\RequirePackage{fix-cm}
\AddToHook{package/hyperref/before}{\RequirePackage[numbers,sort&compress]{natbib}}
\documentclass{iopjournal}
\usepackage{amsmath,amssymb,amsfonts}
\usepackage[normalem]{ulem}

\usepackage{leftindex}
\numberwithin{equation}{section}

\usepackage{amsthm}
\usepackage{dsfont}

\usepackage{braket}
\usepackage{bbm}
\usepackage{relsize}
\usepackage{hhline}
\usepackage{comment}
\usepackage{diagbox}
\usepackage{mathrsfs}
\usepackage{bm}
\usepackage{array}

\usepackage{tikz}
\usetikzlibrary{calc}

\usepackage{enumerate}
\usepackage{textcomp}
\usepackage{stmaryrd}
\SetSymbolFont{stmry}{bold}{U}{stmry}{m}{n}
\usepackage{lettrine}
\usepackage{multirow}
\usepackage{float}
\usepackage{mdframed}
\usepackage{cancel}

\DeclareFontFamily{U}{BOONDOX-calo}{\skewchar\font=45 }
\DeclareFontShape{U}{BOONDOX-calo}{m}{n}{
  <-> s*[1.05] BOONDOX-r-calo}{}
\DeclareFontShape{U}{BOONDOX-calo}{b}{n}{
  <-> s*[1.05] BOONDOX-b-calo}{}
\DeclareMathAlphabet{\mathcalboondox}{U}{BOONDOX-calo}{m}{n}
\SetMathAlphabet{\mathcalboondox}{bold}{U}{BOONDOX-calo}{b}{n}
\DeclareMathAlphabet{\mathbcalboondox}{U}{BOONDOX-calo}{b}{n}

\usepackage{subcaption}
\DeclareCaptionFont{iopcaption}{\fontsize{8}{10}\selectfont}
\usepackage{xstring}
\usetikzlibrary{decorations.pathmorphing} 
\usetikzlibrary{decorations.pathreplacing}
\usetikzlibrary{decorations.markings} 
\usetikzlibrary{arrows} 
\usetikzlibrary{shapes} 
\usetikzlibrary{matrix} 
\usetikzlibrary{positioning} 
\usetikzlibrary{shapes.multipart}
\tikzset{->-/.style={decoration={
  markings,
  mark=at position .5 with {\arrow{>}}},postaction={decorate}}}

\usepackage{booktabs}
\usepackage{tabularx}
\usepackage{makecell}
\usepackage[most]{tcolorbox}

\newcolumntype{C}{>{\centering\arraybackslash}X}

\def\INDEXSET{\mathcal{I}}

\def\re{{\rm e}}
\def\ri{{\rm i}}
\newcommand{\REGf}{\rho}
\newcommand{\WW}[5]{W\left(#1\,\,\bigg|\,\,\,\!\begin{matrix}
  #5 &#4\\[2pt]
  #2 & #3
\end{matrix}\right)}

\newcommand{\WWpq}[7]{W^{(#6,#7)}\left(#1\,\,\bigg|\,\,\,\!\begin{matrix}
  #5 &#4\\[2pt]
  #2 & #3
\end{matrix}\right)}

\newcommand{\F}[7]{
\draw[-] (#1+0,#2+0)--(#1+1,#2+0);
\draw[-] (#1+1,#2+0)--(#1+1,#2+1);
\draw[-] (#1+1,#2+1)--(#1+0,#2+1);
\draw[-] (#1+0,#2+1)--(#1+0,#2+0);
\node[anchor=north east] at (#1,#2) {#3};
\node[anchor=north west] at (#1+1,#2) {#4};
\node[anchor=south west] at (#1+1,#2+1) {#5};
\node[anchor=south east] at (#1,#2+1) {#6};
\node at (#1+0.5,#2+0.5) {#7};
}
\newcommand{\Winding}{w}

\newcommand{\FScal}[8]{
\draw[-] (#1+0,#2+0)--(#1+#3,#2+0);
\draw[-] (#1+#3,#2+0)--(#1+#3,#2+#3);
\draw[-] (#1+#3,#2+#3)--(#1+0,#2+#3);
\draw[-] (#1+0,#2+#3)--(#1+0,#2+0);
\node[anchor=north east] at (#1,#2) {#4};
\node[anchor=north west] at (#1+#3,#2) {#5};
\node[anchor=south west] at (#1+#3,#2+#3) {#6};
\node[anchor=south east] at (#1,#2+#3) {#7};
\node at (#1+0.5*#3,#2+0.5*#3) {#8};
}

\newcommand{\tikzDotsH}[2]{\fill (#1-0.2,#2) circle (1pt)
        (#1,#2) circle (1pt)
        (#1+0.2,#2) circle (1pt);}
\newcommand{\tikzDotsd}[2]{\fill (#1-0.2,#2+0.2) circle (1pt)
        (#1,#2) circle (1pt)
        (#1+0.2,#2-0.2) circle (1pt);}
\newcommand{\tikzDotsV}[2]{\fill (#1,#2+0.2) circle (1pt)
        (#1,#2) circle (1pt)
        (#1,#2-0.2) circle (1pt);}

\newcommand{\Ft}[3]{
\draw[-] (#1+0,#2+0)--(#1+1.25,#2+0);
\draw[-] (#1+1.25,#2+0)--(#1+1.25,#2+1.25);
\draw[-] (#1+1.25,#2+1.25)--(#1+0,#2+1.25);
\draw[-] (#1+0,#2+1.25)--(#1+0,#2+0);
\node at (#1+0.675,#2+0.65) {#3};
}

\newcommand{\rotF}[7]{
\begin{scope}[rotate around={45:(#1+0.5,#2+0.5)}]
  \draw (#1+0,#2+0)--(#1+1,#2+0);
  \draw (#1+1,#2+0)--(#1+1,#2+1);
  \draw (#1+1,#2+1)--(#1+0,#2+1);
  \draw (#1+0,#2+1)--(#1+0,#2+0);

  \node[anchor=north] at (#1,#2) {#3};
  \node[anchor=west] at (#1+1,#2) {#4};
  \node[anchor=south] at (#1+1,#2+1) {#5};
  \node[anchor=east] at (#1,#2+1) {#6};
  \node at (#1+0.5,#2+0.5) {#7};
\end{scope}
}

\newcommand{\rotFWLines}[9]{%
  \pgfmathsetmacro{\hw}{0.5*#8} %
  \pgfmathsetmacro{\hh}{0.5*#9} %

  \coordinate (FWC) at (#1,#2);
  \coordinate (FWT) at ($(FWC)+(0,\hh)$);
  \coordinate (FWR) at ($(FWC)+(\hw,0)$);
  \coordinate (FWB) at ($(FWC)+(0,-\hh)$);
  \coordinate (FWL) at ($(FWC)+(-\hw,0)$);

  \draw (FWT) -- (FWR) -- (FWB) -- (FWL) -- cycle;
  \draw[dashed] ($(FWC)+(-\hw,-\hh)$) -- ($(FWC)+(-\hw,+\hh)$);
  \draw[dashed] ($(FWC)+(\hw,-\hh)$) -- ($(FWC)+(\hw,+\hh)$);
  \node[anchor=south] at (FWT) {#3};
  \node[anchor=west]  at (FWR) {#4};
  \node[anchor=north] at (FWB) {#5};
  \node[anchor=east]  at (FWL) {#6};
  \node at (FWC) {#7};
}

\newcommand{\rotFHLines}[9]{%
  \pgfmathsetmacro{\hw}{0.5*#8} %
  \pgfmathsetmacro{\hh}{0.5*#9} %

  \coordinate (FWC) at (#1,#2);
  \coordinate (FWT) at ($(FWC)+(0,\hh)$);
  \coordinate (FWR) at ($(FWC)+(\hw,0)$);
  \coordinate (FWB) at ($(FWC)+(0,-\hh)$);
  \coordinate (FWL) at ($(FWC)+(-\hw,0)$);

  \draw (FWT) -- (FWR) -- (FWB) -- (FWL) -- cycle;
  \draw[dashed] ($(FWC)+(-\hw,-\hh)$) -- ($(FWC)+(+\hw,-\hh)$);
  \draw[dashed] ($(FWC)+(-\hw,\hh)$) -- ($(FWC)+(\hw,\hh)$);
  \node[anchor=south] at (FWT) {#3};
  \node[anchor=west]  at (FWR) {#4};
  \node[anchor=north] at (FWB) {#5};
  \node[anchor=east]  at (FWL) {#6};
  \node at (FWC) {#7};
}

\newcommand{\Larrow}[2]{
\draw[-<,thick](#1,#2)--( #1 + 0.5 , #2  );
\draw[-,thick]( #1 + 0.4 , #2 )--(#1 + 1 ,#2 );
}

\newcommand{\Rarrow}[2]{
\draw[->,thick](#1,#2)--( #1 + 0.5 , #2  );
\draw[-,thick]( #1 + 0.4 , #2 )--(#1 +1 ,#2 );
}

\newcommand{\Uarrow}[2]{
\draw[->,thick](#1,#2)--( #1  , #2 + 0.5 );
\draw[-,thick]( #1  , #2 +0.4 )--(#1 ,#2 +1 );
}

\newcommand{\Darrow}[2]{
\draw[-<,thick](#1,#2)--( #1  , #2 + 0.5 );
\draw[-,thick]( #1  , #2 + 0.4 )--(#1 ,#2 + 1 );
}

\newcommand{\crp}{\lambda}

\newcommand{\zfa}{\mathbb{A}} \newcommand{\rra}{A}
\newcommand{\rrb}{B}
\newcommand{\rrc}{C}
\newcommand{\rrd}{D}

\newcommand{\Q}{\bm{Q}}

\newcommand{\cL}{\mathcal{L}}
\newcommand{\cO}{\mathcal{O}}
\newcommand{\cN}{\mathcal{N}}
\newcommand{\cC}{\mathcal{C}}
\newcommand{\cE}{\mathcal{E}}
\newcommand{\cT}{\mathcal{T}}
\newcommand{\cD}{\mathcal{D}}
\newcommand{\cH}{\mathcal{H}}
\newcommand{\cM}{\mathcal{M}}

\newcommand{\cZ}{\mathcal{Z}}
\newcommand{\fB}{\mathfrak{B}}
\newcommand{\fT}{\mathfrak{T}}
\newcommand{\fZ}{\mathfrak{Z}}
\newcommand{\Z}{{\mathbb Z}}
\newcommand{\id}{\text{id}}
\newcommand{\VecCat}{\mathsf{Vec}}
\newcommand{\Rep}{\mathsf{Rep}}
\newcommand{\Mod}{\mathsf{Mod}}

\newcommand{\dimtext}{\text{dim}}
\newcommand{\Ising}{\mathsf{Ising}}

\newcommand{\coev}{\text{coev}}
\newcommand{\TY}{\mathsf{TY}}
\newcommand{\Bsym}{\mathfrak{B}^{\text{sym}}}
\newcommand{\Bphys}{\mathfrak{B}^{\text{phys}}}

\newcommand{\phys}{\text{phys}}
\newcommand{\ot}{\otimes}
\newcommand{\Fib}{\mathsf{Fib}}

\providecommand{\kket}[1]{\lvert #1\rangle\!\rangle}
\providecommand{\bbra}[1]{\langle\!\langle #1\rvert}
\providecommand{\dbraket}[2]{\langle\!\langle #1\vert #2\rangle\!\rangle}
\providecommand{\qd}{\mathrm{d}}            %

\providecommand{\tet}[6]{\begin{bmatrix}#1&#2&#3\\#4&#5&#6\end{bmatrix}}

  \definecolor{kinkphi}{rgb}{0.10,0.25,0.60}%
  \definecolor{kinkcut}{rgb}{0.10,0.45,0.20}%
  \definecolor{kinkv}{rgb}{0.60,0.12,0.12}%
  \definecolor{kinkbd}{gray}{0.55}%
  \definecolor{kinkblob}{gray}{0.78}%
  \tikzset{
    kbd/.style={color=kinkbd, line width=0.4pt},
    kslice/.style={color=kinkbd, densely dotted, line width=0.6pt},
    kvac/.style={line width=0.8pt},
    kv/.style={color=kinkv, line width=1.4pt},
    kphi/.style={color=kinkphi, dashed, line width=1pt},
  }

\NewDocumentCommand{\KacTable}{s m m m}{%
\begin{tikzpicture}[scale=0.9]

    \def\kacp{#2}
    \def\kacq{#3}

    \pgfmathtruncatemacro{\rlast}{\kacp-1}
    \pgfmathtruncatemacro{\slast}{\kacq-1}

    \IfBooleanF{#1}{%
        \fill[gray!20]
            (0,0)
            -- (\kacp,0)
            -- (\kacp,\kacq)
            -- cycle;
    }

    \draw (0,0) rectangle (\kacp,\kacq);

    \foreach \r in {0,...,\kacp} {
        \draw (\r,0) -- (\r,0.08);
        \node[below] at (\r,0) {$\r$};
    }

    \foreach \s in {0,...,\kacq} {
        \draw (0,\s) -- (0.08,\s);
        \node[left] at (0,\s) {$\s$};
    }

    \node[below] at ({\kacp/2},-0.55) {$r$};
    \node[left] at (-0.55,{\kacq/2}) {$s$};

    \IfBooleanF{#1}{%
        \draw[dashed] (0,0) -- (\kacp,\kacq);
    }

    \foreach \r in {1,...,\rlast} {
        \foreach \s in {1,...,\slast} {
            \node[
                circle,
                fill,
                inner sep=1.5pt
            ] at (\r,\s) {};
        }
    }

    \foreach \r/\s/\lab in {#4} {
        \node[
            above right,
            font=\scriptsize,
            inner sep=1pt
        ] at (\r,\s) {$\lab$};
    }

\end{tikzpicture}%
}

\tcbset{
    lecturebox/.style={
        enhanced,
        breakable,
        colback=black!7,
        colframe=black!15,
        boxrule=0.4pt,
        arc=1mm,
        left=3mm,
        right=3mm,
        top=2.5mm,
        bottom=2.5mm,
        before skip=4mm,
        after skip=4mm,
    }
}

\newtcolorbox[auto counter]{exercise}[1][]{
    lecturebox,
    before upper={%
        \textbf{Exercise~\thetcbcounter}\qquad
    },
    #1,
}

\newtcolorbox{solution}{
    lecturebox,
    before upper={%
        \textbf{Solution}\qquad
    },
}

\newif\ifshowsolution
\showsolutiontrue   %

\newcommand{\op}[1]{\boldsymbol{#1}}
    
\begin{document}

\articletype{Topical review}

\title{Recent advances on integrable models, 2-D CFTs, and non-invertible symmetries}

\author{Lea E.\ Bottini\,\orcid{0000-0003-4994-1533}$^{a}$,
Sascha Gehrmann\,\orcid{0000-0002-9817-3000}$^{b,c}$,
Enrico Marchetto\,\orcid{0000-0002-2102-383X}$^{d}$,
Alessio Miscioscia\,\orcid{0000-0001-6747-0929}$^{e}$,
Davide~Polvara\,\orcid{0000-0001-5550-6453}$^{f}$,
Alessandro Sfondrini\,\orcid{0000-0001-5930-3100}$^{g,h}$%
\footnote{Corresponding author. On leave from the University of Padova, Italy.}\par}

\affil{$^{a}$ Institut des Hautes
\'Etudes Scientifiques, Bures-sur-Yvette, France}

\affil{$^{b}$ The Rudolf Peierls Centre for Theoretical Physics, Oxford University, Oxford OX1 3PU, UK}

\affil{$^{c}$ SISSA and INFN, via Bonomea 265, 34136 Trieste, Italy}

\affil{$^{d}$ Deutsches Elektronen-Synchrotron DESY, Notkestr. 85, 22607 Hamburg, Germany}

\affil{$^{e}$ C.~N.~Yang Institute for Theoretical Physics, Stony Brook University, Stony Brook, NY 11794, USA}

\affil{$^{f}$
Institut f\"ur Theoretische Physik, Universit\"at Hamburg,
Luruper Chaussee 149, 22761 Hamburg, Germany}

\affil{$^{g}$ School of Mathematics, University of Birmingham, Watson Building, Edgbaston, Birmingham, B15 2TT, UK}

\affil{$^{h}$ INFN, Sezione di Padova, via Marzolo 8, 35131 Padova, Italy}

\email{\href{mailto:bottini@ihes.fr}{bottini@ihes.fr},
\href{mailto:sgehrman@sissa.it}{sgehrman@sissa.it},
\href{mailto:enrico.marchetto@desy.de}{enrico.marchetto@desy.de},
\href{mailto:alessio.miscioscia@stonybrook.edu}{alessio.miscioscia@stonybrook.edu},
\href{mailto:davide.polvara@desy.de}{davide.polvara@desy.de},
\href{mailto:a.sfondrini@bham.ac.uk}{a.sfondrini@bham.ac.uk}\par}

\preprintnr{DESY-26-181; YITP-SB-2026-19; ZMP-HH/26-41.}

\begin{abstract}
\begin{minipage}{\textwidth}
In two dimensions, it is possible to construct quantum models which are interacting, describe non-trivial physical phenomena, and yet are solvable. Some of these models are defined on a lattice, while others arise from the quantisation of a classical field theory; either way, the root cause of their solvability is the presence of symmetries --- also called integrability. This topical review highlights the relation between integrable lattice models, integrable quantum field theories, and two-dimensional conformal field theories, as well as modern techniques to solve them. We give special attention to recent developments, including the study of non-invertible symmetries in all these models. This material was originally presented at the 2026 Young Researchers School in Budapest.
\end{minipage}
\end{abstract}

\vspace{10pt}
\noindent\rule{\textwidth}{1pt}
\tableofcontents
\noindent\rule{\textwidth}{1pt}
\vspace{10pt}

\newpage
\section{Introduction and summary}
Interacting quantum systems can rarely be described exactly. In most cases, interacting quantum field theories can only be described by perturbatively expanding around a free limit, or numerically (e.g.\ by means of a lattice discretisation). Both of these approaches have limitations when we want to address non-perturbative properties of these models. Remarkably, for some special models, there exist exact methods which can provide non-perturbative results for observables of an interacting quantum field theory, such as its scattering matrix, spectrum, form factors, or correlation functions ~\cite{Mussardo:2020rxh,Mussardo:1992uc}. These special models usually live in two spacetime dimensions: they are quantum field theories (with or without conformal symmetry) and lattice models closely related to them. The reason for their solvability is the presence of an infinite number of ``hidden'' symmetries that impose powerful constraints on physical observables.

The study of these exactly-solvable models, and indeed  QFTs, can be approached from several complementary directions. Two particularly fruitful viewpoints are to regard them either as relevant deformations of conformal field theories or as continuum limits of microscopic lattice models. These perspectives motivate the structure of this review, which devotes substantial attention both to two-dimensional conformal field theory and to exact results in integrable lattice models.

The difference between two- and higher-dimensional models is especially evident for conformal field theories. Their local conformal symmetry is enhanced to an infinite-dimensional algebra, the Virasoro algebra, whose representation theory imposes powerful constraints on the spectrum and correlation functions of the theory. In favourable cases, these constraints are strong enough to allow for an essentially complete solution. The Virasoro minimal models provide the most celebrated examples of such exactly solvable conformal field theories.

Integrability also arises naturally in certain lattice models. There, the Yang--Baxter equation ensures the existence of a family of mutually commuting transfer matrices and, consequently, of infinitely many conserved quantities. This rich symmetry structure severely restricts the dynamics and leads to exact functional relations and non-linear integral equations. Solving these equations yields non-perturbative information about the spectrum, thermodynamics, and finite-size properties of the model.

Taking the continuum limit of an integrable lattice model often produces an integrable quantum field theory. From this viewpoint, integrable field theories can be understood as special deformations of conformal field theories that preserve an infinite set of conserved charges. Although conformal invariance is generally broken away from the critical point, enough of the underlying structure survives to retain exact control over many physical observables.

The central role of symmetry in obtaining exact results motivates a careful study of the symmetry structures available in two-dimensional quantum field theory. In the modern perspective, ordinary invertible symmetries—traditionally described by groups—are complemented by non-invertible symmetries. Rather than following a group law, these symmetries obey a fusion algebra (the fusion of two symmetry operators may yield a sum of operators instead of a single one) and are described by fusion categories.

Despite this generalisation, an important geometric picture remains. Symmetries are represented by topological defect lines, which can be freely deformed on the spacetime manifold as long as they do not cross local operator insertions. Non-invertible symmetries therefore retain much of the power of conventional symmetries, while leading to qualitatively new structures.
These symmetries impose strong constraints on the dynamics of a quantum field theory. In particular, they restrict the operator content, the allowed renormalisation-group flows, and the scattering data. Their presence can also modify the usual crossing relations obeyed by the $S$-matrix, providing new consistency conditions that are especially powerful in integrable theories.

The scattering theory of integrable quantum field theories can be studied through the integrable bootstrap programme. Its starting point is the existence of infinitely many conserved charges. These charges forbid particle production and non-elastic processes, so that scattering is elastic. Moreover, every multi-particle \(n\!\to\! n\) scattering process factorises into an ordered sequence of two-particle scatterings.

This dramatic simplification makes the exact determination of the S-matrix possible. The two-particle amplitudes are constrained by integrability, internal (invertible and non-invertible) symmetries, unitarity, analyticity, and crossing symmetry, as well as by their pole structure, which encodes bound states and other physical singularities. Taken together, these conditions often determine the $S$-matrix exactly, up to well-understood ambiguities, and provide non-perturbative access to the scattering data of the theory. 

From the viewpoint in which an integrable quantum field theory arises as a deformation of a conformal field theory, the S-matrix is not always the most natural observable. A conformal field theory is scale invariant and has no intrinsic mass scale; consequently, it does not admit the conventional massive asymptotic particle states on which the standard S-matrix description is based. More natural observables are instead finite-volume energy levels and thermodynamic quantities, such as the thermal free-energy and entropy densities.

In integrable theories, these observables are related to the exact scattering data through the thermodynamic Bethe ansatz (TBA). Starting from the S-matrix, the TBA yields a set of integral equations whose solutions determine the thermodynamic properties of the system and, through a suitable finite-volume interpretation, its energy spectrum. In this way, the TBA provides a bridge between the scattering description of massive integrable quantum field theories and the finite-size observables that are natural from the conformal-field-theory perspective.

The complementary viewpoints outlined above form the guiding thread of these notes, prepared for the \textit{Young Researchers School on Integrability and CFT$_2$}. Our aim is to introduce the main ideas and techniques that make two-dimensional quantum field theories and lattice models particularly amenable to exact analysis.

We conclude this introduction with a brief guide to the chapters.

\paragraph{Chapter~\ref{sec:cft2}. Two-dimensional Conformal Field Theory.}
In this chapter, we provide a basic introduction to 2D CFTs. As in existing reviews of the subject, we begin by deriving the conformal algebra, constructing the Hilbert space, and discussing the role of the stress-energy tensor. We then derive the operator-product expansion (OPE) and correlation functions with a small number of insertions. To lay the groundwork for the techniques developed later in this review, we introduce Virasoro minimal models, discuss their spectra, and derive their Virasoro conformal blocks using the conformal bootstrap approach. Some derivations are presented as exercises for readers who wish to engage actively with the material, prepare for the rest of the lectures, and begin independent research.

\paragraph{Chapter~\ref{sec:Smat}. S-matrix bootstrap in $1+1$ dimensions.}
In this chapter, we show how to derive the analytic S-matrix of 1+1-dimensional integrable massive quantum field theories starting from the assumption of absence of production in scattering processes. This is a well-established topic, and different notes can be found in the literature (e.g.\ \cite{Dorey:1996gd, Bombardelli:2016scq}). In addition to reviewing some well-known features of factorised scattering, we give particular emphasis to the step-by-step derivation and resolution of the crossing equations and the role of symmetries in constraining the scattering. The chapter contains several solved exercises aimed at anyone who wants to become familiar with the topic of quantum integrability.

\paragraph{Chapter~\ref{sec:noninv}. Non-invertible symmetries in $(1+1)$ dimensions.}
In this chapter, we introduce non-invertible symmetries in two space-time dimensions. We start by reviewing how ordinary symmetries can be rephrased in terms of topological operators, and show how dropping the requirement of invertibility naturally leads to topological lines described by a fusion category. We then discuss gauging and 't~Hooft anomalies, and see that gauging a non-abelian group already gives rise to a non-invertible symmetry. We proceed to show how a theory that is self-dual
under gauging a finite abelian group symmetry has a duality defect, with the most emblematic example being the Kramers--Wannier duality line in the critical Ising model. We then turn to the dynamics, and we show how these symmetries constrain the number of gapped vacua and modify the crossing relation for kink scattering, using deformations of the tricritical Ising model as examples throughout. Finally, we introduce the symmetry topological field theory (SymTFT), a three-dimensional topological field theory which separates the symmetry from the dynamics, and describe gapped phases in terms of its topological boundary conditions.

\paragraph{Chapter~\ref{sec:lattice}. Lattice Models and their continuum limit.}
Here we approach exactly solvable quantum field theories from the lattice side. After recalling how effective field theories and conformal invariance emerge at a continuous phase transition, we introduce the restricted solid-on-solid (RSOS) models as a concrete family of
two-dimensional integrable face models and formulate them through the
transfer-matrix framework. We then present the basics of integrability: the
Yang--Baxter equation, the Temperley--Lieb algebra, and the crossing and
inversion relations of the Boltzmann weights. Using the fusion procedure, we
construct a hierarchy of commuting transfer matrices labelled by $(p,q)$, whose
eigenvalues obey the functional relations known as the $T$-system and the
$Y$-system. Combining these relations with the analytic properties of the
eigenvalues, we derive non-linear integral equations (NLIE) for the finite-size
corrections to the ground state and to excited states. Their evaluation, which
relies on the dilogarithm trick, yields the central charge and the conformal
weights of the critical RSOS$(p,p)$ models. For $p=1$ we recover the unitary
Virasoro minimal models, while for higher $p$ we obtain the superconformal series~\cite{Friedan:1984rv,Bershadsky:1985dq} and, more generally,
the diagonal $\widehat{su}(2)$ coset models~\cite{Goddard:1984vk, Goddard:1986ee,Date:1987wy}.
In this chapter, the Yang--Baxter equation, fusion, the $T$- and $Y$-systems and
the NLIE are all derived from first principles under the standard assumption of the Bethe hypothesis. We do rely on  the operator--state correspondence and the formula for the finite-size spectrum of a CFT on the cylinder from chapter~\ref{sec:cft2}, which allow us to read off
the central charge and the scaling dimensions from the asymptotics of the lattice eigenvalues.
The Yang--Baxter equation, which we derive for the Boltzmann weights, is the lattice analogue of the consistency condition for factorised scattering in the $S$-matrix bootstrap, and the crossing and inversion relations of the weights mirror crossing symmetry and unitarity of the $S$-matrix, as seen in chapter~\ref{sec:Smat}.
The $T$- and $Y$-systems derived here are the lattice counterparts of the $Y$-system
appearing in chapter~\ref{sec:TBA}.
Finally, the RSOS models connect to the generalised symmetries discussed in the course on non-invertible symmetries through anyon chains: the height variables of the RSOS model can be interpreted as fusion paths of a fusion category as in chapter~\ref{sec:noninv}.

\paragraph{Chapter~\ref{sec:TBA}. Thermodynamic Bethe Ansatz.}

In this chapter we show how the exact scattering data of an integrable theory can be turned into
finite-volume and thermodynamic observables, which are the natural ones
from the point of view of the UV and IR conformal field theories. We show that periodicity on a circle
constrains the finite-volume spectrum through the Bethe-Yang equations. We illustrate in full detail how those equations can be used in the Lieb--Liniger model.  In relativistic models, however, these equations hold only asymptotically: virtual particles wrapping
around the circle give exponentially small corrections, called L\"uscher  corrections. We use only the asymptotic Bethe equations to derive the thermodynamic
Bethe ansatz (TBA), which expresses the free energy of an integrable model in
terms of its exact $S$-matrix. Exchanging the roles of space and Euclidean time reinterprets the free energy as the ground-state energy on a cylinder of
circumference $R$. This gives a scaling function $c(mR)$ that interpolates
between the massive IR regime and the UV central charge. We extract both the UV and IR values of the central charge
analytically from the TBA. We also
discuss how excited states are obtained by analytic continuation. These ideas are
tested numerically on two examples: the scaling Lee--Yang model, a single TBA
equation, and the magnetically perturbed Ising model, i.e.\ the $E_8$ theory,
whose eight coupled equations display the full Lie-algebraic structure of the
scattering theory. Finally, we show how the TBA can be recast as a local
functional relation, the $Y$-system. We show how this method allows us to extract both the UV central
charge and the conformal dimension of the operator driving the flow.

\ack{
We are especially grateful to Zoltán Bajnok for hosting the 2026 Young Researchers School, which served as the catalyst for these notes.
We thank Federico Ambrosino, Gleb Arutyunov, Daniel Brennan, Alberto Brollo, Saskia Demulder, Patrick Dorey, Paul Fendley, Holger Frahm, Sergey Frolov, Andreas Klümper, and Giuseppe Mussardo for helpful discussions and comments on the notes. 
Finally we also thank all participants of the event for all their amazing questions, for spotting typos and for the wonderful discussions.}

\funding{
We gratefully acknowledge the financial support for that school by COST Action CA22113, ``Fundamental Challenges in Theoretical Physics'' (THEORY-CHALLENGES). 
EM and DP acknowledge support from the German Research Foundation DFG – SFB 1624 – “Higher structures, moduli spaces and integrability” – 506632645. AS gratefully acknowledges support from the CARIPARO Foundation under grant No.~68079.  SG acknowledges support from the EPSRC under grant EP/X030881/1. Further, SG acknowledges support from the European Research Council under the Advanced Grant No. 101199196 (MOSE). Views and opinions expressed are however those of the authors only and do not necessarily reflect those of the European Union or the European Research Council. Neither the European Union nor the granting authority can be held responsible for them.} 

\data{
No new data were created or analysed in this work. Data sharing is not applicable to this article.
Wolfram Mathematica notebooks containing the solutions to some of the exercises are available as part of the arXiv submission of this manuscript.}

\aidecl{%
We used ChatGPT Astra 6.3 and Claude Opus 5.5 for proofreading, creating TikZ figures, searching the literature, and harmonising notation across different parts of the manuscript. Workspace access to ChatGPT was provided through OpenAI's ChatGPT for Academic Researchers program.
}

\newpage
\section{Two-dimensional Conformal Field Theory}
\label{sec:cft2}
Two-dimensional conformal field theory, or 2D CFT, requires little introduction. It is the subject of rigorous mathematical theorems, a framework for investigating quantum field theory, quantum gravity, and string theory, and a tool for describing systems in condensed matter physics and statistical mechanics.

For the purposes of these lecture notes, 2D CFTs are particularly interesting because of their infinite-dimensional conformal symmetry, encoded in the \emph{Virasoro algebra}. This symmetry provides a high degree of analytic control, allowing us to address questions that would be difficult to tackle in other systems. These theories also provide a natural starting point for the study of \emph{integrability}, the central property explored in this lecture series and introduced in the other courses. These notes provide the necessary background for readers unfamiliar with conformal invariance, the Virasoro algebra, and minimal models. The exercises offer a practical approach to the subject, helping readers develop familiarity with the main concepts as they work through the notes.

Starting from conformal transformations, we study the conformal algebra and then introduce the Virasoro algebra, which underlies the subsequent developments. In particular, its representations organize the Hilbert space of 2D CFTs in terms of \emph{Verma modules} and their quotients by null submodules. Through the state-operator correspondence, the same organization applies to local operators. This representation-theoretic structure also constrains correlation functions through Ward identities and, for suitable degenerate insertions, Belavin--Polyakov--Zamolodchikov (BPZ) equations. Together with crossing symmetry, these constraints restrict the spectrum and the operator-product expansion (OPE) coefficients.

Our discussion develops these ideas up to the Virasoro minimal models, a particularly useful class of theories that provides the foundation for the other courses. The treatment is introductory and does not aim to be comprehensive. Many books and reviews offer complementary perspectives and further developments; see \cite{DiFrancesco:1997nk,Ginsparg:1988ui,Gaberdiel:1999mc,Cardy:2008jc,Tong:2009np,Ribault:2014hia,Qualls:2015qjb,Alday:CFTlectures,Teschner:2017del,Simmons-Duffin:2016gjk, Ribault:2016sla} for a non-exhaustive selection that readers may consult alongside these notes.

\subsection{From conformal transformations to the Virasoro algebra}
In this section we will ask ourselves the following question: what happens to a given field theory if we impose invariance under transformations of the Euclidean metric that preserve the angles? It turns out that this requirement is highly constraining, and introduces an amount of symmetry that, under certain conditions, leads to the full solution of the field theory.
\subsubsection{Consequences of conformal transformations}
We start by defining \emph{conformal transformations} of the metric. Given a local QFT defined on the Euclidean flat space $\mathbb{R}^d$, parametrized by a set of coordinates $x^{\mu}$ and with metric $\text{d}s^2=\delta_{\mu \nu}\text{d}x^{\mu} \text{d}x^{\nu}$, we are interested in finding the constraints imposed by the following coordinate transformation: 
\begin{equation} \label{eq: conf transformation}
    x^{\mu}\to x'^{\mu}(x) \ , \quad  \text{such that} \quad  \text{d}s'^2= \Omega^2(x) \text{d}s^2 \ , 
\end{equation}
where the \emph{Weyl} factor appears and can be computed explicitly: starting from flat space, 
\begin{equation} \label{eq: def Omega}
    \delta_{\mu \nu} \frac{\partial x'^{\mu}}{\partial x^{\rho}} \frac{\partial x'^{\nu}}{\partial x^{\sigma}}= \Omega^2(x) \delta_{\rho \sigma} \ .
\end{equation}
We can immediately get a heuristic understanding of this set of transformations: if we simply consider $\Omega^2(x)=1$, we recover Euclidean isometries on the nose; pointwise, i.e., computing the $\Omega^2(x)$ factor in a point $x_0$, the factor $\Omega^2(x_0)$ is in general a number different from 1, leading to a length rescaling. Hence, locally we should imagine this set of transformations to describe, on top of translations, the effect of a rotation combined with a scaling.
\begin{exercise} 
    \textbf{Conformal transformations and angles} \\
    Show that conformal transformations do not modify angles.
\end{exercise}
\begin{solution}
    Given two vectors $v_{1}^{\mu}$ and $v_{2}^{\nu}$, we can define the angle between them via:
    \begin{equation}
        \cos \theta= \frac{v_{1} \cdot v_{2}}{|v_1| |v_2|}=\frac{\delta_{\mu \nu}v_{1}^{\mu} v_{2}^{\nu}}{\sqrt{\delta_{\rho \sigma }v_1^{\rho} v_{1}^{\sigma}} \sqrt{\delta_{\lambda \tau}v_2^{\lambda} v_{2}^{\tau}}} \ .
    \end{equation}
    We can then consider the effect of a conformal transformation on a generic scalar product 
    \begin{equation}
        v' \cdot w'=\delta_{\mu \nu} J^{\mu}_{\;\rho}J^{\nu}_{\;\sigma}v^{\rho} w^{\sigma} \ .
    \end{equation}
    where $J^{\mu}_{\;\nu}$ is the Jacobian
    \begin{equation}
        J^{\mu}_{\;\nu}=\frac{\partial x'^{\mu}}{\partial x^{\nu}} \ .
    \end{equation}
    Employing the constraint given by the equation \eqref{eq: def Omega}, we get
    \begin{equation}
        v' \cdot w'=\Omega^2(x) \;  v \cdot w \ ,
    \end{equation}
    leading to the equivalence between the angle pre and post-transformation:
    \begin{equation}
    \cos \theta'= \frac{v'_{1} \cdot v'_{2}}{|v'_1| |v'_2|}=\frac{\Omega^2(x) \; v_{1} \cdot v_{2}}{\Omega(x) |v_1| \Omega(x) |v_2| }=\cos \theta  \ .
    \end{equation}
\end{solution}
We are now interested in the constraints that the invariance under Weyl transformations entails in a QFT: in particular, which symmetry group do they correspond to? We can first derive the \emph{algebra} of these transformations by considering an \emph{infinitesimal} coordinate transformation:
\begin{equation} \label{eq: inf repara}
    x'^{\mu}(x)=x^{\mu}+\varepsilon^{\mu}(x) \ ,
\end{equation}
where $|\varepsilon(x)| \ll 1$. We can compute the Weyl factor at first order in $\varepsilon(x)$ using the definition \eqref{eq: def Omega}:
\begin{equation} \label{eq: almost killing}
    \Omega^2(x)=1+2\omega(x) \ , \qquad  \partial_\mu \varepsilon_\nu(x)+\partial_\nu \varepsilon_\mu(x)=2 \omega(x) \delta_{\mu \nu} \ .
\end{equation}
The second equation can be conveniently manipulated by taking the trace over the left and the right-hand side. This operation returns a closed form of $\omega(x)$ in terms of the infinitesimal factor $\varepsilon(x)$:
\begin{equation}
    \omega(x)=\frac{1}{d} \partial \cdot \varepsilon(x) \ , 
\end{equation}
which corresponds to an infinitesimal Weyl factor. Plugging this result back into the equation \eqref{eq: almost killing}, it leads to the \emph{conformal Killing equation} in flat space
\begin{equation} \label{eq: conformal killing eq}
    \partial_\mu \varepsilon_\nu(x)+\partial_\nu \varepsilon_\mu(x)=\frac{2}{d} \partial \cdot \varepsilon(x) \delta_{\mu \nu} \ .
\end{equation}
The solutions to equation \eqref{eq: conformal killing eq} are conformal Killing vectors and each one is associated with a generator of the symmetry algebra. The symmetry generated by the conformal Killing vectors is called \emph{conformal symmetry}.
\paragraph{Solving the conformal Killing equation in $d=1$.}  In this particularly simple case, the conformal Killing equation simplifies to an identity for $\varepsilon(x)$:
    \begin{equation}
        \partial \varepsilon(x)+\partial \varepsilon(x)=2 \partial  \varepsilon(x) \ .
    \end{equation}
    We conclude that in $d=1$ \emph{every} smooth reparametrization $x \to x+\varepsilon(x)$ generates a conformal transformation. 
\paragraph{Solving the conformal Killing equation in $d=2$.}
This case is slightly more complicated than the $d=1$ one, and it will be the cornerstone for the rest of the course. In Cartesian coordinates $\lbrace x_1,x_2 \rbrace$, the conformal Killing equation splits into two equations for the Cartesian components of $\varepsilon(x)$:
    \begin{equation}
         \partial_1 \varepsilon^1(x)=\partial_2 \varepsilon^2(x) \ , \qquad \partial_1 \varepsilon^2(x)+\partial_2 \varepsilon^1(x)=0 \ .
    \end{equation}
    It is more enlightening to study these equations in \emph{complex} coordinates $\lbrace z , \Bar{z} \rbrace$, defined as $z=x_1+i x_2, \Bar{z}=x_1-i x_2$: after the change of coordinates, the two equations read:
    \begin{equation}
        \partial_{z}\varepsilon^{\Bar{z}}(z,\Bar{z})=0 \ , \quad \partial_{\Bar{z}}\varepsilon^{z}(z,\Bar{z})=0 \ .
    \end{equation}
    These are the \emph{Cauchy--Riemann conditions} which define holomorphic and anti-holomorphic complex functions. In particular, the component $\varepsilon^{\Bar{z}}(z,\Bar{z})$ of the infinitesimal deformation is bound to be an anti-holomorphic function, while the component $\varepsilon^{z}(z,\Bar{z})$ is a holomorphic function. 

    In what follows, we will adopt a less cluttered notation: 
    \begin{equation}
        \partial_z \to \partial \ , \quad \partial_{\Bar{z}}\to \bar{\partial} \ , \quad \varepsilon^{z}(z, \Bar{z})=\varepsilon(z) \ , \quad \varepsilon^{\Bar{z}}(z,\Bar{z})=\bar{\varepsilon}(\Bar{z}) \ .
    \end{equation}
    The first immediate conclusion is that two-dimensional CFTs are naturally studied in the complex plane $\mathbb{C} \simeq \mathbb{R}^2$; secondly, in 2D every locally invertible holomorphic (or anti-holomorphic) change of coordinates 
    \begin{equation}
        z \to z+\varepsilon(z) \ , \qquad \Bar{z} \to \Bar{z} +  \Bar{\varepsilon}(\Bar{z}) 
    \end{equation}
    will generate an infinitesimal conformal transformation.
    \begin{exercise}
        \textbf{Solving the conformal Killing equation in $d\geq3$} \\
        In this exercise you are asked to compute the conformal Killing vectors in $d \geq 3$ \cite{Rychkov:2016iqz,Simmons-Duffin:2016gjk,Alday:CFTlectures}. In dimensions higher than two (sometimes simply called: higher dimensions) conformal transformations are generated by a \emph{finite} number of infinitesimal change of coordinates.
        \begin{enumerate}
            \item Consider the divergence of $\varepsilon^{\mu}(x)$:
            \begin{equation}
                \partial \cdot \varepsilon(x)=f(x) \ .
            \end{equation}
            Starting from the conformal Killing equation \eqref{eq: conformal killing eq}, derive an equation for the second derivative of $\varepsilon^{\mu}(x)$ as a function of $f(x)$. 
            \item Show that:
            \begin{equation}
                \partial_\mu \partial_\nu f(x)=0  \ 
            \end{equation}
            and solve the equation for $f(x)$.
            \item Using the solution for $f(x)$, find the most general solution for $\varepsilon^{\mu}(x)$. How many independent conformal Killing vectors did you find?
        \end{enumerate}
    \end{exercise}
    \begin{solution}
        \begin{enumerate}
            \item We start by considering the conformal Killing equation \eqref{eq: conformal killing eq}. We can act with an extra derivative on the left-hand side and then consider the correct permutations of the indices to isolate the second derivative of $\varepsilon^{\mu}(x)$:
\begin{equation}
       \frac12 \left(\partial_{\rho}(\partial_\mu \varepsilon_\nu+\partial_\nu \varepsilon_\mu)+\partial_{\nu}(\partial_\mu \varepsilon_\rho+\partial_\rho \varepsilon_\mu)-\partial_{\mu}(\partial_\rho \varepsilon_\nu+\partial_\nu \varepsilon_\rho)\right)=\partial_{\rho}\partial_{\nu}\varepsilon_{\mu} \ .
\end{equation}
At the same time, the same operation performed on the right-hand side would return:
\begin{equation}
       \dots=\frac{1}{d}\left(\partial_\rho  \partial \cdot \varepsilon \delta_{\mu \nu} +\partial_{\nu}  \partial \cdot \varepsilon \delta_{\mu \rho}-\partial_{\mu} \partial \cdot \varepsilon\delta_{\rho \nu} \right) \ ,
\end{equation}
where the divergence $\partial \cdot \varepsilon(x)=f(x)$ appears. Equating the two right-hand sides, we obtain:
\begin{equation} \label{eq: rewritten cke}
   \partial_{\rho}\partial_{\nu}\varepsilon_{\mu}=\frac{1}{d}\left(\delta_{\mu \nu} \partial_\rho  f  + \delta_{\mu \rho} \partial_{\nu}  f - \delta_{\rho \nu} \partial_{\mu} f \right) \ .
\end{equation}
\item To extract a constraint for $f$, we act with the derivative $\partial^{\mu}$ on both sides of the equation \eqref{eq: rewritten cke}: 
\begin{equation} \label{eq: int f}
     (d-2) \partial_{\rho}\partial_{\nu} f= -\delta_{\rho \nu}\partial^2  f  \ .
\end{equation}
By taking the trace of both sides of the equation, we can write:
\begin{equation} \label{eq: d1}
     2(d-1) \partial^2 f= 0 \ .
\end{equation}
This equation has two solutions: either $d=1$, or $\partial^2 f=0$. Since we are assuming to be in higher dimensions, we choose the second possibility. If we plug our finding in the intermediate result \eqref{eq: int f}, we read:
\begin{equation} \label{eq: d2}
     (d-2) \partial_{\rho}\partial_{\nu} f=0 \ .
\end{equation}
Again, we choose to solve the equation by imposing $\partial_{\rho}\partial_{\nu} f=0$, since we are in higher dimensions. It should be appreciated how the intermediate steps \eqref{eq: d1} and \eqref{eq: d2} would fail if we were not studying the case $d \geq 3$. We can now solve for $f(x)$: since all second derivatives of $f$ vanish, $f$ is affine:
    \begin{equation} \label{eq: f}
        f(x)=A+B_\mu x^{\mu} \ ,
    \end{equation}
    where $A$ is a constant scalar, while $B_{\mu}$ is a constant vector.
    \item Now that the most general solution for $f(x)$ is at our disposal, we can plug it in the equation \eqref{eq: rewritten cke} and obtain:
    \begin{equation} \label{eq: simpl0}
    \partial_{\rho}\partial_{\nu}\varepsilon_{\mu}=\frac{1}{d}\left(B_{\rho} \delta_{\mu \nu} +B_{\nu} \delta_{\mu \rho}-B_{\mu}\delta_{\rho \nu}\right) \ .
    \end{equation}
    The right-hand side is constant, so $\varepsilon^{\mu}(x)$ must be at most quadratic in the coordinates $x^{\mu}$: we can produce the Ansatz:
    \begin{equation}
        \varepsilon^{\mu}(x)= a^{\mu}+b^{\mu \nu} x_{\nu}+c^{\mu \nu \rho} x_{\nu} x_{\rho} \ .
    \end{equation}
    At the same time, the original conformal Killing equation still holds: we can plug the result \eqref{eq: f} and obtain:
    \begin{equation} \label{eq: simpl}
         \partial_\mu \varepsilon_\nu+\partial_\nu \varepsilon_\mu=\frac{2}{d} (A+B_{\rho} x^{\rho}) \delta_{\mu \nu} \ .
    \end{equation}
    Thus, we have the constraints \eqref{eq: simpl0} and \eqref{eq: simpl} to apply to our Ansatz. The first one returns:
    \begin{equation}
        c^{\mu \nu \rho}=\frac{1}{2d}(B^{\rho} \delta^{\mu \nu} +B^{\nu} \delta^{\mu \rho}-B^{\mu}\delta^{\rho \nu}) \ ;
    \end{equation}
    once this solution is implemented, the second constraint reads:
    \begin{equation}
        \frac{1}{2}(b^{\mu \nu}+b^{\nu \mu})=\frac{A}{d}\delta^{\mu \nu} \ .
    \end{equation}
    The final solution becomes:
     \begin{equation}
        \varepsilon^{\mu}(x)= a^{\mu}+b^{[\mu \nu]} x_{\nu}+\frac{A}{d} x^{\mu}+\frac{B^{\rho}}{2d}(2x_{\rho} x^{\mu}-\delta_{\rho}^{\; \mu}x^{2})  \ .
    \end{equation}
    Adopting more conventional labels for the parameters, we rewrite the solution as follows: 
    \begin{equation} \label{eq: inf conf}
        \varepsilon^{\mu}(x)= a^{\mu}+\omega^{\mu \nu} x_{\nu}+\lambda x^{\mu}+b^{\rho}(2 x_{\rho} x^{\mu}-\delta_{\rho}^{\; \mu}x^{2})  \ .
    \end{equation}
    $\lambda$ is a scalar, so it is associated with 1 generator; $b^{\mu}$ and $a^{\mu}$ are vectors, hence they produce $d$ generators each; $\omega^{\mu \nu}$ is an antisymmetric matrix, producing $\frac{d(d-1)}{2}$ generators. In total, we have $\frac{(d+1)(d+2)}{2}$ generators.
        \end{enumerate}
    \end{solution}
    \begin{table}[t]
    \centering
    \small
    \renewcommand{\arraystretch}{1.5}
    \setlength{\tabcolsep}{4pt}

    \begin{tabularx}{\textwidth}{@{} l C c c C @{}}
        \toprule
        \textbf{Transformation}
        &
        \makecell{\textbf{Conformal}\\\textbf{Killing vector}}
        &
        \textbf{Generators}
        &
        \makecell{\textbf{Number of}\\\textbf{generators}}
        &
        \textbf{Finite transformation}
        \\
        \midrule

        Translations
        &
        \(a^\mu\)
        &
        \(P^\mu\)
        &
        \(d\)
        &
        \(x'^\mu = x^\mu + a^\mu\)
        \\

        Rotations
        &
        \(\omega^\mu{}_{\nu}x^\nu\)
        &
        \(M^{\mu\nu}\)
        &
        \(\frac{1}{2}d(d-1)\)
        &
        \(x'^\mu = \Lambda^\mu{}_{\nu}x^\nu\)
        \\

        Dilatations
        &
        \(\lambda x^\mu\)
        &
        \(D\)
        &
        \(1\)
        &
        \(x'^\mu = e^\lambda x^\mu\)
        \\

        \makecell[l]{Special conformal\\transformations}
        &
        \(\displaystyle
        b^{\rho}(2 x_{\rho} x^{\mu}-\delta_{\rho}^{\; \mu}x^{2})
        \)
        &
        \(K^\mu\)
        &
        \(d\)
        &
        \(\displaystyle
            x'^\mu
            =
            \frac{x^\mu - b^\mu x^2}{1 - 2b\cdot x + b^2x^2},
            \)
        \\
        \bottomrule
    \end{tabularx}
    \caption{Conformal Killing vectors, generators, and finite conformal
    transformations in \(d\) dimensions.}
    \label{tab:conformal-transformations}
\end{table}
The solution of the conformal Killing equation in $d \geq 3$ is summarised in table \ref{tab:conformal-transformations}. As we expected, we find rotations and translations, associated with $\Omega^2(x)=1$, and dilatations. However, surprisingly we find another set of non-linear transformations, called \emph{special conformal transformations} (SCTs). 
\paragraph{Visualizing a special conformal transformation.}
We can shed some light on the physical motivation behind the existence of SCTs. Consider the \emph{inversion}, i.e., a change of coordinates defined as follows:
\begin{equation}
    x^{\mu} \to x'^{\mu}(x)=\frac{x^{\mu}}{x^2} \ .
\end{equation}
This is not an infinitesimal transformation of the coordinates as in equation \eqref{eq: inf repara}. However, it can be used to produce one in the following way: we compose an inversion, a translation by $-b^{\mu}$, and another inversion. The outcome is the following: 
\begin{equation} \label{eq: sct}
    x'^{\mu}(x)=\frac{x^{\mu}-b^{\mu} x^2}{1-2\, b \cdot  x+b^2 x^{2}} \ .
\end{equation}
Finally, we consider the composed translation to be infinitesimal.
\begin{exercise} 
    \textbf{The nature of SCTs}
    \begin{enumerate}
        \item Prove that SCTs are generated by the composition of an inversion, a translation, and a second inversion. 
        \item Re-derive the SCTs conformal Killing vector from their finite transformation, assuming the translation to be infinitesimal.
    \end{enumerate}
\end{exercise}
\begin{solution}
\begin{enumerate}
    \item The final set of coordinates is the outcome of the composition of three consecutive changes of coordinates:
    \begin{equation}
       x^{\mu} \to  x'''^{\mu} \ .
    \end{equation}
    One can patiently unravel all the changes getting to the final result:
    \begin{equation}
        x'''^{\mu}=\frac{x''^{\mu}}{x''^{2}}=\frac{x'^{\mu}-b^{\mu}}{(x'^{\mu}-b^{\mu})^{2}}=\frac{\frac{x^{\mu}}{x^2}-b^{\mu}}{\left(\frac{x^{\mu}}{x^2}-b^{\mu} \right)^{2}}=\frac{x^{\mu}-b^{\mu} x^2}{1-2\, b \cdot  x+b^2 x^{2}} \ .
    \end{equation}
    \item  We consider $b^{\mu}$ to be infinitesimal and we expand the finite transformation to first order:
\begin{equation}
    x'^{\mu}(x)=\frac{x^{\mu}-b^{\mu} x^2}{1-2\, b \cdot  x+b^2 x^{2}}=x^{\mu}-b^{\mu} x^2 +2 b^{\rho}x_{\rho}x^{\mu}+O(b^2)=x^{\mu}+\varepsilon_{SCT}^{\mu}(x) \ .
\end{equation}
\end{enumerate}
\end{solution}
SCTs should be seen as a counterpart for translations: while the latter shift the origin to a different point, the former shift the point at infinity; the transformation \eqref{eq: sct} shows what such a ``translation at infinity'' looks like from the point of view of the origin. As we will see, this duality between SCTs and translations is the founding stone for building \emph{representations} of the conformal algebra.

\subsubsection{The global conformal algebra} \label{eq: globconfalge}
We have shown that in higher dimensions, i.e., when $d \geq 3$, conformal symmetry is generated by a finite set of generators $P^{\mu}, M^{\mu \nu}, D, K^{\mu}$, corresponding to translations and rotations (isometries of the Euclidean space), dilatations, and special conformal transformations. As we will show later, these transformations are shared among all the spacetime dimensions $d$, and in particular they are present in $d=2$ as well. These symmetries compose the \emph{global conformal algebra}. 

In this section we are interested in answering the following questions: what is the outcome of composing one or more global conformal symmetries? How do global conformal symmetries act on local operators in a quantum CFT?

\paragraph{Deriving the global conformal algebra.} In order to understand how to compose symmetries, we need to derive their algebra. In particular, this is equivalent to the knowledge of the set of generators and all the \emph{commutators} between them. To be able to compute the commutators, we need to assign a non-trivial \emph{realization} to the generators. 

A convenient choice consists of realizing the generators as \emph{differential operators} acting on classical, scalar fields, which are simply functions of the spacetime coordinates $f(x)$. If we consider a generic transformation $x^{\mu} \to x'^{\mu}(x)$, the scalar functions $f(x)$ will transform as follows:
\begin{equation}
    f(x) \to f'(x') \ , \qquad x^{\mu} \to x'^{\mu}(x) \ .
\end{equation}
To derive the algebra of the global conformal transformations, we need to consider these to be infinitesimal as we did in equation \eqref{eq: inf repara}
\begin{equation}
    x^{\mu} \to x'^{\mu}(x)=x^{\mu}+\varepsilon^{\mu}(x) \ .
\end{equation}
this induces the following infinitesimal transformation of the function $f(x)$:
\begin{equation}
    f(x) \to f'(x')=f'(x)+\varepsilon^{\mu}(x)\, \partial_{\mu} f'(x)=\left(f(x)+\delta_{\varepsilon}f(x)\right)+\varepsilon^{\mu}(x)\, \partial_{\mu} \left(f(x)+\delta_{\varepsilon}f(x)\right) \ ,
\end{equation}
where we defined the infinitesimal variation of the scalar function as $\delta_{\varepsilon}f(x)=f'(x)-f(x)$. We can now require that $f'(x')=f(x)$ to obtain the expression: 
\begin{equation}
    \delta_{\varepsilon}f(x)=-\varepsilon^{\mu}(x)  \partial_{\mu} f(x)=i t_{I} \left( i \frac{\delta\varepsilon^{\mu}(x)}{\delta t_{I}}\right)  \partial_{\mu} f(x) \ .
\end{equation}
In the last term we adopted a formal notation: $t_I$ indicates the arbitrary parameters of the conformal Killing vector, while $\frac{\delta\varepsilon^{\mu}(x)}{\delta t_{I}}$ corresponds to the kinematic structure of the conformal Killing vector; $I$ should be regarded as a generic index, or a generic collection of indices, to be adapted case-by-case to the specific transformation under study. We can isolate the terms that do not depend on the free parameters $t_I$ to identify the realization of the generic symmetry generator $G_I^{\varepsilon}$!
\begin{equation}
    \delta_{\varepsilon}f(x)=-i t_{I} G_{I}^{\varepsilon}f(x)=i t_{I} \left( i \frac{\delta\varepsilon^{\mu}(x)}{\delta t_{I}}\right)  \partial_{\mu} f(x) \ ,
\end{equation}
and our final result is a generic prescription to realize the symmetry generators:
\begin{equation} \label{eq: generators}
    G_{I}^{\varepsilon}=-i \frac{\delta\varepsilon^{\mu}(x)}{\delta t_{I}} \partial_{\mu} \ .
\end{equation}
We can now use the prescription \eqref{eq: generators} to assign a realization to the global conformal generators: the results are summarised in table \ref{tab:generators}.
\begin{table}[t]
    \centering
    \small
    \renewcommand{\arraystretch}{1.5}
    \setlength{\tabcolsep}{6pt}

    \begin{tabular}{@{} l c c l @{}}
        \toprule
        \textbf{Transformation}
        &
        \textbf{Generator}
        &
        \textbf{Parameters} $t_I$
        &
        \textbf{Differential-operator realization}
        \\
        \midrule

        Translations
        &
        \(P^\mu\)
        &
        $a_{\mu}$
        &
        \(\displaystyle -i\partial^\mu\)
        \\

        Rotations
        &
        \(M^{\mu\nu}\)
        &
        $\omega_{\mu \nu}$
        &
        \(\displaystyle
        -i\left(
        -x^\mu\partial^\nu
        +x^\nu\partial^\mu
        \right)
        \)
        \\

        Dilatations
        &
        \(D\)
        &
        $\lambda$
        &
        \(\displaystyle
        -i x^\rho\partial_\rho
        \)
        \\

        \makecell[l]{Special conformal\\transformations}
        &
        \(K^\mu\)
        &
        $b_{\mu}$
        &
        \(\displaystyle
        -i\left(
        2x^\mu x^\rho\partial_\rho
        -x^2\partial^\mu
        \right)
        \)
        \\
        \bottomrule
    \end{tabular}
    \caption{Global conformal generators and their realization as differential
    operators acting on scalar functions.}
    \label{tab:generators}
\end{table}
Thanks to this explicit realization, we can finally compute the commutators and derive the structure of the global conformal algebra.
\begin{center}
    \tcboxmath[
        enhanced,
        colback=white,
        colframe=black,
        boxrule=1.2pt,
        arc=1mm,
        left=4mm,
        right=4mm,
        top=5mm,
        bottom=3mm,
        title={Global conformal algebra},
        fonttitle=\bfseries,
        coltitle=black,
        attach boxed title to top center={
            yshift=-2mm
        },
        boxed title style={
            colback=white,
            colframe=black,
            boxrule=1.2pt,
            arc=1mm,
            left=2mm,
            right=2mm,
            top=0.5mm,
            bottom=0.5mm
        }
    ]{
    \begin{gathered}
        [P^\mu,P^\nu]=0,
        \qquad
        [K^\mu,K^\nu]=0,
        \qquad
        [M^{\mu\nu},D]=0,
        \qquad
        [D,D]=0,
        \\[5pt]
        [P^\mu,D]=-iP^\mu,
        \qquad
        [K^\mu,D]=iK^\mu,
        \\[6pt]
        \begin{aligned}
            [M^{\mu\nu},P^\rho]
            &=
            -i\left(
                \delta^{\mu\rho}P^\nu
                -
                \delta^{\nu\rho}P^\mu
            \right),
            \\[3pt]
            [M^{\mu\nu},K^\rho]
            &=
            -i\left(
                \delta^{\mu\rho}K^\nu
                -
                \delta^{\nu\rho}K^\mu
            \right),
            \\[3pt]
            [P^\mu,K^\nu]
            &=
            -2i\left(
                \delta^{\mu\nu}D+M^{\mu\nu}
            \right),
        \end{aligned}
        \\[6pt]
        [M^{\mu\nu},M^{\rho\sigma}]
        =
        -i\Bigl(
            \delta^{\mu\rho}M^{\nu\sigma}
            -
            \delta^{\mu\sigma}M^{\nu\rho}
            -
            \delta^{\nu\rho}M^{\mu\sigma}
            +
            \delta^{\nu\sigma}M^{\mu\rho}
        \Bigr).
    \end{gathered}
    }
\end{center}
We can make a couple of comments:
\begin{itemize}
    \item As expected, the generators $\lbrace P^{\mu}, M^{\mu \nu} \rbrace$ generate the subalgebra of the isometries of the Euclidean spacetime; in Lorentzian signature, this corresponds to the Poincaré algebra;
    \item Interestingly, the same subalgebra is also generated by $\lbrace K^{\mu}, M^{\mu \nu} \rbrace$. This points towards the dual relationship between translations and special conformal transformations, previously highlighted;
    \item The generator $D$ distinguishes between $P^{\mu}$ and $K^{\mu}$, anticipating their different roles in the construction of the representations of the global conformal algebra.
    \item Finally, notice how the generators $\lbrace P^{\mu}, M^{\mu \nu} , D \rbrace$ (and similarly $\lbrace K^{\mu}, M^{\mu \nu} , D \rbrace$) generate a subalgebra, indicating that dilatations are not sufficient to have full conformal symmetry.
\end{itemize}
\begin{exercise}[label={ex:embedding}]
    \textbf{Matrix realizations of the global conformal generators}\\
    Although the realization as differential operators we employed in this section was useful, the most common realizations in physics are formulated in terms of matrices. The most famous example is probably given by the realization of the $\mathfrak{su}(2)$ algebra generators in terms of the Pauli matrices $\sigma_{1,2,3}$.
    In this exercise, we will produce a matrix representation of the global conformal generators in $d=2$ \cite{Rychkov:2016iqz,Simmons-Duffin:2016gjk}.
    \begin{enumerate}
    \item Consider the Lorentz algebra in flat space $\mathbb{R}^{1,3}$, with Lorentzian signature, mostly plus metric $\eta_{ab}$, and coordinates $X^{a}$, $a=0,1,2,3$. Verify that the number of Lorentz generators in $\mathbb{R}^{1,3}$ is equal to the number of global conformal generators in $\mathbb{R}^2$. 
    The Lorentz generators acting on the vector representation admit the following matrix realization: 
    \begin{equation}
        (J_{ab})^{c}_{\; d}=-i \left(\eta_{ad}\delta^{c}_{\; b}-\eta_{bd}\delta^{c}_{\; a}\right) \ .
    \end{equation}
    Use the given expression to build the most general infinitesimal Lorentz transformation in matrix form in $d=4$.
    \item The $\mathbb{R}^2$ space is \emph{embedded} into the $\mathbb{R}^{1,3}$ space as follows:
    \begin{equation}
        X^a=(X^0,X^1, x^{\mu}) \ , \quad \mu=1,2 \ .
    \end{equation}
    Consider the \emph{Poincaré slice} $\mathcal{S} \subset \mathbb{R}^{1,3}$ identified by the constraints:
    \begin{equation}
        X\cdot X=0 \ , \quad X^{0}+X^1=1 \ .
    \end{equation}
    Determine $\left . X^a \right |_{\mathcal{S}}$ and show that every Lorentz transformation on $\mathbb{R}^{1,3}$ generates a conformal transformation on $\mathcal{S}$.
    \item Using the previous result, find a matrix representation for the global conformal generators in $d=2$.
    \end{enumerate}
\end{exercise}
\begin{solution}
    \begin{enumerate}
        \item The number of independent Lorentz generators in four dimensions is 6. The number of global conformal generators in two dimensions is $\frac{(2+1)(2+2)}{2}=6$, as expected. 

        In an explicit matrix form, the six Lorentz generators read:
        {\small
\setlength{\arraycolsep}{2pt}
\renewcommand{\arraystretch}{0.9}
\begin{align}
J_{01}
&=i\begin{pmatrix}
0&1&0&0\\
1&0&0&0\\
0&0&0&0\\
0&0&0&0
\end{pmatrix},
&
J_{02}
&=i\begin{pmatrix}
0&0&1&0\\
0&0&0&0\\
1&0&0&0\\
0&0&0&0
\end{pmatrix},
&
J_{03}
&=i\begin{pmatrix}
0&0&0&1\\
0&0&0&0\\
0&0&0&0\\
1&0&0&0
\end{pmatrix},
\nonumber\\[1em]
J_{12}
&=i\begin{pmatrix}
0&0&0&0\\
0&0&1&0\\
0&-1&0&0\\
0&0&0&0
\end{pmatrix},
&
J_{13}
&=i\begin{pmatrix}
0&0&0&0\\
0&0&0&1\\
0&0&0&0\\
0&-1&0&0
\end{pmatrix},
&
J_{23}
&=i\begin{pmatrix}
0&0&0&0\\
0&0&0&0\\
0&0&0&1\\
0&0&-1&0
\end{pmatrix} \ ,
\end{align}
}
So the most general Lorentz generator $\mathcal{J}$ is given by the linear combination:
\begin{equation} \label{eq: generalLorentz}
    \mathcal{J}=i\begin{pmatrix}
0 & \alpha_1 & \alpha_2 & \alpha_3\\
\alpha_1 &0& \theta_{12} &\theta_{13}\\
\alpha_2 &-\theta_{12} &0&\theta_{23}\\
\alpha_3 &-\theta_{13}&-\theta_{23}&0
\end{pmatrix} \ ,
\end{equation}
where we introduced the parameters $\alpha_{1,2,3}$ and $\theta_{12}, \theta_{13}, \theta_{23}$.
        \item The two constraints read explicitly as a two-equations system for the $X^0$ and $X^1$ coordinates:
        \begin{align*}
            (X^{0})^2-(X^{1})^2&=x \cdot x=r^2 \\
            X^{0}+X^{1} &=1 \ .
        \end{align*}
        When solved, the system returns:
        \begin{equation}
            \left. X^{a} \right|_{\mathcal{S}}=\left(\frac{1+r^2}{2}, \frac{1-r^2}{2}, x^{\mu} \right) \ . 
        \end{equation}
        The metric on the locus $\mathcal{S}$ can be derived from the Minkowski metric in the ambient space:
        \begin{equation}
            \text{d} X^2 \big|_{\mathcal{S}}=\text{d}x^2 \ .
        \end{equation}
        A generic Lorentz transformation $\Lambda \in \mathrm{SO}(1,3)$ acts on the coordinates $X^a$ as $X'^a=\Lambda^{a}_{\; b}X^b$. Since $\Lambda^T \eta \Lambda=\eta$, the constraint $X'\cdot X'=0$ is left unchanged; nevertheless, the constraint $X^{0}+X^1=1$ is not Lorentz-invariant, so $\Lambda$ does not preserve the locus $\mathcal{S}$. In fact, after the transformation:
        \begin{equation}
           \left.  X'^{0}+X'^{1} \right|_{\mathcal{S}}=\left. \Lambda^{0}_{\; a}X^a+\Lambda^{1}_{\; a}X^a \right|_{\mathcal{S}}\equiv \frac{1}{\Omega(X)} \neq 1 \ .
        \end{equation}
        Hence, to reposition ourselves on the locus $\mathcal{S}$ we need to rescale the coordinates by the factor $\Omega(X)$:
        \begin{equation}
            X''^{a}\equiv \Omega(X) X'^{a}(X) \ .
        \end{equation}
        To prove that the Lorentz transformation has produced a conformal transformation on $\mathcal{S}$ we first compute the new differential in the old coordinates:
        \begin{equation}
            \text{d} X''^{a}=\mathrm{d}\Omega(X) \, X'^{a}+\Omega(X) \mathrm{d} X'^{a} \ ,
        \end{equation}
        and the infinitesimal line element reads:
        \begin{align*}
            \text{d} X''^2 &=\Omega(X)^2 \mathrm{d}X'^2+\mathrm{d}\Omega(X)^2 X'\cdot X'+2 \Omega(X)\mathrm{d}\Omega(X) X'\cdot \mathrm{d} X' \\
            &=\Omega(X)^2 \mathrm{d}X^2 \ ,
        \end{align*}
        where we used the fact that $X' \cdot X'=0$ and the Lorentz invariance of the line element. Specializing to the locus $\mathcal{S}$, the last equation reads:
        \begin{equation}
            \mathrm{d} x''^2=\Omega(x)^2 \mathrm{d}x^2 \ ,
        \end{equation}
        which is exactly the definition of conformal transformations \eqref{eq: conf transformation}.
        \item Following the change of coordinates identified in the previous point, we consider an infinitesimal Lorentz transformation generated by $\mathcal{J}$ and we write:
        \begin{equation}
            X^{a} \to X^{a}+\delta X^{a} \ , \qquad \delta X^{a}=-i \mathcal{J}^{a}_{\; b} X^{b} \ .
        \end{equation}
        In particular, making use of the explicit form \eqref{eq: generalLorentz}:
        \begin{align*}
            \delta X^{0}&=\alpha_1 \frac{1-r^2}{2}+\alpha_2 x^1 + \alpha_3 x^2 \ , &
            \delta X^{1}&=\alpha_1 \frac{1+r^2}{2}+\theta_{12}x^1+\theta_{13}x^2 \ , \\
            \delta x^1 &= \alpha_2 \frac{1+r^2}{2}-\theta_{12}\frac{1-r^2}{2}+\theta_{23} x^2 \ , &
            \delta x^{2}&= \alpha_3 \frac{1+r^2}{2} -\theta_{13}\frac{1-r^2}{2}-\theta_{23} x^1 \ .  
        \end{align*}
        To go to the Poincaré section, we need to multiply the $X'^{a}$ coordinates by $\Omega(X)$, which reads:
        \begin{equation}
            \Omega(X)=\frac{1}{1+\delta X^{0}+\delta X^{1}}=1-\delta X^{0}-\delta X^{1}=1-\alpha_1 -(\alpha_2+\theta_{12}) x^1 - (\alpha_3+\theta_{13}) x^2 \ .
        \end{equation}
        Putting everything together we obtain:
        \begin{equation}
            \delta X''^{a}=\delta X^{a}-(\delta X^{0}+\delta X^{1})X^{a} \ ,
        \end{equation}
        from which we can immediately derive the induced transformation on the embedded space:
        \begin{align*}
            \delta x^1 &= \frac{\alpha_2-\theta_{12}}{2}+\theta_{23} x^2-\alpha_1 x^1+\frac{\alpha_2+\theta_{12}}{2} ((x^{2})^2-(x^{1})^2)  - (\alpha_3+\theta_{13}) x^1 x^2 \ , \\
            \delta x^{2}&=\frac{\alpha_3-\theta_{13}}{2} -\theta_{23} x^1-\alpha_1 x^2 +\frac{\alpha_3+\theta_{13}}{2} ((x^{1})^2-(x^{2})^2)-(\alpha_2+\theta_{12}) x^1 x^2  \ .
        \end{align*}
        If we redefine the parameters as follows:
        \begin{align*}
            a_{1}&=\frac{\alpha_2-\theta_{12}}{2} \ , & a_{2}&=\frac{\alpha_3-\theta_{13}}{2} \ , \\
            b_{1}&=-\frac{\alpha_2+\theta_{12}}{2} \ , & 
            b_{2}&=-\frac{\alpha_3+\theta_{13}}{2} \ , \\
            \lambda&=-\alpha_1 \ , & \theta&=\theta_{23} \ , 
        \end{align*}
        the two transformations can be repackaged in the form \eqref{eq: inf conf}:
        \begin{equation}
            \delta x^{\mu}=a^{\mu} +\omega^{\mu \nu}x_{\nu}+\lambda x^{\mu}+b^{\rho}(2 x_{\rho}x^{\mu}-\delta_{\rho}^{\, \mu}x\cdot x ) \ , \quad \omega=\begin{pmatrix}
                0 & \theta \\
                -\theta & 0 
            \end{pmatrix} \ .
        \end{equation}
        Following the prescription given by the new parameters, we finally identify a matricial representation for the global conformal generators:
        \begin{align*}
            P_{1}&=J_{02}-J_{12} \ , & P_{2}&=J_{03}-J_{13} \ , \\
            K_{1}&=-J_{02}-J_{12} \ , & K_{2}&=-J_{03}-J_{13} \ , \\
            D&=-J_{01} \ , & M_{\mu \nu}&=M_{12}=J_{23} \ .
        \end{align*}
        \end{enumerate}
\end{solution}

\paragraph{Global conformal generators acting on quantum fields.} 
We conclude the discussion on the global conformal algebra by studying how the generators $P^{\mu}, K^{\mu}, M^{\mu \nu}, D$ act on quantum fields. The action of $P^{\mu}$ and $M^{\mu \nu}$ should be familiar since they are the generators of the isometries of the Euclidean space. Here we extend it to the whole global conformal algebra. 

We consider a generic quantum field $\Phi_{a}(x)$, decorated with a collection of indices $a$, which could be spacetime indices, or indices of a global symmetry. Once we select the origin of our spacetime, an operator located at the point $x^{\mu}$ can be rewritten, in the Heisenberg picture, as follows:
\begin{equation}
    \Phi_a(x)=e^{-i P \cdot x} \Phi_a(0) e^{i P \cdot x} \ .
\end{equation}
The action of a generic symmetry generator $S$ on the quantum field then can be written down through its \emph{commutator} with the field. In the Heisenberg picture:
\begin{equation}
    [S_{b}, \Phi_a (x)]=S_{b} e^{-i P \cdot x} \Phi_a(0) e^{i P \cdot x}- e^{-i P \cdot x} \Phi_a(0) e^{i P \cdot x}S_{b}=e^{-i P \cdot x} [\hat{S}_b,\Phi_a(0)] e^{i P \cdot x} \ ,
\end{equation}
where $\hat{S}_b\equiv e^{i P \cdot x} S_b e^{-i P \cdot x}$. This expression can be easily expanded order by order in $P^{\mu}$:
\begin{equation}
    \hat{S}_b=S_{b}+i x_{\mu_1} [P^{\mu_1},S_b]-\frac12 x_{\mu_1} x_{\mu_2} \left[P^{\mu_1},[P^{\mu_2},S_b] \right]-\frac{i}{6} x_{\mu_1} x_{\mu_2} x_{\mu_3} \left[P^{\mu_1} ,\left[P^{\mu_2}, [P^{\mu_3}, S_b] \right] \right]+\dots
\end{equation}
Finally, we can make use of the global conformal algebra previously derived to extract $\hat{P}^{\mu}, \hat{M}^{\mu \nu}$, $\hat{D}$ and $\hat{K}^{\mu}$. Most of the commutators truncate after a few orders: this results in:
\begin{align}
    \hat{P}^{\mu}&=P^{\mu} \ , \\
    \hat{M}^{\mu \nu}&=M^{\mu \nu}- x^{\mu} P^{\nu} + x^{\nu} P^{\mu} \ , \\
    \hat{D}&= D + x_{\mu} P^{\mu} \ , \\
    \hat{K}^{\mu}&= K^{\mu}+2x^{\mu}D+2 x_{\rho} M^{\rho \mu}+2x^{\mu}x_{\nu}  P^{\nu}-x^2 P^{\mu}  \ .
\end{align}
We simplified the problem: to know how a global conformal generator acts on a field, it is sufficient to know how it acts on it when it is placed at the origin. We consider first the translations, where we find that: 
\begin{equation}
    \partial_{\mu} \Phi_a (x)=\partial_\mu \left( e^{-i P \cdot x} \Phi_a(0) e^{i P \cdot x}\right)=-i e^{-i P \cdot x} [\hat{P}_{\mu}, \Phi_a(0)] e^{i P \cdot x}=-i [P^{\mu}, \Phi_a (x)] \ ,
\end{equation}
where the relation $\hat{P}^{\mu}=P^{\mu}$ was explicitly used. The result is the familiar action of $P^{\mu}$ on a generic quantum field:
\begin{equation}
    [P_{\mu}, \Phi_{a}(x)]=i \partial_{\mu} \Phi_{a}(x) \ , \quad [P_{\mu}, \Phi_{a}(0)]=i \partial_{\mu} \Phi_{a}(0) \ .
\end{equation}
We are now interested in the action of $M^{\mu \nu}$ and  $D$ on a field placed at the origin. $M^{\mu \nu}$ acts on $\Phi_a$ according to its representation under the $d$-dimensional rotation group. Since $M^{\mu \nu}, D$ generate a global conformal subalgebra on their own, they act on the field $\Phi_a$ according to its representation under the group generated by such subalgebra:
\begin{equation}
    [M^{\mu \nu}, \Phi_a(0)]=(\mathfrak{L}^{\mu \nu})_{a}^{\, \, b}\Phi_b(0) \ , \quad [D,  \Phi_a(0)]=\mathfrak{D}\, \Phi_a(0) \ ,
\end{equation}
where $\mathfrak{L}^{\mu \nu}, \mathfrak{D}$ are quantum numbers (more specifically: collections of quantum numbers); we refer to $\mathfrak{L}^{\mu \nu}$ as \emph{spin}, while $\mathfrak{D}$ is a novelty of the conformal group. The subalgebra dictates the following relations:
\begin{align*}
     [\mathfrak{L}^{\mu \nu},\mathfrak{L}^{\rho \sigma}]&=-i (\mathfrak{L}^{\mu \rho}\delta^{\nu \sigma}-\mathfrak{L}^{\mu \sigma}\delta^{\nu \rho}-\mathfrak{L}^{\nu \rho}\delta^{\mu \sigma}+\mathfrak{L}^{\nu \sigma}\delta^{\mu \rho}) \\
    [\mathfrak{L}^{\mu \nu}, \mathfrak{D}]&=0   \\
     [\mathfrak{D},\mathfrak{D}]&=0 \ .
\end{align*}
We will now assume that $\Phi_a(x)$ is an irreducible representation of the rotation group: by Schur's lemma, this immediately constrains the realization $\mathfrak{D}$ to be a multiple of the identity:
\begin{equation}
    \mathfrak{D}= \hat{\Delta} \mathds{1}  \ ,
\end{equation}
where $\hat{\Delta}$ is a complex number.
\begin{exercise}
    \textbf{The quantum number of dilatations}\\
    Find the relation between the quantum number $\hat{\Delta}$ and the conformal dimension $\Delta_\Phi$ of the quantum field $\Phi_a$. Use the action of the $D$ generator and the finite transformation of the field under coordinate rescalings:
    \begin{equation}
        \Phi'(x')=\lambda^{-\Delta_{\Phi}} \Phi(x) \,,\qquad
        x'^{\mu}(x)=\lambda x^{\mu}\,.
    \end{equation}
\end{exercise}
\begin{solution}
    First of all, we consider the full action of $D$: 
\begin{equation}
    [D, \Phi_a(x)]=\hat{\Delta}\Phi_a (x)+i x_{\mu}\partial^{\mu}\Phi_a(x) \ .
\end{equation}
A finite transformation generated by $D$ can be written as:
\begin{equation}
    \Phi_{a}^{(\alpha)}(x)=e^{-i \alpha D} \Phi_a(x) e^{i \alpha D}  \ .
\end{equation}
To compute the full finite transformation, we adopt a technique similar to the one employed for the translation operator: instead of taking derivative with respect to $x_\mu$, we take a derivative with respect to $\alpha$:
\begin{equation}
    \frac{\mathrm{d}}{\mathrm{d} \alpha}\Phi_{a}^{(\alpha)}(x)=-i e^{-i \alpha D} [D, \Phi_a(x)] e^{i \alpha D} \ .
\end{equation}
Using the action of $D$ on the quantum field, we obtain a differential equation:
\begin{equation}
    \frac{\mathrm{d}}{\mathrm{d} \alpha}\Phi_{a}^{(\alpha)}(x)= -i\hat{\Delta}\Phi^{\alpha}_a (x)+x_{\mu}\partial^{\mu}\Phi^{\alpha}_a(x) \ .
\end{equation}
The solution reads:
\begin{equation}
    \Phi_{a}^{(\alpha)}(x)=e^{-i \alpha \hat{\Delta}} \Phi_a(e^{\alpha} x) \ ,
\end{equation}
which can conveniently be rewritten as: 
\begin{equation}
    \Phi^{(\lambda)}(x)=\lambda^{i \hat{\Delta}} \Phi_a(x/\lambda) \ , \quad \lambda=e^{-\alpha} \ .
\end{equation}
We simply recovered the transformation law of a field under a generic rescaling of the coordinates:
\begin{equation}
    x^{\mu} \to x'^{\mu}(x)=\lambda x^{\mu} \ , \quad \Phi'(x')=\lambda^{-\Delta_{\Phi}} \Phi(x) \ ,
\end{equation}
and we conclude that $\Hat{\Delta}=i \Delta_\Phi$. 
\end{solution}
In conclusion, without any further assumption the full action of the conformal generators on a generic quantum field reads: 
\begin{align*} 
    [P^{\mu}, \Phi_a(x)]
    &= i \partial^{\mu}\Phi_a(x) \ ,
    \\[0.4em]
    [M^{\mu \nu}, \Phi_a(x)]
    &= (\mathfrak{L}^{\mu \nu})_{a}^{\,\,b}\Phi_b(x)
    - i x^{\mu}\partial^{\nu}\Phi_a(x)
    + i x^{\nu}\partial^{\mu}\Phi_a(x) \ ,
    \\[0.4em]
    [D, \Phi_a(x)]
    &= i \Delta_\Phi \Phi_a(x)
    + i x_\mu \partial^{\mu}\Phi_a(x) \ ,
    \\[0.4em]
    [K^{\mu}, \Phi_a(x)]
    &= e^{-iP\cdot x}[K^{\mu}, \Phi_a(0)]e^{iP\cdot x}
    + 2i x^{\mu}\Delta_\Phi \Phi_a(x)
    + 2x_{\rho}(\mathfrak{L}^{\rho\mu})_{a}^{\,\,b}\Phi_b(x)
    \\
    &\quad
    + 2i x^{\mu}x_{\nu}\partial^{\nu}\Phi_a(x)
    - i x^2\partial^{\mu}\Phi_a(x) \ .
\end{align*}
\paragraph{Global conformal multiplets.} After writing down the global conformal algebra, and the action of its generators on quantum fields, the natural next step is to determine its multiplets, i.e., the representations of the algebra. 

It is instructive to first focus on a familiar example: the multiplets of the rotation algebra $\mathfrak{so}(3)$, with generators $J^{+},J^{-},J^{3}$. $\mathfrak{so}(3)$ multiplets are collections of operators $\mathcal{O}_1, \mathcal{O}_2, \dots$ such that:
\begin{equation}
    \mathcal{O}_{\mathrm{p}} \underset{J^{+}}{\overset{J^{-}}{\rightleftarrows}}\; \mathcal{O}_{1}
\;\underset{J^{+}}{\overset{J^{-}}{\rightleftarrows}}\;
\dots 
\;\underset{J^{+}}{\overset{J^{-}}{\rightleftarrows}}\;
\mathcal{O}_{3}\underset{J^{+}}{\overset{J^{-}}{\rightleftarrows}}\;\mathcal{O}_{\mathrm{q}} \ ,
\end{equation}
where the arrows indicate the action of the respective generator. These multiplets have dimension $2j+1$, with $j=0,1/2,1,\dots$: this determines the number of operators in the multiplet. There is a highest weight operator $\mathcal{O}_{\mathrm{p}}$, such that $[J^{+}, \mathcal{O}_{\mathrm{p}}(0)]=0$; there is also a lowest weight $\mathcal{O}_{\mathrm{q}}$, where the role of the $J^{+}$ generator is given to the $J^{-}$ generator. The generator $J^{3}$, once applied to an operator, returns its weight, helping us navigate the multiplet in which it is located. The lowest-dimensional multiplets are well known: for $j=0$, we have the scalar representation, and the multiplets hosts exactly one field $\phi$; for $j=1$, we have the vector representation, and the multiplet hosts three fields $v_1, v_2, v_3$, usually grouped with the notation $v_{i}$; for $j=2$, we have the symmetric traceless 2-rank tensor representation, and the multiplet hosts five fields $T_{11}, T_{12}, T_{13}, T_{22}, T_{23}$ usually grouped with the notation $T_{ij}$ ($T_{33}=-T_{11}-T_{22}$ due to tracelessness). And so on.

The same line of reasoning can be applied to more complicated algebras, like the global conformal algebra. From Exercise~\ref{ex:embedding} we learned that the global conformal algebra is isomorphic to the Lorentz algebra in two dimensions higher: Lorentz algebra does not allow for finite-dimensional unitary representations, and we should have the same expectation for the global conformal algebra as well. To classify the global conformal multiplet we will use the following strategy. We have learned that the action of the dilatation generator $D$ on a quantum field placed at the origin $\Phi_a(0)$ simply returns the conformal dimension of the operator:
\begin{equation}
    [D, \Phi_a(0)]=i \Delta_\Phi \Phi_a(0) \ .
\end{equation}
Then, we can derive the conformal dimensions of the operators $[P^{\mu},\Phi_a(0) ]$ and $[K^{\mu}, \Phi_a(0)]$ respectively using Jacobi relations:
\begin{align*}
    [D, [P^{\mu},\Phi_a(0) ]]&=[[D,P^{\mu}],\Phi_a(0)]+[P^{\mu}, [D,\Phi_a(0)]]=i (\Delta_\Phi+1) [P^{\mu},\Phi_a(0) ] \\ 
    [D, [K^{\mu},\Phi_a(0) ]]&=[[D,K^{\mu}],\Phi_a(0)]+[K^{\mu}, [D,\Phi_a(0)]]=i (\Delta_\Phi-1) [K^{\mu},\Phi_a(0) ]
\end{align*}
We see that $P^{\mu}$ and $K^{\mu}$ act as raising and lowering operators for the action of $D$, similarly to $J^{+}$ and $J^{-}$ in the case of the $\mathfrak{so}(3)$ algebra: we can then use them to define a \emph{global conformal multiplet}, i.e., a set of operators closed under the action of the generators of the global conformal algebra. Since $K^\mu$ acts as a lowering operator, there will exist a class of operators $\mathcal{O}_{\mathrm{p}}$ such that 
\begin{equation}
    [K^\mu, \mathcal{O}_{\mathrm{p}}(0)]=0 \ ,
\end{equation}
In particular, this constraint solves the last un-fixed bit of the action on quantum fields of the generator $K^{\mu}$. These operators are the \emph{primary operators} of the multiplet. The rest of the conformal multiplet is defined by the action of $P^{\mu}$ on the primary $\mathcal{O}_{\mathrm{p}}$: the operators that this action generates are called \emph{conformal descendants} and they are labeled by their conformal dimension. In the schematic form adopted earlier, a global conformal multiplet will look as follows:\footnote{This should be regarded as a simplified, intuitive visual description. At a generic level $N$, the global conformal multiplet entry is given by $i^{N}\partial_{\mu_1}\dots \partial_{\mu_N} \mathcal{O}_{\mathrm{p}}(x)$, which decomposes into several representations of the rotation group.}
\begin{equation}
    \mathcal{O}_{\mathrm{p}} \underset{K^{\mu}}{\overset{P^{\mu}}{\rightleftarrows}}\; \mathcal{O}_{1}
\;\underset{K^{\mu}}{\overset{P^{\mu}}{\rightleftarrows}}\;
\dots 
\;\underset{K^{\mu}}{\overset{P^{\mu}}{\rightleftarrows}}\;
\mathcal{O}_{3}\underset{K^{\mu}}{\overset{P^{\mu}}{\rightleftarrows}}\;\dots \ .
\end{equation}
\subsubsection{Conformal invariance in two dimensions}
In the previous section it was established that any holomorphic (or antiholomorphic) infinitesimal change of coordinates will generate a conformal transformation in two dimensions:
\begin{equation}
    z \to z+\varepsilon(z) \ , \qquad \Bar{z} \to \Bar{z}+\bar{\varepsilon}(\Bar{z}) \ .
\end{equation}
Intuitively this leads to a huge symmetry enhancement, since now the local conformal algebra is infinite-dimensional. To quantify this statement, we want to find a realization of the generators. Locally, a holomorphic (or antiholomorphic) function admits a Laurent expansion:\footnote{When discussing holomorphicity/anti-holomorphicity, we will consider the Riemann sphere punctured in $z=0$ and $z=\infty$ (or $\bar{z}=0$ and $\bar{z}=\infty$) as a domain.}
\begin{equation} \label{eq: laurent exp}
    \varepsilon(z)=\sum_{n \in \mathbb{Z}} \varepsilon_n z^{n+1} \ , \quad  \bar{\varepsilon}(\Bar{z})=\sum_{n \in \mathbb{Z}} \bar{\varepsilon}_n \Bar{z}^{n+1} \ .
\end{equation}
Recalling the prescription \eqref{eq: generators} to associate a differential operator to a generic generator, we can write down an infinite number of generators, labelled by the integer $n$. Adopting the main convention in the literature, we will define $L_n \equiv G_n$ and similarly for the anti-holomorphic ones:
\begin{equation} \label{eq: witt real}
    L_n=-z^{n+1} \partial \ , \qquad \bar{L}_n=-\Bar{z}^{n+1} \bar{\partial} \ .
\end{equation}
Thanks to this explicit realization, the 2D conformal algebra reads:
\begin{align*}
    [L_m, L_n]&=(m-n) L_{m+n} \ , \\
    [\bar{L}_m, \bar{L}_n]&=(m-n) \bar{L}_{m+n} \ , \\
    [L_m, \bar{L}_n]&=0 \ .
\end{align*}
These are two copies, decoupled from each other, of the so-called \emph{Witt algebra} \cite{Ginsparg:1988ui,DiFrancesco:1997nk}. 
\paragraph{Recovering the global conformal algebra.} Although the 2D conformal algebra is generated by an infinite number of generators, we are still expecting to find translations, rotation, dilatations, and special conformal transformations. Their reparametrizations read as in Table \ref{tab:2d-transformations}.
\begin{table}[t]
    \centering
    \small
    \renewcommand{\arraystretch}{1.5}
    \setlength{\tabcolsep}{6pt}

    \begin{tabular}{@{} l c c @{}}
        \toprule
        \textbf{Transformation}
        &
        \textbf{Reparametrization}
        &
        \textbf{Witt generators}
        \\
        \midrule

        Translations
        &
        \(\displaystyle
        (z,\bar z)\to(z+a,\bar z+\bar{a})
        \)
        &
        \(L_{-1},\,\bar L_{-1}\)
        \\

        Rotations
        &
        \(\displaystyle
        (z,\bar z)\to
        (z+i\theta z,\bar z-i\theta\bar z)
        \)
        &
        \(i(L_0-\bar L_0)\)
        \\

        Dilatations
        &
        \(\displaystyle
        (z,\bar z)\to
        (z+\kappa z,\bar z+\kappa\bar z)
        \)
        &
        \(L_0+\bar L_0\)
        \\

        \makecell[l]{Special conformal\\transformations}
        &
        \(\displaystyle
        (z,\bar z)\to
        (z+bz^2,\bar z+\bar b\,\bar z^2)
        \)
        &
        \(L_1,\,\bar L_1\)
        \\
        \bottomrule
    \end{tabular}

    \caption{Global conformal generators as a subalgebra of the Witt algebra.
    The infinitesimal rotations follow from
    \(z\to e^{i\theta}z\) and
    \(\bar z\to e^{-i\theta}\bar z\).}
    \label{tab:2d-transformations}
\end{table}
As expected, the global conformal algebra is generated by two finite sets of generators:
\begin{equation}
    L_1, L_0, L_{-1} \ , \quad \bar{L}_1, \bar{L}_0, \bar{L}_{-1} \ .
\end{equation}
These generators deserve the name ``global'' because they are the only ones that extend to globally defined holomorphic vector fields on the Riemann sphere, i.e., $S^2 \simeq \mathbb{C} \cup \infty$. To see this, it is sufficient to consider the realization \eqref{eq: witt real} of the Witt generators: we notice that they are well defined in $z=0$ (or similarly, in $\Bar{z}=0$) if $n\geq -1$; at the same time, at the point at infinity, which can be reached with the change of coordinates $z \to z'(z)=-1/z$, the realization reads:
\begin{equation}
    L_{n}=-\left(-\frac{1}{z'} \right)^{n-1}\partial_{z'} \ ,
\end{equation}
which is regular when $n \leq 1$. Hence, only $n=-1, 0, 1$ define Witt generators whose realization is well defined all over the Riemann sphere. The finite global conformal transformations in 2D take the form:
\begin{equation} \label{eq: finite conformal tr}
    z \to z'(z)=\frac{a z +b }{cz+d} \ , \quad \Bar{z} \to \Bar{z}'(\Bar{z})=\frac{\bar a \Bar{z} +\bar b }{\bar c \Bar{z}+\bar d} 
\end{equation}
where $a,b,c,d \in \mathbb{C}$ and $ad-bc=1$. These changes of coordinates are often referred to as \emph{Moebius transformations}.
\begin{exercise}
    \textbf{Derivation of the Moebius transformations} \\
    Derive the Moebius transformations \eqref{eq: finite conformal tr} making use of the explicit realization of $L_0, L_1, L_{-1}$ in terms of differential operators.
\end{exercise}
\begin{solution}
    We start by focusing on the holomorphic sector: the anti-holomorphic one will be analogous. The explicit realization for the global conformal generators is given by the vector fields:
    \begin{equation}
        L_{-1}=-\partial \ , \quad L_{0}=-z \partial \ , \quad L_{1}=-z^2 \partial \ .
    \end{equation}
    If we introduce the parameter $t$, the infinitesimal changes of coordinates read:
    \begin{equation}
        z \to z'=z-\delta t \ , \quad z'=z-\delta t \, z \ , \quad z'=z-\delta t \, z^2 \ ,
    \end{equation}
    from which we can derive three flow equations:
    \begin{equation}
        \frac{\mathrm{d} z(t)}{\mathrm{d}t}=-1 \ , \quad \frac{\mathrm{d} z(t)}{\mathrm{d}t}=-z(t) \ , \quad \frac{\mathrm{d} z(t)}{\mathrm{d}t}=-z^2(t) \ .
    \end{equation}
    The flow equations have solutions:
    \begin{equation}
        z'=z+a \ , \quad z'=b z  \ , \quad z'=\frac{z}{1+c z} \ .
    \end{equation}
    The most general transformation is obtained by composing the three individual finite transformations above.
\end{solution}
\paragraph{Witt generators acting on quantum fields.} Similarly to what we did for the global conformal generators, we now investigate how the generators of the Witt algebra act on quantum fields. In the global case, the generator of translations had an important role: in 2D, this role is given to the Witt generators $L_{-1}$ and $\bar{L}_{-1}$. Let us focus on the holomorphic sector, since the anti-holomorphic is completely analogous. 

The strategy is the same: in the Heisenberg picture, we decompose a generic quantum field $\Phi_a(z)$ as follows:
\begin{equation}
    \Phi_a(z)= e^{z L_{-1}} \Phi_a(0) e^{-z L_{-1}} \ ,
\end{equation}
and we know that by acting with a generator $L_n$ we end up with:
\begin{equation}
    [L_n, \Phi_a(z)]=e^{z L_{-1}} [\hat{L}_n,\Phi_a(0)] e^{-z L_{-1}} \ ,
\end{equation}
where $\hat{L}_n \equiv e^{-z L_{-1}} L_n e^{z L_{-1}}$. We are already familiar with these objects: we employ once again the formula:
\begin{equation}
    \hat{L}_n=    \sum_{m=0}^{\infty}
    \frac{(-z)^m}{m!}\,
    \underbrace{
        [L_{-1},[\cdots,[L_{-1},L_n]\cdots]]
    }_{m\ \text{commutators}}  \ .
\end{equation}
Let us choose, for the time being, $n>-1$. We can use Witt algebra directly to evaluate the nested commutator, obtaining:
\begin{equation}
    \hat{L}_n=\sum_{m=0}^{n+1}\binom{n+1}{m}z^{m} L_{n-m} \ .
\end{equation}
Interestingly, the series truncates when $n>-1$! This does not come as a surprise anymore once the reader notices that eventually, in the evaluation of the nested commutator, we reach the step $[L_{-1}, L_{-1}]$, which is identically zero. We conclude that the action of the generator $L_n$ decomposes as follows:
\begin{equation}
    [L_n, \Phi_a(z)]=\sum_{m=0}^{n+1}\binom{n+1}{m}z^{m} e^{z L_{-1}} [L_{n-m},\Phi_a(0)] e^{-z L_{-1}} \ .
\end{equation}
To proceed further, we need to define the action of the Witt generators on a quantum field placed at the origin. In 2D CFTs, we define \emph{primary operators} to be those operators such that:
\begin{equation} \label{eq: quantum num prim}
    [L_0, \Phi_a(0)]= h \Phi_a(0) \ , \quad [L_{-1}, \Phi_a(0)]= (\partial \Phi_a)(0) \ , \quad [L_n, \Phi_a(0)]= 0 \quad n >0 \ ,
\end{equation}
where we introduced the quantum number $h$, called \emph{holomorphic weight} of the field $\Phi_a(z)$. A generic 2D CFT operator $\Phi_a(z,\bar{z})$ has two weights $h, \bar{h}$, defined by the action of $L_{0}$ and $\bar{L}_0$ respectively. By looking at Table \ref{tab:2d-transformations}, we realise that the conformal dimension $\Delta$ (the eigenvalue of $D$) and the spin $s$ (the eigenvalue of $-i M_{12}$) of the operator $\Phi_a(z, \bar{z})$ decompose as follows:
\begin{equation}
    \Delta=h+\bar{h} \ , \quad s=h-\bar{h} \ .
\end{equation}
In particular, scalar fields are defined by $s=0$, and they require $h=\bar{h}$.

We conclude this section with the full action of a Witt generator $L_n$ on a primary operator:
\begin{equation} \label{eq: Witt realization}
    [L_n,\Phi_a(z)]=(n+1)z^{n} h  \Phi_a(z) +z^{n+1} \partial \Phi_a(z) \ , \quad \Phi_a \text{ primary} \ .
\end{equation}
We derived this formula in the case $n>-1$, but it holds for all Witt generators: we will return to this point later, after the introduction of the stress tensor operator.

It is natural to wonder if the action \eqref{eq: Witt realization} can be exponentiated and converted into a rule for finite conformal transformation. The answer is positive and simple: if $z\to z'(z)$ is a conformal transformation, then:
\begin{equation} \label{eq: finite trans}
     \Phi'_{a}(z')=\left(\frac{\partial z'}{\partial z} \right)^{-h} \Phi_{a}(z) \ .
\end{equation}
\subsubsection{The Virasoro algebra}\label{sec:virasoro-algebra}
Although the realization \eqref{eq: Witt realization} is well defined at the quantum level, it is not sensitive to the \emph{central extension} of the Witt algebra, i.e., an extension ruled by a generator which commutes with all the others. In an irreducible representation, the generator must be proportional to the identity by Schur's lemma; since it acts trivially on the fields, it cannot be detected by the action \eqref{eq: Witt realization} on primary operators.

Focusing on the holomorphic sector, once the central extension is taken into account, the full algebra reads:
\begin{equation} \label{eq: virasoro algebra}
    [L_m,L_n]=(m-n)L_{m+n}+\frac{c}{12}m(m^2-1) \delta_{m+n,0} \ .
\end{equation}
This is called the \emph{Virasoro algebra} \cite{Virasoro:1969zu,Belavin:1984vu,Ginsparg:1988ui,DiFrancesco:1997nk}
 and it encodes all the features of conformal symmetry in two dimensions. Of course, a 2D CFT enjoys two copies of the Virasoro algebra, in direct sum with each other, and each equipped with their own central charge $c, \bar{c}$. 
\begin{center}
    \tcboxmath[
        enhanced,
        colback=white,
        colframe=black,
        boxrule=1.2pt,
        arc=1mm,
        left=4mm,
        right=4mm,
        top=5mm,
        bottom=3mm,
        title={2D conformal algebra},
        fonttitle=\bfseries,
        coltitle=black,
        attach boxed title to top center={
            yshift=-2mm
        },
        boxed title style={
            colback=white,
            colframe=black,
            boxrule=1.2pt,
            arc=1mm,
            left=2mm,
            right=2mm,
            top=0.5mm,
            bottom=0.5mm
        }
    ]{
    \begin{gathered}
        [L_m,L_n]=(m-n)L_{m+n}+\frac{c}{12}m(m^2-1) \delta_{m+n,0} \ ,
        \\[6pt]
            [\bar{L}_m,\bar{L}_n]=(m-n)\bar{L}_{m+n}+\frac{\bar{c}}{12}m(m^2-1)\delta_{m+n,0} \ ,
            \\[6pt]
             [L_m,\bar{L}_n]=0 \ .
    \end{gathered}
    }
\end{center}
\begin{exercise}
    \textbf{Construction of the Virasoro algebra} \\
    Consider the following ansatz for the central extension of the Witt algebra:
\begin{equation}
    [L_m, L_n]=(m-n)L_{m+n}+f(m,n)\mathds{1}  \ ,
\end{equation}
where $f(m,n)$ is a generic function of the labels $m,n$.
\begin{enumerate}
    \item Prove that $f(m,n)=-f(n,m)$.
    \item Impose Jacobi relations on the ansatz and derive a constraint involving $f(m,n)$.
\end{enumerate}
A genuine central extension should be defined up to redefinitions of the generators:
\begin{itemize}
    \item[3.] Consider a generic redefinition:
    \begin{equation}
        L_{n} \to L_{n}'=L_{n} + k(n) \mathds{1} 
    \end{equation}
    and derive an equivalence relation for central extensions candidates $f(m,n)$.
    \item[4.] Using the previous results, show that the ansatz can be refined to:
    \begin{equation}
        f(m,n)=f(m) \delta_{m+n,0} \ .
    \end{equation}
    \emph{(Hint: consider $f(0,m+n)$)}.
    \item[5.] Reduce the Jacobi constraint to a recurrence relation for the refined ansatz and show that:
    \begin{equation}
        f(m)=Am^3+Bm \ .
    \end{equation}
    Which additional constraint is needed to fully recover the Virasoro algebra?
\end{itemize}
\end{exercise}
\begin{solution}
\begin{enumerate}
    \item By simply making use of the antisymmetry of the commutator, we get:
    \begin{align*}
        [L_m, L_n]&=(m-n)L_{m+n}+f(m,n)  \\
        -[L_n,L_m]&=(n-m)L_{n+m}+f(n,m) \ ,
    \end{align*}
    which reduces to:
    \begin{equation}
        f(n,m)=-f(m,n) \ .
    \end{equation}
    \item By definition, the Jacobi relations read:
    \begin{equation}
        [L_m,[L_n,L_p]]+[L_n,[L_p,L_m]]+[L_p,[L_m,L_n]]=0 \ .
    \end{equation}
    Substituting the ansatz in the commutators, it is possible to derive the constraint:
    \begin{equation} \label{eq: cocycle}
        (n-p)f(m,n+p)+(p-m)f(n,p+m)+(m-n)f(p,m+n)=0 \ .
    \end{equation}
    \item $f(m,n)$ is defined up to trivial redefinitions of the generators. Considering the redefinition:
    \begin{equation}
        L_n \to L'_n=L_n+k(n) \mathds{1} \ ,
    \end{equation}
    the candidate central extension in this case reads:
    \begin{equation} 
        [L'_m, L'_n]=(m-n)L'_{m+n}+f(m,n)- (m-n)k(m+n) \ .
    \end{equation}
    Thus, we always have the freedom to choose a function $k(m+n)$ to redefine $f(m,n)$ following the equivalence relation:
    \begin{equation} \label{eq: free redef}
        f(m,n)\sim f(m,n)- (m-n)k(m+n) \ .
    \end{equation}
    \item We have all the needed ingredients. We can start by inspecting the constraint \eqref{eq: cocycle}: we notice that, by setting $p=0$, and using antisymmetry, we can write $f(m,n)$ in terms of $f(0,m+n)$, reminiscent of the freedom highlighted in equation \eqref{eq: free redef}:
\begin{equation}
    (m+n) f(m,n)=-(m-n)f(0,m+n) \ .
\end{equation}
There are two choices: either $m+n=0$, or it is possible to set $f(m,n)$ to zero using \eqref{eq: free redef}:
\begin{equation}
    f(m,n)=-\frac{m-n}{m+n}f(0,m+n) \sim 0 \ , \quad k(m+n)=-\frac{1}{m+n}f(0,m+n) \ .
\end{equation}
This greatly simplifies the problem, since we conclude that:
\begin{equation}
    f(m,n)=f(m)\delta_{m+n,0} \ .
\end{equation}
\item We repeat the previous steps:
\begin{itemize}
    \item Antisymmetry now implies that:
    \begin{equation}
        f(m)=-f(-m) \ ;
    \end{equation}
    \item the Jacobi constraint reduces to:
    \begin{equation}
        \left((n-p)f(m)+(p-m)f(n)+(m-n)f(p)\right)\delta_{m+n+p,0}=0 \ ,
    \end{equation}
    and if we focus on the non-trivial case $m+n+p=0$, we get, implementing antisymmetry as well, 
    \begin{equation}
        f(m+n)=\frac{2n+m}{m-n}f(m)-\frac{2m+n}{m-n}f(n) \ .
    \end{equation}
\end{itemize}
The new constraint can be turned into a recurrence relation by choosing $n=1$:
    \begin{equation}
        f(m+1)=\frac{m+2}{m-1}f(m)-\frac{2m+1}{m-1}f(1) \ .
    \end{equation}
The final equation can be solved exactly up to two constants $A$ and $B$:
    \begin{equation}
        f(m)=Am^3+B m \ , 
    \end{equation}
and the centrally extended algebra becomes 
\begin{equation}
    [L_m,L_n]=(m-n)L_{m+n}+(Am^3+B m) \delta_{m+n,0} \ .
\end{equation}
We are interested in preserving the global conformal algebra, which does not require any central extension. Hence, we impose the candidate to vanish on the subalgebra generated by ${L_{-1}, L_{0}, L_{1}}$: there is only one constraint to satisfy:
\begin{equation}
    [L_1,L_{-1}]=2 L_{0}+(A+B) \longrightarrow A=-B \ .
\end{equation}
By relabeling the constant $A$ as $c/12$, we conclude the derivation.
\end{enumerate}
\end{solution}

\subsection{The Hilbert space of a 2D CFT}
In the previous section, we considered conformal invariance in higher dimensions and in 2D, and we derived the global conformal algebra and the 2D conformal algebra, given by two copies of the Virasoro algebra. 

We already commented on the construction of global conformal algebra representations, i.e., the global conformal multiplets. In this section, we will construct the highest-weight representations of the Virasoro algebra associated with local operators. It will be convenient to work at the level of the Hilbert space, and the most straightforward construction of it relies on the so-called \emph{radial quantization} \cite{Fubini:1972mf,Ginsparg:1988ui,Simmons-Duffin:2016gjk,Alday:CFTlectures, Tong:2009np}.
\subsubsection{The radial quantization}
In any QFT, the construction of the Hilbert space requires the choice of spacetime foliation: this choice goes under the name of \emph{quantization}. To impose a quantization means to identify a family of hypersurfaces, with each hypersurface hosting a copy of the Hilbert space. The leftover dimension serves as a ``time'' direction, and each hypersurface is labeled by a value of the coordinate parametrizing such direction. This operation defines a ``past'' and a ``future'' for each hypersurface, i.e., for each Hilbert space at a given ``time''. 

Let us consider a QFT defined by its set of local operators $\mathcal{O}_i$. At a specific ``time'', the corresponding hypersurface will host a state $\ket{\Psi_{\text{in}}}$ if some local operators are inserted at points in the ``past''; similarly, it will host a dual state $\bra{\Psi_{\text{out}}}$ if some local operators are inserted at points in the ``future''. Introducing a notion of product between states, we can compute the ``overlap'':
\begin{equation}
    \braket{\Psi_{\text{out}}|\Psi_{\text{in}}} \ ,
\end{equation}
which defines the correlation function between the operators in the past and the operators in the future. If no local operator is inserted in the past (or in the future), the hypersurface hosts the vacuum state $\ket{0}$ (or the dual $\bra{0}$). 

In the Schroedinger picture, we also need to consider the possibility of evaluating the product between a state $\ket{\Psi_{\text{in}}(t_1)}$, defined at time $t_1$, and a dual state defined at time $t_2$, $\bra{\Psi_{\text{out}}(t_2)}$. The product is defined on the same hypersurface, so we need a unitary evolution operator $U(t_2,t_1)$ which evolves the state  $\ket{\Psi_{\text{in}}(t_1)}$ from time $t_1$ to time $t_2$, evaluating both states on the same hypersurface and enabling the product:
\begin{equation}
    \braket{\Psi_{\text{out}}(t_2) | \tilde{\Psi}_{\text{in}}(t_1)}=\braket{\Psi_{\text{out}}(t_2) | U(t_2,t_1) |\Psi_{\text{in}}(t_1)}
\end{equation}
In conclusion, the construction of a Hilbert space requires: 
\begin{itemize}
    \item a quantization: the choice of a time direction and of the hypersurfaces which will host the states of the Hilbert space; 
    \item a prescription to generate a state $\ket{\Psi}$ out of the local operators in the past (or: in the future) of a given hypersurface; 
    \item a unitary evolution operator, to be able to evolve states in the time direction;
    \item a notion of scalar product between the states.
\end{itemize}
Some quantizations are more convenient than others, and this is usually determined by the symmetries of the theory. If the theory enjoys a symmetry under time translations, then the energy is conserved and the Hamiltonian operator $H$ is a conserved charge, generating time translations. It is convenient then to define the physical time as the ``time'' direction and the spatial slices $\mathbb{R}^{d-1}$ as the hypersurfaces hosting the Hilbert space states. The unitary evolution operator is $U(t_2,t_1)=e^{-i H (t_2-t_1)}$.

In this quantization, states are defined on the hypersurfaces, while local operators are placed at points of the spacetime, hence the prescription that connects the two is not straightforward. In free theories, the Hilbert space admits a convenient Fock-space description in terms of particle creation and annihilation operators. Such a particle-based description is generally unavailable in strongly interacting theories, for which path-integration should be adopted.

Here comes the clear advantage of conformal invariance: the invariance under dilatations allows us to choose another quantization scheme which establishes instead an explicit one-to-one correspondence between states and \emph{local} operators. In the following, we will go through the explicit construction for 2D CFTs, but the statement is correct in any dimension.
\paragraph{From the plane to the cylinder, and then back to the plane.} Up to this point, we have studied two-dimensional CFTs on the complex plane $\mathbb C$, parametrized by the coordinates $z$ and $\bar z$. To relate the plane to the cylinder, we remove the origin and introduce the complex cylinder coordinate:
\begin{equation}
    u=\tau+i\sigma
    =
    R\log\left(\frac{z}{R}\right) \ ,
    \qquad
    \sigma\sim\sigma+2\pi R\  .
\end{equation}
Equivalently:
\begin{equation} \label{eq: conf map cyl}
    z=R e^{u/R} \ ,
    \qquad
    \bar z=R e^{\bar u/R} \ .
\end{equation}
The periodic coordinate $\sigma$ parametrizes a circle $S_R^1$ of circumference $2\pi R$, while $\tau\in\mathbb R$ parametrizes the noncompact direction. Hence, the punctured complex plane is conformally equivalent to the infinite Euclidean cylinder
\begin{equation}
    \mathbb R_\tau\times S_R^1.
\end{equation}

The Euclidean cylinder admits a natural quantization. At every value of the Euclidean time $\tau$, the circle $S^1_{R,\tau}$ is a constant-time hypersurface with an associated state in the Hilbert space. Translations along the cylinder are generated by the cylinder Hamiltonian $H_{\mathrm{cyl}}$, and the Euclidean evolution operator is:
\begin{equation}
    U_{\mathrm{cyl}}(\tau_2,\tau_1)
    =
    e^{-H_{\mathrm{cyl}}(\tau_2-\tau_1)} \ .
\end{equation}
Since we are in Euclidean signature, the evolution operator is not unitary. After a Wick rotation to Lorentzian time, $t=-i\tau$, it becomes the unitary evolution operator:
\begin{equation}
    U_{\mathrm{cyl}}^{L}(t_2,t_1)
    =
    e^{-iH_{\mathrm{cyl}}(t_2-t_1)}.
\end{equation}
Using the conformal map introduced above,
\begin{equation}
    z=R\, e^{(\tau+i\sigma)/R} \ ,
    \quad
    \bar z=R \, e^{(\tau-i\sigma)/R} \ ,
\end{equation}
a constant-$\tau$ slice of the cylinder is mapped to a circle on the complex plane with radius:
\begin{equation} \label{eq: conf map}
    r=|z|=R \, e^{\tau/R} \ .
\end{equation}
Consequently, the infinite Euclidean past $\tau\to-\infty$ is mapped to the origin $z=0$, while the infinite Euclidean future $\tau\to+\infty$ is mapped to the point at infinity. Making use of the map \eqref{eq: conf map}, a time translation along the cylinder is mapped to a rescaling of the plane:
\begin{equation}
    \tau\to \tau+a \ ,
    \quad
    r\to e^{a/R}r \ .
\end{equation}
Thus, time translations on the cylinder correspond to dilatations on the plane. It is convenient to introduce the generator of Euclidean radial evolution:
\begin{equation}
    D_{\rm rad} \equiv -iD = L_0+\bar{L}_0 .
\end{equation}
Consequently, the Euclidean radial-evolution operator between two circles of radii $r_1$ and $r_2$ reads:
\begin{equation}
    U_{\rm rad}(r_2,r_1)
    =\exp\left[-\log\left(\frac{r_2}{r_1}\right)
    D_{\rm rad}\right]
    =\left(\frac{r_2}{r_1}\right)^{-(L_0+\bar{L}_0)} .
\end{equation}
This defines radial quantization: states are associated with concentric circles centred at the origin, and Euclidean radial evolution transports them between circles of different radii. In a scale-invariant theory, and in particular in a CFT,
the generator of radial evolution is conserved.
Consequently, the radial evolution operator depends only on the difference in logarithmic radii, $\log(r_2/r_1)$. Moreover, the cylinder Hamiltonian is directly related to the dilatation generator on the plane through the map \eqref{eq: conf map}: we will study in detail how to switch from one to the other in the following.

In radial quantization, the prescription to generate states out of local operators becomes clear. We consider a circle of radius $r$ and centered at the origin: 
\begin{itemize}
    \item if no local operators are placed inside the circle, we can evolve the state back to the origin without obstruction, reducing the circle to a point: in this case the circle hosts the vacuum state $\ket{0}$. 
    \item if a local operator $\mathcal{O}(z,\bar{z})$ is inserted at the origin, we can still evolve the circle back to the origin, but now both the circle and the local operator are supported on a point! The previous incompatibility between states (supported on hypersurfaces) and local operators (supported on points) is resolved thanks to dilatation invariance. Formally, this means that we can construct a state by acting with the operator on the vacuum:
    \begin{equation} 
        \ket{\mathcal{O}}\equiv  \lim_{z,\bar{z}\to 0}\mathcal{O}(z,\bar{z})\ket{0} \ .
    \end{equation}
    In the following, we will use the short-hand notation:
    \begin{equation}\label{eq: rad quant presc}
        \ket{\mathcal{O}} = \mathcal{O}(0)\ket{0} \ .
    \end{equation}
    \item if the same local operator is inserted inside the circle, but away from the origin, its Taylor series defines its decomposition into operators placed at the origin:
    \begin{equation}
        \mathcal{O}(z,\bar{z})=\sum_{m,n=0}^{\infty} \frac{z^n}{n!}\frac{\bar{z}^m}{m!} \partial^n \bar{\partial}^m \mathcal{O}(0) \ ,
    \end{equation}
    and then we can apply the prescription \eqref{eq: rad quant presc}: the operator in this case generates a state super-position $\ket{\Psi}$:
    \begin{equation}
        \ket{\Psi}=\sum_{m,n=0}^{\infty} \frac{z^n}{n!}\frac{\bar{z}^m}{m!} L_{-1}^n \bar{L}_{-1}^m \ket{\mathcal{O}} \ . 
    \end{equation}
\end{itemize}
This shows that the Hilbert space of a 2D CFT is in one-to-one correspondence with local operators inserted at the origin, where the origin could be seen as the infinite past hypersurface. Thanks to the one-to-one correspondence, the subset of primary operators maps to a subset of primary states \cite{Belavin:1984vu,DiFrancesco:1997nk,Simmons-Duffin:2016gjk}.
\begin{exercise}
    \textbf{The angular quantization} \\
    As we mentioned in this section, there can be many convenient choices for the quantization scheme. In this exercise we focus on 2D CFTs and we consider the basis of an alternative quantization, called \emph{angular quantization} \cite{Agia:2022srj}.

     Consider the polar coordinates in the complex plane:
        \begin{equation}
            z= r e^{i \theta}=e^{\rho+i \theta} \ , \quad \rho=\log r \ .
        \end{equation}
        In the radial quantization, we interpreted $\rho$ as Euclidean time. In the angular quantization, we assume instead that $\theta$ is the Euclidean time.
    \begin{enumerate}
        \item Describe the constant-$\theta$ slices and explain why the endpoints $z=0$ and $z=\infty$ require regularization. Introduce the regulator $\varepsilon \leq |z| \leq \frac{1}{\varepsilon}$, with $0 < \varepsilon< 1$ and compute the length of the constant-$\theta$ slice.
        \item The regulated complex plane in the angular quantization looks like an annulus with two boundaries $\mathcal{B}^{(\varepsilon)}_1$ and $\mathcal{B}^{(\varepsilon)}_2$. The Hilbert space depends on this choice, and can be indicated as $\mathcal{H}_{12}^{(\varepsilon)}$. Consider rotationally-invariant boundaries: in the $\varepsilon \to 0$ limit, what is their correct interpretation? \\
        \emph{(Hint: recall the logic of radial quantization.)}
        \item Consider the generator of rotations $M$ and construct an Euclidean evolution operator $U(\theta_2,\theta_1)$. Prepare a state $\ket{\psi}$ at $\theta=0$ and evolve it to $\theta=2\pi$. Compute the trace over $\mathcal{H}_{12}^{(\varepsilon)}$ and draw a comparison with the partition function of an Euclidean CFT at finite temperature. 
        \end{enumerate}
\end{exercise}
\begin{solution}
    \begin{enumerate}
        \item The constant-$\theta$ slices are rays $-\infty\leq \rho < \infty$. On the Riemann sphere, all rays start and end at the same points: $z=0$ and $z=\infty$. Excising neighborhoods of these points turns every slice into a finite interval and gives a conventional regulated Hilbert-space problem on a strip. The regulator $\varepsilon \leq |z| \leq \frac{1}{\varepsilon}$ defines an annulus, and each slice now reads:
        \begin{equation}
            \log \varepsilon \leq \rho \leq -\log \varepsilon \ .
        \end{equation}
        The length of each slice becomes $\log\left(\frac{1}{\varepsilon^2} \right)$.
        \item In the $\varepsilon \to 0$ limit, the boundaries are identified with points on the Riemann sphere. In the same spirit of radial quantization, each boundary can be specified by a local operator, inserted at $z=0$ or $z=\infty$. This is the so-called \emph{asymptotics-operator} correspondence in the angular quantization.
        \item The construction of the evolution operator is simply:
        \begin{equation}
            U(\theta_2, \theta_1)=e^{-M(\theta_2-\theta_1)} \ .
        \end{equation}
        Evolving the state $\psi$ to itself simply amounts to perform a full rotation back to the starting point:
        \begin{equation}
            \ket{\psi} \to e^{-2 \pi M} \ket{\psi} \ .
        \end{equation}
        The trace over the Hilbert space reproduces the partition function of the 2D CFT:
        \begin{equation}
            \mathcal{Z}^{(\varepsilon)}_{12}=\text{Tr}_{\mathcal{H}_{12}^{(\varepsilon)}} \left(e^{-2 \pi M} \right) \ .
        \end{equation}
        This partition function bears a striking similarity with the one of a CFT at finite temperature, which reads:
        \begin{equation}
            \mathcal{Z}_{\beta}=\text{Tr}_{\mathcal{H}} \left(e^{-\beta H} \right) \ , \quad \beta=1/T.
        \end{equation}
    \end{enumerate}
\end{solution}
\subsubsection{Verma modules and null fields} \label{ssec: hilbert space construction}
Thanks to the radial quantization, we have identified the state-operator correspondence, and we have identified the dilatation operator as the generator of radial evolution. In 2D CFTs, the Hilbert space is organised into representations of the Virasoro algebra. We will use the state-operator correspondence to construct the multiplets associated with such representation \cite{Kac:1978ge,Belavin:1984vu,DiFrancesco:1997nk}.
\paragraph{The vacuum state.} The vacuum state is generated by inserting the identity operator $\mathds{1}$ at the origin of the radially quantized complex plane. The action of the Virasoro generators on the vacuum state is:
\begin{equation}
    L_{n} \ket{0}=\bar{L}_n \ket{0}=0 \ ,  \quad n \geq -1 \ .
\end{equation}
In particular, the vacuum is invariant under the action of the global conformal algebra:
\begin{equation}
    e^{L_n}\ket{0}=e^{\Bar{L}_n}\ket{0}=\ket{0} \ ,  \quad n \geq -1 \ .
\end{equation}
\paragraph{Primary states.} We can now consider the case where the operator inserted at the origin is a primary operator with conformal weights $h$ and $\bar{h}$. Using the state-operator correspondence, we introduce the convention:
\begin{equation}
    \ket{h,\bar{h}} \equiv \mathcal{O}_{h, \bar{h}}(0) \ket{0} \ .
\end{equation}
States built out of primary operators are called \emph{primary states}. Thanks to the identity:
    \begin{equation}
        L_{n} \ket{h, \bar{h}}= L_{n} \mathcal{O}_{h, \bar{h}}(0) \ket{0}=[L_{n}, \mathcal{O}_{h, \bar{h}}(0)] \ket{0} \ , \quad n>{-1} \ ,
    \end{equation}
primary states inherit the properties of primary operators:
\begin{equation}
    L_{0} \ket{h, \bar{h}}=h \ket{h, \bar{h}} \ , \quad 
    L_{n} \ket{h, \bar{h}}=0 \ , \quad n>0 \ ,
\end{equation}
and similarly for the anti-holomorphic sector. These rules define primary states as \emph{highest weight states}, since they annihilate under the action of every $L_{n>0}$ charge. 
\paragraph{Descendant states and Verma modules.} We have already discussed in section \ref{eq: globconfalge} how to build global conformal multiplets: once we identify the primary states, we act on them with the momentum generator, generating an infinite tower of descendants. 

In 2D, the descendants are generated not only by the translations generators, $L_{-1}$ and $\bar{L}_{-1}$, but by all the Virasoro raising operators $L_{n<0}$.
Let us focus in the following only on the holomorphic sector (the anti-holomorphic one will be analogous). The generic form of a Virasoro descendant reads:
\begin{equation} \label{eq: vir desc}
    \ket{N, \bm{n},h}\equiv L_{-n_1}L_{-n_2}\cdots L_{-n_k} \ket{h} \ , \quad  n_1 \geq n_2 \geq \dots \geq n_k \geq 1 \ , \quad \bm{n}=(n_1, \dots, n_k) \ , \quad N=\sum_{i=1}^{k}n_i \ ,
\end{equation}
where we specified the convention adopted to order the raising operators. The Virasoro descendant state \eqref{eq: vir desc} is an eigenstate of $L_0$, and its conformal weight can be computed applying the Virasoro algebra:
\begin{equation} \label{eq: desc weight}
    L_{0} \ket{N,\bm{n},h}=(h+n_1+n_2+\dots+n_k)\ket{N,\bm{n},h}=(h+N)\ket{N,\bm{n},h} \ ,
\end{equation}
where the integer $N=n_1+\dots+n_k$ is called the \emph{level} of the state. Once we choose a primary state $\ket{h}$, the states of the form  \eqref{eq: vir desc} constitute its \emph{Verma module} (see Table \ref{tab:Verma}).
\begin{table}[t]
    \centering
    \small
    \renewcommand{\arraystretch}{1.5}
    \setlength{\tabcolsep}{6pt}

    \begin{tabular}{@{} c c l @{}}
        \toprule
        \textbf{Level $N$}
        &
        $\boldsymbol{p(N)}$
        &
        \textbf{States}
        \\
        \midrule

        $0$
        &
        $1$
        &
        $\ket{h}$
        \\

        $1$
        &
        $1$
        &
        $L_{-1}\ket{h}$
        \\

        $2$
        &
        $2$
        &
        $L_{-1}^{2}\ket{h},\quad L_{-2}\ket{h}$
        \\

        $3$
        &
        $3$
        &
        $L_{-1}^{3}\ket{h},\quad
        L_{-2}L_{-1}\ket{h},\quad
        L_{-3}\ket{h}$
        \\

        \bottomrule
    \end{tabular}

    \caption{Lowest-level states in the Verma module generated by the
    primary state $\ket{h}$. The number $p(N)$ denotes the number of
    integer partitions of the level $N$.}
    \label{tab:Verma}
\end{table}
\paragraph{The scalar product.} A well-defined Hilbert space comes with a scalar product. For this purpose, we introduce a notion of Hermitian conjugation for the Virasoro charges:
\begin{equation}
    L^{\dagger}_{n}=L_{-n} \ .
\end{equation}
The dual of a primary state $\ket{h}$ is indicated by $\bra{h}$ and enjoys the property:
\begin{equation}
    \bra{h}L_{-n}=0 \ , \quad n>0 \ .
\end{equation}
Thus, given two generic states in the Verma module of the primary state $\ket{h}$:
\begin{equation}
    \ket{K,\bm{k}, h}=L_{-k_1}L_{-k_2}\cdots L_{-k_n} \ket{h} \ , \quad \ket{L,\bm{\ell}, h}=L_{-\ell_1}L_{-\ell_2}\cdots L_{-\ell_m} \ket{h}  \ ,
\end{equation}
the scalar product is given by:
\begin{equation}
    \braket{L,\bm{\ell}, h|K,\bm{k}, h}=\braket{h |L_{\ell_m}\cdots L_{\ell_1}L_{-k_1}\cdots L_{-k_n} |h } \ .
\end{equation}
\begin{exercise}
    \textbf{Orthogonality between levels.}\\
    Given a primary state $\ket{h}$ and two descendants in its Verma module $\ket{N,\bm{n}, h}$ and $\ket{M, \bm{m}, h}$, prove that:
    \begin{equation}
        \braket{M, \bm{m}, h| N,\bm{n}, h}=0  \quad  \text{if } N \neq M \ .
    \end{equation}
\end{exercise}
\begin{solution}
    First of all, we act with $L_0$ on $\ket{N,\bm{n}, h}$, and then we take the scalar product with the other descendant:
    \begin{equation}
        \braket{M, \bm{m}, h|L_{0}| N,\bm{n}, h} \ .
    \end{equation}
    Using the property \eqref{eq: desc weight}, the expression can be evaluated in two distinct ways:
    \begin{equation}
        \braket{M, \bm{m}, h|L_{0}| N,\bm{n}, h}=(h+N)\braket{M, \bm{m}, h| N,\bm{n}, h}=(h+M)\braket{M, \bm{m}, h| N,\bm{n}, h} \ .
    \end{equation}
    This leads to the equation:
    \begin{equation}
        (N-M)\braket{M, \bm{m}, h| N,\bm{n}, h}=0 \ .
    \end{equation}
    If $N \neq M$, the scalar product is necessarily zero, proving that descendants at different levels are orthogonal. However, notice that $N=M$ does not exclude the possibility that two descendants at the same level are orthogonal.
\end{solution} 
To conclude the discussion about the scalar product, we need to specify how the state-operator correspondence works when considering a primary operator placed at the point at infinity. If we perform the inversion $z \to z'(z)=-1/z$, then the origin is shifted from $z=0$ to $z=\infty$, and the state-operator correspondence takes exactly the same form:
\begin{equation}
    \bra{h}=\lim_{z'\to 0}\bra{0} \mathcal{O}'_{h}(z') \ . 
\end{equation}
Making use of the formula \eqref{eq: finite trans}, we can define the state-operator correspondence in the original coordinates:
\begin{equation} \label{eq: dual stateop}
    \bra{h}=\lim_{z\to \infty} z^{2h} \bra{0} \mathcal{O}_{h}(z) \ . 
\end{equation}

\paragraph{State-operator correspondence for descendants.} Although the state-operator correspondence for a primary state is straight-forward, it becomes more involved when we deal with Virasoro descendants. We want to answer the following question: given a descendant state $\ket{N, \bm{n}, h}$, what is the local operator associated with it? 

Let us start from an easier perspective, and consider the descendant:
\begin{equation} \label{eq: desc n}
   \ket{n, n, h}= L_{-n} \ket{h} \ .
\end{equation} 
We construct a dual state out of a set of radially ordered primary operators acting on the vacuum state:
\begin{equation} \label{eq: dualsta}
   \bra{0}\mathcal{O}_{h_1}(z_1)\dots \mathcal{O}_{h_r}(z_r) \ .
\end{equation}
The scalar product between \eqref{eq: desc n} and \eqref{eq: dualsta} returns the correlation function:
\begin{equation}
   \bra{0}\mathcal{O}_{h_1}(z_1)\dots \mathcal{O}_{h_r}(z_r) \ket{n, n, h}= \bra{0}\mathcal{O}_{h_1}(z_1)\dots \mathcal{O}_{h_r}(z_r) L_{-n} \ket{h} \ .
\end{equation}
We can now move the Virasoro charge $L_{-n}$ to the left, until it hits the vacuum state, annihilating it. The outcome is:
\begin{equation}
     \bra{0}\mathcal{O}_{h_1}(z_1)\dots \mathcal{O}_{h_r}(z_r) \ket{n, n, h}=-\sum_{i=1}^{r}\bra{0}\mathcal{O}_{h_1}(z_1)\dots [L_{-n},\mathcal{O}_{h_i}(x_i)] \dots \mathcal{O}_{h_r}(z_r) \ket{h} \ ,
\end{equation}
which can be further simplified with the action of $L_n$ on primary operators \eqref{eq: Witt realization}:
\begin{align*}
    \bra{0}\mathcal{O}_{h_r}(z_r)\dots \mathcal{O}_{h_1}(z_1) \ket{\psi}&=\sum_{i=1}^{r} \left[\frac{(n-1)h_i}{z_i^n}-\frac{1}{z_i^{n-1}}\partial_{z_i}\right]\bra{0}\mathcal{O}_{h_1}(z_1)\dots \mathcal{O}_{h_r}(z_r) \ket{h} \ , \\
    &=\sum_{i=1}^{r} \left[\frac{(n-1)h_i}{z_i^n}-\frac{1}{z_i^{n-1}}\partial_{z_i}\right]\langle\mathcal{O}_{h_1}(z_1)\dots \mathcal{O}_{h_r}(z_r) \mathcal{O}_{h}(0)\rangle \ .
\end{align*}
In general, the descendant operator might not be inserted at the origin in the first place: to obtain the most general prescription, we only need to translate the whole set of primaries. Hence, if we indicate the descendant operator as $\mathcal{O}_{h}^{(n,n)}$, we obtain:
\begin{equation}
    \langle \mathcal{O}_{h_1}(z_1)\dots \mathcal{O}_{h_r}(z_r) \mathcal{O}_{h}^{(n,n)}(z)\rangle=\mathcal{L}_{-n}\langle\mathcal{O}_{h_1}(z_1)\dots \mathcal{O}_{h_r}(z_r) \mathcal{O}_{h}(z)\rangle \ .
\end{equation}
where we defined a short-hand notation for the differential operator
\begin{equation} \label{eq: descdifff}
   \mathcal{L}_{-n}= \sum_{i=1}^{r} \left[\frac{(n-1)h_i}{(z_i-z)^n}-\frac{1}{(z_i-z)^{n-1}}\partial_{z_i}\right] \ .
\end{equation} 
If we consider instead the same procedure for a dual state:
\begin{equation}
    \bra{n,n,h}=\bra{h}L_n \ ,
\end{equation}
the prescription would be similar, maintaining the convention \eqref{eq: descdifff}:
\begin{equation}
    \langle n,n,h | \mathcal{O}_{h_1}(z_1)\dots \mathcal{O}_{h_r}(z_r) \rangle=\lim_{z\to \infty} z^{2h}\mathcal{L}_{n}\langle \mathcal{O}_{h}(z) \mathcal{O}_{h_1}(z_1)\dots \mathcal{O}_{h_r}(z_r) \rangle \ ,
\end{equation}
with the differential operator:
\begin{equation}
    \mathcal{L}_{n}=\sum_{i=1}^{r} \left[(n+1)h_i z_i^n+z_i^{n+1}\partial_{z_i}\right] \ .
\end{equation}
These results can be generalized for descendants with a more complicated structure: for a generic Virasoro descendant, the state-operator correspondence reads:
\begin{equation}
    \mathcal{O}_{h}^{(N, \bm{n})}(0)\ket{0}=L_{-n_1}\dots L_{-n_k}\ket{h} 
\end{equation}
and the operations described before can be simply iterated for every Virasoro generator, obtaining: 
\begin{align}\label{eq: desc prescription}
    \langle \mathcal{O}_{h_1}(z_1)\dots \mathcal{O}_{h_r}(z_r) \mathcal{O}_{h}^{(N, \bm{n})}(z)\rangle&=\mathcal{L}_{-n_1}\dots \mathcal{L}_{-n_k}\langle\mathcal{O}_{h_1}(z_1)\dots \mathcal{O}_{h_r}(z_r) \mathcal{O}_{h}(z)\rangle \ , \\[6pt]
   \langle N, \bm{n}, h | \mathcal{O}_{h_1}(z_1)\dots \mathcal{O}_{h_r}(z_r) \rangle&=\lim_{z\to \infty} z^{2h}\mathcal{L}_{n_1}\dots \mathcal{L}_{n_k}\langle \mathcal{O}_{h}(z)\mathcal{O}_{h_1}(z_1)\dots \mathcal{O}_{h_r}(z_r) \rangle \ .
\end{align}

\paragraph{Null states and null fields.} Given a Verma module generated by the primary state $\ket{h}$, it is possible that there exists a descendant $\ket{\chi}$ such that:
\begin{equation}
    L_{n} \ket{\chi}=0 \ , \quad n>0 \ .
\end{equation}
The state, while being a descendant of $\ket{h}$, enjoys the features of a primary state. This has important consequences: 
\begin{itemize}
    \item the norm of the state $\ket{\chi}$ is automatically zero:
    \begin{equation}
        \braket{\chi | \chi}_{0}=0 \ .
    \end{equation}
    \item the norm of all the descendant states built out of $\ket{\chi}$, of the form:
    \begin{equation}
        L_{-k_1}\cdots L_{-k_n} \ket{\chi} \ ,
    \end{equation}
    is also zero;
    \item The scalar product between $\ket{\chi}$ (and all of its descendants) and the other states in the Verma module is also zero.
\end{itemize}
In synthesis, we call $\ket{\chi}$ a \emph{null state}: it identifies a Verma module ``nested'' inside another Verma module. More precisely: if a Verma module is a representation of the Virasoro algebra, the presence of a null state means that the representation is reducible; a Verma module is irreducible if it contains no singular vectors.\footnote{For a representation to be irreducible, every state in the representation must be reachable starting from any other state by composing raising and lowering operators.} When singular vectors are present, the corresponding irreducible highest-weight representation is obtained by quotienting the Verma module by its maximal proper submodule.

Thanks to the state-operator correspondence, there exists a primary operator $V_{0}(z, \Bar{z})$, dual to $\ket{\chi}$, called a \emph{null field}. The insertion of the null field in any correlator sets the result to zero:
\begin{equation}
    \langle \mathcal{O}_n(z_n, \Bar{z}_n) \dots  \mathcal{O}_1(z_1, \Bar{z}_1) V_{0}(z, \Bar{z})\rangle=0 \ .
\end{equation} 
It is a good exercise to explicitly compute some low-level null states and their associated null fields. Let us consider the null fields at level $N=1$: their structure is particularly  simple:
\begin{equation}
    \ket{\chi}=\ket{1,1,h}=L_{-1}\ket{h}
\end{equation}
To find the null state, we impose the primary condition:
\begin{equation}
    L_{n}\ket{1,1,h}=L_{n}L_{-1}\ket{h}=0 \ .
\end{equation}
Making use of the Virasoro algebra, we find that:
\begin{equation}
    L_{n}L_{-1}\ket{h}=[L_{n}, L_{-1}]\ket{h}=(n+1)L_{n-1}\ket{h} \ .
\end{equation}
For every $n>1$, the right-hand side is equal to zero by definition of a primary state; when we consider $n=1$, we obtain a non-trivial constraint:
     \begin{equation}
        L_{1}\ket{1,1,h}=2 L_{0}\ket{h}=2 h \ket{h} \ .
    \end{equation}
We conclude that $\ket{1,1,h}_{0}=L_{-1}\ket{h}$ is a null state if and only if $h=0$. A similar conclusion can be found for $\ket{\bar{1},\bar{1},\bar{h}}_{0}=\bar{L}_{-1}\ket{\bar{h}}$, where the state is null if and only if $\bar{h}=0$. The state reads (in the holomorphic sector):
\begin{center}
    \tcboxmath[
        enhanced,
        colback=white,
        colframe=black,
        boxrule=1.2pt,
        arc=1mm,
        left=4mm,
        right=4mm,
        top=5mm,
        bottom=3mm,
        title={Level-1 null state},
        fonttitle=\bfseries,
        coltitle=black,
        attach boxed title to top center={
            yshift=-2mm
        },
        boxed title style={
            colback=white,
            colframe=black,
            boxrule=1.2pt,
            arc=1mm,
            left=2mm,
            right=2mm,
            top=0.5mm,
            bottom=0.5mm
        }
    ]{
    \begin{gathered}
         \ket{1,1,0}=L_{-1}\ket{0} 
    \end{gathered}
    }
\end{center}
We can apply the prescription \eqref{eq: desc prescription} to the newly-found level-1 null state, to which we assign the null field $\mathcal{O}_{0}^{(1,1)}(z)$. Inserting this null field into any primary correlation functions, we obtain:
\begin{equation} \label{eq: diff111}
         \langle \mathcal{O}_{h_1}(z_1)\dots \mathcal{O}_{h_r}(z_r) \mathcal{O}_{0}^{(1,1)}(z)\rangle =\mathcal{L}_{-1}\langle\mathcal{O}_{h_1}(z_1)\dots \mathcal{O}_{h_r}(z_r)\mathcal{O}_{0}(z) \rangle =0 \ . 
\end{equation}
An important example of this base is obtained when we consider the Verma module generated by the identity $\mathds{1}$: in this case, the differential constraint \eqref{eq: diff111} simply boils down to the invariance under translations:
\begin{equation}
\sum_{i=1}^{r} \partial_{z_i}\langle\mathcal{O}_{h_1}(z_1)\dots \mathcal{O}_{h_r}(z_r) \rangle=0 \ .
\end{equation}
The identity module quotiented by the level-1 null state is usually referred to as the \emph{vacuum module}.
\begin{exercise}[label={ex:null-level-two}]
    \textbf{Level-2 null states}
    \begin{enumerate}
        \item Find the family of level-2 null states of the Virasoro algebra as a function of the central charge $c$.
        \item Associate a differential constraint to the family previously found, and specialize it for $c=\frac{1}{2}$ and $c=-\frac{22}{5}$.
    \end{enumerate} 
\end{exercise} 
\begin{solution}
    \begin{enumerate}
        \item Following the table \ref{tab:Verma} as a reference, it is clear that in a Verma module with primary weight $h$ the most general level-2 descendant reads:
    \begin{equation}
       \ket{\chi}= \left( L_{-1}^2+\alpha L_{-2} \right) \ket{h} \ , \quad \alpha \in \mathbb{R} \ . 
    \end{equation}
    We impose the primary condition on $\ket{\chi}$: a careful computation returns:
    \begin{equation}
        L_n \ket{\chi}=\left[n(n+1)+\alpha (n+2)\right]L_{n-2}\ket{h}+2(n+1)L_{-1}L_{n-1}\ket{h}+\frac{c}{12}\delta_{n,2}\alpha n (n^2-1) \ket{h} \ .
    \end{equation}
    We notice that we need to worry only about the cases $n=1$ and $n=2$. This is actually a general feature: given a descendant of level $N$, we will only have to check the action of $L_{n \leq N}$, since the action of all the other charges will always produce a zero. In the case under exam, we obtain the system of equations:
    \begin{align*}
        L_{1}\ket{\chi}&=(2+3\alpha+4h)L_{-1}\ket{h}=0 \ ,\\
        L_{2}\ket{\chi}&=(6h+4 \alpha h +\alpha \frac{c}{2})\ket{h}=0 \ .
    \end{align*}
    The system has two solutions:
    \begin{equation} \label{eq: gen level2 null}
        \alpha_{\pm}=-\frac{2}{3}(2h_{\pm}+1) \ , \qquad h_{\pm}=\frac{1}{16}\left(5-c \pm \sqrt{(c-1)(c-25)} \right) \ ,
    \end{equation}
    which completely determine the family of level-2 null states:
    \begin{center}
    \tcboxmath[
        enhanced,
        colback=white,
        colframe=black,
        boxrule=1.2pt,
        arc=1mm,
        left=4mm,
        right=4mm,
        top=5mm,
        bottom=3mm,
        title={Level-2 null states},
        fonttitle=\bfseries,
        coltitle=black,
        attach boxed title to top center={
            yshift=-2mm
        },
        boxed title style={
            colback=white,
            colframe=black,
            boxrule=1.2pt,
            arc=1mm,
            left=2mm,
            right=2mm,
            top=0.5mm,
            bottom=0.5mm
        }
    ]{
    \begin{gathered}
         \ket{\chi}_{\pm}=\left( L_{-1}^2+\alpha_{\pm} L_{-2} \right) \ket{h_{\pm}} \\[6pt]
         \alpha_{\pm}=-\frac{2}{3}(2h_{\pm}+1) \\[6pt]
         h_{\pm}=\frac{1}{16}\left(5-c \pm \sqrt{(c-1)(c-25)} \right)
    \end{gathered}
    }
\end{center}
\item Following the prescription \eqref{eq: desc prescription}, we define the two families of null fields $V_{\pm}(z)$ such that:
\begin{equation}
    \langle \mathcal{O}_{h_1}(z_1)\dots \mathcal{O}_{h_r}(z_r) V_{\pm}(z)\rangle=0 \ ,
\end{equation}
and we associate to them the differential constraints:
\begin{equation} \label{eq: specialdiff}
         \left(\mathcal{L}_{-1}\mathcal{L}_{-1}+\alpha_{\pm}\mathcal{L}_{-2}\right)\langle\mathcal{O}_{h_1}(z_1)\dots \mathcal{O}_{h_r}(z_r) \mathcal{O}_{h_{\pm}}(z) \rangle=0  \ .
    \end{equation}
    Specializing the differential constraint to the case of $c=\frac{1}{2}$, we obtain:
    \begin{equation}
        h_{+}=\frac{1}{2} \ ,  \alpha_{+}=-\frac{4}{3} \ , \qquad 
        h_{-}=\frac{1}{16} \ ,  \alpha_{-}=-\frac{3}{4} \ .
    \end{equation}
    Specializing to $c=-\frac{22}{5}$, we obtain:
    \begin{equation}
        h_{+}=\frac{11}{8} \ ,  \alpha_{+}=-\frac{5}{2} \ , \qquad 
        h_{-}=-\frac{1}{5} \ ,  \alpha_{-}=-\frac{2}{5} \ .
    \end{equation}
    To specialize the differential equation \eqref{eq: specialdiff} to the cases considered above, we just need to plug in our favourite $\alpha$ value. 
    
    Every time we insert a null field in a correlation function of primary operators, we can build a similar differential constraint: these equations are referred to in the literature as \emph{BPZ equations} \cite{Belavin:1984vu}.
    \end{enumerate}
\end{solution}
\subsubsection{The operator product expansion}
Thanks to the Hilbert space construction and the understanding of Verma modules, we can introduce the idea of \emph{operator product expansion}, or OPE \cite{Wilson:1969zs,Ferrara:1973yt,Polyakov:1974gs}. Intuitively, the OPE is a decomposition of the product of two quantum fields in terms of the fields in the spectrum of the theory: 
\begin{equation} 
    \mathcal{O}_i \times \mathcal{O}_j \sim \sum_{k} C_{ijk} \mathcal{O}_k \ .
\end{equation}
The idea of OPE is not exclusive to CFTs, but it appears in generic QFTs as well: however, the radius of convergence of the series is not known in general, and the same goes for the coefficients $C_{ijk}$; in these cases, the OPE should be regarded purely as a short-distance expansion. In a CFT, radial quantization implies convergence of the OPE inside correlation functions whenever a circle centered at the expansion point separates the operators being fused from all other insertions \cite{Pappadopulo:2012jk,Hogervorst:2013sma}.
 Conformal symmetry fixes the coordinate dependence of the OPE and determines all the OPE coefficients in terms of primary OPE coefficients. In this section, we will consider the first problem, while we will face the second in section \ref{sec: correlators}.

Let us restrict for the moment to the holomorphic sector and consider a primary state $\ket{h_b}$. We act on it with a local operator $\mathcal{O}_{h_a}$: in general this will produce a new state, which can be decomposed as a linear combination of the states in the Hilbert space:
\begin{equation}
    \mathcal{O}_{h_a}(z)\ket{h_b}=\sum_{\ket{\psi} \in \mathcal{H}} \mathcal{C}^{\psi}_{ab} (z) \ket{\psi} \ ,
\end{equation}
where the coefficients $\mathcal{C}$ depend on the conformal weights and on the position of the local operator. Recalling that the Hilbert space is split into Verma modules, we can restrict the sum to run only over primary states and descendants:
\begin{equation}
    \mathcal{O}_{h_a}(z)\ket{h_b}=\sum_{c} \sum_{N=0}^{\infty} \sum_{\bm{n}}^{N \text{ fixed}} \mathcal{C}_{ab}^{c}(z, N, \bm{n}) \ket{N, \bm{n},h_c} \ .
\end{equation}
Thanks to the state-operator correspondence, we know that we can associate a local operator with each state appearing in the previous equation:
\begin{equation} \label{eq: ope general}
    \mathcal{O}_{h_a}(z)\mathcal{O}_{h_b}(0) \ket{0}=\sum_{c} \sum_{N=0}^{\infty} \sum_{\bm{n}}^{N \text{ fixed}} \mathcal{C}_{ab}^{c}(z, N, \bm{n}) \, \mathcal{O}_{h_c}^{(N, \bm{n})} \ket{0} \ .
\end{equation}
In the following, the vacuum state will be considered implicit, and we will drop it from the OPE. Without further input, the final step can only be to fix the kinematical structure of the OPE, removing the coordinate dependence from the OPE coefficients: this is possible thanks to the absence of intrinsic scales in the theory:
\begin{equation} \label{eq: OPE mome}
    \mathcal{O}_{h_a}(z)\mathcal{O}_{h_b}(0) =\frac{1}{z^{h_a+h_b}}\sum_{c} \sum_{N=0}^{\infty} z^{h_c+N} \sum_{\bm{n}}^{N \text{ fixed}} \mathcal{C}_{ab}^{c}(N, \bm{n}) \,  \,\mathcal{O}_{h_c}^{(N, \bm{n})}(0) \ .
\end{equation}
For the moment, it is sufficient to acknowledge that the OPE between two fields takes the form of a generalized power series, where the OPE coefficients do not depend on any scale.

\begin{exercise}
    \textbf{The OPE in free and massive scalar theories}\\
    Consider the 2D free scalar theory, with action:
    \begin{equation}
        S=\frac{1}{2\pi}\int \mathrm{d}^2 z \ \partial \phi  \bar{\partial} \phi +\frac{m^2}{4} \phi^2\ .
    \end{equation}
    Despite the simplicity, this theory is a good playground thanks to Wick's theorem:
    \begin{equation}
        \phi(z,\bar{z}) \phi(0,0)=G(z,\bar{z})+:\mathrel{\phi(z,\bar{z})\phi(0,0)}: \ ,
    \end{equation}
    where $G(z,\bar{z})$ is the propagator. 
    \begin{enumerate}
        \item Compute the propagator $G(z,\bar{z})$ and consider the $m \to 0$ limit. Comment on the need to regulate the result.
        \item To avoid regularization problems, consider instead:
        \begin{equation}
            J(z,\bar{z})=i\partial \phi(z,\bar{z}) \ .
        \end{equation}
        Using the previous result and Wick's theorem, compute the first terms in the OPE $J(z,\bar{z}) J(0,0)$.
        \item Show that $J$ is a holomorphic field in the $m \to 0$ limit and consider the OPE previously found  in this limit. Comment between the qualitative difference between free scalar and free massive scalar.  
    \end{enumerate}
\end{exercise}
\begin{solution}
    \begin{enumerate}
        \item To compute the propagator $G(z,\bar{z})$ we make use of the equation of motion. It is convenient to switch back to Cartesian coordinates $x^{1}=\frac{z+\bar{z}}{2}$ and $x^{2}=\frac{z-\bar{z}}{2i}$:
        \begin{equation}
            (-\partial_{\mu}\partial^{\mu}+m^2) \phi(x)=0 \ .
        \end{equation}
        The propagator $G(x)$ is simply the Green function of the differential operator:
        \begin{equation}
            (-\partial_{\mu}\partial^{\mu}+m^2)G(x)=4 \pi \delta^{(2)}(x) \ .
        \end{equation}
        In Fourier space the solution is simply:
        \begin{equation}
            G(k)=\frac{4 \pi }{k^2+m^2} \ ,
        \end{equation}
        which then can be Fourier transformed back:
        \begin{equation}
            G(x)=4 \pi \int \frac{\mathrm{d}^2 k}{(2\pi)^2} \, \frac{1}{k^2+m^2} e^{i k \cdot x }=2 K_{0}(m |x|) \ ,
        \end{equation}
        where the modified Bessel function of the second kind $K_0$ appeared. Switching back to complex coordinates, the result reads:
        \begin{equation}
            G(z, \bar{z})=2 K_{0}(m |z|) \ .
        \end{equation}
        This result also regularizes the $m\to 0$ limit, where otherwise the Fourier transform would simply diverge:
        \begin{equation}
            G(x)=\int  \frac{\mathrm{d}^2 k}{k^2} e^{i k \cdot x } \ .
        \end{equation}
        \item The introduction of $J(z,\bar{z})$ removes the regularization problem, since now Wick's theorem reads:
        \begin{align*}
            J(z,\bar{z})J(0,0)&=\partial^2 G(z,\bar{z})+:\mathrel{J(z,\bar{z})J(0,0)}: \\
            &=\frac{m^2}{2}\frac{\bar{z}}{z}K_{2}(m |z|)+:\mathrel{J(z,\bar{z})J(0,0)}: \ .
        \end{align*}
        We can now compute the short distance limit. The Bessel function $K_{\alpha}(w)$ can be expanded for small arguments in the regime $0<|w|\ll 1$, with the following outcome:
        \begin{equation}
            K_{2}(w)\approx \frac{1}{2} \left(\frac{2}{w}\right)^{2}\left[1-\frac{w^2}{4} \right]+\dots
        \end{equation}
        So, we can expand in OPE in the regime:
        \begin{equation} \label{eq: regime}
            0 < m |z| \ll 1 \ ,
        \end{equation}
        leading to the first few terms:
        \begin{equation} \label{eq: mass ope}
            J(z,\bar{z})J(0,0)=\left(\frac{1}{z^2}-\frac{m^2}{4}\frac{\bar{z}}{z}+\dots \right)+:\mathrel{JJ}:(0,0)+z :\mathrel{J \partial J}:(0,0)+\bar{z} :\mathrel{J \bar{\partial} J}:(0,0)+\dots
        \end{equation}
        \item Using the equation of motion for $\phi$:
        \begin{equation}
           4 \bar{\partial} \partial \phi(z,\bar{z})=-4i\bar{\partial} J(z,\bar{z})=m^2 \phi(z, \bar{z}) \ ,
        \end{equation}
        it becomes clear that in the $m \to 0$ limit $\bar{\partial}J=0$. We conclude that in the massless free scalar theory, $J$ is holomorphic. In the same limit, Wick's theorem reduces to:
        \begin{equation}
            J(z)J(0)=\frac{1}{z^2}+:\mathrel{J(z)J(0)}: \ ,
        \end{equation}
        which immediately leads to the OPE:
        \begin{equation} \label{eq: massles ope}
            J(z)J(0)=\frac{1}{z^2}+:\mathrel{JJ}:(0)+z :\mathrel{J \partial J}:(0)+\dots 
        \end{equation}
        By comparing the massive OPE \eqref{eq: mass ope} and the massless OPE \eqref{eq: massles ope}, we notice that the two expansions share the same \emph{deep UV} regime:
        \begin{equation}
            J(z,\bar{z})J(0,0) \sim \frac{1}{z^2}+\dots \ , \quad J(z)J(0)\sim\frac{1}{z^2}+\dots \ .
        \end{equation}
        Notice that the regime \eqref{eq: regime} controls the accuracy of truncating the short-distance expansion and in this case does not set the radius of convergence of the OPE. 
        
        Finally, notice how the structure of the massless OPE follows the general one depicted in equation \eqref{eq: ope general}.
    \end{enumerate}
\end{solution}
\subsubsection{The stress-energy tensor in 2D CFTs}\label{sec:cft-stress-tensor}
In this section we study a specific operator in the CFT, the \emph{stress-energy tensor}, or stress tensor \cite{Belavin:1984vu,DiFrancesco:1997nk,Ginsparg:1988ui}.
 The stress tensor is the current associated with energy and momentum conservation: the goal is to use it in order to understand the physical meaning of the central charge. 
\paragraph{Constructing the stress tensor.} In the following, we will focus on the holomorphic sector of the theory, but the same considerations will hold for the anti-holomorphic sector as well. If we consider the vacuum module, the descendant of conformal weight $h=2$ takes the form:
\begin{equation} \label{eq: stress tensor def}
    L_{-2}\ket{0} \equiv T(0)\ket{0} \ , 
\end{equation}
where we used the state-operator correspondence to define the stress tensor placed at the origin $T(0)$. To compute the stress tensor in a generic point $z$, we can act with a finite translation and act on the vacuum:
\begin{equation}
    T(z) \ket{0}=e^{z L_{-1}} T(0) e^{-z L_{-1}} \ket{0}=T(0)\ket{0}+[e^{z L_{-1}}, L_{-2}] \ket{0} \ .
\end{equation}
We just need to evaluate the commutator. We use the relations:
\begin{equation}
    [e^{z A},B]=\sum_{m=1}^{\infty} \frac{z^m}{m!} [A^m, B] \ , \qquad [A^m, B]=\sum_{j=0}^{m-1}A^j [A,B]A^{m-1-j} \ ,
\end{equation}
to compute explicitly the commutator:
\begin{equation}
    [e^{z L_{-1}}, L_{-2}]=\sum_{m=1}^{\infty} \frac{z^m}{m!} \sum_{j=0}^{m-1}L_{-1}^j L_{-3}^{\vphantom{j}}L_{-1}^{m-1-j} \ .
\end{equation}
Through a tedious, iterative application of the Virasoro algebra, the $L_{-3}$ charge can be moved to the left leading to the final result:
\begin{equation}
    [e^{z L_{-1}}, L_{-2}]=\sum_{n=1}^{\infty} z^n L_{-n-2}e^{z L_{-1}} \ .
\end{equation}
In conclusion, the stress tensor can be decomposed as a Laurent expansion when it acts on the vacuum state:
\begin{equation}
     T(z) \ket{0}=\sum_{n=0}^{\infty} z^n L_{-n-2}\ket{0} \ .
\end{equation}
Of course, acting on $\ket{0}$ annihilates all the $L_{n \geq -1}$ charges, so this procedure is not sensitive to their contribution to the full Laurent expansion. This problem is solved by reproducing the same computation, but acting on the dual vacuum state $\bra{0}$. To perform the computation, we need to Laurent expand the stress tensor not around $z=0$, but around $z=\infty$. To do this, the prescription \eqref{eq: dual stateop} is particularly useful and it leads to:
\begin{equation}
    \bra{0} T(z)=z^{-4}\bra{0}L_{2}e^{\frac{1}{z}L_{1}}=\sum_{n=2}^{\infty} z^{-n-2} \bra{0}L_{n} \ .
\end{equation}
We have identified all the terms in the stress tensor Laurent expansion, apart from those associated with $n=-1,0,1$: we can produce the educated guess:
\begin{equation}  \label{eq: educated guess}
    T(z)=\dots +\frac{L_{1}}{z^{3}}+\frac{L_{0}}{z^{2}}+\frac{L_{-1}}{z}+\dots 
\end{equation}
and the full Laurent series can be repackaged as follows:
\begin{center}
    \tcboxmath[
        enhanced,
        colback=white,
        colframe=black,
        boxrule=1.2pt,
        arc=1mm,
        left=4mm,
        right=4mm,
        top=5mm,
        bottom=3mm,
        title={2D CFT stress tensor},
        fonttitle=\bfseries,
        coltitle=black,
        attach boxed title to top center={
            yshift=-2mm
        },
        boxed title style={
            colback=white,
            colframe=black,
            boxrule=1.2pt,
            arc=1mm,
            left=2mm,
            right=2mm,
            top=0.5mm,
            bottom=0.5mm
        }
    ]{
    \begin{gathered}
         T(z)=\frac{1}{z^2}\sum_{n \in \mathbb{Z}}z^{-n} L_{n}
    \end{gathered}
    }
\end{center}
We want to confirm this result, including the educated guess \eqref{eq: educated guess}, by imposing that the stress tensor transforms as a \emph{global} conformal primary. We consider then the action of a Virasoro charge:
\begin{equation}
    [L_{m}, T(z)]=\sum_{n \in \mathbb{Z}}\frac{1}{z^{n+2}}[L_{m}, L_{n}]=z^{m+1}\partial T(z)+2(m+1)z^m T(z) +\frac{c}{12}m(m^2-1)z^{m-2} \ .
\end{equation}
It is clear that since $c \neq 0$, the stress tensor is not a Virasoro primary: this does not come as a surprise, since it is defined as the level-2 descendant of the identity primary. However, under the global conformal group, the central term disappears and the stress tensor transforms as a primary! 
\begin{equation}
    [L_{0}, T(z)]=z \partial T(z)+2T(z) \ , \quad [L_{-1}, T(z)]=\partial T(z)  \ , \quad  [L_{1}, T(z)]=z^{2}\partial T(z)+4 z T(z)  \ .
\end{equation}
\begin{exercise}[label={ex:primary-ope}]
    \textbf{Primaries, quasi-primaries, and the OPE}\\
    In a 2D CFT, we usually refer to Virasoro primaries as primaries, while we refer to global conformal primaries as \emph{quasi-primaries}. It is very useful to distinguish them at the level of the OPE.
    \begin{enumerate}
        \item Consider a generic operator $\mathcal{O}(z)$ and write down its OPE with the stress tensor:
        \begin{equation}
            T(z) \mathcal{O}(0) \ .
        \end{equation}
        Focus only on the terms in the OPE that dominate in the short-distance regime.
        \emph{(Hint: recall from equation \eqref{eq: ope general} that the OPE is correctly defined when applied to the vacuum state.)}
        \item Consider $\mathcal{O}$ to be a Virasoro primary of weight $h$: what can we say about its OPE?
        \item Consider $\mathcal{O}$ to be a global conformal primary of weight $h$, but not a Virasoro primary: what can we say about its OPE?
    \end{enumerate}
\end{exercise}
\begin{solution}
    \begin{enumerate}
        \item We consider the stress tensor defined via the Laurent series: 
\begin{equation}
    T(z)=\sum_{n \in \mathbb{Z}}\frac{L_{n}}{z^{n+2}} \ .
\end{equation}
We consider the state created by applying the operator $\mathcal{O}$ to the vacuum and we apply the stress tensor:
\begin{equation}
    T(z)\mathcal{O}(0)\ket{0}=\sum_{n \in \mathbb{Z}}\frac{1}{z^{n+2}}[L_{n},\mathcal{O}(0)]\ket{0}+\sum_{n=2}^{\infty}z^{n-2}\mathcal{O}(0)L_{-n}\ket{0} \ .
\end{equation}
We can forget about the second term: it will only give regular terms in the limit $z \to 0$. We are interested in the \emph{poles}, which instead dominate in the short distance limit:
\begin{equation}
    T(z)\mathcal{O}(0)\ket{0}=\sum_{n =-1}^{\infty}\frac{1}{z^{n+2}}[L_{n},\mathcal{O}(0)]\ket{0}+\text{reg.} \ .
\end{equation}
\item We recall that Virasoro primaries are defined by the property:
    \begin{equation} \label{eq: primconstr}
        [L_{n},\mathcal{O}_{h}(0)]=0 \ , \quad n>0 \ .
    \end{equation}
    Hence, only two poles survive in this case!
    \begin{equation}
        T(z)\mathcal{O}_{h}(0)\ket{0}=\frac{1}{z^{2}}[L_{0},\mathcal{O}_{h}(0)]\ket{0}+\frac{1}{z}[L_{-1},\mathcal{O}_{h}(0)]\ket{0}+\text{reg.} \ .
    \end{equation}
    Using the explicit action of the global conformal generators and omitting the vacuum state, we can conclude that a primary operator is characterized by the following OPE with the stress tensor:
    \begin{center}
    \tcboxmath[
        enhanced,
        colback=white,
        colframe=black,
        boxrule=1.2pt,
        arc=1mm,
        left=4mm,
        right=4mm,
        top=5mm,
        bottom=3mm,
        title={OPE $T \, \times$ primary},
        fonttitle=\bfseries,
        coltitle=black,
        attach boxed title to top center={
            yshift=-2mm
        },
        boxed title style={
            colback=white,
            colframe=black,
            boxrule=1.2pt,
            arc=1mm,
            left=2mm,
            right=2mm,
            top=0.5mm,
            bottom=0.5mm
        }
    ]{
    \begin{gathered}
         T(z)\mathcal{O}_{h}(0)\approx \frac{h}{z^{2}} \mathcal{O}_{h}(0)+\frac{1}{z}\partial \mathcal{O}_{h}(0)+\text{reg.}
    \end{gathered}
    }
\end{center}
\item Global conformal primaries, or quasi-primaries, do not enjoy the infinite set of constraints \eqref{eq: primconstr}. Hence, their OPE contains a sum over a higher number of poles:
    \begin{multline}
    T(z)\mathcal{O}_{h}^{\text{q.p.}}(0)\ket{0}=\sum_{n =2}^{n_{\mathrm{max}}}\frac{1}{z^{n+2}}[L_{n},\mathcal{O}_{h}^{\text{q.p.}}(0)]\ket{0} \\ +\frac{1}{z^{3}}[L_{1},\mathcal{O}_{h}^{\text{q.p.}}(0)]\ket{0}+\frac{1}{z^{2}}[L_{0},\mathcal{O}_{h}^{\text{q.p.}}(0)]\ket{0}+\frac{1}{z}[L_{-1},\mathcal{O}_{h}^{\text{q.p.}}(0)]\ket{0}+\text{reg.} 
\end{multline}
    However, there is one simplification: global conformal primaries are annihilated by $L_1$, the generator of special conformal transformations! Hence, at the level of the OPE they are characterized by the absence of the third-order pole:
    \begin{center}
    \tcboxmath[
        enhanced,
        colback=white,
        colframe=black,
        boxrule=1.2pt,
        arc=1mm,
        left=4mm,
        right=4mm,
        top=5mm,
        bottom=3mm,
        title={OPE $T \, \times$ quasi-primary},
        fonttitle=\bfseries,
        coltitle=black,
        attach boxed title to top center={
            yshift=-2mm
        },
        boxed title style={
            colback=white,
            colframe=black,
            boxrule=1.2pt,
            arc=1mm,
            left=2mm,
            right=2mm,
            top=0.5mm,
            bottom=0.5mm
        }
    ]{
    \begin{gathered}
         T(z)\mathcal{O}^{\text{q.p.}}_{h}(0)\approx \dots+\frac{\varnothing}{z^3}+ \frac{h}{z^{2}} \mathcal{O}^{\text{q.p.}}_{h}(0)+\frac{1}{z}\partial \mathcal{O}^{\text{q.p.}}_{h}(0)+\text{reg.}
    \end{gathered}
    }
\end{center}
    \end{enumerate}
\end{solution}
\paragraph{The physical meaning of the central charge.}
We consider the OPE of the stress tensor with itself. Thanks to the Laurent series previously derived, it can be explicitly computed: 
\begin{equation}
     T(z)T(0)\ket{0}=\sum_{n \in \mathbb{Z}}\frac{L_{n}}{z^{n+2}} L_{-2}\ket{0}=\frac{c/2}{z^4}\ket{0} +\sum_{m=2}^{\infty}\frac{1}{z^{4-m}}(4-m)L_{-m} \ket{0}+\sum_{n =2}^{\infty} z^{n-2} L_{-2}L_{-n}\ket{0} \\
\end{equation}
The only contributions that give extra poles come from $m=2,3$: since $L_{-2}\ket{0}=T(0)\ket{0}$, and it can be verified that $L_{-3}\ket{0}=\partial T(0)\ket{0}$, we find the OPE:
\begin{equation}
    T(z)T(0)\ket{0}=\frac{c/2}{z^4}\ket{0}+\frac{2}{z^{2}}T(0) \ket{0}+\frac{1}{z}\partial T (0) \ket{0} +\sum_{r=0}^{\infty}z^r (L_{-2}L_{-r-2}-rL_{-r-4})\ket{0} \ .
\end{equation} 
The last term contains an infinite list of Virasoro descendants of the identity computed at the origin. The dominant terms in the short-distance limit are the poles: omitting the vacuum state, the final OPE reads:
\begin{center}
    \tcboxmath[
        enhanced,
        colback=white,
        colframe=black,
        boxrule=1.2pt,
        arc=1mm,
        left=4mm,
        right=4mm,
        top=5mm,
        bottom=3mm,
        title={OPE $T \times T$},
        fonttitle=\bfseries,
        coltitle=black,
        attach boxed title to top center={
            yshift=-2mm
        },
        boxed title style={
            colback=white,
            colframe=black,
            boxrule=1.2pt,
            arc=1mm,
            left=2mm,
            right=2mm,
            top=0.5mm,
            bottom=0.5mm
        }
    ]{
    \begin{gathered}
         T(z)T(0)=\frac{c/2}{z^4}+\frac{2}{z^{2}}T(0)+\frac{1}{z}\partial T (0) +\text{reg.} 
    \end{gathered}
    }
\end{center}
As expected, the stress tensor OPE shows that it is a quasi-primary operator: the $1/z^3$ pole is missing, and there is only one extra pole at the fourth order.

Since the stress tensor is sensitive to the central charge $c$, we will use it to investigate its physical meaning. In fact, the central charge should be seen as a measure of how the 2D CFT reacts once we introduce a macroscopic scale \cite{Bloete:1986qm,Affleck:1986bv}. 

The easiest way to check this claim is to go from the plane to the cylinder employing the conformal map \eqref{eq: conf map cyl}. We already commented on the fact that the dilatation operator on the plane in radial quantization maps to the cylinder Hamiltonian under the same conformal map. Since
\begin{equation}
    D_{\rm rad}=L_0+\bar{L}_0 \,,
\end{equation}
this boils down to understanding how the Virasoro charges $L_0, \bar{L}_0$ transform. Focusing on the holomorphic sector, we can first study the transformation of the stress tensor as a proxy. 

We already know that a generic Virasoro charge acts on the stress tensor as follows:
\begin{equation}
     [L_{m}, T(z)]=z^{m+1}\partial T(z)+2(m+1)z^m T(z) +\frac{c}{12}m(m^2-1)z^{m-2}
\end{equation}
If the conformal transformation is generated by the conformal Killing vector $\varepsilon(z)=\sum_{n \in \mathbb{Z}} \varepsilon_n z^{n+1}$, then the associated charge will be $Q_{\varepsilon}=\sum_{n \in \mathbb{Z}} \varepsilon_n L_n$, and we find
\begin{equation} \label{eq: inf tra T}
    \delta_{\varepsilon} T(z)=[Q_{\varepsilon},T(z)]=\varepsilon(z)\partial T(z)+ 2 \partial \varepsilon(z)T(z)+\frac{c}{12}\partial^3 \varepsilon(z) \ .
\end{equation}
This is how the stress tensor transforms under a generic, infinitesimal conformal transformation. To move from the plane to the cylinder, we need to find the finite transformation: 
\begin{enumerate}
    \item Consider a conformal map given by $z \to z'(z)$. The first two terms in equation \eqref{eq: inf tra T} correspond to the infinitesimal action of a Virasoro charge on a primary operator, and we already know the corresponding finite transformation \eqref{eq: finite trans}:
    \begin{equation}
        \varepsilon(z)\partial T(z)+ 2 \partial \varepsilon(z)T(z) \longrightarrow \left(\frac{\partial z'}{\partial z} \right)^{-2} T(z)
    \end{equation}
    \item The third term is a novelty and encodes the fact that the stress tensor is not a primary operator, and it must transform differently. One could naively think of the third derivative of the finite transformation:
    \begin{equation} \label{eq: naive exp}
       \partial^3 \varepsilon(z) \overset{?}{\longrightarrow}\partial_{z}^3 z'(z) \ .
    \end{equation}
    However, this cannot be the correct answer! In fact, the stress tensor must be a global conformal primary, so the extra term should vanish when computed for Moebius transformations:
    \begin{equation}
        z'(z)=\frac{a z +b}{c z +d} \ ,  \quad  ad-bc=1 \ .
    \end{equation}
    Hence, we need to find a finite transformation whose infinitesimal version reduce to $\partial^3 \varepsilon(z)$, and which returns zero when evaluated for a Moebius transformation. The answer is given by the \emph{Schwarzian derivative}:
    \begin{equation}
        \lbrace f(w), w \rbrace=\frac{\partial^{3}_{w} f(w)}{\partial_{w} f(w)}-\frac{3}{2}\left(\frac{\partial^{2}_{w} f(w)}{\partial_{w} f(w)} \right)^2 \ ,
    \end{equation}
\end{enumerate}
and this tells us that the naive expectation \eqref{eq: naive exp} should be modified:
 \begin{equation}
       \partial^3 \varepsilon(z) \longrightarrow \lbrace z'(z), z \rbrace \ .
    \end{equation}
\begin{exercise}
    \textbf{Schwarzian derivative of an infinitesimal transformation}\\
    Consider an infinitesimal transformation:
    \begin{equation}
        w \to f(w)=w+\varepsilon(w) \ .
    \end{equation}
    Show that the Schwarzian derivative reduces to a third-order derivative:
    \begin{equation}
        \lbrace w+\varepsilon(w), w \rbrace= \partial_{w}^3 \varepsilon(w)+O(\varepsilon^2)  \ .
    \end{equation}
\end{exercise}
\begin{solution}
    To verify the statement, we consider:
    \begin{equation}
        \partial_{w} f(w)=1+\partial_{w} \varepsilon(w) \ , \quad \partial_{w}^2 f(w)=\partial_{w}^2 \varepsilon(w) \ , \quad \partial_{w}^3 f(w)=\partial_{w}^3 \varepsilon(w)  \ .
    \end{equation}
    The Schwarzian derivative reduces to:
    \begin{equation}
        \lbrace w+\varepsilon(w), w \rbrace=\frac{\partial_{w}^3 \varepsilon(w)}{1+\partial_{w} \varepsilon(w)}-\frac32\left(\frac{\partial_{w}^2 \varepsilon(w)}{1+\partial_{w} \varepsilon(w)} \right)^2 \ .
    \end{equation}
    Expanding the denominators using the geometric series, we can identify the leading term:
    \begin{equation}
        \lbrace w+\varepsilon(w), w \rbrace=\partial_{w}^3 \varepsilon(w)+O(\varepsilon^2) \ .
    \end{equation}
\end{solution}
In summary, a finite conformal transformation transforms the stress tensor as follows:
\begin{equation}
    T'(z')= \left(\frac{\partial z'}{\partial z} \right)^{-2} \left[T(z)-\frac{c}{12}\lbrace z'(z), z \rbrace\right] \ .
\end{equation}
We can finally move to the cylinder by specializing to the map in equation \eqref{eq: conf map cyl}, which is:\footnote{Notice that the conformal map from the plane to the cylinder is not a Moebius transformation, so the Schwarzian derivative does not vanish.}
\begin{equation}
    u(z)=z'(z)=R \log\left( \frac{z}{R} \right) \ .
\end{equation}
After evaluating the derivatives, the result is the following:
\begin{equation}\label{eq:cft-stress-cylinder}
    T_{\text{cyl.}}(u)= \frac{1}{R^2}\left[\sum_{n \in \mathbb{Z}}\frac{1}{R^{n}} \, e^{-\frac{n}{R}u} L_n-\frac{c}{24}\right] \ ,
\end{equation}
where the $L_0$ Virasoro charge acquired an anomalous term proportional to the central charge. Thus, we reached our goal: we transformed the stress tensor from the plane to the cylinder, and as a by-product we obtained the rule to transform the $L_0$ Virasoro charge. Similar considerations can be made in an exactly analogous way for the anti-holomorphic stress tensor $\bar{T}(\bar{z})$ and charge $\bar{L}_0$.

Now, we consider the dilatation and angular momentum operator on the plane:
\begin{equation}
    D_{\rm rad}=L_0+\bar{L}_0 , \qquad
    J=L_0-\bar{L}_0 .
\end{equation}
The conformal map from the plane to the cylinder transforms these generators as:
\begin{equation}
    D_{\rm cyl.}=D_{\rm rad}-\frac{c}{12} , \qquad
    J_{\rm cyl.}=J .
\end{equation}
where we assumed that $c=\bar{c}$. The cylinder Hamiltonian is obtained by restoring the dimensionful factor $1/R$:
\begin{equation}
    H_{\text{cyl.}}=\frac{1}{R} \left(L_{0}+\bar{L}_0-\frac{c}{12}\right)  \ , \qquad J_{\text{cyl.}}=L_{0}-\bar{L}_0 \ .
\end{equation}
Thanks to the conformal map going from the plane to the cylinder, we can adopt on the cylinder the same Hilbert space we constructed on the plane. If we consider the generic Virasoro descendant:
\begin{equation}
    \ket{N,\bar{N}, \bm{n}, \Bar{\bm{n}},h, \bar{h}}=L_{-n_1}\dots L_{-n_k}\bar{L}_{-\bar{n}_1}\dots \bar{L}_{-\bar{n}_\ell} \ket{h,\bar{h}} \ ,
\end{equation}
the energy and spin of this descendant state on the cylinder read:
\begin{center}
    \tcboxmath[
        enhanced,
        colback=white,
        colframe=black,
        boxrule=1.2pt,
        arc=1mm,
        left=4mm,
        right=4mm,
        top=5mm,
        bottom=3mm,
        title={Energy and spin on the cylinder},
        fonttitle=\bfseries,
        coltitle=black,
        attach boxed title to top center={
            yshift=-2mm
        },
        boxed title style={
            colback=white,
            colframe=black,
            boxrule=1.2pt,
            arc=1mm,
            left=2mm,
            right=2mm,
            top=0.5mm,
            bottom=0.5mm
        }
    ]{
    \begin{gathered}
         E=\frac{1}{R} \left(h+\bar{h}+N+\bar{N}-\frac{c}{12}\right) \ , \quad  s=h-\bar{h}+N-\bar{N} \ .
    \end{gathered}
    }
\end{center}
There are two important considerations to make:
\begin{itemize}
    \item All energy eigenvalues vanish in the limit $R\to \infty$;
    \item The identity operator acquires a non-trivial energy eigenvalue:
    \begin{equation}
        E_{\mathrm{vac.}}=-\frac{c}{12 R} \ .
    \end{equation}
    The energy of the vacuum is called \emph{Casimir energy} \cite{Bloete:1986qm,Affleck:1986bv,Cardy:2008jc}. The Casimir energy proves our initial point: $c$ is a physical parameter that determines how a 2D CFT reacts to different geometries other than the plane.
\end{itemize}
\paragraph{Boundedness of the energy spectrum and primary states.} As shown in this section, once a 2D CFT is placed on the cylinder, it is possible to build its energy spectrum by explicitly constructing the Hamiltonian operator. Since in a well-defined physical theory the energy spectrum should be bounded from below, the energy eigenvalue of a primary state can be negative, but it must always be finite. This clarifies the following aspect:
\begin{itemize}
    \item In a unitary CFT, the conformal weights of primary states are non-negative. Indeed, for a normalized primary state $|h\rangle$, using $L_n^\dagger=L_{-n}$ and $L_n|h\rangle=0$ for $n>0$, we find:
    \begin{equation}
    \|L_{-1}|h\rangle\|^2
    = \langle h|L_1L_{-1}|h\rangle
    = \langle h|[L_1,L_{-1}]|h\rangle
    = 2h \geq 0 .
    \label{eq:primary-unitarity-bound}
    \end{equation}
    Similarly, $\bar h\geq0$. The vacuum saturates both bounds,
    since $L_{-1}|0\rangle=\bar L_{-1}|0\rangle=0$. 
    \item Without unitarity,\footnote{In these notes, the most prominent example of a non-unitary 2D CFT is the Lee--Yang model.} conformal weights can be negative. Nevertheless, we still require the cylinder energy spectrum to be bounded from below. The existence of a primary state is ensured by imposing the physicality of the energy spectrum.
\end{itemize}
\begin{exercise}[label={ex:free-stress}]
    \textbf{The stress tensor of the 2D free scalar theory} \\
    The definition \eqref{eq: stress tensor def}, and the Laurent series which can be derived from that, represent a non-perturbative definition of the stress tensor operator $T(z)$, which holds true for strongly-coupled 2D CFTs, too. Nevertheless, we would like to check if such definition is compatible with the usual definition of stress tensor in QFT as the translations Noether current. 
    
    We will work in the free scalar theory, where Wick's theorem is available.
    \begin{enumerate}
        \item Consider the 2D free scalar theory:
        \begin{equation}
        S=\frac{1}{2\pi}\int \mathrm{d}^2 z \ \partial \phi  \bar{\partial} \phi \ .
        \end{equation}
        Consider an infinitesimal holomorphic translation $z \to z+\varepsilon$ and compute the Noether current $\mathcal{J}(z)$. If $J(z)=i \partial \phi(z)$, and we identify $T(z)=-\pi \mathcal{J}(z)$, verify that:
        \begin{equation}
            T(z)=\frac{1}{2}J(z)J(z) \ .
        \end{equation}
        Is $T(z)$ holomorphic? \\
        \emph{(Hint: the computation of the Noether current requires you to give a fictitious coordinate dependence to $\varepsilon$.)}
        \item The quantum stress tensor is defined via normal ordering \cite{Sugawara:1967rw,Ginsparg:1988ui,DiFrancesco:1997nk}:
        \begin{equation}
            T(z)=\frac{1}{2}:\mathrel{J(z)J(z)}: \ .
        \end{equation}
        Use Wick's theorem and the results of Exercise~\ref{ex:primary-ope} to evaluate: i) the OPE $T(z)J(0)$, and check that $J(z)$ is a primary; ii) the OPE $T(z)T(0)$, and compute the central charge $c$.
        \item We already checked that $J(z)$ is holomorphic, so it admits a Laurent expansion:
        \begin{equation}
            J(z)=\sum_{n \in \mathbb{Z}} \frac{\alpha_n}{z^{n+1}} \ .
        \end{equation}
        Use Wick's theorem and the generalized binomial theorem to show that:
        \begin{equation}
            [\alpha_m, \alpha_n]=m\, \delta_{m+n,0} \ .
        \end{equation}
        \item Express the Virasoro charges in terms of $\alpha_n$ and verify explicitly that:
        \begin{equation}
            \lim_{z \to 0}T(z)\ket{0}=L_{-2}\ket{0} \ .
        \end{equation}
        You should assume that $\alpha_0 \ket{0}=0$, which means that the vacuum state has zero momentum. Since the vacuum corresponds to no insertion at the origin, require $J(z)\lvert0\rangle$ to be regular as $z\to0$.
    \end{enumerate}
\end{exercise}
\begin{solution}
    \begin{enumerate}
        \item Under an infinitesimal holomorphic translation $z \to z+\varepsilon(z,\bar{z})$, the action transforms as follows:
        \begin{equation}
            S=\frac{1}{2\pi}\int \mathrm{d}^2 z  \ \partial \phi \bar{\partial} \phi + \varepsilon(z,\bar{z})( \partial \partial \phi \bar{\partial} \phi+ \partial \phi \bar{\partial} \partial\phi)+\partial \varepsilon(z,\bar{z})\partial \phi \bar{\partial} \phi +\bar{\partial} \varepsilon(z,\bar{z})\partial \phi \partial \phi \  .
        \end{equation}
        Integrating by part, the second term cancels the third one. We conclude that the infinitesimal variation of the action reads:
        \begin{equation}
            \delta S=- \int \mathrm{d}^2 z  \ \varepsilon \bar{\partial}\left(\frac{1}{2\pi}\partial \phi \partial \phi \right)=- \int \mathrm{d}^2 z  \ \varepsilon \bar{\partial}\mathcal{J}(z,\bar{z}) \  .
        \end{equation}
        In order to be a conserved current, the Noether current $\mathcal{J}$ must be holomorphic, and we verify that:
        \begin{equation}
            T(z)=\frac{1}{2} J(z)J(z) \ .
        \end{equation}
        \item i) Using Wick's theorem, we can reduce the $T(z)J(0)$ OPE as follows:
        \begin{equation}
            T(z)J(0)=\frac{1}{2}:\mathrel{J(z)J(z)}:J(0)=\frac{1}{2}:\mathrel{J^2(z)J(0)}:+G_{JJ}(z)\mathrel{J(z)} \ ,
        \end{equation}
        where the propagator $G_{JJ}(z)$ can be immediately read from the highest pole in the $J(z)J(0)$ OPE:
        \begin{equation}
            G_{JJ}(z)=\frac{1}{z^2} \ .
        \end{equation}
        A small manipulation shows that:
        \begin{equation}
            T(z)J(0)=\frac{1}{z^2} J(0)+\frac{1}{z} \partial J(0)+\mathrm{reg.} \ ,
        \end{equation}
        revealing the stress tensor-primary OPE found in Exercise~\ref{ex:primary-ope}: in particular, $J(z)$ is a primary of weight 1.
        
        ii) Using Wick's theorem, we can reduce the stress tensor OPE as follows:
        \begin{equation}
            T(z)T(0)=\frac{1}{4}:\mathrel{J(z)J(z)}::\mathrel{J(0)J(0)}:=\frac{1}{4}:\mathrel{J^2(z)J^2(0)}:+G_{JJ}(z):\mathrel{J(z)J(0)}:+\frac{1}{2}G_{JJ}^2(z) \ ,
        \end{equation}
        where the propagator $G_{JJ}(z)$ can be immediately read from the highest pole in the $J(z)J(0)$ OPE:
        \begin{equation}
            G_{JJ}(z)=\frac{1}{z^2} \ .
        \end{equation}
        A small manipulation shows that:
        \begin{equation}
            T(z)T(0)=\frac{1/2}{z^4}+\frac{2}{z^2}\frac12 :\mathrel{JJ}:(0)+\frac{1}{z}:\mathrel{J\partial J}:(0)+\mathrm{reg.} \ ,
        \end{equation}
        revealing the stress tensor OPE and a central charge $c=1$.
        \item We can engineer the commutator considering the products difference:
        \begin{equation}
            \mathcal{P}(z,w)=J(z)J(w)-J(w)J(z) \ .
        \end{equation}
        Using Wick's theorem and the generalized binomial theorem, this reads:
        \begin{align*}
            \mathcal{P}(z,w)&=\left.\frac{1}{(z-w)^2}\right|_{|z|>|w|}-\left.\frac{1}{(w-z)^2}\right|_{|w|>|z|}+:\mathrel{J(z)J(w)}:-:\mathrel{J(w)J(z)}: \\
            &=\sum_{\ell=0}^{\infty} (\ell+1)(w^{\ell}z^{-\ell-2}-z^{\ell}w^{-\ell-2}) \ ,
        \end{align*}
        At the same time, using the mode expansion:
        \begin{equation}
            \mathcal{P}(z,w)=\sum_{m,n \in \mathbb{Z}} [\alpha_{m},\alpha_{n}]z^{-m-1}w^{-n-1}  \ .
        \end{equation}
        Comparing the two expressions for $\mathcal{P}(z,w)$, we can extract the commutator:
        \begin{equation}
            [\alpha_m, \alpha_n]=m \delta_{m+n,0} \ .
        \end{equation}
        \item Using the Laurent expansion for the free scalar current, we can find a Laurent expansion for the stress tensor:
        \begin{equation}
            T(z)=\frac{1}{2} \sum_{m \in \mathbb{Z}}\sum_{n \in \mathbb{Z}} \frac{1}{z^{n+m+2}} :\mathrel{\alpha_{n}\alpha_{m}}:= \sum_{n \in \mathbb{Z}} \frac{1}{z^{n+2}}\left(\frac{1}{2}\sum_{k \in \mathbb{Z}} :\mathrel{\alpha_{n-k}\alpha_{k}}:\right) \ ,
        \end{equation}
        which should be compared with:
        \begin{equation}
            T(z)=\sum_{n \in \mathbb{Z}} \frac{L_n}{z^{n+2}} \ .
        \end{equation}
        Strikingly, we found a realization of the Virasoro charges in terms of the modes of the free scalar current!
        \begin{equation}
            L_n=\frac{1}{2}\sum_{k \in \mathbb{Z}} :\mathrel{\alpha_{n-k}\alpha_{k}}: \ .
        \end{equation}
        To act on the vacuum with $L_{-2}$, we need to know how the $\alpha_n$ modes act on the vacuum. The information we need is provided by the regularity condition:
        \begin{equation}
            J(z)\ket{0}=\sum_{n\in \mathbb{Z}} z^{-n-1} \alpha_n \ket{0} \ .
        \end{equation}
        If $\alpha_{n>0}$ didn't annihilate the vacuum, it would create a pole. Hence:
        \begin{equation}
            \alpha_n \ket{0}=0 \ , \quad n \geq 0 \ ,
        \end{equation}
        and the insertion of a current in the vacuum state reads:
        \begin{equation} \label{eq: currentinsertio}
            J(z)\ket{0}=\alpha_{-1}\ket{0}+O(z) \ .
        \end{equation}
        Hence, when acting with $L_{-2}$:
        \begin{equation}
            L_{-2}\ket{0}=\frac{1}{2}\sum_{k \in \mathbb{Z}} :\mathrel{\alpha_{-2-k}\alpha_{k}}:\ket{0} 
        \end{equation}
        , we realize that the only way not to annihilate the vacuum is not to have any destruction operator acting on it: this is only achieved by $k=-1$:
        \begin{equation}
            L_{-2}\ket{0}=\frac{1}{2}\alpha_{-1}^2 \ket{0} \ . 
        \end{equation}
        Using the result \eqref{eq: currentinsertio}, we can instead apply the stress tensor to the vacuum:
        \begin{equation}
            T(z)\ket{0}=\frac{1}{2}:\mathrel{J(z)J(z)}:\ket{0}=\frac{1}{2}\alpha_{-1}^2 \ket{0}+O(z) \ ,
        \end{equation}
        which in the limit $z \to 0$ recovers the desired check.
    \end{enumerate}
\end{solution}
\subsection{Correlation functions in 2D CFTs} \label{sec: correlators}
Now that we have established a rich set of tools to use in the study of 2D CFTs, we want to use these information to constrain the observables of our theories: the correlation functions between quantum fields. In particular, we will focus on the correlation functions between primary fields. 

We already know that correlation functions can be constructed by acting on the vacuum state with a set of radially ordered primaries, and then taking the scalar product with the vacuum dual state. After this procedure, the outcome is a function of the coordinates (kinematic information) and of the conformal weight (dynamical information):
\begin{equation}
    \bra{0} \times \mathcal{O}_{h_1}(z_1)\dots \mathcal{O}_{h_r}(z_r)\ket{0}=\braket{\mathcal{O}_{h_1}(z_1)\dots \mathcal{O}_{h_r}(z_r)}=f_{h_1, \dots, h_r}(z_1, \dots, z_r) \ .
\end{equation}
In this section, we will use conformal invariance to constrain these functions from a dynamical and a kinematic point of view. We will focus on the holomorphic sector, and we will include the holomorphic one when needed.
\subsubsection{Ward identities}
Conformal symmetry in 2D is generated by the Virasoro charges $L_{n}$: how do these charges constrain the correlation functions?

Let us consider a generic Virasoro charge $L_{-n}$ and insert it in the correlation function of a set of primary operators: this is equivalent to inserting a descendant of the identity operator:
\begin{equation} 
    \braket{\mathcal{O}_{h_1}(z_1)\dots \mathcal{O}_{h_r}(z_r)L_{-n}}=\braket{\mathcal{O}_{h_1}(z_1)\dots \mathcal{O}_{h_r}(z_r) \mathds{1}^{(n,n)}} \ .
\end{equation}
This is a special case of the more general scenario we already solved with equation \eqref{eq: desc prescription}. The answer is:
\begin{equation} \label{eq: gen ward ide}
    \braket{\mathcal{O}_{h_1}(z_1)\dots \mathcal{O}_{h_r}(z_r)L_{-n}}=\mathcal{L}_{-n}\braket{\mathcal{O}_{h_1}(z_1)\dots \mathcal{O}_{h_r}(z_r)} \ .
\end{equation}
We can produce a similar relation for the Virasoro charges $L_{n}$:
\begin{equation}
    \braket{L_n\mathcal{O}_{h_1}(z_1)\dots \mathcal{O}_{h_r}(z_r)}=\mathcal{L}_{n}\braket{\mathcal{O}_{h_1}(z_1)\dots \mathcal{O}_{h_r}(z_r)} \ .
\end{equation}
These are the most general Virasoro \emph{Ward identities}. Ward identities are differential constraints that encode how a symmetry acts at the level of correlation functions. The Ward identities we derived do not set a tight constraint, since we do not know a priori how to compute their left-hand sides. However, we can restrict to the global conformal algebra generated by $L_{-1}, L_{0}, L_{1}$: in this case we know that the vacuum is always annihilated, hence we derive powerful differential equations \cite{Belavin:1984vu,DiFrancesco:1997nk,Ribault:2016sla,Alday:CFTlectures, Tong:2009np}:
\begin{align*}
    \mathcal{L}_{-1}\braket{\mathcal{O}_{h_1}(z_1)\dots \mathcal{O}_{h_r}(z_r)}&= -\sum_{i=1}^{r} \partial_{z_i}\braket{\mathcal{O}_{h_1}(z_1)\dots \mathcal{O}_{h_r}(z_r)}=0 \\
    \mathcal{L}_{0}\braket{\mathcal{O}_{h_1}(z_1)\dots \mathcal{O}_{h_r}(z_r)}&= -\sum_{i=1}^{r} \left(h_i+z_i\partial_{z_i}\right)\braket{\mathcal{O}_{h_1}(z_1)\dots \mathcal{O}_{h_r}(z_r)}=0 \\
    \mathcal{L}_{1}\braket{\mathcal{O}_{h_1}(z_1)\dots \mathcal{O}_{h_r}(z_r)}&= \sum_{i=1}^{r} \left(2h_i z_i+z_i^{2}\partial_{z_i}\right)\braket{\mathcal{O}_{h_1}(z_1)\dots \mathcal{O}_{h_r}(z_r)}=0
\end{align*}
\subsubsection{One-point and two-point functions}
The Ward identities can be immediately put to use by setting up systems of differential equations whose solutions return low-points correlators. 

We consider the one-point function of a primary operator:
\begin{equation}
    \langle \mathcal{O}_{h}(z) \rangle=f_{h}(z) \ .
\end{equation}
There are only two independent Ward identities: the one encoding translation invariance, and the one encoding scale invariance. The system can be reduced to:
\begin{equation}
     \partial f_{h}(z)=0 \ , \quad 
     h \, f_{h}(z)=0  \ .
\end{equation}
Translation invariance requires the one-point function to be a constant; scale invariance requires the one-point function to be equal to zero, unless $h=0$. In a completely analogous way, it is possible to derive the same conclusion for the anti-holomorphic sector, in which case the condition is $\bar{h}=0$. Hence, all one-point functions are set to zero, apart from the one-point function of the identity, which is set to 1:
\begin{center}
    \tcboxmath[
        enhanced,
        colback=white,
        colframe=black,
        boxrule=1.2pt,
        arc=1mm,
        left=4mm,
        right=4mm,
        top=5mm,
        bottom=3mm,
        title={One-point functions},
        fonttitle=\bfseries,
        coltitle=black,
        attach boxed title to top center={
            yshift=-2mm
        },
        boxed title style={
            colback=white,
            colframe=black,
            boxrule=1.2pt,
            arc=1mm,
            left=2mm,
            right=2mm,
            top=0.5mm,
            bottom=0.5mm
        }
    ]{
    \begin{gathered}
          \langle \mathcal{O}_{h, \bar{h}}(z) \rangle=0  \quad\mathrm{if }\quad \mathcal{O}_{h, \bar{h}} \neq \mathds{1} \ , \qquad \langle \mathds{1} \rangle = 1 \ . 
    \end{gathered}
    }
\end{center}
This result holds on the plane, but it can be modified when we apply a conformal map sending the plane to different geometries, e.g. the cylinder. 

Now, we can consider two-point functions of primary operators:
\begin{equation}
    \langle\mathcal{O}_{h_1}(z_1)\mathcal{O}_{h_2}(z_2)\rangle=f_{h_1, h_2}(z_1, z_2) \ .
\end{equation}
The Ward identities set up a more complicated differential system:
\begin{align*}
    \partial_{1}f_{h_1, h_2}(z_1, z_2)+\partial_{2}f_{h_1, h_2}(z_1, z_2)&=0 \\[6pt]
\left(h_1+h_2+z_1\partial_{1}+z_2\partial_{2}\right)f_{h_1, h_2}(z_1, z_2)&=0 \\[6pt]
    \left(2h_1 z_1+2h_2 z_2+z_1^{2}\partial_{1}+z_2^{2}\partial_{2}\right)f_{h_1, h_2}(z_1, z_2)&=0 \ .
\end{align*}
In this case all equations are independent, and their solution reads:
\begin{equation}
    \langle\mathcal{O}_{h_1}(z_1)\mathcal{O}_{h_2}(z_2)\rangle=\frac{C_{12} \delta_{h_1, h_2}}{(z_1-z_2)^{h_1+h_2}} \ ,
\end{equation}
where $C_{12}$ is an overall constant unfixed by symmetries. Including the anti-holomorphic part of the two-point function, it reads:
\begin{equation}
    \langle\mathcal{O}_{h_1, \bar{h}_1}(z_1, \bar{z}_1)\mathcal{O}_{h_2, \bar{h}_2}(z_2, \bar{z}_2)\rangle=\frac{C_{12} \delta_{h_1, h_2}\delta_{\bar{h}_1, \bar{h}_2}}{(z_1-z_2)^{h_1+h_2}(\bar{z}_1-\bar{z}_2)^{\bar{h}_1+\bar{h}_2}} \ .
\end{equation}

From the point of view of the state-operator correspondence, two-point functions of primary operators define all the scalar products between primary states. In particular, given two generic primary states $\ket{h_1}, \ket{h_2}$, the prescription \eqref{eq: dual stateop} leads to:
\begin{equation}
    \braket{h_1 | h_2}= \lim_{z_1\to \infty}\lim_{z_2\to 0} z_1^{2h_1} \bra{0}\mathcal{O}_{h_1}(z_1) \times \mathcal{O}_{h_2}(z_2) \ket{0}=\lim_{z_1\to \infty}\lim_{z_2\to 0} z_1^{2h_1} \langle\mathcal{O}_{h_1}(z_1)\mathcal{O}_{h_2}(z_2)\rangle \ .
\end{equation}
If we consider the solution of the Ward identities differential system, we derive the physical meaning of $C_{12}$ as the matrix underlying the Hilbert space scalar product:
\begin{equation} \label{eq: scalar prod. matrix}
    \braket{h_1 | h_2}=C_{12} \delta_{h_1, h_2} \ .
\end{equation}
In summary, the scalar product matrix is diagonal in the conformal weights and the entries are given by the $C_{12} \delta_{h_1, h_2}$ coefficients. We have the freedom to choose our favourite normalizations for the Hilbert space states, and our choice will be:
\begin{equation} \label{eq: normalization 2pt}
    \braket{h_1 | h_2}=\delta_{h_1, h_2} \ ,
\end{equation}
leading to:
\begin{center}
    \tcboxmath[
        enhanced,
        colback=white,
        colframe=black,
        boxrule=1.2pt,
        arc=1mm,
        left=4mm,
        right=4mm,
        top=5mm,
        bottom=3mm,
        title={Two-point functions},
        fonttitle=\bfseries,
        coltitle=black,
        attach boxed title to top center={
            yshift=-2mm
        },
        boxed title style={
            colback=white,
            colframe=black,
            boxrule=1.2pt,
            arc=1mm,
            left=2mm,
            right=2mm,
            top=0.5mm,
            bottom=0.5mm
        }
    ]{
    \begin{gathered}
          \langle\mathcal{O}_{h_1}(z_1)\mathcal{O}_{h_2}(z_2)\rangle=\frac{\delta_{h_1, h_2}}{(z_1-z_2)^{h_1+h_2}} \ .
    \end{gathered}
    }
\end{center}
From this point onwards, the normalization of primary states (and, consequently, primary operators) will be fixed. 
\paragraph{Two-point functions and OPE.} It is possible to look at two-point functions through the lens of OPE. In particular, recalling the explicit expansion, to which we applied a translation and where we made explicit the role of the vacuum state:
\begin{equation}
    \mathcal{O}_{h_a}(z)\mathcal{O}_{h_b}(w)\ket{0} =\frac{1}{(z-w)^{h_a+h_b}}\sum_{c} \sum_{N=0}^{\infty} (z-w)^{h_c+N} \sum_{\bm{n}}^{N \text{ fixed}} \mathcal{C}_{ab}^{c}(N, \bm{n}) \,  \,\mathcal{O}_{h_c}^{(N, \bm{n})}(w)\ket{0} \ .
\end{equation}
Taking the scalar product with a dual vacuum state, we can build the two-point function:
\begin{align*}
    \bra{0}\mathcal{O}_{h_a}(z)\mathcal{O}_{h_b}(w)\ket{0} &=\braket{\mathcal{O}_{h_a}(z)\mathcal{O}_{h_b}(w)}\\&=\frac{1}{(z-w)^{h_a+h_b}}\sum_{c} \sum_{N=0}^{\infty} (z-w)^{h_c+N} \sum_{\bm{n}}^{N \text{ fixed}} \mathcal{C}_{ab}^{c}(N, \bm{n}) \,  \bra{0}\mathcal{O}_{h_c}^{(N, \bm{n})}(w)\ket{0} \ .
\end{align*}
Using the results previously found for the one-point functions, we obtain:
\begin{equation}
    \braket{\mathcal{O}_{h_a}(z)\mathcal{O}_{h_b}(w)}=\frac{\mathcal{C}_{ab}^{\mathds{1}}(0,0) }{(z-w)^{h_{a}+h_{b}}}=\frac{\delta_{h_a,h_b}}{(z-w)^{h_{a}+h_{b}}} \ ,
\end{equation}
where we identified the OPE coefficient with the normalization previously chosen.
\paragraph{Degenerate primaries.} It is worth noticing that, for a given 2D CFT, more than one primary might exist with the same conformal weight $h$. The scalar product matrix  introduced in \eqref{eq: scalar prod. matrix} is block diagonal in the conformal weights, and taking degeneracy into account leads to the following normalization: 
\begin{equation} 
    \braket{h_1, I | h_2, J}=\delta_{I,J}\delta_{h_1, h_2} \ ,
\end{equation}
where the indices $I,J$ indicate a different primary. 
\begin{exercise}
    \textbf{The central charge $c$ is a dynamical parameter} \\
    We have just learned that the two-point function constants $C_{12}$ are not dynamical parameters, since they can easily be absorbed as normalization constants. We want to understand if the central charge $c$ can or cannot be treated analogously.
    \begin{enumerate}
    \item Using the stress tensor OPE, compute the two-point function $\langle T(z) T(0) \rangle$.
    \item Is it possible to set $c=1$ by redefining $T(z)$? \\
    \emph{(Hint: consider how the redefinition of $T(z)$ affects its Laurent expansion).}
    \end{enumerate}
\end{exercise}
\begin{solution}
    \begin{enumerate}
    \item The stress tensor OPE reads:
    \begin{equation}
        T(z)T(0)\ket{0}=\frac{c/2}{z^4}\ket{0}+\frac{2}{z^2}T(0)\ket{0}+\frac{1}{z}\partial T(0)\ket{0}+(\mathrm{reg.})\ket{0} \ ,
    \end{equation}
    where we wrote explicitly the vacuum state $\ket{0}$. Taking the scalar product with a dual vacuum state, we can build the two-point function:
    \begin{equation}
      \langle T(z)T(0) \rangle= \bra{0} T(z)T(0)\ket{0}=\frac{c/2}{z^4}+\frac{2}{z^2}\bra{0}T(0)\ket{0}+\frac{1}{z}\bra{0}\partial T(0)\ket{0}+\bra{0}(\mathrm{reg.})\ket{0} \ ,
    \end{equation}
    but all the matrix elements vanish identically, leaving:
    \begin{equation}
         \langle T(z)T(0) \rangle=\frac{c/2}{z^4} \ .
    \end{equation}
    \item Naively one could think to adopt a similar reasoning as for primary operators, redefining $T \to \tilde{T}=\frac{1}{\sqrt{c}}T$ and obtaining:
    \begin{equation}
         \langle \tilde{T}(z)\tilde{T}(0) \rangle=\frac{1/2}{z^4} \ .
    \end{equation}
    However, for consistency this entails:
    \begin{equation}
        T \to \tilde{T}=\frac{1}{\sqrt{c}}T  \ , \qquad L_{n} \to \tilde{L}_n=\frac{1}{\sqrt{c}} L_{n} \ .
    \end{equation}
    This redefines the commutators of the Virasoro algebra:
    \begin{equation}
        [\tilde{L}_m, \tilde{L}_n]=\frac{(m-n)}{\sqrt{c}}\tilde{L}_{m+n}+\frac{1}{12}m(m^2-1)\delta_{m+n,0} \ .
    \end{equation}
    We conclude that it is not possible to absorb the central charge into a normalization: when trying to do that, the parameter will pop up somewhere else. Hence, we conclude that $c$ is dynamical.
    \end{enumerate}
\end{solution}
\subsubsection{Three-point functions}
The next step is to consider three-point functions of primary operators, defined as:
\begin{equation}
    \langle \mathcal{O}_{h_1}(z_1)\mathcal{O}_{h_2}(z_2)\mathcal{O}_{h_3}(z_3) \rangle=f_{h_1, h_2, h_3}(z_1, z_2, z_3)  \ .
\end{equation}

The strategy is the same: the Ward identities provide us with a differential system, and we need to solve it. The equations are:
\begin{align*}
    (\partial_{1}+\partial_{2}+\partial_{3})f_{h_1, h_2, h_3}(z_1, z_2, z_3)&=0 \\[6pt]
\left(h_1+h_2+h_3+z_1\partial_{1}+z_2\partial_{2}+z_3\partial_{3}\right)f_{h_1, h_2, h_3}(z_1, z_2, z_3)&=0 \\[6pt]
    \left(2h_1 z_1+2h_2 z_2+2h_3 z_3+z_1^{2}\partial_{1}+z_2^{2}\partial_{2}++z_3^{2}\partial_{3}\right)f_{h_1, h_2, h_3}(z_1, z_2, z_3)&=0 \ .
\end{align*}
The solution is given by the following expression:
\begin{center}
    \tcboxmath[
        enhanced,
        colback=white,
        colframe=black,
        boxrule=1.2pt,
        arc=1mm,
        left=4mm,
        right=4mm,
        top=5mm,
        bottom=3mm,
        title={Three-point functions},
        fonttitle=\bfseries,
        coltitle=black,
        attach boxed title to top center={
            yshift=-2mm
        },
        boxed title style={
            colback=white,
            colframe=black,
            boxrule=1.2pt,
            arc=1mm,
            left=2mm,
            right=2mm,
            top=0.5mm,
            bottom=0.5mm
        }
    ]{
    \begin{gathered}\label{eq: 3ptfunction}
        \langle \mathcal{O}_{h_1}(z_1)\mathcal{O}_{h_2}(z_2)\mathcal{O}_{h_3}(z_3) \rangle=\frac{C_{123}}{(z_1-z_2)^{h_{123}}(z_2-z_3)^{h_{231}}(z_1-z_3)^{h_{312}}} \ ,
    \end{gathered}
    }
\end{center}
where we defined $h_{ijk}=h_i+h_j-h_k$. The anti-holomorphic part of the expression can be derived following the same procedure. The kinematic structure of three-point functions is fully fixed up to an overall constant: since the normalization for the primary fields was already chosen, this constant is not redundant, but it encodes \emph{dynamical} information that depends on the specific 2D CFT we are looking at.
\begin{exercise} \textbf{Stress tensor Ward identity} \\
 Derive a new Ward identity involving the stress tensor and compute the three-point function:
    \begin{equation}
        \langle \mathcal{O}_{h_1}(z_1)\mathcal{O}_{h_2}(z_2)T(z_3) \rangle \ ,
    \end{equation}
    where $\mathcal{O}_{h_1}$ and $\mathcal{O}_{h_2}$ are primary operators. 
\end{exercise}
\begin{solution}
     If we consider the general Ward identity \eqref{eq: gen ward ide} with $n=2$, then we can use the definition of stress tensor and the prescription \eqref{eq: desc prescription} to derive:
    \begin{equation} \label{eq: T wid}
        \braket{\mathcal{O}_{h_1}(z_1)\dots \mathcal{O}_{h_r}(z_r)T(0)}=\sum_{i=1}^{r} \left[\frac{h_i}{z_i^2}-\frac{1}{z_i}\partial_{z_i}\right]\braket{\mathcal{O}_{h_1}(z_1)\dots \mathcal{O}_{h_r}(z_r)} \ .
    \end{equation}
    
    Applying this formula in the case of a two point function, we obtain:
    \begin{equation}
        \langle \mathcal{O}_{h_1}(z_1)\mathcal{O}_{h_2}(z_2)T(0) \rangle=\frac{\delta_{h_1, h_2}}{(z_1-z_2)^{h_1+h_2-1}} \left( \frac{h_2 z_1-h_1 z_2}{z_1^2 z_2^2} \right) \ .
    \end{equation}
    Applying a translation, we can implement a coordinate dependence for the stress tensor:
    \begin{equation}
        \langle \mathcal{O}_{h_1}(w_1)\mathcal{O}_{h_2}(w_2)T(w_3) \rangle=\frac{\delta_{h_1, h_2}}{(w_1-w_2)^{h_1+h_2-1}} \left[ \frac{h_2 (w_1-w_3)-h_1 (w_2-w_3)}{(w_1-w_3)^2 (w_2-w_3)^2} \right] \ .
    \end{equation}
\end{solution}

\paragraph{Three-point functions and OPE.} Another way to look at three-point function is through the state-operator correspondence. In particular, we can consider a state $\ket{h_3}$ and a dual state $\bra{h_1}$: before taking the scalar product, we consider acting on $\ket{h_3}$ with a primary $\mathcal{O}_{h_2}$. The result is:
\begin{align}
    \braket{h_1 | \mathcal{O}_{h_2}(z_2)|h_3}&= \lim_{z_1\to \infty}\lim_{z_3\to 0} z_1^{2h_1} \bra{0}\mathcal{O}_{h_1}(z_1) \times \mathcal{O}_{h_2}(z_2) \mathcal{O}_{h_3}(z_3)\ket{0} \nonumber\\
    &=\lim_{z_1\to \infty}\lim_{z_3\to 0} z_1^{2h_1}  \langle \mathcal{O}_{h_1}(z_1)\mathcal{O}_{h_2}(z_2)\mathcal{O}_{h_3}(z_3) \rangle  \ . \label{eq: compthreept}
\end{align}
Substituting the explicit expression of the three-point function, we obtain the following result:
\begin{equation} \label{eq: 3pt res 1}
    \braket{h_1 | \mathcal{O}_{h_2}(z_2)|h_3}=\frac{C_{123}}{z_{2}^{h_{231}}} \ .
\end{equation}
However, this was only one possible way to compute the left-hand side of the equation \eqref{eq: compthreept}. In fact, we could have put to use the OPE \eqref{eq: OPE mome} between the $\mathcal{O}_{h_2}$ and $\mathcal{O}_{h_3}$ primaries: 
\begin{equation}
    \mathcal{O}_{h_2}(z_2)\ket{h_3} =\frac{1}{z_2^{h_2+h_3}}\sum_{c} \sum_{N=0}^{\infty} z_2^{h_c+N} \sum_{\bm{n}}^{N \text{ fixed}} \mathcal{C}_{23}^{c}(N, \bm{n}) \,  \ket{N, \bm{n}, h_{c}} \ .
\end{equation}
Closing the scalar product, we end up with its OPE decomposition:
\begin{equation}
    \bra{h_1}\mathcal{O}_{h_2}(z_2)\ket{h_3} =\frac{1}{z_2^{h_{231}}}\sum_{c} \sum_{N=0}^{\infty} z_2^{h_c-h_1+N} \sum_{\bm{n}}^{N \text{ fixed}} \mathcal{C}_{23}^{c}(N, \bm{n}) \,  \braket{h_1|N, \bm{n}, h_{c}} \ ,
\end{equation}
but the matrix element greatly simplifies, since every descendant is orthogonal to every primary state:
\begin{equation}
    \braket{h_1|N, \bm{n}, h_{c}}=\delta_{N,0} \braket{h_1| h_{c}}=\delta_{N,0} \delta_{h_1,h_c} \ ,
\end{equation}
where we made use of our normalization \eqref{eq: normalization 2pt}. This is a significant simplification! In particular:
\begin{equation} \label{eq: 3pt res 2}
    \bra{h_1}\mathcal{O}_{h_2}(z_2)\ket{h_3} =\frac{\mathcal{C}_{23}^{1}(0,0)}{z_2^{h_{231}}} \ .
\end{equation}
But now we have two expressions \eqref{eq: 3pt res 1} and \eqref{eq: 3pt res 2} for the same object, and by comparing the two we fix a whole class of OPE coefficients!
\begin{equation}
    \mathcal{C}_{23}^{1}(0,0)=C_{123} \ ,
\end{equation}
and this allows us to refine our general expression for the OPE between primaries:
\begin{equation}
    \mathcal{O}_{h_a}(z)\mathcal{O}_{h_b}(0) = \sum_{c} \frac{1}{z^{h_{abc}}}\left[   C_{abc}   \,\mathcal{O}_{h_c}(0)+ \sum_{N=1}^{\infty} z^{N} \sum_{\bm{n}}^{N \text{ fixed}} \mathcal{C}_{ab}^{c}(N, \bm{n}) \,  \,\mathcal{O}_{h_c}^{(N, \bm{n})}(0)\right] \ .
\end{equation}
The formula \eqref{eq: 3pt res 2} has a nice physical interpretation. We already know that the one-point function in the vacuum state of a generic primary is zero. However, we can always generate a new state $\ket{\tilde{h}}$ and use it to compute our correlators: in this case, a generic primary acquires a one-point function:
    \begin{equation}
        \langle \mathcal{O}_{h}(z) \rangle_{\tilde{h}}=\langle \tilde{h} | \mathcal{O}_{h}(z) | \tilde{h}  \rangle=\frac{C_{\tilde{h} \tilde{h} h}}{z^{h}} \ .
    \end{equation}
    The one-point function is not a constant anymore, since by placing an operator at the origin and at infinity we explicitly broke conformal invariance.
\begin{exercise}[label={ex:ope-descendant-coefficients}]
    \textbf{The OPE coefficients of low-level descendants}
    \begin{enumerate} 
        \item Following the same strategy adopted to fix primary OPE coefficients, derive the following equation, which allows us to fix, in principle, any OPE coefficient:
        \begin{equation*}
   C_{123} \, \left[\mathcal{L}_{m_1}\dots \mathcal{L}_{m_k}z_{2}^{-h_{231}}\right]_{z_2=1}=\sum_{\bm{n}}^{M} \mathcal{C}_{23}^{1}(M, \bm{n}) \,  \braket{M, \bm{m}, h_1|M, \bm{n}, h_{1}} \ .
    \end{equation*}
        \item Solve the equation for level-1 descendants.
    \end{enumerate}
\end{exercise}
\begin{solution}
    \begin{enumerate}
        \item Our starting point is once again the OPE:
        \begin{equation}
    \mathcal{O}_{h_2}(z_2)\ket{h_3} =\frac{1}{z_2^{h_2+h_3}}\sum_{c} \sum_{N=0}^{\infty} z_2^{h_c+N} \sum_{\bm{n}}^{N \text{ fixed}} \mathcal{C}_{23}^{c}(N, \bm{n}) \,  \ket{N, \bm{n}, h_{c}} \ ,
\end{equation} 
but this time we will not take the scalar product with a primary state, but with a generic descendant state:
\begin{equation}
    \braket{M, \bm{m}, h_1|\mathcal{O}_{h_2}(z_2)|h_3}=\frac{1}{z_2^{h_2+h_3}}\sum_{c} \sum_{N=0}^{\infty} z_2^{h_c+N} \sum_{\bm{n}}^{N \text{ fixed}} \mathcal{C}_{23}^{c}(N, \bm{n}) \,  \braket{M, \bm{m}, h_1|N, \bm{n}, h_{c}} \ .
\end{equation}
In general, the computation of the matrix element is complicated: however, we already know that descendant states at different levels are orthogonal; moreover, states belonging to different Verma modules are bound to be orthogonal. Then the OPE reduces to:
\begin{equation}
    \braket{M, \bm{m}, h_1|\mathcal{O}_{h_2}(z_2)|h_3}=\frac{1}{z_2^{h_{231}-M}}  \sum_{\bm{n}}^{M} \mathcal{C}_{23}^{1}(M, \bm{n}) \,  \braket{M, \bm{m}, h_1|M, \bm{n}, h_{1}} \ .
\end{equation}
At the same time, the prescription \eqref{eq: desc prescription} provides an alternative way to compute the scalar product. We start from:
\begin{equation}
    \langle M, \bm{m}, h_1| \mathcal{O}_{h_2}(z_2)\mathcal{O}_{h_3}(z_3) \rangle=\lim_{z_1\to \infty} z_1^{2h_1}\mathcal{L}_{m_1}\dots \mathcal{L}_{m_k}\langle \mathcal{O}_{h_1}(z_1)\mathcal{O}_{h_2}(z_2)\mathcal{O}_{h_3}(z_3) \rangle \ ,
\end{equation}
and then we take the limits required by the state-operator correspondence:
\begin{equation}
    \braket{M, \bm{m}, h_1|\mathcal{O}_{h_2}(z_2)|h_3}= \lim_{z_1 \to \infty} \lim_{z_3 \to 0} z_1^{2h_1}\mathcal{L}_{m_1}\dots \mathcal{L}_{m_k}\langle \mathcal{O}_{h_1}(z_1)\mathcal{O}_{h_2}(z_2)\mathcal{O}_{h_3}(z_3) \rangle \ .
\end{equation}
The equation looks as follows:
\begin{equation}
\begin{aligned}
    &\lim_{z_1 \to \infty} \lim_{z_3 \to 0} z_1^{2h_1}\mathcal{L}_{m_1}\dots \mathcal{L}_{m_k}\frac{C_{123}}{z_{12}^{h_{123}}z_{23}^{h_{231}}z_{13}^{h_{312}}}\\
    &\quad=\frac{1}{z_2^{h_{231}-M}}\sum_{\bm{n}}^{M} \mathcal{C}_{23}^{1}(M, \bm{n}) \,  \braket{M, \bm{m}, h_1|M, \bm{n}, h_{1}} \ .
\end{aligned}
\end{equation}
It should be noticed that in the $z_{3} \to 0$ limit, the differential operators $\mathcal{L}_{m_i}$ are regular and they vanish; at the same time, they do not act on the $z_1$ coordinate. We can commute the limits with the differential operators and simplify further; moreover, we can set $z_2=1$ to get to the final result:
\begin{equation} \label{eq: gen ope coeff}
   C_{123} \, \left[\mathcal{L}_{m_1}\dots \mathcal{L}_{m_k}z_{2}^{-h_{231}}\right]_{z_2=1}=\sum_{\bm{n}}^{M} \mathcal{C}_{23}^{1}(M, \bm{n}) \,  \braket{M, \bm{m}, h_1|M, \bm{n}, h_{1}} \ .
\end{equation}
\item If we select the level $M=1$, the equation reduces to:
\begin{equation}
     C_{123} \, \left[\mathcal{L}_{1}z_{2}^{-h_{231}}\right]_{z_2=1}=\mathcal{C}_{23}^{1}(1,1) \,  \braket{1, 1, h_1|1, 1, h_{1}} \ .
\end{equation}
The matrix element can be computed: 
\begin{equation}
    \braket{1, 1, h_1|1, 1, h_{1}}=\bra{h_1}L_1 L_{-1}\ket{h_1}=2h_{1} \ ,
\end{equation}
while the action of the differential operator reads:
\begin{equation}
   \left[\mathcal{L}_{1}z_{2}^{-h_{231}}\right]_{z_2=1}=h_1+h_2-h_3 \ .
\end{equation}
Putting everything together, we get to the result:
\begin{equation}
    \mathcal{C}_{23}^{1}(1,1)=\left(\frac{h_1+h_2-h_3}{2 h_1}\right) C_{123} \ .
\end{equation}
    \end{enumerate}
\end{solution}
In general, it is complicated to extract high-level OPE coefficients. Nevertheless, the Virasoro Ward identities imply that all descendant coefficients in a fixed conformal family are proportional to the primary three-point coefficient. After quotienting by possible null states, the remaining proportionality coefficients are fixed entirely by conformal symmetry. We can see that the coefficients $\mathcal{C}_{23}^{1}(N, \bm{n})$ will be proportional to the three-point function constant $C_{123}$: thus, we can simply set:
\begin{equation}
    \mathcal{C}_{23}^{1}(N, \bm{n})=C_{123}^{\vphantom{1}} \, \beta_{23}^{1}(N, \bm{n}) \ , 
\end{equation}
where the coefficients $\beta_{23}^{1}(N, \bm{n})$ do not contain dynamical information, but they are fully fixed via conformal invariance.

In conclusion, the OPE between primaries can be further refined introducing the new $\beta$ factors:
\begin{center}
    \tcboxmath[
        enhanced,
        colback=white,
        colframe=black,
        boxrule=1.2pt,
        arc=1mm,
        left=4mm,
        right=4mm,
        top=5mm,
        bottom=3mm,
        title={Primaries OPE},
        fonttitle=\bfseries,
        coltitle=black,
        attach boxed title to top center={
            yshift=-2mm
        },
        boxed title style={
            colback=white,
            colframe=black,
            boxrule=1.2pt,
            arc=1mm,
            left=2mm,
            right=2mm,
            top=0.5mm,
            bottom=0.5mm
        }
    ]{
    \begin{gathered}
         \mathcal{O}_{h_a}(z)\mathcal{O}_{h_b}(0) = \sum_{c}\frac{1}{z^{h_{abc}}}C_{abc}\left[\mathcal{O}_{h_c}(0)+ \sum_{N=1}^{\infty} z^{N} \sum_{\bm{n}}^{N \text{ fixed}}  \beta_{ab}^{c}(N, \bm{n}) \,  \,\mathcal{O}_{h_c}^{(N, \bm{n})}(0)\right] \ ,
    \end{gathered}
    }
\end{center}
but now the dynamical information has been completely factorized and the terms inside the square brackets are fully fixed by conformal invariance! For later convenience, we will repackage everything into a single object:
\begin{equation}
    \Psi_{ab}^{c}(z|0) \equiv \mathcal{O}_{h_c}(0)+ \sum_{N=1}^{\infty} z^{N} \sum_{\bm{n}}^{N \text{ fixed}}  \beta_{ab}^{c}(N, \bm{n}) \,  \,\mathcal{O}_{h_c}^{(N, \bm{n})}(0)  \ ,
\end{equation}
and we reach the final stage for our OPE:
\begin{equation} \label{eq: Psi OPE}
    \mathcal{O}_{h_a}(z)\mathcal{O}_{h_b}(0) = \sum_{c}\frac{1}{z^{h_{abc}}}C_{abc}^{\vphantom{c}}\Psi_{ab}^{c}(z|0) \ .
\end{equation}
\subsubsection{Four-point functions} \label{sec: 4pt function}
The last correlation functions we will consider are four-point functions. These are the lowest-point functions whose kinematic structure is not completely fixed by Ward identities. However, global conformal transformations can still be used to highly constrain it

We consider the four-point function of primary operators:
\begin{equation} \label{eq: four point }
    \langle \mathcal{O}_{h_1}(z_1)\mathcal{O}_{h_2}(z_2)\mathcal{O}_{h_3}(z_3)\mathcal{O}_{h_4}(z_4) \rangle=f_{h_{1},h_{2},h_{3},h_{4}}(z_1, z_2, z_3, z_4) \ .
\end{equation}
The application of the Ward identities becomes very involved at this stage, so we can employ a different technique. We can consider a Moebius transformation sending $z_1\to w$, $z_2\to 1$, and $z_4 \to 0$, with $w \to \infty$ :
\begin{equation}
    z \to \frac{a z +b}{c z +d} \ , \quad ad-bc=1 \ . 
\end{equation}
It is a matter of a few algebraic step to determine four coefficients that reproduce this transformation (only three are independent):
\begin{align}
    a=\sqrt{\frac{z_{12}}{z_{14}z_{24}}} \ , \quad b=-z_4\sqrt{\frac{z_{12}}{z_{14}z_{24}}} \ , \quad c=-\sqrt{\frac{z_{24}}{z_{14}z_{12}}} \ , \quad d=z_1\sqrt{\frac{z_{24}}{z_{14}z_{12}}} \ .  \label{eq: paramter 4pt}
\end{align}
Under this transformation, $z_3$ is sent to:
\begin{equation} \label{eq: inv ratio}
    z_3 \to \eta \equiv \frac{z_{12}z_{34}}{z_{13}z_{24}}   \ .
\end{equation}
The cross-ratio $\eta$ is special: it is invariant under any global conformal transformation, and it cannot be further constrained by global conformal invariance.

In conclusion, under a finite global conformal transformation four-point functions can be reduced to functions of the conformally invariant cross-ratio $\eta$:
\begin{equation} \label{eq: 4pt trans}
    \lim_{w \to \infty } w^{2h_{1}} \langle \mathcal{O}'_{h_1}(w)\mathcal{O}'_{h_2}(1)\mathcal{O}'_{h_3}(\eta)\mathcal{O}'_{h_4}(0) \rangle \equiv G^{12}_{34}(\eta) \ .
\end{equation}
Now we want to write the function $G^{12}_{34}(\eta)$ in terms of the original four-point function \eqref{eq: four point }. To do this, we need to employ the transformation formula for primary operators under finite conformal transformations \eqref{eq: finite trans}, which for a Moebius transformation reads:
\begin{equation}
    z'(z)=\frac{a z+b}{c z +d} \ , \quad \mathcal{O}'_{h}(z'(z))=(c z+d)^{2h} \mathcal{O}_{h}(z) \ .
\end{equation}
Now we can transform the function back to the original coordinates:
\begin{multline} \label{eq: 4pt2}
     \lim_{w \to \infty } w^{2h_{1}} \langle \mathcal{O}'_{h_1}(w)\mathcal{O}'_{h_2}(1)\mathcal{O}'_{h_3}(\eta)\mathcal{O}'_{h_4}(0) \rangle\\=(a z_1 +b)^{2h_{1}} (c z_2 +d)^{2h_2} (c z_3 +d)^{2h_3} (c z_4 +d)^{2h_4} \langle \mathcal{O}_{h_1}(z_1)\mathcal{O}_{h_2}(z_2)\mathcal{O}_{h_3}(z_3)\mathcal{O}_{h_4}(z_4) \rangle   \ .
\end{multline}
By comparing the equations \eqref{eq: 4pt trans} and \eqref{eq: 4pt2} and substituting the parameters \eqref{eq: paramter 4pt}, we can reconstruct the portion of the four-point function's structure fixed by global conformal invariance:
\begin{center}
    \tcboxmath[
        enhanced,
        colback=white,
        colframe=black,
        boxrule=1.2pt,
        arc=1mm,
        left=4mm,
        right=4mm,
        top=5mm,
        bottom=3mm,
        title={Four-point functions},
        fonttitle=\bfseries,
        coltitle=black,
        attach boxed title to top center={
            yshift=-2mm
        },
        boxed title style={
            colback=white,
            colframe=black,
            boxrule=1.2pt,
            arc=1mm,
            left=2mm,
            right=2mm,
            top=0.5mm,
            bottom=0.5mm
        }
    ]{
    \begin{gathered}
        \langle \mathcal{O}_{h_1}(z_1)\mathcal{O}_{h_2}(z_2)\mathcal{O}_{h_3}(z_3)\mathcal{O}_{h_4}(z_4) \rangle=\frac{1}{z_{12}^{h_1+h_2} z_{34}^{h_3+h_4}}
\left(\frac{z_{24}}{z_{14}}\right)^{h_1-h_2}
\left(\frac{z_{14}}{z_{13}}\right)^{h_3-h_4} \eta^{h_3+h_4} \ G^{12}_{34}(\eta)
    \end{gathered}
    }
\end{center}
The function $G^{12}_{34}(\eta)$ encodes important information about the theory and will be the main object of our study in the following.
\paragraph{Four-point functions and OPE.} To gain more insights into the structure of the function $G^{12}_{34}(\eta)$, we employ the state-operator correspondence. Under the same Moebius transformation considered before, the function reads as the matrix element:
\begin{equation}
    G^{12}_{34}(\eta)=\braket{h_1 |\mathcal{O}_{h_2}(1) \mathcal{O}_{h_3}(\eta)|h_4}  \ ,
\end{equation}
and we can apply the OPE \eqref{eq: Psi OPE} to reduce it to the form:
\begin{equation}
    G^{12}_{34}(\eta)=\sum_{c}\frac{C_{34c}}{\eta^{h_{34c}}} \braket{h_1 |\mathcal{O}_{h_2}(1) | \Psi_{34}^{c}(\eta)}  \ ,
\end{equation}
where we spelled out linear combination of states:
\begin{equation}
    \ket{\Psi_{34}^{c}(\eta)} = \sum_{N=0}^{\infty} \eta^{N} \sum_{\bm{n}}^{N \text{ fixed}}  \beta_{34}^{c}(N, \bm{n}) \,  \ket{N, \bm{n}, h_c}  \ , 
\end{equation}
We can plug this linear combination back into the expression for $G^{12}_{34}(\eta)$: crucially, we realize that $G^{12}_{34}(\eta)$ can be decomposed in a generalized power series of $\eta$:
\begin{equation}
     G^{12}_{34}(\eta)=\sum_{c} C_{34c}\sum_{N=0}^{\infty}\sum_{\bm{n}}^{N \text{ fixed}}   \,  \eta^{N-h_{34c}}\, \beta_{34}^{c}(N, \bm{n}) \braket{h_1 |\mathcal{O}_{h_2}(1) | N, \bm{n}, h_c}  \ .
\end{equation}
We can introduce an additional manipulation to completely isolate the dynamical information from what is fixed by conformal invariance:
\begin{equation} \label{eq: 4pt function decom}
     G^{12}_{34}(\eta)=\sum_{c} C_{12c}C_{34c} \left[\eta^{-h_{34c}}\sum_{N=0}^{\infty}\eta^{N}\sum_{\bm{n}}^{N \text{ fixed}}   \,  \, \beta_{34}^{c}(N, \bm{n}) \frac{\braket{h_1 |\mathcal{O}_{h_2}(1) | N, \bm{n}, h_c}}{\braket{h_1 |\mathcal{O}_{h_2}(1) | h_c}}\right]  \ .
\end{equation}
It is convenient to repackage the terms in the square bracket into a single object, called \emph{Virasoro conformal block} \cite{Belavin:1984vu,Zamolodchikov:1987avt,Ribault:2014hia,Teschner:2017del}:
\begin{center}
    \tcboxmath[
        enhanced,
        colback=white,
        colframe=black,
        boxrule=1.2pt,
        arc=1mm,
        left=4mm,
        right=4mm,
        top=5mm,
        bottom=3mm,
        title={Virasoro conformal block},
        fonttitle=\bfseries,
        coltitle=black,
        attach boxed title to top center={
            yshift=-2mm
        },
        boxed title style={
            colback=white,
            colframe=black,
            boxrule=1.2pt,
            arc=1mm,
            left=2mm,
            right=2mm,
            top=0.5mm,
            bottom=0.5mm
        }
    ]{
    \begin{gathered}
      \mathcal{F}_{34}^{12}(h_{c}|\eta)= \eta^{-h_{34c}}\sum_{N=0}^{\infty}\eta^{N}\sum_{\bm{n}}^{N \text{ fixed}}   \,  \, \beta_{34}^{c}(N, \bm{n}) \frac{\braket{h_1 |\mathcal{O}_{h_2}(1) | N, \bm{n}, h_c}}{\braket{h_1 |\mathcal{O}_{h_2}(1) | h_c}}
    \end{gathered}
    }
\end{center}
and the (reduced) four-point function finally reads:
\begin{equation}
    G^{12}_{34}(\eta)=\sum_{c} C_{12c} \, C_{34c} \, \mathcal{F}_{34}^{12}(h_{c}|\eta) \ .
\end{equation}
The Virasoro conformal block depends on all the four conformal weights involved in the four-point function, on the central charge, and on the primary operator involved in the OPE with weight $h_c$. Although it looks like a simple repackaging, this form achieves something important: it separates the theory dependent information (the product between the three-point function structure constants) from the universal contribution, which is fully fixed by conformal invariance once the weights involved have been specified.

\subsubsection{Crossing symmetry and the bootstrap equation} 
With a simplification, one could say that to solve a QFT is equivalent to know all the possible correlation functions in such a theory, or at least have a prescription to generate them out of an initial data set. In the previous sections we looked at one, two, three, and four-point functions in a 2D CFT, and we verified that their kinematic structure, if not fully fixed, can be iteratively generated by employing conformal invariance: this was possible thanks to the OPE, which allows us to systematically break down higher-point functions into lower ones. The only dynamical input needed by such tool are the conformal weights of the primaries (equivalent to the knowledge of the Hilbert space), the central charge $c$, and the three-point function structure constants $C_{abc}$.

At this point, one could wonder if, given a choice of Hilbert space and central charge, the $C_{abc}$ are fully free, or they are still constrained by relations we still have to consider: the second option is the correct one. 

In particular, notice that in order to single-out the function $G^{12}_{34}(\eta)$, we made the specific choice to send $z_1 \to \infty$, $z_2\to 1$, and $z_4 \to 0$. We could have made another choice: to send $z_2\to 0$, and $z_4 \to 1$ instead. To reproduce the outcome at the level of the four-point function, it is sufficient to exchange $z_2 \longleftrightarrow z_4$ and $h_2 \longleftrightarrow h_4$. The computation is tedious, but it boils down to the following constraint:
\begin{equation} \label{eq: crossing sym}
    G^{12}_{34}(\eta)=G^{14}_{32}(1-\eta) \ .
\end{equation}
This equation is usually labeled as \emph{crossing equation}, since it derives from one primary ``crossing'' each other when applying the Moebius transformation \cite{Polyakov:1974gs,Belavin:1984vu,Rattazzi:2008pe,Simmons-Duffin:2016gjk,Poland:2018epd}.

We want to rewrite the crossing equation making use of the Virasoro conformal blocks. In this case:
\begin{equation}
    \sum_{c} C_{12c} \, C_{34c} \mathcal{F}_{34}^{12}(h_{c}|\eta) =\sum_{p} C_{14p} \, C_{32p} \mathcal{F}_{32}^{14}(h_{p}|1-\eta) \ .
\end{equation}
Since the Virasoro conformal blocks are not crossing symmetric on their own, it is clear that in general only fine-tuned values of the $C_{abc}$ coefficients will be able to make the two channel expansions equal! We will refer to this equation as \emph{bootstrap equation}.\footnote{According to the Cambridge dictionary, the idiom ``to pull yourself up by your (own) bootstraps'' means ``to improve your situation without any help from other people''. In these lectures, we will be satisfied with ``to compute your theory's dynamical data without any help from other tools but the internal self-consistency of the theory itself''.
}

In the following, we will focus on a particular, easier to handle specific case: the four-point function of four identical (bosonic) primaries $\phi$, of conformal weight $h$:
\begin{equation}
    \langle \phi(z_1) \phi(z_2) \phi(z_3) \phi(z_4) \rangle \ .
\end{equation}
The simplified bootstrap equation then reads:
\begin{equation} \label{eq:cft-crossing-chiral}
    \sum_{p} C_{\phi \phi p}^{2} \left[\mathcal{F}(h_{p}|\eta)-\mathcal{F}(h_{p}|1-\eta) \right]=0 \ .
\end{equation}
\paragraph{Reintroducing the anti-holomorphic sector.} At this stage, it becomes convenient to reintroduce the anti-holomorphic sector. If we consider the scalar four-point function:
\begin{equation}
    \langle \phi(z_1,\bar{z}_1)\phi(z_2,\bar{z}_2)\phi(z_3,\bar{z}_3)\phi(z_4,\bar{z}_4) \rangle \ ,
\end{equation}
the reduced four-point function is not only a function of $\eta$, but also of $\bar{\eta}$, i.e., the same ratio \eqref{eq: inv ratio} but with anti-holomorphic coordinates, instead of the holomorphic ones. The crossing symmetry reads as follows:
\begin{equation}
    G(\eta, \bar{\eta})=G(1-\eta, 1-\bar{\eta}) \ ,
\end{equation}
and it can be reduced into a sum of Virasoro conformal blocks as follows:
\begin{equation}
    G(\eta, \bar{\eta})=\sum_{p} C_{\phi \phi p}^2 \mathcal{F}(h_p|\eta)\bar{\mathcal{F}}_{p}(\bar{h}_{p}|\bar{\eta}) \ ,
\end{equation}
where the definition of the anti-holomorphic Virasoro conformal blocks is identical to the holomorphic one, but involving the anti-holomorphic Virasoro representations. In conclusion, the bootstrap equation becomes:
\begin{equation}
    \label{eq:cft-crossing-full}
    \sum_{p} C_{\phi \phi p}^{2} \left[\mathcal{F}(h_{p}|\eta)\bar{\mathcal{F}}_{p}(\bar{h}_{p}|\bar{\eta})-\mathcal{F}(h_{p}|1-\eta)\bar{\mathcal{F}}_{p}(\bar{h}_{p}|1-\bar{\eta}) \right]=0 \ .
\end{equation}

\begin{exercise}
\textbf{The $W_4$ higher current in free theory}
    \begin{enumerate} 
        \item In the theory of a 2D massless scalar $\phi(z)$, consider the operator:
        \begin{equation}
            J(z)=i \partial \phi(z) \ .
        \end{equation}
        In Exercise~\ref{ex:free-stress} we proved that this is a primary field with weight $h=1$. Making use of Wick's theorem, compute the four-point function:
        \begin{equation}
            \langle J(z_1)J(z_2)J(z_3)J(z_4) \rangle \ ,
        \end{equation}
        and extract the reduced four-point function $G(\eta)$. Expand this function into a generalized power series.
        \item Compute the OPE $J(z)J(0)$ and show that at weight $h=4$ the higher current $W_4$ appears \cite{Zamolodchikov:1985wn,Bouwknegt:1992wg}. Compute the coefficient $C_{JJ W_4}$. \\
        \emph{(Hint: remember to apply the standard normalization \eqref{eq: normalization 2pt})}
        \item Using the decomposition \eqref{eq: 4pt function decom}, extract the dynamical coefficient $C_{JJ W_4}$ from the four-point function.
    \end{enumerate}
\end{exercise}
\begin{solution}
\begin{enumerate}
    \item Using Wick's theorem, we can limit ourselves to consider full contractions between the fields. In fact, any normal ordered operator will automatically vanish once acting on the dual vacuum $\bra{0}$. There are three independent contributions:
    \begin{multline}
         \langle J(z_1)J(z_2)J(z_3)J(z_4) \rangle\\=G_{JJ}(z_1-z_2)G_{JJ}(z_3-z_4)+G_{JJ}(z_1-z_3)G_{JJ}(z_2-z_4)+G_{JJ}(z_1-z_4)G_{JJ}(z_2-z_3) \ ,
    \end{multline}
    where the propagator reads:
    \begin{equation}
        G_{JJ}(z)=\frac{1}{z^2} \ .
    \end{equation}
    The four-point function can be explicitly evaluated in this case, providing a concrete example to work with:
    \begin{equation}
\begin{aligned}
       \langle J(z_1)J(z_2)J(z_3)J(z_4) \rangle&= \frac{1}{(z_1-z_4)^2(z_2-z_3)^2}
+\frac{1}{(z_1-z_3)^2(z_2-z_4)^2}
\\
       &\quad+\frac{1}{(z_1-z_2)^2(z_3-z_4)^2} \ .
    \end{aligned}
\end{equation}
    Finally, we can obtain the reduced four-point function by sending $z_1 \to 0$, $z_2 \to 1$, $z_3 \to \eta$, and $z_4 \to \infty$ (after multiplying by $z_4^2$):
    \begin{equation} 
        G(\eta)=1+\frac{1}{\eta^2}+\frac{1}{(1-\eta)^2} \ .
    \end{equation}
    Notice how the crossing symmetry \eqref{eq: crossing sym} is manifest. This function can be easily expanded into a generalized power series:
    \begin{equation} \label{JJJJ ope}
        G(\eta)=\eta^{-2}(1+2\eta^2+2 \eta^3 +3 \eta ^4+\dots) \ .
    \end{equation}
    \item We can use Wick's theorem to expand the OPE up to the conformal weight $h=4$: recalling that $T(z)=\frac{1}{2}:\mathrel{JJ}:(z)$, we obtain:
    \begin{align*}
        J(z)J(0)&=\frac{1}{z^2}+:\mathrel{J(z)J(0)}: \\
        &=\frac{1}{z^2}+2 T(0)+ z \,  \partial T(0)+\frac{z^2}{2}:\mathrel{J\partial^2 J}:(0)+\dots
    \end{align*}
    The last operator is the mixture descendants of the identity and a genuine new primary $\mathcal{O}_4$. To show this, we consider the most general combination of weight-4 fields:
    \begin{equation}
        \mathcal{O}_4=:\mathrel{J}^4:+a_1 :\mathrel{(\partial J)^2}:+a_2 :\mathrel{J \partial^2 J}:
    \end{equation}
    and we compute the OPE $T(z) \mathcal{O}_4(0)$:
    \begin{multline}
T(z)\mathcal{O}_4(0)=
\frac{4a_1+6a_2}{z^6}
+\frac{6(1+a_2):J^2:(0)}{z^4}
\\
+
\frac{(4a_1+6a_2):J\partial J:(0)}{z^3}
+\frac{4\mathcal{O}_4(0)}{z^2}
+\frac{\partial \mathcal{O}_4(0)}{z}+\mathrm{reg.}
\end{multline}
We recognize the last two terms as the only ones appearing in the primary OPE: setting the other coefficients to zero returns:
\begin{equation}
    \mathcal{O}_4=:\mathrel{J}^4:+\frac32 :\mathrel{(\partial J)^2}:-:\mathrel{J \partial^2 J}: \ .
\end{equation}
We have found a new free scalar theory primary! Before proceeding, we need to unit-normalize it according to \eqref{eq: normalization 2pt}. We compute the two-point function using Wick's theorem, leading to:
\begin{equation}
    \braket{\mathcal{O}_4(z)\mathcal{O}_4 (0)}=\frac{54}{z^8} \ .
\end{equation}
For the purpose of extracting the OPE coefficient, we define the unit-normalized primary:
\begin{equation}
    W_4\equiv\frac{1}{\sqrt{54}} \mathcal{O}_4 \ ;
\end{equation}
it is easy to see that $\bar{\partial} W_4=0$, so  $W_4$ is a holomorphic current of higher weight compared to $J$, in short labeled as \emph{higher current}. \\

Since the second derivative of the stress tensor reads:
\begin{equation}
    \partial^2 T=:\mathrel{(\partial J)^2}:+:\mathrel{J \partial^2 J}: \ ,
\end{equation}
while the normal product of two stress tensor is:
\begin{equation}
    :\mathrel{TT}:=\frac{1}{4}:\mathrel{J}^4:+\frac{1}{2}:\mathrel{J \partial^2 J}: \ ,
\end{equation}
we can recreate the term appearing in the OPE:
\begin{equation}
    \frac{1}{2}:\mathrel{J\partial^2 J}:= \frac{4}{9} :\mathrel{TT}:+\frac{1}{6} \,  \partial^2 T- \sqrt{\frac{2}{3}} \, W_4 \ ,
\end{equation}
Leading to the refined OPE:
\begin{equation}
    J(z)J(0)=\frac{1}{z^2}+ 2 T(0)+ z \,  \partial T(0)+z^2\left(\frac{4}{9} :\mathrel{TT}:(0)+\frac{1}{6} \,  \partial^2 T(0)- \sqrt{\frac{2}{3}} \, W_4(0)\right)+\dots
\end{equation}
Recalling the structure of the OPE between primaries, we can extract the OPE coefficient directly from the expression above:
\begin{equation}
    C_{JJW_4}=-\sqrt{\frac{2}{3}} \ .
\end{equation}
    \item In this setup, the four-point function reads as follows:
    \begin{equation}
       G(\eta)=\eta^{-2}\sum_{c} C_{JJc}^2 \left[\eta^{h_{c}}\sum_{N=0}^{\infty}\eta^{N}\sum_{\bm{n}}^{N \text{ fixed}}   \,  \, \beta^{c}(N, \bm{n}) \frac{\braket{J |J(1) | N, \bm{n}, h_c}}{\braket{J |J(1) | h_c}}\right] \ .
    \end{equation}
    The contribution given by $W_4$ enters from $h_c=4$, level $N=0$:
    \begin{equation}
        \mathcal{G}_{W_{4}}=\eta^{2} C_{JJ W_4}^2  \ ,
    \end{equation}
    while the contribution given by the identity enters at level $N=4$:
    \begin{equation}
       \mathcal{G}_{\mathds{1}}=\eta^{2} \left[\sum_{\bm{n}}^{N=4}   \,  \, \beta^{0}(4, \bm{n}) \frac{\braket{J |J(1) | 4, \bm{n}, 0}}{\braket{J |J(1) | 0}}\right] \ .
    \end{equation}
    and we know from the OPE \eqref{JJJJ ope} that their sum will return:
    \begin{equation}
        \mathcal{G}_{\mathds{1}}+\mathcal{G}_{W_{4}}=3 \eta^{2} \ .
    \end{equation}
    We need to patiently evaluate the contribution coming from the vacuum module. The descendants that do not make the Virasoro conformal block coefficient automatically evaluate to zero are the following:
    \begin{equation}
        \ket{4,(4),0}=L_{-4}\ket{0} \ , \qquad \ket{4,(2,2),0}=L_{-2}^2\ket{0} \ .
    \end{equation}
    The computation of the matrix elements goes as follows:
    \begin{align*}
        \braket{J |J(1) | 4, (4), 0}&=-\braket{J |[L_{-4}, J(1)] |0} \\
        &=\left[-(-3 z^{-4} + z^{-3}\partial) \lim_{w \to \infty}w^2\braket{J(w) J(z)}\right]_{z=1} \\
        &=3 \braket{J |J(1) | 0} \ ,
    \end{align*}
    and similarly we have:
    \begin{align*}
        \braket{J |J(1) | 4, (2,2), 0}&=\braket{J | [L_{-2},[L_{-2},J(1)]]|0} \\
        &=\left[(-z^{-2} + z^{-1}\partial)(-z^{-2} + z^{-1}\partial) \lim_{w \to \infty}w^2\braket{J(w) J(z)}\right]_{z=1} \\
        &=3 \braket{J |J(1) | 0} \ .
    \end{align*}
    The computation of $\mathcal{G}_{\mathds{1}}$ simplifies immediately to:
    \begin{equation}
        \mathcal{G}_{\mathds{1}}=3\eta^{2} \left(\beta^{0}(4,(4))+\beta^{0}(4,(2,2))\right) \ .
    \end{equation}
    To compute the coefficients $\beta^{0}(4,(4)), \beta^{0}(4,(2,2))$ we employ the master equation derived in Exercise~\ref{ex:ope-descendant-coefficients} (here adapted to the current setup):
    \begin{equation} 
    \left[\mathcal{L}_{m_1}\dots \mathcal{L}_{m_k}z^{-2}\right]_{z=1}=\sum_{\bm{n}}^{4} \beta^{0}(4, \bm{n}) \,  \braket{4, \bm{m}, 0|4, \bm{n},0} \ .
    \end{equation}
    This equation can be spelled down for the level-4 descendants of the vacuum module in more detail into a system of two linear equations:
    \begin{align*}
        \left[\mathcal{L}_{4}z^{-2}\right]_{z=1}&= \beta^{0}(4,(4)) \,  \braket{4,(4), 0|4,(4),0}+\beta^{0}(4, (2,2)) \,  \braket{4,(4), 0|4,(2,2),0} \\
        \left[\mathcal{L}_{2}\mathcal{L}_{2}z^{-2}\right]_{z=1}&= \beta^{0}(4,(4)) \,  \braket{4,(2,2), 0|4,(4),0}+\beta^{0}(4, (2,2)) \,  \braket{4,(2,2), 0|4,(2,2),0} \ .
    \end{align*}
    Once computed, the left-hand sides read:
    \begin{equation}
         \left[\mathcal{L}_{4}z^{-2}\right]_{z=1}=3  \ , \qquad  \left[\mathcal{L}_{2}\mathcal{L}_{2}z^{-2}\right]_{z=1}=3 \ ,
    \end{equation}
    while the matrix elements can be evaluated using the Virasoro algebra:
    \begin{align*}
         \braket{4,(4), 0|4,(4),0}&=\braket{0|L_{4}L_{-4}|0}=5 \ , \\
         \braket{4,(4), 0|4,(2,2),0}&=\braket{0|L_{4}L_{-2}L_{-2}|0}= 3 \ , \\
         \braket{4,(2,2), 0|4,(2,2),0}&=\braket{0|L_{2}L_2 L_{-2}L_{-2}|0}=9/2 \ ,
    \end{align*}
    where we used the central charge of the free scalar theory $c=1$. In conclusion, the coefficients we are looking for are the solutions of the equation:
    \begin{equation}
        \begin{pmatrix}
            3 \\ 3 
        \end{pmatrix}=\begin{pmatrix}
            5 & 3 \\
            3 & 9/2 
        \end{pmatrix}\begin{pmatrix}
            \beta^{0}(4,(4)) \\
            \beta^{0}(4,(2,2)) 
        \end{pmatrix} \ .
    \end{equation}
    The solution reads:
    \begin{equation}
        \beta^{0}(4,(4))=\frac{1}{3} \ , \quad \beta^{0}(4,(2,2))=\frac{4}{9} \ , 
    \end{equation}
    and we can finally compute the contribution of the vacuum module to the level-4 Virasoro conformal block coefficient:
    \begin{equation}
        \mathcal{G}_{\mathds{1}}=\frac{7}{3} \eta^2  \ ,
    \end{equation}
    leading immediately to the contribution of the $W_4$ primary and to the final result of the exercise:
    \begin{equation}
        \mathcal{G}_{W_4}=\frac{2}{3} \eta^2 \ , \quad C_{JJ W_4}^2=\frac{2}{3} \ .
    \end{equation}
\end{enumerate}
\end{solution}
\subsection{Virasoro minimal models}
In the previous section we studied how conformal invariance constrains one, two, three, and four-point functions in 2D CFTs. Thanks to the state-operator correspondence and the OPE, we reduced the problem of determining the four-point function:
\begin{equation}
    \langle \phi(z_1,\bar{z}_1)\phi(z_2,\bar{z}_2)\phi(z_3,\bar{z}_3)\phi(z_4,\bar{z}_4) \rangle
\end{equation}
to the problem of solving the bootstrap equation:
\begin{equation} 
    \sum_{p} C_{\phi \phi p}^{2} \left[\mathcal{F}(h_{p}|\eta)\bar{\mathcal{F}}_{p}(\bar{h}_{p}|\bar{\eta})-\mathcal{F}(h_{p}|1-\eta)\bar{\mathcal{F}}_{p}(\bar{h}_{p}|1-\bar{\eta}) \right]=0 \ .
\end{equation}
The goal of this section will be to solve the bootstrap equation. 

Solving the bootstrap equation in a generic 2D CFT is a highly non-trivial task: in particular, the OPE may involve infinitely many Virasoro primary operators. A remarkable simplification occurs in the \emph{Virasoro minimal models}, which contain only a \emph{finite} number of Virasoro primaries. Moreover, the existence of null states in their Verma modules provides differential constraints on correlation functions, making the bootstrap equation particularly tractable.

A trivial example of a minimal model is provided by the 2D CFT with no primaries but the identity operator $\mathds{1}$: the theory is exactly solved, since every primary correlation function evaluates to 1. Nevertheless, all the other minimal models are \emph{interacting}, and it is possible to classify them.
\paragraph{The heuristic mechanism.} The fundamental question we would like to answer is: how does the number of primaries become finite in the first place? 

Let us first focus on the OPE between two primary operators. This decomposes into a series over conformal primaries and their descendants, following \eqref{eq: Psi OPE}:
\begin{equation}
    \mathcal{O}_{h_a}(z)\mathcal{O}_{h_b}(0) = \sum_{c}\frac{1}{z^{h_{abc}}}C_{abc}^{\vphantom{c}}\Psi_{ab}^{c}(z|0) \ .
\end{equation}
The series in general runs over infinitely many primaries: is there a mechanism that leads to its truncation?

The heuristic mechanism behind the OPE truncation is connected to the \emph{existence of null states} in the Verma modules. We make a concrete example. In Exercise~\ref{ex:null-level-two} we identified the level-2 null states:
\begin{equation} \label{eq: ising null state}
      \ket{\chi}=\left( L_{-1}^2-\frac{3}{4} L_{-2} \right) \Ket{1/16}  \ , \quad c=\frac12 \ .
\end{equation}

We already identified in section \ref{ssec: hilbert space construction} the existence of a level-2 null state in the Verma module generated by the primary $h=\frac{1}{16}$, with $c=\frac{1}{2}$
\textbf{ \begin{equation}
       \ket{\chi}= \left( L_{-1}^2-\frac34 L_{-2} \right) \ket{h}  \ ,
\end{equation}}
associated with the \emph{BPZ equation}:
\begin{equation}
    \left(\mathcal{L}_{-1}\mathcal{L}_{-1}-\frac34\mathcal{L}_{-2}\right)\langle\mathcal{O}_{h_1}(z_1)\dots \mathcal{O}_{h_r}(z_r) | 1/16 \rangle=0 \ .
\end{equation}
In particular, it is possible to apply this BPZ equation to a three-point function:
\begin{align*}
     0&=\left(\mathcal{L}_{-1}\mathcal{L}_{-1}-\frac34\mathcal{L}_{-2}\right)\langle\mathcal{O}_{h_1}(z_1)\mathcal{O}_{h_2}(z_2) | 1/16 \rangle \\
     &=\left[ (\partial_{1}+\partial_{2})^2-\frac34 
     \left(\frac{h_1}{z_1^2}-\frac{1}{z_1}\partial_{1}\right)-\frac34 
     \left(\frac{h_2}{z_2^2}-\frac{1}{z_2}\partial_{2}\right)\right]
     \frac{C_{123}}{(z_1-z_2)^{h_1+h_2-\frac{1}{16}} z_2^{h_{2}-h_1+\frac{1}{16}}z_1^{\frac{1}{16}+h_1-h_2}} \ .
\end{align*}
Strikingly, the expression above boils down to a constraint between the conformal weights! 
\begin{equation}
    256 \,  h_1^2-32 \,  h_1 (16 h_2+3)+32 \,  h_2 (8 h_2-3)+5=0 \ .
\end{equation}
This is particularly significant: the existence of a null state led to the existence of a BPZ equation, and the BPZ equation produced a constraint between the primary conformal weights. If we solve for $h_2$, there are two solutions:
\begin{equation}
 h_2^{\pm}= \frac{1}{16} \left(16 h_1\pm 2 \sqrt{48 h_1+1}+3\right).
\end{equation}
In particular, if we set $h_1=\frac{1}{16}$, too, the expressions become extremely simple:
\begin{equation}
 h_2^{-}=0 \ ,  \qquad  h_2^{+}= \frac{1}{2} \ .
\end{equation}
We conclude that a BPZ equation (read: the existence of a null state) imposes a constraint that some conformal weights cannot satisfy; hence, in the equation above, the only way to satisfy the BPZ equation is to set the structure constant $C_{123}$ to zero for some primaries $\mathcal{O}_{h_2}$. Consequently, when considering the OPE $\mathcal{O}_{1/16}(z)\mathcal{O}_{1/16}(0)$, those primaries will not appear! More precisely: only a primary $\mathcal{O}_{0}$ with weight $h_2=0$ and a primary $\mathcal{O}_{1/2}$ with weight $h_2=1/2$ will appear. 

The conclusion of the example shown above is the following: when considering the OPE $\mathcal{O}_{\frac{1}{16}} \times \mathcal{O}_{\frac{1}{16}}$, with $c=\frac12$, only two primaries can appear in the OPE!
Adopting a simplified but self-explanatory notation, the truncated OPE decomposes as follows:
\begin{equation}
    \mathcal{O}_{\frac{1}{16}}(z) \mathcal{O}_{\frac{1}{16}}(0) =   z^{-\frac{1}{8}}   \Psi_{0}(z| 0)+  C_{\frac{1}{16}, \frac{1}{16}, \frac{1}{2}} \,  z^{\frac{3}{8}}  \Psi_{\frac{1}{2}}(z| 0) \ , \quad c=\frac12 \ .
\end{equation}
The notation can be lightened up by specifying only the primary operators involved, dropping the dynamical structure constants and the kinematic factors: in this case, we will employ the symbol ``$\sim$'':
\begin{equation} 
    \left[\frac{1}{16}\right] \times  \left[\frac{1}{16}\right] \sim \left[0\right]+\left[\frac{1}{2}\right] \ , \quad c=\frac12 \ .
\end{equation}

\subsubsection{The \texorpdfstring{$\mathcal{M}(p,q)$}{M(p,q)} minimal models} The lesson we have learned is that null states are crucial to identify OPE truncations. Hence, the natural step is to find a tool to make the search for null states systematic. This tool is the \emph{Kac determinant} \cite{Kac:1978ge,Belavin:1984vu,Friedan:1983xq,DiFrancesco:1997nk,Alday:CFTlectures}. 

The starting point is to consider a generic Verma module with central charge $c$ and a primary of weight $h$. To identify the presence of a null state, we can consider the generic state at level $N$, written as a linear combination of the basis elements:
\begin{equation}
    \ket{\psi}=\sum_{\bm{n}}\psi_{\bm{n}} \ket{N, \bm{n}, h} \ .
\end{equation}
Then, when we compute its norm we are faced with the \emph{Gram matrix}, whose entries are the scalar products of the basis elements at the same level in the module:
\begin{equation}
    \braket{\psi | \psi}=\sum_{\bm{n}, \bm{m}} \Bar{\psi}_{\bm{m}}\psi_{\bm{n}} \Braket{N, \bm{m}, h | N, \bm{n},h}=\Bar{\psi}_{\bm{m}}^{T} M^{(N)}_{\bm{m}, \bm{n}} \psi_{\bm{n}} \ ,
    \end{equation}
where $M^{(N)}_{\bm{m}, \bm{n}}$ is the Gram matrix at level $N$; we will drop the labels in the following. The Kac determinant is the determinant of the Gram matrix, computed level by level using the basis \eqref{eq: vir desc}:
\begin{enumerate}
    \item[$\star$] $\bm{N=0}$: this is simply the scalar product of the primary state with itself:
    \begin{equation}
        M^{(0)}=\braket{h | h}=1 \ ;
    \end{equation}
    \item[$\star$] $\bm{N=1}$: now we consider the basis of descendants of level-1. There is only one element:
    \begin{equation}
        M^{(1)}=\braket{h |L_1 L_{-1} | h}=2\braket{h |L_0| h}=2h  \ .
    \end{equation}
    The only possibility to set this ``determinant'' equal to zero is to select $h=0$, i.e., the vacuum state;
    \item[$\star$] $\bm{N=2}$: the first non-trivial example of Kac determinant is given by descendants of level-2. There are two elements in the basis:
    \begin{equation}
        \ket{2, (1,1),h}=L_{-1}^2 \ket{h} \ , \qquad \ket{2,(2),h}=L_{-2}\ket{h} \ ,
    \end{equation}
    and the products between them is encoded in the $2 \times 2$ Gram matrix:
    \begin{equation}
        M^{(2)}=\begin{pmatrix}
            \braket{2, (1,1),h|2, (1,1),h} & \braket{2, (1,1),h|2,(2),h} \\
            \braket{2,(2),h|2, (1,1),h} & \braket{2,(2),h|2,(2),h} 
        \end{pmatrix}=\begin{pmatrix}
            4h(2h+1) & 6h \\
            6h & 4h+\frac{c}{2}
        \end{pmatrix} \ .
    \end{equation}
    The determinant of the Gram matrix can be computed and it reads:
    \begin{equation}
        \det M^{(2)}=32 (h-h_{1,1})(h-h_{1,2})(h-h_{2,1}) \ ,
    \end{equation}
    where we find the already familiar results:
    \begin{equation}
        h_{1,1}=0 \ , \quad h_{1,2}=\frac{1}{16}\left(5-c-\sqrt{(1-c)(25-c)} \right) \ , \quad h_{2,1}=\frac{1}{16}\left(5-c+\sqrt{(1-c)(25-c)} \right) \ ;
    \end{equation}
    \item[$\star$] $\bm{N}$ generic: thanks to the examples set above, we heuristically understand the mechanism: the entries of the Gram matrix will be polynomial functions of the weight $h$; the determinant will be a polynomial of $h$, and the determinant will be null when $h$ is equal to the roots of the polynomial; the roots will be an algebraic function of the central charge $c$.
    
    We can now give the general result for descendants of level-$N$:
    \begin{center}
    \tcboxmath[
        enhanced,
        colback=white,
        colframe=black,
        boxrule=1.2pt,
        arc=1mm,
        left=4mm,
        right=4mm,
        top=5mm,
        bottom=3mm,
        title={Kac determinant},
        fonttitle=\bfseries,
        coltitle=black,
        attach boxed title to top center={
            yshift=-2mm
        },
        boxed title style={
            colback=white,
            colframe=black,
            boxrule=1.2pt,
            arc=1mm,
            left=2mm,
            right=2mm,
            top=0.5mm,
            bottom=0.5mm
        }
    ]{
    \begin{gathered}
      \det M^{(N)}=\alpha_{N} \prod_{r,s \geq 1 }^{r s \leq N} (h-h_{r,s}(c))^{p(N-rs)} 
    \end{gathered}
    }
\end{center}
    where $p(N-rs)$ is the number of partitions of the integer $N - rs$ and $\alpha_N$ is a constant that depends on neither $h$ nor $c$. The $h_{r,s}$ values have a specific expression:
    \begin{equation} \label{eq: minimal hrs}
        h_{r,s}(c)=h_0+\frac{1}{4}\left(r \alpha_{+}+s\alpha_{-} \right)^2 \ , \qquad h_0=\frac{c-1}{24} \ , \quad \alpha_{\pm}=\frac{\sqrt{1-c}\pm\sqrt{25-c}}{\sqrt{24}} \ .
    \end{equation}
\end{enumerate}
Given a central charge $c$, the roots $h_{r,s}$ of the Kac determinant identify the Verma modules that develop a null state at level $rs$. The emergence of such a null state will then lead to a truncated OPE, following the same line of reasoning as in the example above.
\begin{exercise}[label={ex:truncate-ope}]
    \textbf{Truncating the free scalar OPE}
    \begin{enumerate}
        \item Consider the free scalar theory and the primary $J(z)$. Using the formula for the roots of the Kac determinant, verify the existence of a null state at level-3 in the $J$ module, determine its explicit linear combination of level-3 descendants, and derive the corresponding BPZ equation.
        \item Verify that this leads to the truncated OPE:
        \begin{equation}
            J \times J \sim \mathds{1}+W_{4}  \ .
        \end{equation}
        \emph{(Hint: consider the invariance under parity $\phi \to -\phi$ of the free scalar theory.)}
    \end{enumerate}
\end{exercise}
\begin{solution}
    \begin{enumerate}
        \item The Kac determinant for a level-3 Gram matrix reads:
        \begin{align*}
            \det M^{(3)}&=\alpha_{3} \prod_{r,s \geq 1 }^{r s \leq 3} (h-h_{r,s}(1))^{p(3-rs)} \\
            &=\alpha_{3} (h-h_{1,1}(1))^{2}(h-h_{1,2}(1))(h-h_{2,1}(1))(h-h_{1,3}(1))(h-h_{3,1}(1)) \ ,
        \end{align*}
        where the Kac roots are given explicitly by:
        \begin{equation}
            h_{r,s}(1)=\frac{(r-s)^2}{4} \ .
        \end{equation}
        In particular, $h_{3,1}=h_{1,3}=1$: this is the weight of the primary $J$!
        \item We want to find the structure of the null state. We consider the linear combination:
        \begin{equation}
            \ket{\chi}=L_{-1}^3+\alpha L_{-2}L_{-1}+\beta L_{-3}\ket{J} \ , \quad \alpha, \beta \in \mathbb{R} \ .
        \end{equation}
        We impose the primary condition:
        \begin{align*}
            L_1\ket{\chi}&=\left[
(12+3\alpha)L_{-1}^2
+
(2\alpha+4\beta)L_{-2}
\right]\ket{1}
=0 \ ,\\
            L_2\ket{\chi}&=\left(
24+\frac{17}{2}\alpha+5\beta
\right)L_{-1}\ket{1}
=0 \ ,\\
            L_3\ket{\chi}&=\left(
24+10\alpha+8\beta
\right)\ket{1}
=0 \ ,\\
        \end{align*}
        with solution given by:
        \begin{equation}
            \alpha=-4 \ , \quad \beta=2 \ .
        \end{equation}
        The null state then reads:
        \begin{equation}
            \ket{\chi}=\left(L_{-1}^3-4 L_{-2}L_{-1}+2 L_{-3}\right)\ket{J} \ .
        \end{equation}
        We can then write down the BPZ equation for the three-point function $\langle J \mathcal{O}_{h_2}J\rangle$:
        \begin{equation}
            \left(\mathcal{L}_{-1}\mathcal{L}_{-1}\mathcal{L}_{-1}-4 \mathcal{L}_{-2}\mathcal{L}_{-1}+2 \mathcal{L}_{-3} \right) \langle J(z_1)\mathcal{O}_h(z_2)|J \rangle=0 \ .
        \end{equation}
        The full constraint reads:
        \begin{equation}
\begin{aligned}
\Bigg [&-\left(\partial_1+\partial_2\right)^3
\\[4pt]
&+4
\left(
    \frac{1}{z_1^2}
    -\frac{1}{z_1}\partial_1
    +\frac{h}{z_2^2}
    -\frac{1}{z_2}\partial_2
\right)
\left(\partial_1+\partial_2\right)
\\[4pt]
&+2
\left(
    \frac{2}{z_1^3}
    -\frac{1}{z_1^2}\partial_1
    +\frac{2h}{z_2^3}
    -\frac{1}{z_2^2}\partial_2
\right)
\Bigg]
\frac{C_{JJh}}
     {(z_1-z_2)^{h}z_1^{2-h} z_2^h}
=0  \ .
\end{aligned}
\end{equation}
This boils down to the following condition on $h$:
\begin{equation}
    h(h-1)(h-4)=0 \ ,
\end{equation}
implying that only the primaries $\mathds{1}$, $J$, and $W_4$ can appear in the $J(z)J(0)$ OPE:
\begin{equation}
    J \times J \sim \mathds{1}+J+W_{4} \ .
\end{equation}
The conclusion can still be refined by considering invariance under parity: if $\phi \to -\phi$, then $J \to -J$, and:
\begin{equation}
    (-J) \times (-J)=J \times J \sim \mathds{1}-J+W_{4} \ ,
\end{equation}
which is possible only if $J$ drops from the OPE, i.e., $C_{JJJ}=0$. In conclusion, we verified that:
\begin{equation}
    J \times J \sim \mathds{1}+W_4 \ .
\end{equation}
    \end{enumerate}
\end{solution}

\paragraph{Fusion rules.} The expression \eqref{eq: minimal hrs} for the roots of the Kac determinant has a particular property: if there exist two coprime integers $p,q$ such that:
\begin{equation} \label{eq: periodicity}
    p \, \alpha_{+}+q \,  \alpha_{-}=0 \ , 
\end{equation}
then 
\begin{equation} \label{eq: identities minimal}
    h_{r,s}=h_{r+p, s+q}  \ ,  \qquad h_{r,s}=h_{p-r, q-s} \ .
\end{equation}
The equation \eqref{eq: periodicity} imposes a constraint on the central charge as well, returning:
\begin{equation}
    c=1-6\frac{(p-q)^2}{pq} \ ,
\end{equation}
which in turn leads to a new expression for the roots of the Kac determinant:
\begin{equation} \label{eq: hrs minimal}
    h_{r,s}=\frac{(q r -p s)^2-(p-q)^2}{4 pq } \ .
\end{equation}
There is one final key fact. By looking at Kac determinant, we know that the Verma module with primary $h_{r,s}$ has a null state at level $rs$. However, the following identity holds for the roots \eqref{eq: hrs minimal}:
\begin{equation}
    h_{r,s}+rs=h_{p-r, q+s}
\end{equation}
which is on his own a root of the Kac determinant! We now restrict to a minimal model spectrum, taking the integers
$p,q\geq2$ to be coprime and retaining only those irreducible
representations labelled by the interior of the Kac table: 
\begin{equation} \label{eq: range}
    1 \leq r \leq p-1 \ , \quad 1 \leq s \leq q-1  \ .
\end{equation} 
For these labels, the Verma module of weight $h_{r,s}$
has two primitive singular vectors, at levels $rs$ and
$(p-r)(q-s)$. After quotienting the module by the submodules generated by these null vectors, and together with
the identification $h_{r,s}=h_{p-r, q-s}$, this gives
$(p-1)(q-1)/2$ distinct irreducible representations.
It is important to realize that the restriction to this finite spectrum is an additional assumption, and not a consequence of the central charge or the dynamics of the CFT. 

If we indicate with $\phi_{r,s}$ the primary field with weight $h_{r,s}$, with this being a Kac root, then we can write down a set of \emph{fusion rules} \cite{Belavin:1984vu,Dotsenko:1984nm,Verlinde:1988sn,Ribault:2016sla},
 i.e., truncated OPEs where kinematical and dynamical factors have been dropped:
\begin{center}
    \tcboxmath[
        enhanced,
        colback=white,
        colframe=black,
        boxrule=1.2pt,
        arc=1mm,
        left=4mm,
        right=4mm,
        top=5mm,
        bottom=3mm,
        title={Minimal model fusion rules},
        fonttitle=\bfseries,
        coltitle=black,
        attach boxed title to top center={
            yshift=-2mm
        },
        boxed title style={
            colback=white,
            colframe=black,
            boxrule=1.2pt,
            arc=1mm,
            left=2mm,
            right=2mm,
            top=0.5mm,
            bottom=0.5mm
        }
    ]{
    \begin{gathered}
       \phi_{r,s}\times\phi_{m,n}
    =
    \sum_{\substack{
        |r-m|+1\leq k\leq k_{\max}\\
        k\equiv r+m+1\!\!\!\pmod{2}
    }}
    \;
    \sum_{\substack{
        |s-n|+1\leq \ell\leq \ell_{\max}\\
        \ell\equiv s+n+1\!\!\!\pmod{2}
    }}
    \phi_{k,\ell}  
    \end{gathered}
    }
\end{center}
where the upper bounds are defined as:
\begin{equation} \label{eq: upper bounds}
k_{\max}
=
\min \left( r+m-1,\, 2p -1-r-m \right),
\qquad
\ell_{\max}
=
\min \left( s+n-1,\, 2q -1-s-n \right).
\end{equation}

\paragraph{Drawing the Kac Table.} The information provided in this paragraph can be visualized by drawing a \emph{Kac table}. The table is an evenly spaced lattice of dimension $p \times q$, here reproduced in the case of $(p,q)=(3,4)$: the labels $r,s$ have the finite range indicated in equation \eqref{eq: range}:
\begin{equation*}
\KacTable*{3}{4}{}
\end{equation*}
Each point in the inside of this table represents a primary $\phi_{r,s}$ associated with a Kac weight $h_{r,s}$, given by equation \eqref{eq: hrs minimal}:
\begin{equation*}
\KacTable*{3}{4}{
1/1/\phi_{1,1},
1/2/\phi_{1,2},
2/1/\phi_{2,1},
2/2/\phi_{2,2},
1/3/\phi_{1,3},
2/3/\phi_{2,3}
}
\end{equation*}
The identification $h_{r,s}=h_{p-r,q-s}$ is introduced by drawing a diagonal line, and retaining only the lower half of the table:
\begin{equation*}
\KacTable{3}{4}{
1/1/\phi_{1,1},
2/1/\phi_{2,1},
2/2/\phi_{2,2}
}
\end{equation*}

\paragraph{Identifying the $\mathcal{M}(p,q)$ minimal models.}
The Kac table example drawn above identifies three primaries $\phi_{1,1}, \phi_{2,1}, \phi_{2,2}$; each of these primaries is identified with a Kac weight, hence with a Verma module containing a null state, which then leads to truncated OPEs encoded in the general fusion rules.

Thus, the 2D CFT identified by the primaries $\phi_{1,1}, \phi_{2,1}, \phi_{2,2}$ is fully self-consistent on its own!\footnote{To be more precise, up to crossing symmetry, locality, and modular invariance. In the rest of the lectures, we will be mostly concerned with crossing symmetry.} In particular it is a CFT containing a finite number of primaries, which is exactly the condition we were looking for. It is completely identified by the pair of coprime numbers $(p,q)$. Hence it will be labelled as the $\mathcal{M}(p,q)$ \emph{minimal model}. 

A finer classification inside the $\mathcal{M}(p,q)$ minimal models class is between \emph{unitary} and \emph{non-unitary} minimal models. In a unitary CFT, all the states in the Hilbert space have a positive norm; in particular, primaries must have a non-negative conformal weight:
\begin{equation}
    \braket{h |L_1 L_{-1}|h}=2h \geq 0 \ ,
\end{equation}
and the central charge must be non-negative:
\begin{equation}
    \braket{0 |L_2 L_{-2}|0}=\frac{c}{2} \geq 0 \ .
\end{equation}
To impose these constraints on the $\mathcal{M}(p,q)$ minimal models, we use Bézout's identity, stating that for any integers $p, q$, there are integers $a,b$ such that:
\begin{equation}
    ap + bq =\mathrm{gcd}(p,q) \ .
\end{equation}
Since in our context $p,q$ are coprime, $\mathrm{gcd}(p,q)=1$ and it can be proven that there exist $r^{\star},s^{\star}$ in the range $\eqref{eq: range}$ such that:
\begin{equation}
    q r^{\star}-p s^{\star}=1 \ .
\end{equation}
The pair $r^{\star},s^{\star}$ is associated with the Kac weight:
\begin{equation}
    h_{r^{\star},s^{\star}}=\frac{1-(p-q)^2}{4 p q}  \ .
\end{equation}
Imposing unitarity, combined with the co-prime condition, leads to the following relation between $p$ and $q$:
\begin{equation}
    |p-q|=1 \ .
\end{equation}
Assuming that $p<q$, then we relabel $p=m$ and $q=m+1$: the expression for the central charge becomes:
\begin{equation} \label{eq: unitary series}
    c=1-\frac{6}{m(m+1)} \ ,
\end{equation}
and unitarity requires $m \geq 2$. It would be possible to prove that these necessary conditions are also sufficient. In summary, we have identified a sub-class of the $\mathcal{M}(p,q)$ minimal models, called $\mathcal{M}(m,m+1)$ \emph{unitary} minimal models \cite{Friedan:1983xq,Belavin:1984vu,DiFrancesco:1997nk}.

\paragraph{Diagonal minimal models.} 
Finally, let us highlight the fact that up to this point we have been describing only the holomorphic sector of the Hilbert space. The full Hilbert space of a 2D CFT is given by the tensor product of holomorphic and antiholomorphic representations of the Virasoro algebra. In the following, we will focus on \emph{diagonal} minimal models: in diagonal CFTs, the same representations are paired in the holomorphic-antiholomorphic tensor product. A practical consequence is:
\begin{equation}
    \bar{h}_{r,s}=h_{r,s} \ , \quad \bar{c}=c \ .
\end{equation}
This choice is particularly convenient because it allows us to keep focusing on the holomorphic sector, with great benefit for notation clarity and exposition. The anti-holomorphic sector can be reintroduced when considering the full bootstrap equation \eqref{eq:cft-crossing-full}.

In general, anti-holomorphic and holomorphic sectors of the Hilbert space are tied together by locality and modular invariance: these aspects go beyond the scope of these lecture notes, and can be reviewed in \cite{Cappelli:1986hf,Moore:1988qv,Verlinde:1988sn}.

\subsubsection{\texorpdfstring{$\mathcal{M}(2,3)$}{M(2,3)}: the trivial CFT} 
$\mathcal{M}(p,q)$ minimal models are the perfect testing ground for the bootstrap equation \eqref{eq:cft-crossing-full}. We can start analysing the simplest among them.

The easiest model is the unitary minimal model $\mathcal{M}(2,3)$: it contains only one primary and is represented by the following Kac table:
\begin{equation}
\KacTable{2}{3}{
    1/1/{\; \mathds{1}}
}
\end{equation}
Its central charge and conformal weights are:
\begin{equation}
    c=0 \ , \quad h_{1,1}=0 \ .
\end{equation} 
The $\phi_{1,1}$ primary is identified with the identity operator: this is a true statement in every minimal model. This model is also known as the \emph{trivial CFT}.

After identifying the spectrum of the trivial CFT, we can consider its fusion rules. There is only one fusion to consider:
\begin{equation}
    \mathds{1} \times \mathds{1} \ .
\end{equation}
Recalling the fusion rules general structure, the upper bounds \eqref{eq: upper bounds} are identified with:
\begin{equation}
    k_{\text{max}}=\ell_{\text{max}}=1  \ ,
\end{equation}
and the fusion rules contain only the identity operator itself:
\begin{equation}
    \mathds{1} \times \mathds{1} = \mathds{1} \ .
\end{equation}
Thus, the trivial CFT only contains the vacuum module. Notice that since $c=0$, the stress tensor identifies a state with zero norm, so it drops. Thus, the identity operator is not only the only primary in the CFT, but also the only operator.

\subsubsection{\texorpdfstring{$\mathcal{M}(3,4)$}{M(3,4)}: the critical Ising model}
After the trivial CFT, the next unitary minimal model in the sequence is $\mathcal{M}(3,4)$: this model is represented by the following Kac table:
\begin{equation}
    \KacTable{3}{4}{
    1/1/{\; \mathds{1}},
    2/1/{\; \epsilon},
    2/2/{\; \sigma}
}
\end{equation}
where we labelled the primaries as:
\begin{equation}
    \phi_{1,1}=\mathds{1} \ , \quad \phi_{2,1}=\epsilon \ , \quad \phi_{2,2}=\sigma \ .
\end{equation}
The central charge and the non-trivial conformal weights read as follows:
\begin{equation}
    c=\frac{1}{2} \ , \qquad  h_{\epsilon}=\frac{1}{2} \ , \quad h_{\sigma}=\frac{1}{16} \ .
\end{equation}
The $\mathcal{M}(3,4)$ model is identified with the 2D critical Ising model \cite{Onsager:1943jn,Belavin:1984vu,DiFrancesco:1997nk,Cardy:2008jc},
 and it is the simplest unitary non-trivial 2D CFT.

\paragraph{Solving the bootstrap equation.}
The model is characterized by three fusions:
\begin{equation}
    \sigma \times \sigma=\mathds{1}+\epsilon  \ , \quad \sigma \times \epsilon = \sigma  \ , \quad \epsilon \times \epsilon = \mathds{1}\ .
\end{equation}
It is clear that the only structure constant to determine is $C_{\sigma \sigma \epsilon}$, which fully encodes the dynamics of the model.

We can determine $C_{\sigma \sigma \epsilon}$ by solving the bootstrap equation associated with the four-point function: 
\begin{equation}
    \langle \sigma(z_1, \bar{z}_1) \sigma(z_2,\bar{z}_2) \sigma(z_3, \bar{z}_3) \sigma(z_4, \bar{z}_4) \rangle \ .
\end{equation}
Once we specialize the equation \eqref{eq:cft-crossing-full} to the Ising model, this reads:
\begin{equation} \label{eq: Ising crossing}
    \mathcal{F}(\mathds{1}|\eta)\bar{\mathcal{F}}(\mathds{1}|\bar{\eta})+C_{\sigma \sigma \epsilon}^{2} \mathcal{F}(\epsilon|\eta)\bar{\mathcal{F}}(\epsilon|\bar{\eta})=\mathcal{F}(\mathds{1}|1-\eta)\bar{\mathcal{F}}(\mathds{1}|1-\bar{\eta})+C_{\sigma \sigma \epsilon}^{2} \mathcal{F}(\epsilon|1-\eta)\bar{\mathcal{F}}(\epsilon|1-\bar{\eta}) \ .
\end{equation}
We can appreciate that the bootstrap equation highly simplified since the sum runs over a finite number of primaries. 

Another important advantage is that there is a BPZ equation always available. Once applied to three-point functions, this produced the fusion rules; we can now apply it to four-point functions, in the hope to obtain a full-fledged differential constraint.
\begin{enumerate}
    \item We are considering the four-point function of the $\sigma=\phi_{2,2}$ primary. The Kac determinant tells us that in the $\sigma$ module there is a null state at level $rs=4$, and one at level $(p-r)(q-s)=2$. 
    \item The null state at level-2 will be associated with central charge $c=1/2$ and a primary weight $h=1/16$. This is exactly the null state identified previously in equation \eqref{eq: ising null state}!
    \begin{equation} \label{eq: null state IIIsing}
    \left( L_{-1}^2-\frac{3}{4} L_{-2} \right) \left | \frac{1}{16} \right \rangle=\left( L_{-1}^2-\frac{3}{4} L_{-2} \right) \sigma(0) \left |0 \right \rangle \ .
\end{equation}
\item The null state \eqref{eq: null state IIIsing} can be plugged into the four-point function, producing the differential constraint we were going after:
\begin{equation} \label{eq: diff equ}
    \left(\mathcal{L}_{-1}\mathcal{L}_{-1}-\frac{3}{4}\mathcal{L}_{-2}\right)\langle \sigma(z_1) \sigma(z_2) \sigma(z_3) \sigma(0) \rangle=0 \ .
\end{equation}
\end{enumerate}
This is a general mechanism in minimal models, since by construction each of their primaries is associated with a Verma module containing a null state, leading to a BPZ equation. 

After applying the conformal map given in section \ref{sec: 4pt function}, the differential equation \eqref{eq: diff equ} boils down to a differential equation for the reduced four-point function:
\begin{equation}
G''(\eta)
+
\frac{3(1-2\eta)}{4\eta(1-\eta)}
G'(\eta)
-
\frac{3}{64\eta^2(1-\eta)^2}
G(\eta)
=0 .
\end{equation}
There are two independent solutions:
\begin{equation} \label{eq: sol BPZ}
    G_{+}(\eta)=\frac{\sqrt{1+\sqrt{\eta}}}{\left[(1-\eta)\eta\right]^{\frac{1}{8}}} \ , \quad G_{-}(\eta)=\frac{\sqrt{1-\sqrt{\eta}}}{\left[(1-\eta)\eta\right]^{\frac{1}{8}}} \ .
\end{equation}
The reduced four-point function $G(\eta)$ should be decomposed into the sum of two Virasoro conformal blocks $\mathcal{F}(\mathds{1}|\eta)$, $\mathcal{F}(\epsilon|\eta)$: recalling the Virasoro conformal block definition, these should be normalized as follows:
\begin{equation}
    \mathcal{F}(\mathds{1}|\eta)=\eta^{-\frac{1}{8}}\left(1+\dots \dots  \right)  \ , \quad \mathcal{F}(\epsilon|\eta)=\eta^{\frac{3}{8}}\left(1+ \dots  \right) \ ,
\end{equation}
and the linear combinations of the solutions \eqref{eq: sol BPZ} returning the correct normalisation are:
\begin{equation}
   \mathcal{F}(\mathds{1}|\eta)=\frac{\sqrt{1+\sqrt{\eta }}+\sqrt{1-\sqrt{\eta }}}{2\left[(1-\eta)\eta\right]^{\frac{1}{8}}} \ , \quad  \mathcal{F}(\epsilon|\eta)=\frac{\sqrt{1+\sqrt{\eta }}-\sqrt{1-\sqrt{\eta }}}{\left[(1-\eta)\eta\right]^{\frac{1}{8}}} \ .
\end{equation}
The anti-holomorphic Virasoro conformal blocks can be determined in a completely analogous way.

Here we can admire the power of null states: although Virasoro conformal blocks are in general difficult to determine and require recursive techniques, we just computed them exactly in the Ising model \cite{Belavin:1984vu,Ribault:2016sla,Dotsenko:1984nm}
!
\begin{exercise}
    \textbf{Free scalar theory bootstrap}\\
    The techniques we considered to solve the 2D critical Ising model do not rely on the fact that it is a minimal model, but only on the existence of null states. In this exercise, we will apply the same line of reasoning to a theory which is not a minimal model: the free scalar theory.

    Consider the four-point function of the primary $J(z)$, already considered in previous exercises, with fusion rule:
        \begin{equation}
            J \times J \sim \mathds{1}+W_4  \  . 
        \end{equation}
    \begin{enumerate}
        \item Use the level-3 null state (considered in exercise~\ref{ex:truncate-ope}) to set up a differential equation for the reduced four-point function $G(\eta)$.
        \item Find the Virasoro conformal block associated with $W_4$.
        \item Using the coefficient $C_{JJW_4}^2=2/3$ and the exact reduced four-point function:
        \begin{equation}
            G(\eta)=1+\frac{1}{\eta^2}+\frac{1}{(1-\eta)^2} \ ,
        \end{equation}
        identify the Virasoro conformal block of the identity.
    \end{enumerate}
\end{exercise}
\begin{solution}
    \begin{enumerate}
        \item The level-3 null state in the $J$ module reads:
        \begin{equation}
            \ket{\chi}=(L_{-1}^3-4 L_{-2}L_{-1}+2 L_{-3})\ket{J} \ ,
        \end{equation}
        and the BPZ equation for the four-point function $\langle JJJJ\rangle$ is as follows:
        \begin{equation}
            \left(\mathcal{L}_{-1}\mathcal{L}_{-1}\mathcal{L}_{-1}-4 \mathcal{L}_{-2}\mathcal{L}_{-1}+2 \mathcal{L}_{-3} \right) \langle J(z_1)J(z_2) J(z_3)|J \rangle=0 \ .
        \end{equation}
        The full constraint reads:
        \begin{equation}
\begin{aligned}
\Bigg [&-\left(\partial_1+\partial_2+\partial_3\right)^3
\\[4pt]
&+4
\left(
    \frac{1}{z_1^2}
    -\frac{1}{z_1}\partial_1
    +\frac{1}{z_2^2}
    -\frac{1}{z_2}\partial_2+\frac{1}{z_3^2}
    -\frac{1}{z_3}\partial_3
\right)
\left(\partial_1+\partial_2+\partial_3\right)
\\[4pt]
&+2
\left(
    \frac{2}{z_1^3}
    -\frac{1}{z_1^2}\partial_1
    +\frac{2}{z_2^3}
    -\frac{1}{z_2^2}\partial_2+\frac{2}{z_3^3}
    -\frac{1}{z_3^2}\partial_3
\right)
\Bigg]
\frac{1}{z_{13}^2 z_{2}^2}  G\left(\frac{z_{12}z_{3}}{z_{13}z_{2}}\right)
=0  \ .
\end{aligned}
\end{equation}
This boils down to a differential equation for the reduced four-point function:
\begin{equation}
\begin{aligned}
&\eta^3(\eta-1)^3\,G^{(3)}(\eta)
+4\eta^2(\eta-1)^2(2\eta-1)\,G''(\eta)
\\
&\qquad
+2\eta(\eta-1)
\left(5\eta^2-5\eta-1\right)G'(\eta)
-4(2\eta-1)G(\eta)
=0 \ ,
\end{aligned}
\end{equation}
whose general solutions can be decomposed in terms of a basis given by the fundamental solutions:
\begin{align*}
    G_{a}(\eta )&=\frac{1}{\eta^2 (1-\eta)^2} \ , &  G_{a}(\eta )&\approx \eta^{-2}(1+\dots) \ ,  \\ 
    G_{b}(\eta )&=\frac{1}{\eta}+\frac{1}{2(1-\eta)^2} \ ,  &  G_{b}(\eta )&\approx \eta^{-1}(1+\dots) \ , \\
    G_{c}(\eta )&= \frac{\eta^2}{(1-\eta)^2} \ , &  G_{a}(\eta )&\approx \eta^{2}(1+\dots) \ .
\end{align*}
\item The basis of solutions we found is already in the optimal shape to identify the Virasoro conformal block of the primary $W_4$, fully identified by its asymptotic in the limit $\eta \to 0$:
\begin{equation}
    \mathcal{F}(W_4|\eta)=\frac{\eta^2}{(1-\eta)^2}=\eta^2(1+2 \eta+3\eta^2+4\eta^3+5 \eta^4\dots ) \ .
\end{equation}
\item Having identified the Virasoro conformal block of the primary $W_4$, we can use it to compute the identity Virasoro conformal block by imposing the equation:
\begin{equation}
    \mathcal{F}(\mathds{1}|\eta)+C_{JJ W_4}^2 \frac{\eta^2}{(1-\eta)^2}=1+\frac{1}{\eta^2}+\frac{1}{(1-\eta)^2} \ ,
\end{equation}
which leads to the final solution:
\begin{equation}
    \mathcal{F}(\mathds{1}|\eta)=\frac{\eta^4-6\eta^3+9 \eta^2-6 \eta+3}{3 \eta^2 (1-\eta)^2}=\frac{1}{\eta^2}\left(1+2\eta^2+2 \eta^3 +\frac{7}{3}\eta^4+\dots\right) \ .
\end{equation}
    \end{enumerate}
\end{solution}
To finally solve the bootstrap equation, we introduce the \emph{fusion matrix} \cite{Moore:1988qv,DiFrancesco:1997nk, Teschner:2017del}. The fusion matrix expresses the Virasoro conformal blocks computed in $1-\eta$ (called \emph{t-channel}) in a basis given by the same blocks, computed in $\eta$ (called \emph{s-channel}). 

For Virasoro minimal models, the fusion matrix always exists. We can show how it simplified the bootstrap equation. Consider the vectors:
\begin{equation}
    \bm{\lambda}(\eta)=\begin{pmatrix}
        \mathcal{F}(\mathds{1}|\eta) \\
        \mathcal{F}(\epsilon|\eta) 
    \end{pmatrix} \ , \qquad \bar{\bm{\lambda}}(\bar{\eta})=\begin{pmatrix}
        \bar{\mathcal{F}}(\mathds{1}|\bar{\eta}) \\
        \bar{\mathcal{F}}(\epsilon|\bar{\eta}) 
    \end{pmatrix} \ ,
\end{equation}
then there exists a fusion matrix $\mathbb{F}$ such that:
\begin{equation}
    \bm{\lambda}(1-\eta)=\mathbb{F}\, \bm{\lambda}(\eta) \ , \qquad \bar{\bm{\lambda}}(1-\bar{\eta})=\mathbb{F}\, \bar{\bm{\lambda}}(\bar{\eta}) \ .
\end{equation}
We can also define the coefficient matrix:
\begin{equation}
    \mathbb{C}=\begin{pmatrix}
        1 & 0 \\
        0 & C_{\sigma \sigma \epsilon}^2
    \end{pmatrix} \ ,
\end{equation}
and in this notation the bootstrap equation for the Ising model reads:
\begin{equation}
   \bar{\bm{\lambda}}^{\mathrm{T}}(\eta) \, \mathbb{C} \, \bm{\lambda}(\eta)=\bar{\bm{\lambda}}^{\mathrm{T}}(1-\eta) \,\mathbb{C} \,  \bm{\lambda}(1-\eta)=\bar{\bm{\lambda}}^{\mathrm{T}}(\eta) \,\mathbb{F}^{\mathrm{T}} \, \mathbb{C}\, \mathbb{F} \, \bm{\lambda}(\eta) \ .
\end{equation}
Here we can appreciate the introduction of the fusion matrix: in this formalism, the bootstrap problem is simply rewritten as an algebraic, matrix equation:
\begin{equation} \label{eq: matrix eq}
    \mathbb{C}=\mathbb{F}^{\mathrm{T}}\, \mathbb{C} \, \mathbb{F} \ .
\end{equation}

We can now proceed to deriving the fusion matrix of the Ising model. We start by considering the conformal blocks in the t-channel:
\begin{equation}
   \mathcal{F}(\mathds{1}|1-\eta)=\frac{\sqrt{1+\sqrt{1-\eta }}+\sqrt{1-\sqrt{1-\eta }}}{2\left[(1-\eta)\eta\right]^{\frac{1}{8}}} \ , \qquad  \mathcal{F}(\epsilon|1-\eta)=\frac{\sqrt{1+\sqrt{1-\eta }}-\sqrt{1-\sqrt{1-\eta }}}{\left[(1-\eta)\eta\right]^{\frac{1}{8}}} \ .
\end{equation}
By using the algebraic identity:
\begin{equation}
    \sqrt{1 \pm \sqrt{1-\eta}}=\frac{1}{\sqrt{2}}\left( \sqrt{1+\sqrt{\eta}} \pm \sqrt{1-\sqrt{\eta}} \right) 
\end{equation}
we can write down the following identity between t-channel and s-channel Virasoro conformal blocks:
\begin{equation}
   \bm{\lambda}(1-\eta)=\frac{1}{\sqrt{2}}\begin{pmatrix}
        1 & 1/2 \\
        2 & -1 
    \end{pmatrix}\bm{\lambda}(\eta) \ .
\end{equation}
From the expression above we immediately read the fusion matrix:
\begin{equation} \label{eq: Ising fusion matrix}
    \mathbb{F}=\frac{1}{\sqrt{2}}\begin{pmatrix}
        1 & 1/2 \\
        2 & -1 
    \end{pmatrix} 
\end{equation}
and  solve the matrix equation \eqref{eq: matrix eq}, leading to the solution of the bootstrap problem:
\begin{equation}
    C_{\sigma \sigma \epsilon}=\frac{1}{2} \ ,
\end{equation}
where we chose the positive, standard sign convention. 

There is one last comment. Once we know all the structure constants, one could re-define the Virasoro conformal blocks as follows:
\begin{equation}
    \mathcal{F}(\mathds{1}|\eta) \to \tilde{\mathcal{F}}(\mathds{1}|\eta)=\mathcal{F}(\mathds{1}|\eta) \ , \quad \mathcal{F}(\epsilon|\eta) \to \tilde{\mathcal{F}}(\epsilon|\eta)=C_{\sigma \sigma \epsilon}\mathcal{F}(\epsilon|\eta) \ .
\end{equation}
The fusion matrix changes accordingly to this redefinition:
\begin{equation}
    \tilde{\mathbb{F}}=\frac{1}{\sqrt{2}}\begin{pmatrix}
        1 & 1 \\
        1 & -1 
    \end{pmatrix} \ .
\end{equation}
In this form, the fusion matrix is usually known as the $F$-matrix of the \emph{Ising fusion category} \cite{Kitaev:2005hzj}.

\subsubsection{\texorpdfstring{$\mathcal{M}(2,5)$}{M(2,5)}: the critical Lee--Yang model} 
Although the Ising model is the easiest unitary minimal model, it is not the simplest minimal model after the trivial CFT: in fact, there is a model which does not fall into the unitary series, but accounts for only two primary operators. This is the $\mathcal{M}(2,5)$ model minimal model, also labelled as the critical \emph{Lee--Yang model} \cite{Yang:1952be,Lee:1952ig,Fisher:1978pf,Cardy:1985yy}, with Kac table given by:
\begin{equation}
    \KacTable{2}{5}{
    1/1/{\; \mathds{1}},
    1/2/{\; \Phi}
}
\end{equation}
where the primaries are:
\begin{equation}
    \phi_{1,1}=\mathds{1} \ , \quad \phi_{1,2}=\Phi \ .
\end{equation}
The central charge and the non-trivial conformal weight read as follows:
\begin{equation}
    c=-\frac{22}{5} \ , \qquad  h_{\Phi}=-\frac{1}{5} \ .
\end{equation}
Negative central charge and conformal weights are a clear smoking gun of non-unitarity. However, the Lee-Yang model is still a well-defined minimal model, with interesting applications. We have only one non-trivial fusion to consider:
\begin{equation}
    \Phi \times \Phi = \mathds{1}+\Phi \ .
\end{equation}

\begin{exercise}
    \textbf{Lee-Yang model bootstrap}\\
    Following the strategy adopted for the Ising model, compute the structure constant $C_{\Phi \Phi \Phi}$ by solving the bootstrap equation.
    \begin{itemize}
        \item[i.] To solve the BPZ equation, it is convenient to rewrite the Virasoro conformal blocks as: 
        \begin{equation}
            \mathcal{F}(p|\eta)=\left[\eta(1-\eta)\right]^{-h_{\Phi}-h_{\Phi}+h_p} \mathcal{H}(p|\eta) \ ,
        \end{equation}
        and then solve for $\mathcal{H}(p|\eta)$ \ .
        \item[ii.] It is convenient to know the hypergeometric function:
        \begin{equation}
           f(y)= {}_2F_1 (a,b; c;y) \ .
        \end{equation}
        This is the solution of the hypergeometric differential equation:
        \begin{equation} \label{eq: hyper eq}
            y(1-y)\partial_{y}^2 f(y)+[c-(a+b+1)y]\partial_{y} f(y)-ab f(y)=0 \ .
        \end{equation}
        \item[iii.] The hypergeometric function enjoys the following identity:
        \begin{align}
{}_2F_1(a,b;c;y) 
&=
\frac{\Gamma(c)\Gamma(c-a-b)}
{\Gamma(c-a)\Gamma(c-b)}
\,{}_2F_1(a,b;a+b+1-c;1-y)
\nonumber\\[2mm]
&\quad
+
\frac{\Gamma(c)\Gamma(a+b-c)}
{\Gamma(a)\Gamma(b)}
(1-y)^{c-a-b}
\,{}_2F_1(c-a,c-b;1+c-a-b;1-y) \ , \label{eq: other id}
\end{align}
and it follows the Euler transformation:
\begin{equation} \label{eq: euler}
    {}_2F_1(a,b;c;z)
=
(1-z)^{c-a-b}
\,{}_2F_1(c-a,c-b;c;z) \ .
\end{equation}
    \end{itemize}
\end{exercise}
\begin{solution}
In this exercise we focus on the four-point function:
\begin{equation}
    \langle \Phi(z_1, \bar{z}_1) \Phi(z_2, \bar{z}_2)\Phi(z_3, \bar{z}_3)\Phi(z_4, \bar{z}_4) \rangle \ .
\end{equation}
 Since $\Phi=\phi_{1,2}$, we know there is a level-2 null state in the Verma module of $\Phi$. Since $c=-\frac{22}{5}$ and $h=-\frac{1}{5}$, we can specialize the general result \eqref{eq: gen level2 null} to:
\begin{equation}
    \left( L_{-1}^{2}-\frac{2}{5}L_{-2}\right)\left| -\frac{1}{5} \right \rangle =\left( L_{-1}^{2}-\frac{2}{5}L_{-2}\right) \Phi(0)\ket{0} \ .
\end{equation}
This immediately leads to the BPZ equation:
\begin{equation}
    \left(\mathcal{L}_{-1}\mathcal{L}_{-1}-\frac{2}{5}\mathcal{L}_{-2}\right)\langle \Phi(z_1) \Phi(z_2) \Phi(z_3) \Phi(0) \rangle=0 \ ,
\end{equation}
which boils down to the differential equation:
\begin{equation} \label{eq: LY bpz}
G''(\eta)
+
\frac{2(1-2\eta)}{5\eta(1-\eta)}
G'(\eta)
+
\frac{2}{25\eta^2(1-\eta)^2}
G(\eta)
=0  \ .
\end{equation}
To solve this equation, it is convenient to adopt the ansatz suggested in the hints of the exercise:
\begin{equation}
    \mathcal{F}(\mathds{1}|\eta)=\eta^{\frac{2}{5}}(1-\eta)^{\frac{2}{5}} \mathcal{H}(\mathds{1}|\eta) \ , \quad \mathcal{F}(\Phi|\eta)=\eta^{\frac{1}{5}}(1-\eta)^{\frac{1}{5}} \mathcal{H}(\Phi|\eta) \ .
\end{equation}
The BPZ equation for $\mathcal{H}(\mathds{1}|\eta)$ reads:
\begin{equation}
    (1-\eta ) \eta  \mathcal{H}''(\mathds{1}|\eta)+\frac{6}{5} (1-2 \eta ) \mathcal{H}'(\mathds{1}|\eta)-\frac{12}{25} \mathcal{H}(\mathds{1}|\eta)=0 \ .
\end{equation}
We managed to reduce the BPZ equation to the hypergeometric differential equation \eqref{eq: hyper eq}. Adopting a completely analogous procedure for the conformal block of $\Phi$, we can identify the Virasoro conformal blocks:
\begin{equation}
    \mathcal{F}(\mathds{1}|\eta)=\eta^{\frac{2}{5}}(1-\eta)^{\frac{2}{5}} {}_2F_1 \left(\frac{3}{5},\frac{4}{5}; \frac{6}{5};\eta\right) \ , \quad \mathcal{F}(\Phi|\eta)=\eta^{\frac{1}{5}}(1-\eta)^{\frac{1}{5}} {}_2F_1 \left(\frac{1}{5},\frac{2}{5}; \frac{4}{5};\eta\right) \ .
\end{equation}
To write down the fusion matrix $\mathbb{F}$, we make use of the identities \eqref{eq: other id} and \eqref{eq: euler}, obtaining:
\begin{equation}
    \bm{\lambda}(\eta)=\begin{pmatrix}
        - f_1 & f_2 \\
        f_3 & f_1 
    \end{pmatrix} \bm{\lambda}(1-\eta) \ ,
\end{equation}
where the entries are given by ratios of Gamma functions:
\begin{equation}
    f_1=\frac{\Gamma\left(\frac{1}{5}\right)\Gamma\left(\frac{4}{5}\right)}
{\Gamma\left(\frac{2}{5}\right)\Gamma\left(\frac{3}{5}\right)} \ , \quad f_{2}=\frac{\Gamma\left(\frac{6}{5}\right)\Gamma\left(\frac{1}{5}\right)}
{\Gamma\left(\frac{3}{5}\right)\Gamma\left(\frac{4}{5}\right)} \ , \quad f_{3}=\frac{\Gamma\left(\frac{4}{5}\right)\Gamma\left(-\frac{1}{5}\right)}
{\Gamma\left(\frac{1}{5}\right)\Gamma\left(\frac{2}{5}\right)} \ .
\end{equation}
In particular, notice that:
\begin{equation}
    f_2 f_3+f_1=0 \ .
\end{equation}
Moreover, if we consider the identity
\begin{equation}
    \Gamma(x)\Gamma(1-x)=\frac{\pi}{\sin(\pi x)} \ ,
\end{equation}
this leads to a simplification of the $f_1$ coefficient:
\begin{equation}
    f_1= 2 \cos \left(\frac{\pi}{5} \right)=\varphi \ ,
\end{equation}
where $\varphi$ is the golden ratio $\varphi=\frac{1+\sqrt{5}}{2}$.
The fusion matrix is given by the inverse of the matrix identified above:
\begin{equation}
  \mathbb{F}=  \begin{pmatrix}
    -\varphi & f_2 \\
    f_3 & \varphi
    \end{pmatrix}^{-1}= \frac{1}{\varphi(1-\varphi)} \begin{pmatrix}
    \varphi & -f_2 \\
    -f_3 & -\varphi
    \end{pmatrix}=\begin{pmatrix}
    -\varphi & f_2 \\
    f_3 & \varphi
    \end{pmatrix} \ .
\end{equation}
Once we define the coefficient matrix:
\begin{equation}
    \mathbb{C}=\begin{pmatrix}
        1 & 0 \\
        0 & C_{\Phi \Phi \Phi}^2 
    \end{pmatrix} 
\end{equation}
we are finally able to solve the bootstrap equation, written as in the equation \eqref{eq: matrix eq}: the solution reads:
\begin{equation}
         C_{\Phi \Phi \Phi}^2=\frac{f_2}{f_3}=-\frac{
\Gamma^3\!\left(\frac15\right)\Gamma\!\left(\frac25\right)
}{
25\,\Gamma\!\left(\frac35\right)\Gamma^3\!\left(\frac45\right)
} \ .
\end{equation}
In particular, choosing the standard convention, the coefficient evaluates to:
\begin{equation}
    C_{\Phi \Phi \Phi}=\frac{i}{5} \sqrt{\frac{
\Gamma^3\!\left(\frac15\right)\Gamma\!\left(\frac25\right)
}{
\Gamma\!\left(\frac35\right)\Gamma^3\!\left(\frac45\right)
}}\approx i \,  1.91131 \dots 
\end{equation}
Given our previous choices of two-point functions normalization, the structure constant can be an imaginary number, since the model is non-unitary. Finally, we can redefine the fusion matrix by absorbing the structure constants into the Virasoro conformal blocks, obtaining:
\begin{equation}
    \tilde{\mathbb{F}}= \begin{pmatrix}
    -\varphi & i \sqrt{\varphi} \\
    i\sqrt{\varphi} & \varphi
    \end{pmatrix} \ ,
\end{equation}
which also appears in the definition of the \emph{Lee--Yang category} \cite{Bakalov:2001,Kitaev:2005hzj}.
\end{solution}

\subsubsection{\texorpdfstring{$\mathcal{M}(4,5)$}{M(4,5)}: the tri-critical Ising model}
The final minimal model we want to consider is the next in the unitary series after the Ising model, i.e., the tri-critical Ising model \cite{Friedan:1983xq,Qiu:1986if,DiFrancesco:1997nk}, denoted by $\mathcal{M}(4,5)$. Its Kac table reads:
\begin{equation}
    \KacTable{4}{5}{
    1/1/{\; \mathds{1}},
    2/1/{\; \sigma'},
    2/2/{\; \sigma},
    3/1/{\; \epsilon''},
    3/2/{\; \epsilon'},
    3/3/{\; \epsilon}
}
\end{equation}
This model has 6 primaries denoted by:
\begin{equation}
    \phi_{1,1}=\mathds{1} \ , \quad \phi_{2,1}=\sigma' \ , \quad \phi_{2,2}=\sigma \ , \quad \phi_{3,1}=\epsilon'' \ , \quad \phi_{3,2}=\epsilon' \ , \quad \phi_{3,3}=\epsilon \ .
\end{equation}
The central charge and the non-trivial conformal weights are given by:
\begin{equation}
    c=\frac{7}{10}  \ , \qquad h_{\sigma}=\frac{3}{80} \ , \quad  h_{\sigma'}=\frac{7}{16} \ ,\quad  h_{\epsilon}=\frac{1}{10} \ , \quad h_{\epsilon'}=\frac{3}{5} \ , \quad  h_{\epsilon''}=\frac{3}{2}  \ .
\end{equation}
The complete set of fusion rules is given by:
\begin{align*}
\epsilon \times \epsilon
    &= \mathds{1} + \epsilon' &
\epsilon \times \epsilon'
    &= \epsilon + \epsilon'' &
\epsilon \times \epsilon''
    &= \epsilon' &
\epsilon' \times \epsilon'
    &= \mathds{1} + \epsilon' &
\epsilon' \times \epsilon''
    &= \epsilon \\
\epsilon'' \times \epsilon''
    &= \mathds{1} &
\epsilon \times \sigma
    &= \sigma + \sigma' &
\epsilon \times \sigma'
    &= \sigma &
\epsilon' \times \sigma
    &= \sigma + \sigma' &
\epsilon' \times \sigma'
    &= \sigma \\
\epsilon'' \times \sigma
    &= \sigma &
\epsilon'' \times \sigma'
    &= \sigma' &
\sigma \times \sigma
    &= \mathds{1} + \epsilon + \epsilon' + \epsilon'' &
\sigma \times \sigma'
    &= \epsilon + \epsilon' &
\sigma' \times \sigma'
    &= \mathds{1} + \epsilon'' .
\end{align*}
\begin{exercise}
    \textbf{Emergent supersymmetry}\\
    In a 2D CFT with $\mathcal{N}=1$ supersymmetry, the stress tensor $T(z)$ can be promoted to a super-stress tensor $\mathcal{T}(z,\theta)$, where $\theta$ is a Grassmann coordinate; the super-stress tensor decomposes as follows:
    \begin{equation}
        \mathcal{T}(z,\theta)=-\frac{1}{2}G(z)+\theta \, T(z) \ .
    \end{equation}
    The symmetry enhancement is encoded in the super-OPE:
    \begin{equation} \label{eq: super OPE}
        \mathcal{T}(z_{1},\theta_{1}) \mathcal{T}(z_{2},\theta_{2})=\frac{c/6}{Z_{12}^3}+\frac{3}{2}\frac{\theta_{12}}{Z_{12}^2}\mathcal{T}(z_{2},\theta_{2})+\frac{1}{2 Z_{12}} D\mathcal{T}(z_{2},\theta_{2})+\frac{\theta_{12}}{Z_{12}}\partial \mathcal{T}(z_{2},\theta_{2})+\mathrm{reg.} \  ,
    \end{equation}
    where $D=\partial_{\theta}+\theta \partial$ is the super-derivative, $Z_{12}=z_{1}-z_{2}-\theta_1 \theta_2$, and $\theta_{12}=\theta_1-\theta_2$.
    \begin{enumerate}
        \item Decompose the super-OPE into the OPEs $T(z)T(0)$, $T(z)G(0)$, and $G(z)G(0)$. Verify that $G(z)$ is a primary of weight $h_{G}=3/2$.
        \item Consider the fusion rules of the tri-critical Ising model and show that $\epsilon''$ enhances conformal symmetry introducing $\mathcal{N}=1$ supersymmetry \cite{Friedan:1984rv,Qiu:1986if,Bae:2020xzl}.
        \item Can this be achieved if the minimal model is diagonal?
    \end{enumerate}
\end{exercise}
\begin{solution}
    \begin{enumerate}
        \item To decompose the OPE we need to organize it in terms of polynomials in the Grassmann variables. In particular, consider that: 
        \begin{equation}
            \frac{1}{Z_{12}^n}=\frac{1}{z_{12}^n}\left(1+n\frac{\theta_1 \theta_2}{z_{12}}\right) \ , 
        \end{equation}
        hence the super-stress tensor OPE can be expanded as follows:
        \begin{align*}
            \frac{1}{4}G(z_1)G(z_2)&+\frac{1}{2}\theta_2 G(z_1)T(z_2)-\frac{1}{2}\theta_1 T(z_1)G(z_2)+\theta_1 \theta_2 T(z_1)T(z_2)
            \\&=\left[\frac{c/6}{z_{12}^3}+\frac{1}{2 z_{12}}T(z_2)\right]+\frac12 \theta_2 \left[\frac{3/2}{ z_{12}^2}G(z_2)+\frac{1}{2 z_{12}}\partial G(z_2)\right]\\&-\frac12 \theta_{1}\left[\frac{3/2}{ z_{12}^2}G(z_2)+\frac{1}{ z_{12}}\partial G(z_2)\right]\\
            &+\theta_1 \theta_2\left[\frac{c/2}{z_{12}^4}+\frac{2}{z_{12}^2}T(z_2)+ \frac{1}{z_{12}} \partial T(z_2)\right]+\mathrm{reg.} 
        \end{align*}
        which reduces to the OPEs:
        \begin{align*}
            T(z_1)T(z_2)&=\frac{c/2}{z_{12}^4}+\frac{2}{z_{12}^2}T(z_2)+ \frac{1}{z_{12}} \partial T(z_2)+\mathrm{reg.} \ , \\
            T(z_1)G(z_2)&=\frac{3/2}{ z_{12}^2}G(z_2)+\frac{1}{ z_{12}}\partial G(z_2)+\mathrm{reg.} \ , \\
            G(z_1)G(z_2)&=\frac{2c/3}{z_{12}^3}+\frac{2}{z_{12}}T(z_2)  +\mathrm{reg.} \ .
        \end{align*}
        The first OPE is simply the stress tensor OPE dictated by the Virasoro algebra; the second OPE confirms that $G$ is a primary field of weight $h_{G}=\frac{3}{2}$, while the third OPE closes the supersymmetric extension of Virasoro generated by $T$ and $G$, which is called \emph{supercurrent}.
        \item The tri-critical Ising model contains for sure the $T(z)T(0)$ OPE, and by construction $\epsilon''$ is a primary of weight $3/2$. Following the fusion rule:
        \begin{equation}
            \epsilon'' \times \epsilon '' = \mathds{1} \ , 
        \end{equation}
        we can adapt the general formula and write the OPE:
        \begin{equation}
            \epsilon''(z)\epsilon''(0) =\frac{1}{z^{3}}+ \frac{1}{z} \beta_{\epsilon'' \epsilon''}^{\mathds{1}}(2,(2)) \; T(0)+\mathrm{reg.}   
        \end{equation}
        We need to compute the $\beta$ coefficient: we employ the master equation derived in Exercise~\ref{ex:ope-descendant-coefficients}, adapted to this setup:
        \begin{equation}
            \left[\mathcal{L}_{2}z^{-3}\right]_{z=1}=\beta_{\epsilon'' \epsilon''}^{\mathds{1}}(2,(2)) \,  \braket{2, (2), 0|2, (2), 0} \ .
        \end{equation}
        The matrix element evaluates to:
        \begin{equation}
            \braket{2, (2), 0|2, (2), 0}=\braket{0|[L_{2}, L_{-2}]|0}=\frac{c}{2} \ ,
        \end{equation}
        while the left-hand side evaluates to:
        \begin{equation}
            \left[\mathcal{L}_{2}z^{-3}\right]_{z=1}=\frac{3}{2} \ .
        \end{equation}
        In conclusion:
        \begin{equation}
            \beta_{\epsilon'' \epsilon''}^{\mathds{1}}(2,(2))=\frac{3}{c} \  ,
            \end{equation}
        so the $\epsilon'' (z) \epsilon''(0)$ OPE is fixed:
        \begin{equation}
            \epsilon'' (z) \epsilon''(0)=\frac{1}{z^3}+\frac{3/c}{z}T(0)+\mathrm{reg.}
        \end{equation}
        To recover the supercurrent OPE, it is sufficient to redefine $\epsilon''$:
        \begin{equation}
            G(z)=\sqrt{\frac{2c}{3}} \epsilon''(z) \ .
        \end{equation}
        \item The diagonal tri-critical Ising model cannot be supersymmetric, since it contains the primary field $\epsilon''(z)$ with weights $(h, \bar{h})=(3/2, 3/2)$, but it cannot contain holomorphic (or anti-holomorphic) supercurrents $G(z), \bar{G}(\bar{z})$, with weights respectively $(h, \bar{h})=(3/2, 0)$ and $(h, \bar{h})=(0,3/2)$.
    \end{enumerate}
\end{solution}
\subsection{Summary and further reading}
These lectures were motivated by two goals: to introduce the basic tools and models needed for the other courses, and to provide a pedagogical introduction to 2D CFTs for readers approaching the subject for the first time. Although self-contained, they only scratch the surface of this rich subject. We conclude by suggesting four directions for further study that develop the connections between conformal symmetry and integrability beyond the material covered in these notes.

\paragraph{Affine current algebras and Wess--Zumino--Witten models.}
The Virasoro algebra might not exhaust the chiral symmetry of a CFT. Wess--Zumino--Witten (WZW) models provide a family of interacting theories whose holomorphic currents generate an \emph{affine Lie algebra}. For a compact simple Lie algebra $\mathfrak{g}$ at positive integer level $k$, the Sugawara construction expresses the stress tensor in terms of these currents and fixes the central charge to:
\begin{equation}
c=\frac{k\,\dimtext\mathfrak{g}}{k+h^\vee} \ ,
\end{equation}
where $h^\vee$ is the dual Coxeter number. The additional structure not only makes WZW models a very interesting topic from a mathematical perspective, but also provides computational leverage: for example, the additional Ward identities lead to the Knizhnik--Zamolodchikov (KZ) equations, which further constrain the chiral correlation functions \cite{DiFrancesco:1997nk, Ginsparg:1988ui, Eberhardt:2019WZW}.

\paragraph{$\mathcal{W}$-algebras and $\mathcal{W}$-minimal models.}
A different extension of Virasoro symmetry introduces holomorphic currents of higher spin. For example, the $\mathcal{W}_N$ algebra is generated by currents of spins $2,3,\ldots,N$, with the stress tensor providing the spin-$2$ generator. The OPEs defining $\mathcal{W}$-algebras generally contain \emph{non-linear} composite fields, defined via \emph{normal ordering}. In the $\mathcal{W}_N$ case, the unitary minimal series has central charges:
\begin{equation}
    c=(N-1)\left[1-\frac{N(N+1)}{p(p+1)}\right] \ ,
\qquad p=N+1,N+2,\ldots \ ,
\end{equation}
recovering the unitary Virasoro series \eqref{eq: unitary series} for $N=2$. These theories extend the null-state and fusion methods developed in these notes, with finitely many primary representations of the extended chiral algebra \cite{Zamolodchikov:1985wn, Bouwknegt:1992wg}. 

\paragraph{Quantum Korteweg--de Vries and integrable structures within CFT.}
The Virasoro algebra itself supports an integrable structure: suitable integrals of local polynomials in the stress tensor and its derivatives define infinitely many mutually commuting charges. For instance, on a cylinder of circumference $2\pi$, the first holomorphic charges can be normalized as:
\begin{equation}
    I_1=L_0-\frac{c}{24} \ ,
\qquad
I_3=
2\sum_{n=1}^{\infty}L_{-n}L_n
+L_0^2-\frac{c+2}{12}L_0
+\frac{c(5c+22)}{2880} \ ,
\end{equation}
and belong to the quantum Korteweg--de Vries (KdV) hierarchy,
$[I_{2r-1},I_{2s-1}]=0$.
Their simultaneous eigenvalues distinguish states within the same Verma module beyond the conformal weight alone \cite{Bazhanov:1994ft, Dorey:2007zx}.

\newpage
\section{The S-matrix bootstrap in 1+1 dimensions}
\label{sec:Smat}
Integrable quantum field theories (IQFTs) in 1+1 dimensions are characterised by an infinite hierarchy of mutually commuting higher-spin conserved charges. These charges generate momentum-dependent translations of asymptotic wave packets, which imply that scattering is elastic and factorised~\cite{Shankar:1977cm, Parke:1980ki}. Consequently, the two-body S-matrix is the fundamental building block from which all multiparticle scattering amplitudes can be constructed.

Combined with suitable assumptions about the analytic structure and particle spectrum, the constraints of unitarity, generalised unitarity, crossing symmetry, fusion and the Yang-Baxter equation can then be used to obtain exact, non-perturbative expressions for two-body S-matrices~\cite{Zamolodchikov:1978xm}. Once these are known, the scattering problem is completely solved. This approach to determining exact S-matrices is known as the \textit{analytic S-matrix bootstrap}\footnote{To distinguish it from the numerical S-matrix bootstrap approach developed more recently~\cite{Paulos:2016but}.} and has been successfully applied to a wide range of interacting theories in 1+1 dimensions.

The bootstrap programme can be carried out in theories with either diagonal or non-diagonal scattering. In the former case, the outgoing particles retain not only the masses and momenta of the incoming particles, but also their individual identities. Following a standard convention in the literature, we refer to such models as \textit{purely elastic} IQFTs. In theories with non-diagonal scattering, by contrast, particle flavours can change within symmetry multiplets, while the set of masses and momenta remains unchanged. Additional symmetries can then be used, together with the constraints discussed above, to determine the corresponding S-matrices. This symmetry-based approach dates back to~\cite{Bernard:1990ys} and has been widely used in more recent years to construct worldsheet S-matrices for various string theories (see e.g.~\cite{Arutyunov:2009ga,Beisert:2010jr, Demulder:2023bux}).

The first part of this chapter introduces the bootstrap approach to constructing the S-matrix. Sections~\ref{subs:Davide1p1dKin} and~\ref{subs:DavideConsChar} describe the kinematical constraints imposed by higher-spin conserved charges. Section~\ref{sec:Davide_fac_sc} introduces the Zamolodchikov-Faddeev (ZF) algebra~\cite{Zamolodchikov:1978xm, Faddeev:1980zy}, which provides an algebraic framework for formulating the defining properties of the S-matrix. In section~\ref{sec:Davide_matrix_form}, we introduce the matrix formalism used to describe non-purely elastic S-matrices. The fusion relations, crossing equations and generalised crossing equations are presented in sections~\ref{sec:Davide_poles}, \ref{sec:Davide_crossing} and~\ref{sec:generalised_crossing}, respectively. Our treatment of generalised crossing follows~\cite{Frolov:2025ozz}, with earlier results appearing in~\cite{Copetti:2024rqj,Copetti:2024dcz} and related observations already made in~\cite{Colomo:1991gw}. Finally, section~\ref{sec:Davide_add_sym} discusses the additional constraints imposed on the S-matrix by parity, charge conjugation and time reversal.

Although integrability does not require conformal invariance, many IQFTs in 1+1 dimensions can be obtained as relevant deformations of conformal field theories. From this perspective, their higher-spin conserved charges can be understood as remnants of the conserved quantities associated with the chiral symmetry of the underlying CFT. When sufficiently many of these charges survive the deformation, integrability provides powerful tools for determining the spectrum and scattering amplitudes away from the conformal point. A landmark example is Alexander Zamolodchikov's study of the scaling limit of the critical Ising model perturbed by a magnetic field~\cite{Zamolodchikov:1989fp, Zamolodchikov:1989hfa}. These results paved the way for the study of integrable deformations of many other CFTs describing universality classes of two-dimensional critical phenomena. While the critical points themselves are described by CFTs, suitable relevant perturbations generate renormalisation group flows that preserve integrability and admit an exact treatment. This provides a bridge between the models studied in this chapter and those considered in Chapter~\ref{sec:cft2}.

In the second part of this chapter, we apply the analytic bootstrap approach to determine the S-matrices of several massive IQFTs. More specifically, in section~\ref{sec:Davide_E8} 
we revisit the construction of the $E_8$ scattering theory describing the critical Ising field theory perturbed by a magnetic field.  This celebrated example of a purely elastic IQFT illustrates many of the properties derived in the first part of the chapter. In sections~\ref{sec:Davide_sym_inel_Smat} and~\ref{sec:Davide_N2susy} we introduce an integrable theory with non-diagonal scattering and determine its S-matrix using symmetry constraints. Finally, in section~\ref{sec:Davide_mod_cr} we discuss a model obeying the generalised crossing equations earlier derived in section~\ref{sec:generalised_crossing}. 
The relevant symmetry structure is described by non-invertible symmetries rather than conventional group symmetries, as discussed in~\cite{Copetti:2024rqj,Copetti:2024dcz}.
This discussion connects the present chapter with Chapter~\ref{sec:noninv}. We conclude in section~\ref{sec:Davide_further_readings}, providing a non-exhaustive list of uncovered topics.

\subsection{1+1 dimensional kinematics}
\label{subs:Davide1p1dKin}

In this chapter, we will focus on massive theories in 1+1 dimensions with particles having the following type of dispersion relation
\begin{equation}
\label{eq:Davide_rel_dispersion}
E_j^2 - P_j^2 = m_j^2 \,.
\end{equation}
Here, $j$ corresponds to the type of particle, to which we associated a mass $m_j$, an energy $E_j$, and a momentum $P_j$. Because of the dispersion relation~\eqref{eq:Davide_rel_dispersion} it is convenient to express the energy and momentum of a massive relativistic particle as follows
\begin{equation}
\label{eq:Davide_onshell_paramet}
E_j= m_j \cosh \theta_j \,, \qquad P_j= m_j \sinh \theta_j \,.
\end{equation}
Particles having energies and momenta satisfying this parameterisation are called \textit{on-shell} and the parameter $\theta_j$ is called \textit{rapidity}. It is often useful to parameterise the particle kinematics in terms of light-cone components, $p_j$ and $\bar{p}_j$, which are connected to the energy and momentum as follows
\begin{equation}
p_j=E_j+P_j \,, \qquad \bar{p}_j=E_j-P_j \,.
\end{equation}
Using these components, the on-shell parameterisation becomes
\begin{equation}
\label{eq:Davide_light_cone_comp}
p_j=m_j e^{\theta_j} \,, \qquad \bar{p}_j=m_j e^{-\theta_j} \,.
\end{equation}

For the kinematics to be physical, the energy must be positive and $\theta_j$ must be real. More specifically, a single particle moving to the right has a rapidity $\theta_j>0$, while a single particle moving to the left has $\theta_j<0$. Despite this fact, the relations in~\eqref{eq:Davide_onshell_paramet} can be continued to any value of $\theta_j$ in the complex plane and considering this analytic continuation is important to understand many properties of the scattering (we will return to this later).
We represent a state associated to a particle of type $j$ and carrying a rapidity $\theta$ by a creation operator acting on the vacuum
\begin{equation}
\zfa^\dagger_{j}(\theta) |0 \rangle \,.
\end{equation}
We define an $n$-particle state by
\begin{equation}
\label{eq:Davide_Free_n_particle_state}
\zfa^\dagger_{a_1}(\theta_1) \zfa^\dagger_{a_2}(\theta_2) \ldots \zfa^\dagger_{a_n}(\theta_n) | 0 \rangle \,.
\end{equation}
Such a state is composed of $n$ possibly-different particles of types $a_1,\ldots, a_n$, carrying rapidities $\theta_1,\ldots, \theta_n$. 
We should imagine each
particle to be spread around a certain time-dependent position, with a momentum smeared around the central value given by the corresponding rapidity.
The state is then a collection of wave packets. As long as the distance between the different wave packets is much bigger than the interaction scale of the model it makes sense to think of the state in~\eqref{eq:Davide_Free_n_particle_state} as a free state. 
In the following, we restrict to massive theories, for which the interaction has a finite length. We are interested in the transition probability that a state subject to no interaction in the far past ($t \to -\infty$) evolves into another free state in the far future ($t \to +\infty$). Since we require that the particles do not interact in the far past, then at $t=-\infty$ they must be located on the spatial line following the decreasing order of their rapidities
\begin{equation}
\label{eq:Davide_in_state}
\zfa^\dagger_{a_1}(\theta_1) \zfa^\dagger_{a_2}(\theta_2) \ldots \zfa^\dagger_{a_n}(\theta_n) | 0 \rangle \,, \qquad \theta_1> \dots > \theta_n \,.
\end{equation}
Here, the order of the operators is important; it means that the particle of rapidity $\theta_1$ is to the left of the particle of rapidity $\theta_2$ and so on.
Similarly, for $t \to +\infty$ the state must be free of any interactions. If the outgoing state is composed of $m$ particles, with rapidities $\theta'_1>\theta'_2> \dots >\theta'_m$, then we will represent such an outgoing state by
\begin{equation}
\label{eq:Davide_out_state}
\zfa^\dagger_{b_m}(\theta'_m)  \ldots \zfa^\dagger_{b_2}(\theta'_2) \zfa^\dagger_{b_1}(\theta'_1) | 0 \rangle \,, \qquad \theta'_1> \dots > \theta'_m \,.
\end{equation}
Assuming asymptotic completeness, any intermediate state can equivalently be expanded in the in- or out-basis. Moreover, there exists a change of basis through which it is possible to write each element of the basis of in-states as a linear combination of out-states (and vice-versa). Usually, a state taking a simple form when it is written in the in-basis becomes a very complicated object after it is written in the basis of out-states. This reflects the fact that eigenstates of the free Hamiltonian in the far past become, in the far future, complicated superpositions of out-states; contrarily, simple eigenstates of the free Hamiltonian in the far future were complicated superpositions of in-states in the far past.
The matrix of the change of basis, describing the evolution between incoming- and outgoing-states, is called the `S-matrix'. Given an incoming state defined in~\eqref{eq:Davide_in_state}, with rapidities $\theta_1>\theta_2>\ldots>\theta_n$,
it can be written on the basis of the out-states~\eqref{eq:Davide_out_state} as
\begin{equation}
\begin{split}
\label{eq:Davide_changing_basis}
&\zfa^\dagger_{a_1}(\theta_1) \ldots \zfa^\dagger_{a_n}(\theta_n) | 0 \rangle =\\
&\sum_{m=2}^{+\infty} \ \ \int_{\theta'_m<\ldots < \theta'_1} d\theta'_m \ldots d\theta'_1 S_{a_1, \ldots, a_n}^{b_1,\ldots,b_m}(\theta_1,\ldots,\theta_n;\theta'_1,\ldots,\theta'_m) \zfa^\dagger_{b_m}(\theta'_m) \ldots \zfa^\dagger_{b_1}(\theta'_1) | 0 \rangle.
    \end{split}
\end{equation}
The absolute values squared of the different S-matrix elements 
$$
S_{a_1, \ldots, a_n}^{b_1,\ldots,b_m}(\theta_1,\ldots,\theta_n;\theta'_1,\ldots,\theta'_m)
$$ 
correspond to the probabilities that the initial state $\zfa^\dagger_{a_1}(\theta_1) \ldots \zfa^\dagger_{a_n}(\theta_n)$ evolves, after the interaction, into the different final states $\zfa^\dagger_{b_m}(\theta'_m) \ldots \zfa^\dagger_{b_1}(\theta'_1)$.
Not all the final states $\zfa^\dagger_{b_m}(\theta'_m) \ldots \zfa^\dagger_{b_1}(\theta'_1)$ are kinematically allowed. 
Usually, conserved quantities constrain the space of possible nonzero S-matrix elements. For example, the outcomes that do not satisfy energy and momentum conservation have zero S-matrix elements. 
Let $Q_1$ and $Q_{-1}$ be the light-cone operators of the momentum. These operators act on single-particle states as
\begin{equation}
Q_1 \zfa^\dagger_{a}(\theta)|0 \rangle= m_a e^\theta \zfa^\dagger_{a}(\theta) |0\rangle \hspace{5mm}, \hspace{5mm} Q_{-1} \zfa^\dagger_{a}(\theta) | 0 \rangle= m_a e^{-\theta} \zfa^\dagger_{a}(\theta) | 0 \rangle , 
\end{equation}
i.e. they are diagonal and have as eigenvalues the light-cone components~\eqref{eq:Davide_light_cone_comp}. Since $Q_1$ and $Q_{-1}$ are local charges, which means they can be written as integrals of local densities, their action on well-separated multi-particle wave packets behaves additively 
\begin{equation}
\label{energy_momentum_light_cone_opers_action_on_states_thesis}
Q_{\pm 1} \zfa^\dagger_{a_1}(\theta_1) \ldots \zfa^\dagger_{a_n}(\theta_n) | 0 \rangle= \bigl(m_{a_1} e^{\pm \theta_1}+\ldots+m_{a_n} e^{\pm \theta_n}\bigr) \zfa^\dagger_{a_1}(\theta_1) \ldots \zfa^\dagger_{a_n}(\theta_n) |0\rangle.
\end{equation}
Such charges are conserved in all the translation-invariant theories, so that the corresponding eigenvalues cannot change during the collisions; therefore the only nonzero S-matrix elements
\[
S_{a_1, \ldots, a_n}^{b_1,\ldots,b_m}(\theta_1,\ldots,\theta_n;\theta'_1,\ldots,\theta'_m)
\]
are those satisfying
$$
m_{a_1} e^{\pm \theta_1}+\ldots+m_{a_n} e^{\pm \theta_n}=m_{b_1} e^{\pm \theta'_1}+\ldots+m_{b_m} e^{\pm \theta'_m}.
$$

\subsection{Conserved charges}
\label{subs:DavideConsChar}

Beyond energy and momentum, certain theories possess an infinite tower of functionally-independent higher-spin conserved charges $Q_{s}$. 
If these charges are in involution, which means they all commute between one another (and with $Q_1$ and $Q_{-1}$), then they can be simultaneously diagonalized by a suitable basis of particle-states and the S-matrix can be exactly solved on this basis. In this sense, the theory is said to be `integrable'.
By `higher-spin' we mean that the commutator between
these operators and the generator $M$ of the Lorentz boosts is
\begin{equation}
\label{eq:Davide_M_Qs_comm}
[M,Q_s]=s Q_s,
\end{equation}
where the integer $s$ is called the `spin' of $Q_s$. We should recall that in 1+1 dimensions the Lorentz group has a single generator, which in Euclidean signature becomes a rotation in a plane.
Lorentz covariance fixes the rapidity dependence of the one-particle eigenvalues of $Q_{\pm s}$ to be $w_a^{(\pm s)}(\theta)=w_a^{(\pm s)}(0)e^{\pm s\theta}$. In the following we consider pairs of charges for which $w_a^{(-s)}(0)=w_a^{(s)}(0)$ for every particle species $a$, and denote their common value by $\gamma_a^{(s)}$. This holds, for example, when parity exchanges $Q_s$ and $Q_{-s}$ and preserves the particle species.
As a consequence of this fact, it is possible to show that the action of these charges on single-particle states is determined by
\begin{equation}
\label{eq:Davide_action_of_Qpms_on_single_part}
Q_s \zfa^\dagger_{a}(\theta) | 0 \rangle= \gamma^{(s)}_a e^{s \theta} \zfa^\dagger_{a}(\theta) | 0 \rangle \hspace{5mm}, \hspace{5mm} Q_{-s} \zfa^\dagger_{a}(\theta) | 0 \rangle= \gamma^{(s)}_a e^{-s\theta} \zfa^\dagger_{a}(\theta)  | 0 \rangle.
\end{equation}
\begin{exercise}
 Starting from~\eqref{eq:Davide_M_Qs_comm},
 derive the rapidity dependence of the one-particle eigenvalues in~\eqref{eq:Davide_action_of_Qpms_on_single_part}.
\end{exercise} 

\begin{solution}
Let $w^{(s)}_a(\theta)$ be a function of the rapidity defined by
\begin{equation}
Q_s \zfa^\dagger_{a}(\theta) | 0 \rangle= w^{(s)}_a(\theta) \zfa^\dagger_{a}(\theta) | 0 \rangle.
\end{equation}
Then, it holds that
\begin{equation}
\label{eq:Davide_was}
\delta(\theta-\theta') w^{(s)}_a(\theta)=\langle 0 | \zfa^{a}(\theta')   \ Q_s \ \zfa^\dagger_{a}(\theta) | 0 \rangle.
\end{equation}
In 1+1 dimensions, the action of the Lorentz group is very simple, being determined by rapidity translations: $\theta \to \theta + \lambda$, $\theta' \to \theta' + \lambda$. Under one of these transformations, the eigenvalue changes as follows
$$
\delta(\theta-\theta') w^{(s)}_a(\theta+\lambda)=\langle \zfa^{a}(\theta') | e^{\lambda M} \ Q_s \ e^{-\lambda M}  | \zfa_{a}(\theta) \rangle = \delta(\theta-\theta') e^{\lambda s } w^{(s)}_a(\theta),
$$
where equations~\eqref{eq:Davide_M_Qs_comm} and~\eqref{eq:Davide_was} have been used in the last equality. It follows that $w_a^{(s)}(\theta)=\gamma^{(s)}_a e^{s \theta}$.
\end{solution}

For the first part of these lectures, we will just consider local charges and their effect on the scattering, following the lines presented in~\cite{Zamolodchikov:1978xm}. 
If we label by $V$ the Hilbert space of the single particle states, over which these charges act as shown in~\eqref{eq:Davide_action_of_Qpms_on_single_part}, then their action can be trivially extended to multi particle states in $V \otimes V \otimes \ldots \otimes V$. 
The action of a charge $Q_s$ on multi particle states is usually referred to as the comultiplication $\Delta(Q_s)$. If $Q_s$ is local then it is characterized by a trivial comultiplication:
$$
\Delta(Q_s)=Q_s \otimes 1 \otimes \ldots \otimes 1 +1 \otimes Q_s \otimes \ldots \otimes 1 + \ldots+ 1 \otimes 1 \otimes \ldots \otimes Q_s
$$
so that its action on a multiparticle state $\zfa^\dagger_{a_1}(\theta_1) \ldots \zfa^\dagger_{a_n}(\theta_n)$ is determined by
\begin{equation}
\label{eq:Davide_action_Qs_on_multi_particle}
Q_{s} \zfa^\dagger_{a_1}(\theta_1) \ldots \zfa^\dagger_{a_n}(\theta_n) |0\rangle 
= \bigl(\gamma^{(s)}_{a_1} e^{s \theta_1}+\ldots+\gamma^{(s)}_{a_n} e^{s \theta_n}\bigr) \zfa^\dagger_{a_1}(\theta_1) \ldots \zfa^\dagger_{a_n}(\theta_n) |0\rangle.
\end{equation}
The simplest examples of these charges are the light-cone components of the energy and momentum operators previously defined. The effect of non-local charges is also very important: they are symmetries of the theory acting with non-trivial comultiplication on multi particle states.
Since the comultiplication is non-trivial, the $2$-to-$2$ S-matrix elements can be directly constrained by requiring the vanishing of $[Q_s,\hat{S}]$ on two-particle states~\cite{Bernard:1990ys,Luscher:1977uq}. The non-local charges belong to the mathematical framework of Hopf algebras, to which notably the Yangian group belongs. 
We will return to this topic later.

The action of the local charges on multi-particle states behaves as in~\eqref{eq:Davide_action_Qs_on_multi_particle}: since they are conserved during the scattering, an infinite set of conservation equations 
\begin{equation}
\label{eq:Davide_higher_spin_conservation}
\gamma^{(s)}_{a_1} e^{s \theta_1}+\ldots+\gamma^{(s)}_{a_n} e^{s \theta_n}=\gamma^{(s)}_{b_1} e^{s \theta'_1}+\ldots+\gamma^{(s)}_{b_m} e^{s \theta'_m}
\end{equation}
needs to be imposed. For $s=\pm1$ we have the usual energy-momentum conservation, with $\gamma_a^{(\pm1)}=m_a$.
The existence of such conservation laws, for infinitely-many different values of $s$, suggests that there are only trivial solutions of the scattering:
the number of particles has to be the same before and after the collision, $n=m$, and the sets of incoming- and outgoing-particles need to have the same quantum numbers. Although this argument is reasonable, it is only qualitative, since an infinite number of constraints does not automatically imply a trivial solution.
A more rigorous argument was presented in~\cite{Parke:1980ki}. In that paper, Stephen Parke argued that the existence of a pair of higher-spin charges in (1+1)-dimensional theories is sufficient alone to ensure the absence of production and the factorization of the scattering. 
In other words, after having chosen a particular order of the rapidities, for any conserved charge of spin $s$ the following relations need to hold 
$$
\theta_i=\theta'_i \hspace{5mm} \text{and} \hspace{5mm} \gamma_{a_i}^{(s)}=\gamma_{b_i}^{(s)} \ \forall \ i=1,\dots,n.
$$
This does not imply that the initial and the final particles have to be the same (i.e. $a_i=b_i$); they just need to have the same sets of quantum numbers ($\gamma_{a_i}^{(s)}=\gamma_{b_i}^{(s)}$) under these higher-spin representations of the Lorentz group. In particular the following conditions are satisfied:
\begin{itemize}
    \item the number of incoming particles has to be the same as the number of the outgoing ones;
    \item the sets of incoming and outgoing momenta are the same;
    \item any allowed $n\to n$ nonzero S-matrix factorises into the product of $2 \to 2$ S-matrices.
\end{itemize}
The Parke argument, through which the bullet points above can be more rigorously proved can be found in the lecture notes~\cite{Dorey:1996gd,Bombardelli:2016scq} or in the original paper~\cite{Parke:1980ki}. We invite the interested reader to solve the following exercise, which covers part of the proof given by Parke.

\begin{figure}
\begin{center}
\includegraphics[width=0.8\linewidth]{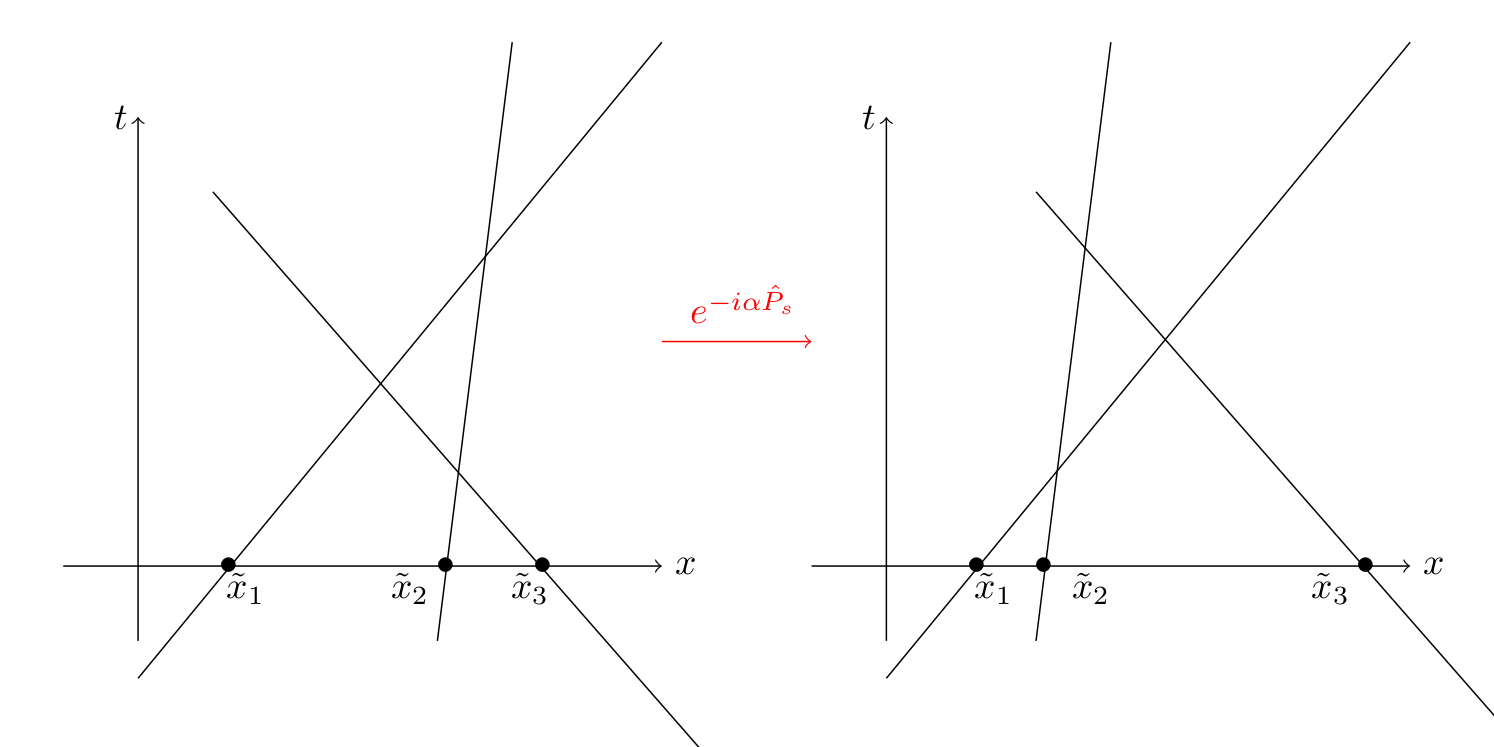}
\caption{Particle trajectories obtained by evolving $|\psi\rangle$ (left) and $e^{-i\alpha\hat{P}_s}|\psi\rangle$ (right) with the same Hamiltonian. The additive charge $\hat{P}_s$ shifts the centre of the $i$th packet by $\alpha s \tilde{P}^{s-1}_i$. For suitable momenta and $\alpha$, these relative displacements change the order of the collisions.}
\label{fig:Davide_changing_order_collisions}
\end{center}
\end{figure}

\begin{exercise}
Consider a single-particle wave-packet 
\begin{equation}
| \psi \rangle =  \left(\frac{2 a^2}{\pi} \right)^{1/4} \, \int^{+\infty}_{-\infty} dP \, e^{-a^2 (P - \tilde{P})^2} e^{- i P \tilde{x}} | P \rangle 
\end{equation}
having a momentum centered in $\tilde{P}$ at $t=0$, and spatial position centered at $\tilde{x}$. Here $| P \rangle$ is a momentum eigenvector, which in coordinate representation is 
\begin{equation}
\langle x | P \rangle = \frac{1}{\sqrt{2 \pi}} e^{i P x} \,.
\end{equation}
\begin{enumerate}
    \item Determine the action of $e^{-i \alpha \hat{P}}$ on the wave-packet. What is the role of $\alpha$?

    \item Assuming the free Hamiltonian to be
\begin{equation}
\hat{H} = \sqrt{\hat{P}^2 + m^2}\,,
\end{equation}
and $a$ to be large, determine the action of $e^{-i \alpha \hat{H}}$ on the wave-packet at the leading order in $1/a$. What is the role of $\alpha$ in this case?

\item Consider now a wave-packet composed of $n$ particles having momenta centered in $\tilde{P}_1$, \dots, $\tilde{P}_n$, with a width $1/a$, and spatial coordinate centered in $\tilde{x}_1<\tilde{x}_2<\dots\tilde{x}_n$, with $\tilde{x}_{i+1}-\tilde{x}_i \gg a$. Write down the wave function for this state.
Let $\hat{P}_s$ act additively on asymptotic multiparticle states, as in~\eqref{eq:Davide_action_Qs_on_multi_particle}. For this exercise, take its one-particle eigenvalue to be $P^s$, where $s\geq2$ is an integer.
Determine the action of $e^{-i \alpha \hat{P}_s}$ on the wave packet to leading order in $1/a$.

\item Suppose that $\hat{P}_s$ is a conserved charge for the interacting theory. What does its action on the wave packets imply about the dependence of the scattering amplitude on the order of pairwise collisions?
\end{enumerate}

\end{exercise}
\begin{solution}
Let
\begin{equation}
| \psi \rangle =  \left(\frac{2 a^2}{\pi} \right)^{1/4} \, \int^{+\infty}_{-\infty} dP \, e^{-a^2 (P - \tilde{P})^2} e^{- i P \tilde{x}} | P \rangle 
\end{equation}
be our wavepacket. Using that
\begin{equation}
\langle x | P \rangle = \frac{1}{\sqrt{2 \pi}} e^{i P x} \,,
\end{equation}
in the space representation we have
\begin{equation}
\langle x | \psi \rangle =  \left(\frac{2 a^2}{\pi} \right)^{1/4} \, \int^{+\infty}_{-\infty} \frac{dP}{\sqrt{2 \pi}} \, e^{-a^2 (P - \tilde{P})^2} e^{i P(x - \tilde{x})} = \frac{1}{(2 \pi a^2)^{1/4}} e^{- \frac{(x-\tilde{x})^2}{(2a)^2}} e^{i \tilde{P} (x - \tilde{x})}\,,
\end{equation}
and notice that the wave packet is centered around $\tilde{x}$.

\begin{enumerate}
    \item If we now consider an operator $\hat{\Phi}$ having eigenvalue $\Phi(P)$ on the momentum eigenstates
\begin{equation}
\hat{\Phi} | P \rangle = \Phi(P) | P \rangle \,,
\end{equation}
we obtain the following action on the wave packet
\begin{equation}
\label{eq:ex_Davide_actionhatPhi}
\langle x | e^{-i \alpha \hat{\Phi}}  | \psi \rangle =  \left(\frac{2 a^2}{\pi} \right)^{1/4}  \int^{+\infty}_{-\infty} \frac{dP}{\sqrt{2 \pi}} \, e^{-a^2 (P - \tilde{P})^2} e^{i P(x - \tilde{x})} e^{-i \alpha \Phi(P)} \,.
\end{equation}
If $\Phi(P)=P$ then we have
\begin{equation}
\langle x | e^{-i \alpha \hat{P}}  | \psi \rangle =  \left(\frac{2 a^2}{\pi} \right)^{1/4}  \int^{+\infty}_{-\infty} \frac{dP}{\sqrt{2 \pi}} \, e^{-a^2 (P - \tilde{P})^2} e^{i P(x - \tilde{x} - \alpha )} \,,
\end{equation}
and see that the action of the momentum operator corresponds to translating the center of the wave packet by $\alpha$:
\begin{equation}
\tilde{x} \to \tilde{x} + \alpha \,.
\end{equation}
In this case $\alpha$ plays the role of a spatial distance.

\item
Let us assume that $\Phi(P)$ is a generic function of $P$.
For $a$ big enough, most of the contribution to the integral in~\eqref{eq:ex_Davide_actionhatPhi} comes from the integration region around $\tilde{P}$. We can then expand
\begin{equation}
\Phi(P) = \Phi(\tilde{P})+ (P - \tilde{P}) \Phi'(\tilde{P})+ \dots 
\end{equation}
and obtain
\begin{equation}
\label{eq:Davide_expmialphahatPhi_sing}
\begin{split}
\langle x | e^{-i \alpha \hat{\Phi}}  | \psi \rangle 
&\simeq \left(\frac{2 a^2}{\pi} \right)^{1/4} e^{-i \alpha (\Phi(\tilde{P}) -  \tilde{P} \Phi'(\tilde{P}) )} \,   \int^{+\infty}_{-\infty} \frac{dP}{\sqrt{2\pi}} \, e^{-a^2 (P - \tilde{P})^2} e^{i P(x - \tilde{x} - \alpha \Phi'(\tilde{P}))} 
\end{split}
\end{equation}

If $\hat{\Phi}=\sqrt{\hat{P}^2 + m^2}$ then $\Phi'(\tilde{P})= \frac{\tilde{P}}{\sqrt{\tilde{P}^2 + m^2}}$. In this case, we are dealing with the energy operator and its action corresponds to translating the center of the wave packet by a momentum-dependent quantity
\begin{equation}
\tilde{x} \to \tilde{x} + \alpha \, \frac{P}{\sqrt{P^2 + m^2}}\,.
\end{equation}
Parameterising $P=m \sinh \theta$ and identifying $\alpha$ with the time $t$, then we observe that the center of the wave packet moves in time 
\begin{equation}
\tilde{x}(t) = \tilde{x} + t \tanh \theta \,.
\end{equation}
As expected, $\theta$ is the rapidity and $\tanh{\theta}$ is the relativistic velocity of the particle. For $\theta \to + \infty$ such a velocity tends to the speed of light (that we are assuming to be equal to 1).

\item Consider now a state composed of $n$ particles spread around initial positions $\tilde{x}_i$, with spatial width $a$. 
We order the particles so that $\tilde{x_1} < \tilde{x_2} < \dots < \tilde{x}_n$, and assume $\tilde{x}_{i+1} - \tilde{x}_i \gg a$, so that each particle can be assumed to be free at the starting time:
\begin{equation}
\langle x_1, \dots, x_n | \psi \rangle =  \left(\frac{2 a^2}{\pi} \right)^{n/4} \, \prod^n_{i=1} \, \int^{+\infty}_{-\infty} \frac{dP_i}{\sqrt{2 \pi}} \, e^{-a^2 (P_i - \tilde{P}_i)^2} e^{i P_i (x_i - \tilde{x}_i)} \,.
\end{equation}
By additivity, the action of $\hat{P}_s$ on an asymptotic momentum eigenstate is
$$
\hat{P}_s | P_1, \dots, P_n \rangle = \left(\sum^n_{i=1} \Phi(P_i) \right) | P_1, \dots, P_n \rangle \,, \qquad \Phi(P_i)=P^s_i \,.
$$
Thus $e^{-i\alpha \hat{P}_s}$ multiplies the momentum-space wave function by $\prod_i e^{-i\alpha \Phi(P_i)}$. Expanding each $\Phi(P_i)$ around the central momentum $\tilde{P}_i$, as in~\eqref{eq:Davide_expmialphahatPhi_sing}, and omitting an overall phase and normalization factor, we obtain
\begin{equation}
\label{eq:Davide_action_expmialphahatPs_on_psi}
\langle x_1, \dots, x_n | e^{-i \alpha \hat{P}_s} | \psi \rangle \simeq  \prod^n_{i=1} \, \int^{+\infty}_{-\infty} \frac{dP_i}{\sqrt{2 \pi}} \, e^{-a^2 (P_i - \tilde{P}_i)^2} e^{i P_i (x_i - \tilde{x}_i - \alpha \Phi'(\tilde{P}_i))} \,.
\end{equation}
For comparison, setting $s=1$ gives $\hat{P}_1=\hat{P}$, the total momentum. In this case every wave packet is translated by the same distance $\alpha$. Translation invariance therefore implies
\begin{equation}
\langle f | e^{+i \alpha \hat{P}} S e^{-i \alpha \hat{P}} | i \rangle = \langle f | S | i \rangle \,.
\end{equation}
Returning to $s \ge 2$, we have $\Phi'(P)=s P^{s-1}$, so~\eqref{eq:Davide_action_expmialphahatPs_on_psi} becomes
\begin{equation}
\langle x_1, \dots, x_n | e^{-i \alpha \hat{P}_s} | \psi \rangle \simeq  \prod^n_{i=1} \, \int^{+\infty}_{-\infty} \frac{dP_i}{\sqrt{2 \pi}} \, e^{-a^2 (P_i - \tilde{P}_i)^2} e^{i P_i (x_i - \tilde{x}_i - \alpha \, s \,  \tilde{P}_i^{s-1})} \,.
\end{equation}

\item Notice that now the starting position of each particle is shifted by a momentum-dependent quantity
\begin{equation}
\tilde{x}_i \to \tilde{x}_i + \alpha \,s \, \tilde{P}^{s-1}_i \,.
\end{equation}

Since the displacement depends on the central momentum of each packet, the transformation can change the order in which the particles collide, as illustrated in figure~\ref{fig:Davide_changing_order_collisions}. If $\hat{P}_s$ is a conserved charge, then $[\hat{P}_s,S]=0$, and hence
\begin{equation}
\langle f | e^{+i \alpha \hat{P}_s} S e^{-i \alpha \hat{P}_s} | i \rangle = \langle f | S | i \rangle \,.
\end{equation}
The two sides describe the same scattering amplitude, although the collisions can occur in different orders. When the collisions are well separated and pairwise, the corresponding ordered products of two-particle S-matrices must therefore agree.
\end{enumerate}
\end{solution}

\subsection{Factorised scattering and ZF algebras}
\label{sec:Davide_fac_sc}

From now on, without any loss of information, we will define the states by
\begin{equation}
 \zfa_{a_1}^\dagger(\theta_1) \equiv \zfa_{a_1}^\dagger(\theta_1) |0 \rangle\,, \qquad \zfa_{a_1}^\dagger(\theta_1) \zfa_{a_2}^\dagger(\theta_2) \equiv \zfa_{a_1}^\dagger(\theta_1) \zfa_{a_2}^\dagger(\theta_2) |0 \rangle \,, \quad \dots \,.
\end{equation}
Since in integrable theories the number and momenta of the incoming and outgoing particles must be the same then for a two-to-two scattering process the relation~\eqref{eq:Davide_changing_basis} takes the following form
\begin{equation}
\label{eq:Davide_changing_basis_2to2}
\zfa^\dagger_{a}(\theta_1)  \zfa^\dagger_{b}(\theta_2)  = S_{a b}^{c d}(\theta_1,\theta_2) \zfa^\dagger_{d}(\theta_2)  \zfa^\dagger_{c}(\theta_1) \, ,
\end{equation}
where $c$ and $d$ are summed over all possible asymptotic particles of the theory sharing the same quantum numbers of $a$ and $b$ ($\gamma^{(s)}_a=\gamma^{(s)}_c$,$\gamma^{(s)}_b=\gamma^{(s)}_d$).
In the expression above, we are assuming $\theta_1>\theta_2$, where the expression on the LHS is an incoming state, while the sum on the RHS is performed over outgoing states.

The relation in~\eqref{eq:Davide_changing_basis_2to2} is part of the so-called Zamolodchikov-Faddeev (ZF) algebra~\cite{Zamolodchikov:1978xm, Faddeev:1980zy}. The requirement that such an algebra is invariant under relativistic boosts $\theta_i \to \theta_i + \lambda$, imposes the S~matrix to be of difference form
\begin{equation}
S_{a b}^{c d}(\theta_1,\theta_2) = S_{a b}^{c d}(\theta_{12})\,, \qquad \theta_{12} \equiv \theta_1 - \theta_2 \,.
\end{equation}
The relation in~\eqref{eq:Davide_changing_basis_2to2} is then given by
\begin{equation}
\label{eq:Davide_changing_basis_2to2dif}
\zfa^\dagger_{a}(\theta_1)  \zfa^\dagger_{b}(\theta_2)  = S_{a b}^{c d}(\theta_{12}) \zfa^\dagger_{d}(\theta_2)  \zfa^\dagger_{c}(\theta_1) \, .
\end{equation}

For each element of the \textit{in} basis
\begin{equation}
\zfa^\dagger_{a}(\theta_1)  \zfa^\dagger_{b}(\theta_2)= S^{cd}_{ab}(\theta_{12}) \zfa^\dagger_{d}(\theta_2)  \zfa^\dagger_{c}(\theta_1) \,,
\end{equation}
we associated a dual one connected by Hermitian conjugation 
\begin{equation}
\zfa^{b}(\theta_2) \zfa^{a}(\theta_1) =  S^{cd}_{ab}(\theta_{12})^*  \zfa^{c}(\theta_1) \zfa^{d}(\theta_2)  \,.
\end{equation}

The requirement that the \textit{in} basis is orthonormal leads to
\begin{equation}
\leftindex_{\text{in}} {\langle}  \zfa^{f}(\theta'_2) \zfa^{e}(\theta'_1)  | \zfa^\dagger_{a}(\theta_1)  \zfa^\dagger_{b}(\theta_2)  \rangle_{\text{in}} = \delta^e_{a} \delta^f_{b} \delta(\theta_1 - \theta'_1) \, \delta(\theta_2 - \theta'_2)\,,
\end{equation}
where we take $\theta_1>\theta_2$ and $\theta'_1>\theta'_2$.
Similarly, the requirement that the \textit{out} basis is orthonormal leads to
\begin{equation}
\leftindex_{\text{out}}\langle   \zfa^{f}(\theta'_2) \zfa^{e}(\theta'_1)  | \zfa^\dagger_{a}(\theta_1)  \zfa^\dagger_{b}(\theta_2)  \rangle_{\text{out}} = \delta^e_{a} \delta^f_{b} \delta(\theta_1 - \theta'_1) \, \delta(\theta_2 - \theta'_2)\,,
\end{equation}
where now $\theta_1<\theta_2$ and $\theta'_1<\theta'_2$.

The fact that orthonormality must hold both for the \textit{in} and for the \textit{out} basis leads to the unitarity constraint on the S~matrix
\begin{equation}
\label{eq:Davide_unit_Smat}
\sum_{c,d} S^{cd}_{ef}(\theta_{12})^* S^{cd }_{ab}(\theta_{12}) =\delta_{ae} \delta_{bf} \,, \qquad \theta_{12} \ge 0  \qquad \text{(unitarity)} \,.
\end{equation}
\begin{exercise}
Show that the S-matrix must satisfy the unitarity constraint~\eqref{eq:Davide_unit_Smat}.
\end{exercise}
\begin{solution}
Take $\theta_1>\theta_2$. Comparing the coefficients of the common rapidity delta functions on the two sides of the inner product, we obtain
\begin{equation}
\begin{split}
&\delta^e_{a} \delta^f_{b}=\langle   \zfa^{f}(\theta_2) \zfa^{e}(\theta_1)  | \zfa^\dagger_{a}(\theta_1)  \zfa^\dagger_{b}(\theta_2)  \rangle_{\text{in}} =\\
&S^{cd}_{ef}(\theta_{12})^* S^{lm }_{ab}(\theta_{12}) \langle   \zfa^{c}(\theta_1) \zfa^{d}(\theta_2)  | \zfa^\dagger_{m}(\theta_2)  \zfa^\dagger_{l}(\theta_1)  \rangle_{\text{out}}= S^{cd}_{ef}(\theta_{12})^* S^{lm }_{ab}(\theta_{12}) \delta^d_{m} \delta^c_{l}\,.
\end{split}
\end{equation}
where we used that both the \textit{in} and \textit{out} basis are orthonormal. From the relation above, it follows that the S-matrix is a unitary operator.
\end{solution}
The relation~\eqref{eq:Davide_changing_basis_2to2dif} was obtained assuming $\theta_1>\theta_2$, and connects \textit{in} and \textit{out} states.
However, it is tempting to promote this commutation relation to be valid at all values of $\theta_1$ and $\theta_2$ in the complex plane. By doing so, and requiring the algebra of operators~\eqref{eq:Davide_changing_basis_2to2dif} to be associative one can immediately check that the S~matrix must satisfy the following properties 
\begin{equation}
\label{eq:DavideBraiding}
\sum_{c,d} S^{cd}_{ab}(\theta_{12}) S^{lm}_{dc}(\theta_{21}) =\delta^m_{a} \delta^l_{b} \,, \qquad \text{(braiding unitarity)} \,,
\end{equation}
\begin{equation}
\label{eq:DavideYBE}
\sum_{d,e,g} S^{hl}_{eg}(\theta_{23}) S^{fg}_{dc}(\theta_{13}) S^{de}_{ab}(\theta_{12}) = \sum_{d,e,g}  S^{fh}_{gd}(\theta_{12}) S^{gl}_{ae}(\theta_{13})  S^{de}_{bc}(\theta_{23}) \,, \qquad \text{(YBE)} \,.
\end{equation}
These important relations are called \textit{braiding unitarity} and the Yang-Baxter Equation (YBE). They are a common feature of the S-matrices of all integrable theories. For a systematic account of the relation between factorised scattering, Bethe wave functions and the algebraic Bethe ansatz, see~\cite{Arutyunov:BetheAnsatz}.

\begin{exercise}
Show that the associativity of the algebra~\eqref{eq:Davide_changing_basis_2to2dif} implies the braiding unitarity constraint~\eqref{eq:DavideBraiding} and the YBE~\eqref{eq:DavideYBE}.
\end{exercise}
\begin{solution}
We show how to check the YBE. Braiding unitarity can be checked similarly.
Let us consider the following element of the ZF algebra
\begin{equation}
\zfa^\dagger_a(\theta_1) \zfa^\dagger_b(\theta_2) \zfa^\dagger_c(\theta_3)
\end{equation}
Now we start commuting the different creation operators starting from $\zfa^\dagger_a(\theta_1)$ and $\zfa^\dagger_b(\theta_2)$. By doing so, we obtain
\begin{equation}
\label{eq:Davide_Ex_YB1}
\begin{split}
&\zfa^\dagger_a(\theta_1) \zfa^\dagger_b(\theta_2) \zfa^\dagger_c(\theta_3)\\
&=S^{de}_{ab}(\theta_{12}) \zfa^\dagger_e(\theta_2) \zfa^\dagger_d(\theta_1) \zfa^\dagger_c(\theta_3)=S^{de}_{ab}(\theta_{12}) S^{fg}_{dc} (\theta_{13}) \zfa^\dagger_e(\theta_2) \zfa^\dagger_g(\theta_3) \zfa^\dagger_f(\theta_1)\\
&=S^{de}_{ab}(\theta_{12}) S^{fg}_{dc} (\theta_{13}) S^{hl}_{eg} (\theta_{23}) \zfa^\dagger_l(\theta_3) \zfa^\dagger_h(\theta_2) \zfa^\dagger_f(\theta_1) \,.
\end{split}
\end{equation}
Repeating the same steps but starting commuting $\zfa^\dagger_b(\theta_2)$ and $\zfa^\dagger_c(\theta_3)$ we obtain
\begin{equation}
\label{eq:Davide_Ex_YB2}
\begin{split}
&\zfa^\dagger_a(\theta_1) \zfa^\dagger_b(\theta_2) \zfa^\dagger_c(\theta_3)\\
&=S^{de}_{bc}(\theta_{23}) S^{gl}_{ae}(\theta_{13}) S^{fh}_{gd}(\theta_{12}) \zfa^\dagger_l(\theta_3) \zfa^\dagger_h(\theta_2) \zfa^\dagger_f(\theta_1) \,.
\end{split}
\end{equation}
Comparing~\eqref{eq:Davide_Ex_YB1} and~\eqref{eq:Davide_Ex_YB2} we obtain the YBE~\eqref{eq:DavideYBE}.
\end{solution}

\begin{figure}
\begin{center}
    \includegraphics[width=0.8\linewidth]{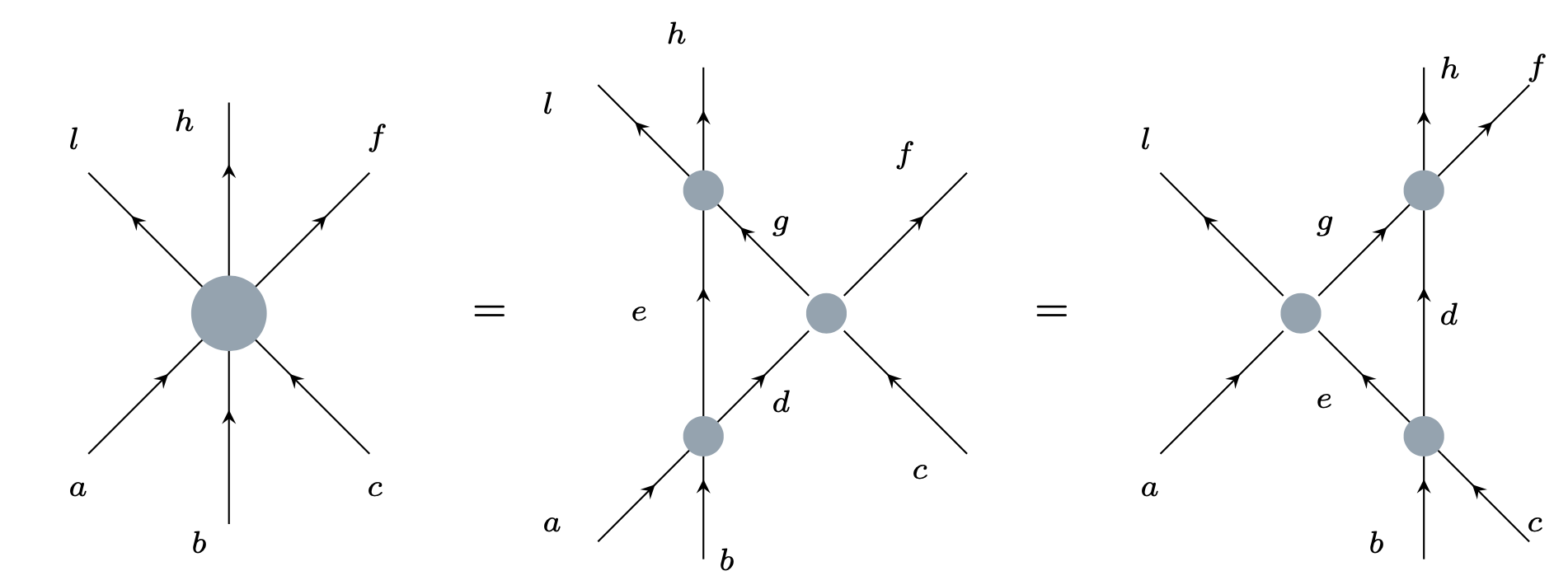}
\end{center}
\caption{Pictorial representation of the Yang-Baxter equation. The three-to-three scattering process factorises into 3 separate two-body processes.}
\label{fig:Davide_YBE}
\end{figure}

While we derived these constraints starting from the axiom that the ZF algebra must be associative at all values of the rapidities, it is worth emphasising that these constraints can also be obtained from a more physical input. In particular, following the argument presented by Parke~\cite{Parke:1980ki}, one can show that higher spin charges act on particle trajectories in a rapidity-dependent way. While energy and momentum are generators of translations in the space-time, which means that a common amount shifts all the trajectories, any higher-spin charge $Q_s$ translates trajectories differently depending on the particle rapidities. These charges can then be used to rearrange the order in which particles interact macroscopically and lead to the Yang-Baxter Equation. A pictorial representation of this equation is reported in figure~\ref{fig:Davide_YBE}.

We conclude this section by writing all commutation relations characterising the ZF algebra, comprising the one between the creation and annihilation operators
\begin{equation}
\label{eq:Davide_complete_ZF_algebra}
    \begin{split}
&\zfa^\dagger_{a}(\theta_1)  \zfa^\dagger_{b}(\theta_2)= S^{cd}_{ab}(\theta_{12}) \zfa^\dagger_{d}(\theta_2)  \zfa^\dagger_{c}(\theta_1) \,,\\
&\zfa^{b}(\theta_2)  \zfa^{a}(\theta_1)=  S^{cd}_{ab}(\theta_{12})^* \zfa^{c}(\theta_1)  \zfa^{d}(\theta_2) \,,\\
&\zfa^a(\theta_1) \zfa^\dagger_b(\theta_2)=\zfa^\dagger_c(\theta_2) S_{db}^{ac}(\theta_{21}) \zfa^d(\theta_1) + \delta(\theta_{12}) \delta^a_b \,.
    \end{split}
\end{equation}
These relations generalise the commutation relations between creation and annihilation operators in a free quantum field theory.

\subsection{Matrix formalism}
\label{sec:Davide_matrix_form}

So far, we have written the S-matrix in components using the indexed notation $S^{cd}_{ab}$. However, often it is useful to work in a matrix notation, especially when the scattering is non-elastic.
We recall indeed that particles can change during the scattering. What does not get changed is the set of quantum numbers $\gamma^{(s)}_{i}$.
In general, there can be different particles, say $a \ne c$ sharing all these quantum numbers
\begin{equation}
\gamma^{(s)}_{a}=\gamma^{(s)}_{c} \quad \forall \ s\,.
\end{equation}
If this is the case, then the S~matrix can have a nontrivial matrix structure.
Two particles $a$ and $c$ having the same eigenvalues under all the higher spin conserved charges belong to the same \textit{representation}, in the sense that they belong to the same flavour multiplet and there can be mixing between them in the scattering process. The exact type of representations depend on the Lie algebra underlying the model. We will return to this point in the next sections.
We define by $A$ a representation and by $d_{A}$ its dimensionality. The total number of particles is 
\begin{equation}
r=\sum^N_{A=1} d_{A}
\end{equation}
and $N$ is the total number of representations. 
Since each representation is composed of particles with the same set of quantum numbers, for each spin $s$, we can label the quantum number through their representation index, and we have
\begin{equation}
\gamma^{(s)}_{\rra}\,, \qquad \rra=1, \dots, N \,.
\end{equation}

For each representation $\rra$, we define a basis of vectors
\begin{equation}
E^{(\rra)}_1, \dots, E^{(\rra)}_{d_\rra} \,,
\end{equation}
defined by
\begin{equation}
(E^{(\rra)}_a)_i \equiv \delta_{ai} \,, \qquad a,i \in \{1, \dots d_{\rra} \} \,.
\end{equation}
In other words, we define $E^{(\rra)}_a$ ($a=1, \dots, d_\rra$) to be the vector having $1$ on the $a^{\text{th}}$ component and zero everywhere else.
Similarly, we define a basis of matrices $E^{(\rra \rrb)}_{ab}$ defined by
\begin{equation}
(E^{(\rra \rrb)}_{ab})_{ij}= \delta_{ai} \delta_{bj} \,, \qquad a,i \in \{1, \dots, d_\rra \} \,, \qquad b,j \in \{1, \dots, d_\rrb \} \,.
\end{equation}
These elements satisfy the following matrix multiplication 
\begin{equation}
\label{eq:DavideEab_Ecmult}
E^{(\rra \rrb)}_{ab} E^{(\rrb)}_{c} = \delta_{bc} E^{(\rra)}_a \,, \qquad E^{(\rra \rrb)}_{ab} E^{(\rrb \rrc)}_{cd}=\delta_{bc} E^{(\rra \rrc)}_{ad} \,. 
\end{equation}

As already mentioned, the scattering between representations is purely elastic, of type
\begin{equation}
A(\theta_1) + B(\theta_2) \to B(\theta_2) + A(\theta_1) \,,
\end{equation}
but the particles inside each representation can change. To work in a more compact matrix formalism we associate to each element of the out basis of the ZF algebra a vector. If $a \in \rra$ and $b \in \rrb$, then for the \textit{in} states we identify
\begin{equation}
\label{eq:Davide_in_basis_vec}
    \zfa^\dagger_a(\theta_1) \zfa^\dagger_b(\theta_2) \simeq (E^{(\rra)}_a \otimes E^{(\rrb)}_b )_{\text{in}} \,, \qquad \theta_1> \theta_2 \,.
\end{equation}
Similarly, we identify the elements of the \textit{out} basis as follows
\begin{equation}
\label{eq:Davide_out_basis_vec}
    \zfa^\dagger_a(\theta_2) \zfa^\dagger_b(\theta_1) \simeq (E^{(\rra)}_a \otimes E^{(\rrb)}_b )_{\text{out}} \,, \qquad \theta_1> \theta_2 \,.
\end{equation}
The relations~\eqref{eq:DavideEab_Ecmult} are satisfied separately by the \textit{in} and \textit{out} basis
\begin{equation}
\label{eq:DavideEab_Ecmult2}
\begin{split}
&(E^{(\rra \rrb)}_{ab})_{\text{in}} (E^{(\rrb)}_{c})_{\text{in}} = \delta_{bc} E^{(\rra)}_a \,, \qquad \quad (E^{(\rra \rrb)}_{ab})_{\text{in}} (E^{(\rrb \rrc)}_{cd})_{\text{in}}=\delta_{bc} (E^{(\rra \rrc)}_{ad})_{\text{in}} \,,\\
&(E^{(\rra \rrb)}_{ab})_{\text{out}} (E^{(\rrb)}_{c})_{\text{out}} = \delta_{bc} E^{(\rra)}_a \,, \qquad (E^{(\rra \rrb)}_{ab})_{\text{out}} (E^{(\rrb \rrc)}_{cd})_{\text{out}}=\delta_{bc} (E^{(\rra \rrc)}_{ad})_{\text{out}} \,.
\end{split}
\end{equation}
We want to find an S-matrix operator for the change of basis, which transform the states as follows
\begin{equation}
\label{eq:Davide_change_basis_S}
(E^{(\rra)}_a \otimes E^{(\rrb)}_b )_{\text{in}} = \mathbf{\widehat{S}}_{\rra \rrb}(\theta_{12}) (E^{(\rra)}_a \otimes E^{(\rrb)}_b )_{\text{out}} \,.
\end{equation}
Each vector of the \textit{in} basis can be written as a linear combination of the vectors of the \textit{out} basis, according to the previously introduced ZF algebra:
\begin{equation}
(E^{(\rra)}_a \otimes E^{(\rrb)}_b )_{\text{in}} = \sum_{c \in \rra, d \in \rrb} S^{cd}_{ab}(\theta_{12})  (E^{(\rrb)}_d \otimes E^{(\rra)}_c )_{\text{out}} \,.
\end{equation}
It is then simple to check that the operator $\mathbf{S}$ mapping one basis to the other is 
\begin{equation}
\label{eq:Davide_S_mat_matrix}
\mathbf{\widehat{S}}_{\rra \rrb}(\theta_{12}) = \sum_{a,c \in \rra, b,d \in \rrb} S^{cd}_{ab}(\theta_{12}) (E^{(\rrb \rra)}_{da} \otimes E^{(\rra \rrb)}_{cb})_{\text{out}}
\end{equation}
Since we always use as a reference the out basis of states, then from now on we will neglect the subscript index `out'.

Using that 
\begin{equation}
(E^{(\rrb \rra)}_{da} \otimes E^{(\rra \rrb)}_{cb} )^\dagger = (E^{(\rrb \rra)}_{da})^\dagger  \otimes (E^{(\rra \rrb)}_{cb})^\dagger =E^{(\rra \rrb)}_{ad}  \otimes E^{(\rrb \rra)}_{bc} \,,
\end{equation}
it is simple to show that unitarity and braiding unitarity (equations~\eqref{eq:Davide_unit_Smat} and~\eqref{eq:DavideBraiding}) take the following form
\begin{equation}
\label{eq:Davide_unit_braidingunit_matrix}
\begin{split}
&\mathbf{\widehat{S}}^\dagger_{\rra \rrb}(\theta) \mathbf{\widehat{S}}_{\rra \rrb}(\theta) =1 \,, \qquad \mathbf{\widehat{S}}_{\rra \rrb}(\theta) \mathbf{\widehat{S}}_{\rrb \rra}(-\theta)=1 \,,
\end{split}
\end{equation}
that hold for each pair of representations $\rra$ and $\rrb$.
Similarly, the YBE in this matrix formalism takes the following form 
\begin{equation}
\label{eq:DavideYBE2}
    \begin{split}
\left(\hat{\mathbf{S}}_{\rrb \rrc}(\theta_{23}) \otimes 1 \right) & \left(1 \otimes \hat{\mathbf{S}}_{\rra \rrc}(\theta_{13}) \right) \left( \hat{\mathbf{S}}_{\rra \rrb}(\theta_{12}) \otimes 1 \right) \\
    &= \left(1 \otimes \hat{\mathbf{S}}_{\rra \rrb}(\theta_{12}) \right) \left( \hat{\mathbf{S}}_{\rra \rrc}(\theta_{13}) \otimes 1 \right) \left( 1 \otimes \hat{\mathbf{S}}_{\rrb \rrc}(\theta_{23}) \right)\,.
    \end{split}
\end{equation}
In this equation $\rra$, $\rrb$ and $\rrc$ are three representations to which the particles $a$, $b$ and $c$ belong.

With the notation introduced in this section we can then write the ZF algebra in the form
\begin{equation}
\label{eq:Davide_Shat_change_basis}
\zfa^\dagger_a(\theta_1) \zfa^\dagger_b(\theta_2) = \mathbf{\widehat{S}}_{\rra \rrb}(\theta_{12}) \, \zfa^\dagger_a(\theta_2) \zfa^\dagger_b(\theta_1) \,,
\end{equation}
where we understand the states on the LHS and RHS of the expressions above to be~\eqref{eq:Davide_in_basis_vec} and~\eqref{eq:Davide_out_basis_vec}, respectively.
The operator $\mathbf{\widehat{S}}_{\rra \rrb}(\theta_{12})$ maps
\begin{equation}
\mathbf{\widehat{S}}_{\rra \rrb}(\theta_{12}): \rra \otimes \rrb \to \rrb \otimes \rra \,.
\end{equation}
For the scattering or three particles in the representations $\rra$, $\rrb$ and $\rrc$, propagating with rapidities $\theta_1>\theta_2>\theta_3$ we have instead
\begin{equation}
\zfa^\dagger_a(\theta_1) \zfa^\dagger_b(\theta_2) \zfa^\dagger_c(\theta_3) = \hat{\mathbf{S}}_{\rra \rrb \rrc}(\theta_{12}, \theta_{23}) \zfa^\dagger_a(\theta_3) \zfa^\dagger_b(\theta_2) \zfa^\dagger_c(\theta_1) \,.
\end{equation}
The three-body S-matrix $\hat{\mathbf{S}}_{\rra \rrb \rrc}(\theta_{12}, \theta_{23})$ can be equivalently written as the first or second row of~\eqref{eq:DavideYBE2}, which must be the same by the associativity of the ZF algebra.

\begin{exercise}
Show that~\eqref{eq:DavideYBE} and~\eqref{eq:DavideYBE2} are the same constraint.
\end{exercise}

\begin{solution}
We start by considering the RHS of~\eqref{eq:DavideYBE2}. 
Expanding this expression on the basis of $E_{ij}$ we obtain
\begin{equation}
\label{eq:Davide_exYB1}
    \begin{split}
    &\left(1 \otimes  \mathbf{\widehat{S}}_{\rra \rrb}(\theta_{12}) \right) \left(  \mathbf{\widehat{S}}_{\rra \rrc}(\theta_{13}) \otimes 1 \right) \left( 1 \otimes \mathbf{\widehat{S}}_{\rrb \rrc}(\theta_{23}) \right)=\\
    &S^{f h}_{g d}(\theta_{12}) S^{s l}_{a e}(\theta_{13}) S^{k m}_{b c}(\theta_{23}) \left(1 \otimes E^{(\rrb \rra)}_{h g} \otimes E^{(\rra \rrb)}_{fd} \right) \left(E^{(\rrc \rra)}_{l a} \otimes E^{(\rra \rrc)}_{s e} \otimes 1 \right)\\
    &\qquad{}\times\left( 1 \otimes  E^{(\rrc \rrb)}_{m b} \otimes E^{(\rrb \rrc)}_{kc} \right)=\\
    &S^{f h}_{g d}(\theta_{12}) S^{s l}_{a e}(\theta_{13}) S^{k m}_{b c}(\theta_{23}) \left(E^{(\rrc \rra)}_{l a } \otimes E^{(\rrb \rra)}_{h g} E^{(\rra \rrc)}_{s e} E^{(\rrc \rrb)}_{m b} \otimes E^{(\rra \rrb)}_{f d} E^{(\rrb \rrc)}_{k c}  \right)=\\
    &S^{f h}_{g d}(\theta_{12}) S^{s l}_{a e}(\theta_{13}) S^{k m}_{b c}(\theta_{23}) \delta_{g s} \delta_{e m} \delta_{d k} \left(E^{(\rrc \rra)}_{l a} \otimes E^{(\rrb \rrb)}_{h b}  \otimes E^{(\rra \rrc)}_{f c} \right)=\\
    &S^{f h}_{gd}(\theta_{12}) S^{g l}_{a e}(\theta_{13}) S^{de}_{b c}(\theta_{23}) \left(E^{(\rrc \rra)}_{l a} \otimes E^{(\rrb \rrb)}_{h b}  \otimes E^{(\rra \rrc)}_{f c} \right) \,.
    \end{split}
\end{equation}
Similarly, after decomposing the LHS of~\eqref{eq:DavideYBE2} on the basis of $E_{ij}$ we get
\begin{equation}
\label{eq:Davide_exYB2}
  \begin{split}
        &\left(\mathbf{\widehat{S}}_{\rrb \rrc}(\theta_{23}) \otimes 1 \right) \left(1 \otimes \mathbf{\widehat{S}}_{\rra \rrc}(\theta_{13}) \right) \left( \mathbf{\widehat{S}}_{\rra \rrb}(\theta_{12}) \otimes 1 \right)=\\
        & S^{hl}_{eg}(\theta_{23}) S^{fg}_{dc}(\theta_{13}) S^{de}_{ab}(\theta_{12}) \left( E^{(\rrc \rra)}_{la} \otimes E^{(\rrb \rrb)}_{hb} \otimes E^{(\rra \rrc)}_{fc} \right) \,.
   \end{split}
\end{equation}
Comparing~\eqref{eq:Davide_exYB1} and~\eqref{eq:Davide_exYB2} we obtain the result in~\eqref{eq:DavideYBE}.
\end{solution}

\subsection{Poles and bound states}
\label{sec:Davide_poles}

In this section, we define a set of `fusion relations' of great importance to construct consistent S-matrix elements. While the unitary and Yang-Baxter equations are a common feature of any integrable theory, the fusion equations depend on the mass spectrum and $3$-point couplings of the model under discussion. In this regard, they characterise dynamical properties of the theory, as we will see in a moment.
The fusion equations were first developed by Alexander B. Zamolodchikov~\cite{Zamolodchikov:1989fp} in the context of integrable diagonal S-matrices. Through these equations, he conjectured the S-matrix elements for the quantum field theory describing the scaling limit of the Ising model at the critical temperature perturbed by a magnetic field. We will return to this particular model in the next section, after we show how these equations arise.

\begin{figure}
\begin{center}
    \includegraphics[width=0.7\linewidth]{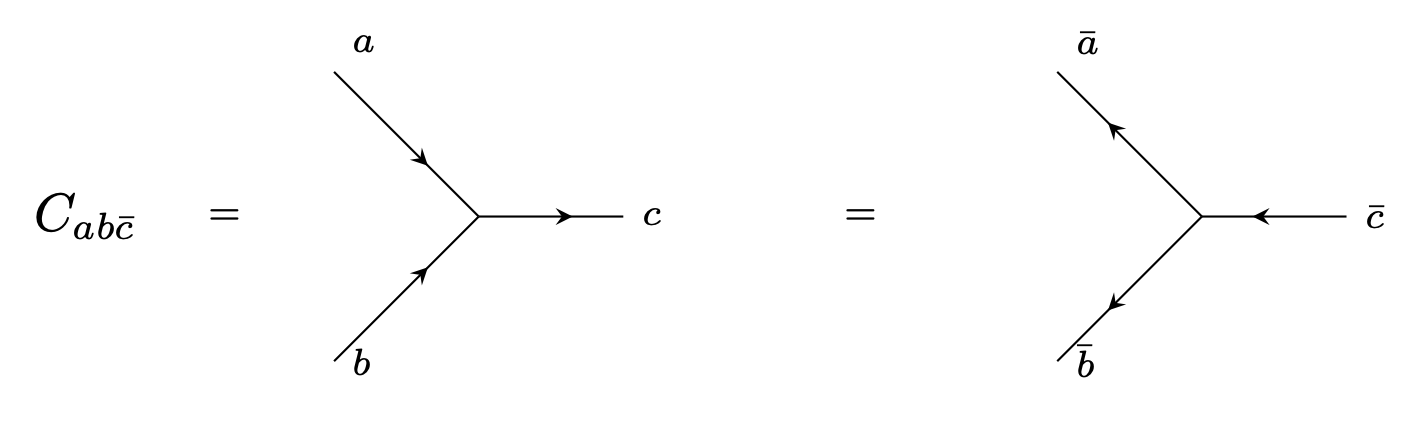}
\end{center}
\caption{Pictorial representation of the three-point coupling $C_{ab \bar{c}}$. Such a coupling is responsible for the annihilation/creation of particles  $a/\bar{a}$, $b/\bar{b}$, $\bar{c}/c$.}
\label{fig:Davide_3pt_coupling}
\end{figure}

\begin{figure}
\begin{center}
    \includegraphics[width=0.8\linewidth]{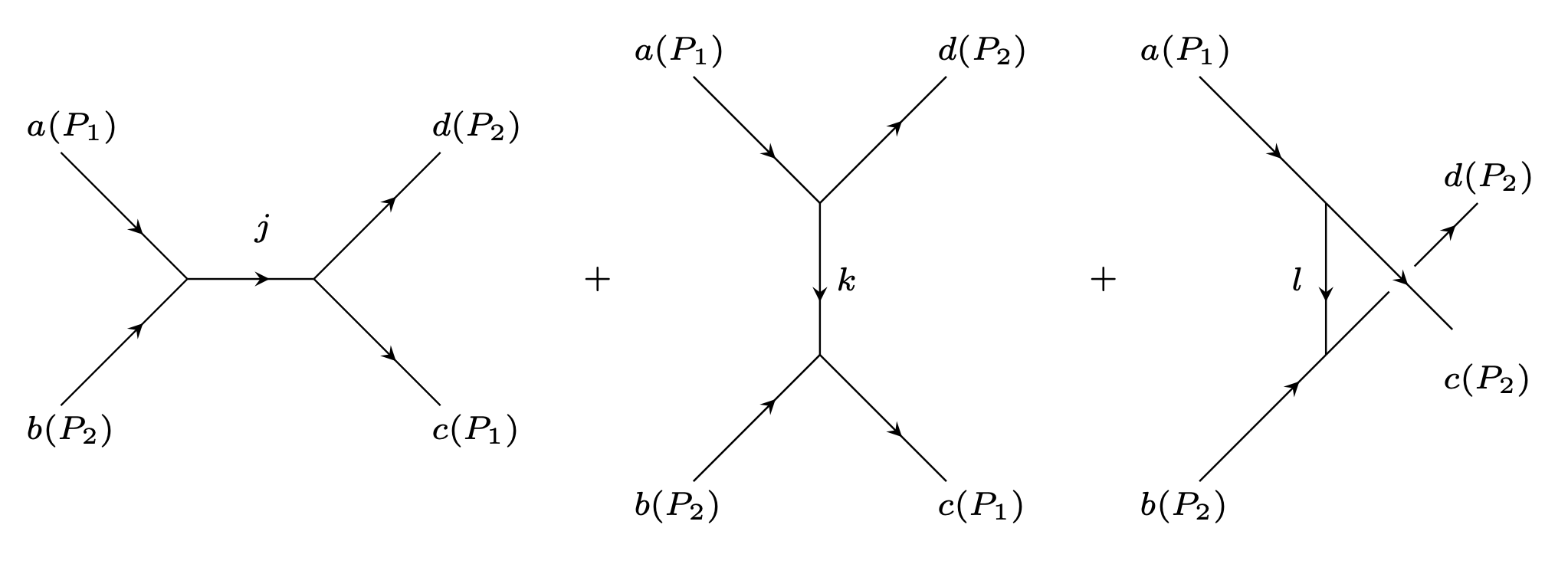}
\caption{Tree-level Feynman diagrams contributing to the amplitude $M^{cd}_{ab}$.}
\label{fig:Davide_tree_amplitude}
\end{center}
\end{figure}

In the following, for a given particle of type $c$, we label by $\bar{c}$ the associated antiparticle. The corresponding Lagrangian fields are related by complex conjugation
\begin{equation}
\phi_{\bar{c}}= \phi^{\star}_c \,.
\end{equation}
Unitary theories have a real Lagrangian. Then coupling between complex fields always appear in pairs in the interacting Lagrangian
\begin{equation}
\mathcal{L}_{\text{int}} \ni C_{abc} \phi_a \phi_b \phi_c + C_{\bar{a} \bar{b} \bar{c}} \phi_{\bar{a}} \phi_{\bar{b}} \phi_{\bar{c}}\,,
\end{equation}
and the reality of $\mathcal{L}_{\text{int}} $ requires
\begin{equation}
\label{eq:Davide_coupling_compl_conj}
C_{\bar{a} \bar{b} \bar{c}}=C^*_{abc} \,.
\end{equation}
As usual, the field $\phi_c$  annihilates particles of type $c$ and creates particles of type $\bar{c}$. On the opposite, the field $\phi_{\bar{c}}$  annihilates particles of type $\bar{c}$ and creates particles of type $c$. We can then imagine the coupling $C_{ab \bar{c}}$ to be responsible for the annihilation of the particles $a$ and $b$, and creation of the particle $c$. The same coupling is responsible for the annihilation of $\bar{c}$, and creation of $\bar{a}$ and $\bar{b}$ (see figure~\ref{fig:Davide_3pt_coupling}). 
Physically, the S-matrix elements previously discussed should be imagined as collections of Feynman diagrams. In the presence of $3$-point couplings, Feynman diagrams develop singularities due to the propagation of bound states.
Let us consider a process of the form
\begin{equation}
\label{eq:Davide_ab_to_cd_process}
a(P_1) + b(P_2) \to d(P_2) + c(P_1) \,.
\end{equation}
If the theory is integrable then this process is allowed only if $m_a=m_c$ and $m_b=m_d$. Labeling the Mandelstam variables by
\begin{equation}
\begin{split}
&s=(P_1+P_2)^2= m_a^2+m_b^2+2 m_a m_b \cosh{\theta}\,,\\
&t=(P_1-P_2)^2= m_a^2+m_b^2-2 m_a m_b \cosh{\theta}\,,\\
&u=(P_1-P_1)^2=0 \,,
\end{split}
\end{equation}
where
\begin{equation}
\theta \equiv \theta_1-\theta_2\,,
\end{equation}
then the S-matrix for the process~\eqref{eq:Davide_ab_to_cd_process} is given by
\begin{equation}
\label{eq:Davide_S_mat_M_connection}
S^{cd}_{ab}(\theta)=\delta_a^c\delta_b^d+ \frac{M^{cd}_{ab}(\theta)}{4 m_a m_b \sinh \theta}
\end{equation}
where $M^{cd}_{ab}(\theta)$ is the scattering amplitude defined as the sum over Feynman diagrams.
The normalisation in~\eqref{eq:Davide_S_mat_M_connection} comes from the external particles, and Dirac delta function of the overall energy-momentum conservation.
Using the coupling convention just mentioned, the scattering amplitude for the process~\eqref{eq:Davide_ab_to_cd_process} is given by
\begin{equation}
\begin{split}
M^{cd}_{ab}(\theta) &= \sum_{j \in s}(i C_{ab \bar{j}}) \frac{i}{s-m_j^2} (i C_{j \bar{c} \bar{d}}) + \sum_{k \in t} (i C_{a \bar{d} \bar{k}}) \frac{i}{t-m_k^2} (i C_{k b \bar{c}} )+ \sum_{l \in u}(i C_{a \bar{c} \bar{l}}) \frac{i }{0-m_l^2} (i C_{l b \bar{d}} )\\
&+i C_{ab \bar{c} \bar{d}} + \text{loop diagrams} \,,
\end{split}
\end{equation}
where the sums run over particles propagating in the $s$, $t$ and $u$ channels, respectively.
A pictorial representation of these diagrams is shown in figure~\ref{fig:Davide_tree_amplitude}. 

\begin{exercise}
Consider a theory with a single type of particle of mass $m$ in 1+1 dimensions. Show that 
    \begin{equation}
\delta^{(2)}(P_1+P_2-P_3-P_4)=  \frac{\delta (\theta_{13}) \delta (\theta_{24})+ \delta (\theta_{14}) \delta (\theta_{23})}{m^2 |\sinh \theta_{12} |}   \,.
\end{equation}
With the convention used in these notes each external particle carries a normalization factor $1/\sqrt{4 \pi}$ and the interacting contribution to the S-matrix is obtained from the equality
\begin{multline}
\left( \frac{1}{\sqrt{4 \pi}} \right)^4M(P_1, P_2)(2 \pi)^2 \, \delta^{(2)}(P_1+P_2-P_3-P_4) \\
= S^{\text{int}}(\theta_{12}) \left( \delta (\theta_{13}) \delta (\theta_{24})+ \delta (\theta_{14}) \delta (\theta_{23}) \right) \,.
\end{multline}
\end{exercise}

\begin{solution}
We write the Dirac delta function of the overall energy-momentum conservation as
\begin{equation}
\begin{split}
&\delta(P_1 + P_2 - P_3 - P_4) \delta(E_1 + E_2 - E_3 - E_4)\\
&= \delta(P_1 + P_2 - P_3 - P_4) \delta(\sqrt{(P_2-P_3-P_4)^2+m^2} +\sqrt{P_2^2+m^2} - E_3 - E_4)
\end{split}
\end{equation}
In terms of $P_2$, the nonvanishing support of the Delta function is when $P_2=P_3$ or $P_2=P_4$. Using that
\begin{equation}
\delta(f(x)) = \sum_{i \in \text{zeros of f(x)}} \frac{\delta(x-x_i)}{|f'(x_i)|} \,,
\end{equation}
the expression above becomes
\begin{equation}
\begin{split}
&\delta(P_1 + P_2 - P_3 - P_4) \delta(E_1 + E_2 - E_3 - E_4)\\
&= \delta(P_1 + P_2 - P_3 - P_4) \biggl( \frac{\delta(P_2-P_3)}{\bigl| \frac{P_2}{\sqrt{P^2_2+m^2}}-  \frac{P_4}{\sqrt{P^2_4+m^2}} \bigl|} +\frac{\delta(P_2-P_4)}{\bigl|\frac{P_2}{\sqrt{P^2_2+m^2}}-  \frac{P_3}{\sqrt{P^2_3+m^2}}\bigl|} \biggr)\\
&= \frac{E_1 E_2}{|E_1 P_2 - E_2 P_1|} \left(\delta(P_1 - P_4) \delta(P_2-P_3) + \delta(P_1 - P_3) \delta(P_2-P_4) \right) 
\end{split}
\end{equation}
Now we can write
\begin{equation}
    \delta (P_1 - P_4)=\delta (m \sinh{\theta_1} - m \sinh{\theta_4})= \frac{\delta(\theta_1 - \theta_4)}{m\cosh{\theta_1}} = \frac{\delta(\theta_1 - \theta_4)}{E_1}
\end{equation}
and similarly for the other Delta functions. Using also that
\begin{equation}
|E_1 P_2 - E_2 P_1|= m^2 |\sinh{\theta_{12}}|
\end{equation}
we end up with
\begin{equation}
\begin{split}
&\delta(P_1 + P_2 - P_3 - P_4) \delta(E_1 + E_2 - E_3 - E_4)\\
&= \frac{1}{m^2 |\sinh{\theta_{12}}|} \left(\delta(\theta_1 - \theta_4) \delta(\theta_2-\theta_3) + \delta(\theta_1 - \theta_3) \delta(\theta_2-\theta_4) \right) \,.
\end{split}
\end{equation}
\end{solution}

\begin{figure}
\begin{center}
    \includegraphics[width=0.7\linewidth]{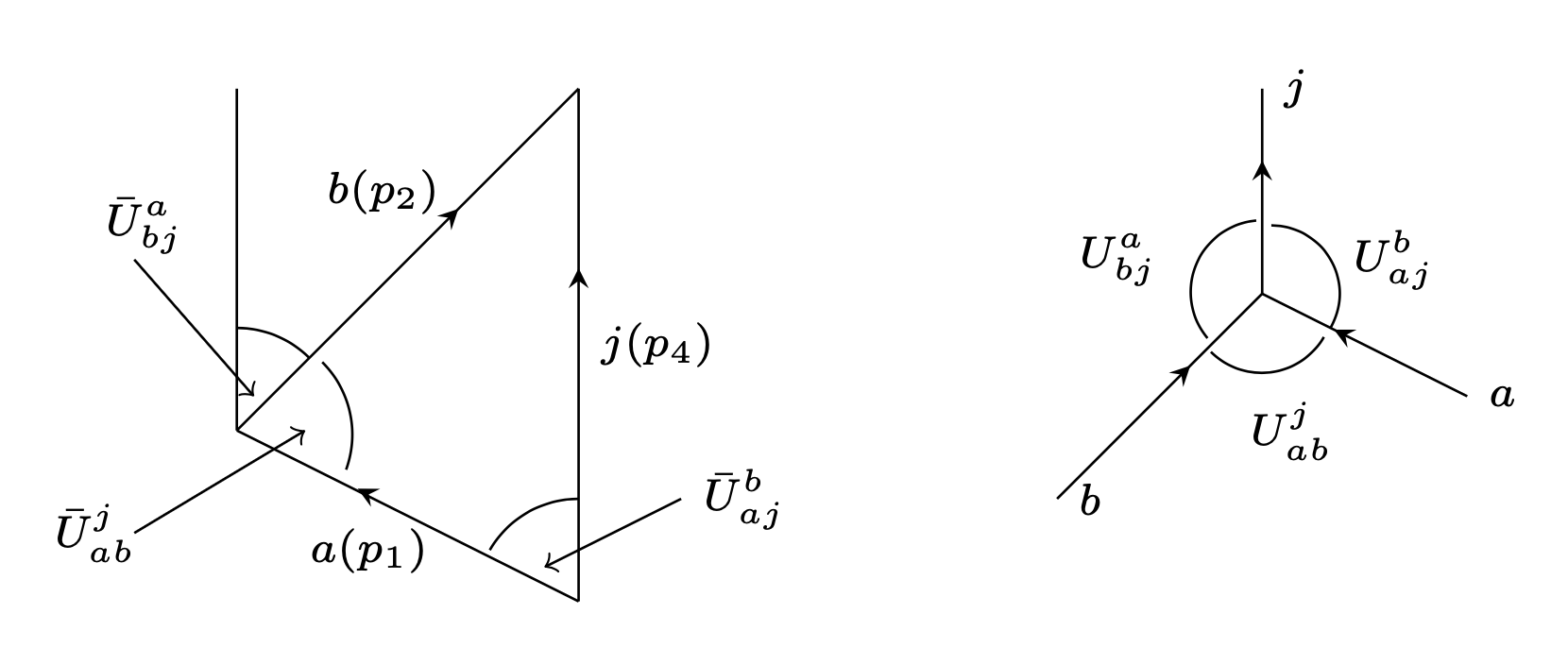}
\caption{On-shell vertex on the right and its dual description on the left. The lengths of the arrows composing the triangle are equal to the particle masses $m_a$, $m_b$ and $m_j$.}
\label{fig:Davide_triangular_relation}
\end{center}
\end{figure}

We notice that the S-matrix has simple poles any time the Mandelstam variables $s$ or $t$ are evaluated at the on-shell value of one of the masses of the particles propagating in the $s$ or $t$ channels. Let us suppose that we are on the pole $s=m_j^2$, for some particle $j$ propagating in the $s$ channel. To find out what rapidity corresponds to this singularity, we need to solve
\begin{equation}
\label{eq:Davide_spole_equation}
m_a^2+m_b^2+2 m_a m_b \cosh \theta = m_j^2 \,.
\end{equation}
Here, the particles are assumed to be asymptotic states of the theory; this implies that equation~\eqref{eq:Davide_spole_equation} has no solution for real values of $\theta$. If this were not the case, then the particle $j$ could decay into the particles $a$ and $b$; this is in contradiction with the starting hypothesis that the theory is integrable and the number of particles is conserved in a scattering process. 
To prevent decay processes, we must require that any time a $3$-point coupling $C^{(3)}_{ab\bar{j}}$ is nonzero, then the mass of each particle appearing in the coupling must be smaller than the sum of the other two. 
As a consequence of this, the masses of three
particles admitting a nonzero $3$-point coupling can be
drawn in Euclidean space as the sides of a triangle, as shown on the LHS of figure~\ref{fig:Davide_triangular_relation}.
Defining $\bar{U}^j_{ab}$ to be the angle opposite to the side $m_j$ in the triangle composed of the masses $m_a$, $m_b$ and $m_j$ (see figure~\ref{fig:Davide_triangular_relation}), then
the value of $m_j$ is given by
\begin{equation}
m_j^2=m_a^2+m_b^2+2 m_a m_b \cos U^j_{ab} \,, \qquad U^j_{ab} \equiv \pi - \bar{U}^j_{ab} \,,
\end{equation}
and the solution to equation~\eqref{eq:Davide_spole_equation} is
\begin{equation}
\theta=i U^j_{ab} = i \left( \pi - \bar{U}^j_{ab}\right) \,, \quad 0< U^j_{ab}< \pi \,.
\end{equation}
Expanding $\theta$ around the singularity $i U^{j}_{ab}$ we find that
\begin{equation}
\begin{split}
M^{cd}_{ab}(\theta) &\sim \frac{i (iC_{ab \bar{j}}) (iC_{j \bar{c} \bar{d}})}{2 m_a m_b \left(\cosh{\theta}- \cos U^j_{ab} \right)} \sim \frac{(i C_{ab \bar{j}}) (i C_{j \bar{c} \bar{d}})}{2 m_a m_b \sin{U^j_{ab}} \left( \theta-i U^{j}_{ab} \right)}\\
&= - \frac{(C_{ab \bar{j}}) (C_{j \bar{c} \bar{d}})}{4 \Delta_{abj}  \left( \theta-i U^{j}_{ab} \right)}\,,
\end{split}
\end{equation}
where $\Delta_{abj}$ is the area of the triangle composed of the masses $m_a$, $m_b$ and $m_j$.

Repeating a similar argument for a $t$ channel pole, we obtain
\begin{equation}
\begin{split}
M^{cd}_{ab}(\theta) &\sim \frac{i (iC_{a\bar{d} \bar{k}}) (iC_{k b \bar{c} })}{2 m_a m_d \left(-\cosh{\theta}- \cos U^k_{ad} \right)} \sim -\frac{(iC_{a\bar{d} \bar{k}}) (iC_{k b \bar{c} })}{2 m_a m_b \sin{\bar{U}^k_{ad}} \left( \theta-i \bar{U}^{k}_{ad} \right)}\\
&=  \frac{(C_{a \bar{d} \bar{k}}) (C_{k b \bar{c} })}{4 \Delta_{adk}  \left( \theta-i \bar{U}^{k}_{ad} \right)}\,,
\end{split}
\end{equation}
Expanding also the normalization factor in~\eqref{eq:Davide_S_mat_M_connection}, one finds out that at the pole locations we have
\begin{equation}
\begin{split}
&S^{cd}_{ab}(\theta) \sim + i \frac{(C_{ab\bar{j}}) (C_{j \bar{c} \bar{d}}) }{32 \Delta^2_{abj}} \, \frac{1}{\theta - i U^j_{ab}} \,, \qquad j \ \text{particle s-channel pole}\,,\\
&S^{cd}_{ab}(\theta)  \sim - i \frac{(C_{a \bar{d}\bar{k}}) (C_{k b \bar{c}})}{32 \Delta^2_{adk}} \, \frac{1}{\theta - i \bar{U}^k_{ad}} \,, \qquad k \ \text{particle t-channel pole}\,.
\end{split}
\end{equation}
In unitary theories, if the process is purely elastic (meaning that $c=a$ and $d=b$) then we have
\begin{equation}
\label{eq:Davide_residue_rule_st}
\begin{split}
&S^{ab}_{ab}(\theta) \sim +i \frac{|C_{ab\bar{j}}|^2 }{32 \Delta^2_{abj}} \, \frac{1}{\theta - i U^j_{ab}} \,, \qquad j \ \text{particle s-channel pole}\,,\\
&S^{ab}_{ab}(\theta)  \sim - i \frac{|C_{a \bar{d}\bar{k}}|^2}{32 \Delta^2_{abk}} \, \frac{1}{\theta - i \bar{U}^k_{ab}} \,, \qquad k \ \text{particle t-channel pole}\,.
\end{split}
\end{equation}
The reality of the Lagrangian requires condition~\eqref{eq:Davide_coupling_compl_conj} to be satisfied\footnote{This is the case only if the theory is unitary.}. Using this fact, the residues at the poles are proportional to the absolute values of the couplings; they are positive for particles propagating in the $s$ channel, and negative for particles propagating in the $t$ channel, as highlighted in the expression above. More specifically, we have
\begin{equation}
\text{Res} \left( S^{ab}_{ab}(i u) \right)\biggl|_{u=U^j_{ab}}= \frac{|C_{ab\bar{j}}|^2 }{32 \Delta^2_{abj}} \,, \qquad \text{Res} \left( S^{ab}_{ab}(i u) \right)\biggl|_{u=\bar{U}^k_{ab}}= -\frac{|C_{ab\bar{k}}|^2 }{32 \Delta^2_{abk}} \,.
\end{equation}

As an axiom of the bootstrap for (1+1)-dimensional theories, we require the S-matrix to be a meromorphic function on the entire $\theta$ plane. On the opposite, it is a function with branch cuts 
$$s \le (m_a - m_b)^2  \quad \text{and} \quad s \ge (m_a+m_b)^2
$$
on the $s$-plane. The $s$-plane with branch cuts is mapped to the strip
\begin{equation}
\label{eq:Davide_phys_strip}
0< \text{Im} (\theta) < \pi \,.
\end{equation}
Physical values of the external momenta correspond to taking $s$ on the upper edge of the cut $((m_a+m_b)^2, +\infty)$, which on the $\theta$ plane is mapped to $(0, +\infty)$. Poles associated with the propagation of bound states correspond to values of $s$ in the interval
$$
(m_a-m_b)^2<s<(m_a+m_b)^2 \,.
$$
On the $\theta$ plane they correspond to purely imaginary values of $\theta$ in the strip~\eqref{eq:Davide_phys_strip}. From now on, we will refer to the region identified by~\eqref{eq:Davide_phys_strip}
as the \textit{physical strip} of the $\theta$ plane. We refer to~\cite{Dorey:1996gd} for more details on the map between $\theta$ and $s$ plane, and associated cut structure. Most of the properties that are derived in these notes as axiomatic conditions on the ZF algebra can be equivalently obtained as analyticity conditions on the S-matrix. 

As we just discussed, if there exists a nonzero coupling $C_{ab\bar{j}}$ mediating the interaction between  three on-shell particles $a$, $b$ and $j$ 
, then the light-cone components (see definition~\eqref{eq:Davide_light_cone_comp}) $p_1$, $p_2$ and $p_4$ making the process
$$
a(p_1)+b(p_2)\to c(p_4)
$$
on-shell are complex numbers satisfying 
\begin{equation}
\label{eq:Davide_bstate_lightcone_constr}
    p_1+p_2=p_4
\end{equation}
and having absolute values equal respectively to $m_a$, $m_b$ and $m_j$. By considering the conservation of the light cone components then \eqref{eq:Davide_bstate_lightcone_constr} can be written as
\begin{equation}
\label{fusing_3_momenta_phases_expressed_124_PhD_Thesis_Chapter_1}
    m_a e^{iU_1}+m_b e^{iU_2}=m_j e^{iU_4}
\end{equation}
where the imaginary values of the rapidities of the different particles have been labelled by $i U$. A similar equality is obtained for the other light-cone components of the momenta, $ \bar{p}_1+\bar{p}_2=\bar{p}_4$, corresponding to substitute $U$ with $-U$ for all the rapidities in~\eqref{fusing_3_momenta_phases_expressed_124_PhD_Thesis_Chapter_1}.
The three complex numbers in~\eqref{fusing_3_momenta_phases_expressed_124_PhD_Thesis_Chapter_1} close a mass-triangle corresponding to the $3$-point vertex $C^{(3)}_{ab \bar{j}}$. By looking at the triangle in figure~\ref{fig:Davide_triangular_relation}, assuming the direction of $p_4$ to be the axis with respect to which the angles are measured in a counterclockwise way, 
we see that $p_1=m_a e^{i \bar{U}_{aj}^b}$, $p_2=m_b e^{-i \bar{U}_{bj}^a}$ and $p_4=m_j$; the conservation equations for the light-cone components of the momentum can therefore be written as

\begin{subequations}
\label{eq:Davide_bound_st_fusion_mom}
\begin{align}
\label{eq:Davide_bound_st_fusion_mom1}
 &m_a e^{i \bar{U}_{aj}^b}+m_b e^{-i\bar{U}_{bj}^a}=m_j  \ \ \text{(conservation of $Q_1$)},\\
\label{eq:Davide_bound_st_fusion_mom2}
    &m_a e^{-i \bar{U}_{aj}^b}+m_b e^{i\bar{U}_{bj}^a}=m_j \ \ \text{(conservation of $Q_{-1}$)}.
\end{align}
\end{subequations}

\begin{figure}
\begin{center}
    \includegraphics[width=0.4\linewidth]{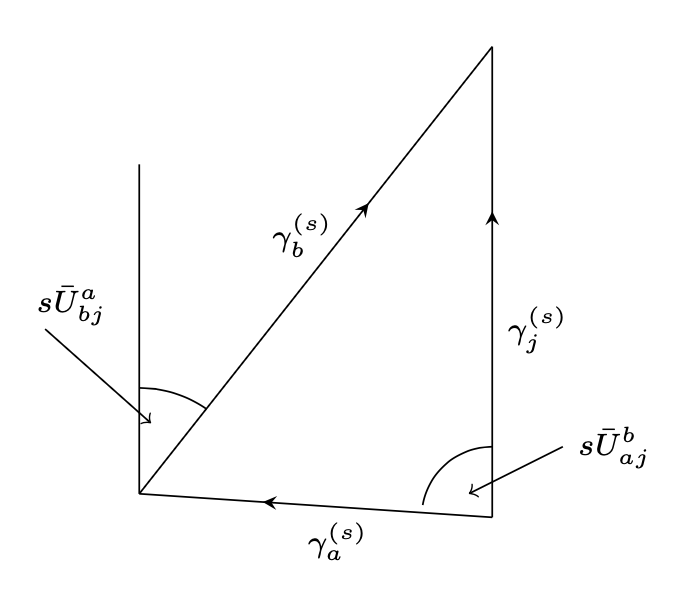}
\caption{Closure relation associated to the conservation of $Q_s$ when $C_{ab\bar{j}}\ne 0$.}
\label{fig:Davide_Triangular_relation_of_a_b_j_higher_s}
\end{center}
\end{figure}

The conservation of the light-cone components of the momentum~\eqref{eq:Davide_bound_st_fusion_mom} can be extended to all the higher-spin conserved charges in a natural way. The idea is that the particle $j$, propagating with rapidity $\theta_4$ in figure~\ref{fig:Davide_triangular_relation}, can be seen as a superposition of two bound particles $a$ and $b$, propagating with rapidities $\theta_1=\theta_4+i\bar{U}_{aj}^b$ and $\theta_2=\theta_4-i\bar{U}_{bj}^a$ respectively. If the S-matrix is purely elastic, for which particles and representations can be identified (we have a single particle for each representation), we have
\begin{equation}
\label{ea:Davide_Ac_as_Aa_Ab} \zfa^\dagger_b(\theta_2) \zfa^\dagger_a(\theta_1)=\zfa^\dagger_j(\theta_4).
\end{equation}
Acting on such a state with any pairs of higher spin conserved charges, $Q_s$ and $Q_{-s}$, and comparing the eigenvalues obtained on the two sides of~\eqref{ea:Davide_Ac_as_Aa_Ab}, we obtain
\begin{subequations}
\label{eq:Davide_bound_st_fusion_spins}
\begin{align}
\label{eq:Davide_bound_st_fusion_spins1}
 &\gamma^{(s)}_a e^{i s \bar{U}_{aj}^b}+\gamma^{(s)}_b e^{-i s \bar{U}_{bj}^a}=\gamma^{(s)}_j  \ \ \text{(conservation of $Q_s$)},\\
\label{eq:Davide_bound_st_fusion_spins2}
    &\gamma^{(s)}_a e^{-i s \bar{U}_{aj}^b}+\gamma^{(s)}_b e^{is\bar{U}_{bj}^a}=\gamma^{(s)}_j \ \ \text{(conservation of $Q_{-s}$)}.
\end{align}
\end{subequations}
Such `fusion relations' provide a generalisation of~\eqref{eq:Davide_bound_st_fusion_mom} to the higher-spin conserved charges of the model. As it happens for the momenta, also the fusion relations of higher-spin charges can be drawn in the complex plane as closure conditions of triangles (this time having sides of length $\gamma_a^{(s)}$,  $\gamma_b^{(s)}$ and  $\gamma_j^{(s)}$); the pictorial representation of~\eqref{eq:Davide_bound_st_fusion_spins} is given in figure~\ref{fig:Davide_Triangular_relation_of_a_b_j_higher_s}.
If the S-matrix is not purely-elastic then fusion is telling us that the representation $J$ is in the space obtained from the tensor product of the representations $A$ and $B$:
\begin{equation}
J(\theta_4) \subset  \rrb(\theta_4-i \bar{U}^a_{bj})  \otimes \rra(\theta_4+i \bar{U}^b_{aj}) \,.
\end{equation}
Labelling by $d_J$ the dimensionality of the representation $J$ then we can write
\begin{equation}
\label{eq:Davide_j_particle_from_fusion}
\zfa^\dagger_j(\theta_4)=\sum_{a \in \rra, b \in \rrb} \alpha^j_{ba} \zfa_b^\dagger(\theta_4- i \bar{U}^a_{bj}) \zfa_a^\dagger(\theta_4+ i \bar{U}^b_{aj}) \,, \qquad j=1, \, \dots \, d_J \,,
\end{equation}
for properly tuned coefficients $\alpha^j_{ba}$.
Since the eigenvalues of the higher spin charges are the same for all the particles in the same representation, then acting with $Q_s$ and $Q_{-s}$ on~\eqref{eq:Davide_j_particle_from_fusion} leads to 
\begin{subequations}
\label{eq:Davide_bound_st_fusion_spinsrep}
\begin{align}
\label{eq:Davide_bound_st_fusion_spins1rep}
 &\gamma^{(s)}_\rra e^{i s \bar{U}_{aj}^b}+\gamma^{(s)}_\rrb e^{-i s \bar{U}_{bj}^a}=\gamma^{(s)}_J  \ \ \text{(conservation of $Q_s$)},\\
\label{eq:Davide_bound_st_fusion_spins2rep}
    &\gamma^{(s)}_\rra e^{-i s \bar{U}_{aj}^b}+\gamma^{(s)}_\rrb e^{is\bar{U}_{bj}^a}=\gamma^{(s)}_J \ \ \text{(conservation of $Q_{-s}$)}.
\end{align}
\end{subequations}
The set of relations~\eqref{eq:Davide_bound_st_fusion_spins1rep} is known as the `conserved charge bootstrap'. 
Starting with a set of masses and $3$-point couplings, all the angles of the mass-fusing triangles are determined. From them, the angles of the higher spin triangles are fixed, being just the angles of the mass-triangles multiplied by $s$, the spin of the charges (as shown in figure~\ref{fig:Davide_Triangular_relation_of_a_b_j_higher_s}). 
This returns an overdetermined set of constraints for $\gamma_{i}^{(s)}$, 
the eigenvalues of the higher-spin charges. In a theory with $r$ different types of particles, for a given $s$, if the only solution to such constraints is the trivial one 
\begin{equation}
(\gamma_1^{(s)}, \dots , \gamma_r^{(s)})=(0, \dots, 0)\,,
\end{equation}
then there is no conserved charge of spin $s$. Given the masses and the $3$-point couplings, the fusing equations constrain the allowed spins and the relative one-particle eigenvalues of any local conserved charges. The eigenvalues of such charges are defined up to overall multiplicative factors, one for each $s$, that do not modify the fusing angles of the triangles in figure~\ref{fig:Davide_Triangular_relation_of_a_b_j_higher_s}.

\begin{figure}
\begin{center}
        \includegraphics[width=0.9\linewidth]{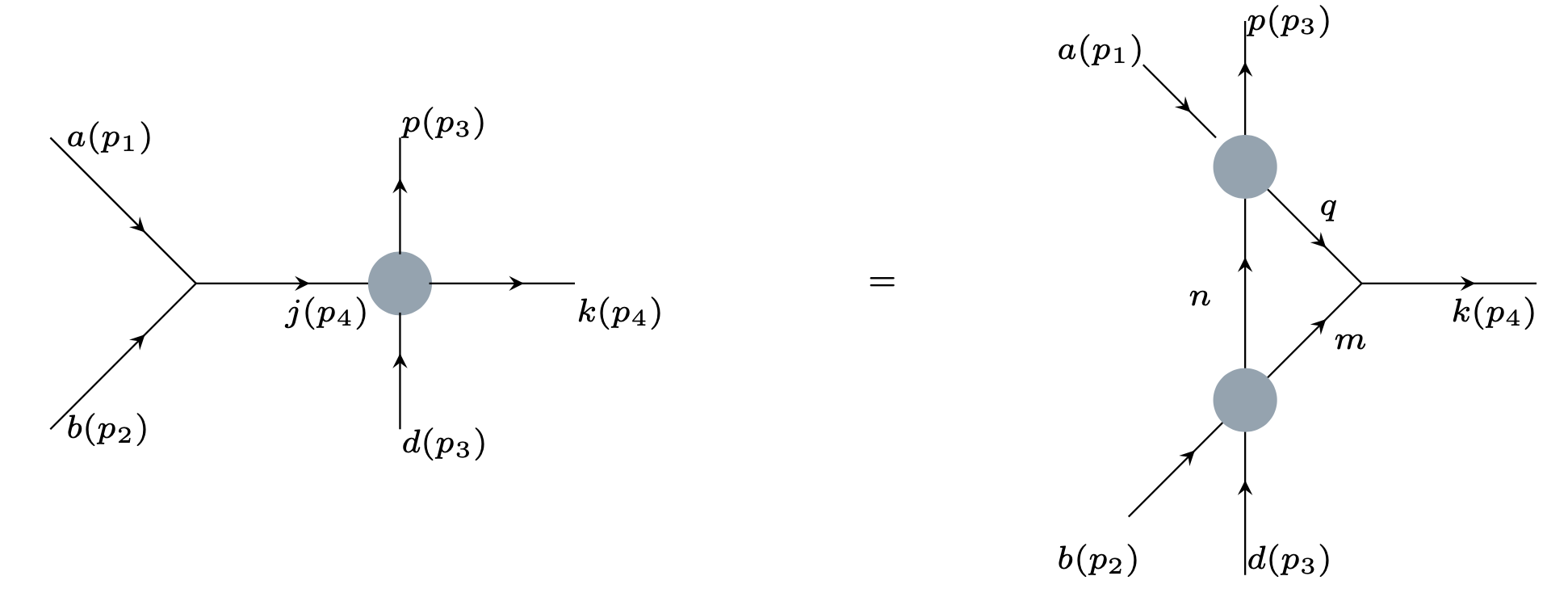}
\end{center}
\caption{Pictorial representation of an S-matrix bootstrap constraint.}
\label{fig:Davide_S_matrix_bootstrap}
\end{figure}

The argument can be repeated similarly for the S-matrix and leads to a set of algebraic bootstrap relations \cite{Karowski:1978ps} connecting the S-matrix elements to one another. Such equations emerge from the following fusing idea: suppose that $j$ is a bound state of two elementary particles $a$ and $b$. Then consider a particle of type $d$; it can interact before or after the particles $a$ and $b$ fuse together to generate $j$. Through the action of the higher-spin conserved charges, it is possible to move from the LHS to the RHS picture in figure~\ref{fig:Davide_S_matrix_bootstrap}. 
By equating the two expressions, the S-matrix $S_{\rrd J}$ can be obtained from the tensor product of the elements $S_{\rrd \rra}$ and $S_{\rrd \rrb}$ shifted by the proper fusing angles. From the point of view of the ZF algebra, we should imagine a particle of type $d \in \rrd$ scattering with the element in~\eqref{eq:Davide_j_particle_from_fusion}
\begin{equation}
\label{eq:Davide_Sj_from_fusion_step1}
\zfa^\dagger_d(\theta_3) \zfa^\dagger_j(\theta_4)= \zfa^\dagger_d(\theta_3)  \sum_{a \in \rra, b \in \rrb} \alpha^j_{ba} \zfa_b^\dagger(\theta_4- i \bar{U}^a_{bj}) \zfa_a^\dagger(\theta_4+ i \bar{U}^b_{aj}) \,, \qquad j=1, \, \dots \, d_J \,.
\end{equation}
After moving $\zfa^\dagger_d(\theta_3) $ to the right on both sides of~\eqref{eq:Davide_Sj_from_fusion_step1}, we obtain  for fixed $q \in \rra$, $m \in \rrb$ and $p \in \rrd$:
\begin{equation}
\label{eq:Davide_bootstrap_fusion_inelastic}
\sum_{k \in J} S^{pk}_{dj}(\theta_{34}) \alpha^k_{mq}=\sum_{a \in \rra, b \in \rrb, n \in \rrd } \alpha^j_{ba} S^{nm}_{db}(\theta_{34} + i \bar{U}^a_{bj}) S_{na}^{pq}(\theta_{34} - i \bar{U}^b_{aj}) \,.
\end{equation}
The values of the coefficients $\alpha^k_{ij}$ are fixed by representation theory, and are model-dependent.
\begin{exercise}
Starting from~\eqref{eq:Davide_Sj_from_fusion_step1} derive the fusion relation~\eqref{eq:Davide_bootstrap_fusion_inelastic}.
\end{exercise}

\begin{solution}
After moving $\zfa^\dagger_d(\theta_3)$ to the right the LHS and RHS of~\eqref{eq:Davide_Sj_from_fusion_step1} become
\begin{equation}
\begin{split}
\text{LHS}&=\sum_{p \in \rrd, k \in J} S^{pk}_{dj}(\theta_{34}) \zfa^\dagger_k(\theta_4) \zfa^\dagger_p(\theta_3) \,,\\
&=\sum_{p \in \rrd, k \in J} \sum_{q \in \rra, m \in \rrb} S^{pk}_{dj}(\theta_{34}) \alpha^k_{mq} \zfa^\dagger_m(\theta_4 - i \bar{U}^a_{bj}) \zfa^\dagger_q(\theta_4 + i \bar{U}^b_{aj}) \zfa^\dagger_p(\theta_3) \,,
\end{split}
\end{equation}
\begin{equation}
\begin{split}
\text{RHS}=\sum_{a, q \in \rra} \sum_{b, m \in \rrb} \sum_{n, p \in \rrd}  \alpha^j_{ba} S^{nm}_{db}(\theta_{34} + i \bar{U}^a_{bj}) &S_{na}^{pq}(\theta_{34} - i \bar{U}^b_{aj}) \\
&\times \zfa^\dagger_m(\theta_4 - i \bar{U}^a_{bj}) \zfa^\dagger_q(\theta_4 + i \bar{U}^b_{aj}) \zfa^\dagger_p(\theta_3) \,.
\end{split}
\end{equation}
Comparing LHS and RHS we obtain the fusion relation~\eqref{eq:Davide_bootstrap_fusion_inelastic}.
\end{solution}

Of course, it is possible to embed the elements $S^{cd}_{ab}$ into a single S-matrix, as shown in section~\ref{sec:Davide_matrix_form}.
Applying two times the change of basis~\eqref{eq:Davide_change_basis_S}, the fusion equation takes the form
\begin{equation}
\label{eq:Davide_EdEj_change_of_basis}
\begin{split}
&\left(E_d^{(\rrd)} \otimes E_j^{(J)} \right)_{\text{in}} =\\
&\left(1 \otimes \mathbf{\widehat{S}}_{\rrd \rra}(\theta_{34}-i \bar{U}^b_{aj}) \right)\left(\mathbf{\widehat{S}}_{\rrd \rrb}(\theta_{34}+i \bar{U}^a_{bj}) \otimes 1 \right) \left(E_d^{(\rrd)} \otimes E_j^{(J)} \right)_{\text{out}}\,,
\end{split}
\end{equation}
from which we can read the S-matrix for the bound state representation
\begin{equation}
\label{eq:Davide_Sec_boot_fusion_rep}
C_{ab \bar{j}} \ne 0 \implies \mathbf{\widehat{S}}_{\rrd J} (\theta)=  \left(1 \otimes \mathbf{\widehat{S}}_{\rrd \rra}(\theta-i \bar{U}^b_{aj}) \right)\left(\mathbf{\widehat{S}}_{\rrd \rrb}(\theta+i \bar{U}^a_{bj}) \otimes 1 \right) \, .
\end{equation}
While~\eqref{eq:Davide_EdEj_change_of_basis} is an exact equality, the relation~\eqref{eq:Davide_Sec_boot_fusion_rep} is valid only if the action takes place in the subspace
$$
\rrd \otimes J  \subset \rrd \otimes \rrb \otimes \rra \,,
$$
where the bound state lives.
Indeed, the S-matrix defined in~\eqref{eq:Davide_Sec_boot_fusion_rep} acts on the space $\rrd \otimes \rrb \otimes \rra$ \footnote{In particular it maps 
$$
\rrd \otimes \rrb \otimes \rra \to \rrb \otimes \rra \otimes \rrd \,.
$$}
, whose dimensionality is, in general, bigger than the dimensionality of $\rrd \otimes J$. This is always the case if $d_J< d_\rra \cdot d_\rrb$.

We should stress that theories containing a single particle for each representation have a purely elastic S-matrix
\begin{equation}
\label{eq:Davide_purely_elastic_Smat}
S^{cd}_{ab}(\theta)= S_{ab}(\theta) \delta^c_a \delta^d_b \,.
\end{equation}
In this case, the fusion equations drastically simplify and take the form
\begin{equation}
\label{eq:Davide_Sec_boot_fusion}
C_{ab \bar{j}} \ne 0 \implies S_{dj} (\theta)= S_{db} (\theta+i \bar{U}^a_{bj})S_{da} (\theta-i \bar{U}^b_{aj}) .
\end{equation}

\subsection{Singlet states and crossing}
\label{sec:Davide_crossing}

In each theory, we can see the vacuum state as a particular bound state made of copies of particles and anti-particles with opposite energies and momenta. In general, we can construct many of these vacuum states, one for each representation belonging to the spectrum. We label these vacua by \textit{singlet states}.
For a given representation $\rra$, we associate a singlet state given by
\begin{equation}
\label{eq:singlet_state}
\Omega_\rra(\theta)= \sum_{a \in \rra} \lambda_a \zfa^\dagger_a(\theta) \zfa^\dagger_{\bar{a}}(\theta + i \pi)\,,
\end{equation}
for properly tuned coefficients $\lambda_a$. Since particles and anti-particles have the same mass (which is identified by the representation $\rra$), particle–antiparticle pairs with rapidities differing by $i \pi$ form a zero-energy, zero-momentum singlet. Note indeed that
\begin{equation}
(E(\theta+i\pi), P(\theta+i \pi))= m (\cosh(\theta+ i \pi), \sinh(\theta+ i \pi))=-(E(\theta), P(\theta)) \,.
\end{equation}
If we act with the light cone components of the energy and momentum on this state, we get zero:
\begin{equation}
Q_{\pm 1} \Omega_\rra(\theta)= \sum_{a \in \rra} \lambda_a \left(m_\rra e^{\pm \theta }+ m_\rra e^{\pm (\theta + i \pi)} \right) \zfa^\dagger_a(\theta) \zfa^\dagger_{\bar{a}}(\theta+ i \pi) =0\,.
\end{equation}
Similarly, we can act with any higher-spin conserved charge and obtain
\begin{equation}
\begin{split}
Q_{\pm s} \Omega_\rra(\theta)&= \sum_{a \in \rra} \lambda_a \left(\gamma^{(s)}_{\rra} e^{\pm s \theta }+ \gamma^{(s)}_{\bar{\rra}} e^{\pm s (\theta + i \pi)} \right) \zfa^\dagger_a(\theta) \zfa^\dagger_{\bar{a}}(\theta + i \pi)\\
&= \sum_{a \in \rra} \lambda_a e^{\pm s \theta } \left(\gamma^{(s)}_{\rra}  + \gamma^{(s)}_{\bar{\rra}} (-1)^s  \right) \zfa^\dagger_a(\theta ) \zfa^\dagger_{\bar{a}}(\theta+i \pi) \,.
\end{split}
\end{equation}
The requirement that the singlet is annihilated by all the higher-spin local conserved charges requires that
\begin{equation}
\gamma^{(s)}_\rra= (-1)^{s+1} \gamma^{(s)}_{\bar{\rra}} \,.
\end{equation}
Particle and anti-particle representations are then distinguished by having opposite eigenvalues under the action of the even higher-spin conserved charges, with $s=2, 4, \dots$. Real particles, for which $\rra=\bar{\rra}$, have zero eigenvalues when $s$ is even.

As for any bound state, one can define the S-matrix between this singlet and the other particles of the theory through the bootstrap equation.
Let us scatter the singlet in~\eqref{eq:singlet_state} with an element $\zfa^\dagger_d(\theta_2)$ in the representation $\rrd$ coming from the right. Then, applying two times the commutation relations of the ZF algebra, we have
\begin{equation}
\label{eq:Davide_singlet_state_withAd}
\begin{split}
 \Omega_\rra(\theta_1) \zfa^\dagger_d(\theta_2)&= \sum_{a \in \rra} \lambda_a \zfa^\dagger_a(\theta_1) \zfa^\dagger_{\bar{a}}(\theta_1+i \pi)\,\zfa^\dagger_d(\theta_2) \\
 &= \sum_{a, n \in \rra} \sum_{f \in \bar{\rra}} \sum_{e,k \in \rrd} \lambda_a \zfa^\dagger_k(\theta_2) S^{n k}_{ae} (\theta_{12}) S^{fe}_{\bar{a} d}(\theta_{12}+i \pi) \zfa^\dagger_n(\theta_1) \zfa^\dagger_{f}(\theta_1+i \pi) \,.
 \end{split}
\end{equation}
Following the idea proposed in~\cite{Beisert:2005tm} in the context of $N=4$ SYM, we require that scattering any particle through such a singlet must leave the state unchanged, meaning that 
\begin{mdframed}
\begin{equation}
\label{eq:Davide_first_crossing}
 \Omega_\rra(\theta_1) \zfa^\dagger_d(\theta_2)=  \zfa^\dagger_d(\theta_2) \Omega_\rra(\theta_1) \,.
\end{equation}
\end{mdframed}
Here $\zfa^\dagger_d(\theta_1)$ is a general state scattering the singlet from the right. 
This constraint is known as \textit{crossing equation}.
The constraint~\eqref{eq:Davide_first_crossing} is valid in most of the theories; however, it must be slightly changed for certain exotic models, as we will discuss in section~\ref{sec:generalised_crossing}.

Imposing~\eqref{eq:Davide_first_crossing}, then from~\eqref{eq:Davide_singlet_state_withAd} we derive the following constraint
\begin{equation}
\label{eq:Davide_crossing_in_components}
\sum_{a \in \rra} \sum_{f \in 
\bar{\rra}} \sum_{e \in \rrd} \lambda_a S^{nk}_{ae}(\theta_{12}) S^{fe}_{\bar{a} d} (\theta_{12} + i \pi) = \lambda_n \delta_{kd} \delta_{f \bar{n}}
\end{equation}
for the coefficients $\lambda_a$ and the different S-matrix elements.
If the symmetry algebra underlying the model is known, then the coefficients $\lambda_a$ can be separately fixed by the requirement that the singlet is annihilated by all the generators of the symmetry.

As for the bound states, we can write the scattering between the singlet and a state $\zfa_d^\dagger$ coming from the right as
\begin{equation}
\left( \Omega_\rra \otimes E_d^{(\rrd)} \right)_{\text{in}}= \left( \mathbf{\widehat{S}}_{\rra \rrd}(\theta_{12}) \otimes 1 \right) \left(  1 \otimes \mathbf{\widehat{S}}_{\bar{\rra} \rrd}(\theta_{12}+ i \pi) \right) \left( \Omega_\rra \otimes E_d^{(\rrd)} \right)_{\text{out}} \,.
\end{equation}
The scattering is trivial if 
\begin{equation}
\left( \Omega_\rra \otimes E_d^{(\rrd)} \right)_{\text{in}}=\left( E_d^{(\rrd)} \otimes \Omega_\rra \right)_{\text{out}} \,,
\end{equation}
from which we obtain the crossing equation 
\begin{equation}
\label{eq:Davide_crossing_standard_singlet}
\left( E_d^{(\rrd)} \otimes \Omega_\rra \right)_{\text{out}}= \left( \mathbf{\widehat{S}}_{\rra \rrd}(\theta_{12}) \otimes 1 \right) \left(  1 \otimes \mathbf{\widehat{S}}_{\bar{\rra} \rrd}(\theta_{12}+ i \pi) \right) \left( \Omega_\rra \otimes E_d^{(\rrd)} \right)_{\text{out}} \,.
\end{equation}

\paragraph{Crossing in purely-elastic theories.}
The situation simplifies in purely elastic theories, where the S-matrix elements take the form~\eqref{eq:Davide_purely_elastic_Smat}. In these cases, the crossing equations reduce to
\begin{equation}
\label{eq:Davide_crossing_sym_el1}
S_{ad}(\theta) S_{\bar{a} d}(\theta+i \pi)=1 \,.
\end{equation}
Multiplying by $S_{da}(-\theta)$ on both sides and applying braiding unitarity, one can write the crossing equation also as
\begin{equation}
\label{eq:Davide_crossing_sym_el2}
S_{\bar{a} d}(i \pi-\theta)=S_{da}(\theta) \,.
\end{equation}
Applying in order crossing, braiding unitarity, crossing and braiding unitarity on a purely elastic S-matrix, we obtain
\begin{equation}
S_{ab}(\theta)=S_{\bar{b}a} (i \pi - \theta) = S_{a\bar{b}} (\theta - i \pi)^{-1} = S_{b a} (2 i \pi -\theta)^{-1}=S_{ab} (\theta-2 i \pi) \,.
\end{equation}
From the chain of equalities above, we see that any purely elastic S-matrix must be a $2 \pi i$ periodic function in the rapidity. This is the case only if the S-matrix is purely-elastic, meaning that it is of type~\eqref{eq:Davide_purely_elastic_Smat}.

\paragraph{Crossing in the literature.}

In the literature, the crossing equations are normally written in the form
\begin{equation}
\label{eq:Davide_literature_crossing}
S^{kl}_{ij}(\theta)=S^{\bar{j} k}_{\bar{l} i} (i \pi -\theta) = S^{\bar{i} \bar{j}}_{\bar{k} \bar{l}} (\theta) = S^{l \bar{i}}_{j \bar{k}} (i \pi -\theta) \,.
\end{equation}
If an S-matrix satisfies the relation above then 
\begin{equation}
\label{eq:Davide_symm_singlet}
\Omega_\rra (\theta) = \sum_{a \in \rra} \zfa^\dagger_a(\theta) \zfa^\dagger_{\bar{a}}(\theta+ i \pi) 
\end{equation}
(with all coefficients $\lambda_a=1$) trivially commutes with any element of the ZF algebra, and is therefore a singlet.
Indeed in this case the equality~\eqref{eq:Davide_crossing_in_components} becomes
\begin{equation}
\sum_{a \in \rra} \sum_{f \in 
\bar{\rra}} \sum_{e \in \rrd}  S^{nk}_{ae}(\theta_{12}) S^{fe}_{\bar{a} d} (\theta_{12} + i \pi) = \delta_{kd} \delta_{f \bar{n}} \,.
\end{equation}
Because of~\eqref{eq:Davide_literature_crossing} we can write the relation above as
\begin{equation}
\sum_{a \in \rra} \sum_{f \in 
\bar{\rra}} \sum_{e \in \rrd}  S^{nk}_{ae}(\theta_{12}) S^{e a}_{d\bar{f}} (-\theta_{12}) = \delta_{kd} \delta_{f \bar{n}} \,,
\end{equation}
which is satisfied because of braiding unitarity (see equation~\eqref{eq:DavideBraiding}).
The constraints~\eqref{eq:Davide_literature_crossing} then imply that~\eqref{eq:Davide_symm_singlet} must commute with any element of the ZF algebra, and is a singlet of the theory. 

We can summarise this paragraph with the following implication
\begin{equation}
\begin{split}
        S^{kl}_{ij}(\theta)=S^{\bar{j} k}_{\bar{l} i} &(i \pi -\theta) \\
    &\implies  \Omega_\rra (\theta) = \sum_{a \in \rra} \zfa^\dagger_a(\theta) \zfa^\dagger_{\bar{a}}(\theta+ i \pi) \quad  \text{is a singlet} \,.
    \end{split}
\end{equation}
However, we stress that condition~\eqref{eq:Davide_literature_crossing}, as well as the fact that~\eqref{eq:Davide_symm_singlet} is a singlet, is not always true and depends on the basis used to write the S-matrix.
The crossing equations written in this way are correct only if we work with a basis where particles and anti-particles are connected by complex conjugation. Finding the right basis where this is the case can often be difficult, especially if there is no Lagrangian and no straightforward notion of what should be the particle content of the theory. If one work in a basis where particles and anti-particles are not connected by complex conjugation (for example, they are twisted by some constant phases), then condition~\eqref{eq:Davide_literature_crossing} might not be true. On the other hand, a singlet can be defined in any basis with the only requirement that it needs to be annihilated by all the symmetries of the theory. In general, this is sufficient to uniquely determine the coefficients $\lambda_a$. One can obtain crossing equations by imposing trivial commutation relations between the singlet and the other states on a general basis. A better basis (connected by a unitary transformation) can be found afterwards. 
We will return to this point later, with an exercise.

\subsection{Exchange relations and generalised crossing}
\label{sec:generalised_crossing}

In this section, we generalise crossing to theories with non-trivial exchange relations along the lines of~\cite{Frolov:2025ozz}.
There are certain theories where there is no basis
allowing for crossing to take the form~\eqref{eq:Davide_literature_crossing}.
This is the case if the singlet cannot be written in the completely symmetric form~\eqref{eq:Davide_symm_singlet}, as previously discussed. A simple example where this happens is the $SU(2)$ chiral Gross-Neveu model.
This model is characterised by two particles of the same mass in the fundamental representation of $SU(2)$, which we label by $\uparrow(\theta)$ and $\downarrow(\theta)$.
The S-matrix must commute with the generators of $SU(2)$, and  the singlet under the action of $SU(2)$ is given by
\begin{equation}
\Omega(\theta)_{su(2)}= \frac{1}{\sqrt{2}} \left(\uparrow(\theta)   \downarrow(\theta+i \pi) -   \downarrow(\theta) \uparrow(\theta+i \pi) \right)\,,
\end{equation}
which is anti-symmetric (and not symmetric as wanted to have crossing in the form~\eqref{eq:Davide_literature_crossing}).
Another class of theories where the crossing equations need to be modified is the class of $A_n$ minimal models deformed by the relevant operator $\Phi_{(1,3)}$, recently revisited in~\cite{Copetti:2024rqj,Copetti:2024dcz}. These are examples of models for which in the large rapidity limit $\theta_{12} \to +\infty$ the S-matrix is not proportional to the permutation operator. We have instead
\begin{equation}
\lim_{\theta \to +\infty } \mathbf{\widehat{S}}(\theta) = \mathbf{\widehat{R}} = \, R^{cd}_{ab} (E_{da} \otimes E_{cb}) \,,
\end{equation}
where $\hat{\mathbf{R}}$ is a constant matrix. 
This feature follows from the fact that these models have non-trivial exchange relations in the free theory limit, as we discuss below following~\cite{Frolov:2025ozz}.

Consider a theory having creation and annihilation operators that in the free theory limit $\theta_1 \gg \theta_2$ satisfy
\begin{equation}
\mathbf{a}^\dagger_a(\theta_1) \, \mathbf{a}^\dagger_b(\theta_2) =  \mathbf{a}^\dagger_d(\theta_2) \mathbf{a}^\dagger_c(\theta_1) R^{cd}_{ab} \,,
\end{equation}
where the elements $R^{cd}_{ab}$ are independent on $\theta_1$ and $\theta_2$. The simplest case corresponds to 
\begin{equation}
R^{cd}_{ab}= \delta^c_a \, \delta^d_b \, e^{-2 \pi i s_{ab}} \,,
\end{equation}
where $s_{ab}= s_{ba}$ is a real number associated to the relative spin of the operators  $\mathbf{a}^\dagger_a$ and $\mathbf{a}^\dagger_b$.
States in the in and out basis are defined by
\begin{equation}
| \theta_1, \, \theta_2 \rangle^{\text{in}}_{ab} = {\mathbf{a}^\dagger}^{\text{in}}_a(\theta_1) \, {\mathbf{a}^\dagger}^{\text{in}}_b(\theta_2) | 0 \rangle \,, \qquad | \theta_1, \, \theta_2 \rangle^{\text{out}}_{ab} = {\mathbf{a}^\dagger}^{\text{out}}_a(\theta_1) \, {\mathbf{a}^\dagger}^{\text{out}}_b(\theta_2) | 0 \rangle \,, \qquad \theta_1>\theta_2 \,.
\end{equation}
As usual, these states are connected by a physical S-matrix, which we label by ${\mathbb S}$:
\begin{equation}
\begin{split}
| \theta_1, \, \theta_2 \rangle^{\text{in}}_{ab} = &{\mathbb S}^{cd}_{ab}(\theta_{12}) | \theta_1, \, \theta_2 \rangle^{\text{out}}_{cd}\\
&\implies {\mathbf{a}^\dagger}^{\text{in}}_a(\theta_1) \, {\mathbf{a}^\dagger}^{\text{in}}_b(\theta_2) | 0 \rangle = {\mathbb S}^{cd}_{ab}(\theta_{12}) {\mathbf{a}^\dagger}^{\text{out}}_c(\theta_1) \, {\mathbf{a}^\dagger}^{\text{out}}_d(\theta_2) | 0 \rangle \,.
\end{split}
\end{equation}
To determine the ZF algebra, we should first exchange the creation operators of the out basis
\begin{equation}
{\mathbf{a}^\dagger}^{\text{in}}_a(\theta_1) \, {\mathbf{a}^\dagger}^{\text{in}}_b(\theta_2) | 0 \rangle = {\mathbb S}^{cd}_{ab}(\theta_{12}) {\mathbf{a}^\dagger}^{\text{out}}_f(\theta_2) \, {\mathbf{a}^\dagger}^{\text{out}}_e(\theta_1) R^{ef}_{cd} | 0 \rangle  \,,
\end{equation}
and then replace ${\mathbf{a}^\dagger}$ with the ZF creation operators $\zfa^\dagger$. By doing so, we obtain
\begin{equation}
\zfa^\dagger_a(\theta_1) \, \zfa^\dagger_b(\theta_2) = {\mathbb S}^{cd}_{ab}(\theta_{12}) R^{ef}_{cd} \, \zfa^\dagger_f(\theta_2) \, \zfa^\dagger_e(\theta_1)    \,.
\end{equation}
We refer to~${\mathbb S}^{cd}_{ab}(\theta)$ as the physical S-matrix, which becomes trivial in the free theory limit
\begin{equation}
\lim_{\theta \to + \infty} {\mathbb S}^{cd}_{ab}(\theta)= \delta^c_a \, \delta^d_b \,.
\end{equation}
We refer to $S^{cd}_{ab}(\theta)$ as the Zamolodchikov-Faddeev (ZF) S-matrix, defined by
\begin{equation}
S^{ef}_{ab}(\theta) = {\mathbb S}^{cd}_{ab}(\theta) R^{ef}_{cd} \,.
\end{equation}
Such an S-matrix should be defined for $\theta_1>\theta_2$ and then analytically continued to the entire complex $\theta$ plane. It is the ZF S-matrix $S^{ef}_{ab}(\theta)$ which 
satisfies the usual axioms of analyticity, braiding unitarity, YB equation and modified
crossing symmetry.

To enlarge crossing to this class of theories, we should relax condition~\eqref{eq:Davide_first_crossing}. In particular, we require that the singlet is not destroyed by the scattering, but the state $\zfa^\dagger_d$ can mix inside its representation, so that
\begin{equation}
\sum_f \mathcal{K}_{d f}\left( E_f^{(\rrd)} \otimes \Omega_\rra \right)_{\text{out}}= \left( \mathbf{\widehat{S}}_{\rra \rrd}(\theta_{12}) \otimes 1 \right) \left(  1 \otimes \mathbf{\widehat{S}}_{\bar{\rra} \rrd}(\theta_{12}+ i \pi) \right) \left( \Omega_\rra \otimes E_d^{(\rrd)} \right)_{\text{out}} \,,
\end{equation}
$\mathcal{K}_{d f}$ 
is a constant matrix mixing states in the representation $\rrd$.
To determine the value of this matrix, we need to take the limit $\theta_{12} \to +\infty$. Since the physical S-matrix becomes trivial in this limit, then it holds
\begin{equation}
\sum_f \mathcal{K}_{d f}\left( E_f^{(\rrd)} \otimes \Omega_\rra \right)_{\text{out}}= \left( \mathbf{\widehat{R}}_{\rra \rrd} \otimes 1 \right) \left(  1 \otimes \mathbf{\widehat{R}}_{\bar{\rra} \rrd} \right) \left( \Omega_\rra \otimes E_d^{(\rrd)} \right)_{\text{out}} \,.
\end{equation}
For theories having trivial exchange relations between creation operators, $\mathcal{K}$ is 1, so that crossing equations take the usual form~\eqref{eq:Davide_crossing_standard_singlet}. We refer to~\cite{Frolov:2025ozz} for more details on this topic.

\subsection{Additional symmetries}
\label{sec:Davide_add_sym}

In addition to the properties previously discussed, certain theories exhibit extra symmetries, such as parity (P), charge conjugation (C), and time reversal (T).
These symmetries manifest themselves on the S-matrix elements in the following way
\begin{equation}
\label{eq:Davide_CPT_symmetries}
\begin{split}
&S^{cd}_{ab}(\theta_{12})= S^{dc}_{ba}(\theta_{12}) \qquad \text{(P)}\,,\\
&S^{cd}_{ab}(\theta_{12})= S^{\bar{c} \bar{d}}_{\bar{a} \bar{b}}(\theta_{12}) \qquad \text{(C)}\,,\\
&S^{cd}_{ab}(\theta_{12})= S^{ba}_{dc}(\theta_{12}) \qquad  \, \text{(T)}\,.
\end{split}
\end{equation}
Defining the permutation operator
\begin{equation}
\mathbb{P}_{\rrb \rra} \equiv \sum^{d_\rra}_{i=1} \sum^{d_\rrb}_{j=1} \left(E^{(\rrb \rra)}_{ij} \otimes E^{(\rra \rrb)}_{ji} \right)
\end{equation}
acting on the unit-matrix basis as follows
\begin{equation}
\mathbb{P}_{\rrb \rra} \left(E^{(\rra \rrb)}_{cb} \otimes E^{(\rrb \rra)}_{da} \right) \mathbb{P}_{\rrb \rra} = E^{(\rrb \rra)}_{da} \otimes E^{(\rra \rrb)}_{cb}\,,
\end{equation}
it is possible to show that the parity and time-reversal constraints can be written in the form
\begin{equation}
\label{eq:Davide_PT_matrix}
\begin{split}
&\mathbf{\widehat{S}}_{\rra \rrb}(\theta) = \mathbb{P}_{\rrb \rra} \, \mathbf{\widehat{S}}_{\rrb \rra}(\theta) \,  \mathbb{P}_{\rrb \rra}  \hspace{10mm} \text{(P)}\,,\\
&\mathbf{\widehat{S}}_{\rra \rrb}(\theta) = \mathbf{\widehat{S}}_{\rrb \rra}(\theta)^{t} \hspace{23mm} \text{(T)}\,,
\end{split}
\end{equation}
where by $t$ we mean the transpose. 

\begin{exercise}
Show that the parity and time-reversal constraints in~\eqref{eq:Davide_CPT_symmetries} can be expressed using the matrix notation~\eqref{eq:Davide_PT_matrix}.
\end{exercise}

\begin{solution}
    If parity holds at the level of the S-matrix elements then
\begin{equation}
\begin{split}
\hat{\mathbf{S}}_{\rra \rrb} (\theta)&= S^{cd}_{ab}(\theta) E^{(\rrb \rra)}_{da} \otimes E^{(\rra \rrb)}_{cb} = S^{dc}_{ba}(\theta) E^{(\rrb \rra)}_{da} \otimes E^{(\rra \rrb)}_{cb} \\
&= \mathbb{P}_{\rrb \rra} \left(S^{dc}_{ba}(\theta) E^{(\rra \rrb)}_{cb} \otimes E^{(\rrb \rra)}_{da} \right) \mathbb{P}_{\rrb \rra} = \mathbb{P}_{\rrb \rra} \, \hat{\mathbf{S}}_{\rrb \rra} (\theta) \,  \mathbb{P}_{\rrb \rra} \,.
\end{split}
\end{equation}
Similarly, using time reversal on the S-matrix elements, we can write
\begin{equation}
\begin{split}
\hat{\mathbf{S}}_{\rra \rrb} (\theta)&= S^{cd}_{ab}(\theta) E^{(\rrb \rra)}_{da} \otimes E^{(\rra \rrb)}_{cb} = S^{ba}_{dc}(\theta) E^{(\rrb \rra)}_{da} \otimes E^{(\rra \rrb)}_{cb} \\
&= S^{ba}_{dc}(\theta) \left(E^{(\rra \rrb)}_{ad} \otimes E^{(\rrb \rra)}_{bc} \right)^t =  \hat{\mathbf{S}}_{\rrb \rra} (\theta)^t \,.
\end{split}
\end{equation}
\end{solution}
Now we show the derivation of the constraints in~\eqref{eq:Davide_CPT_symmetries}.

\paragraph{Derivation of parity.}

Parity is a unitary operator flipping the positions and momenta of the particles. It acts on the Hilbert space of in and out states as follows
\begin{equation}
\mathcal{P} \left(\zfa^\dagger_a(\theta_1) \zfa^\dagger_b(\theta_2) \right) = \zfa^\dagger_b(-\theta_2) \zfa^\dagger_a(-\theta_1) \,.
\end{equation}
One should imagine the state to be reflected in a mirror.
If we start with a certain ZF algebra
\begin{equation}
\label{eq:Davide_beforeparity_ZF}
\zfa^\dagger_a(\theta_1) \zfa^\dagger_b(\theta_2)= S^{cd}_{ab}(\theta_1, \theta_2) \zfa^\dagger_d(\theta_2) \zfa^\dagger_c(\theta_1) \,,
\end{equation}
by applying the parity operator both on the LHS and RHS we obtain
\begin{equation}
\zfa^\dagger_b(-\theta_2) \zfa^\dagger_a(-\theta_1) = S^{cd}_{ab}(\theta_1, \theta_2)  \zfa^\dagger_c(-\theta_1) \zfa^\dagger_d(-\theta_2) \,.
\end{equation}
Since the rapidities, as well as the indices, are arbitrary, the expression above is equivalent to
\begin{equation}
\label{eq:Davide_parity_ZF}
\zfa^\dagger_a(\theta_1) \zfa^\dagger_b(\theta_2) = S^{dc}_{ba}(-\theta_2, -\theta_1)  \zfa^\dagger_d(\theta_2) \zfa^\dagger_c(\theta_1) \,,
\end{equation}
where we exchanged the indices $a \leftrightarrow b$,  $c \leftrightarrow d$, and swapped rapidities and associated signs.
If the theory is parity invariant then the starting ZF algebra~\eqref{eq:Davide_beforeparity_ZF} must be equivalent to the one~\eqref{eq:Davide_parity_ZF} after the application of the parity operator. This translates to the constraint
\begin{equation}
S^{cd}_{ab}(\theta_1, \theta_2)= S^{dc}_{ba}(-\theta_2, -\theta_1)  \,.
\end{equation}
If the S-matrix is relativistic, then it is a function of the rapidity difference, and the constraint above is equivalent to the first line in~\eqref{eq:Davide_CPT_symmetries}.

\paragraph{Derivation of charge conjugation.}
The charge conjugation operator swaps particles to anti-particles and immediately leads to the second constraint in~\eqref{eq:Davide_CPT_symmetries}. 

\paragraph{Derivation of time-reversal.}

Time reversal is an anti-unitary operator that flips the momenta and leaves the particle positions unchanged
\begin{equation}
\mathcal{T} \left( \zfa^\dagger_a (\theta_1) \zfa^\dagger_b (\theta_2) \right)=\zfa^\dagger_a (-\theta_1) \zfa^\dagger_b (-\theta_2) \,.
\end{equation}
As a consequence of this fact, \textit{in} states are mapped to \textit{out} states and vice versa.
The anti-unitarity of an operator $\mathcal{O}$ requires that its action on the Hilbert space is given by
\begin{equation}
\mathcal{O} (\alpha | \Psi_1 \rangle+ \beta | \Psi_2 \rangle) = \alpha^* \mathcal{O} | \Psi_1 \rangle+ \beta^* \mathcal{O} | \Psi_2 \rangle \,,
\end{equation}
where one should take the complex conjugation of the coefficients $\alpha$ and $\beta$.
Applying $\mathcal{T}$ on the ZF algebra~\eqref{eq:Davide_beforeparity_ZF} then one obtain
\begin{equation}
\zfa^\dagger_a (-\theta_1) \zfa^\dagger_b (-\theta_2) = S^{cd}_{ab}(\theta_1, \theta_2)^* \zfa^\dagger_d (-\theta_2) \zfa^\dagger_c (-\theta_1) \,.
\end{equation}
Replacing $\theta_1 \to -\theta_2$ and $\theta_2 \to -\theta_1$ in the expression above, and also $a \to d$ and $b \to c$, we read
\begin{equation}
\zfa^\dagger_d (\theta_2) \zfa^\dagger_c (\theta_1) = S^{ba}_{dc}(-\theta_2, -\theta_1)^* \zfa^\dagger_a (\theta_1) \zfa^\dagger_b (\theta_2) \,.
\end{equation}
This ZF algebra is in principle different from the starting one, and it is compatible with the original algebra only if time reversal is a symmetry.
Then the requirement
\begin{equation}
\langle \zfa^c(\theta_1) \zfa^d(\theta_2)|\zfa^\dagger_a(\theta_1) \zfa^\dagger_b(\theta_2) \rangle = \langle \zfa^b(\theta_2) \zfa^a(\theta_1)|\zfa^\dagger_d(\theta_2) \zfa^\dagger_c(\theta_1) \rangle^* 
\end{equation}
translates into
\begin{equation}
S^{cd}_{ab}(\theta_1, \theta_2)=S^{ba}_{dc}(-\theta_2, -\theta_1) \,.
\end{equation}
If the S-matrix is relativistic, then it is of difference form in the rapidities and the expression above becomes equal to the third line in~\eqref{eq:Davide_CPT_symmetries}.

\subsection{Building blocks and minimal elastic S-matrices}
\label{sec:Davide_E8}

Based on the axioms previously introduced we show how it is possible to construct exact analytic S-matrices of integrable theories.
We start to look at this construction in purely elastic theories, in which case the S-matrix is given by
\begin{equation}
\label{eq:Davide_purely_elS}
S^{cd}_{ab}(\theta)= S_{ab}(\theta) \delta^c_a \delta^d_b \,.
\end{equation}
In these models, if the nonzero $3$-point couplings and a single S-matrix element, say $S_{11}$\footnote{In this regard the particle $1$ has to be `fundamental' in the sense that will be discussed in this section.}, of a given integrable theory are known, then it is possible to construct all the other S-matrix elements by using the bootstrap condition~\eqref{eq:Davide_Sec_boot_fusion}. The approach, that was used by A. B. Zamolodchikov in his seminal works \cite{Zamolodchikov:1989hfa,Zamolodchikov:1989fp} on perturbed conformal field theories, is to make an ansatz for a single S-matrix element and from that apply the bootstrap to generate new S-matrix elements iteratively. The process should close on a finite number of S-matrix elements reproducing through their poles a particular set of particles. In this section we will show how the `bootstrap philosophy' works for the example first studied in~\cite{Zamolodchikov:1989fp}.
The same philosophy generalises to integrable theories with off-diagonal S-matrix elements. We will provide an example of these more complicated models in the next section. 

The scaling limit of the Ising model taken at the critical temperature $T=T_c$ and zero magnetic field is probably the best-known example of a conformal field theory. It is the $c=1/2$ conformal field theory, which is $k=1$ in the series of unitary minimal models identified by central charge
\begin{equation}
c=1- \frac{6}{(k+2) (k+3)} \,.
\end{equation}
It describes the propagation of free massless Majorana fermions. Defining by $H_{1/2}$ the action of this theory, it is then possible to perturb it by switching on a magnetic field:
\begin{equation}
\label{eq:Davide_ising_model_with_sigma}
H=H_{1/2}+\lambda \int d^2x \sigma(x).
\end{equation}
In~\eqref{eq:Davide_ising_model_with_sigma} $\sigma(x)$ is the local spin density in the scaling limit, while $\lambda$ is the external magnetic field coupled to it.
The renormalisation group flow induced by the presence of such a perturbation drags the theory out from the conformal point. The $c$ theorem~\cite{Zamolodchikov:1986gt} teaches us that the effective central charge has to decrease along with the RG flow and reaches its minimal value in the infrared limit. Since there is no unitary CFT with $c<1/2$, it is reasonable to believe that the perturbation introduces a mass gap and the perturbed theory has to be massive. Even though the conformal symmetry
is broken, the trajectory of the renormalization group induced by $\lambda$ is integrable.  In~\cite{Zamolodchikov:1989fp,Zamolodchikov:1989hfa} Zamolodchikov argued, based on the counting of dimensions in Virasoro representations, that the perturbed action~\eqref{eq:Davide_ising_model_with_sigma} supported integrals of motion with (at least) spins
\begin{equation}
\label{eq:Davide_spin_found_counting_arg}
s=1,7,11,13,17,19
\end{equation}
(and their negatives $s=-1,-7,-11,-13,-17,-19$), a remnant of the conformal symmetry. 

\paragraph{A sketch of Zamolodchikov's counting argument.}

The operator spectrum of the Ising model is characterised by the following three primary fields  and their descendants
\begin{equation}
\label{eq:Davide_primary_Ising}
\begin{split}
&I \, : \, (0,0) \,; \hspace{10mm} \epsilon \, : \, (\frac{1}{2}, \frac{1}{2}) \,; \hspace{10mm} \sigma \, : \, (\frac{1}{16}, \frac{1}{16}) \,.
\end{split}
\end{equation}
The primaries are the identity $I$, the energy density $\epsilon$, and the spin density $\sigma$. Their left and right dimensions under the Virasoro algebra are written in the parentheses above. 
Let us work in complex coordinates
\begin{equation}
z = \frac{1}{\sqrt{2}} (t+ i x) \,, \qquad \bar{z} = \frac{1}{\sqrt{2}} (t - i x) \,,
\end{equation}
and their derivatives
\begin{equation}
\partial = \frac{\partial}{\partial z} = \frac{1}{\sqrt{2}} ( \partial_t - i \partial_x) \,, \qquad \bar{\partial} = \frac{\partial}{\partial \bar{z}} = \frac{1}{\sqrt{2}} ( \partial_t + i \partial_x) \,.
\end{equation}
The left Virasoro descendants of the identity define the following space of currents\footnote{The subscript index $s$ corresponds to the spin, defined as $h_L-h_R$. For the case under discussion, we have $h_L=s$ and $h_R=0$.}
\begin{equation}
J_s = \prod_{i} L_{-n_i} I \,, \qquad \sum_i n_i =s \,.
\end{equation}
These currents are all holomorphic; indeed we recall from equation~\eqref{eq: witt real} that $\bar{\partial}= -\bar{L}_{-1}$, and we have 
\begin{equation}
\bar{\partial} J_s = - \bar{L}_{-1} J_s =0 \,.
\end{equation}
We obtained zero in the last equality because $\bar{L}_{-1}$ commute with all the $L_{-n_i}$ and the identity is invariant under translations $\bar{L}_{-1} I=0$. We can similarly define the right descendants of the identity; in this case we obtain a set of anti-holomorphic fields. 

For each left current we can associate a conserved charge of dimension $(s-1,0)$
\begin{equation}
Q_{s-1} = \int^{+\infty}_{-\infty} dx J_s \,.
\end{equation}
Because
\begin{equation}
\bar{\partial} J_s= 0 \iff \partial_t J_s + i \partial_x J_s=0 \,,
\end{equation}
then
\begin{equation}
\partial_t Q_{s-1} = -i \int^{+\infty}_{-\infty} dx \partial_x J_s =0 \,,
\end{equation}
and $Q_{s-1}$ is indeed a conserved charge. The simplest example of such a charge is obtained for $s=2$ and is associated to the holomorphic component of the stress-energy tensor.

We can decompose the space $\Lambda$ generated by left descendants of the identity as follows
\begin{equation}
\Lambda = \bigoplus^{+\infty}_{s=2} \Lambda_s\,, \qquad \text{where} \qquad L_0 \Lambda_s = s \Lambda_s \,, \qquad \bar{L}_0 \Lambda_s = 0 \,.
\end{equation}
Before the perturbation, a current $J_s \in \Lambda_s$ satisfies  $\bar{\partial} J_s = 0$. After the perturbation, the conservation law is modified as follows
\begin{equation}
\label{eq:deformed_conserv_law}
\bar{\partial} J_s = \lambda R^{(1)}_{s-1} + \lambda^2 R^{(2)}_{s-1} + \dots
\end{equation}
where $\lambda$ is the external magnetic field introduced in~\eqref{eq:Davide_ising_model_with_sigma}.
We expect the modification of the conservation law to be a power expansion in $\lambda$ (this is what happens if we imagine computing the perturbative corrections in $\lambda$ through the path integral). The terms $R^{(1)}_{s-1}$, $R^{(2)}_{s-1}$, $\dots$ must instead be identified with certain primary or descendant fields of the starting CFT.
Looking at~\eqref{eq:Davide_ising_model_with_sigma} and knowing that the left and right dimensions of $\sigma$ are $(\frac{1}{16}, \frac{1}{16})$, we see that the perturbing parameter $\lambda$ must have dimension $(1-\frac{1}{16}, 1-\frac{1}{16})$.
The expression on the LHS of~\eqref{eq:deformed_conserv_law} has clearly dimension $(s,1)$. These considerations fix the dimension of $R^{(n)}_{s-1}$ to be
\begin{equation}
R_{s-1}^{(n)} \, : \qquad (h_L, h_R) =  \left( s-n(1-\frac{1}{16}) ,1-n(1-\frac{1}{16}) \right) \,.
\end{equation}
For $R_{s-1}^{(n)}$ to be a field of the CFT, only the value $n=1$ is allowed. Indeed for $n=2, 3, \dots$ we have that
\begin{equation}
\label{eq:Davide_hR_less_1ov16}
h_R = 1- n (1- \frac{1}{16}) = \frac{1}{16} - (n-1) (1- \frac{1}{16}) < \frac{1}{16} \,.
\end{equation}
The action of $\bar{L}_{-m}$ always increases the right dimension by an integer $m$. Looking at the primaries in~\eqref{eq:Davide_primary_Ising} we see that the only fields satisfying $h_R<\frac{1}{16}$ are left descendants of the identity, for which the right dimension must be exactly $0$. However, there is no integer value of $n$ in~\eqref{eq:Davide_hR_less_1ov16} leading to $h_R=0$, and for this reason equation~\eqref{eq:deformed_conserv_law} must have the form
\begin{equation}
\label{eq:deformed_conserv_law2}
\bar{\partial} J_s = \lambda R^{(1)}_{s-1} \,.
\end{equation}
The operator on the RHS of this equation has dimension
\begin{equation}
R_{s-1}^{(1)} \, : \qquad (h_L, h_R) =  \left(\frac{1}{16}+s-1 ,\frac{1}{16} \right) \,,
\end{equation}
and can be identified with a left descendant of $\sigma$.
We define the space generated by left descendants of $\sigma$ by
\begin{equation}
\Sigma = \bigoplus^{+\infty}_{s=0} \Sigma_s\,, \qquad \text{where} \qquad  L_0 \Sigma_{s} = (\frac{1}{16}+s) \Sigma_s \,, \qquad \bar{L}_0 \Sigma_s = \frac{1}{16} \Sigma_s \,.
\end{equation}
Equation~\eqref{eq:deformed_conserv_law2} still defines a conservation law if the RHS is a total derivative. In particular, we must obtain
\begin{equation}
\label{eq:deformed_conserv_law2special}
\bar{\partial} J_s = \partial \Theta_{s-2} \,.
\end{equation}
If this is the case, then 
\begin{equation}
\partial_t \left( J_s - \Theta_{s-2} \right) = -i \partial_x \left( J_s + \Theta_{s-2} \right)
\end{equation}
and
\begin{equation}
\label{eq:DavideQsm1_charge}
Q_{s-1} = \int^{+\infty}_{-\infty} dx (J_s - \Theta_{s-2}) 
\end{equation}
defines a conserved charge.
The question we should ask is then the following: `Can we prove that for a certain spin $s$, equation~\eqref{eq:deformed_conserv_law2} takes the form~\eqref{eq:deformed_conserv_law2special}?'
This fact can be proven by noting that $\bar{\partial}$ is a linear operator mapping
\begin{equation}
\label{eq:Davide_barpartial_oper}
\bar{\partial} \, : \, \Lambda_s \to \Sigma_{s-1} \,.
\end{equation}
Conserved currents are always defined up to total derivatives.
Suppose for example that
\begin{equation}
J_s = \partial A \,,
\end{equation}
for some operator $A$. Then we have
\begin{equation}
\bar{\partial} J_s = \partial \Theta_{s-2} \quad \text{where} \quad \Theta_{s-2} = \bar{\partial} A \,.
\end{equation}
The charge in~\eqref{eq:DavideQsm1_charge} is then
\begin{equation}
Q_{s-1} = \int^{+\infty}_{-\infty} dx (\partial - \bar{\partial}) A = -i \sqrt{2} \int^{+\infty}_{-\infty} dx \partial_x A =0 \,.
\end{equation}
Then we need to quotient out the total derivatives and look at the action of the operator~\eqref{eq:Davide_barpartial_oper} on the space
\begin{equation}
\label{eq:Davide_barpartial_oper_hat}
\bar{\partial} \, : \, \hat{\Lambda}_s \to \hat{\Sigma}_{s-1} \,,
\end{equation}
where
\begin{equation}
\hat{\Lambda}_s=\Lambda_s/L_{-1}\Lambda_{s-1} \,, \qquad \hat{\Sigma}_{s-1}=\Sigma_{s-1}/L_{-1}\Sigma_{s-2} \,.
\end{equation}
The total derivatives on the right-hand side of~\eqref{eq:deformed_conserv_law2} should be identified with zero, as they correspond to the image of the kernel of~\eqref{eq:Davide_barpartial_oper_hat}. Since $\bar{\partial}$ is a linear map, its kernel is guaranteed to be non-trivial whenever
\begin{equation}
\label{eq:Davide_dim_check}
\text{dim}(\hat{\Lambda}_s)>\text{dim}(\hat{\Sigma}_{s-1}) \,.
\end{equation}
Therefore, to establish the existence of a conserved current of spin $s$, it is sufficient to verify whether condition~\eqref{eq:Davide_dim_check} holds. Whenever this inequality is satisfied, there exists at least one conserved current of spin $s$. On the other hand, if condition~\eqref{eq:Davide_dim_check} is not satisfied, this does not imply that no conserved current exists at that spin. The dimension counting argument provides a sufficient, but not necessary, condition for the existence of conserved currents. The dimensional counting was implemented in~\cite{Zamolodchikov:1989hfa} using the Virasoro characters. Here we do not go into the details of how the counting argument was implemented. We just stress one more time that through this argument Zamolodchikov was able to prove that the values in~\eqref{eq:Davide_spin_found_counting_arg} were the spins of local conserved charges.

\paragraph{Finding the S-matrix.}
Even though the counting argument implemented by Zamolodchikov is not sufficient to verify the existence of conserved charges for infinitely many spins, it provides enough spins to guarantee the factorisation of the S-matrix, in accordance with the Parke argument~\cite{Parke:1980ki}. With the additional assumption that all the masses of the deformed theory are different, and the associated S-matrix is therefore purely elastic, Zamolodchikov was able to implement the bootstrap technology previously explained to derive a proposal for the S-matrix and the mass spectrum of the model. This is incredibly surprising since he started only from the knowledge of the existence of conserved charges with spins~\eqref{eq:Davide_spin_found_counting_arg}.
In the following we will revisit the steps of~\cite{Zamolodchikov:1989fp,Zamolodchikov:1989hfa} that made this construction possible.

Let us start assuming the existence of a massive real particle, that we label by $1$ with associated mass $m_1$ and with a nonzero $3$-point coupling $C_{111}$. In this case, there is a fusing relation leading to an equilateral triangle in figure~\ref{fig:Davide_triangular_relation}, for which the conservation equations~\eqref{eq:Davide_bound_st_fusion_spins} become
\begin{equation}
\label{eq:Davide_bound_st_fusion_spinsIsing}
\gamma^{(s)}_1 e^{is\frac{\pi}{3}}+ \gamma^{(s)}_1 e^{-is\frac{\pi}{3}}=\gamma^{(s)}_1
\end{equation}
and the associated complex conjugate.
Zamolodchikov worked with the assumption that the particle $1$ is `fundamental', by which we mean that all the other particles can be obtained by initial fusions of $1$. This implies that $\gamma^{(s)}_1\ne0$ for all the conserved charges $Q_s$ that the theory possesses. Indeed, if we suppose that there exists a particular $\tilde{s}$ such that $\gamma^{(\tilde{s})}_1 = 0$, then all the particles
$a$ propagating in one of the direct or crossed channels of $S_{11}$
need to have $\gamma^{(\tilde{s})}_a=0$ or the fusing relations~\eqref{eq:Davide_bound_st_fusion_spins} associated with $\tilde{s}$ cannot be satisfied. We can then apply the fusion on the particles $a$ so generated: since $1$ is fundamental we can continue fusing generating the eigenvalues of all the other particles. In the end, we would obtain that $\gamma^{(\tilde{s})}_a= 0$ for any particle $a$ of the model. Since by asymptotic completeness any state $|\psi \rangle$ can be written as a superposition of multi-particle states in the in- or out-basis, and $Q_s$ acts additively on these states, we have
$$
Q_{\tilde{s}} |\psi \rangle=0 \ \ \forall \ \ |\psi \rangle,
$$
having as only solution $Q_{\tilde{s}}=0$.
Therefore, $\tilde{s}$ cannot be the spin of a conserved charge.
This implies $\gamma_1^{(s)}\ne0$ for all the spins $s$ of the conserved charges and equation~\eqref{eq:Davide_bound_st_fusion_spinsIsing} becomes
$$
2 \cos \bigl( \frac{\pi s}{3} \bigr)=1.
$$
It admits as solutions all integers $s$ coprime to $6$.
These are
\begin{equation}
\label{First_spin_restriction_C111_Chapter_1_PhD_Thesis}
s=1,5,7,11,13,17,19,23,25,29\ldots
\end{equation}
and their negatives.
We note that the spins found in~\eqref{First_spin_restriction_C111_Chapter_1_PhD_Thesis} are more than is expected from the counting argument in~\eqref{eq:Davide_spin_found_counting_arg}. In particular it is tempting to exclude $s=5$ since it is not present in~\eqref{eq:Davide_spin_found_counting_arg}. This induced Zamolodchikov to enlarge the starting spectrum by adding a further particle with mass $m_2>m_1$, and to assume two other nonzero couplings: $C_{112}^{(3)}$ and $C_{221}^{(3)}$. If that is the case then the following fusion relations have to hold:
\begin{equation}
\label{First_bootstrap_charge_fusing_relation_C112_C_221_Chapter_1_PhD_Thesis}
\begin{split}
C_{112}\ne 0 \implies \gamma^{(s)}_1 e^{i s \bar{U}_{12}^1}+\gamma^{(s)}_1 e^{-i s \bar{U}_{12}^1}=\gamma^{(s)}_2\\
C_{221}\ne 0 \implies \gamma^{(s)}_2 e^{i s \bar{U}_{21}^2}+\gamma^{(s)}_2 e^{-i s \bar{U}_{21}^2}=\gamma^{(s)}_1
\end{split}
\end{equation}
Dividing the first equation by $\gamma^{(s)}_1$ and the second equation by $\gamma^{(s)}_2$ respectively, and multiplying the two we obtain
\begin{equation}
\label{sistem_to_be_solved_to_obtain_the_Zam_golden_ratio_Chapter_1_PhD_Thesis}
4 \cos s \bar{U}_{12}^1 \cos s \bar{U}_{21}^2=1.
\end{equation}
If we have more than two conserved charges \eqref{sistem_to_be_solved_to_obtain_the_Zam_golden_ratio_Chapter_1_PhD_Thesis} provides an overdetermined  system of equations in $\bar{U}_{12}^1$ and $\bar{U}_{21}^2$. However, for all values of $s$ in~\eqref{First_spin_restriction_C111_Chapter_1_PhD_Thesis} that are not multiples of $5$, it admits the solution
$$
\bar{U}_{12}^1=\frac{\pi}{5} \hspace{4mm},\hspace{4mm} \bar{U}_{21}^2=\frac{2\pi}{5}.
$$
The remaining angles $\bar{U}_{11}^2$ and $\bar{U}_{22}^1$ (obtained by imposing the sum of the internal angles of triangles equal to $\pi$) are $\frac{3\pi}{5}$ and $\frac{\pi}{5}$ respectively. 
Then $m_2$ is determined by
$$
m_2^2=2m_1^2-2m_1^2 \cos(\bar{U}_{11}^2).
$$
leading to the `golden' mass ratio
$$
\frac{m_2}{m_1}=2 \cos{\frac{\pi}{5}}.
$$
This is a promising result, that removes all multiples of $5$ from the allowed spins; the list~\eqref{First_spin_restriction_C111_Chapter_1_PhD_Thesis} is therefore further reduced to
\begin{equation}
\label{Second_spin_restriction_C111_Chapter_1_PhD_Thesis}
s=1,7,11,13,17,19,23,29\ldots
\end{equation}
This is now a set that looks in agreement with what we expect from the lower-order spins of the surviving Virasoro currents~\eqref{eq:Davide_spin_found_counting_arg}.

\begin{figure}
\begin{center}
    \includegraphics[width=0.9\linewidth]{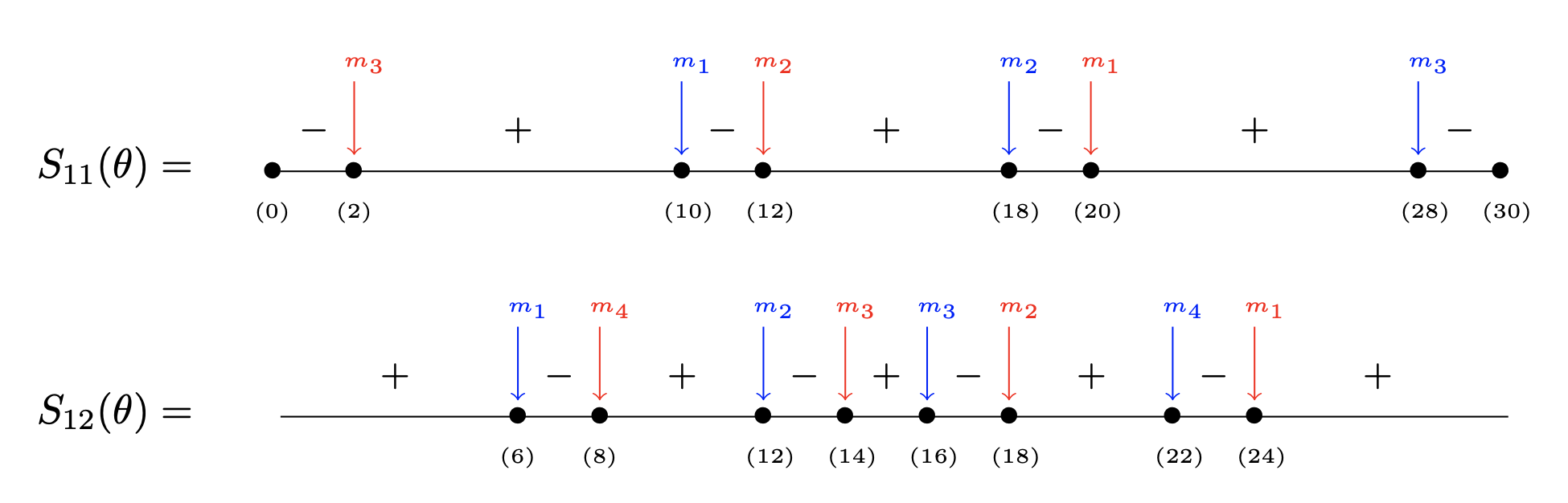}
\end{center}
\caption{Pole structure of $S_{11}$ and $S_{12}$. Each nontrivial building block corresponds to the propagation of a bound state in the forward (red) or crossed (blue) channel. The masses of the intermediate propagators are indicated above the poles.}
\label{fig:Davide_S11_picture_sign_BB}
\end{figure}

Having imposed the fusing relations on the charges, we now study their effect on the S-matrix. In that regard, a convenient choice of building blocks from which to construct the S-matrix elements is given by
\begin{equation}
\label{eq:Davide_minimal_building}
(x)_\theta=\frac{\sinh \bigl(\frac{\theta}{2} + \frac{i \pi x}{2h} \bigr)}{\sinh \bigl(\frac{\theta}{2} - \frac{i \pi x}{2h} \bigr)},
\end{equation}
where $h$ is an integer depending on the theory under consideration. In this case, because we know in advance the final result, we adopt the choice $h=30$; this is the minimum number making all the arguments $x$ of the building blocks integers.
The building blocks~\eqref{eq:Davide_minimal_building} are  $2 \pi i$-periodic functions that by construction satisfy 
\begin{equation}
(x)_{-\theta}=(2h-x)_\theta = (x)^{-1}_\theta.
\end{equation}
Each S-matrix element $S_{ab}$ constructed as a product over these fundamental blocks is therefore meromorphic on the complex $\theta$ plane, $2 \pi i$-periodic and unitary, in agreement with the bootstrap axioms for purely-elastic S-matrices. Crossing symmetry is less straightforward and has to be imposed. For each building block $(x)_{\theta}$ its crossed symmetric partner is $(h-x)_{\theta}$ for which
\begin{equation}
\label{eq:Davide_crissing_BB}
(x)_{i \pi-\theta}=- (h-x)_{\theta}.
\end{equation}
An S-matrix element $S_{ab}$, describing the interactions of two particles of types $a$ and $b$, will be written (up to an overall sign) as the product over certain building blocks
\begin{equation}
\label{eq:Davide_Smat_as_buildingblocks}
S_{ab}(\theta)=\prod_{x \in \Lambda} (x)_\theta , 
\end{equation}
where $\Lambda$ is a set of possibly-repeated integers in $[0,h]$.
Imposing parity, crossing symmetry (see eq.~\eqref{eq:Davide_crossing_sym_el2}) and making use of~\eqref{eq:Davide_crissing_BB}, the element $S_{a \bar{b}}$ has then to be
\begin{equation}
\label{eq:Davide_crossed_S_mat_prod_BB}
S_{a \bar{b}}(\theta)=\prod_{x \in \Lambda} -(h-x)_\theta .
\end{equation}
In the special situation in which the particle $b$ is real (i.e. $\bar{b}=b$) the two S-matrices in~\eqref{eq:Davide_Smat_as_buildingblocks} and~\eqref{eq:Davide_crossed_S_mat_prod_BB} have to be the same, implying that for each $x \in \Lambda$, $h-x$ must also be in $\Lambda$. In other words S-matrices involving real particles always have blocks coming in pairs $(x)(h-x)$.
The product between crossed symmetric building blocks $(x)(h-x)$ is often found in the literature in the more compact notation 
\begin{equation}
(x)_\theta \, (h-x)_\theta = -\frac{\sinh{\theta}+i\sin{(\pi x/h)}}{\sinh{\theta}-i\sin{(\pi x/h)}} = -\frac{\tanh{(\theta/2+i \pi x/2h)}}{\tanh{(\theta/2-i \pi x/2h)}} \, .
\end{equation}
This combination of building blocks is usually called a `CDD' factor (by Castillejo-Dalitz-Dyson \cite{Castillejo:1955ed}) and solves homogeneous crossing equations.
The overall sign of each S-matrix is then fixed in such a way that the residues at the poles come with the correct sign depending on whether they are generated by bound states propagating in the forward or crossed channels, according to equation~\eqref{eq:Davide_residue_rule_st}. 
\begin{figure}
\begin{center}
    \includegraphics[width=0.5\linewidth]{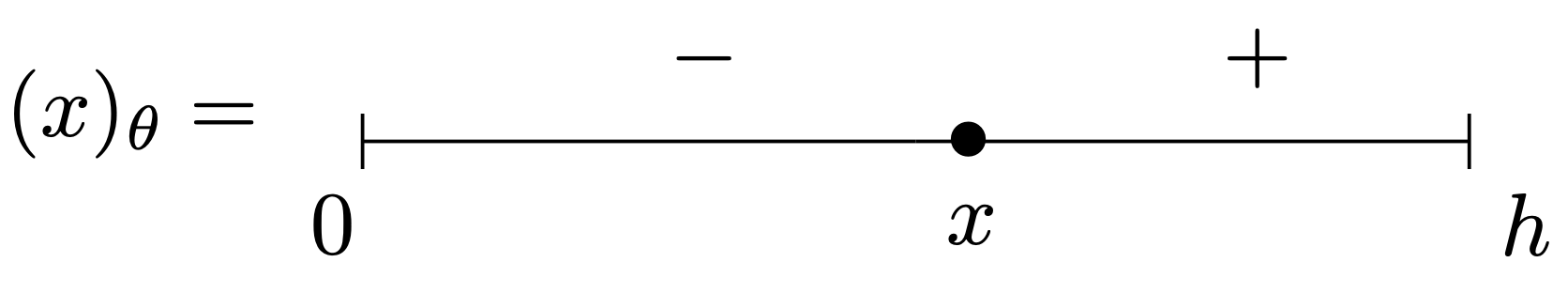}
\end{center}
\caption{Picture of the building block $(x)_\theta$. For purely imaginary rapidities the sign of $(x)_\theta$ is negative for $\text{Im} \theta < \frac{\pi x}{h}$ and is positive for $\text{Im} \theta > \frac{\pi x}{h}$. The pole region of the physical strip has been represented in units of $\frac{\pi}{h}$ with increasing angles from the left to the right.}
\label{fig:Davide_building_block_sign}
\end{figure}
Note that each building block, for purely imaginary rapidity $\theta=i u$ ($u \in [0,\pi]$), is negative if $u < \frac{\pi x}{h}$ and positive if $u > \frac{\pi x}{h}$ as shown in figure~\ref{fig:Davide_building_block_sign}. At the pole, the residue is therefore positive, and we have
\begin{equation}
(x)_{iu} \sim \frac{2 \sin{\frac{\pi x}{h}}}{ u -\frac{ \pi x}{h}} \, .
\end{equation}
If there is no more than one building block in the S-matrix, then we expect it corresponds to a particle propagating in the forward (or $s$) channel, its residue being positive\footnote{This requirement can fail if the theory is not unitary, as it happens in the Lee-Yang model~\cite{Cardy:1989fw}. However, this is not the case here.}. For multiple building blocks the situation is more complicated: the sign changes each time we cross a building block in the way shown in figure~\ref{fig:Davide_S11_picture_sign_BB}. 
The requirement is that poles dividing a negative (on the left) and a positive (on the right) region of the S-matrix correspond to bound states propagating in the forward ($s$) channel while poles dividing a positive region from a negative one correspond to bound states propagating in the crossed ($t$) channel. In certain cases blocks appear with even multiplicity, as happens in equation~\eqref{ansatz_for_S13_E8_Chapter_1_PhD_Thesis}, where two blocks (at positions $11$ and $19$) are of type $(x)^2$. In this case, the sign does not change when we cross the block and they do not have an explanation in terms of particles propagating in one of the direct or crossed channels. Their origin is due to certain threshold singularities in loop-level Feynman diagrams~\cite{Coleman:1978kk}, but we will not go further into that discussion here.

Let us now move on with our original discussion. 
We have indeed defined all the necessary ingredients to start constructing the S-matrix elements of the model described by~\eqref{eq:Davide_ising_model_with_sigma}. 
We note that $C^{(3)}_{111}$ and $C^{(3)}_{112}$ are both nonzero implying that  $S_{11}$ has two poles at $iU_{11}^1=i\frac{2\pi}{3}$ and $iU_{11}^2=i\frac{2\pi}{5}$ corresponding to the propagation in the forward channel of the particles $1$ and $2$ previously found. Since all the particles are real, the same bound states have also to propagate in the crossed channel, and other two poles are present at $i\bar{U}_{11}^1=i\frac{\pi}{3}$ and $i\bar{U}_{11}^2=i\frac{3\pi}{5}$. Having set $h=30$ then the arguments of the building blocks (corresponding to the pole positions) are represented in units of $\frac{\pi}{30}$ and a reasonable guess for $S_{11}$ is
$$
S_{11}(\theta)=(10)(12)(18)(20).
$$
However, it turns out that the bootstrap equation
\begin{equation}
\label{bootstrap_fusing_equation_on_S11_E8_Chapter_1_PhD_Thesis}
S_{11} (\theta)= S_{11} (\theta-i \frac{\pi}{3}) S_{11} (\theta+i \frac{\pi}{3}),
\end{equation}
coming from setting $a=b=j=d=1$ in~\eqref{eq:Davide_Sec_boot_fusion}, is not satisfied by this guess. The minimal way to satisfy~\eqref{eq:Davide_Sec_boot_fusion} is to add a pair of building blocks, $(2)$ and $(28)$, to $S_{11}$ corresponding to the propagation of a further particle. The minimal solution to~\eqref{bootstrap_fusing_equation_on_S11_E8_Chapter_1_PhD_Thesis} is then given by
\begin{equation}
\label{ansatz_for_S11_E8_Chapter_1_PhD_Thesis}
S_{11} (\theta)= -(2)(10)(12)(18)(20)(28).
\end{equation}
The overall sign has been set to make all the poles appear with the correct sign of the residues, in agreement with the expected channels of the propagating bound states. Noting that
$$
(0)=1 \hspace{5mm} \text{and} \hspace{5mm} (h)=-1
$$
the element in~\eqref{ansatz_for_S11_E8_Chapter_1_PhD_Thesis} can also be written as
\begin{equation}
\label{eq:Davide_ansatz_for_S11_E8}
S_{11} (\theta)= (0)(2)(10)(12)(18)(20)(28)(30).
\end{equation}
Its pictorial representation is shown in the first line in figure~\ref{fig:Davide_S11_picture_sign_BB}.
The pole at $i\frac{2 \pi}{30}$ has to correspond to a particle, say $3$ (with $m_3>m_1$), propagating in the $s$-channel, for which it holds $U_{11}^3=\frac{2}{30}\pi$ and $\bar{U}_{11}^3=\frac{28 }{30}\pi$. From the presence of this new pole, obtained by requiring the bootstrap relation~\eqref{bootstrap_fusing_equation_on_S11_E8_Chapter_1_PhD_Thesis}, the spectrum has to be enlarged so to contain a new particle with mass
$$
m_3^2= 2m_1^2(1+\cos{U_{11}^3})
$$
from which we obtain
$$
\frac{m_3}{m_1}=2 \cos{\frac{\pi}{30}}.
$$
Having found the masses $m_1$, $m_2$ and $m_3$ (which are defined up to an overall scale) the angles of the triangle $\Delta_{123}$, having as sides $m_1$, $m_2$ and $m_3$, can be determined. They are
\begin{equation}
\label{fusing_angles_particles_123_Chapter_1_PhD_Thesis}
\bar{U}_{12}^3=\frac{16 \pi}{30} \hspace{3mm}, \hspace{3mm} \bar{U}_{13}^2=\frac{9 \pi}{30} \hspace{3mm}, \hspace{3mm} \bar{U}_{23}^1=\frac{5 \pi}{30}.
\end{equation}
Moreover, we can now go forward by applying the bootstrap. Since $C^{(3)}_{112} \ne 0$ the S-matrix element $S_{12}$ is obtained from~\eqref{eq:Davide_ansatz_for_S11_E8} by using~\eqref{eq:Davide_Sec_boot_fusion} with $a=b=d=1$ and $c=2$
\begin{equation}
\label{eq:Davife_ansatz_for_S12_E8}
S_{12}(\theta)=S_{11}(\theta-i\frac{\pi}{5})S_{11}(\theta+i\frac{\pi}{5})=(6)(8)(12)(14)(16)(18)(22)(24).
\end{equation}
Most of the poles of $S_{12}$ are expected. The pair of blocks $(6)(24)$ and $(12)(18)$ corresponds to the propagation of $1$ and $2$. Similarly the pair $(14)(16)$ corresponds to the propagation of the particle $3$ in agreement with the fusing angle $\bar{U}_{12}^3$ found in~\eqref{fusing_angles_particles_123_Chapter_1_PhD_Thesis}. This confirms that the coupling $C_{123}$ is not zero and can be used to introduce additional fusing relations between different S-matrix elements. There is just one pair of building blocks that could not have been predicted. It is $(8)(22)$, which introduces an additional particle that we label by $4$. 
The interested reader can try to go forward and generate new S-matrix elements by applying the fusing relations~\eqref{eq:Davide_Sec_boot_fusion}, inserting from time to time as input the masses and fusing angles obtained from the pole structure predicted by the S-matrices previously generated.
For example, it can be checked that
\begin{equation}
\label{ansatz_for_S13_E8_Chapter_1_PhD_Thesis}
S_{13} (\theta)= (1)(3)(9)(11)^2(13)(17)(19)^2(21)(27)(29).
\end{equation}
Incredibly in~\cite{Zamolodchikov:1989fp,Zamolodchikov:1989hfa} Zamolodchikov discovered that the bootstrap closed within exactly eight particles  with the following masses:
\begin{equation}
\label{eq:Davide_set_of_masses_E8}
    \begin{split}
    m_1& \hspace{41mm} m_5=2m_2\cos{\frac{2\pi}{15}}\\
    m_2&=2m_1 \cos{\frac{\pi}{5}} \hspace{21mm} m_6=\frac{m_2}{m_1}m_3\\
    m_3&=2m_1 \cos{\frac{\pi}{30}} \hspace{19mm} m_7=\frac{m_2}{m_1}m_4 \\
    m_4&=2m_2\cos{\frac{7\pi}{30}} \hspace{19mm} m_8=\frac{m_2}{m_1}m_5
    \end{split}
\end{equation}
One of the strongest pieces of evidence that the S-matrix conjectured by Zamolodchikov was the correct one to describe the system in~\eqref{eq:Davide_ising_model_with_sigma}
comes from~\cite{Klassen:1989ui}. In that paper, Klassen and Melzer, by using the thermodynamic Bethe ansatz (TBA)~\cite{Zamolodchikov:1989cf}, recovered the central charge of the unperturbed model $H_{1/2}$ starting from the S-matrix elements described above.
Indeed, by putting the theory on a ring of finite length $R$ and taking the ultraviolet limit $R\to0$, they observed that $\tilde{c}(R) \to 1/2$.

The final set of masses and S-matrix elements obtained by closing the bootstrap have many interesting features. 
The masses~\eqref{eq:Davide_set_of_masses_E8} correspond to the components of the 
lowest eigenvalue eigenvector of the Cartan matrix of $E_8$, which we label by $C^{[E_8]}$. This means that, if we define 
$$
\vec{\gamma}^{(1)} =(m_1,\dots,m_8) \,,
$$ then
\begin{equation}
C^{[E_8]} \vec{\gamma}^{(1)}= 4\sin^2 \frac{\pi}{60}\vec{\gamma}^{(1)}.
\end{equation}
Surprisingly, the first eight spins~\eqref{Second_spin_restriction_C111_Chapter_1_PhD_Thesis} correspond to the exponents of the Lie algebra $E_8$. For each of them there is an eigenvector of $C^{[E_8]}$ defined by 
$$
\vec{\gamma}^{(s)}=(\gamma^{(s)}_1,\ldots, \gamma^{(s)}_8),
$$
where $\gamma^{(s)}_a$ are the sides of the higher-spin fusing triangles (see figure~\ref{fig:Davide_Triangular_relation_of_a_b_j_higher_s}), satisfying
\begin{equation}
C^{[E_8]} \vec{\gamma}^{(s)}= 4\sin^2 \frac{\pi s}{60}\vec{\gamma}^{(s)} \,.
\end{equation}
This observation suggests that a generalization should also be possible for other Lie algebras, which therefore have to be in correspondence with certain integrable theories. 
S-matrices of this type, which do not show any further poles or zeros in addition to those demanded by the bootstrap fusing relations, have been linked in the literature with perturbations of certain conformal field theories; a representative example is the one just discussed.
These S-matrices are called `minimal' since they contain only the minimal requirements imposed by the bootstrap, with no additional zeros or poles.

\begin{figure}
\begin{center}
\includegraphics[width=1\linewidth]{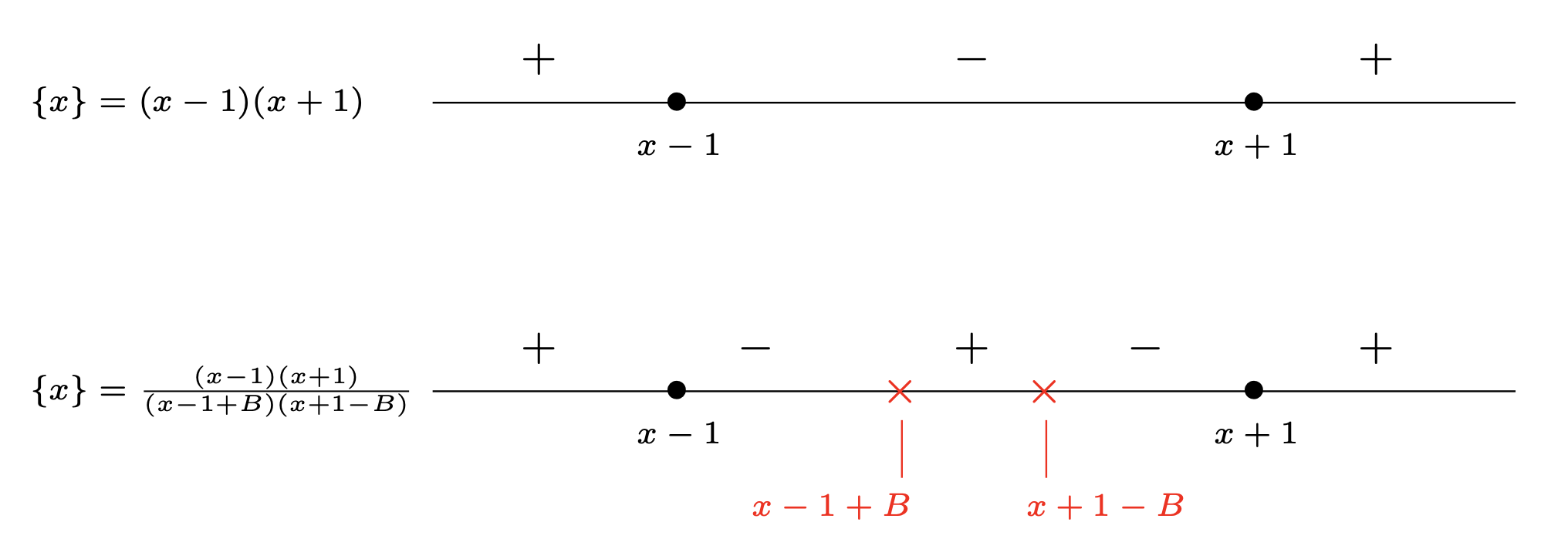}
\end{center}
\caption{Picture of the minimal building block $\{x\}_\theta$ (on the first line) and the one deformed by the addition of extra zeros in the physical strip (on the second line).
The zeros (coloured red) do not modify the sign of residues at the poles.
The pole region of the physical strip has been represented in units of $\frac{\pi}{h}$ with increasing angles from the left to the right.}
\label{fig:Davide_building_block_min_and_not}
\end{figure}

\paragraph{Relaxing the minimality assumption.}
It is interesting to note that the S-matrix elements of the $E_8$ model just introduced can be expressed in terms of the following combination of building blocks
\begin{equation}
\{ x \}_\theta= (x-1)_\theta \, (x+1)_\theta \,.
\end{equation}
For example, the elements found previously can be written as 
\begin{equation}
\label{eq:Davide_brick_S_mat}
\begin{split}
&S_{11}(\theta)=\{1\}_\theta \{11\}_\theta \{19\}_\theta \{29\}_\theta \,, \\
&S_{12}(\theta)=\{7\}_\theta \{13\}_\theta \{17\}_\theta \{23\}_\theta \,,\\
&S_{13}(\theta)=\{2\}_\theta \{10\}_\theta \{12\}_\theta \{18\}_\theta \{20\}_\theta \{28 \}_\theta \,.
\end{split}
\end{equation}
Because of crossing, they always appear in pairs $\{x\}$ and $\{h-x \}$ (where, for the current theory $h=30$, being the Coxeter number of the $E_8$ Lie algebra). These elements cannot be derived from a Lagrangian using standard Feynman diagram methods. If that were the case, then the S-matrix should contain a dependence on a coupling $g$ inherited from the interacting part of the Lagrangian, and in the limit $g \to 0$ we should obtain a free theory, where $S_{ab}=1$. However, there exists a parent theory which has a Lagrangian description; this theory belongs to the ADE classification of affine Toda models studied in~\cite{Braden:1989bu}. This is the $E_8$ affine Toda model. Its S-matrix is very similar to the one found by Zamolodchikov, with the only exception that the building blocks should be modified with two additional zeros in the physical strip, as follows
\begin{equation}
\label{eq:Davide_nonmin_buildB}
\{ x \}_\theta= \frac{(x-1)_\theta \, (x+1)_\theta}{(x-1+B)_\theta \, (x+1-B)_\theta} \,.
\end{equation}
For each building block $\{x\}_\theta$, to avoid a modification of the sign of the residues at the pole locations\footnote{For the $E_8$ model, as well as the other Toda theories in the ADE class, this is the case because the arguments of the building blocks appearing in~\eqref{eq:Davide_brick_S_mat} are always separated by multiples of two digits. This means that an S-matrix containing both $\{x\}$ and $\{y\}$ satisfies $|x-y|=2 n$, with $n \in \mathbb{N}$. The introduction of two zeros internally to each building block then does not affect the residues of the other building blocks. This is not the case for the theory that is considered in Exercise~\ref{ex:single-particle}, which contains a pair of building blocks separated by one digit.}, it must hold that
\begin{equation}
x-1<x-1+B< x+1 \, \qquad \text{and} \qquad x-1<x+1-B< x+1 \,.
\end{equation}
In other words, both zeros must have imaginary parts
$$
\frac{\pi}{h} (x\pm 1 \mp B)
$$
belonging to the interval
$$
(\frac{\pi}{h} (x-1) , \frac{\pi}{h} (x+1) ) \,,
$$
as shown in figure~\ref{fig:Davide_building_block_min_and_not}. If that were not the case, then poles would have wrong residues, in disagreement with what is expected from particles propagating in the $s$ and $t$ channels in unitary theories (see equation~\eqref{eq:Davide_residue_rule_st}). From this observation we should conclude that 
\begin{equation}
0<B<2 \,.
\end{equation}
We also notice that the building block~\eqref{eq:Davide_nonmin_buildB} is invariant under the map $B \to 2-B$.
Indeed, under this transformation, the zeros are just swapped.
This observation, together with perturbative computation at small coupling, suggested the following functional behaviour of $B$ on the Lagrangian coupling $g$
\begin{equation}
\label{eq:Davide_B_on_g}
B= \frac{g^2}{2 \pi} \frac{1}{1+ \frac{g^2}{4 \pi}} \,.
\end{equation}
As previously mentioned, in the limit $g \to 0$, which corresponds to zero interaction in the Lagrangian, zeros and poles overlap, and the building block~\eqref{eq:Davide_nonmin_buildB} becomes $1$.
We also remark that the function in~\eqref{eq:Davide_B_on_g} exhibits the weak-strong coupling duality
\begin{equation}
B(4 \pi/g) = 2 -  B(g) \,.
\end{equation}
The S-matrix of the $E_8$ affine Toda theory is then invariant under $g \to \frac{4 \pi}{g}$. The interested reader can find more information on this topic in~\cite{Corrigan:1994nd}, or~\cite{Dorey:2021hub,Fabri:2024qgd,Gabai:2018tmm} for a perturbative analysis of these theories.

\begin{exercise}
Using the modified building blocks~\eqref{eq:Davide_nonmin_buildB}, show that the S-matrix elements~\eqref{eq:Davide_brick_S_mat} still satisfy good fusion relations, despite having added extra zeros in the physical strip.
\end{exercise}

\begin{solution}
The check can be found in the Mathematica file attached to these lecture notes.
\end{solution}

\begin{exercise}[label={ex:single-particle}]
Consider a theory with a single massive particle and non-zero $3$-point coupling.
Provide an S-matrix satisfying unitarity, braiding unitarity, crossing symmetry and fusion. 
\end{exercise}

\begin{solution}
Since there is only one particle of a certain mass $m$, the Mandelstam variables for a two-to-two scattering process are given by
\begin{equation}
s=2 m^2 (1 + \cosh \theta) \,, \qquad t=2 m^2 (1 - \cosh \theta) \,.
\end{equation}
The singularities of the S-matrix are located at $s=m^2$ and $t=m^2$, that in the $\theta$ plane corresponds to $\theta=i \frac{2 \pi}{3}$ and $\theta=i\frac{\pi}{3}$, respectively.
Using the building block notation~\eqref{eq:Davide_minimal_building}, with $h=3$, we introduce
\begin{equation}
(x)_\theta= \frac{\sinh \bigl(\frac{\theta}{2} + \frac{i \pi x}{6} \bigr)}{\sinh \bigl(\frac{\theta}{2} - \frac{i \pi x}{6} \bigr)}
\end{equation}
and make the following ansatz for the S-matrix
\begin{equation}
S(\theta)= \alpha (1)_\theta (2)_\theta \,.
\end{equation}
This S-matrix has the minimal number of singularities expected from the bound states propagating in the $s$ and $t$ channels. For unitarity and braiding unitarity to hold, the parameter $\alpha$ can be either $+1$ or $-1$. 
The nonzero $3$-point coupling requires the fusion condition
\begin{equation}
\label{eq:Davide_fusion_Lee_Yang}
S(\theta)=S(\theta+i\frac{\pi}{3}) \, S(\theta-i\frac{\pi}{3}) \,,
\end{equation}
which is realised for $\alpha=-1$.
Then we obtain
\begin{equation}
\label{eq:Davide_Lee_Yang_Smat}
S(\theta)= -(1)_\theta (2)_\theta \,.
\end{equation}
This is the S-matrix of the Lee-Yang model~\cite{Cardy:1989fw}. It is possible to show that crossing
$$
S(\theta)=S(i \pi - \theta)
$$
is also verified.
\end{solution}

\begin{exercise}
Check if the residues at the poles of the S-matrix bootstrapped in the previous exercise have the correct sign, according to bound states propagating in the $s$ and $t$ channels. If not, can you introduce some zeros in the physical strip to adjust the signs without spoiling fusion, crossing and unitarity?
\end{exercise}

\begin{figure}
\begin{center}
    \includegraphics[width=0.8\linewidth]{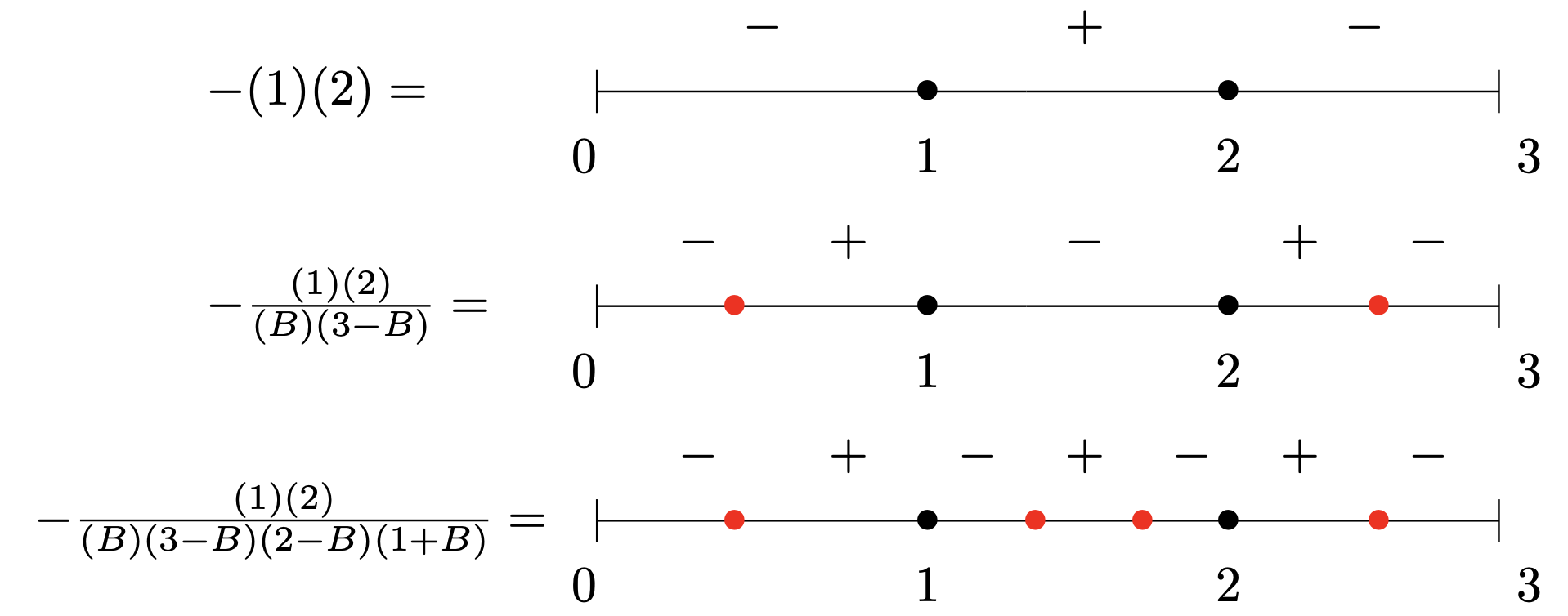}
\end{center}
\caption{Steps to add zeros (colored red) to the S-matrix of the Lee-Yang model in order to change signs of residues at the poles without affecting the other bootstrap axioms. The pole region of the physical strip has been represented in units of $\frac{\pi}{3}$ with increasing angles from the left to the right.}
\label{fig:Davide_Lee_Yang_sign}
\end{figure}

\begin{solution}
According to~\eqref{eq:Davide_residue_rule_st}, for the Lee-Yang S-matrix to be associated to a unitary theory (with an underlying real Lagrangian) we should expect the residue of the $s$-channel (corresponding to $\theta=i\frac{2 \pi}{3}$) to be positive and the residue of the $t$-channel (corresponding to $\theta=i\frac{\pi}{3}$) to be negative. In this case the situation is swapped, meaning that the theory is nonunitary, despite the S-matrix satisfies $|S(\theta)|=1$ for real $\theta$. In particular the $3$-point coupling is purely imaginary. The first line of figure~\ref{fig:Davide_Lee_Yang_sign} shows the sign of the Lee-Yang S-matrix using the parameterisation $\theta= i \frac{u}{3}$, and moving $u$ on the interval $(0,3)$. The minimal requirement to change the residues of the S-matrix at the singularities is to introduce a pair of zeros, as shown in the second line of figure~\ref{fig:Davide_Lee_Yang_sign}.
A first guess for a modification of the Lee-Yang S-matrix preserving unitarity and braiding unitarity is 
\begin{equation}
\label{eq:Davide_Lee_Yang_Smat_mod1}
S(\theta)= -\frac{(1)_\theta (2)_\theta}{(B)_\theta (3-B)_\theta} \,,
\end{equation}
for some value $0<B<1$. Remember that the building blocks always need to appear in pairs
$$
(x) (3-x)
$$
in order for the S-matrix to satisfy crossing symmetry. This is why we need to add two building blocks for the zeros having arguments connected by sending $x \to 3-x$. It turns out that the modification~\eqref{eq:Davide_Lee_Yang_Smat_mod1} is not compatible with the fusion relation~\eqref{eq:Davide_fusion_Lee_Yang}. In order for fusion to work without affecting the sign of the residues (that now are correct) we need to introduce two extra zeros as shown in the third line of figure~\ref{fig:Davide_Lee_Yang_sign}.
The deformation of the Lee-Yang S-matrix is then given by
\begin{equation}
\label{eq:Davide_Lee_Yang_Smat_mod2}
S(\theta)= -\frac{(1)_\theta (2)_\theta}{(B)_\theta (2-B)_\theta (1+B)_\theta (3-B)_\theta} \,,
\end{equation}
As for the $E_8$ affine Toda theory also here we can introduce a new building block notation
\begin{equation}
\{x\}_{\theta}=\frac{(x-1)_\theta \, (x+1)_\theta}{(x-1+B)_\theta \, (x+1-B)_\theta} \,.
\end{equation}
In this notation 
\begin{equation}
\label{eq:Davide_Lee_Yang_Smat3}
S(\theta)= \{1\}_\theta \{2\}_\theta \,.
\end{equation}
After setting 
$$
B=\frac{g^2}{2 \pi} \, \frac{1}{1+\frac{g^2}{4 \pi}}
$$
it is possible to identify the S-matrix~\eqref{eq:Davide_Lee_Yang_Smat3} with that of the Bullough–Dodd model. This model has a Lagrangian
\begin{equation}
\label{eq:Davide_BDodd_Lag}
\mathcal{L}=\frac{1}{2} \partial_\mu \phi \partial^\mu \phi - \frac{m^2}{6 g^2} \left( 2 e^{g \phi} + e^{-2 g \phi} -3\right) \,.
\end{equation}
It is possible to show that the S-matrix obtained from~\eqref{eq:Davide_BDodd_Lag} order-by-order in perturbation theory for small $g$ matches with~\eqref{eq:Davide_Lee_Yang_Smat3}.
\end{solution}

\subsection{Symmetries to constrain non-diagonal S-matrices}
\label{sec:Davide_sym_inel_Smat}

In this section, we focus on integrable theories in which the flavour of each individual particle is not preserved by scattering, meaning that the S-matrix does not take the simplified form~\eqref{eq:Davide_purely_elS}.
Despite this fact, the particle masses and momenta are still conserved. For this class of models
usually, in addition to an infinite set of higher-spin conserved charges, there are symmetries $\mathfrak{q}$ commuting with the Hamiltonian
\begin{equation}
[\mathcal{H}, \mathfrak{q}]=0 \,.
\end{equation}
If this is the case, then $\mathfrak{q}$ is independent of time and acts equally on the in and out basis. As a consequence of this fact $\mathfrak{q}$ must commute with the S-matrix.

Let us set up our conventions for the action of these additional symmetries, which in general are non-diagonal. We define the action of $\mathfrak{q}$ on a single-particle state $a$ in the representation $\rra$ by
\begin{equation}
\mathfrak{q} \cdot \zfa^\dagger_{a}(\theta_1)= \sum_{c \in \rra} \mathfrak{q}^c_a (\theta_1) \zfa^\dagger_{c}(\theta_1) \,.
\end{equation}
Similarly, we define the action of $\mathfrak{q}$ on a two-particle state $\zfa^\dagger_{a}(\theta) \zfa^\dagger_{b}(\theta)$ (with $a \in \rra$ and $b \in \rrb$) by
\begin{equation}
\label{eq:Davide_action_of_q_on_double_part}
\mathfrak{q} \cdot \zfa^\dagger_{a}(\theta_1) \, \zfa^\dagger_{b}(\theta_2)= \sum_{c \in \rra, d \in \rrb} \mathfrak{q}^{c d}_{a b} (\theta_1, \theta_2) \zfa^\dagger_{c}(\theta_1) \zfa^\dagger_{d}(\theta_2) \,.
\end{equation}
Because $\mathfrak{q}$ is a symmetry it acts in the same manner on the \text{in} and $\text{out}$ basis. In this regard the action does not depend on whether $\theta_1>\theta_2$ or $\theta_1<\theta_2$, and the expressions above can be continued everywhere in the complex plane, at all the rapidity values.
For the action~\eqref{eq:Davide_action_of_q_on_double_part} to be consistent with the ZF algebra the following two operations must commute. We can act first with $\mathfrak{q}$ and then make a change of basis through the S-matrix. Or we can first make the change of basis and act with $\mathfrak{q}$ afterwards.
Following the first way we have
\begin{equation}
\label{eq:Davide_qS_action}
\begin{split}
\mathfrak{q} \cdot \zfa^\dagger_{a}(\theta_1) \, \zfa^\dagger_{b}(\theta_2) &= \sum_{c \in \rra, d \in \rrb} \mathfrak{q}^{c d}_{a b} (\theta_1, \theta_2) \zfa^\dagger_{c}(\theta_1) \zfa^\dagger_{d}(\theta_2)\\
&=\sum_{c ,e \in \rra \,, d,f \in \rrb} \mathfrak{q}^{c d}_{a b} (\theta_1, \theta_2) S^{ef}_{cd}(\theta_{12}) \zfa^\dagger_{f}(\theta_2) \zfa^\dagger_{e}(\theta_1) \,.
\end{split}
\end{equation}
If we follow the second way, we obtain instead
\begin{equation}
\label{eq:Davide_Sq_action}
\begin{split}
\mathfrak{q} \cdot \zfa^\dagger_{a}(\theta_1) \, \zfa^\dagger_{b}(\theta_2) &= \mathfrak{q} \cdot \sum_{c \in \rra, d \in \rrb} S^{cd}_{ab}(\theta_{12}) \, \zfa^\dagger_{d}(\theta_2) \zfa^\dagger_{c}(\theta_1)\\
&= \sum_{c,e \in \rra \,, d,f \in \rrb} S^{cd}_{ab}(\theta_{12}) \,\mathfrak{q}^{fe}_{dc}(\theta_2, \theta_1)  \zfa^\dagger_{f}(\theta_2) \zfa^\dagger_{e}(\theta_1) \,.
\end{split}
\end{equation}
Consistency between the action of $\mathfrak{q}$ with the ZF algebra requires that the expressions in~\eqref{eq:Davide_qS_action} and~\eqref{eq:Davide_Sq_action} are the same. This leads to the following constraint
\begin{equation}
\label{eq:Davide_S_mat_comm_with_q}
\begin{split}
    \sum_{c  \in \rra \,, d \in \rrb} \mathfrak{q}^{c d}_{a b} (\theta_1, \theta_2) &S^{ef}_{cd}(\theta_{12}) =\\ &\sum_{c \in \rra \,, d \in \rrb} S^{cd}_{ab}(\theta_{12}) \,\mathfrak{q}^{fe}_{dc}(\theta_2, \theta_1) \,, \qquad \forall \ a,e \in \rra \,, \  \forall \ b,f \in \rrb \,.
    \end{split}
\end{equation}
As we did for the S-matrix in~\eqref{eq:Davide_S_mat_matrix}, we can write the action of $\mathfrak{q}$ on a state
\begin{equation}
\zfa^\dagger_a(\theta_1) \, \zfa^\dagger_b(\theta_2) \simeq E^{(\rra)}_a \otimes  E^{(\rrb)}_b 
\end{equation}
belonging to the representation $\rra(\theta_1) \otimes \rrb(\theta_2)$ in a matrix form as
\begin{equation}
\label{eq:Davide_q_matrix_form}
\hat{\mathfrak{q}}_{\rra \rrb}(\theta_1, \theta_2) = \sum_{a,c \in \rra, b,d \in \rrb} \mathfrak{q}^{cd}_{ab}(\theta_1, \theta_2) \, (E^{(\rra \rra)}_{ca} \otimes E^{(\rrb \rrb)}_{db} ) \,.
\end{equation}
Since the action of $\mathfrak{q}$ is the same on the in and out basis, we can choose for the matrix basis on the RHS of~\eqref{eq:Davide_q_matrix_form} to be \begin{equation}
(E^{(\rra \rra)}_{ca} \otimes E^{(\rrb \rrb)}_{db} )_{\text{in}} \qquad 
\text{or}
\qquad (E^{(\rra \rra)}_{ca} \otimes E^{(\rrb \rrb)}_{db} )_{\text{out}} \,.
\end{equation}
One can show that this definition agrees with~\eqref{eq:Davide_action_of_q_on_double_part}. 
Using~\eqref{eq:Davide_S_mat_matrix} and~\eqref{eq:Davide_q_matrix_form} the constraint~\eqref{eq:Davide_S_mat_comm_with_q} can be written in a matrix formalism as 
\begin{equation}
\label{eq:Davide_S_mat_comm_with_q_mat}
\mathbf{\widehat{S}}_{\rra \rrb}(\theta_{12}) \hat{\mathfrak{q}}_{\rra \rrb}(\theta_{1}, \theta_{2})=\hat{\mathfrak{q}}_{\rrb \rra}(\theta_{2}, \theta_{1}) \mathbf{\widehat{S}}_{\rra \rrb}(\theta_{12}) \,. 
\end{equation}
The knowledge of the action of $\mathfrak{q}$ on the different representations can then be used to constrain the matrix structure of the S-matrix. Of course, if the representations are all trivial (in the sense that each representation contains a single particle) then there is no matrix structure to play with, and the S-matrix is purely elastic.

\subsection{Integrable theories with N=2 supersymmetry}
\label{sec:Davide_N2susy}

As examples of integrable models with an S-matrix which is not purely elastic, we consider the class of $A_{r}$ minimal models with $\mathcal{N}=(2,2)$ supersymmetry perturbed by their most relevant operator. This leads to a class of integrable theories composed of $r$ two-dimensional representations, each featuring one boson and one fermion, with mass
\begin{equation}
\label{eq:Davide_mass_FI}
m_j= \mu \sin \left(\frac{\pi j}{r+1} \right) \,, \qquad j=1, \dots, r \,.
\end{equation}
Here $\mu$ is a mass scale common to all particles.
These models were studied early on by Fendley and Intriligator in~\cite{Fendley:1992dm}. We also introduce the parameter 
\begin{equation}
\label{eq:Davide_Coxeter_Ar}
h=r+1 \,.
\end{equation}
It corresponds to the Coxeter number for the $A_r$ Lie algebras.

\paragraph{Supersymmetry algebra.}

In 1+1 dimensions, the supersymmetry algebra $\mathcal{N}=(2,2)$ is identified by two left supercharges ($\mathbf{q}_+$ and   $\bar{\mathbf{q}}_+$) and two right supercharges ($\mathbf{q}_-$ and  $\bar{\mathbf{q}}_-$), satisfying the following commutation relations
\begin{equation}
\label{eq:Davide_susy_alg_1}
\begin{split}
    &\{ \mathbf{q}_+,  \bar{\mathbf{q}}_+ \}= \mathbf{P}_+ \,, \qquad \{ \mathbf{q}_-,  \bar{\mathbf{q}}_- \}= \mathbf{P}_- \,.
\end{split}
\end{equation}
The elements $\mathbf{P}_\pm$ correspond to the light cone components of the momentum and are identified by
\begin{equation}
\mathbf{P}_\pm = \mathbf{E} \pm \mathbf{P} \,.
\end{equation}
Additionally to these relations, the only other non-vanishing commutation relations are
\begin{equation}
\label{eq:Davide_susy_alg_2}
\{ \mathbf{q}_+,  \mathbf{q}_- \}= \mathbf{Z} \, , \qquad  \{ \bar{\mathbf{q}}_+,  \bar{\mathbf{q}}_- \}= \mathbf{\bar{Z}} \, ,
\end{equation}
where $\mathbf{Z}$ and $\mathbf{\bar{Z}}$ are the central charges. We focus on representations having a \textit{bosonic} highest weight state (HWS), which we define to be the state annihilated by $\mathbf{q}_-$ and $\bar{\mathbf{q}}_+$, and a \textit{fermionic} lowest weight state (LWS), which is annihilated by $\mathbf{q}_+$ and $\bar{\mathbf{q}}_-$. We label the HWS and LWS by $\phi_j$ and $\varphi_j$, respectively, with $j=1, \, \dots, \, r$. The number of these representations is equal to the rank of the Lie algebra $A_r$. These representations are subject to the following action of the supercharges
\begin{equation}
\label{eq:Davide_sing_part_short}
\begin{split}
     &\mathbf{q}_+ \, \phi_j (\theta) = a_j (\theta)  \varphi_j (\theta) \,, \hspace{6mm} \bar{\mathbf{q}}_+ \, \varphi_j(\theta) = \bar{a}_j (\theta)  \phi_j(\theta) ,\\
     &\mathbf{q}_- \, \varphi_j(\theta) = b_j(\theta) \phi_j(\theta) \,, \hspace{6.5mm} \bar{\mathbf{q}}_- \, \phi_j(\theta) = \bar{b}_j (\theta)  \varphi_j(\theta).
\end{split}
\end{equation}
Given the mass spectrum~\eqref{eq:Davide_mass_FI}, we have
\begin{equation}
\mathbf{P}_{\pm} \phi_j(\theta)= \mu \sin \left( \frac{\pi j}{r+1} \right)\, e^{\pm \theta} \, \phi_j(\theta) \,, \qquad \mathbf{P}_{\pm} \varphi_j(\theta)= \mu \sin \left( \frac{\pi j}{r+1} \right)\, e^{\pm \theta} \, \varphi_j(\theta)
\end{equation}
From the structure in~\eqref{eq:Davide_sing_part_short} we see that
\begin{equation}
\mu^2 \sin^2 \left( \frac{\pi j}{r+1} \right) \phi_j(\theta) = \mathbf{P}_+ \mathbf{P}_- \, \phi_j(\theta) = \{ \mathbf{q}_+,  \bar{\mathbf{q}}_+ \} \, \{ \mathbf{q}_-,  \bar{\mathbf{q}}_- \} \phi_j(\theta)  =  \mathbf{Z} \bar{\mathbf{Z}} \, \phi_j(\theta) \,.
\end{equation}
The same constraint applies to $\varphi_j$. This constraint fixes the Bogomolny mass bound for the absolute value of the eigenvalues of $\mathbf{Z}$ to be
\begin{equation}
|Z_j| = \mu \sin \left(\frac{\pi j}{r+1} \right) \,.
\end{equation}
This is a necessary condition for the representation to be short, of the type in~\eqref{eq:Davide_sing_part_short}. The eigenvalues of $\mathbf{Z}$ and $\bar{\mathbf{Z}}$ are then fixed up to a phase, which we set to $e^{\mp \frac{i \pi}{r+1} j}$:
\begin{equation}
\begin{split}
&\mathbf{Z} \, \phi_j(\theta)= \mu \sin \left(\frac{\pi j}{r+1} \right) \, e^{-\frac{i \pi}{r+1} j} \, \phi_j(\theta) \,,\\
&\bar{\mathbf{Z}} \, \phi_j(\theta)= \mu \sin \left(\frac{\pi j}{r+1} \right) \,e^{+\frac{i \pi}{r+1} j} \,  \phi_j(\theta) \,.
\end{split}
\end{equation}
Of course $\varphi_j$ has the same eigenvalues under the action of $\mathbf{Z}$ and $\bar{\mathbf{Z}}$, since it belongs to the same representation as $\phi_j$.
Once the eigenvalues of the central charges $\mathbf{P}_+$, $\mathbf{P}_-$, $\mathbf{Z}$ and $\bar{\mathbf{Z}}$ are known, the coefficients $a_j(\theta)$, $b_j(\theta)$, $\bar{a}_j(\theta)$ and $\bar{b}_j(\theta)$ can be determined in terms of them. Imposing the commutation relations of the algebra we obtain 
\begin{equation}
\label{eq:Davide_a_b_solutions}
\begin{split}
    &a_j(\theta)= \sqrt{ \mu \sin \left( \frac{\pi j}{r+1} \right) } e^{\frac{\theta}{2}}, \qquad b_j(\theta)= \ e^{-i\frac{\pi j}{r+1}} \sqrt{ \mu  \sin \left(\frac{\pi j}{r+1} \right)} e^{-\frac{\theta}{2}} \,,\\
    &\bar{a}_j(\theta)= \sqrt{ \mu \sin \left( \frac{\pi j}{r+1} \right) } e^{\frac{\theta}{2}}, \qquad \bar{b}_j(\theta)= \ e^{+i\frac{\pi j}{r+1}} \sqrt{ \mu  \sin \left(\frac{\pi j}{r+1} \right)} e^{-\frac{\theta}{2}} \,.
\end{split}
\end{equation}

\begin{exercise}
By imposing the commutation relations in~\eqref{eq:Davide_susy_alg_1} and~\eqref{eq:Davide_susy_alg_2}, derive the constraints on $a_j(\theta)$, $b_j(\theta)$, $\bar{a}_j(\theta)$ and $\bar{b}_j(\theta)$ and solve them.
\end{exercise}

\begin{solution}
From the commutation relations in~\eqref{eq:Davide_susy_alg_1} and~\eqref{eq:Davide_susy_alg_2} we obtain
\begin{equation}
\begin{split}
&m_j e^{+\theta} \phi_j(\theta)= \mathbf{P}_+ \phi_j(\theta) = \{ \mathbf{q}_+, \bar{\mathbf{q}}_+ \} \phi_j(\theta) = \bar{\mathbf{q}}_+ \mathbf{q}_+ \phi_j(\theta) = |a_j(\theta)|^2 \, \phi_j(\theta) \,,\\
&m_j e^{-\theta} \phi_j(\theta)= \mathbf{P}_- \phi_j(\theta) = \{ \mathbf{q}_-, \bar{\mathbf{q}}_- \} \phi_j(\theta) =  \mathbf{q}_- \bar{\mathbf{q}}_- \phi_j(\theta) = |b_j(\theta)|^2 \, \phi_j(\theta) \,.
\end{split}
\end{equation}
and
\begin{equation}
\begin{split}
&m_j e^{-\frac{i \pi}{r+1} j} \phi_j(\theta)= \mathbf{Z} \phi_j(\theta) = \{ \mathbf{q}_+, \mathbf{q}_- \} \phi_j(\theta) = a_j(\theta) b_j(\theta) \phi_j(\theta) \,,\\
&m_j e^{+\frac{i \pi}{r+1} j} \phi_j(\theta)= \bar{\mathbf{Z}} \phi_j(\theta) = \{ \bar{\mathbf{q}}_+, \bar{\mathbf{q}}_- \} \phi_j(\theta) = \bar{a}_j(\theta) \bar{b}_j(\theta) \phi_j(\theta) \,.
\end{split}
\end{equation}
From the expressions above, we derive the following constraints for the coefficients $a_j(\theta)$, $b_j(\theta)$, $\bar{a}_j(\theta)$ and $\bar{b}_j(\theta)$:
\begin{subequations}
\begin{align}
&|a_j(\theta)|^2 = m_j e^{+\theta}, \qquad a_j(\theta)b_j(\theta) = m_j e^{-\frac{i \pi}{r+1} j}\\
&|b_{j}(\theta)|^2 = m_j e^{-\theta}, \qquad \bar{a}_j(\theta)\bar{b}_j(\theta) = m_j e^{+\frac{i \pi}{r+1} j}.
\end{align}
\end{subequations}
We notice that~\eqref{eq:Davide_a_b_solutions} is a solution for these constraints. Choosing a different solution corresponds to adopting a different basis for the single particle states. The resulting S-matrix will differ from the one used in these notes by a unitary transformation of the basis.
\end{solution}

The action of the light-cone components of energy and momentum on double-particle representations is local, and we simply have
\begin{equation}
\label{eq:Davide_Pom_action_2part}
\begin{split}
\mathbf{P}_\pm (j_1, \theta_1; j_2, \theta_2)= \mathbf{P}_{\pm} (j_1, \theta_1) \otimes 1 + 1 \otimes \mathbf{P}_{\pm} (j_2, \theta_2) \\
= \left(\mu \sin \left( \frac{\pi}{r+1} j_1 \right) e^{\pm \theta_1} +  \mu \sin \left( \frac{\pi}{r+1} j_2 \right) e^{\pm \theta_2} \right) \mathbf{I} \, ,
\end{split}
\end{equation}
where $\mathbf{I}$ is the identity operator.
For the supercharges, a local action is not compatible with the closure of the superalgebra relations in~\eqref{eq:Davide_susy_alg_1} and~\eqref{eq:Davide_susy_alg_2}. Instead, it must hold
\begin{subequations}
\label{eq:Davide_superch_action_2part}
\begin{align}
\label{eq:Davide_qplus_action_2part}
&\mathbf{q}_+ (j_1, \theta_1; j_2, \theta_2)= \mathbf{q}_{+} (j_1, \theta_1) \otimes 1 + e^{-\frac{i \pi}{h} j_1} \ \Sigma \otimes \mathbf{q}_{+} (j_2, \theta_2) \, ,
\\
\label{eq:Davide_barqplus_action_2part}
&\bar{\mathbf{q}}_+ (j_1, \theta_1; j_2, \theta_2)= \bar{\mathbf{q}}_{+} (j_1, \theta_1) \otimes 1 + e^{+\frac{i \pi}{h} j_1} \ \Sigma \otimes \bar{\mathbf{q}}_{+} (j_2, \theta_2) \, ,\\
\label{eq:Davide_qminus_action_2part}
&\mathbf{q}_- (j_1, \theta_1; j_2, \theta_2)= \mathbf{q}_{-} (j_1, \theta_1) \otimes 1 + e^{-\frac{i \pi}{h} j_1} \ \Sigma \otimes \mathbf{q}_{-} (j_2, \theta_2) \, ,
\\
\label{eq:Davide_barqminus_action_2part}
&\bar{\mathbf{q}}_- (j_1, \theta_1; j_2, \theta_2)= \bar{\mathbf{q}}_- (j_1, \theta_1) \otimes 1 + e^{+\frac{i \pi}{h} j_1} \ \Sigma \otimes \bar{\mathbf{q}}_- (j_2, \theta_2) \, ,
\end{align}
\end{subequations}
where $\Sigma$ corresponds to the fermionic sign of the first particle.
Similarly $\mathbf{Z}$ and $\bar{\mathbf{Z}}$ have a nontrivial coproduct when acting on double-particle states, and we require
\begin{equation}
\label{eq:Davide_Z_action_2part}
\begin{split}
\mathbf{Z} (j_1, \theta_1; j_2,  \theta_2)&=\mathbf{Z} (j_1, \theta_1) \otimes 1 + e^{-\frac{2 i \pi j_1}{r+1}}  \otimes \mathbf{Z} (j_2, \theta_2) \\
&=e^{- i \frac{\pi}{r+1} (j_1+j_2) } \mu \sin \left( \frac{\pi}{r+1} (j_1+j_2) \right) \mathbf{I}\, ,\\
\bar{\mathbf{Z}} (j_1, \theta_1; j_2,  \theta_2)&=\bar{\mathbf{Z}} (j_1, \theta_1) \otimes 1 + e^{+\frac{2 i \pi j_1}{r+1}}  \otimes \bar{\mathbf{Z}} (j_2, \theta_2)\\
&=e^{+ i \frac{\pi}{r+1} (j_1+j_2) } \mu \sin \left( \frac{\pi}{r+1} (j_1+j_2) \right) \mathbf{I} \, .
\end{split}
\end{equation}

\begin{exercise}
Show that the action of the charges in~\eqref{eq:Davide_Pom_action_2part}, \eqref{eq:Davide_superch_action_2part} and~\eqref{eq:Davide_Z_action_2part} is consistent with the superalgebra commutation relations.
\end{exercise}

\begin{solution}
The solution can be found in the Mathematica file attached to these lecture notes.
\end{solution}

\paragraph{Bound states.}

We start recalling that the theory has a mass spectrum~\eqref{eq:Davide_mass_FI}; energies and momenta are parameterised in terms of it by
\begin{equation}
E_j(\theta)=m_j \cosh \theta \,, \qquad P_j(\theta)=m_j \sinh \theta \,.
\end{equation}
Using this fact it is simple to show that for $j_1+j_2<h$ it holds that
\begin{equation}
\label{eq:Davide_bound_en_mom}
\begin{split}
    &E_{j_2}(\theta_2)+E_{j_1}(\theta_1)=E_{J}(\theta_b) \, ,\\
    &P_{j_2}(\theta_2)+P_{j_1}(\theta_1)=P_{J}(\theta_b) \, .
\end{split}
\end{equation}
with
\begin{equation}
\label{eq:Davide_J_as_sumj1j2}
J\equiv j_1+j_2 \, , \qquad  \theta_1=\theta_b+\frac{i \pi}{h} j_2 \, , \qquad \theta_2=\theta_b-\frac{i \pi}{h} j_1
\end{equation}
In~\eqref{eq:Davide_bound_en_mom} $\theta_b \in \mathbb{R}$ is a free parameter corresponding to the rapidity of a bound state carrying energy $E_{j_1+j_2}(\theta_b)$ and momentum $P_{j_1+j_2}(\theta_b)$.
While the bound state is a physical particle propagating with rapidity $\theta_b \in \mathbb{R}$, its constituents have nonreal rapidities. This means that the bound state cannot decay and generate the two constituent particles, since the solution of the energy-momentum conservation has complex solutions for the constituents.
If we choose $0<J<h$, after defining
\begin{equation}
\label{eq:Davide_chi_def}
\chi_{j_a, j_b} \equiv \sqrt{\frac{\sin \bigl(\frac{j_a \pi}{h}\bigr) }{\bigl| \sin \bigl(\frac{(j_a+j_b) \pi}{h}\bigl) \bigr|}} \, ,
\end{equation}
it can be checked that the doublet
\begin{equation}
\label{eq:Davide_def_bound_state_FI}
\begin{split}
    &\phi_{J}(\theta_b)=\phi_{j_2}(\theta_2)\phi_{j_1}(\theta_1)\\
    &\varphi_{J}(\theta_b)= e^{-i\frac{j_2 \pi}{2 h}}\chi_{j_1, j_2} \phi_{j_2}(\theta_2)\varphi_{j_1}(\theta_1)+ e^{-i\frac{j_1 \pi}{2 h}}\chi_{j_2, j_1} \varphi_{j_2}(\theta_2)\phi_{j_1}(\theta_1)
\end{split}
\end{equation}
forms a short representation of the superalgebra~\eqref{eq:Davide_sing_part_short}, with coefficients $a_J(\theta_b)$, $b_J(\theta_b)$, $\bar{a}_J(\theta_b)$ and $\bar{b}_J(\theta_b)$ given by~\eqref{eq:Davide_a_b_solutions}. It is therefore a candidate to be a bound state.

\begin{exercise}
Acting on the state~\eqref{eq:Davide_def_bound_state_FI} with the supercharges show that
\begin{equation}
\label{eq:Davide_charge_action_boundst}
\begin{split}
     &\mathbf{q}_+ (j_2, \theta_2; j_1 , \theta_1) \phi_J (\theta_b) = a_J(\theta_b)  \varphi_J(\theta_b) \,,\\
     &\bar{\mathbf{q}}_{+}(j_2, \theta_2; j_1 , \theta_1)  \varphi_J(\theta_b) = \bar{a}_J(\theta_b)  \phi_J(\theta_b) \, ,\\
     &\mathbf{q}_-(j_2,\theta_2; j_1, \theta_1)  \varphi_J(\theta_b) = b_J(\theta_b) \phi_J(\theta_b)\,,\\
     &\bar{\mathbf{q}}_- (j_2 , \theta_2; j_1, \theta_1)  \phi_J(\theta_b) = \bar{b}_J(\theta_b) \varphi_J(\theta_b) \,.
\end{split}
\end{equation}
with the same coefficients  $a_M(\theta_b)\,, \dots$ defined in~\eqref{eq:Davide_a_b_solutions}. 
\end{exercise}

\begin{solution}
The solution can be found in the Mathematica file attached to these lecture notes.
\end{solution}

\paragraph{S-matrix structure.}
Once we know the action of the supercharges on double-particle states, we can constrain the S-matrix by the requirement that it must commute with the supercharges, according to~\eqref{eq:Davide_S_mat_comm_with_q_mat}.
As in the previous sections, we work in the \textit{out} state basis, given by (where we should imagine $\theta_1>\theta_2$)
\begin{equation}
\begin{split}
&\phi (\theta_2) \phi(\theta_1) \simeq \begin{pmatrix}
           1 \\
           0
         \end{pmatrix}
         \otimes
         \begin{pmatrix}
           1 \\
           0
         \end{pmatrix} = 
         \begin{pmatrix}
           1 \\
           0 \\
           0 \\
           0
         \end{pmatrix} \, , \qquad
         \phi  (\theta_2) \varphi (\theta_1) \simeq 
         \begin{pmatrix}
           1 \\
           0
         \end{pmatrix}
         \otimes
         \begin{pmatrix}
           0 \\
           1
         \end{pmatrix}=\begin{pmatrix}
           0 \\
           1 \\
           0 \\
           0
         \end{pmatrix} \, ,\\
         &\vspace{2mm}\\
         &\varphi (\theta_2) \phi
         (\theta_1) \simeq \begin{pmatrix}
           0 \\
           1
         \end{pmatrix}
         \otimes
         \begin{pmatrix}
           1 \\
           0
         \end{pmatrix}= 
         \begin{pmatrix}
           0 \\
           0 \\
           1 \\
           0
         \end{pmatrix}\, , \qquad
         \varphi (\theta_2) \varphi (\theta_1) \simeq
         \begin{pmatrix}
           0 \\
           1
         \end{pmatrix}
         \otimes
         \begin{pmatrix}
           0 \\
           1
         \end{pmatrix}= 
         \begin{pmatrix}
           0 \\
           0 \\
           0 \\
           1 
         \end{pmatrix} \, .
         \end{split}
\end{equation}
For each pair of representations, identified by the indices $j_1$ and $j_2 \in \{1, \dots, r \}$, we label by $\mathbf{\widehat{S}}_{j_1 j_2}(\theta_{12})$ the S-matrix associated the scattering of the representations $j_1$ and $j_2$; following the convention~\eqref{eq:Davide_Shat_change_basis}, such an S-matrix maps out-states to in-states as follows
\begin{equation}
\begin{split}
&\phi_{j_1}(\theta_1) \phi_{j_2}(\theta_2) = \mathbf{\widehat{S}}_{j_1 j_2}(\theta_{12}) \, \phi_{j_1}(\theta_2) \, \phi_{j_2}(\theta_1) \,, \\
&\phi_{j_1}(\theta_1) \varphi_{j_2}(\theta_2) = \mathbf{\widehat{S}}_{j_1 j_2}(\theta_{12}) \, \phi_{j_1}(\theta_2) \, \varphi_{j_2}(\theta_1) \,, \\
&\varphi_{j_1}(\theta_1) \phi_{j_2}(\theta_2) = \mathbf{\widehat{S}}_{j_1 j_2}(\theta_{12}) \, \varphi_{j_1}(\theta_2) \, \phi_{j_2}(\theta_1) \,,\\
&\varphi_{j_1}(\theta_1) \varphi_{j_2}(\theta_2) = \mathbf{\widehat{S}}_{j_1 j_2}(\theta_{12}) \, \varphi_{j_1}(\theta_2) \, \varphi_{j_2}(\theta_1) \,.
\end{split}
\end{equation}
Imposing the commutation with the supercharges, one obtains that
\begin{equation}
\label{eq:Davide_S_mat_matrix_structure}
\mathbf{\widehat{S}}_{j_1 j_2}(\theta)= \sigma_{j_1, j_2}(\theta) 
\begin{pmatrix}
A_{j_1, j_2}(\theta) & 0 & 0 & 0\\
0 & C_{j_1, j_2}(\theta) & D_{j_1, j_2}(\theta) & 0\\
0 & B_{j_1, j_2}(\theta) & E_{j_1, j_2}(\theta) & 0\\
0 & 0 & 0 & F_{j_1, j_2}(\theta)
\end{pmatrix} \ ,
\end{equation}
with coefficients given by
\begin{equation}
\begin{aligned}
    &A_{j_1, j_2}(\theta)= 1 \, , \hspace{42mm} B_{j_1, j_2}(\theta)= \frac{\sinh \Bigl(\frac{\theta}{2} - \frac{i \pi}{2 h} (j_1-j_2) \Bigr)}{\sinh \Bigl(\frac{\theta}{2} + \frac{i \pi}{2 h} (j_1+j_2) \Bigr)} \, ,\\
    &D_{j_1,j_2}(\theta)= \frac{\sinh \Bigl(\frac{\theta}{2} + \frac{i \pi}{2 h} (j_1-j_2) \Bigr)}{\sinh \Bigl(\frac{\theta}{2} + \frac{i \pi}{2 h} (j_1+j_2) \Bigr)}  \, , \hspace{6mm} F_{j_1,j_2}(\theta)=- \frac{\sinh \Bigl(\frac{\theta}{2} - \frac{i \pi}{2 h} (j_1+j_2) \Bigr)}{\sinh \Bigl(\frac{\theta}{2} + \frac{i \pi}{2 h} (j_1+j_2) \Bigr)} \, ,\\
    &C_{j_1,j_2}(\theta)= e^{\frac{i \pi}{h} (j_1-j_2)} E_{j_1,j_2}(\theta)= \frac{i \sqrt{\sin \bigl(j_1 \pi/h\bigr)} \sqrt{\sin \bigl(j_2 \pi/h \bigr)}}{ \sinh \Bigl(\frac{\theta}{2} + \frac{i \pi}{2h} (j_1+j_2) \Bigr)} e^{\frac{i \pi}{2 h} (j_1-j_2)} \, .
\end{aligned}
\end{equation}
The parameter $h$ in the expressions above was defined in~\eqref{eq:Davide_Coxeter_Ar}.
This matrix structure corresponds to the following ZF algebra
\begin{equation}
\label{eq:Davide_ZF_algebra_FI_model}
\begin{split}
    &\phi_{j_1}(\theta_1) \phi_{j_2}(\theta_2)=\sigma_{j_1, j_2}(\theta) A_{j_1,j_2}(\theta)\, \phi_{j_2}(\theta_2) \phi_{j_1}(\theta_1) \, , \\
    &\phi_{j_1}(\theta_1) \varphi_{j_2}(\theta_2)=\sigma_{j_1, j_2}(\theta) \left(B_{j_1,j_2}(\theta)\, \varphi_{j_2}(\theta_2) \phi_{j_1}(\theta_1) + C_{j_1,j_2}(\theta)\, \phi_{j_2}(\theta_2) \varphi_{j_1}(\theta_1) \right)\, ,\\
    &\varphi_{j_1}(\theta_1) \phi_{j_2}(\theta_2)=\sigma_{j_1, j_2}(\theta) \left(D_{j_1,j_2}(\theta)\, \phi_{j_2}(\theta_2) \varphi_{j_1}(\theta_1) + E_{j_1,j_2}(\theta)\, \varphi_{j_2}(\theta_2) \phi_{j_1}(\theta_1) \right) \, ,\\
    &\varphi_{j_1}(\theta_1) \varphi_{j_2}(\theta_2)=\sigma_{j_1, j_2}(\theta) \, F_{j_1,j_2}(\theta)\, \varphi_{j_2}(\theta_2) \varphi_{j_1}(\theta_1) \, ,
\end{split}
\end{equation}
and it is completely constrained up to a scalar factor $\sigma_{j_1 j_2}(\theta)$. There is one such scalar factor for each pair of representations $j_1$ and $j_2$ which are scattered. These scalar factors are usually called `dressing factors' or `dressing phases'.

\begin{exercise}
Write the action of the supercharges on double-particle representations.
Imposing the commutation of these supercharges with the S-matrix obtain the matrix structure in~\eqref{eq:Davide_S_mat_matrix_structure}. 
\end{exercise}

\begin{solution}
The solution can be found in the Mathematica file attached to these lecture notes.
\end{solution}

\begin{exercise}
Show that when $\sigma_{j_1 j_2}(\theta)$ is set to $1$, the S-matrix satisfies unitarity, braiding unitarity, parity and the Yang-Baxter equation. 
\end{exercise}

\begin{solution}
The solution can be found in the Mathematica file attached to these lecture notes.
\end{solution}

\begin{exercise}[label={ex:fusion-matrix}]
Show that when $\sigma_{j_1 j_2}(\theta)$ is set to $1$, the fusion equation~\eqref{eq:Davide_Sec_boot_fusion_rep} is solved by the bound state
~\eqref{eq:Davide_def_bound_state_FI} with the S-matrix given in~\eqref{eq:Davide_S_mat_matrix_structure}.
\end{exercise}

\begin{solution}
The solution can be found in the Mathematica file attached to these lecture notes.
\end{solution}

\paragraph{Crossing equations.}
Let us now find out 
the dressing factor $\sigma_{j_1 j_2}(\theta)$ by imposing \textit{crossing symmetry}.
Because the matrix part of the S-matrix (obtained by setting $\sigma_{j_1 j_2}(\theta)=1$) satisfies unitarity, braiding unitarity and parity by itself, the dressing factors are expected to verify all these properties separately
\begin{equation}
\begin{split}
&|\sigma_{j_1 j_2}(\theta)|^2=1 \,, \qquad \text{for} \  \theta >0 \qquad \text{(unitarity)}\,,\\
&\sigma_{j_1 j_2}(\theta) \sigma_{j_2 j_1}(-\theta)=1 \,,  \hspace{17mm} \text{(braiding unitarity)}\,,\\
&\sigma_{j_1 j_2}(\theta)= \sigma_{j_2 j_1}(\theta) \,,  \hspace{22mm} \text{(parity)}\,.
\end{split}
\end{equation}
Moreover, if we set $\sigma_{j_1 j_2}(\theta)=1$ the S-matrix satisfies the correct fusion relations (as can be checked by solving Exercise~\ref{ex:fusion-matrix}), meaning that by itself the dressing factor has to satisfy good fusion properties of type
\begin{equation}
\sigma_{j_1+j_2, j_3}(\theta)=\sigma_{j_1, j_3}(\theta+\frac{i \pi}{h} j_2) \sigma_{j_2, j_3}(\theta-\frac{i \pi}{h} j_1) \,,
\end{equation}
for any $j_1$ and $j_2 \in \{1, \dots, r \}$ with $j_1+j_2 \in \{1, \dots, r \}$. This allows us to generate the S-matrix for all representations by fusion starting with $j_1=j_2=1$.

In addition, the dressing factors must satisfy \textit{crossing}. To obtain these equations we consider an integer $j \in \{1\,, \dots \,, r\}$ and consider the following singlet state
\begin{equation}
\label{eq:Davide_single_FImodel}
    \Omega_j (\delta) \equiv  \phi_j(\delta) \varphi_{h-j}(\delta+i\pi)  -i e^{i \frac{j \pi}{h}} \varphi_j(\delta) \phi_{h-j}(\delta+i\pi).
\end{equation}

\begin{exercise}
Show that the state in~\eqref{eq:Davide_single_FImodel} is annihilated by all the charges of the superalgebra. Imposing that the singlet trivially commutes with any particle find out the crossing equations. 
\end{exercise}

\begin{solution}
The solution can be found in the Mathematica file attached to these lecture notes.
\end{solution}

The imposition that the singlet~\eqref{eq:Davide_single_FImodel} commutes trivially with any other state of the ZF algebra leads to the following crossing equation
\begin{equation}
\label{eq:Davide_crossingFI}
   \sigma_{j , j_3}(\theta) \sigma_{h-j , j_3}(\theta+i \pi) = f_{j, j_3}(\theta) \, .
\end{equation}
The function $f_{j, j_3}$ in the expression above is given by
\begin{equation}
\label{eq:Davide_function_f}
    f_{j, j_3}(\theta)=\frac{\sinh \Bigl( \frac{\theta}{2}-\frac{i \pi}{2 h} (j-j_3) \Bigr)}{\sinh \Bigl( \frac{\theta}{2}-\frac{i \pi}{2 h} (j+j_3) \Bigr)} \, .
\end{equation}
We highlight that, differently from the matrix part of the S-matrix, which is $2 \pi i$-periodic in the complex $\theta$-plane, the dressing phase is not periodic. This is easily proven by taking the ratio of equation~\eqref{eq:Davide_crossingFI} evaluated at $j=h-j_1$, $j_3=j_2$ and $\theta=z$ and the same equation evaluated at $j=j_1$, $j_3=j_2$ and $\theta=z-i \pi$. By taking this ratio, we obtain
\begin{equation}
\frac{\sigma_{j_1 j_2} (z+ i \pi)}{\sigma_{j_1 j_2} (z- i \pi)}= \frac{f_{h-j_1, j_2}(z)}{f_{j_1, j_2}(z - i \pi)} = \frac{\cosh{z + \cos{\bigl( \frac{\pi}{h} (j_1+j_2) \bigr)}}}{\cosh{z + \cos{\bigl( \frac{\pi}{h} (j_1-j_2) \bigr)}}}.
\end{equation}
We see that the dressing factor has a nontrivial monodromy under shifts of $2 \pi i$.

We solve the crossing equation~\eqref{eq:Davide_crossingFI} following the approach of~\cite{Frolov:2023lwd}.
We define by $\sigma^{\text{min}}$ the minimal solution to the crossing equations, characterised by having no poles in the strip $(0, i \pi)$ of the complex $\theta$-plane. 
The building block for the minimal solution is given by the following ratio of Barnes Gamma functions
\begin{equation}
\label{eq:Davide_R_function}
     R(\theta)\equiv \frac{G(1- \frac{\theta}{2\pi i})}{G(1+ \frac{\theta}{2\pi i}) }\,.
\end{equation}
The function~$R(\theta)$ obeys the properties
\begin{equation}
    R (-\theta)\,R (\theta)=1\,,\qquad
    [R(\theta^*)]^*\,R(\theta)=1\,,
\end{equation}
as well as the monodromy relations
\begin{equation}
\label{eq:Davide_R_function_monodromy}
    R(\theta-2\pi i) =i\,  \frac{\pi}{ \sinh{\tfrac{\theta}{2}}}\,R(\theta)\,,\qquad  R (\theta+\pi i) =   \frac{\cosh{\tfrac{\theta}{2}}}{\pi} \,R(\theta-\pi i)\,,
\end{equation}
The minimal solution to the crossing equations can be written in a closed form as follows
\begin{equation}
\label{eq:Davide_minimal_sigma}
\sigma^{\text{min}}_{j_1 j_2}(\theta) =  \frac{R\left(\theta-\frac{i\pi(j_1+j_2)}{h}\right)\,R\left(\theta+\frac{i\pi(j_1+j_2)}{h}\right)}{R\left(\theta-\frac{i\pi(j_1-j_2)}{h}\right) \,R\left(\theta+\frac{i\pi(j_1-j_2)}{h}\right)} \,.
\end{equation}

\begin{exercise}
Using~\eqref{eq:Davide_R_function_monodromy} derive the solution~\eqref{eq:Davide_minimal_sigma} to the crossing equations and show that it fuses nicely.
\end{exercise}

\begin{solution}
The crossing equation~\eqref{eq:Davide_crossingFI} is valid for any $j \in \{1, \dots, h-1\}$. We can then write pairs of crossing equations as follows 
\begin{equation}
\label{eq:Davide_crossingFIex1}
\begin{split}
   \sigma_{j , j_3}(\theta) \sigma_{h-j , j_3}(\theta+i \pi) &= \frac{\sinh \left(\frac{\theta}{2} - \frac{i \pi}{2 h} (j-j_3) \right)}{\sinh \left(\frac{\theta}{2} - \frac{i \pi}{2 h} (j+j_3) \right)} \, ,\\
   \sigma_{h-j , j_3}(\theta) \sigma_{j , j_3}(\theta+i \pi) &= \frac{\sinh \left(\frac{\theta}{2} - \frac{i \pi}{2 h} (h-j-j_3) \right)}{\sinh \left(\frac{\theta}{2} - \frac{i \pi}{2 h} (h-j+j_3) \right)} \, .
   \end{split}
\end{equation}
This is the same crossing equation evaluated at $j$ and $h-j$, respectively.
Let us define
\begin{equation}
g_{j, j_3} (\theta) \equiv \sigma_{j, j_3}(\theta) \sigma_{h-j, j_3}(\theta) \,, \qquad h_{j, j_3} (\theta) \equiv \frac{\sigma_{j, j_3}(\theta)}{\sigma_{h-j, j_3}(\theta)} \,.
\end{equation}
Then, taking the product and the ratio of the two equations in~\eqref{eq:Davide_crossingFIex1}, we obtain
\begin{equation}
\label{eq:Davide_crossingFIex2}
\begin{split}
   g_{j , j_3}(\theta) g_{j , j_3}(\theta+i \pi) &= \frac{\sinh \left(\frac{\theta}{2} - \frac{i \pi}{2 h} (j-j_3) \right)}{\sinh \left(\frac{\theta}{2} - \frac{i \pi}{2 h} (j+j_3) \right)} \, \frac{\sinh \left(\frac{\theta}{2} - \frac{i \pi}{2 h} (h-j-j_3) \right)}{\sinh \left(\frac{\theta}{2} - \frac{i \pi}{2 h} (h-j+j_3) \right)}  \, ,\\
   \frac{h_{j , j_3}(\theta)} {h_{j , j_3}(\theta+i \pi)} &= \frac{\sinh \left(\frac{\theta}{2} - \frac{i \pi}{2 h} (j-j_3) \right)}{\sinh \left(\frac{\theta}{2} - \frac{i \pi}{2 h} (j+j_3) \right)} \, \frac{\sinh \left(\frac{\theta}{2} - \frac{i \pi}{2 h} (h-j+j_3) \right)}{\sinh \left(\frac{\theta}{2} - \frac{i \pi}{2 h} (h-j-j_3) \right)} \, .
   \end{split}
\end{equation}
The equation for $g_{j, j_3}$ is now decoupled from the equation for $h_{j, j_3}$. We can then find the two functions $g_{j, j_3}$ and $h_{j, j_3}$ independently.
The quasi-periodicity of $R$ is
\begin{equation}
R(\theta+2 i \pi) = \frac{i}{\pi} \sinh \left( \frac{\theta}{2} \right) R(\theta) \,.
\end{equation}
We can define the following combination of $R$ functions to solve the crossing equations
\begin{equation}
B_\alpha(\theta)= \frac{R(\theta + i \alpha + i \pi)}{R(\theta + i \alpha)}\,, \qquad \tilde{B}_\alpha(\theta)= R(\theta + i \alpha + i \pi) R(\theta + i \alpha) \,.
\end{equation}
We see that the functions above satisfy
\begin{equation}
\begin{split}
&B_\alpha(\theta) B_\alpha(\theta+i \pi)= \frac{R(\theta + i \alpha + 2 i \pi)}{R(\theta + i \alpha)}= \frac{i}{\pi} \sinh \left(\frac{\theta}{2} + i \frac{\alpha}{2} \right)\,,\\
&\frac{\tilde{B}_\alpha(\theta)}{\tilde{B}_\alpha(\theta+i \pi)}= \frac{R(\theta + i \alpha)}{R(\theta + i \alpha+ 2 i \pi)}= \frac{\pi}{i} \frac{1}{\sinh \left(\frac{\theta}{2} + i \frac{\alpha}{2} \right)} \,.
\end{split}
\end{equation}
A solution to crossing is then provided by
\begin{equation}
\begin{split}
g_{j, j_3}(\theta) &= \frac{B_{-\frac{\pi}{h} (j-j_3)} (\theta) \, B_{-\frac{\pi}{h} (h-j-j_3)} (\theta)}{B_{-\frac{\pi}{h} (j+j_3)} (\theta) B_{-\frac{\pi}{h} (h-j+j_3)} (\theta)} \,,\\
h_{j, j_3}(\theta) &= \frac{\tilde{B}_{-\frac{\pi}{h} (j+j_3)} (\theta) \, \tilde{B}_{-\frac{\pi}{h} (h-j-j_3)} (\theta)}{\tilde{B}_{-\frac{\pi}{h} (j-j_3)} (\theta) B_{-\frac{\pi}{h} (h-j+j_3)} (\theta)} \,,
\end{split}
\end{equation}
from which we obtain
\begin{equation}
\begin{split}
\sigma_{j, j_3}(\theta)^2 = g_{j, j_3}(\theta) h_{j, j_3}(\theta) &= \frac{B_{-\frac{\pi}{h} (j-j_3)} (\theta) }{\tilde{B}_{-\frac{\pi}{h} (j-j_3)} (\theta)} \, \frac{B_{-\frac{\pi}{h} (h-j-j_3)}(\theta) \tilde{B}_{-\frac{\pi}{h} (h-j-j_3)}(\theta)}{    B_{-\frac{\pi}{h} (h-j+j_3)} (\theta) \tilde{B}_{-\frac{\pi}{h} (h-j+j_3)} (\theta)       }  
\, \frac{\tilde{B}_{-\frac{\pi}{h} (j+j_3)} (\theta)}{B_{-\frac{\pi}{h} (j+j_3)} (\theta)} \\
&= \frac{R^2(\theta+\frac{i\pi}{h} (j+j_3))}{R^2(\theta -\frac{i\pi}{h} (j-j_3))} \, \frac{R^2(\theta-\frac{i\pi}{h} (j+j_3)}{    R^2(\theta+\frac{i \pi}{h} (j-j_3)) }   
\end{split}
\end{equation}
and
\begin{equation}
\begin{split}
\sigma_{h-j, j_3}(\theta)^2 = \frac{g_{j, j_3}(\theta)} {h_{j, j_3}(\theta)} &= \frac{B_{-\frac{\pi}{h} (j-j_3)} (\theta) \tilde{B}_{-\frac{\pi}{h} (j-j_3)} (\theta) }{\tilde{B}_{-\frac{\pi}{h} (j+j_3)} (\theta) B_{-\frac{\pi}{h} (j+j_3)} (\theta)} \, \frac{B_{-\frac{\pi}{h} (h-j-j_3)}(\theta) \tilde{B}_{-\frac{\pi}{h} (h-j+j_3)} (\theta)    }{ \tilde{B}_{-\frac{\pi}{h} (h-j-j_3)}(\theta)   B_{-\frac{\pi}{h} (h-j+j_3)} (\theta) }   \\
&= \frac{R^2(\theta-\frac{i\pi}{h} (j-j_3) + i\pi)}{R^2(\theta -\frac{i\pi}{h} (j+j_3) + i \pi) } \, \frac{R^2(\theta-\frac{i \pi}{h} (h-j+j_3))}{    R^2(\theta-\frac{i \pi}{h} (h-j-j_3)) } \\
&= \frac{R^2(\theta+\frac{i\pi}{h} (h-j+j_3))}{R^2(\theta +\frac{i\pi}{h} (h-j-j_3) ) } \, \frac{R^2(\theta-\frac{i \pi}{h} (h-j+j_3))}{    R^2(\theta-\frac{i \pi}{h} (h-j-j_3)) }  \,.
\end{split}
\end{equation}
From the expressions above, we read
\begin{equation}
\begin{split}
\sigma_{j, j_3}(\theta)&=\frac{R(\theta+\frac{i\pi}{h} (j+j_3))}{R(\theta -\frac{i\pi}{h} (j-j_3))} \, \frac{R(\theta-\frac{i\pi}{h} (j+j_3)}{    R(\theta+\frac{i \pi}{h} (j-j_3)) } \,, \\
\sigma_{h-j, j_3}(\theta)&= \frac{R(\theta+\frac{i\pi}{h} (h-j+j_3))}{R(\theta +\frac{i\pi}{h} (h-j-j_3) ) } \, \frac{R(\theta-\frac{i \pi}{h} (h-j+j_3))}{    R(\theta-\frac{i \pi}{h} (h-j-j_3)) } \,.
\end{split}
\end{equation}
The two functions above are equivalent since $j$ can take any value in $\{1, \dots, h-1\}$, and correspond to the unique minimal solution to the crossing equation.
\end{solution}

As we have shown previously, for any pair of indices $j_1$ and $j_2$ such that $j_1+j_2<h$ one should expect a bound state of type~\eqref{eq:Davide_def_bound_state_FI}. This bound state should manifest itself with a simple pole for the scattering
\begin{equation}
\phi_{j_1}(\theta_1) + \phi_{j_2}(\theta_2) \to \phi_{j_2}(\theta_2) + \phi_{j_1}(\theta_1) \,.
\end{equation}
These simple poles, for any copies of representations $j_1$ and $j_2$, must be introduced into the dressing factor through a `CDD' factor $\Phi_{j_1, j_2}(\theta)$; the complete solution for the dressing factor is then given by
\begin{equation}
\label{eq:Davide_dressing_solution}
\sigma_{j_1, j_2}(\theta)= \Phi_{j_1, j_2}(\theta) \, \sigma^{\text{min}}_{j_1, j_2}(\theta) \,.
\end{equation}
The `CDD' phase must satisfies trivial crossing equation\footnote{Strictly speaking, a CDD factor satisfies homogeneous crossing equations of type
$$
\Phi(\theta) \Phi(\theta+i \pi) = 1 \,.
$$
The phase $\Phi_{j , j_3}(\theta)$ we are searching for is then not a CDD. It is instead half CDD, in the sense that $\Phi_{j , j_3}(\theta) \Phi_{h-j , j_3}(\theta)$ is a CDD factor.}
\begin{equation}
\label{eq:Davide_crossingFI_CDD}
   \Phi_{j , j_3}(\theta) \Phi_{h-j , j_3}(\theta+i \pi) = 1 
\end{equation}
and
takes into account poles due to the propagation of bound states. According to the bound state structure previously discussed one finds the following solution for $\Phi_{j_1 j_2}$
\begin{equation}
\label{eq:Davode_CDD_proposal}
\Phi_{j_1 j_2}(\theta)= (j_1+j_2)_\theta \, (j_1+j_2 -2)^2_\theta \, \dots (|j_1 - j_2|+2)_\theta^2 \, (|j_1-j_2|)_\theta \,,
\end{equation}
where the building blocks $(x)_\theta$ were previously defined in~\eqref{eq:Davide_minimal_building}.
The only difference is that here we should take $h=r+1$ instead of $h=30$, as in the $E_8$ model. The complete S-matrix is then given by
\begin{equation}
\label{eq:Davide_complete_FI_Smat}
\mathbf{\widehat{S}}_{j_1 j_2}(\theta)= \Phi_{j_1 j_2}(\theta) \, \sigma^{\text{min}}_{j_1 j_2} (\theta)
\begin{pmatrix}
A_{j_1, j_2}(\theta) & 0 & 0 & 0\\
0 & C_{j_1, j_2}(\theta) & D_{j_1, j_2}(\theta) & 0\\
0 & B_{j_1, j_2}(\theta) & E_{j_1, j_2}(\theta) & 0\\
0 & 0 & 0 & F_{j_1, j_2}(\theta)
\end{pmatrix} \ .
\end{equation}

\begin{exercise}
Show that the phase~\eqref{eq:Davode_CDD_proposal} satisfies the crossing equations~\eqref{eq:Davide_crossingFI_CDD}.
\end{exercise}
\begin{solution}
The building blocks satisfy simple crossing equations of the form
\begin{equation}
(x)_{\theta} (h-x)_{\theta+i \pi}=-1 \,.
\end{equation}
To show that~\eqref{eq:Davode_CDD_proposal} is a solution of~\eqref{eq:Davide_crossingFI_CDD} is enough to show that any time a building block $(x)_\theta$ is present in $\Phi_{j, j_3}(\theta)$ then $(h-x)_\theta$ is present in $\Phi_{h-j, j_3}(\theta)$. Since the building blocks always appear in even numbers in the $\Phi$ functions, then this fact is sufficient to prove~\eqref{eq:Davide_crossingFI_CDD} with the correct sign.
The function $\Phi_{j_1, j_2}(\theta)$ clearly satisfies parity
$$
\Phi_{j_1, j_2}(\theta)=\Phi_{j_2, j_1} (\theta) \,.
$$
We can then assume $j_1 \ge j_2$ and write
\begin{equation}
\label{eq:Davide_ex_phij1j2}
\Phi_{j_1, j_2}(\theta)= (j_1+j_2)_\theta \, (j_1+j_2 -2)^2_\theta \, \dots (j_1 - j_2+2)_\theta^2 \, (j_1-j_2)_\theta \,.
\end{equation}
Replacing $j_1 \to h-j_1$ we get
\begin{equation}
\label{eq:Davide_ex_phihmj1j2}
\Phi_{h-j_1, j_2}(\theta)= (h-(j_1-j_2) )_\theta \, (h-(j_1-j_2 +2) )^2_\theta \, \dots (h-(j_1 + j_2-2) )_\theta^2 \, (h-(j_1+j_2) )_\theta \,,
\end{equation}
From the two expressions above it is clear that any time $(x)_\theta$ is contained in~\eqref{eq:Davide_ex_phij1j2} then $(h-x)_\theta$ is contained in~\eqref{eq:Davide_ex_phihmj1j2}. The crossing equation~\eqref{eq:Davide_crossingFI_CDD} is then solved by the functions $\Phi_{j_1, j_2}$.
\end{solution}

\begin{exercise}
Show that the minimal dressing phase satisfies fusion. Based on this
introduce a simple pole in the S-matrix for the scattering of the lightest particle
$$
\Phi_{11}(\theta)=\frac{\sinh \left( \frac{\theta}{2} + \frac{i \pi}{h} \right)}{\sinh \left( \frac{\theta}{2} - \frac{i \pi}{h} \right)}
$$
and derive formula~\eqref{eq:Davode_CDD_proposal} by fusion.
\end{exercise}

\begin{solution}
We already checked that the matrix part of the S-matrix satisfies good fusion properties (see Exercise~\ref{ex:fusion-matrix}). Now we check that the same fusion relations are also satisfied by the dressing factor.
From the minimal dressing factor~\eqref{eq:Davide_minimal_sigma} we obtain that
\begin{equation}
\begin{split}
&\sigma^{\text{min}}_{j_1, j_3}(\theta-\frac{i \pi}{h} j_2) \sigma^{\text{min}}_{j_2, j_3}(\theta+\frac{i \pi}{h} j_1)= \frac{ R\left(\theta-\frac{i\pi(j_1+j_3)}{h} - \frac{i \pi}{h} j_2\right) \, \cancel{R\left(\theta+\frac{i\pi(j_1+j_3)}{h} - \frac{i \pi}{h} j_2 \right)} }{R\left(\theta-\frac{i\pi(j_1-j_3)}{h} - \frac{i \pi}{h} j_2 \right) \, \cancel{R\left(\theta+\frac{i\pi(j_1-j_3)}{h} - \frac{i \pi}{h} j_2\right) } }\\
& \times \, \frac{\cancel{R\left(\theta-\frac{i\pi(j_2+j_3)}{h} + \frac{i \pi}{h} j_1\right) }\,R\left(\theta+\frac{i\pi(j_2+j_3)}{h} + \frac{i \pi}{h} j_1 \right)}{\cancel{R\left(\theta-\frac{i\pi(j_2-j_3)}{h} + \frac{i \pi}{h} j_1 \right)} \,R\left(\theta+\frac{i\pi(j_2-j_3)}{h} + \frac{i \pi}{h} j_1\right)}\\
&=\frac{ R\left(\theta-\frac{i\pi(j_1+j_2+j_3)}{h}\right)  }{R\left(\theta-\frac{i\pi(j_1+j_2-j_3)}{h}  \right)  }  \, \frac{R\left(\theta+\frac{i\pi(j_1+j_2+j_3)}{h}  \right)}{R\left(\theta+\frac{i\pi(j_1+j_2-j_3)}{h} \right)} = \sigma^{\text{min}}_{j_1+j_2, j_3}(\theta) \,.
\end{split}
\end{equation}
The minimal dressing factor then fuses well by itself.
The `CDD' part of the dressing factor is obtained by introducing a pole in the $A_{j_1 j_2}$ element of the S-matrix, where for $j_1=j_2=1$ we expect the bound state~\eqref{eq:Davide_def_bound_state_FI} to propagate.
We introduce this pole by the function
$$
\Phi_{11}(\theta)=\frac{\sinh \left( \frac{\theta}{2} + \frac{i \pi}{h} \right)}{\sinh \left( \frac{\theta}{2} - \frac{i \pi}{h} \right)} = (2)_\theta (0)_\theta\,.
$$
Applying fusion, we obtain
\begin{equation}
\Phi_{12}(\theta)=\Phi_{11}(\theta+\frac{i \pi}{h}) \Phi_{11}(\theta-\frac{i \pi}{h})= \frac{\sinh \left( \frac{\theta}{2} +\frac{3 i \pi}{2h} \right) \sinh \left( \frac{\theta}{2} +\frac{i \pi}{2h} \right)}{\sinh \left( \frac{\theta}{2} -\frac{3 i \pi}{2h} \right) \sinh \left( \frac{\theta}{2} -\frac{i \pi}{2h} \right)} = (3)_\theta (1)_\theta \,,
\end{equation} 
\begin{equation}
\begin{split}
\Phi_{13}(\theta)&=\Phi_{11}(\theta+\frac{2i \pi}{h}) \Phi_{11}(\theta) \Phi_{11}(\theta-\frac{2i \pi}{h})\\
&= 
\frac{\sinh \left( \frac{\theta}{2} + \frac{2 i \pi}{h} \right)}{\sinh \left( \frac{\theta}{2} \right)} \, \frac{\sinh \left( \frac{\theta}{2} + \frac{i \pi}{h} \right)}{\sinh \left( \frac{\theta}{2} - \frac{i \pi}{h} \right)} \,
\frac{\sinh \left( \frac{\theta}{2} \right)}{\sinh \left( \frac{\theta}{2} - \frac{2i \pi}{h} \right)}=(4)_\theta (2)_\theta \,,
\end{split}
\end{equation}
and so on for all the other values of $j_1$ and $j_2$.
Iterating this procedure, one ends up with formula~\eqref{eq:Davode_CDD_proposal}.

\end{solution}

\begin{exercise}
Does the S-matrix~\eqref{eq:Davide_complete_FI_Smat} satisfy the standard crossing equations~\eqref{eq:Davide_literature_crossing}? Can you find a change of basis where these equations are satisfied?
Write the singlet in the new basis.
\end{exercise}

\begin{solution}

From the way in which the singlet was constructed, it is clear that up to eventual phases particles and anti-particles are associated as follows
\begin{equation}
\label{eq:Davide_particle_antiparticle_at1}
\phi_j(\theta) \leftrightarrow \varphi_{h-j}(\theta) \,.
\end{equation}
This means that $\phi_j$ is the anti-particle of $\varphi_{h-j}$ and vice-versa, with $j=1, \, 2, \, \dots, \, h-1$.
Comparing the ZF algebra~\eqref{eq:Davide_ZF_algebra_FI_model} with the one written in~\eqref{eq:Davide_changing_basis_2to2dif} we identify the different S-matrix elements as follows
\begin{equation}
\begin{split}
&S^{\phi_{j_1} \phi_{j_2}}_{\phi_{j_1} \phi_{j_2}}(\theta) =\sigma_{j_1, j_2}(\theta) A_{j_1,j_2}(\theta)\,, \qquad S^{\phi_{j_1} \varphi_{j_2}}_{\phi_{j_1} \varphi_{j_2}}(\theta) =\sigma_{j_1, j_2}(\theta) B_{j_1,j_2}(\theta)\,,\\
&S^{\varphi_{j_1} \phi_{j_2}}_{\phi_{j_1} \varphi_{j_2}}(\theta) =\sigma_{j_1, j_2}(\theta) C_{j_1,j_2}(\theta)\,, \qquad S^{\varphi_{j_1} \phi_{j_2}}_{\varphi_{j_1} \phi_{j_2}}(\theta) =\sigma_{j_1, j_2}(\theta) D_{j_1,j_2}(\theta) \,,\\
&S^{\phi_{j_1} \varphi_{j_2}}_{\varphi_{j_1} \phi_{j_2}}(\theta) =\sigma_{j_1, j_2}(\theta) E_{j_1,j_2}(\theta) \,, \qquad S^{\varphi_{j_1} \varphi_{j_2}}_{\varphi_{j_1} \varphi_{j_2}}(\theta) =\sigma_{j_1, j_2}(\theta) F_{j_1,j_2}(\theta) \,.
\end{split}
\end{equation}
Then the crossing equations~\eqref{eq:Davide_literature_crossing} correspond to require
\begin{multline}
\label{eq:Davide_ex_standard_crossing1}
    S^{\phi_{j_1} \phi_{j_2}}_{\phi_{j_1} \phi_{j_2}}(\theta)=S^{\varphi_{h-j_2} \phi_{j_1}}_{\varphi_{h-j_2} \phi_{j_1}}(i \pi-\theta) \\
    \implies \sigma_{j_1, j_2}(\theta) A_{j_1 j_2}(\theta)=\sigma_{h-j_2, j_1}(i \pi - \theta) D_{h-j_2, j_1}(i \pi-\theta) \,,
\end{multline}
\begin{multline}
\label{eq:Davide_ex_standard_crossing2}
    S^{\phi_{j_1} \varphi_{j_2}}_{\phi_{j_1} \varphi_{j_2}}(\theta)=S^{\phi_{h-j_2} \phi_{j_1}}_{\phi_{h-j_2} \phi_{j_1}}(i \pi-\theta) \\
    \implies \sigma_{j_1, j_2}(\theta) B_{j_1 j_2}(\theta)=\sigma_{h-j_2, j_1}(i \pi - \theta) A_{h-j_2, j_1}(i \pi-\theta) \,,
\end{multline}
\begin{multline}
\label{eq:Davide_ex_standard_crossing3}
    S^{\varphi_{j_1} \phi_{j_2}}_{\phi_{j_1} \varphi_{j_2}}(\theta)=S^{\phi_{h-j_2} \varphi_{j_1}}_{\varphi_{h-j_2} \phi_{j_1}}(i \pi-\theta) \\
    \implies \sigma_{j_1, j_2}(\theta) C_{j_1 j_2}(\theta)=\sigma_{h-j_2, j_1}(i \pi - \theta) E_{h-j_2, j_1}(i \pi-\theta) \,,
\end{multline}
\begin{multline}
\label{eq:Davide_ex_standard_crossing4}
    S^{\varphi_{j_1} \phi_{j_2}}_{\varphi_{j_1} \phi_{j_2}}(\theta)=S^{\varphi_{h-j_2} \varphi_{j_1}}_{\varphi_{h-j_2} \varphi_{j_1}}(i \pi-\theta) \\
    \implies \sigma_{j_1, j_2}(\theta) D_{j_1 j_2}(\theta)=\sigma_{h-j_2, j_1}(i \pi - \theta) F_{h-j_2, j_1}(i \pi-\theta) \,,
\end{multline}
\begin{multline}
\label{eq:Davide_ex_standard_crossing5}
    S^{\phi_{j_1} \varphi_{j_2}}_{\varphi_{j_1} \phi_{j_2}}(\theta)=S^{\varphi_{h-j_2} \phi_{j_1}}_{\phi_{h-j_2} \varphi_{j_1}}(i \pi-\theta) \\
    \implies \sigma_{j_1, j_2}(\theta) E_{j_1 j_2}(\theta)=\sigma_{h-j_2, j_1}(i \pi - \theta) C_{h-j_2, j_1}(i \pi-\theta) \,,
\end{multline}
\begin{multline}
\label{eq:Davide_ex_standard_crossing6}
    S^{\varphi_{j_1} \varphi_{j_2}}_{\varphi_{j_1} \varphi_{j_2}}(\theta)=S^{\phi_{h-j_2} \varphi_{j_1}}_{\phi_{h-j_2} \varphi_{j_1}}(i \pi-\theta) \\
    \implies \sigma_{j_1, j_2}(\theta) F_{j_1 j_2}(\theta)=\sigma_{h-j_2, j_1}(i \pi - \theta) B_{h-j_2, j_1}(i \pi-\theta) \,.
\end{multline}
One can easily show numerically that equations~\eqref{eq:Davide_ex_standard_crossing1}, \eqref{eq:Davide_ex_standard_crossing2}, \eqref{eq:Davide_ex_standard_crossing4}, \eqref{eq:Davide_ex_standard_crossing6} are solved by our solution for the dressing factor.
It turns out that equations~\eqref{eq:Davide_ex_standard_crossing3} and~\eqref{eq:Davide_ex_standard_crossing5} are not satisfied. Instead, with the current solution, it holds that
\begin{equation}
\label{eq:Davide_ex_strange_crossing}
\frac{\sigma_{j_1 , j_2}(\theta)}{\sigma_{h-j_2 , j_1}(i \pi - \theta)}=e^{+ \frac{i \pi}{2h}(h - 2 j_2)} \frac{E_{h-j_2, j_1}(i \pi - \theta)}{C_{j_1, j_2}(\theta)} = e^{- \frac{i \pi}{2h}(h - 2 j_2)} \frac{C_{h-j_2, j_1}(i \pi - \theta)}{E_{j_1, j_2}(\theta)} \,,
\end{equation}
and the standard crossing equations are violated by the presence of the phases $e^{\pm \frac{i \pi}{2h}(h - 2 j_2)}$.
This happens because the identification of particles and anti-particles in~\eqref{eq:Davide_particle_antiparticle_at1} is incorrect. One should instead identify the anti-particle of $\phi_j$ to be $$
\tilde{\varphi}_j= e^{\frac{i \pi}{2 h} j} \varphi_j \,.
$$
Writing the ZF algebra in the basis $(\phi_j, \tilde{\varphi}_j)$ we obtain
\begin{equation}
\begin{split}
    &\phi_{j_1}(\theta_1) \phi_{j_2}(\theta_2)=\sigma_{j_1, j_2}(\theta) A_{j_1,j_2}(\theta)\, \phi_{j_2}(\theta_2) \phi_{j_1}(\theta_1) \, , \\
    &\phi_{j_1}(\theta_1) \tilde{\varphi}_{j_2}(\theta_2)=\sigma_{j_1, j_2}(\theta) \left(B_{j_1,j_2}(\theta)\, \tilde{\varphi}_{j_2}(\theta_2) \phi_{j_1}(\theta_1) + \tilde{C}_{j_1,j_2}(\theta)\, \phi_{j_2}(\theta_2) \tilde{\varphi}_{j_1}(\theta_1) \right)\, ,\\
    &\tilde{\varphi}_{j_1}(\theta_1) \phi_{j_2}(\theta_2)=\sigma_{j_1, j_2}(\theta) \left(D_{j_1,j_2}(\theta)\, \phi_{j_2}(\theta_2) \tilde{\varphi}_{j_1}(\theta_1) + \tilde{E}_{j_1,j_2}(\theta)\, \tilde{\varphi}_{j_2}(\theta_2) \phi_{j_1}(\theta_1) \right) \, ,\\
    &\tilde{\varphi}_{j_1}(\theta_1) \tilde{\varphi}_{j_2}(\theta_2)=\sigma_{j_1, j_2}(\theta) \, F_{j_1,j_2}(\theta)\, \tilde{\varphi}_{j_2}(\theta_2) \tilde{\varphi}_{j_1}(\theta_1) \, ,
\end{split}
\end{equation}
where the reflection elements of the S-matrix get modified
\begin{equation}
\tilde{C}_{j_1 j_2}(\theta)=C_{j_1 j_2}(\theta) e^{-\frac{i \pi}{2h} (j_1-j_2)} \,, \qquad \tilde{E}_{j_1 j_2}(\theta)=E_{j_1 j_2}(\theta) e^{+\frac{i \pi}{2h} (j_1-j_2)}  \,.
\end{equation}
In the new basis, the crossing equation~\eqref{eq:Davide_ex_strange_crossing} takes the form
\begin{equation}
\frac{\sigma_{j_1 , j_2}(\theta)}{\sigma_{h-j_2 , j_1}(i \pi - \theta)}= \frac{\tilde{E}_{h-j_2, j_1}(i \pi - \theta)}{\tilde{C}_{j_1, j_2}(\theta)} =  \frac{\tilde{C}_{h-j_2, j_1}(i \pi - \theta)}{\tilde{E}_{j_1, j_2}(\theta)} \,,
\end{equation}
and the singlet~\eqref{eq:Davide_single_FImodel} is a completely symmetric combination of particles and anti-particles
\begin{equation}
    \Omega_j (\delta) = -i e^{\frac{i \pi}{2 h} j} \left(\phi_j(\delta) \tilde{\varphi}_{h-j}(\delta+i\pi)  + \tilde{\varphi}_j(\delta) \phi_{h-j}(\delta+i\pi) \right).
\end{equation}
The overall normalization of the singlet is irrelevant for the crossing equation and can be adjusted.

In the main text of these notes we worked in a basis with a strange relation between particles and anti-particles.
Namely we worked in the basis $(\phi_j, \varphi_j)$, while the states connected by charge conjugation 
are $\phi_j$ and $e^{\frac{i \pi}{2 h}} \varphi_j$. The basis $(\phi_j, e^{\frac{i \pi}{2 h}} \varphi_j)$ is then preferable since it makes crossing more manifest and the S-matrix real analytic.
Despite this fact, there is nothing wrong to work in the basis $(\phi_j, \varphi_j)$, and one could proceed in the derivation of the Thermodynamic Bethe Ansatz starting with the basis $(\phi_j, \varphi_j)$. Care is needed when implementing crossing symmetry by defining a suitable singlet state, which in the basis $(\phi_j, \varphi_j)$ is not symmetric.
\end{solution}

\begin{exercise}
The function $R(z)$ has poles and zeros in the complex plane at
\begin{equation}
\text{poles:} \ z=-2 \pi i n \  \,, \qquad \text{zeros:} \ z=+2 \pi i n \,, \qquad n=1, 2, \dots \,,
\end{equation}
where the $n$-th zero or pole has order~$n$.
Using this fact, show that $\sigma^{\text{min}}_{j_1 j_2}(\theta)$ is free of singularity on the physical strip $0<\text{Im}(\theta)<\pi$ for all values $j_1$ and $j_2 \in \{1, \dots, r\}$. 
What happens if $j_1+j_2>h$ and what is the consequence on the closure of the bootstrap on a finite number of representations?
\end{exercise}

\begin{solution}

We recall the minimal solution for the dressing factor
\begin{equation}
\sigma^{\text{min}}_{j_1 j_2}(\theta) =  \frac{R\left(\theta-\frac{i\pi(j_1+j_2)}{h}\right)\,R\left(\theta+\frac{i\pi(j_1+j_2)}{h}\right)}{R\left(\theta-\frac{i\pi(j_1-j_2)}{h}\right) \,R\left(\theta+\frac{i\pi(j_1-j_2)}{h}\right)} \,.
\end{equation}
Poles and zeros of the function 
$R\left(\theta-\frac{i\pi(j_1+j_2)}{h}\right)$ are located at
$$
\theta= \frac{i \pi}{h} (j_1+j_2) \mp 2 \pi i n \,, \qquad n=1, \,2, \, \dots \,,
$$ 
where the upper sign is for the poles and the lower sign is for the zeros. It is clear that both poles and zeros are outside the physical strip $(0,i\pi)$ for all values of $j_1$ and $j_2\in \{1, \dots, h-1\}$. The same consideration applies to the functions $R\left(\theta+\frac{i\pi(j_1-j_2)}{h}\right)$ and $R\left(\theta-\frac{i\pi(j_1-j_2)}{h}\right)$.

The function $R\left(\theta+\frac{i\pi(j_1+j_2)}{h}\right)$ has the following poles and zeros
$$
\theta= -\frac{i \pi}{h} (j_1+j_2) \mp 2 \pi i n \,, \qquad n=1, \,2, \, \dots \,,
$$ 
with the same sign convention as before. Poles are always outside the physical strip. We can then conclude that the minimal dressing factor is always free of singularities on the physical strip.
However, for $j_1+j_2>h$ the zero
\begin{equation}
\label{eq:Davide_ex_zero_smin}
\theta=-\frac{i \pi}{h} (j_1+j_2) + 2 \pi i = \frac{i \pi}{h} (2h-j_1-j_2)
\end{equation}
is inside the physical strip $(0, i \pi)$. This zero plays an important role for fusion, as we will see in one moment.
To understand the meaning of this zero on the bootstrap we need to study the behaviour of the remaining part of the S-matrix around this zero.
First of all, let us check the CDD factor.
Using that
\begin{equation}
\label{eq:Davide_ex_inverse_minimalbb}
(h-x)_\theta \cdot (h+x)_\theta=1 \, ,
\end{equation}
then, for $j_1+j_2=2h-n$ with $n$ odd in $\{1,\, \dots, \, h-1\}$, we obtain
\begin{equation}
\label{eq:Davide_cancellation_bb}
\begin{split}
\Phi_{j_1,j_2} (\theta)&=(2h-n)_{\theta} \ (2h-n-2)^2_{\theta} \dots (h+3)^2_{\theta} \ \cancel{(h+1)^2_{\theta}} \cancel{(h-1)^2_{\theta}} \ (h-3)^2_{\theta} \dots (n+2)^2_{\theta} \ (n)^2_{\theta}\\
&\times (n-2)^2_{\theta} \dots (|j_1-j_2|+2)^2_{\theta} \ (|j_1-j_2|)_{\theta}\\
&=(2h-n)_{\theta} \ (2h-n-2)^2_{\theta} \dots (h+5)^2_{\theta} \ \cancel{(h+3)^2_{\theta}}\cancel{(h-3)^2_{\theta}} \ (h-5)^2_{\theta} \dots (n+2)^2_{\theta} \ (n)^2_{\theta}\\
&\times (n-2)^2_{\theta} \dots (|j_1-j_2|+2)^2_{\theta} \ (|j_1-j_2|)_{\theta}= \dots\\
&=(2h-n)_{\theta} \ \cancel{(2h-n-2)^2_{\theta}} \cancel{(n+2)^2_{\theta}} \ (n)^2_{\theta} \ (n-2)^2_{\theta} \dots (|j_1-j_2|+2)^2_{\theta} \ (|j_1-j_2|)_{\theta}=\\
&=(n)_{\theta} \ (n-2)^2_{\theta} \dots (|j_1-j_2|+2)^2_{\theta} \  (|j_1-j_2|)_{\theta}
\end{split}
\end{equation}
For $n$ even the same argument applies with the only exception that the term $(h)^2=1$ cancels with itself.
By assumption, $n=2h - j_1 - j_2$; therefore the last row in~\eqref{eq:Davide_cancellation_bb} can be written as
\begin{equation}
\label{eq:Davide_simplified_CDDex}
\Phi_{j_1,j_2} (\theta)=(2h-j_1 - j_2)_{\theta} \ (2h-j_1 - j_2-2)^2_{\theta} \dots (|j_1-j_2|+2)^2_{\theta} \ (|j_1-j_2|)_{\theta} \,.
\end{equation}
We see that $\Phi_{j_1, j_2}$ has a pole at $\frac{i \pi}{h} (2h -j_1 - j_2)$, due to the building block
$(2h -j_1 - j_2)_\theta$. 
The complete dressing factor 
$$
\sigma_{j_1 j_2}(\theta)= \Phi_{j_1 j_2}(\theta) \sigma^{\text{min}}_{j_1 j_2}(\theta)
$$
is regular at $\theta=\frac{i \pi}{h}(2h-j_1-j_2)$, which is neither a pole nor a zero. Since the S-matrix element $A_{j_1 j_2}=1$ now there is no singularity associated to the scattering
$$
\phi_{j_1}(\theta_1) + \phi_{j_2}(\theta_2) \to \phi_{j_2}(\theta_2) + \phi_{j_1}(\theta_1) \,,
$$
and~\eqref{eq:Davide_def_bound_state_FI} cannot be a bound state for $j_1+j_2>h$. On the opposite the element
\begin{equation}
F_{j_1,j_2}(\theta)=- \frac{\sinh \Bigl(\frac{\theta}{2} - \frac{i \pi}{2 h} (j_1+j_2) \Bigr)}{\sinh \Bigl(\frac{\theta}{2} + \frac{i \pi}{2 h} (j_1+j_2) \Bigr)}
\end{equation}
has a singularity at $\theta=\frac{i \pi}{h} (2h - j_1 - j_2)$. Then we expect a bound state propagating in the process
$$
\varphi_{j_1}(\theta_1) + \varphi_{j_2}(\theta_2) \to \varphi_{j_2}(\theta_2) + \varphi_{j_1}(\theta_1) \,.
$$
One can show that the bound state obtained by the fusion of these representations is 
\begin{equation}
\label{eq:Davide_ex_new_boundstate}
\begin{split}
&\phi_{j_1+j_2-h}(\theta_b) = -i e^{\frac{i \pi}{2h} j_1} \chi_{j_2, j_1}\phi_{j_2}(\theta_2) \varphi_{j_1}(\theta_1) -i e^{\frac{i \pi}{2h} j_2} \chi_{j_1, j_2}  \varphi_{j_2}(\theta_2) \phi_{j_1}(\theta_1) \,, \\ 
&\varphi_{j_1+j_2-h}(\theta_b) = \varphi_{j_2}(\theta_2) \varphi_{j_1}(\theta_1) 
\end{split}
\end{equation}
where we used the function $\chi$ defined in~\eqref{eq:Davide_chi_def}.
The rapidities of the constituent particles are given by
\begin{equation}
\theta_1=\theta_b + \frac{i \pi}{h} (h-j_2)\,, \qquad  \theta_2=\theta_b - \frac{i \pi}{h} (h-j_1)
\end{equation}
so that $\theta_{12}$ is evaluated at the pole. By acting with the supercharges, one can show that the state~\eqref{eq:Davide_ex_new_boundstate} satisfies the relations~\eqref{eq:Davide_sing_part_short} with coefficients $a_{j_1+j_2-h}(\theta_b)$,  $b_{j_1+j_2-h}(\theta_b)$, $\dots$ provided in~\eqref{eq:Davide_a_b_solutions}.

It is possible to show that the bound state~\eqref{eq:Davide_ex_new_boundstate} is compatible with the S-matrix. In particular using the complete S-matrix~\eqref{eq:Davide_complete_FI_Smat} it holds that
\begin{equation}
\begin{split}
&\mathbf{\widehat{S}}_{j_1+j_2 - h , j_3}(\theta_{b3}) \phi_{j_1+j_2-h}(\theta_b) \phi_{j_3}(\theta_3)=\\
&\left( \mathbf{\widehat{S}}_{j_2 , j_3}(\theta_{b3} - \frac{i \pi}{h} (h- j_1)) \otimes 1 \right) \, \left(1 \otimes \mathbf{\widehat{S}}_{j_1 , j_3}(\theta_{b3} + \frac{i \pi}{h} (h- j_2)) \right) \, \phi_{j_1+j_2-h}(\theta_b) \phi_{j_3}(\theta_3) \,,
\end{split}
\end{equation}
where on the RHS one needs to write the bound state as the linear combination~\eqref{eq:Davide_ex_new_boundstate} and on the LHS one uses the S-matrix~\eqref{eq:Davide_complete_FI_Smat} and $\phi_{j_1+j_2-h}(\theta_b)$ corresponds to the vector $(1,0)$ of the basis. The same logic applies to any other pair of scattered states:
$$
\phi_{j_1+j_2-h}(\theta_b) \varphi_{j_3}(\theta_3) \,, \quad \varphi_{j_1+j_2-h}(\theta_b) \phi_{j_3}(\theta_3) \,, \quad \varphi_{j_1+j_2-h}(\theta_b) \varphi_{j_3}(\theta_3)\,.
$$
A check of this fact can be found in the attached Mathematica notebook.
This is an important fact: for $j_1+j_2>h$ we stop generating new representations by fusion. Instead we start generating back representations already obtained. This is similar to the $E_8$ model, where the fusion closes with exactly eight particles (being $8$ the rank of the Lie algebra). In this case we obtain $r=h-1$ representations, since the underlying Lie algebra is $A_r$.

As a final remark we should stress that fusing two LWS $\varphi_{j_1}$ and $\varphi_{j_2}$, which are both fermionic, one should get a boson. Instead in~\eqref{eq:Davide_ex_new_boundstate} we obtain again a fermion. This may seem suspicious. Anyway to this end it plays an important role the fact that the new state has a quantum number which is not $j_1+j_2$, but $j_1+j_2-h$. The translation by $h$ is equivalent to a change of the particle statistic from bosonic to fermionic. This is clear from the action of the supercharges on double-particle states, as shown in~\eqref{eq:Davide_superch_action_2part}. From those equations we see that shifting $j_1 \to j_1 \pm h$ is equivalent to shift the fermionic sign $\Sigma \to -\Sigma$.

\end{solution}

\begin{exercise}
The $SU(N)$ chiral Gross-Neveu model exhibits a ZF algebra of type~\eqref{eq:Davide_changing_basis_2to2dif} with
\begin{equation}
S^{cd}_{ab}(\theta)= \frac{\Sigma_N(\theta)}{\theta- \frac{2 i \pi}{N}} \left(\theta \delta^c_{a} \delta^d_b - \frac{2 i \pi}{N} \delta^d_a \delta^c_b \right) \,.
\end{equation}
The indices $a$, $b$, $c$ and $d$ are in the fundamental representation of $SU(N)$. For $N=3$, show that setting $\Sigma_3(\theta)=1$ the S-matrix above satisfies unitarity, braiding unitarity and the YBE.
Then write down a singlet state, the associated crossing equation and solve the equation. Do you see a generalisation at arbitrary $N$?
\end{exercise}

\begin{solution}
The check of unitarity, braiding unitarity and YBE in the case $N=3$ can be found in the Mathematica file attached to these lecture notes.
The file also provides a solution to crossing for $N=3$.
We see here how to extend such a solution to the case of arbitrary $N$. In particular, one can set up a singlet state for generic $N$ by taking the completely antisymmetric representation with $N$ indices:
\begin{equation}
\Omega(\theta_1)= \sum^N_{a_1, \, \dots, \, a_N=1} \epsilon_{a_1, \, \dots, \, a_N} 
\, \zfa^\dagger_{a_1}(\theta_1) \zfa^\dagger_{a_2}(\theta_1+\frac{2 \pi i}{N}) \zfa^\dagger_{a_3}(\theta_1+\frac{4 \pi i}{N} ) \dots \zfa^\dagger_{a_N}(\theta_1+\frac{2 \pi i}{N} (N-1)) \,.
\end{equation}
The rapidities of the constituents have been chosen so that the total energy and momentum of the singlet vanish.
It is possible to show that the commutation relation between such a singlet-state with any element of the ZF algebra returns
\begin{equation}
\label{eq:Davide_ex_singletSUN_com}
\Omega(\theta_1) \zfa^\dagger_a(\theta_2) = \frac{\theta_{12} +2 i \pi \left( 1- \frac{1}{N}\right) }{\theta_{12}}\left( \prod^N_{j=1} \Sigma_{N}(\theta_{12}+\frac{2i \pi}{N} (j-1)) \right) \, \zfa^\dagger_a(\theta_2) \, \Omega(\theta_1) \,.
\end{equation}
At this point the requirement that the singlet trivially commutes with any element of the ZF algebra leads to the following crossing equation
\begin{equation}
\label{eq:Davide_ex_trivial_crossing_SUN}
 \prod^N_{j=1} \Sigma_{N}(\theta+\frac{2i \pi}{N} (j-1)) =   \frac{\theta}{\theta + 2 i \pi \bigl( 1- \frac{1}{N}\bigr)}\,.
\end{equation}
In the case of $N$ odd, a natural solution to this equation, with no poles in the physical strip and compatible both with unitarity and braiding unitarity, is~\cite{Koberle:1979ne,Berg:1977dp,Berg:1978zn,Abdalla:1979sa}
\begin{equation}
\label{eq:Davide_ex_sol_Sig_SUN}
\Sigma_{N}(\theta)= \frac{\Gamma \bigl( +\frac{i \theta}{2 \pi} \bigr)}{\Gamma \bigl( -\frac{i \theta}{2 \pi} \bigr)} \, \frac{\Gamma \bigl( \frac{N-1}{N} -\frac{i \theta}{2 \pi} \bigr)}{\Gamma \bigl( \frac{N-1}{N} + \frac{i \theta}{2 \pi} \bigr)} \,. 
\end{equation}
However it turns out that the function~\eqref{eq:Davide_ex_sol_Sig_SUN} does not solve~\eqref{eq:Davide_ex_trivial_crossing_SUN} for even $N$. Instead it satisfies
\begin{equation}
\prod^N_{j=1} \Sigma_{N}(\theta+\frac{2i \pi}{N} (j-1)) = (-1)^{N-1} \, \frac{\theta}{\theta + 2 i \pi \bigl( 1- \frac{1}{N}\bigr)} \,.
\end{equation}
It is quite difficult to modify~\eqref{eq:Davide_ex_sol_Sig_SUN} to make the crossing equation~\eqref{eq:Davide_ex_trivial_crossing_SUN} satisfied and at the same time preserving braiding unitarity. For $N=2$ a natural modification would be to multiply~\eqref{eq:Davide_ex_sol_Sig_SUN} by a $i$ factor, but this would spoil braiding unitarity.
Instead of searching to modify the solution, it is tempting to require a modification of the crossing equation in the way proposed at the end of section~\ref{sec:Davide_crossing}. To get the correct crossing equation of this model, one should not impose that the singlet must commute trivially with the other states. Instead, it should be imposed that the commutation of the singlet with any other element of the ZF algebra happens as in the free theory limit, where $\theta \to \infty$. Then the correct crossing equations are given by
\begin{equation}
\label{eq:Davide_ex_general_crossing_SUN}
\frac{\theta_{12} +2 i \pi \left( 1- \frac{1}{N}\right) }{\theta_{12}}\left( \prod^N_{j=1} \Sigma_{N}(\theta_{12}+\frac{2i \pi}{N} (j-1)) \right) =   \Sigma_{N}(\infty)^N \,,
\end{equation}
and is solved by~\eqref{eq:Davide_ex_sol_Sig_SUN} also for even values of $N$.
The reason for this modified equation is due to the fact that in the free-theory limit, creation and annihilation operators obey non-trivial exchange relations for this class of models. More detail on this topic can be found in~\cite{Frolov:2025ozz}. Let us just stress that any solution of the standard crossing equation~\eqref{eq:Davide_ex_trivial_crossing_SUN}
also solves~\eqref{eq:Davide_ex_general_crossing_SUN}, but the opposite is not true. Under this respect the generalised crossing equation~\eqref{eq:Davide_ex_general_crossing_SUN} enlarges the space of solutions.
\end{solution}

\subsection{Modified crossing and non-invertible symmetries}
\label{sec:Davide_mod_cr}

\begin{figure}
\begin{center}
\includegraphics[width=0.8\linewidth]{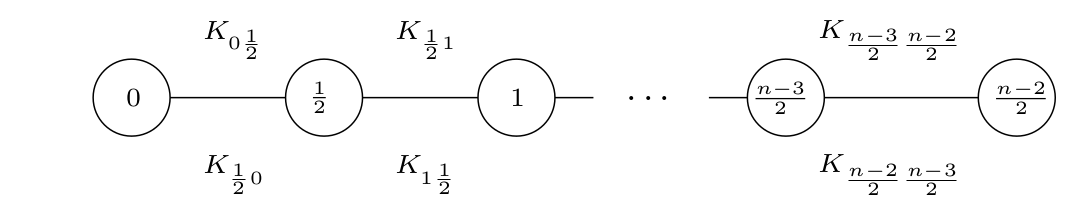}
\end{center}
\caption{Vacua and kink structure associated to $A_{n-1}$ minimal model deformed by $\phi_{(1,3)}$. We have $n-1$ vacua (one for each node) and $2n-4$ kinks interpolating between adjacent vacua (there are two kinks for each link).}
\label{fig:Davide_Anm1_Dynkin}
\end{figure}

In this section, we study the scattering of kinks for the class of $A_{n-1}$ minimal models (with $n=3,4, \dots$) deformed by their relevant operator $\phi_{(1,3)}$:
\begin{equation}
S = S_{A_{n-1}} + \lambda \int d^2 x \, \phi_{(1,3)}(x) \,.
\end{equation}
Depending on whether $\lambda$ is positive or negative, such a deformation induces different RG flows. 
For $n\geq 4$ and $\lambda>0$, we have a flow
between subsequent minimal models of the A-class. Namely, we flow from $A_{n-1}$ in the UV to $A_{n-2}$ in the IR. These flows are integrable, and to each point in the flow, we can associate a massless theory described by the S-matrix studied in~\cite{Zamolodchikov:1992zr}.
For $\lambda<0$ and all $n\geq3$, the perturbed $A_{n-1}$ theory is gapped and has $n-1$ vacua.
The particles correspond to kinks interpolating between subsequent vacua, as depicted in figure~\ref{fig:Davide_Anm1_Dynkin}.
We label these $n-1$ vacua by $0, \frac{1}{2}, \frac{2}{2} , \dots, \frac{n-3}{2}, \frac{n-2}{2}$.
The $n=3$ case is the Ising model. Here $\phi_{(1,3)}$ is the energy-density operator and $\lambda$ is proportional to $T-T_c$. The thermal perturbation generates a Majorana mass $m\propto\lambda$, so the theory is gapped for either sign of the coupling. For $\lambda>0$ ($T>T_c$), the system is in the disordered phase and has a unique vacuum. For $\lambda<0$ ($T<T_c$), it is in the ordered phase and has two degenerate vacua, with kinks interpolating between them. This is the simplest example of the vacuum and kink structure shown in figure~\ref{fig:Davide_Anm1_Dynkin} for the $\lambda<0$ branch.
The situation generalises to the entire class of these models, where the vacua and kink structure is schematised in figure~\ref{fig:Davide_Anm1_Dynkin}.

For the rest of this section we focus on the case of $A_3$ ($n=4$) and $\lambda<0$, which is the $\phi_{(1,3)}$ deformation of the Tricritical Ising Model. 
This theory has three vacua, which we label by $0$, $\frac{1}{2}$ and $1$.
The single-particle basis is given by relativistic kinks interpolating between adjacent vacua:
\begin{equation}
\label{eq:basis_single_kink_Davide}
\mathcal{B}_1 = \{ K_{0\frac{1}{2}} ,K_{\frac{1}{2} 1}, K_{\frac{1}{2} 0}, K_{1 \frac{1}{2}} \} \,.
\end{equation}
Unlike other theories studied in this section, in this case not all two-kink states are allowed. We construct the two-particle basis by taking the tensor product of one-particle states with the additional constraint that the two kinks have an interpolating vacuum between them.
For example the two particle state
\begin{equation}
K_{1 {\color{purple}\frac{1}{2}}} (\theta_1)\, K_{{\color{purple}\frac{1}{2}} 0} (\theta_2) \hspace{13mm} \text{(good state)}\,,
\end{equation}
is good, since the two kinks composing the state have the same interpolating vacuum $\frac{1}{2}$ (written in purple in the equation above).
The state
\begin{equation}
K_{1 {\color{purple}\frac{1}{2}}} (\theta_1)\, K_{{\color{purple}0} \frac{1}{2}} (\theta_2)=0 \qquad \text{(bad state)}\,,
\end{equation}
is instead not allowed, since there is no common vacuum interpolating between the two kinks. We assume these states to be zero. Among the $4 \times 4 = 16$ two-particle states obtained by taking the tensor product of $\mathcal{B}_1$ with itself, only the following $6$ states are allowed:
\begin{equation}
\mathcal{B}_2 = \{ K_{0\frac{1}{2}} K_{\frac{1}{2} 0}, \, K_{0\frac{1}{2}} K_{\frac{1}{2} 1} \, , K_{\frac{1}{2} 0} K_{0\frac{1}{2}} \, , K_{\frac{1}{2} 1} K_{1 \frac{1}{2}}, K_{1 \frac{1}{2}} K_{\frac{1}{2} 0},  K_{1 \frac{1}{2}} K_{\frac{1}{2} 1}  \} \,.
\end{equation}
They define the physical basis of two-particle states, and correspond to pairs of kinks with a common interpolating vacuum. It is usually said that models with this feature have a restricted Hilbert space.

\begin{figure}
\begin{center}
\includegraphics[width=0.5\linewidth]{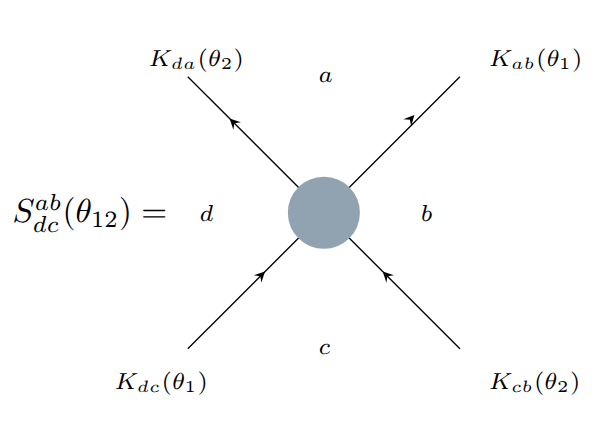}
\end{center}
\caption{S-matrix for the scattering $K_{dc}(\theta_1) + K_{cb}(\theta_2) \to K_{da}(\theta_2) + K_{ab}(\theta_1)$. The interpolating vacuum can change during the scattering but the topological external vacua $d$ and $b$ remain the same.}
\label{fig:Davide_KK_Scattering}
\end{figure}

\paragraph{Constrained scattering and S-matrix.}
The ZF algebra for the scattering of kinks in this theory is given by
\begin{equation}
\label{eq:ZF_Anm1_class}
    K_{dc}(\theta_1) K_{cb}(\theta_2) = \sum_{a} S^{ab}_{dc}(\theta_{12}) K_{da}(\theta_2) K_{ab}(\theta_1) \,.
\end{equation}
The space of two-particle states is subject to the topological constraint that the boundary vacua cannot change in the scattering. In the expression above the external vacua ($d$ and $b$) are the same in the incoming and outgoing states. The interpolating vacuum can instead get modified: notice that in the equation above an \textit{in} state, with interpolating vacuum $c$ between the colliding kinks, is written as a superposition of states with interpolating vacua $a$ in the \textit{out} basis.
The S-matrix elements for the change of basis can be pictorially represented as in figure~\ref{fig:Davide_KK_Scattering}.

Notice that we are using a different convention compared to the ZF algebras considered in the previous sections, since now the S-matrix carries the labels of the vacua, instead of the labels of the particles. Writing the ZF algebra explicitly for the $\phi_{(1,3)}$ deformation of $A_{3}$, we get
\begin{equation}
\begin{split}
K_{0 \frac{1}{2}}(\theta_1) K_{\frac{1}{2} 0} (\theta_2) &= S^{\frac{1}{2} 0}_{0 \frac{1}{2}} (\theta)K_{0 \frac{1}{2}}(\theta_2) K_{\frac{1}{2} 0} (\theta_1)\,,\\
K_{0 \frac{1}{2}}(\theta_1) K_{\frac{1}{2} 1} (\theta_2) &= S^{\frac{1}{2} 1}_{0 \frac{1}{2}} (\theta)K_{0 \frac{1}{2}}(\theta_2) K_{\frac{1}{2} 1} (\theta_1) \,,\\
K_{\frac{1}{2} 0}(\theta_1) K_{0 \frac{1}{2}} (\theta_2) &= S^{0 \frac{1}{2}}_{ \frac{1}{2} 0} (\theta)K_{\frac{1}{2} 0}(\theta_2) K_{0 \frac{1}{2}} (\theta_1) +S^{1 \frac{1}{2}}_{ \frac{1}{2} 0} (\theta) K_{\frac{1}{2} 1}(\theta_2) K_{1 \frac{1}{2}} (\theta_1) \,,\\
K_{\frac{1}{2} 1}(\theta_1) K_{1 \frac{1}{2}} (\theta_2) &= S^{0 \frac{1}{2}}_{ \frac{1}{2} 1} (\theta)K_{\frac{1}{2} 0}(\theta_2) K_{0 \frac{1}{2}} (\theta_1) +S^{1 \frac{1}{2}}_{ \frac{1}{2} 1} (\theta) K_{\frac{1}{2} 1}(\theta_2) K_{1 \frac{1}{2}} (\theta_1) \,,\\
K_{1 \frac{1}{2}}(\theta_1) K_{\frac{1}{2} 0} (\theta_2) &= S^{\frac{1}{2} 0}_{1 \frac{1}{2}} (\theta)K_{1 \frac{1}{2}}(\theta_2) K_{\frac{1}{2} 0} (\theta_1) \,,\\
K_{1 \frac{1}{2}}(\theta_1) K_{\frac{1}{2} 1} (\theta_2) &= S^{\frac{1}{2} 1}_{1 \frac{1}{2}} (\theta)K_{1 \frac{1}{2}}(\theta_2) K_{\frac{1}{2} 1} (\theta_1) \,.
\end{split}
\end{equation}
As usual, we defined $\theta \equiv \theta_1 - \theta_2$.

The matrix structure for these theories is known from~\cite{Bernard:1990cw,Zamolodchikov:1991vh,Fendley:1993xa} and turns out to be
\begin{equation}
\label{eq:A4defphe13_Smat}
S^{ab}_{dc}(\theta_{12}) = Z(\theta) \left(\sqrt{\frac{d_a d_c}{d_b d_d}} \sinh \frac{\theta}{4} \delta_{bd} + \sinh \frac{i \pi - \theta}{4} \delta_{ac} \right) \,,
\end{equation}
where $d_i$ ($i=a,b,c,d$) is the quantum dimension, defined by the expectation value of the closed loop associated to the line operator for the vacuum $i$. We remand the reader to the section of Lea Bottini for a deeper discussion on the topic. For the case under discussion is enough to say that
$$
d_0 = d_1 =1\,, \qquad d_{\frac{1}{2}} = \sqrt{2} \,.
$$
It was recently observed that the solution for the dressing factor $Z(\theta)$ originally conjectured in~\cite{Bernard:1990cw,Zamolodchikov:1991vh,Fendley:1993xa} was not compatible with the fact that the S-matrix should commute with the category algebra of non-invertible symmetries. In a pair of recent papers~\cite{Copetti:2024rqj,Copetti:2024dcz}, a new proposal for $Z(\theta)$ was advanced allowing for the S-matrix to commute with non-invertible symmetries. Such a new proposal involves a new notion of crossing equation, which requires to be suitable modified.
The standard crossing equations written in the old literature for this model correspond to 
\begin{equation}
S^{ab}_{dc}(\theta) = S^{bc}_{ad} (i \pi - \theta) \,.
\end{equation}
In~\cite{Copetti:2024rqj,Copetti:2024dcz}, the following \textit{modified crossing equations} were advanced
\begin{equation}
\label{eq:modif_crossing_Shota}
S^{ab}_{dc}(\theta) = \sqrt{\frac{d_a d_c}{d_b d_d}} S^{bc}_{ad} (i \pi - \theta) \,,
\end{equation}
since the previous ones were not compatible with the presence of non-invertible symmetries. In this section, we show how the correct solution to $Z(\theta)$, compatible with the modified crossing~\eqref{eq:modif_crossing_Shota}, can be obtained by imposing trivial commutation relations with a singlet state. This follows the derivation of the general crossing equations discussed in the previously sections, and is along the lines of~\cite{Frolov:2025ozz}.  We should remark that the necessity of modifying the crossing equations had already been noted in~\cite{Colomo:1991gw} for the $\phi_{(2,1)}$ deformation of the Tricritical Ising Model. 

\paragraph{Braiding unitarity.}
Before studying crossing, let us show what is the constraint on $Z(\theta)$ arising from braiding unitarity. By applying two times the ZF algebra we notice that
\begin{equation}
\label{eq:Anm1_brunit}
\begin{split}
    K_{dc}(\theta_1) K_{cb}(\theta_2) &= \sum_{a} S^{ab}_{dc}(\theta_{12}) K_{da}(\theta_2) K_{ab}(\theta_1)\\
    &=\sum_{a, \, e} S^{ab}_{dc}(\theta_{12}) S^{eb}_{da}(\theta_{21}) K_{de}(\theta_1) K_{eb}(\theta_2) \,,
    \end{split}
\end{equation}
which requires
\begin{equation}
\label{eq:Davide_braiding_S_matrix_Anm1}
\sum_{a} S^{ab}_{dc}(\theta) S^{eb}_{da}(-\theta) = \delta_{ec}\,, \qquad \forall \ d,\, b, \, c, \,e. 
\end{equation}
For the case under discussion, which is $n=4$, this leads to the following constraint
\begin{equation}
\label{eq:braiding_unitarity_Z}
Z(\theta) Z(-\theta) = - \frac{2}{\cosh \frac{\theta}{2}} \,.
\end{equation}

\begin{exercise}
For the $\phi_{(1,3)}$ deformation of the $A_{n-1}$ minimal model (with general $n=3,4,5,\dots$) the S-matrix is given by
 \begin{equation}
\label{eq:Davide_S_matrix_Anm1}
S^{ab}_{dc}(\theta_{12}) = Z(\theta) \left(\sqrt{\frac{d_a d_c}{d_b d_d}} \sinh \frac{\theta}{n} \delta_{bd} + \sinh \frac{i \pi - \theta}{n} \delta_{ac} \right) \,,
\end{equation}
where
\begin{equation}
d_a = \frac{\sin \frac{(2a+1) \pi}{n}}{\sin \frac{\pi}{n}} \,, \qquad a=0, \, \frac{1}{2}, \, \frac{2}{2}, \, \dots, \, \frac{n-2}{2} \,.
\end{equation}
What constraint on $Z(\theta)$ arises by imposing braiding unitarity?
\end{exercise}

\begin{solution}
Plugging~\eqref{eq:Davide_S_matrix_Anm1} into~\eqref{eq:Davide_braiding_S_matrix_Anm1} we obtain the following constraint
\begin{equation}
\begin{split}
Z(\theta) Z(-\theta) \biggl[ &\delta_{bd} \sinh^2 \frac{\theta}{n}  \frac{\sqrt{d_c d_e}}{d_b}\left( - \sum_a \frac{d_a}{d_b} + 2 \cos \frac{\pi}{n} \right) \\
&+ \delta_{ec} \sinh \left( \frac{i \pi-\theta}{n} \right) \sinh \left( \frac{i \pi+\theta}{n} \right)\biggr] = \delta_{ec} \,.
\end{split}
\end{equation}
Notice that the sum over $a$ on the LHS of the equation above is performed on vacua attached to $b$ (otherwise the associated S-matrix element would be zero). Then we have
\begin{equation}
\sum_{a\sim b} \frac{d_a}{d_b} = \frac{d_{b+\frac{1}{2}}+d_{b-\frac{1}{2}}}{d_b} = 2 \cos \frac{\pi}{n} \,.
\end{equation}
Using this fact, we find that the constraint arising from imposing braiding unitarity is
\begin{equation}
\label{eq:Davide_braiding_on_Z}
Z(\theta) Z(-\theta) = \frac{1}{\sinh \left( \frac{i \pi - \theta}{n} \right) \, \sinh \left( \frac{i \pi + \theta}{n} \right)} \,.
\end{equation}
\end{solution}

\paragraph{Crossing equations.}

We obtain the crossing equations along the lines of the previous sections. We should define singlet states by pairing kinks and anti-kinks. A reasonable assumption is that charge conjugation maps $K_{0 \frac{1}{2}}$ to $K_{\frac{1}{2} 0}$, and  $K_{\frac{1}{2} 1}$ to $K_{1\frac{1}{2}}$. Then we have the following pairs of (particles, anti-particles): $(K_{0 \frac{1}{2}}, K_{ \frac{1}{2} 0})$, $(K_{\frac{1}{2}1}, K_{1\frac{1}{2}})$. We use these pairs to compose the following potential singlet states:
\begin{equation}
\begin{split}
&\Omega_1(\theta_1) = K_{0 \frac{1}{2}} (\theta_1) K_{\frac{1}{2} 0}(\theta_1+ i \pi)\,, \qquad \Omega_2(\theta_1) = K_{\frac{1}{2} 0} (\theta_1) K_{0 \frac{1}{2}}(\theta_1+ i \pi)\,,\\
&\Omega_3(\theta_1) = K_{\frac{1}{2}1} (\theta_1) K_{1\frac{1}{2}}(\theta_1+ i \pi)\,, \qquad \Omega_4(\theta_1) = K_{1\frac{1}{2}} (\theta_1) K_{\frac{1}{2} 1}(\theta_1+ i \pi)\,.
\end{split}
\end{equation}
Notice that each singlet has zero topological jump, in the sense that the first and last vacuum composing it are always the same. This is what we expect from a vacuum state.
As for two-body scattering, we assume the scattering between a singlet and a kink with no common interpolating vacuum to vanish.
For example, we assume
\begin{equation}
\Omega_2(\theta_{1}) K_{0 \frac{1}{2}}(\theta_{2}) = K_{\frac{1}{2} 0}(\theta_{1}) K_{0 \frac{1}{2}}(\theta_{1}+i \pi) K_{0 \frac{1}{2}}(\theta_{2}) =0 \,.
\end{equation}
The reason is that $K_{0 \frac{1}{2}}(\theta_{1}+i \pi) K_{0 \frac{1}{2}}(\theta_{2})=0$, because they do not have a common interpolating vacuum, as explained previously. For the allowed scattering processes, by applying two times the ZF algebra we find that
\begin{equation}
\begin{split}
&\Omega_1(\theta_1) K_{0 \frac{1}{2}}(\theta_2) = -\frac{1}{2 \sqrt{2}} \cosh \frac{\theta_{12}}{2} \, Z(\theta_{12}) \, Z(\theta_{12}+i \pi) \, K_{0 \frac{1}{2}}(\theta_{2}) \left(\Omega_2(\theta_{1})+\Omega_3(\theta_{1}) \right)\,,\\
&\left(\Omega_2(\theta_{1})+\Omega_3(\theta_{1}) \right)K_{ \frac{1}{2} 0}(\theta_{2}) = -\frac{1}{\sqrt{2}} \cosh \frac{\theta_{12}}{2} \, Z(\theta_{12}) \, Z(\theta_{12}+i \pi) \, K_{\frac{1}{2} 0}(\theta_{2}) \Omega_1(\theta_{1})\,,\\
&\left(\Omega_2(\theta_{1})+\Omega_3(\theta_{1}) \right)K_{ \frac{1}{2} 1}(\theta_{2}) = -\frac{1}{\sqrt{2}} \cosh \frac{\theta_{12}}{2} \, Z(\theta_{12}) \, Z(\theta_{12}+i \pi) \, K_{\frac{1}{2} 1}(\theta_{2}) \Omega_4(\theta_{1})\,,\\
&\Omega_4(\theta_{1}) K_{1,\frac{1}{2}}(\theta_2) = -\frac{1}{2 \sqrt{2}} \cosh \frac{\theta_{12}}{2} \, \, Z(\theta_{12}) \, Z(\theta_{12}+i \pi) \, K_{1,\frac{1}{2}}(\theta_2) \left(\Omega_2(\theta_{1}) + \Omega_3(\theta_{1}) \right)\,.
\end{split}
\end{equation}
From these equalities we see that the total singlet scattering trivially as an element of the ZF algebra is
\begin{equation}
\Omega(\theta_{1}) = \sqrt{2} \, \Omega_1(\theta_{1}) + \, \Omega_2(\theta_{1}) + \Omega_3(\theta_{1})+  \sqrt{2} \, \Omega_4(\theta_{1}) \,.
\end{equation}
Up to the crossing equation, such a singlet scatters trivially with any kink. In particular it satisfies the following commutation relation
\begin{equation}
\Omega(\theta_{1}) K_{ab}(\theta_{2}) = -\frac{1}{2} \cosh \frac{\theta}{2} \, Z(\theta) \, Z(\theta+i \pi) K_{ab}(\theta_{2}) \Omega(\theta_{1}) \,,
\end{equation}
where we defined $\theta \equiv \theta_{1}-\theta_{2}$. Requiring that the scattering is the same as in the free theory limit $\theta \to \infty$, we obtain
\begin{equation}
\label{eq:crossing_equation_A3withphi13}
\cosh \frac{\theta}{2} Z(\theta) Z(\theta+ i \pi) = \lim_{\Lambda \to + \infty} \cosh \frac{\Lambda}{2} Z(\Lambda) Z(\Lambda+ i \pi) \,.
\end{equation}
This equation can be solved using the following ratio of Barnes-Gamma functions introduced in the previous section
\begin{equation}
\label{eq:non_inv_R_fun}
R(\theta) = \frac{G(1 - \frac{\theta}{2 \pi i})}{G(1 + \frac{\theta}{2 \pi i})} \,.
\end{equation}
The $R$ function satisfies
\begin{equation}
\label{eq:properties_R_functions}
 \frac{R(\theta- i \pi )}{R(\theta+ i \pi)} = \frac{\pi}{\cosh \frac{\theta}{2}} \,, \qquad R(\theta) R(-\theta)=1\,. 
\end{equation}
Then, if we define
\begin{equation}
Z(\theta) = b \, \frac{R(\theta - i\pi)}{R(\theta)} \,,
\end{equation}
we get
\begin{equation}
\label{eq:checking_crossing_for_Z}
Z(\theta)Z(\theta+ i \pi) = b^2 \, \frac{R(\theta - i \pi)}{R(\theta + i \pi)} =   \frac{b^2 \, \pi}{\cosh \frac{\theta}{2}} \,.
\end{equation}
From~\eqref{eq:checking_crossing_for_Z} we see that equation~\eqref{eq:crossing_equation_A3withphi13} is satisfied.
Here $b$ is an arbitrary constant which cannot be fixed by crossing symmetry alone.

Let us find for what value of $b$ braiding unitarity is also satisfied. Using the properties in~\eqref{eq:properties_R_functions}, we obtain
\begin{equation}
Z(\theta)Z(-\theta) = b^2 R(\theta - i\pi) R(-\theta- i \pi) = b^2 \frac{R(\theta - i\pi)}{R(\theta+ i \pi)} = b^2 \frac{\pi}{\cosh \frac{\theta}{2}} \,.
\end{equation}
Comparing this result with the constraint in~\eqref{eq:braiding_unitarity_Z}, we find out that $b=i \sqrt{\frac{2}{\pi}}$. The final result for the dressing factor $Z(\theta)$ is then given by
\begin{equation}
\label{eq:Davide_solution_Ztheta}
Z(\theta) = i \sqrt{\frac{2}{\pi}}  \frac{R(\theta - i \pi)}{R(\theta)} \,.
\end{equation}

With this solution, it is simple to check that
\begin{equation}
Z(\theta) = Z(i \pi - \theta) \implies S^{ab}_{dc}(\theta) = \sqrt{\frac{d_a d_c}{d_b d_d}} S^{bc}_{ad} (i \pi - \theta) \,,
\end{equation}
in agreement with the results of~\cite{Copetti:2024rqj, Copetti:2024dcz}. The advantage of having obtained the crossing equations by imposing trivial commutation relations with a singlet does not require introducing normalization corrections to the states propagating in the $s$ and $t$ channels, as is done in~\cite{Copetti:2024rqj, Copetti:2024dcz}.

\begin{figure}
\begin{center}
\includegraphics[width=0.4\linewidth]{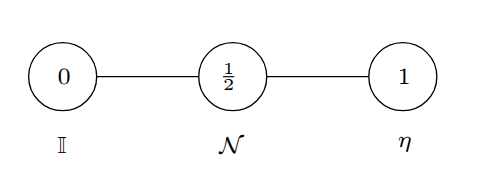}
\end{center}
\caption{Vacua ($0$, $\frac{1}{2}$, $1$) and associated line operators ($\mathbb{I}$, $\mathcal{N}$, $\eta$) for the Ising category algebra of the $A_3$ minimal model deformed by $\phi_{(1,3)}$. This category is preserved along the RG flow of $\phi_{(1,3)}$ and is present in both the Tricritical Ising and Ising models.}
\label{fig:Davide_A3_Dynkin_category}
\end{figure}

\paragraph{Non-invertible symmetries to constrain the S-matrix.}
Let us briefly show how symmetries can be used to construct the matrix structure of the S-matrix~\eqref{eq:A4defphe13_Smat}.
It was recently shown that the $A_3$ minimal model deformed by $\phi_{(1,3)}$ has three simple topological lines $\mathbb{I}$, $\mathcal{N}$ and $\eta$, which satisfy the following categorical relations 
\begin{equation}
\label{eq:category_algebra_Davide}
\begin{split}
&\mathbb{I} \times X = X \quad (\forall \ X)\,, \hspace{10mm} \eta \times \eta = \mathbb{I} \,,\\
&\eta \times \mathcal{N} = \mathcal{N} \times \eta = \mathcal{N} \,, \qquad \mathcal{N} \times \mathcal{N} = \mathbb{I}+ \eta \,.
\end{split}
\end{equation}
A topological line is invertible if it admits an inverse under fusion. Here $\eta$ is its own inverse, since $\eta\times\eta=I$. The line $\mathcal{N}$, on the other hand, has no fusion inverse. Fusing it with either $I$ or $\eta$ gives $\mathcal{N}$, while fusing it with itself gives $I+\eta$, where $+$ denotes the direct sum of two simple lines in the same category.
As discussed in Chapter~\ref{sec:noninv}, the vacua correspond to the simple objects of a module category. The action of a symmetry line $a$ on a vacuum $m$ can therefore involve several vacua $n$, with multiplicities $\widetilde{N}_{am}^{\,n}$ as in~\eqref{eq:Lea_Davide_intersect}. For the three vacua of the present model, this action takes the following form:
\begin{equation}
\label{eq:Davide_action_on_vacua_noniv}
\begin{split}
&\mathcal{L}_\mathbb{I} | 0 \rangle = | 0 \rangle \,, \hspace{12mm} \mathcal{L}_\mathbb{I} | 1/2 \rangle =| 1/2 \rangle \,, \hspace{14mm} \mathcal{L}_\mathbb{I} | 1 \rangle =| 1 \rangle \,,\\
&\mathcal{L}_\mathcal{N} | 0 \rangle = | 1/2 \rangle \,, \qquad \mathcal{L}_\mathcal{N} | 1/2 \rangle =| 0 \rangle +  | 1 \rangle \,, \qquad \mathcal{L}_\mathcal{N} | 1 \rangle =| 1/2 \rangle \,,\\
&\mathcal{L}_\eta | 0 \rangle = | 1 \rangle \,, \hspace{12mm} \mathcal{L}_\eta | 1/2 \rangle =| 1/2 \rangle \,, \hspace{13mm}  \mathcal{L}_\eta | 1 \rangle =| 0 \rangle \,.
\end{split}
\end{equation}
In other words, to each vacuum we can associate a symmetry line, as depicted in figure~\ref{fig:Davide_A3_Dynkin_category}, and the action of the symmetry lines on the vacua reflects the fusion rules of the category.
The action of the symmetry lines on the vacua induces the action on the kinks. Because
\begin{equation}
\label{eq:Davide_LN_action_on_kinks}
\mathcal{L}_\mathcal{N} | 1/2 \rangle = | 0 \rangle + | 1 \rangle \,, \quad \mathcal{L}_\mathcal{N} | 0 \rangle = | 1/2 \rangle
\end{equation}
then the action of $\mathcal{L}_\mathcal{N}$ on the kink $K_{\frac{1}{2} 0}$, is given by
\begin{equation}
\label{eq:a1a2_first_appearing}
\mathcal{L}_\mathcal{N}  K_{\frac{1}{2} 0} = K_{\mathcal{L}_\mathcal{N}\frac{1}{2},  \mathcal{L}_\mathcal{N} 0} = a_1 K_{0\frac{1}{2}} + a_2 K_{1 \frac{1}{2}} \,.
\end{equation}
The explicit values of the coefficients $a_1$ and $a_2$ can be determined in terms of the F -symbols of the fusion category. As a side remark, we should stress that this is different from what one does with normal groups. If we were dealing with a normal group, the action on solitons would be obtained by requiring the fusion rules~\eqref{eq:category_algebra_Davide} to be satisfied on all the representations. Subsequently, multi-particle representations are generated by taking the tensor product of single-particle representations.
For non-invertible symmetries this formulation does not work and the determination of the coefficients $a_1$ and $a_2$ appearing in~\eqref{eq:a1a2_first_appearing} is highly non-trivial. Their determination follows by imposing a set of pentagon identities, which are pictorially represented in equations (7), (11) and (15) in~\cite{Copetti:2024dcz}. 

Once a representation of the category on double-kink states is found, we can use it to constrain the S-matrix.
Consider for example the following action of $\mathcal{L}_\mathcal{N}$ on a two particle state
\begin{equation}
\begin{split}
\mathcal{L}^{(2)}_\mathcal{N} K_{0 \frac{1}{2}} (\theta_1) K_{\frac{1}{2} 0} (\theta_2) &= K_{\mathcal{L}_\mathcal{N}0, \mathcal{L}_\mathcal{N} \frac{1}{2}} (\theta_1) K_{\mathcal{L}_\mathcal{N} \frac{1}{2}, \mathcal{L}_\mathcal{N} 0} (\theta_2)\\
&=1 \cdot K_{\frac{1}{2} \,  0} (\theta_1) K_{0 \frac{1}{2}} (\theta_2) + 1 \cdot K_{\frac{1}{2} \,  1} (\theta_1) K_{1 \frac{1}{2}} (\theta_2) \,.
\end{split}
\end{equation}
While the allowed double-particle states on the RHS of the expression above are determined by the action of $\mathcal{L}_{\mathcal{N}}$ on the vacua (see~\eqref{eq:Davide_LN_action_on_kinks}), the explicit coefficients (which in this case are both equal to $1$) are obtained using the pentagon identity for the fusion of topological lines, according to the F symbols discussed in~\cite{Copetti:2024dcz}.

Let us show what requirements on the S-matrix arise by imposing the compatibility of the category with the ZF algebra. We compute the action of $\mathcal{L}_{\mathcal{N}}$ on  $K_{0 \frac{1}{2}} (\theta_1) K_{\frac{1}{2} 0} (\theta_2)$ in two different ways, and require the two paths to give the same result.
The first path is the following. 
We first commute the two particles by using the ZF algebra and then act with $\mathcal{L}_\mathcal{N}$. This returns
\begin{equation}
\begin{split}
\text{LHS}&= \mathcal{L}^{(2)}_\mathcal{N} K_{0 \frac{1}{2}} (\theta_1) K_{\frac{1}{2} 0} (\theta_2)   =  \mathcal{L}^{(2)}_\mathcal{N} K_{0 \frac{1}{2}} (\theta_2) K_{\frac{1}{2} 0} (\theta_1) S_{0 \frac{1}{2}}^{\frac{1}{2}0}  (\theta)\\
&= K_{\frac{1}{2} 0} (\theta_2) K_{0 \frac{1}{2}} (\theta_1) S_{0 \frac{1}{2}}^{\frac{1}{2}0}  (\theta) +  K_{\frac{1}{2} 1} (\theta_2) K_{1 \frac{1}{2}} (\theta_1) S_{0 \frac{1}{2}}^{\frac{1}{2} 0}  (\theta) \,.
\end{split}
\end{equation}
For the second path, first apply $\mathcal{L}_{\mathcal{N}}$ to the state and then use the ZF algebra.
Then we get
\begin{equation}
\begin{split}
\text{RHS} &= \mathcal{L}_\mathcal{N} K_{0 \frac{1}{2}} (\theta_1) K_{\frac{1}{2} 0} (\theta_2) =  K_{\frac{1}{2} 0} (\theta_1) K_{0 \frac{1}{2}} (\theta_2) +  K_{\frac{1}{2} 1} (\theta_1) K_{1 \frac{1}{2}} (\theta_2)\\
&= K_{\frac{1}{2} 0} (\theta_2) K_{0 \frac{1}{2}} (\theta_1) S^{0\frac{1}{2}}_{\frac{1}{2} 0}(\theta) +  K_{\frac{1}{2} 1} (\theta_2) K_{1 \frac{1}{2}} (\theta_1) S^{1\frac{1}{2}}_{\frac{1}{2} 0}(\theta) \\
&+  K_{\frac{1}{2} 1} (\theta_2) K_{1 \frac{1}{2}} (\theta_1) S^{1\frac{1}{2}}_{\frac{1}{2} 1}(\theta)+  K_{\frac{1}{2} 0} (\theta_2) K_{0 \frac{1}{2}} (\theta_1) S^{0\frac{1}{2}}_{\frac{1}{2} 1}(\theta) \,.
\end{split}
\end{equation}
Comparing LHS and RHS one finds that
\begin{equation}
\begin{split}
& S^{\frac{1}{2} 0}_{0 \frac{1}{2} } (\theta)= S^{0 \frac{1}{2}}_{\frac{1}{2} 0} (\theta) + S^{0 \frac{1}{2}}_{\frac{1}{2} 1} (\theta)\,,\\
& S^{\frac{1}{2} 0}_{0 \frac{1}{2}} (\theta) =  S^{1 \frac{1}{2}}_{\frac{1}{2} 0}(\theta)+  S^{1 \frac{1}{2}}_{\frac{1}{2} 1}(\theta) \,.
\end{split}
\end{equation}
One can easily show that both equalities are satisfied by the S-matrix~\eqref{eq:A4defphe13_Smat} with the dressing solution~\eqref{eq:Davide_solution_Ztheta}. They were not satisfied with the index depending solution for $Z(\theta)$ advanced in the past~\cite{Bernard:1990cw,Zamolodchikov:1991vh,Fendley:1993xa}, as recently shown in~\cite{Copetti:2024rqj, Copetti:2024dcz}.

\subsection{Further reading}
\label{sec:Davide_further_readings}

In this chapter we developed the analytic S-matrix bootstrap for massive relativistic integrable field theories in $1+1$ dimensions, as initiated in~\cite{Zamolodchikov:1978xm}. Once the spectrum and two-body S-matrix are known, factorization determines the scattering of any number of asymptotic particles. Several questions that lie beyond the scope of the chapter can be approached from this starting point (below we only mention a few of them). 

\paragraph{Form factors.}
The first concerns local observables. For instance, how much can we learn about a spin--spin correlation function once we know how the particles scatter? 
The \emph{form factor programme} addresses this question through matrix elements of local operators between the vacuum and asymptotic states,
\begin{equation}
 F^{\mathcal O}_{a_1\ldots a_n}(\theta_1,\ldots,\theta_n)
 =\langle 0|\mathcal{O}(0)|\zfa^\dagger_{a_1}(\theta_1)\cdots \zfa^\dagger_{a_n}(\theta_n)\rangle_{\rm in}.
\end{equation}
Exchanging two adjacent particles acts on the form factor through the same two-body S-matrix that appears in the Zamolodchikov--Faddeev algebra. Crossing and residue conditions impose further constraints, while information about $\mathcal O$ selects the appropriate solution. Inserting a complete set of asymptotic states between two operators then gives a spectral expansion of their two-point function.
The original paper by Karowski and Weisz~\cite{Karowski:1978vz} and the paper by Smirnov~\cite{Smirnov:1992vz} are natural starting points. An introduction to the form factor programme can be found in the lecture notes by D. Bombardelli~\cite{Bombardelli:2016scq}. This programme has been recently applied in a wide range of topics, from $T \bar{T}$ deformations~\cite{Castro-Alvaredo:2023wmw} to the worldsheet of string theory~\cite{Torrielli:2021hnd}.

\paragraph{The numerical S-matrix bootstrap.}

A different question leads to the modern \emph{numerical S-matrix bootstrap}. Suppose, for example, that we fix the mass of a particle and its bound states. How large can three-point couplings be in a unitary theory? Since the coupling determines the residue of a pole, one can bound it by extremising the residue over amplitudes compatible with analyticity, crossing and unitarity, without assuming integrability. In two dimensions, numerical bounds were obtained~\cite{Paulos:2016but} and it was found that, for certain spectra, known integrable S-matrices saturate them.  The same authors subsequently developed a numerical optimisation directly for scattering amplitudes in $3+1$ dimensions, where unitarity constrains individual partial waves\cite{Paulos:2017fhb}.

\paragraph{Perturbative integrability.}

One can also approach factorised scattering from a Lagrangian. In integrable models, in perturbation theory individual Feynman diagrams generally give nonzero contributions to particle production, even when their on-shell sum vanishes. Requiring this cancellation relates interactions of different orders in the fields: a contact vertex contributing to a production amplitude must cancel exchange diagrams built from lower-point vertices. Such a mechanism was shown by P.\ Dorey in~\cite{Dorey:1996gd} and systematically carried out more recently to prove the tree-level integrability of Sinh-Gordon and Bullough-Dodd~\cite{Gabai:2018tmm}, the affine Toda theories~\cite{Dorey:2021hub} and certain supersymmetric models~\cite{Bercini:2018ysh}. A similar systematic understanding of integrability at loop level is still missing and was carried out only at one loop using both on-shell Feynman diagram techniques~\cite {Polvara:2023vnx, Fabri:2024qgd,Fabri:2024xmi} and unitarity cut methods~\cite{Bianchi:2013nra,Bianchi:2014rfa}.
Understanding how these cancellations organise themselves at arbitrary loop order remains an open problem in \emph{perturbative integrability}, even for simple theories.

\paragraph{Integrability on the string world-sheet.}
Finally, many of the ideas of this chapter carry over to non-relativistic models, such as those living on different string worldsheets.
For the light-cone gauge-fixed string on AdS$_5\times$ S$^5$, the worldsheet dispersion relation is no longer relativistic, yet scattering still factorises. The residual centrally extended symmetry fixes the matrix structure of the two-body S-matrix, crossing constrains its dressing factor, and the resulting amplitudes enter the Bethe equations for the string spectrum at large worldsheet volume. We invite the interested reader to look at the reviews~\cite{Beisert:2010jr,Arutyunov:2009ga,Demulder:2023bux} for more details about the role of integrability in finding the spectrum of closed strings. For the purpose of computing the spectrum, the S-matrix is only the starting ingredient. One should then use the technology of Bethe Ansatz and Thermodynamic Bethe Ansatz discussed in Chapter~\ref{sec:TBA}, which can also be generalised to non-relativistic models.

\newpage
\section{Non-Invertible Symmetries in \texorpdfstring{$(1+1)$}{(1+1)}d}
\label{sec:noninv}

This chapter is an introduction to \emph{non-invertible symmetries}. The key idea is that a symmetry can be described as a topological operator, which in general does not admit an inverse. We will focus on two space-time dimensions, where
non-invertible symmetries turn out to be ubiquitous. Examples are the Kramers--Wannier duality of the Ising
model, the Verlinde lines of the minimal models and the symmetries of the anyon chains of the next chapter. Moreover, just like ordinary symmetries, they constrain the dynamics: they are preserved along RG flows, restrict the possible gapped phases, and even modify the crossing relations of kink S-matrices.

The chapter is organised as follows. In Section~\ref{sec:top-defects} we rephrase ordinary
symmetries in terms of topological defects, and in Section~\ref{sec:cat-sym} we introduce the
basics of fusion categories through some key examples: finite groups, $\mathsf{Rep}(G)$ and the
Ising category. Section~\ref{sec:gauging} is devoted to gauging, 't~Hooft anomalies and duality
defects. In Section~\ref{sec:constraints} we turn to applications: gapped phases and RG flows, a
spin selection rule for $\mathbb{Z}_2$ twisted sectors, and modified crossing. Finally, in
Section~\ref{sec:SymTFT} we introduce the SymTFT, which separates the symmetry from the dynamics
and gives a unified picture of many of these results.

Notice that there exist already several excellent lectures about generalised and non-invertible symmetries, from which we also borrowed in the preparation of this material. See for example: \cite{Shao:2023gho, Luo:2023ive,McGreevy:2022oyu, Brennan:2023mmt, Bhardwaj:2023kri, Schafer-Nameki:2023jdn, Kaidi:2026urc}. We recommend also referring to these references for a comprehensive review of the literature on the topic. 

\subsection{Symmetries as topological defects}\label{sec:top-defects}

Symmetries are a crucial tool in theoretical physics. But what exactly counts as symmetry in a theory? Let us begin by reviewing the well-known case.\footnote{We will consider only \textit{internal} symmetries in these lectures.} A standard way to describe a symmetry is in terms of a unitary operator $U(t)$
acting on the Hilbert space at time $t$ which commutes with the Hamiltonian generating time evolution, i.e.\
\begin{equation}\label{t1}
U(t)=U(t')\,, \qquad \forall~t,t'\,.
\end{equation}
The operator $U(t)$ acts on local operators located at a point in space  by conjugation
\begin{equation}\label{a1}
U(t)\cO(\vec{x},t)U^{-1}(t)=\cO'(\vec{x},t)\,,
\end{equation}
transforming a local operator $\cO(\vec{x},t)$ into another local operator $\cO'(\vec{x},t)$.

The crucial insight of \cite{Gaiotto:2014kfa} is that these properties can be rephrased as the following statement: a symmetry is a codimension-1 operator $U$ which is \textit{topological} and \textit{invertible}. For works preceding \cite{Gaiotto:2014kfa} in the identification of symmetries with topological defects, see also e.g.\ \cite{Frohlich:2006ch, Kapustin:2014gua}.

The codimension-1 operator $U$ can be inserted along any codimension-1 manifold $\Sigma_{d-1}$ inside the $d$-dimensional spacetime. We denote this by $U(\Sigma_{d-1})$. In particular, we can choose 
\begin{equation}
\Sigma_{d-1} =\{\text{Spatial slice at a particular time $t$}\}\equiv\Sigma_t\,,
\end{equation}
in which case the inserted operator can be identified with the unitary operator $U(t)$ acting on the Hilbert space that we discussed above.\footnote{Note that $U(\Sigma_{d-1})$ is best interpreted as a codimension-1 operator inside a correlation function rather than an operator acting on a Hilbert space. This is because if a particular time direction has been chosen, then the submanifold $\Sigma_{d-1}$ need not be a spatial slice. In general, if we work in Euclidean space-time, we can use the terms \textit{operators}, which act on the Hilbert space at a given time, and \textit{defects}, which extend along the time direction, interchangeably. We will take this approach and come back to the different interpretations in Section~\ref{sec:op_vs_defect}.}

The fact that $U$ is a topological operator means that we have
\begin{equation}\label{t2}
U(\Sigma_{d-1})=U(\Sigma'_{d-1})\,,
\end{equation}
if $\Sigma'_{d-1}$ is a codimension-1 submanifold of spacetime that can be obtained by topologically deforming $\Sigma_{d-1}$, i.e.\ if we have
\begin{equation}\label{d}
\Sigma'_{d-1}-\Sigma_{d-1}=\partial\Sigma_d\,,
\end{equation}
where $\partial\Sigma_d$ is the boundary of a $d$-dimensional submanifold $\Sigma_d$ of spacetime (this is true if no local operator is crossed in deforming $\Sigma_{d-1}$ to $\Sigma'_{d-1}$, as we will see momentarily). This topological nature (\ref{t2}) of the codimension-1 operator $U(\Sigma_{d-1})$ is a generalisation of the fact (\ref{t1}) that the unitary operator $U(t)$ is time independent, as substituting
\begin{equation}\label{s}
\Sigma_{d-1}=\Sigma_t,\qquad \Sigma'_{d-1}=\Sigma_{t'}\,,
\end{equation}
in (\ref{t2}) recovers the familiar statement (\ref{t1}).

The fact that $U$ is invertible means that there exists another topological codimension-1 operator $U^{-1}$ such that we have the relationship
\begin{equation}\label{i}
U(\Sigma_{d-1})U^{-1}(\Sigma_{d-1})=1\,.
\end{equation}
That is, inserting both $U$ and $U^{-1}$ along the same codimension-1 submanifold $\Sigma_{d-1}$ is equivalent to inserting no operator along $\Sigma_{d-1}$. 
For the operators acting on the Hilbert space, the invertibility follows from the fact that they are unitary.

\paragraph{Action on local operators.}
The action (\ref{a1}) on local operators can be phrased using the general operators $U(\Sigma_{d-1})$ as the following equation (valid inside a correlation function)
\begin{equation}\label{a2}
U(\Sigma_{d-1})\cO(x)=\cO'(x)U(\Sigma'_{d-1})\,,
\end{equation}
where
\begin{equation}
x\equiv(\vec{x},t)\,,
\end{equation}
is a spacetime point lying inside the submanifold $\Sigma_d$ of spacetime relating $\Sigma_{d-1}$ and $\Sigma'_{d-1}$ as in (\ref{d}). Given the equation (\ref{a2}), we say that the  symmetry $U$ acts on the local operator $\cO(x)$ by converting it into the local operator $\cO'(x)$. The equation (\ref{a1}) is recovered by substituting (\ref{s}) into (\ref{a2}) and taking the limit $\Delta t=t'-t\to 0$. 

\begin{figure}
\centering
\scalebox{0.8}{
  \begin{tikzpicture}
  \draw[gray,thick] (0,0) circle (2cm);
  \draw[gray,thick] (-2,0) arc (180:360:2 and 0.6);
  \draw[dashed,gray,thick] (2,0) arc (0:180:2 and 0.6);
  \fill[fill=black] (0,0) circle (1pt);
\node[gray] (n4) at (0,1) {$U(S^{d-1})$};
\node[] (n4) at (-0.5,0) {$\cO(x)~$};
\begin{scope}[shift={(5,0)}]
\draw[gray,thick] (1,0) circle (0.5cm);
  \draw[gray,thick] (0.5,0) arc (180:360:0.5 and 0.2);
  \draw[dashed,gray,thick] (1.5,0) arc (0:180:0.5 and 0.2);
  \fill[fill=black] (0,0) circle (1pt);
\node[] (n4) at (-0.5,0) {$\cO'(x)~$};
\node[gray] (n4) at (1,-1) {$U(S^{d-1})$};
\end{scope}
\begin{scope}[shift={(9.5,0)}]
\fill[fill=black] (0,0) circle (1pt);
\node[] (n4) at (-0.5,0) {$\cO'(x)~$};
\end{scope}
\node at (3,0) {=};
\node at (7.5,0) {=};
\end{tikzpicture}
}
\caption{Left: a topological operator $U$ is inserted on a sphere $S^{d-1}$ which links with the point $x$ where the local operator $\cO$ is placed. Middle: $U(S^{d-1})$ has been topologically deformed such that it now does not link with $x$. Due to (\ref{a2}), this process modifies the local operator placed at $x$ to be $\cO'$. Right: as $S^{d-1}$ is now the boundary of a $d$-dimensional ball, we can contract away $U(S^{d-1})$.}
\label{fig:spheretopopcontraction}
\end{figure}
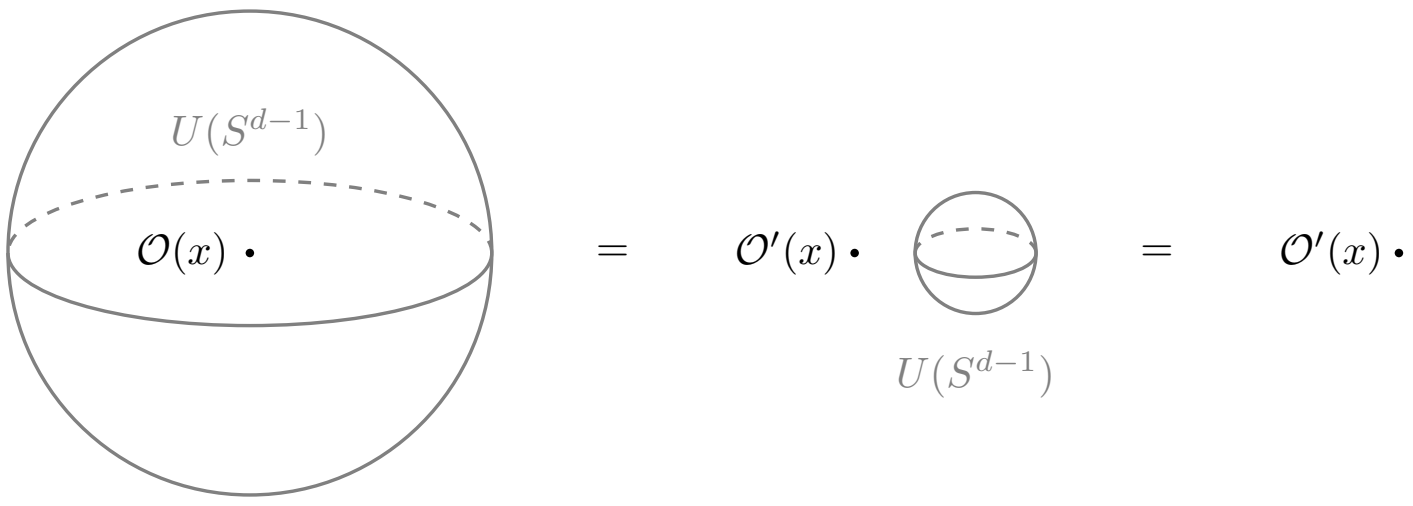

An equivalent way of describing the action (\ref{a2}) is
\begin{equation}\label{a3}
U(S^{d-1})\cO(x)=\cO'(x)\,.
\end{equation}
where on the LHS we insert the operator $U$ along a $(d-1)$-dimensional sphere $S^{d-1}$ linking the spacetime point $x$ as shown in figure~\ref{fig:spheretopopcontraction}. This representation (\ref{a3}) of the action can be obtained from (\ref{a2}) as explained in figure \ref{fig:spheretopopcontraction}. We call this \textit{action via linking}. 

\paragraph{Symmetry Group.}
In general, symmetries combine to form a (possibly non-abelian) symmetry group $G$. 
This means that we have topological codimension-1 operators
\begin{equation}
U_g,\qquad \forall~g\in G\,,
\end{equation}
parametrized by the elements of the group $G$. The group multiplication describes the composition of these operators
\begin{equation}\label{c}
U_g(\Sigma_{d-1})U_{g'}(\Sigma_{d-1})=U_{gg'}(\Sigma_{d-1})\,,
\end{equation}
which is often denoted as a \textit{fusion rule}
\begin{equation}
U_g\otimes U_{g'}=U_{gg'}\,.
\end{equation}

The vector space of local operators (at a spacetime point $x$) forms a representation of $G$. To see this, use the presentation (\ref{a3}) of the action of operators $U_g$ on local operators
\begin{equation}
U_g\left(S^{d-1}\right)\cO(x)=g\cdot\cO(x)\,.
\end{equation}
Using (\ref{c}) for $\Sigma_{d-1}=S^{d-1}$, we then obtain
\begin{equation}\label{actfus}
g\cdot\left(g'\cdot\cO(x)\right)=(gg')\cdot\cO(x)\,.
\end{equation}

\subsubsection{Example: \texorpdfstring{$U(1)$}{U(1)} symmetry} The example of  $G =U(1)$ neatly illustrates all of the above concepts. Such a continuous symmetry is associated to a Noether current, which is a local operator $j^\mu(x)$ satisfying the continuity equation
\begin{equation}\label{ce}
\partial_\mu j^\mu=0 \,.
\end{equation}
From this, one usually defines the charge operator
\begin{equation}
Q(t)=\int d^{d-1}\vec{x}~~j^0(\vec{x},t)\,,
\end{equation}
which satisfies
\begin{equation}\label{ce2}
\frac{dQ}{dt}=0\,,
\end{equation}
as a consequence of (\ref{ce}). The unitary operators $U_g(t),~g\in U(1)$ implementing the $U(1)$ global symmetry on the Hilbert space are constructed as
\begin{equation}
U_g(t)=\exp\left(i\alpha Q(t)\right),\qquad g=e^{i\alpha}\in U(1)\,,
\end{equation}
which satisfy $U_g(t')=U_g(t)$ as a consequence of (\ref{ce2}). 

Let us now describe the associated topological codimension-1 operators $U_g$. The insertion on an arbitrary submanifold $\Sigma_{d-1}$ of spacetime can be described as
\begin{equation}
U_g(\Sigma_{d-1})=\exp\left(i\alpha\int_{\Sigma_{d-1}} j^{d-1} \right)\,,
\end{equation}
where $j^{d-1} = \star j$ is a $(d-1)$-form on spacetime, which in index notation takes the form
\begin{equation}
j^{d-1}_{\mu_1\mu_2\cdots\mu_{d-1}}=\epsilon_{\mu_1\mu_2\cdots\mu_{d-1}\mu_d}j^{\mu_d}\,,
\end{equation}
where $\epsilon_{\mu_1\mu_2\cdots\mu_{d-1}\mu_d}$ is the completely antisymmetric Levi-Civita tensor. This $(d-1)$-form is closed
\begin{equation}
dj^{d-1}=0\,,
\end{equation}
as a consequence of (\ref{ce}), which in form notation reads $d \star j =0$. This implies the topological property
\begin{equation}\label{t0}
\begin{aligned}
U_g(\Sigma'_{d-1})&=U_g(\Sigma_{d-1})\times\exp\left(i\alpha\int_{\Sigma'_{d-1}-\Sigma_{d-1}=\partial\Sigma_d} j^{d-1} \right)\,,\\
&=U_g(\Sigma_{d-1})\times\exp\left(i\alpha\int_{\Sigma_d} d j^{d-1} \right)\,,\\
&=U_g(\Sigma_{d-1})\,.
\end{aligned}
\end{equation}
In the presence of a local operator $\cO(x)$ of charge
\begin{equation}
q\in\Z\,,
\end{equation}
under $U(1)$, the continuity equation is modified to
\begin{equation}
\cO(x)\partial_\mu j^\mu(x')=q\delta(x-x')\cO(x)\,,
\end{equation}
or in terms of the $(d-1)$-form
\begin{equation}
\cO(x)dj^{d-1}=q\delta^d(x)\cO(x)\,,
\end{equation}
where $\delta^d(x)$ is the $d$-form Poincaré dual to the delta function $\delta(x-x')$. Using this, we explicitly compute the action (\ref{a3}) to be
\begin{equation}\label{da}
\begin{aligned}
U_g\left(S^{d-1}\right)\cO(x)&=\exp\left(i\alpha\int_{S^{d-1}} j^{d-1} \right)\cO(x)\,,\\
&=\exp\left(i\alpha\int_{D^d} dj^{d-1} \right)\cO(x)\,,\\
&=\exp\left(i\alpha\int_{D^d} q\delta^d(x) \right)\cO(x)\,,\\
&=\exp\left(iq\alpha\right)\cO(x)\,.
\end{aligned}
\end{equation}
where $D^d$ is the $d$-dimensional disk containing the point $x$ whose boundary is $S^{d-1}$.

Notice however that the notion of symmetries as topological operators is particularly useful for \textit{discrete} symmetries, which do not have an associated conserved current, but admit a description in terms of the corresponding topological defects.

\subsection{Categorical symmetries in \texorpdfstring{$(1+1)$}{(1+1)}d}\label{sec:cat-sym}

Once we embrace the notion that we presented in the previous section, i.e.\ that we should really think of symmetries as topological operators in the theory, several generalisations are immediately available. 

\paragraph{Higher-form symmetries.} Notably, \cite{Gaiotto:2014kfa} introduced the so-called \textit{higher-form} symmetries (for precursors, see also \cite{Nussinov:2009zz,Banks:2010zn,  Kapustin:2013uxa, Aharony:2013hda, Kapustin:2014gua}). A $p$-form symmetry $\Gamma^{(p)}$ is implemented by an associated symmetry defect which now has codimension $p+1$
\begin{equation}
U^{(\gamma)}(\Sigma_{d-p-1}) \qquad \gamma \in \Gamma^{(p)} \,.
\end{equation}
Correspondingly, if a 0-form symmetry measures the charge of a local operator by linking it with a $(d-1)$-dimensional sphere $S^{d-1}$, the  symmetry defect $U^{(\gamma)}(S^{d-p-1})$ for a $p$-form symmetry supported on a $(d-p-1)$-dimensional sphere $S^{d-p-1}$ naturally links with -- and therefore measures the charge of -- a $p$-dimensional extended object. The most famous example is 1-form symmetries, which act on line operators. Higher-form symmetries always form an abelian group $\Gamma^{(p)}$. In this context, a standard symmetry is also called a 0-form symmetry $G^{(0)}$. We will not discuss further higher-form symmetries, as they are more relevant in theories of space-time dimension higher than 2, which is the focus of these lectures. However, we refer the reader to the lectures notes mentioned at the beginning of this chapter for an introduction. If interested in the first great application of higher-form symmetries, see \cite{Gaiotto:2017yup}.

\paragraph{Non-invertible symmetries.} Another generalisation, perhaps even more surprising,  is possible: symmetries that do not correspond to a group action at all, and that have been named \textit{non-invertible} symmetries.  In this case, the associated topological operators $D^{(a)}(\Sigma_n)$ do not obey fusion rules based on a group, but rather a more complicated fusion algebra of the form
\begin{equation}\label{eq:noninvs}
    D^{(a)}(\Sigma_n) \otimes D^{(b)}(\Sigma_n) = \bigoplus_{c} N^c_{ab}\, D^{(c)}(\Sigma_n) \,.
\end{equation}
Since two topological defects generally fuse into the sum of many others, it can happen that an element $D^{(a)}$ has no inverse $D^{(a^{-1})}$ such that their fusion is the identity operator $D^{(\id)}$, hence the name non-invertible. 

In these lecture notes, we restrict our attention to quantum field theories in two space-time dimensions, and we want to describe the topological sector of symmetries associated to such a theory. This is relatively easy to do, as 2d theories can only have codimension-1 defects, i.e.\ lines, and codimension-2 defects, i.e.\ local operators. We will see how the topological sector is captured by a \textit{fusion category}, which emerges naturally as the most convenient mathematical framework to describe topological lines and local operators in the theory.\footnote{In doing this, we assume the absence of topological local operators besides the identity. With multiple topological local operators, the symmetry is described by a multi-fusion, rather than fusion, category.} 

An important point is that our discussion will also restrict to \textit{finite} symmetries. In the case of invertible symmetries, this means restricting to finite groups, while in the case of non-invertible symmetries it means restricting to a finite set of symmetry generators. 

\subsubsection{Fusion category basics}

We claimed the symmetries of a 2d QFT $\fT$ are described by a (unitary) fusion category $\cC$, which is also called the \textit{symmetry category}. So let us describe what this means. For a standard maths reference on the topic, see \cite{EGNO}. For a physicist's introduction, see e.g.\ \cite{Bhardwaj:2017xup,Chang:2018iay, Barkeshli:2014cna}. 

A category $\mathcal{C}$ consists of \textit{objects} and maps (or \textit{arrows}) between objects, which are called \textit{morphisms}. When specifying $\cC$ as the symmetry of $\fT$, we assign a topological line $D_1^a$ to each of the objects $a \in \cC$. Actually, in the rest of these notes we will often forget the distinction between $D_1^a$ and $a$, and we will simply use the latter to denote a topological line and use the terms line/object interchangeably. We also have topological operators sitting at the junction of lines. For example, consider a local operator at the junction of $a$ and $b$, which we can denote by
\begin{equation}
    \cO^{a,b}: a \rightarrow b \quad \text{or}\quad \cO^{a,b} \in \text{Hom}(a,b) \,.
\end{equation}
\begin{equation}
\begin{tikzpicture}
\draw[thick,->-] (0,0) -- (2,0);
\draw[thick,->-] (2,0) -- (4,0);
\draw[fill=black] (2,0) ellipse (0.08 and 0.08);
\node at (1,-0.5) {$a$};
\node at (3,-0.5) {$b$};
\node[] at (2,0.5) {$\cO^{a,b}$};
\end{tikzpicture}
\end{equation}
Such an operator corresponds to a morphism in the fusion category. The set Hom$(a,b)$ is a complex vector space.

An object $a$ in the category is called \textit{simple} if its 1-endomorphism space is 1-dimensional, i.e.\ it is just given by $\mathbb{C}$: Hom$(a,a) \simeq \mathbb{C}$.  We will consider categories with a finite number of (isomorphism classes of) simple objects.
A fusion category is also \textit{semi-simple}, which means  every object can be written as a finite direct sum of simple objects, i.e.\ admits a decomposition
\begin{equation}
    x = \bigoplus_{a} n_a \, a \quad \text{with } a \text{ simple } \,.
\end{equation}
All the categories we will encounter are going to be of this type. We also assume the identity $1$ to be simple, i.e.\ Hom$(1,1)=\mathbb C$. Physically, we can interpret this condition as saying that there is only the topological identity operator in the theory of interest. We also have that for two simple objects $a, b$ in $\cC$
\begin{equation}
    \text{Hom}(a,b)=
    \begin{cases}
          \mathbb{C} &\qquad  a\cong b \\
          0 \quad  &\qquad a \ncong b
    \end{cases}
\end{equation}
that is, there are no nonzero morphisms between distinct simple objects. This is known as Schur's lemma. 

A \textit{functor} is a map between two categories. A monoidal category is then defined as a category equipped with a functor 
\begin{equation}
    \otimes: \cC \times \cC \rightarrow \cC \,,
\end{equation}
which provides the category with a tensor product structure (or \textit{fusion} structure). Physically, the fusion corresponds to bringing two lines parallel and considering them as a single operator. There must be an \textit{identity} object $1$ (which is simple) that acts as the identity for the tensor product. The objects in $\cC$ satisfy fusion rules of the form
\begin{equation}\label{fusion_ring}
a \otimes b \cong \bigoplus_{c} N_{ab}^c \; c \,, \quad N_{ab}^c \in \mathbb{N} \,.
\end{equation} 
The coefficients $N_{ab}^c$ are called fusion coefficients and they are non-negative integers corresponding to the dimension of the junction vector space $V_{ab}^c := \text{Hom}(a\otimes b,c)$
\begin{equation}\label{eq:fusion_basis}
\begin{tikzpicture}
    \draw [thick,->-] (-1,-1) -- (0,0);
    \draw[thick,->-] (1,-1) -- (0,0);
    \draw[thick, ->-] (0,0) -- (0,1);
    \node[below] at (-1,-1) {$a$};
    \node[below] at (1,-1) {$b$};
    \node[above] at (0,1) {$c$};
    \draw [fill=black] (0,0) ellipse (0.05 and 0.05);
    \node[right] at (0.2,0) {$\mu \in V_{ab}^c $}; 
    \node at (6,0) {dim$(V_{ab}^c)= N_{ab}^c$} ;
\end{tikzpicture}    \,.
\end{equation}
We also have splitting junctions 
\begin{equation}
\begin{tikzpicture}
    \draw[thick,->-]  (0,0) -- (-1,1);
    \draw[thick,->-]  (0,0) -- (1,1);
    \draw[thick, ->-] (0,-1) -- (0,0);
    \node[above] at (-1,1) {$a$};
    \node[above] at (1,1) {$b$};
    \node[below] at (0,-1) {$c$};
    \draw [fill=black] (0,0) ellipse (0.05 and 0.05);
    \node[right] at (0.2,0) {$\mu^\dagger \in V_{c}^{ab} $}; 
\end{tikzpicture}    \,.
\end{equation}
The basis vectors $\mu$ and $\mu^\dagger$ are usually chosen such that the following completeness and orthogonality relations are satisfied
\begin{equation}\label{eq:orth_comp_basis}
\begin{tikzpicture}
\begin{scope}[shift={(0,0)}]
    \draw[thick,->-]  (0,0) -- (0,1.5); 
    \draw[thick,->-]  (1,0) -- (1,1.5); 
    \node at (0,-0.25) {$a$};
    \node at (1,-0.25) {$b$};
    \node at (2.5,0.75) {$= \sum_{c,\mu} \sqrt{\frac{d_c}{d_a d_b}}$};
\end{scope} 
\begin{scope}[shift={(4,0)}]
\draw[thick,->-] (0.5,0.5) -- (0.5,1);
\draw[thick,->-] (0,0) -- (0.5,0.5); 
\draw[thick,->-] (1,0) -- (0.5,0.5);
\draw[thick,->-] (0.5,1) -- (0,1.5); 
\draw[thick,->-] (0.5,1) -- (1,1.5); 
\node at (0,-0.25) {$a$};
\node at (1,-0.25) {$b$};
\node at (0,1.75) {$a$};
\node at (1,1.75) {$b$};
\node at (0.15,0.75) {$c$};
\draw [fill=black] (0.5,0.5) ellipse (0.05 and 0.05);
\draw [fill=black] (0.5,1) ellipse (0.05 and 0.05);
\node at (0.85,0.5) {\footnotesize $\mu$};
\node at (0.85,1) {\footnotesize $\mu^\dagger$};
\end{scope}
\begin{scope}[shift={(8,0)}]
\draw[thick,->-] (0,0) -- (0,0.5); 
\draw[thick,->-] (0,1) -- (0,1.5); 
\draw[thick,->-] (0,0.5) arc[start angle=-90, end angle=90, radius=0.25];
\draw[thick,->-] (0,0.5) arc[start angle=270, end angle=90, radius=0.25];
\draw [fill=black] (0,0.5) ellipse (0.05 and 0.05);
\draw [fill=black] (0,1) ellipse (0.05 and 0.05);
\node at (2.25,0.75) {$= \delta_{cd} \, \delta_{\mu\nu} \sqrt{\frac{d_a d_b}{d_c}}$};
\draw[thick,->-] (4,0) -- (4,1.5); 
\node at (0,-0.25) {$c$};
\node at (4,-0.25) {$c$};
\node at (0,1.75) {$d$};
\node at (-0.5,0.75) {$a$};
\node at (0.5,0.75) {$b$};
\node at (0.25,0.35) {\footnotesize $\nu$};
\node at (0.25,1.1) {\footnotesize $\mu$};
\end{scope} 
\end{tikzpicture}    \,.
\end{equation}
Here, $d_a$ is known as the \textit{quantum dimension} of the line $a$. This is defined by considering a loop formed by $a$. Generally, in the absence of other operators, this loop can be shrunken to zero, at the cost of changing the partition function by a number $d_a > 0$
\begin{equation}\label{eq:q_dim}
\begin{tikzpicture}
\draw[thick,->-] (0,0) ellipse (0.5 and 0.5);
\node at (-1,0) {$a$};
\node at (2,0) {$  = $ dim$(a) = d_a$};
\end{tikzpicture}
\end{equation}
Let us denote by $[a]$ the isomorphism classes of simple objects in the symmetry category. We then define the total dimension of the symmetry category as $\text{dim}(\mathcal{C}) = \sqrt{\sum_{[a]}  d_a^2}$.

We also assume a condition that mathematically is known as \textit{rigidity}. This means that every line $a$ has a unique \textit{dual} $\bar{a}$ such that $a \otimes \bar{a} = 1 \oplus \dots$, i.e.\ their fusion rule contains the identity operator. Physically, we can think of $\bar{a}$ as the orientation-reversal of the line $a$: basically, we can replace $a$ by $\overline{a}$ at the expense of flipping the line orientation. 
We further assume that the identification \(\overline{\overline a}\cong a\) can be made consistently for all objects \(a\), in a way compatible with morphisms and tensor products. A category equipped with such a consistent choice is called \textit{pivotal}.
The rigidity structure provides two morphisms 
\begin{equation}
    \text{ev}_a : \bar{a} \otimes a \rightarrow 1 \,, \quad \text{coev}_a: 1 \rightarrow a \otimes \bar{a} \,, 
\end{equation}
known as the \textit{evaluation} and \textit{coevaluation} respectively. Physically, we can think of the coevaluation as creating a pair of $a,\overline{a}$ out of the vacuum (the identity line) and the evaluation as annihilating a pair $\overline{a},a$ into the vacuum. These have to obey a consistency condition (the so-called zig-zag identity) that ensures that a line $a$ with two folds (obtained by composing ev$_a$ with coev$_a$ ) can be straightened. The quantum dimension of the line $a$ can then be formulated more precisely by constructing a loop via the composition of a coevaluation and evaluation morphisms. Notice that coev$_a:1 \rightarrow a \otimes \overline{a} $ cannot be composed directly with ev$_a:\overline{a} \otimes a \rightarrow 1$: to close the loop we would need some map $a \otimes \overline{a} \rightarrow 1$. This is provided by ev$_{\overline{a}}:\overline{\overline{a}} \otimes \bar{a} \rightarrow 1 $ by using the pivotal structure. Finally, notice this creates a clockwise loop of $a$, which gives a quantum dimension dim$_c (a)$. We could use an analogous procedure to create a counter-clockwise loop of $a$ (or equivalently a clockwise loop of $\overline{a}$), which gives dim$_{cc} (a)$. We will assume a property called \textit{sphericity} which states that the two quantum dimensions agree, and therefore a single unambiguously defined quantum dimension exists
\begin{equation}
    \text{dim}_c(a) =  \text{dim}_{cc}(a) :=\text{dim}(a)\,.
\end{equation}

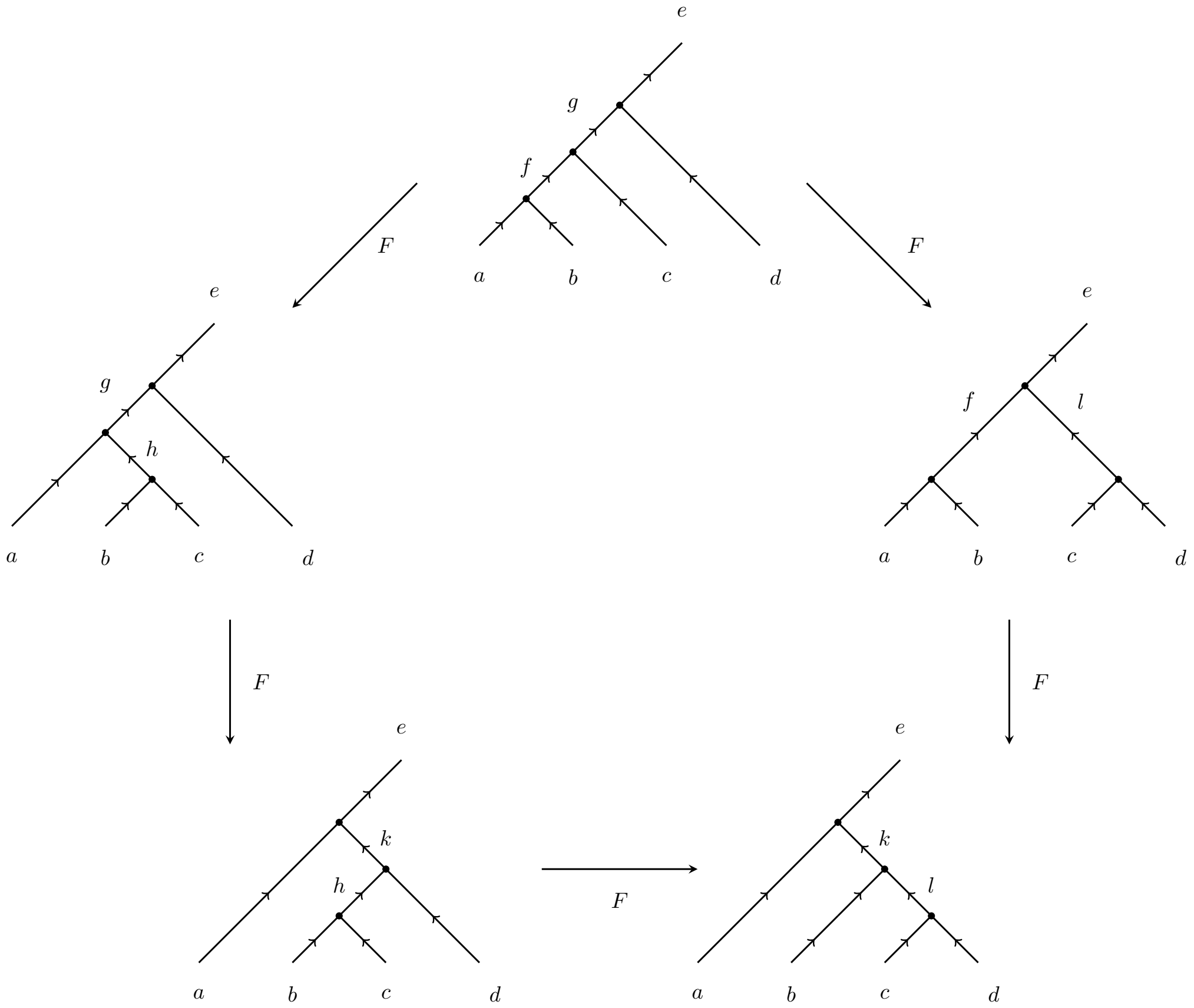
\begin{figure}
\centering
\scalebox{0.7}{
\begin{tikzpicture}
\begin{scope}[shift={(0,0)}]
\draw [thick,->-] (1.5,-7) -- (2.25,-6.25);
\draw [thick,->-] (4.5,-7) -- (3,-5.5);
\draw [thick,->-] (2.25,-6.25) -- (3,-5.5);
\draw [thick,->-] (3,-7) -- (2.25,-6.25);
\draw [thick,->-] (3,-5.5) -- (3.75,-4.75);
\draw [thick,->-] (3.75,-4.75) -- (4.75,-3.75);
\draw [thick,->-] (6,-7) -- (3.75,-4.75);
\node[] at (1.5,-7.5) {$a$};
\node[] at (3,-7.5) {$b$};
\node[] at (4.5,-7.5) {$c$};
\node[] at (4.75,-3.25) {$e$};
\node[] at (6.25,-7.5) {$d$};
\node[] at (2.25,-5.75) {$f$};
\node[] at (3,-4.75) {$g$};
\draw [fill=black] (3.75,-4.75) ellipse (0.05 and 0.05);
\draw [fill=black] (2.25,-6.25) ellipse (0.05 and 0.05);
\draw [fill=black] (3,-5.5) ellipse (0.05 and 0.05);
\end{scope}
\draw [thick,-stealth](0.5,-6) -- (-1.5,-8);
\node[] at (0,-7) {$F$};
\begin{scope}[shift={(-7.5,-4.5)}]
\draw [thick,->-] (1.5,-7) -- (3,-5.5);
\draw [thick,->-] (4.5,-7) -- (3.75,-6.25);
\draw [thick,->-] (3.75,-6.25) -- (3,-5.5);
\draw [thick,->-] (3,-7) -- (3.75,-6.25);
\draw [thick,->-] (3,-5.5) -- (3.75,-4.75);
\draw [thick,->-] (3.75,-4.75) -- (4.75,-3.75);
\draw [thick,->-] (6,-7) -- (3.75,-4.75);
\node[] at (1.5,-7.5) {$a$};
\node[] at (3,-7.5) {$b$};
\node[] at (4.5,-7.5) {$c$};
\node[] at (4.75,-3.25) {$e$};
\node[] at (6.25,-7.5) {$d$};
\node[] at (3.75,-5.75) {$h$};
\node[] at (3,-4.75) {$g$};
\draw [fill=black] (3.75,-4.75) ellipse (0.05 and 0.05);
\draw [fill=black] (3,-5.5) ellipse (0.05 and 0.05); 
\draw [fill=black] (3.75,-6.25) ellipse (0.05 and 0.05);
\end{scope}
\draw [thick,-stealth](-2.5,-13) -- (-2.5,-15);
\node[] at (-2,-14) {$F$};
\begin{scope}[shift={(-4.5,-11.5)}]
\draw [thick,->-] (1.5,-7) -- (3.75,-4.75);
\draw [thick,->-] (4.5,-7) -- (3.75,-6.25);
\draw [thick,->-] (3.75,-6.25) -- (4.5,-5.5);
\draw [thick,->-] (3,-7) -- (3.75,-6.25);
\draw [thick,->-] (3.75,-4.75) -- (4.75,-3.75);
\draw [thick,->-] (6,-7) -- (4.5,-5.5);
\draw [thick,->-] (4.5,-5.5) -- (3.75,-4.75);
\node[] at (1.5,-7.5) {$a$};
\node[] at (3,-7.5) {$b$};
\node[] at (4.5,-7.5) {$c$};
\node[] at (4.75,-3.25) {$e$};
\node[] at (6.25,-7.5) {$d$};
\node[] at (4.5,-5) {$k$};
\node[] at (3.75,-5.75) {$h$};
\draw [fill=black] (3.75,-4.75) ellipse (0.05 and 0.05);
\draw [fill=black] (4.5,-5.5) ellipse (0.05 and 0.05);
\draw [fill=black] (3.75,-6.25) ellipse (0.05 and 0.05);   
\end{scope}
\draw [thick,-stealth](6.75,-6) -- (8.75,-8);
\node[] at (8.5,-7) {$F$};
\begin{scope}[shift={(6.5,-4.5)}]
\draw [thick,->-] (1.5,-7) -- (2.25,-6.25);
\draw [thick,->-] (4.5,-7) -- (5.25,-6.25);
\draw [thick,->-] (2.25,-6.25) -- (3.75,-4.75);
\draw [thick,->-] (3,-7) -- (2.25,-6.25);
\draw [thick,->-] (3.75,-4.75) -- (4.75,-3.75);
\draw [thick,->-] (5.25,-6.25) -- (3.75,-4.75);
\draw [thick,->-] (6,-7) -- (5.25,-6.25);
\node[] at (1.5,-7.5) {$a$};
\node[] at (3,-7.5) {$b$};
\node[] at (4.5,-7.5) {$c$};
\node[] at (4.75,-3.25) {$e$};
\node[] at (6.25,-7.5) {$d$};
\node[] at (2.85,-5) {$f$};
\node[] at (4.65,-5) {$l$};
\draw [fill=black] (5.25,-6.25) ellipse (0.05 and 0.05);
\draw [fill=black] (3.75,-4.75) ellipse (0.05 and 0.05);
\draw [fill=black] (2.25,-6.25) ellipse (0.05 and 0.05);
\end{scope}
\draw [thick,-stealth](2.5,-17) -- (5,-17);
\node[] at (3.75,-17.5) {$F$};
\begin{scope}[shift={(3.5,-11.5)}]
\draw [thick,->-] (1.5,-7) -- (3.75,-4.75);
\draw [thick,->-] (4.5,-7) -- (5.25,-6.25);
\draw [thick,->-] (3.75,-6.25) -- (4.5,-5.5);
\draw [thick,->-] (3,-7) -- (3.75,-6.25);
\draw [thick,->-] (3.75,-4.75) -- (4.75,-3.75);
\draw [thick,->-] (6,-7) -- (5.25,-6.25);
\draw [thick,->-] (5.25,-6.25) -- (4.5,-5.5);
\draw [thick,->-] (4.5,-5.5) -- (3.75,-4.75);
\node[] at (1.5,-7.5) {$a$};
\node[] at (3,-7.5) {$b$};
\node[] at (4.5,-7.5) {$c$};
\node[] at (4.75,-3.25) {$e$};
\node[] at (6.25,-7.5) {$d$};
\node[] at (4.5,-5) {$k$};
\node[] at (5.25,-5.75) {$l$};
\draw [fill=black] (3.75,-4.75) ellipse (0.05 and 0.05);
\draw [fill=black] (4.5,-5.5) ellipse (0.05 and 0.05); 
\draw [fill=black] (5.25,-6.25) ellipse (0.05 and 0.05);
\end{scope}
\draw [thick,-stealth](10,-13) -- (10,-15);
\node[] at (10.5,-14) {$F$};
\end{tikzpicture}}
\caption{The pentagon equation: following the two distinct paths for the fusion of the four lines $a,b,c,d$ into $e$ must give the same result. \label{fig:pentagon}}
\end{figure}

The tensor product is associative up to a natural isomorphism called the \textit{associator}
\begin{equation}
    \alpha(a,b,c): (a \otimes b) \otimes c \rightarrow   a \otimes (b \otimes c) \,.
\end{equation}
After choosing a basis for the junction vector spaces as in \eqref{eq:fusion_basis}, this can be written as a matrix known as the $F$-symbol:
\begin{equation}\label{eq:F-symbol}
\begin{tikzpicture}
\begin{scope}[shift={(0,0)}]
\draw[thick,->-] (-2.5,-1.5) -- (-1.5,-0.5);
\draw[thick,->-] (-0.5,-1.5) -- (-1.5,-0.5);
\draw[thick,->-] (-1.5,-0.5) -- (-0.5,0.5);
\draw[thick,->-] (1.5,-1.5) -- (-0.5,0.5);
\draw[thick,->-] (-0.5,0.5) -- (-0.5,2);
\draw [fill=black] (-1.5,-0.5) ellipse (0.05 and 0.05);
\draw [fill=black] (-0.5,0.5) ellipse (0.05 and 0.05);
\node[] at (-1.75,-0.5) {$\mu$};
\node[] at (-0.75,0.5) {$\nu$};
\node at (-2.5,-1.75) {$a$};
\node at (-0.5,-1.75) {$b$};
\node at (1.5,-1.75) {$c$};
\node at (-0.5,2.25) {$d$};
\node at (-1.25,0.2) {$x$};
\node at (2.25,0.5) {= \quad $\sum_{y,\rho,\sigma}\,(F_{d}^{abc})_{(x,\mu,\nu),(y,\rho,\sigma)}$};
\end{scope}
\begin{scope}[shift={(6,0)}]
\draw[thick,->-] (-2.5,-1.5) -- (-0.5,0.5);
\draw[thick,->-] (-0.5,-1.5) -- (0.5,-0.5);
\draw[thick,->-] (1.5,-1.5) -- (0.5,-0.5);
\draw[thick,->-] (0.5,-0.5) -- (-0.5,0.5);
\draw[thick,->-] (-0.5,0.5) -- (-0.5,2);
\draw [fill=black] (0.5,-0.5) ellipse (0.05 and 0.05);
\draw [fill=black] (-0.5,0.5) ellipse (0.05 and 0.05);
\node[] at (0.25,-0.5) {$\rho$};
\node[] at (-0.75,0.5) {$\sigma$};
\node at (-2.5,-1.75) {$a$};
\node at (-0.5,-1.75) {$b$};
\node at (1.5,-1.75) {$c$};
\node at (-0.5,2.25) {$d$};
\node at (0.3,0.2) {$y$};
\end{scope}
\end{tikzpicture}
\end{equation}
The $F$-symbols have to satisfy a consistency condition, the famous \textit{pentagon identity}, that ensures that two distinct ways of applying them in the fusion of four lines give the same result. See Figure \ref{fig:pentagon}, where to keep the picture not too cluttered, we are suppressing the junction vector space labels. 
Explicitly, the pentagon identity reads 
\begin{equation}
    \sum_\delta [F^{fcd}_e]_{(g,\beta,\gamma)(l,\nu,\delta)} [F^{abl}_e]_{(f,\alpha,\delta)(k,\mu,\lambda)} =  \sum_{h,\sigma,\psi,\rho} [F^{abc}_g]_{(f,\alpha,\beta)(h,\psi,\sigma)} [F^{ahd}_e]_{(g,\sigma,\gamma)(k,\rho,\lambda)} [F^{bcd}_k]_{(h,\psi,\rho)(l,\nu,\mu)} \,.
\end{equation}
Many familiar examples of fusion categories are multiplicity-free, i.e.\ $N_{ab}^c \in \{ 0,1\} $ for all simple objects $a,b,c \in \cC$. In this case, we can suppress the vector space indices, and the above equation simplifies to 
\begin{equation}\label{eq:pentagon_simple}
    [F^{fcd}_e]_{gl} [F^{abl}_e]_{fk} =  \sum_{h} [F^{abc}_g]_{fh} [F^{ahd}_e]_{gk} [F^{bcd}_k]_{hl} \,.
\end{equation}
 For a given set of fusion rules, the possible solutions to the pentagon identity are finite (up to gauge equivalence), something known as \textit{Ocneanu's rigidity} \cite{Etingof:2002vpd}. Notice that the fusion rules and the $F$-symbols specify fully the fusion category. 

A final word on the assumption that $\cC$ is \textit{unitary}. Physically, this is inherited from reflection positivity of the underlying QFT; mathematically, every morphism $\mu \in \text{Hom}(a,b)$ acquires an adjoint $\mu^\dagger \in \text{Hom}(b,a)$ with $\mu^\dagger \circ \mu \in \text{Hom}(a,a)$ required to be positive semi-definite. Two consequences of unitarity are particularly relevant for us: the $F$-symbols are unitary matrices, and the quantum dimensions are real with
$d_a \geq 1$. A unitary fusion category is moreover automatically spherical.

\subsubsection{Examples}\label{sec:cat_examples}

\paragraph{Group symmetry.} Consider a theory $\fT$ with a finite flavour symmetry group $G$. What is the associated symmetry category $\cC$? The simple objects correspond to topological line defects labelled by $G$ elements
\begin{equation}
    D_1^g \quad , \quad g \in G \,.
\end{equation}
The tensor product follows the multiplication structure of $G$
\begin{equation}
    D_1^g \otimes D_1^{g'} = D_1^{gg'} \quad g , g', gg' \in G \,.
\end{equation}
Here dim$(g) = 1$ $\forall g \in G$: every line that is invertible has quantum dimension 1. Hence the total quantum dimension is $\sqrt{|G|}$. 

There are no nonzero 1-morphisms $D_0^{g,g'}$ between two distinct simple objects. We also have 
\begin{equation}
    \text{Hom} (D_1^g, D_1^g) = \mathbb{C}
\end{equation}
corresponding to the fact that we have the (trivial) identity operator living on each line. A general object in the category is given by 
\begin{equation}
    D_1^V = \bigoplus_{g \in G} n_g D_1^g\;, \quad n_g \in \mathbb{N} \,.
\end{equation}
This is equivalent to the category of $G$-graded vector spaces $\cC \cong \VecCat_G$, since a general object in $\VecCat_G$ is 
\begin{equation}
    V = \oplus_{g \in G} V_g
\end{equation}
where we identify $V_g = \mathbb{C}^{n_g}$. 

We can also consider a theory with an anomalous $G$ symmetry, for which we denote the corresponding category $\cC = \VecCat^\omega_G$.
In category language, this corresponds to the associator being non-trivial, which means that rearranging a network of $G$ topological lines can produce some phases. Consider the $F$-symbol defined in \eqref{eq:F-symbol}. In the case of $G$-symmetry, this is fully specified by the labelling of the three initial lines, as everything is fixed by group multiplication. Therefore, we write $F = \omega(g_1,g_2,g_3)$. Such a function is known  as a group 3-cochain which we take to be valued in $U(1)$, i.e.\ $\omega \in C^3(G,U(1))$.  The pentagon identity \eqref{eq:pentagon_simple} now reads 
\begin{equation}
    \omega(g_1,g_2,g_3) \omega(g_1,g_2 g_3,g_4) \omega (g_2,g_3,g_4) = \omega(g_1g_2,g_3,g_4) \omega(g_1,g_2,g_3 g_4) \,.
\end{equation}
In general, a $U(1)$-valued $p$-group-cochain $\alpha_p$ on $G$ is a function $\alpha_p:~G^p\rightarrow U(1)$. Let us now define a \textit{differential} $\delta$ that maps $\alpha_p$ to a $U(1)$-valued $(p+1)$-group-cochain on $G$
\begin{equation}
\begin{aligned}  \delta\alpha_p(g_1,g_2,\cdots,g_{p+1})=&\alpha_p(g_2,g_3,\cdots,g_{p+1})\alpha_p^{s(p+1)}(g_1,g_2,\cdots,g_p)\\
&\prod_{i=1}^p\alpha_p^{s(i)}(g_1,g_2,\cdots,g_{i-1},g_ig_{i+1},g_{i+2},g_{i+3}\cdots,g_{p+1})\,,
\end{aligned} 
\end{equation}
where $s(n)=(-1)^n$, i.e.\ we take $\alpha_p$ for even $i$ and $\alpha_p^{-1}$ for odd $i$. In this language, the pentagon identity becomes 
\begin{equation}
    \delta \omega(g_1,g_2,g_3,g_4) = 1 \,.
\end{equation}
A cochain satisfying the above equation is called a \textit{cocycle}.
Additionally, we have  the freedom of changing the junction operators between two symmetry lines $g_1$ and $g_2$, i.e.\ redefine the corresponding Hom spaces, which is called a \textit{gauge transformation}\footnote{This is true more generally in any fusion category. In this case  $\mu \in V_{ab}^c$ gets mapped to $\sum_{\nu=1}^{N_{ab}^c} (U_{ab}^c)_{\mu\nu} \, \nu$.}
\begin{equation}
\cO(g_1,g_2)\rightarrow\beta(g_1,g_2)\cO(g_1,g_2),\qquad \beta(g_1,g_2)\in U(1) \,.
\end{equation}
One can check that this modifies the $F$-symbol as 
\begin{equation}
    \omega(g_1,g_2,g_3) \rightarrow \omega(g_1,g_2,g_3) \, \delta \beta(g_1, g_2, g_3) \,,
\end{equation}
so that besides being closed with respect to the differential $\delta$, $\omega$ is also defined up to \textit{exact} cocycles, that is cocycles of the form $\delta$(something). We can define the $p$-th \textit{cohomology group} $H^p(G,U(1))$ of closed cochains (cocycles) modulo exact cocycles. In conclusion, we learn that inequivalent choices of $F$-symbols for a discrete 0-form symmetry group $G$ in 2d are characterized by elements of its third group cohomology valued in $U(1)$
\begin{equation}
[\omega]\in H^3(G,U(1))\,.
\end{equation}

\paragraph{Rep symmetry.}

This is also a fusion category symmetry that appears very often, since (as we will see) it is related to the gauging of the symmetry $G$. It is denoted as $\cC = \Rep(G)$. Its simple objects correspond to irreducible representations of $G$
\begin{equation}
    \rho\,, \quad \rho \in \text{irrep}(G) \,.
\end{equation}
The monoidal structure is given by the tensor product of representations. A 1-morphism $\cO_{\rho, \rho'}$ between two simple objects correspond to an intertwiner between the two representations $\rho$ and $\rho'$. The quantum dimension of each simple object is given by the dimension of the corresponding representation. The dimension of the symmetry category is then given by 
\begin{equation}
    \text{dim}(\Rep(G)) = \sqrt{\sum_{[\rho]} \left( \text{dim}(\rho) \right)^2 }= \sqrt{|G|}
\end{equation}
using the standard formula for representations of finite groups.

When $G$ is abelian we have an equivalence of categories
\begin{equation}
    \VecCat_{\widehat{G}} = \Rep(G) \,,
\end{equation}
where $\widehat{G}$ is known as the Pontryagin dual group of $G$
\begin{equation}\label{eq:pontryagin}
    \widehat{G} =\{\text{group formed by homomorphisms $G\to U(1)$}\}\,.
\end{equation}
Indeed, irreducible representations of an abelian group $G$ are 1-dimensional and are equivalently homomorphisms
\begin{equation}
\phi:~G\to U(1) \,.
\end{equation}
Such homomorphisms are often referred to as \textit{characters}, and themselves form an abelian group, with the product operation being
\begin{equation}
(\phi\phi')(g)=\phi(g)\times\phi'(g)\in U(1)\,.
\end{equation}

\paragraph{Ising symmetry.}

The Ising fusion category $\cC = \Ising$ has three simple objects 
\begin{equation}
    \{ 1,\eta,\cN\}
\end{equation}
and non-trivial fusion rules 
\begin{equation}
    \eta \otimes \eta = 1  \,, \quad \eta \otimes \cN = \cN \otimes \eta = \cN \,, \quad \cN \otimes \cN = 1 \oplus \eta \,.
\end{equation}
By looking at the fusion rules, we can immediately see that $\eta$ is the generator of a standard $\Z_2$ symmetry, while $\cN$ clearly generates a non-invertible symmetry. 

Given this set of fusion rules, there are two possible solutions to the pentagon identity:
\begin{equation}
    F^{\eta \cN \eta}_\cN = F^{\cN \eta \cN}_\eta = -1 \,, \qquad F^{\cN \cN \cN}_\cN = \pm \frac{1}{\sqrt{2}}\begin{pmatrix}
        1 & 1 \\ 1 & -1
    \end{pmatrix} \,.
\end{equation}
All the other $F$-symbols are trivial. Typically, the $\Ising$ symmetry is assumed to be the one with $+1$ solution.

\begin{exercise}[label={Ex:fib}]
    Determine the $F$-symbols of the unitary Fibonacci fusion category $\mathcal C = \Fib$, which contains only two simple objects 1 and $\tau$ with non-trivial fusion rule $\tau \otimes \tau = 1 \oplus \tau$. Choosing the $F$-matrix to be real, this is completely determined up to a sign (which is a gauge choice). Hint: you need to consider only the case where $a=b=c=d=\tau$ and use the fact that all the other $F$s (involving one or more external legs labelled by the identity $1$) are trivial. 
\end{exercise}

\begin{solution}
    Part of the calculation can be found in \cite{Nayak:2008zza}. 
\end{solution}

\begin{exercise}
   Using the definition of quantum dimension as expectation value of a loop, show that the following relation is satisfied
   \begin{equation}
       d_a d_b = \sum_{c} N_{ab}^c \,d_c \,.
   \end{equation}
   Use this to show that our definition of quantum dimension agrees with the definition of quantum dimension $d_a$ as the largest eigenvalue of the matrix $[N_a]_b^c$. 
\end{exercise}

\begin{solution}
    The solution can be found in \cite{Simon:2023hdq}. 
\end{solution}

\subsection{Gaugings \& duality defects}\label{sec:gauging}

The topics treated at the beginning of this section are fairly standard. Regarding coupling to background gauge fields and gauging finite symmetries, discrete gauge theories and 't Hooft anomalies see e.g.\ \cite{Dijkgraaf:1989hb, Vafa:1989ih, Dijkgraaf:1989pz, Bais:1991pe, Chen:2011pg, Kapustin:2014zva, Kapustin:2014tfa, Barkeshli:2014cna,Tachikawa:2017gyf,Bhardwaj:2017xup,Monnier:2019ytc}. For pioneering works on topological defect lines in (conformal) field theory see \cite{Verlinde:1988sn,Moore:1988qv, Oshikawa:1996dj,Petkova:2000ip}. A sample of the earlier works regarding duality defects and generalisation of symmetries towards non-invertible ones is \cite{Fuchs:2002cm, Frohlich:2004ef,Frohlich:2006ch, Fuchs:2007tx,Frohlich:2009gb,Carqueville:2012dk,Brunner:2013ota}. 

\subsubsection{Background gauge fields}

A standard thing we can do if we have a theory $\fT$ with symmetry $G$ is to couple the theory to a \textit{background gauge field} for the symmetry. By background gauge field we mean a  fixed, non-dynamical, field on spacetime that is not summed over in the path integral (while a gauge field is a dynamical field being summed over in the path integral).

For example, for a continuous $U(1)$ symmetry, we can introduce a background 1-form field $A$, with $F = dA$ a closed 2-form, and gauge transformations for the background field $A \rightarrow A + d \lambda$. The partition function $Z[A]$ with the background gauge field turned on has then the additional term
\begin{equation}
    \int d^d x A_\mu(x) j^\mu(x)= \int A \wedge \star j\,,
\end{equation}
where $j^\mu$ is the Noether current for the $G=U(1)$ $0$-form symmetry. 

How does this change for finite symmetries? In some sense the situation simplifies, as discrete gauge fields must always be  flat, that is they have no analogue of the field strength $F$.\footnote{Essentially, the discreteness leaves no room for infinitesimal transformations. Consequently, the holonomy $e^{i\oint_\gamma A}$ must remain constant under any continuous deformation of the path $\gamma$. It follows that the holonomy around every contractible loop $\gamma = \partial D$ is the identity, which is the defining property of a flat connection: $e^{i\oint_\gamma A} = e^{i\oint_{D} dA} = 1 \rightarrow dA=0$. All non-trivial information in the background field is thus captured by the global holonomies around non-contractible cycles, characterized by homomorphisms $\varphi: \pi_1(M_d) \rightarrow G$. } This also means that all the information stored in the background gauge fields can equivalently be expressed by decorating the manifold where the theory is defined by topological defects of the symmetry. Let us spell out what we mean more precisely. Since $A$ is flat,  all it encodes is a holonomy $g_\gamma \in G$ for each non-trivial 1-cycle $\gamma \subset M_d$.  The defect network reproduces exactly this data. Take $\Sigma = \bigcup_i \Sigma_i$, a union of codimension-1 sheets, each co-oriented (equipped with a choice of normal direction) and each labelled by a group element $g_i$, with the labels fusing to
the identity at every junction. The physical content of a sheet labelled $g$ is that any operator carried through it, along the
normal direction, is acted on by $g$ (and by $g^{-1}$ if carried in the opposite direction). So to read off the holonomy of the corresponding gauge field along $\gamma$, one simply transports a probe once around $\gamma$ and multiplies in order the group elements of the sheets it crosses.

More concretely, to describe a discrete gauge field for a $0$-form symmetry we need an analogue
of a $1$-form on spacetime. To do this, we use the language of cochains with values in $G$ defined
on a triangulation of spacetime.\footnote{A triangulation of a $d$-dimensional manifold $M_d$ is a
decomposition of $M_d$ into $d$-simplices glued along their faces, together with an ordering of the vertices.} We assume here that our symmetry group $G$ is
abelian. The background gauge field $A_1$ (where the subscript stands for $1$-form) is then a
$G$-valued $1$-cochain, $A_1\in C^1(M_d,G)$, i.e.\ an assignment of a group element to every
$1$-simplex of the triangulation. The discrete analogue of the exterior derivative is the
coboundary $\delta: C^p\to C^{p+1}$, and the analogue of the wedge product is the cup product
$\cup: C^p\times C^q\to C^{p+q}$.

As we have seen, a background field for a finite symmetry must be flat, which in this language
reads $\delta A_1=0$, i.e.\ $A_1$ is a cocycle. A convenient way to impose this condition is to
introduce a Lagrange multiplier $B_{d-2}\in C^{d-2}(M_d,\widehat G)$, a $(d-2)$-cochain valued in
the Pontryagin dual group $\widehat G$ defined in \eqref{eq:pontryagin}, and to sum over it in the
path integral with weight
\begin{equation}
  \exp\Big(2\pi i\int_{M_d} A_1\cup\delta B_{d-2}\Big)\,.
  \label{eq:BF-multiplier}
\end{equation}
Here the cup product uses the canonical pairing between $G$ and its characters,
\begin{equation}
  \langle\,\cdot\,,\cdot\,\rangle: G\times\widehat G\to \mathbb{R}/\mathbb{Z}\,,\qquad
  \langle g,\chi\rangle=\alpha \quad\text{if}\quad \chi(g)=e^{2\pi i\alpha}\,.
\end{equation}
After integrating by parts, the sum over $B_{d-2}$ produces a delta function that sets $\delta A_1=0$. Notice that $A_1$ itself
is not summed over: it is still a background field, and $B_{d-2}$ only serves to impose flatness.
If we also summed over $A_1$, \eqref{eq:BF-multiplier} would become the action of a \textit{discrete
gauge theory}; we will come back to this when we discuss gauging in Section~\ref{sec:gauging_actual}. Gauge transformations of the background field act as
\begin{equation}
  A_1\to A_1+\delta\lambda_0\,,
\end{equation}
for $G$-valued $0$-cochains $\lambda_0$. Since $\delta^2=0$, they preserve the flatness condition.
We conclude that background gauge fields for a finite abelian symmetry $G$ are cocycles modulo
coboundaries, i.e.\ they are classified by the cohomology group $H^1(M_d,G)$.

\begin{figure}[h]
\centering
\scalebox{0.8}{
\begin{tikzpicture}
\draw [thick](0,1.25) -- (0,-0.5) (0,-0.5) -- (-1.5,-3) (0,-0.5) -- (1.5,-3);
\draw [thick,purple](-1.5,0) -- (0,-2) -- (1.5,0) --cycle;
\draw [thick](-1.5,-3) -- (1.5,-3);
\draw [thick,purple](0,-2) -- (0,-4);
\end{tikzpicture}
}
\caption{Local pieces of two triangulations in $d=2$, shown in purple and black, that are dual to each other. Note that 2-simplices (or faces) of one of the triangulations correspond to 0-simplices (or vertices) of the other triangulation, in the sense that each face of a triangulation contains a single vertex of the other triangulation. Similarly, the 1-simplices (or edges) are in a one-to-one correspondence, in the sense that an edge of a triangulation intersects precisely one edge of the other triangulation.}
\label{dtri}
\end{figure}
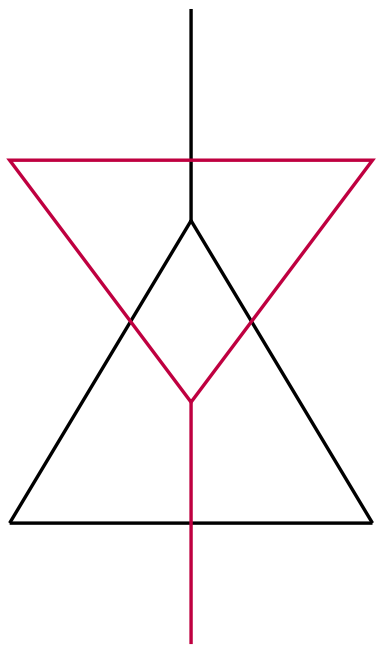

As we introduced before, the background gauge field $A_1$ can be equivalently described by a network of codimension-1 topological defects generating the symmetry $G$. This boils down mathematically to Poincaré duality, which provides an isomorphism 
\begin{equation}
    H^1(M_d,G) \cong H_{d-1}(M_d,G) \,,
\end{equation}
where on the left is the class of the gauge field $A_1$ and on the right the homology class of the defect $\Sigma_{d-1}$. Let us now see this more concretely in $d=2$, which is the dimension we are working with in these lectures. Recall that $A_1$ is defined in terms of a triangulation $\cT$ of spacetime. Then, we can equivalently describe the coupling of the theory to the symmetry as  topological defects that are placed in the dual triangulation $\widehat{\cT}$, see figure \ref{dtri}.  This is defined such that
\begin{itemize}
    \item  A vertex (or 0-simplex) of $\widehat{\cT}$ corresponds to a $2$-simplex of $\cT$, and is placed inside the $2$-simplex.
    \item An edge (or 1-simplex) $\hat{s}_1$ of $\widehat{\cT}$ corresponds to a $1$-simplex $s_1$ of $\cT$, and connects the two vertices of $\widehat{\cT}$ associated to the two $2$-simplices of $\cT$ sharing $s_1$. The edge $\hat{s}_1$ intersects exactly once  $s_1$.
    \item A face (or 2-simplex) $\hat{s}_2$ of $\widehat{\cT}$ corresponds to a $0$-simplex $s_0$ of $\cT$ which is contained inside the 2-simplex.
\end{itemize}
The network of topological defects is constructed as follows. The background gauge field $A_1$ is an assignment $A_1(s_1) = g \in G$ to every 1-simplex $s_1 \in \cT$. Given this, we decorate the corresponding 1-simplex $\hat{s}_1 \in \widehat{\cT}$ by the associated topological line defect $D_1^g$. The partition function $Z[A_1]$ in the presence of a background field is then the same as the correlation function of the corresponding network of topological defects.

\subsubsection{'t Hooft anomalies}

Just like background gauge fields describe networks of topological defects on spacetime, gauge transformations of background fields describe deformations of the topological defects, including local rearrangements of the network of topological defects. This can be expressed as a change of triangulation of the underlying manifold.

A pure 't Hooft anomaly of a $0$-form symmetry arises when a gauge transformation of a background gauge field $ A_1 \rightarrow \tilde{A}_1 =  A_1 + d \lambda_0$ does not leave the partition function invariant
\begin{equation}
    Z[\tilde{A}_1] \neq Z[A_1] \,, \quad Z[\tilde{A}_1] = Z[A_1] \times e^{-i \int \mathcal A[A_1,\lambda_0]} \,,
\end{equation}
such that $\mathcal A[A_1,0]=0$ and this cannot be fixed by adding a local counter-term to the action, which is a function of $A_1$. It is important to stress that these anomalies do not indicate any sickness of the theory, but are rather a feature of the symmetry that has several physical consequences.\footnote{This is to be contrasted with ABJ-type anomalies, which indicate that a global symmetry at the classical level fails to be a symmetry of the quantum theory, or even worse gauge anomalies, which signal that the theory is ill defined.}

\begin{figure}
    \centering
    \begin{tikzpicture}
    \begin{scope}[shift={(0,0)}]
        \draw[thick] (0,0) -- (0,2) -- (2,2) -- (2,0) -- (0,0);  
        \draw[thick] (0,0) -- (2,2);
        \draw[thick,purple] (2/3,4/3) -- (4/3,2/3); 
        \draw[thick,purple] (2/3,4/3) -- (2/3,7/3); 
        \draw[thick,purple] (-1/3,4/3) -- (2/3,4/3); 
        \draw[thick,purple] (4/3,2/3) -- (4/3,-1/3); 
        \draw[thick,purple] (4/3,2/3) -- (7/3,2/3); 
        \node at (3,1) {$\Longrightarrow$};
        \begin{scope}[shift={(4,0)}]
        \draw[thick] (0,0) -- (0,2) -- (2,2) -- (2,0) -- (0,0);  
        \draw[thick] (2,0) -- (0,2);
        \draw[thick,purple] (2/3,2/3) -- (4/3,4/3); 
        \draw[thick,purple] (2/3,2/3) -- (2/3,-1/3);
        \draw[thick,purple] (2/3,2/3) -- (-1/3,2/3);
        \draw[thick,purple] (4/3,4/3) -- (4/3,7/3);
        \draw[thick,purple] (4/3,4/3) -- (7/3,4/3);
        \end{scope}
    \end{scope}    
    \end{tikzpicture}
    \caption{A change of triangulation corresponds to an $F$-move on the topological network. If the phases it produces cannot be removed by redefining the junctions, i.e.\ if $[\omega]\neq0\in H^3(G,U(1))$, the theory cannot be coupled to the symmetry in a topologically invariant way.}
    \label{fig:triangulation}
\end{figure}
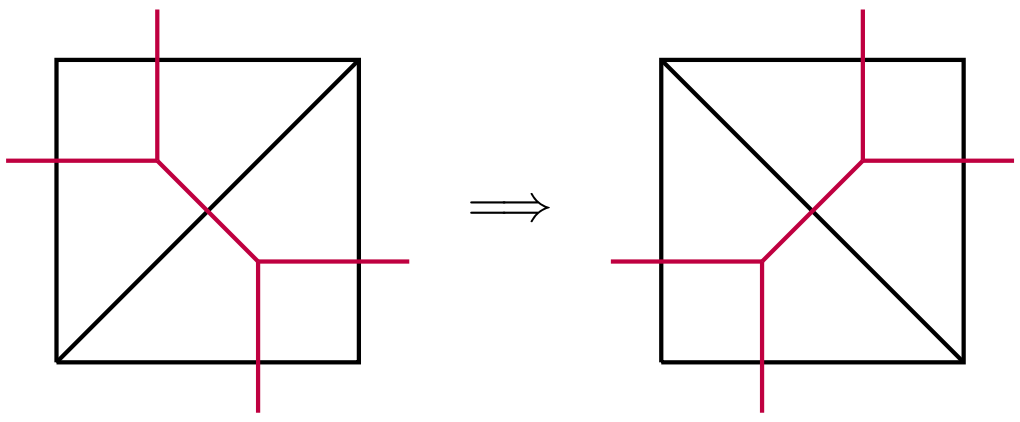

Consider now discrete symmetries. Above we discussed that gauge transformations of background fields are equivalent to deformations of topological defects generating these symmetries. Thus, an 't Hooft anomaly arises when such deformations are not topological and change the correlation functions. This is precisely what happens when performing an $F$-move as in \eqref{eq:F-symbol}, see figure \ref{fig:triangulation}. We then understand why we called the 3-cocycle $[\omega] \in H^3(G,U(1))$ associated to an $F$-move an anomaly. 
However, everything we said so far holds beyond the group case and is true for more general non-invertible symmetries. In this case, we don't have an explicit description of the background gauge fields as some cochains on space-time, and we literally think of them as the network of topological line defects we decorate our manifold with. Again, the $F$-symbol of a generic fusion category captures then some kind of 't Hooft anomaly of the theory. However, a non-trivial $F$-symbol does not by itself imply an anomaly: as we will see more precisely in Section~\ref{sec:gapped}, the correct criterion for the absence of an anomaly is the existence of a \textit{fiber functor}.

\subsubsection{Gaugings and dual symmetries}\label{sec:gauging_actual}

Gauging is the procedure of promoting the background field $A_1$ to a dynamical gauge field $a_1$. Concretely, this means that we sum over all possible \textit{gauge-inequivalent} backgrounds $A_1$. If we start with a theory $\fT$ with $G$ symmetry, we denote the gauged theory by $\fT / G$. The partition function of the gauged theory is
\begin{equation}\label{eq:gauging}
\begin{aligned}
Z_{\fT/G}\propto\sum_{[A_1]}Z_\fT[A_1],\qquad\quad&\text{$G $ discrete}\,,\\
Z_{\fT/G }\propto\int \cD[A_1]~~Z_\fT[A_1],\qquad&\text{$G $ continuous}\,.
\end{aligned}
\end{equation}
Notice that above procedure is sensible only if the choice of representatives is immaterial, i.e.\ if we have $Z[A_1] = Z[\tilde{A}_1]$, where $\tilde{A}_1$ is related to $A_1$ by a gauge transformation. That is, we learn that a group symmetry can be gauged only if it carries no 't Hooft anomaly. 

A remark: in the CFT literature, gauging a finite global symmetry is often denoted as \textit{orbifolding}. 

\paragraph{Discrete torsion.} A symmetry protected topological phase (SPT) for a non-anomalous symmetry $G$ is an invertible TQFT with $G$ symmetry, such that its partition function $Z[A_1]$ is completely trivial once the background gauge fields for $G$ are turned off, $Z[A_1=0]=1$. Moreover, $Z[A_1] \in U(1)$, that is, the partition function on a closed 2-manifold is a phase. In other words, an SPT is the same as the trivial theory in the absence of the symmetry. SPT phases for a finite group symmetry $G$ in 2d are classified by the second group cohomology with coefficients in $U(1)$, $[\beta] \in  H^2(G,U(1))$. 

It turns out that we can consider a slightly different definition of gauging a symmetry $G$, where in \eqref{eq:gauging} we may weight each background by the partition function of an SPT before summing over them. For finite $G$, we have
\begin{equation}
    Z_{\fT/G}\propto\sum_{[A_1]} Z_\beta[A_1]\,Z_\fT[A_1] \,,
\end{equation}
where $Z_\beta[A_1]$ is the partition function of the SPT corresponding to the choice of $[\beta] \in  H^2(G,U(1))$. 
Stacking an SPT before gauging in this way is referred to as a choice of \textit{discrete torsion}. Different choices generically produce inequivalent gauged theories $\fT / G$.

\paragraph{Dual symmetry.} Let us now consider more in detail the case of an abelian $G=\Z_n$ anomaly free symmetry. We denote by small $a_1$ the background gauge field $A_1$ for the $\Z_n$ symmetry, now promoted to a dynamical gauge field. We observe that in  the gauged theory, we can consider the Wilson lines for $a_1$, i.e.\ the operators 
\begin{equation}
    W_1(\gamma) = e^{\frac{2\pi i}{n} \oint_\gamma a_1} \,.
\end{equation}
Since $a_1$ is flat, these operators are topological (the difference between $W_1(\gamma)$ and $W_1(\gamma')$ would pick up $\delta a_1=0$ by Stokes' theorem). Therefore, they generate a symmetry of the gauged theory $\fT / G$ which is typically referred to as the \textit{dual} symmetry. Moreover, notice that since $W_1^n = 1$, the dual symmetry is also  $\Z_n$. The more precise statement is: a theory $\fT / G$ obtained by gauging an Abelian symmetry $G$ has a dual symmetry which is given by the Pontryagin dual group $\widehat{G} \cong G$. Explicitly, the partition function of the gauged theory is 
\begin{equation}\label{eq:gauged_pf}
    Z_{\fT / \Z_n} [\widehat{A}_1] \propto \sum_{a_1\in H^1(M_2,\Z_n)} e^{\frac{2\pi i}{n} \int_{M_2} \widehat{A}_1 \cup a_1 } Z_{\fT}[a_1] \,. 
\end{equation}
Here $M_2$ is the 2d manifold where the theory is defined and $\widehat{A}_1$ is the background gauge field for the dual $\Z_n$ symmetry, which couples to the original background using the canonical $\Z_n \times \widehat{\Z}_n \rightarrow \mathbb{R} / \Z$ pairing. We can think of that term as some discrete analogue of $\int A_\mu j^\mu$. Moreover, the presence of this term guarantees that gauging the dual symmetry recovers the original theory, i.e.\ $(\fT / G) / \widehat{G} \cong \fT$. 

\begin{exercise}
    Check explicitly at the level of the partition function that gauging the dual symmetry recovers the original theory (up to coefficients). 
\end{exercise}

\begin{solution}
    Start from the expression \eqref{eq:gauged_pf} for the gauged theory $\fT / \Z_n$. Promote $\hat{A}_1$ to a dynamical gauge field $\hat{a}_1$ and sum over it, and introduce the coupling to the new dual symmetry background gauge field $\hat{\hat{A}}_1$. You will find a delta function that sets $\hat{\hat{A}}_1 = A_1$, i.e.\ the dual of the dual symmetry is the original one. 
\end{solution}

\paragraph{Charged to twisted and vice versa.} We define a $g$-twisted sector operator as a local operator arising at the end of the topological line operator associated to $g$. More generally, any operator living at the end of a topological line (which may be non-invertible) is called a twisted sector operator. 

\begin{figure}
\centering
\scalebox{1.1}{
\begin{tikzpicture}
\draw [thick](-2,0) -- (0,0);
\draw [purple,fill=purple] (0,0) ellipse (0.05 and 0.05);
\node[] at (-2.5,0) {$D_1^g$};
\node[purple] at (0.5,0) {$\cO$};
\draw [thick,-stealth](1.25,0) -- (3.25,0);
\node at (2.25,0.25) {\footnotesize{gauge $G$}};
\begin{scope}[shift={(4,0)}]
\draw [purple,fill=purple] (0,0) ellipse (0.05 and 0.05);
\node[purple] at (0.5,0) {$\cO$};
\end{scope}
\end{tikzpicture}
}
\caption{A twisted-sector operator $\cO$  becomes a genuine operator after gauging of $G$ (provided $\cO$ is not also charged under $G$).}
\label{invisible}
\end{figure}
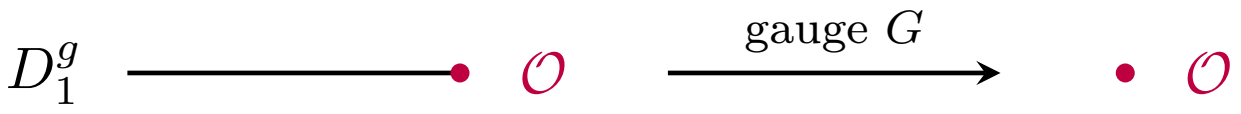

We would now like to illustrate the following: gauging a symmetry $G$ exchanges charged operators with twisted sector operators. We start by showing that local operators charged under the dual symmetry $\widehat{G}$ in $\fT / G$ are operators that were in the twisted sector for the symmetry $G$ in $\fT$. Indeed, consider an operator $\cO$ at the end of a $g$ line $D_1^g$, $g\in G$.  After gauging the symmetry $G$, the topological line operator $D_1^g$ implements a gauge symmetry, and therefore it acts trivially on any physical observable (which is by definition gauge invariant). Consequently, in the theory $\fT /G$ the operator $D_1^g$ can be identified as the identity operator (this is often stated as the fact that the $G$ symmetry lines become \textit{invisible} in the gauged theory). Thus, $\cO$ is a genuine local operator in $\fT / G$, see figure \ref{invisible}. Moreover, sweeping a $\chi \in \widehat{G}$ line past the point where a line $g \in G$ starts picks up a charge $\chi(g) \in U(1)$ since the dual symmetry, given by the Pontryagin group, detects the $g$ flux via the canonical pairing. Therefore, the operator $\cO$, which is genuine in $\fT / G$, carries that charge under the dual symmetry.

On the other hand, operators charged under the $G$ symmetry of $\fT$ become twisted sector operators of the $\widehat{G}$ symmetry of $\fT/ G $. The reason for this is that an operator $\cO$ carrying a charge under $G$ is not gauge invariant in the gauged theory $\fT /G$. Therefore, $\cO$ must necessarily be attached to a Wilson line operator transforming exactly in the opposite way. But a Wilson line for the gauged symmetry $G$ is exactly a topological line for the dual symmetry $\widehat{G}$. Therefore charged operators go to twisted sector operators. 

\begin{figure}
\centering
\begin{tikzpicture}
\draw [thick,black](-2.5,0) -- (0,0);
\draw [purple,fill=purple] (0,0) ellipse (0.05 and 0.05);
\node[] at (-3,0) {$D_1^{g'}$};
\node[purple] at (0.5,0) {$\cO$};
\draw [thick,gray] (0,0) ellipse (1 and 1);
\node[gray] at (-0.5,1.25) {$D_1^g$};
\node at (1.75,0) {=};
\begin{scope}[shift={(7,0)}]
\draw [thick,black](-2.5,0) -- (0,0);
\draw [purple,fill=purple] (0,0) ellipse (0.05 and 0.05);
\node[] at (-3,0) {$D_1^{g'}$};
\node[purple] at (0.5,0) {$\cO$};
\end{scope}
\node at (2.75,0) {$\phi(g)~\times$};
\end{tikzpicture}
\caption{An operator $\cO$ that is both in a twisted sector for a $G$ symmetry and also charged under it.}
\label{tcboth}
\end{figure}
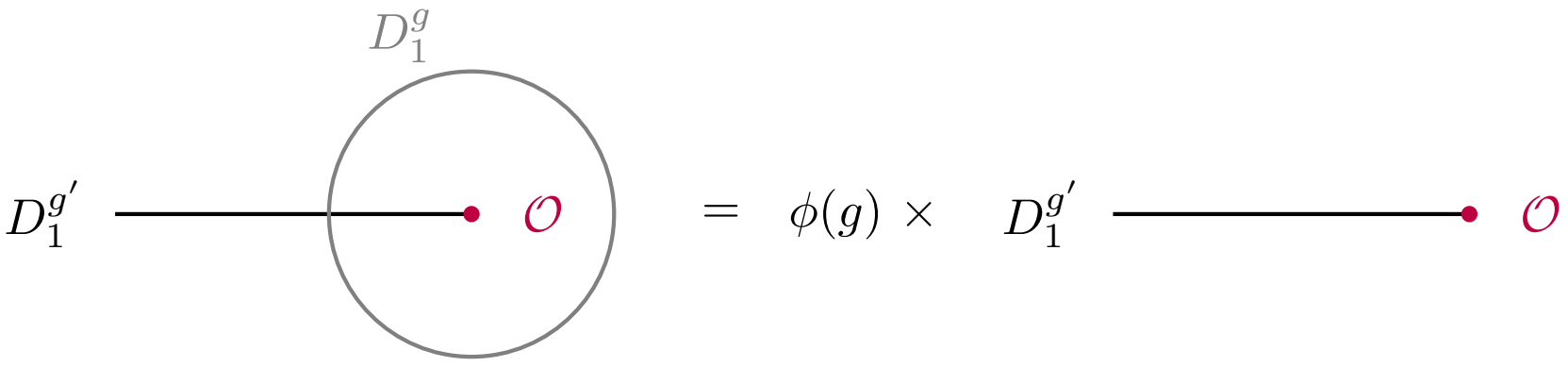

Notice that it is possible to have an operator which is both in the twisted sector and charged under a symmetry, see figure \ref{tcboth}. Gauging the symmetry then swaps the charge and the twist values. 

\subsubsection{Gauging via an algebra object}\label{sec:generalised_gauging}

Let us now graduate from the group $G$ examples and go back to the more general fusion category symmetries we have introduced at the beginning. Here, we will follow mostly \cite{Bhardwaj:2017xup} (see also \cite{Bartsch:2022mpm}). Indeed, one of the motivations for considering fusion categories in 2d comes from  a very simple question: what is the dual symmetry we obtain after gauging a flavour symmetry $G$ in a theory $\mathfrak{T}$? As we know well by now, if we gauge an abelian flavour symmetry $G$, the gauged theory $\mathfrak{T'} = \mathfrak{T} / G$ has a dual symmetry given by $\widehat{G}$. This symmetry is generated by topological Wilson lines labelled by elements in $\widehat{G}$. 

A natural question to ask is then what happens if we instead gauge some \textit{non-abelian} finite flavour symmetry group $G$.
When $G$ is non-abelian, the topological Wilson lines for the dual symmetry are still labelled by representations of $G$: in particular they form the fusion category Rep$(G)$ we introduced in \ref{sec:cat_examples}. However, as we have seen at the beginning, Rep$(G)$ is not group-like: two elements can be fused into the sum of many others. We find then that the innocuous operation of gauging a flavour symmetry in a 2d QFT leads us inevitably to non-invertible symmetries. What we need to understand is then the following: how do we gauge a non-abelian group symmetry in 2d, and how do we see the dual non-invertible symmetry emerge? The techniques we will learn in the process can be applied universally to fusion category symmetries.

\begin{figure}[h]
\centering
\scalebox{0.8}{
\begin{tikzpicture}
\begin{scope}[shift={(0,0)}]
\draw[thick,->-] (-2.5,-1.5) -- (-1.5,-0.5);
\draw[thick,->-] (-0.5,-1.5) -- (-1.5,-0.5);
\draw[thick,->-] (-1.5,-0.5) -- (-0.5,0.5);
\draw[thick,->-] (1.5,-1.5) -- (-0.5,0.5);
\draw[thick,->-] (-0.5,0.5) -- (-0.5,2);
\draw [purple,fill=purple] (-1.5,-0.5) ellipse (0.05 and 0.05);
\draw [purple,fill=purple] (-0.5,0.5) ellipse (0.05 and 0.05);
\node[purple] at (-2,-0.5) {$\mu$};
\node[purple] at (-1,0.5) {$\mu$};
\node at (-2.5,-2) {$A$};
\node at (-0.5,-2) {$A$};
\node at (1.5,-2) {$A$};
\node at (-0.5,2.5) {$A$};
\node at (2.5,0.5) {=};
\end{scope}
\begin{scope}[shift={(6,0)}]
\draw[thick,->-] (-2.5,-1.5) -- (-0.5,0.5);
\draw[thick,->-] (-0.5,-1.5) -- (0.5,-0.5);
\draw[thick,->-] (1.5,-1.5) -- (0.5,-0.5);
\draw[thick,->-] (0.5,-0.5) -- (-0.5,0.5);
\draw[thick,->-] (-0.5,0.5) -- (-0.5,2);
\node at (-2.5,-2) {$A$};
\node at (-0.5,-2) {$A$};
\node at (1.5,-2) {$A$};
\node at (-0.5,2.5) {$A$};
\draw [purple,fill=purple] (0.5,-0.5) ellipse (0.05 and 0.05);
\draw [purple,fill=purple] (-0.5,0.5) ellipse (0.05 and 0.05);
\node[purple] at (1,-0.5) {$\mu$};
\node[purple] at (-1,0.5) {$\mu$};
\end{scope}
\begin{scope}[shift={(2,-6)}]
\draw[thick,->-] (-2.5,-1.5) -- (-2.5,2);
\draw[thick,->-] (-4.5,-1) -- (-2.5,0.75);
\draw [purple,fill=purple] (-2.5,0.75) ellipse (0.05 and 0.05);
\draw [purple,fill=purple] (-4.5,-1) ellipse (0.05 and 0.05);
\node[purple] at (-2,0.75) {$\mu$};
\node[purple] at (-4,-1) {$u$};
\node at (-2.5,-2) {$A$};
\node at (-2.5,2.5) {$A$};
\node at (-4,0) {$A$};
\node at (-0.25,0.5) {=};
\end{scope}
\begin{scope}[shift={(6,-6)}]
\draw[thick,->-] (-2.5,-1.5) -- (-2.5,2);
\draw[thick,->-] (-0.5,-1) -- (-2.5,0.75);
\draw [purple,fill=purple] (-2.5,0.75) ellipse (0.05 and 0.05);
\draw [purple,fill=purple] (-0.5,-1) ellipse (0.05 and 0.05);
\node[purple] at (-2,0.75) {$\mu$};
\node[purple] at (0,-1) {$u$};
\node at (-2.5,-2) {$A$};
\node at (-2.5,2.5) {$A$};
\node at (-1,0) {$A$};
\node at (0.5,0.5) {=};
\end{scope}
\begin{scope}[shift={(10.5,-6)}]
\draw[thick,->-] (-2.5,-1.5) -- (-2.5,2);
\node at (-2.5,-2) {$A$};
\end{scope}
\end{tikzpicture}}
\caption{Associativity and unity conditions for the algebra object $A$.\label{fig:algebra_morph}}
\end{figure}
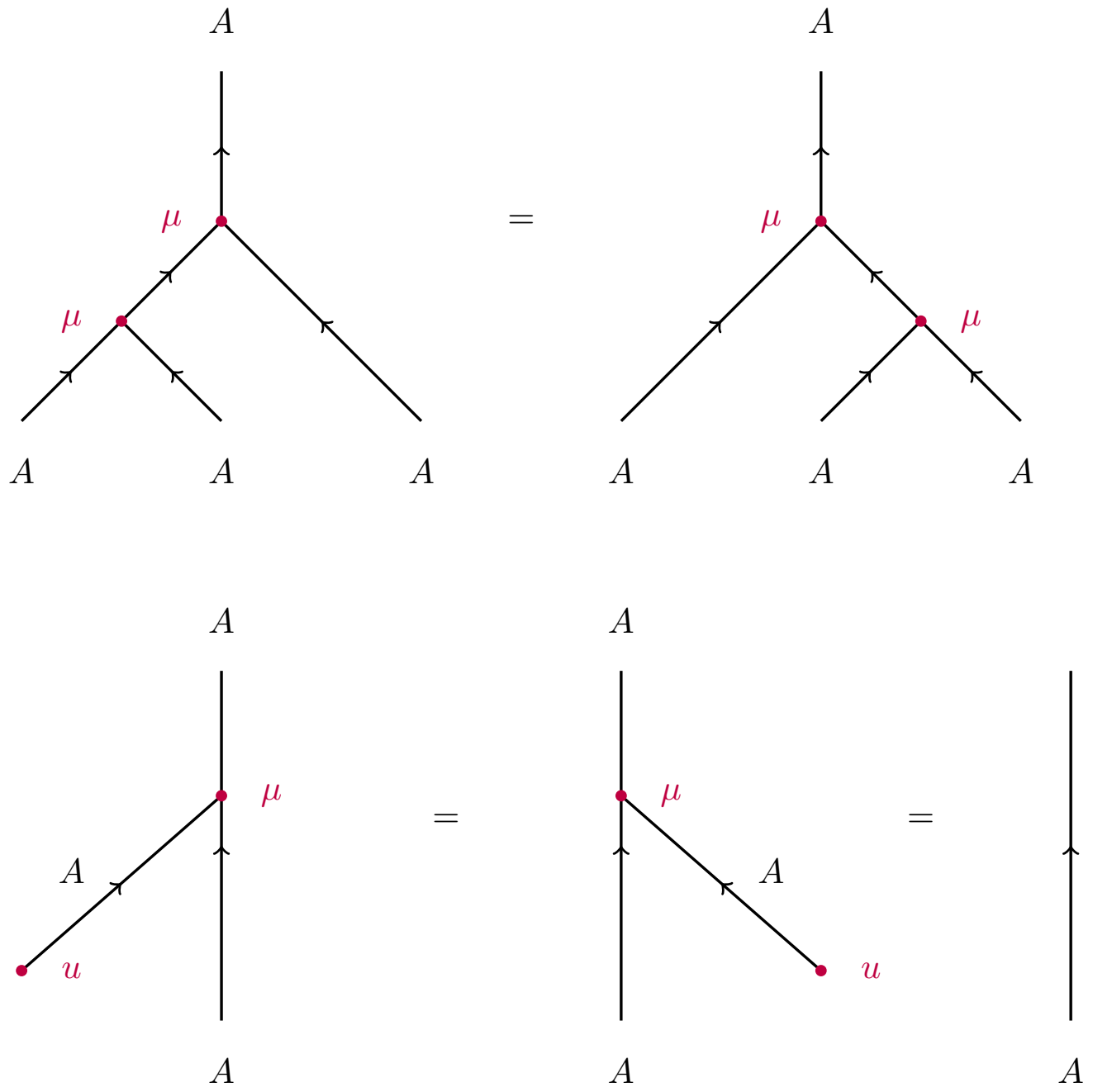

A general gauging (or \textit{generalised gauging}) is implemented in the symmetry category $\cC$ via the so-called \textit{algebra object}. This is defined as sum over simple objects 
\begin{equation}\label{eq:algebra_obj}
    A = \bigoplus_{a} n_a \, a \,,
\end{equation}
with $n_1=1$, i.e.\ the identity appears only once in $A$ (this says $A$ is \textit{connected}). 
We also have multiplication and unit morphisms
\begin{equation}
\begin{aligned}
    &\mu: A \otimes A \rightarrow A \\
     &u: 1 \rightarrow A \,.
\end{aligned}
\end{equation}
Physically, the multiplication $\mu$ encodes the choice of (generalised) discrete torsion. These morphisms must satisfy the conditions shown in figure \ref{fig:algebra_morph}. Explicitly, the conditions for the algebra $A$ to be \textit{associative} and \textit{unital} read
\begin{equation}
    \mu \circ (\mu \otimes \id_A ) = \mu \circ (\id_A \otimes \mu) \,, \quad \mu \circ (u \otimes \id _A) = \mu \circ (\id_A \otimes u) = \id_A \,,
\end{equation}
where $\id_A$ denotes the identity morphism on $A$. 
We also have corresponding co-unit $\epsilon: A \rightarrow 1$ and co-multiplication $\Delta: A \rightarrow A \otimes A$. These are involved in other conditions the algebra $A$ needs to satisfy. The first one is the \textit{separability} condition, which states that 
\begin{equation}
    \mu \circ \Delta = \id_A \,.
\end{equation}
Then we have the \textit{Frobenius} condition, which reads
\begin{equation}
    \Delta \circ \mu = (\id_A \otimes \mu) \circ (\Delta \otimes \id_A) = (\mu \otimes \id_A) \circ (\id_A \otimes \Delta) \,.
\end{equation}
Finally, $A$ has to be \textit{symmetric}. This condition is slightly more complicated, and it involves the evaluation and coevaluation morphisms we have introduced before.
Concretely, the symmetric condition for the algebra $A$ involves equating two distinct ways of constructing a morphism  $\phi_{L,R}: A \rightarrow \bar{A}$
\begin{equation}
    \phi_L = (\epsilon \otimes \id_{\bar{A}})\circ(\mu \otimes \id_{\bar{A}})\circ (\id_A \otimes \coev_A)= \phi_R = (\id_{\bar{A}} \otimes \epsilon)\circ(\id_{\bar{A}} \otimes \mu)\circ (\coev_{\bar{A}} \otimes \id_A )\,,
\end{equation}
where $\coev_{\bar{A}}: 1 \rightarrow \bar{A} \otimes A$ making use of the pivotal structure $\bar{\bar{A}} \cong A$. 
An algebra $(A,\mu,u,\Delta,\epsilon)$ is called a symmetric separable Frobenius algebra, which we will simply call a  Frobenius algebra.
\begin{exercise}
    Draw line diagrams corresponding to all the above conditions, analogously to figure \ref{fig:algebra_morph}. 
\end{exercise}

\begin{solution}
    The diagrams can be found in \cite{Bhardwaj:2017xup}.
\end{solution}

Once we have the Frobenius algebra $A$, we can define the partition function of $\mathfrak{T}/A$ on a 2-manifold $M_2$ as the partition function of $\mathfrak{T}$ with a mesh of the algebra object $A$ lines inserted on $M_2$
\begin{equation}
    Z_{\mathfrak{T}/A} (M_2) = Z_\mathfrak{T} (M_{2}^A) \,,
\end{equation}
where $M_{2}^A$ denotes the manifold $M_2$ with the network of $A$-lines stretched on top of it. 
Concretely, what we do is to triangulate $M_2$ and insert the algebra object on the edges of the dual triangulation. The conditions described in figure \ref{fig:algebra_morph}, together with the conditions listed after, then guarantee that the result does not depend on the specific choice of triangulation. 

To understand why this is the correct prescription for gauging, recall that coupling to a background gauge field for $G$ in 2d is equivalent to inserting a network of corresponding topological defects labelled by group elements. Since here we are inserting a mesh of $A$, which for $\VecCat_G$ is defined as $A = \bigoplus_{g \in G} g$, we are effectively summing over background gauge fields, that is, we are gauging the symmetry. If for a group $G$ we define the process of gauging by inserting a mesh of $A$ where the algebra object runs over the elements of the group, nothing stops us from taking this as a definition of gauging in a generalised sense. 

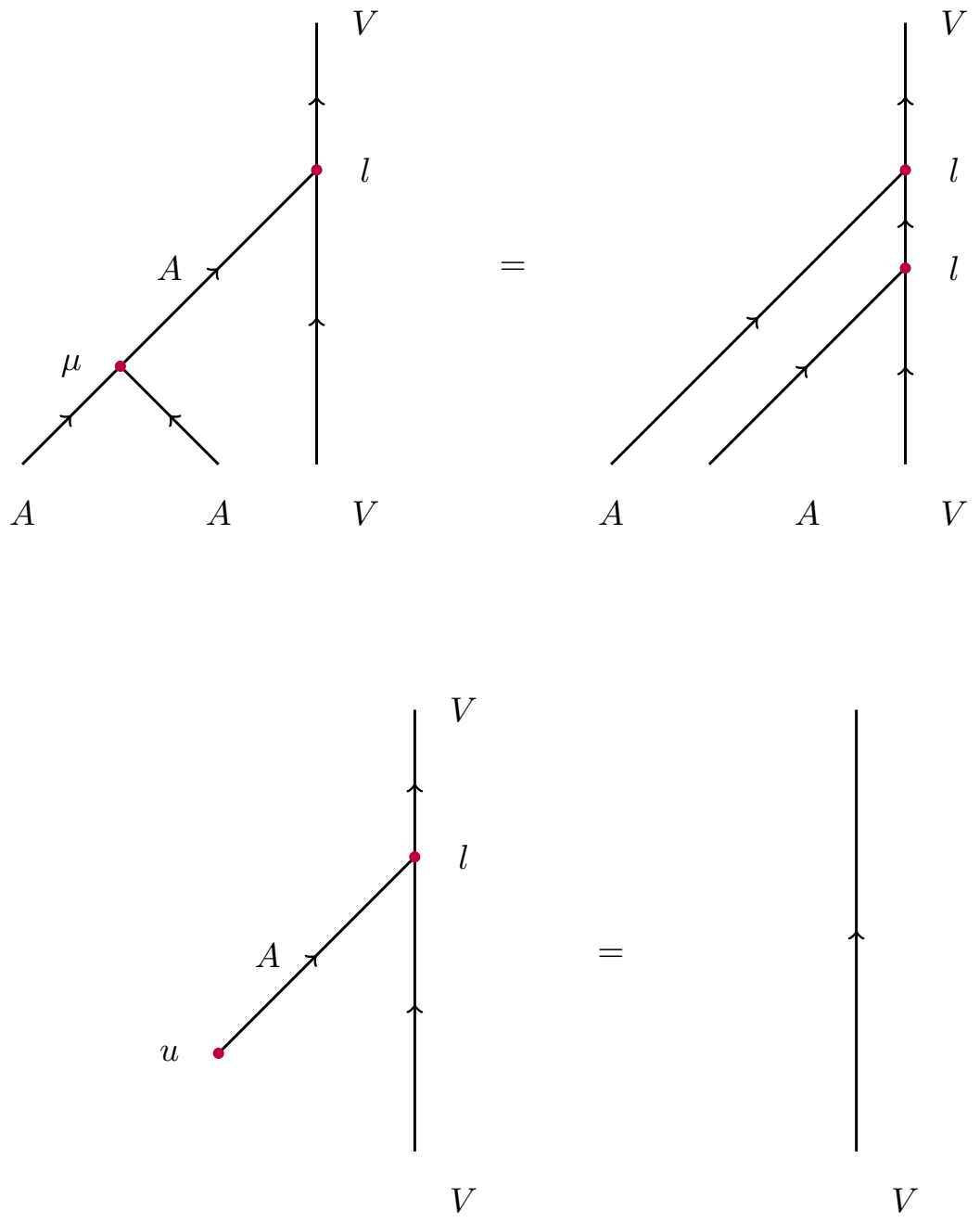
\begin{figure}
\centering
\scalebox{0.7}{
\begin{tikzpicture}
\begin{scope}[shift={(0,0)}]
\draw[thick,->-] (-2.5,-1.5) -- (-1.5,-0.5);
\draw[thick,->-] (-0.5,-1.5) -- (-1.5,-0.5);
\draw[thick,->-] (-1.5,-0.5) -- (0.5,1.5);
\draw[thick,->-] (0.5,-1.5) -- (0.5,1.5);
\draw[thick,->-] (0.5,1.5) -- (0.5,3);
\draw [purple,fill=purple] (-1.5,-0.5) ellipse (0.05 and 0.05);
\draw [purple,fill=purple] (0.5,1.5) ellipse (0.05 and 0.05);
\node at (-2,-0.5) {$\mu$};
\node at (-1,0.5) {$A$};
\node at (-2.5,-2) {$A$};
\node at (-0.5,-2) {$A$};
\node at (1,-2) {$V$};
\node at (1,3) {$V$};
\node at (1,1.5) {$l$};
\node at (2.5,0.5) {=};
\end{scope}
\begin{scope}[shift={(6,0)}]
\draw[thick,->-] (-2.5,-1.5) -- (0.5,1.5);
\draw[thick,->-] (-1.5,-1.5) -- (0.5,0.5);
\draw[thick,->-] (0.5,-1.5) -- (0.5,0.5);
\draw[thick,->-] (0.5,0.5) -- (0.5,1.5);
\draw[thick,->-] (0.5,1.5) -- (0.5,3);
\draw [purple,fill=purple] (0.5,0.5) ellipse (0.05 and 0.05);
\draw [purple,fill=purple] (0.5,1.5) ellipse (0.05 and 0.05);
\node at (-2.5,-2) {$A$};
\node at (-0.5,-2) {$A$};
\node at (1,-2) {$V$};
\node at (1,3) {$V$};
\node at (1,1.5) {$l$};
\node at (1,0.5) {$l$};
\end{scope}
\begin{scope}[shift={(1,-7)}]
\draw[thick,->-] (-1.5,-0.5) -- (0.5,1.5);
\draw[thick,->-] (0.5,-1.5) -- (0.5,1.5);
\draw[thick,->-] (0.5,1.5) -- (0.5,3);
\draw [purple,fill=purple] (-1.5,-0.5) ellipse (0.05 and 0.05);
\draw [purple,fill=purple] (0.5,1.5) ellipse (0.05 and 0.05);
\node at (-2,-0.5) {$u$};
\node at (-1,0.5) {$A$};
\node at (1,-2) {$V$};
\node at (1,3) {$V$};
\node at (1,1.5) {$l$};
\node at (2.5,0.5) {=};
\draw[thick,->-] (5,-1.5) -- (5,3);
\node at (5.5,-2) {$V$};
\end{scope}
\end{tikzpicture}}
\caption{Compatibility conditions that the morphisms $l$ and $u$ have to satisfy. Conditions for the right action $r$ can be drawn completely analogously. \label{fig:bimod_cond}}
\end{figure}

\begin{figure}
\centering
\scalebox{0.7}{
\begin{tikzpicture}
\begin{scope}[shift={(0,0)}]
\draw[thick,->-] (-1.5,-1.5) -- (0.5,1.5);
\draw[thick,->-] (1.5,-1.5) -- (0.5,-0.5);
\draw[thick,->-] (0.5,1.5) -- (0.5,3);
\draw[thick,->-] (0.5,-1.5) -- (0.5,-0.5);
\draw[thick,->-] (0.5,-0.5) -- (0.5,1.5);
\draw [purple,fill=purple] (0.5,-0.5) ellipse (0.05 and 0.05);
\draw [purple,fill=purple] (0.5,1.5) ellipse (0.05 and 0.05);
\node at (1,-0.5) {$r$};
\node at (-1.5,-2) {$A$};
\node at (0.5,-2) {$V$};
\node at (0.5,3.25) {$V$};
\node at (1.5,-2) {$A$};
\node at (1,1.5) {$l$};
\node at (4,0.5) {=};
\end{scope}
\begin{scope}[shift={(6,0)}]
\draw[thick,->-] (-0.5,-1.5) -- (0.5,-0.5);
\draw[thick,->-] (2.5,-1.5) -- (0.5,1.5);
\draw[thick,->-] (0.5,1.5) -- (0.5,3);
\draw[thick,->-] (0.5,-1.5) -- (0.5,-0.5);
\draw[thick,->-] (0.5,-0.5) -- (0.5,1.5);
\draw [purple,fill=purple] (0.5,-0.5) ellipse (0.05 and 0.05);
\draw [purple,fill=purple] (0.5,1.5) ellipse (0.05 and 0.05);
\node at (1,-0.5) {$l$};
\node at (-0.5,-2) {$A$};
\node at (0.5,-2) {$V$};
\node at (0.5,3.25) {$V$};
\node at (2.5,-2) {$A$};
\node at (1,1.5) {$r$};
\end{scope}
\end{tikzpicture}}
\caption{For $V$ to be an $(A,A)$-bimodule, this additional condition must be satisfied, ensuring that we can commute the left and right action. \label{fig:bimod_comm}}
\end{figure}
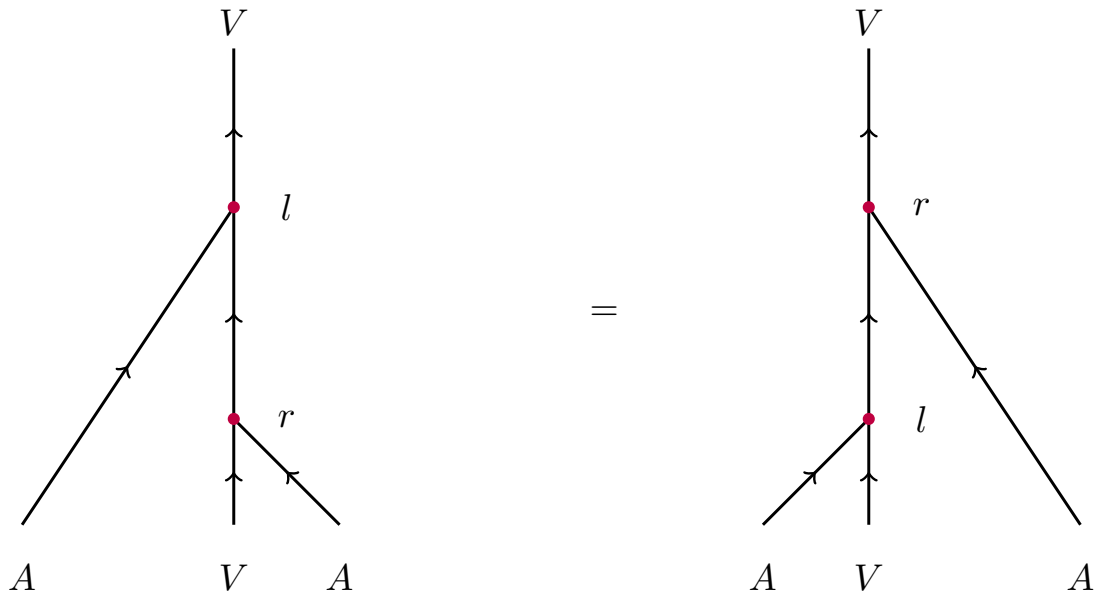

\paragraph{Dual symmetries again.}
We are left with one important question to answer. How can we determine in general the symmetry category associated to the gauged theory? To answer this we must determine what the topological lines in $\mathfrak{T}/A$ are. First of all, recall that the gauged theory is nothing but the original theory with a mesh of algebra objects $A$ inserted. Then a generic line in $\mathfrak{T} / A$ is given by a line in $\cC$
\begin{equation}
    V = \bigoplus_v n_v \, v \,.
\end{equation}
However, $V$ must satisfy consistency conditions that guarantee that such a line can be moved freely across networks of algebra objects. In other words, the algebra must be invisible for properly topological lines in $\mathfrak{T} / A$. These conditions are implemented in terms of morphisms
\begin{equation}\label{eq:left_right_morph}
\begin{aligned}
    &l: A \otimes V \rightarrow V  \\
    &r: V \otimes A \rightarrow V \,,
\end{aligned}
\end{equation}
that guarantee that $A$-lines can end on an object in $\mathfrak{T} / A$. These have to satisfy the associativity and unit conditions as shown in figure \ref{fig:bimod_cond}. 
For $V$ to be well defined, we must also impose that we can commute the left and right $A$-action (see figure \ref{fig:bimod_comm}).
Together, these conditions turn $V$ into what is called an $(A, A)$-bimodule in $\mathcal{C}$.

Then we can say that the topological lines in $\mathfrak{T} / A$ form the category of $(A,A)$-bimodules in $\mathcal{C}$, which we can denote as Bimod$_{\mathcal{C}}(A)$. This is the generalisation of the concept of \textit{dual symmetry} for more general gaugings.

\paragraph{Gauging $G$ in $\VecCat_G$.}

Since the discussion so far has been quite abstract, let us discuss concretely how to obtain the symmetry category of $\mathfrak{T} / G$ from $\VecCat_G$. 

The gauging of $G$ is implemented via the algebra object $A = \bigoplus_{g \in G} g$ (here the multiplication $\mu$ of the algebra is simply induced by group multiplication). What we want to determine now is the set of line defects in $\mathfrak{T} / A$, that is, the set of $(A,A)$-bimodules in $\VecCat_G$. Concretely, this means that we take a generic line in $\mathfrak{T}$
\begin{equation}\label{eq:general_obj}
    V = \bigoplus_{g \in G}  n_g \,g \,, 
\end{equation}
or equivalently a $G$-graded vector space $V = \bigoplus V_g$, $V_g = \mathbb{C}^{n_g}$, and impose the consistency conditions discussed above which guarantee the compatibility of \eqref{eq:general_obj} with the mesh of the algebra. 

We start by considering the components of the morphisms in \eqref{eq:left_right_morph}. We denote these by  
\begin{equation}
\begin{aligned}
&l_{h,g}: h \otimes V_g \rightarrow  V_{hg}\\
&r_{g,h}: V_g \otimes  h \rightarrow  V_{gh} \,.
\end{aligned}
\end{equation}
These morphisms have to satisfy the product condition
\begin{equation}\label{condition_prod}
    l_{hh',g} =  l_{h,h'g} \circ l_{h',g} \quad , \quad r_{g,hh'} = r_{gh,h'} \circ r_{g,h}
\end{equation}
and the commuting condition
\begin{equation}\label{condition_comm}
    l_{h,gh'} \circ r_{g,h'} = r_{hg,h'} \circ l_{h,g} \,.
\end{equation}
coming from figures \ref{fig:bimod_cond} and \ref{fig:bimod_comm} respectively.
We also impose the normalization conditions
\begin{equation}\label{condition_norm}
    l_{1,g} = 1 \quad , \quad r_{g,1} = 1
\end{equation}
coming from the unit axiom for the algebra $A$. To solve these constraints, let us first consider \eqref{condition_prod} in the special case $hh'=1$. Using also \eqref{condition_norm}, we obtain $ 1 = l_{h^{-1},hg} \circ l_{h,g}$ and $ 1 = r_{g h,h^{-1}} \circ r_{g,h} $, which means that the morphisms are invertible. Now let us consider \eqref{condition_prod} for the special case $g= 1$. This, together with the invertibility, implies that the most generic morphisms $l_{h,g}$ and $r_{g,h}$ can be written in terms of the components $l_{h,1}$ and $r_{1,h}$
\begin{equation}
    l_{h,h'} = l_{hh',1} \circ (l_{h',1})^{-1} \,,\quad r_{h,h'} = r_{1,hh'} \circ (r_{1,h})^{-1} \,.
\end{equation}
Moreover, this identifies $V_g \cong V_{1} = \mathbb{C}^n$ for all $g\in G$, which means that a general bimodule is 
\begin{equation}
    V = n \bigoplus_{g \in G} g  = n \,A \,.
\end{equation}    
Finally, we can reformulate the remaining condition \eqref{condition_comm} introducing the combination 
\begin{equation}
    \Phi_{g} = (r_{1,g} )^{-1} \circ l_{g,1} : V_1 \rightarrow V_1 \,.
\end{equation} 
Equation \eqref{condition_comm} implies that the $\Phi_{g}$ have to satisfy
\begin{equation}
    \Phi_{gg'} = \Phi_{g} \circ \Phi_{g'} \,,
\end{equation}
which is precisely the defining condition of a $G$ representation.
In summary, simple objects in $\mathfrak{T} / G = \mathfrak{T}'$ are lines labelled by representations of $G$, i.e.\  
\begin{equation}
    \text{Bimod}_{\VecCat_G} (A) \cong \Rep(G) \,.
\end{equation}

\begin{exercise}
This approach also allows us to gauge back Rep$(G)$ to go back to the original theory:
    \begin{equation}
        \fT' / \Rep(G) = \fT / G / \Rep(G) \simeq \fT \,.
    \end{equation}
In this case the algebra object $A \in \text{Rep}(G)$ is given by the \textit{regular representation}. The regular representation admits a decomposition in terms of irreducible representations as 
\begin{equation}
    A = \oplus_{[\rho] \in \text{Rep}(G)}\, \text{dim}(\rho) \,\rho \,,
\end{equation}
where every irreducible representation appears with a multiplicity given by its dimension.
Solve the consistency conditions for the bimodules of this algebra to find that lines in $\mathfrak{T}' / \text{Rep}(G)$ are labelled by elements of $G$. 
\end{exercise}

\begin{solution}
    The solution can be found in \cite{Bhardwaj:2017xup}. 
\end{solution}

\subsubsection{Duality defects}\label{sec:duality_defects}

We now consider a topic that ties together many of the things that we have discussed in the previous section. That is, we introduce what are known as \textit{duality defects}, a way of constructing non-invertible symmetries in a theory that has some specific properties under the gauging of a finite symmetry $G$ \cite{Thorngren:2021yso, Choi:2021kmx, Kaidi:2021xfk} (see also \cite{Diatlyk:2023fwf}).

For simplicity, let us focus on $G =\Z_n$ in the following. Let us consider a theory $\fT$ with a very specific property, namely a \textit{self-duality} under gauging, that is 
\begin{equation}
    \fT \simeq \fT / \Z_n \,.
\end{equation}
This is the main input of the construction. Notice this is indeed possible as the gauged theory has a dual symmetry which is also $\Z_n$. Consider then the theory $\fT$ and gauge $\Z_n$ only on half of the space-time, say on the right hand side. To gauge $\Z_n$, we couple the theory $\fT$ to dynamical $\Z_n$ gauge field $a_1$ 
\begin{equation}
\begin{tikzpicture}
    \draw[thick] (0,0) -- (0,2);
    \node at (-1,1.5) {$\fT$};
    \node at (1,1.5) {$\fT / \Z_n$};
    \node at (-1,0.5) {$S_\fT$};
    \node at (1,0.5) {$S_\fT[a_1] $};
    \node at (0,-0.5) {$\cN$};
\end{tikzpicture}    
\end{equation}
This half-space gauging produces an interface between the original theory and the gauged one. Moreover, this interface is topological since deforming it picks up $\delta a_1$ which is zero as $a_1$ is a flat gauge field. On the interface, we impose Dirichlet boundary conditions, i.e.\ $a_1 |_{\cN} = 0$. On the right hand side we have a dual symmetry generated by $\eta = \exp(\frac{2\pi i}{n} \oint a_1)$.

Since we assume $\fT \simeq \fT / \Z_n$, the interface $\cN$ is actually a topological defect in a single theory, rather than an interface between two distinct theories. We can now ask about the fusion rules of the topological defects. First of all, we clearly have $\eta^n =1$. Moreover, since we impose Dirichlet boundary conditions for $\eta$ on $\cN$, we conclude that $\cN \otimes \eta = \cN$. Finally, let us consider the fusion rule of $\cN$ with itself. Consider placing the two $\cN$ defects parallel. The first $\cN$ gauges the $\Z_n$ symmetry, while the second $\cN$ gauges the dual symmetry and brings us back to the original theory. Therefore we get a slab in the middle where the $\Z_n$ symmetry is gauged. Recall that gauging a $\Z_n$ symmetry is achieved by inserting a mesh of the algebra object $A = 1 \oplus \eta \oplus \cdots \oplus \eta^{n-1}$.
Therefore, when shrinking the slab to zero size, we obtain 
\begin{equation}
\begin{tikzpicture}
    \draw[thick] (0,0) -- (0,2);
    \node at (-1,1) {$\fT$};
    \node at (1,1) {$\fT / \Z_n$};
    \node at (0,-0.5) {$\cN$};
    \draw[thick] (2,0) -- (2,2);
    \node at (2,-0.5) {$\cN$};
    \node at (3,1) {$\fT$};
    \node at (4,1) {$\Longrightarrow$};
    \draw[thick] (6,0) -- (6,2);
    \node at (6,-0.5) {$1 \oplus \eta\oplus \cdots \oplus \eta^{n-1}$};
\end{tikzpicture}    
\end{equation}
that is,
\begin{equation}
    \cN \otimes \cN = 1 \oplus \eta \oplus \cdots \oplus \eta^{n-1} \,.
\end{equation}

Notice this is also the only fusion rule consistent with $\cN \otimes \eta^i = \cN$ for $i=1,\cdots,n-1$ assuming $\cN \otimes \cN$ contains at least the identity $1$ (and  $\cN \notin \cN \otimes \cN$).  In summary, we obtain 
\begin{equation}
    \eta^n=1, \quad \cN \otimes \eta = \cN, \quad \cN \otimes \cN = \bigoplus_{i\in \Z_n} \eta^i \,.
\end{equation}
This is an example of fusion categories known as \textit{Tambara-Yamagami} (TY) categories \cite{Tambara:1998vmj}. In particular $ \TY(A)$, with $A$ an abelian group, has a single non-invertible defect such that $\cN \otimes \cN = \bigoplus_{g\in A} g$ and $\cN \otimes g = g \otimes \cN = \cN$ for every $g \in A$. Notice $TY(\Z_2) = \Ising$.\footnote{$\TY(A)$ categories are labelled by a triple $(A,\chi,\tau)$ where $A$ is the abelian group, $\chi: A \times A \rightarrow U(1)$ is a non-degenerate symmetric bi-character and $\tau = \pm 1 / \sqrt{|A|}$ involves a choice of sign (also referred to as the \textit{Frobenius-Schur indicator}). The non-trivial $F$-symbols are completely fixed in terms of $\chi$ and $\tau$. For example $F^{g\cN h}_{\cN} = \chi(g,h)$. }

How does the non-invertible symmetry $\cN$ act on operators? Suppose we have an operator $\cO$ of $\fT$ with charge $-q$ under the $\Z_n$ symmetry. After dragging it through the interface, the operator will not be gauge invariant, and therefore it needs to be attached to a Wilson line $W_q$, which is precisely the dual symmetry generator $\eta^q$. Therefore, the duality defect $\cN$ maps charged operators to twisted sector operators (also known as disorder operators). This possibility of mapping between different twisted sectors is one of the peculiarities of non-invertible symmetries.

\paragraph{Example: Ising model} Consider the Ising model on a square lattice. This has a $\Z_2$ spin flip symmetry which flips all the spins simultaneously. This symmetry can be gauged. The famous Kramers-Wannier duality (\cite{Kramers:1941kn,Kramers:1941zz}) states that the Ising model at temperature $T$ is dual to the Ising model at the dual temperature $\tilde{T}$ coupled to a $\Z_2$ gauge field
\begin{equation}
    \text{Ising}[T] \cong  \text{Ising} / \Z_2 [\tilde{T}] \,.
\end{equation} 
where the Kramers--Wannier map $T \mapsto \tilde T$ exchanges the high- and low-temperature regimes. 
At the critical temperature $T = \tilde{T} = T_c$ we have 
\begin{equation}\label{eq:KW}
    \text{Ising}[T_c] \cong  \text{Ising} / \Z_2 [T_c] \,,
\end{equation}
that is, Kramers-Wannier duality becomes a self-duality inside a single theory. Moreover, at the critical temperature the theory becomes a CFT, the critical Ising CFT. Notice that the condition \eqref{eq:KW} is precisely what we required to derive the duality defect. Therefore, we learn that the Ising CFT has an $\Ising$ fusion category symmetry. See also e.g.\ \cite{Aasen:2016dop,Aasen:2020jwb, Lootens:2021tet,Seiberg:2024gek} for a lattice realisation.

Consider now the spin operator $\sigma$ of the Ising model, which is charged $-1$ under the $\Z_2$ spin flip symmetry
\begin{equation}
   \eta \cdot \sigma = -\sigma \,. 
\end{equation}
We also have a disorder operator $\mu$ which is attached to a $\Z_2$ symmetry line $\eta$. Following the discussion above, these two are exchanged by the non-invertible symmetry $\cN$
\begin{equation}\label{eq:sigmamu}
\begin{tikzpicture}
    \draw[thick] (0,0) -- (0,2);
    \node at (0,-0.5) {$\cN$};
    \node at (2,-0.5) {$\cN$};
    \draw [black,fill=black] (-1,1) ellipse (0.05 and 0.05);
    \node[] at (-1,0.75) {$\sigma$};
    \node[] at (1,1) {$\Longrightarrow$};
    \draw[thick] (2,0) -- (2,2);
    \node[] at (3.5,0.75) {$\mu$};
    \draw[thick,purple] (2,1) -- (3.5,1);
    \node[purple] at (2.75,1.25) {$\eta$};
    \draw [black,fill=black] (3.5,1) ellipse (0.05 and 0.05);
\end{tikzpicture}    
\end{equation}

Using the half-space gauging, we have proved that a theory self-dual under gauging a $\Z_n$ symmetry, necessarily has non-invertible symmetry of $\text{TY}(\Z_n)$ type. But actually it is true also the opposite! A theory $\fT$ which has a fusion category symmetry $\text{TY}(\Z_n)$ is necessarily self-dual under gauging the abelian symmetry. Let us show it in the case of $\Z_2$ using the partition function of the theory $\fT$ on the torus, $M=T^2$. 
Schematically, we start by nucleating a $\cN$ defect, which we can freely do, with the only caveat that we need to divide by the quantum dimension of the line $\cN$ (the quantum dimension $\sqrt{2}$ for $\cN$ immediately follows from the fusion rule $\cN^2 = 1 \oplus \eta$) and use the $F$-symbol $F^{\cN \cN \cN}_{\cN}$ to rearrange things in the following way
\begin{equation}\label{eq:T2_pf}
\begin{tikzpicture}
    \draw[thick]  (0,0) -- (0,2) -- (2,2) -- (2,0) -- (0,0);
    \node[] at (3,1) {$= \frac{1}{\sqrt{2}}$};
    \draw[thick]  (4,0) -- (4,2) -- (6,2) -- (6,0) -- (4,0);
    \draw[thick,purple] (5,1) ellipse (0.5 and 0.5);
    \node[purple] at (5.5,0.45) {$\cN$};
    \node[] at (7,1) {$=\quad\frac{1}{2}$};
    \node[] at (11,1) {$+\quad \frac{1}{2}$};
    \begin{scope}[shift={(8,0)}]
    \draw[thick]  (0,0) -- (0,2) -- (2,2) -- (2,0) -- (0,0);
    \draw[thick]  (4,0) -- (4,2) -- (6,2) -- (6,0) -- (4,0);
    \draw[thick,purple] (0,2/3) -- (2,2/3);
    \draw[thick,purple] (0,4/3) -- (2,4/3);
    \draw[thick,purple] (4,2/3) -- (6,2/3);
    \draw[thick,purple] (4,4/3) -- (6,4/3);
    \draw[thick,gray] (5,2/3) -- (5,4/3);
    \node[gray] at (5.25,1) {$\eta$};
    \end{scope}
    \begin{scope}[shift={(2,-3)}]
    \node[] at (-0.5,1) {$=\frac{1}{2}$};
    \node[] at (2.5,1) {$+\frac{1}{2}$};
    \node[] at (5.5,1) {$+\frac{1}{2}$};
    \node[] at (8.5,1) {$+\frac{1}{2}$};
    \draw[thick] (0,0) -- (0,2) -- (2,2) -- (2,0) -- (0,0);
    \draw[thick] (3,0) -- (3,2) -- (5,2) -- (5,0) -- (3,0);
    \draw[thick] (6,0) -- (6,2) -- (8,2) -- (8,0) -- (6,0);
    \draw[thick] (9,0) -- (9,2) -- (11,2) -- (11,0) -- (9,0);
    \draw[thick,gray] (3,1) -- (5,1);
    \draw[thick,gray] (7,0) -- (7,2);
    \draw[thick,gray] (9,1) -- (11,1);
    \draw[thick,gray] (10,0) -- (10,2);
    \end{scope}
\end{tikzpicture}    
\end{equation}
Therefore, we find that the torus partition function of $\fT$ is equivalent to the torus partition function with an insertion of the symmetry line $1 \oplus \eta$ on all non-trivial cycles.  This is exactly our prescription for gauging a $\Z_2$ symmetry, which is to place $1\oplus \eta$ on the dual of a triangulation of $T^2$
\begin{equation}
\begin{tikzpicture}
    \draw[thick,->-] (0,0) -- (2,0);
    \draw[thick,->-] (0,2) -- (2,2);
    \draw[thick,->-] (0,0) -- (0,2);
    \draw[thick,->-] (2,0) -- (2,2);
    \draw[thick,->-] (0,0) -- (2,2);
    \draw[thick,gray] (2/3,4/3) -- (4/3,2/3); 
    \draw[thick,gray] (2/3,4/3) -- (2/3,7/3); 
    \draw[thick,gray] (-1/3,4/3) -- (2/3,4/3); 
    \draw[thick,gray] (4/3,2/3) -- (4/3,-1/3); 
    \draw[thick,gray] (4/3,2/3) -- (7/3,2/3); 
    \node[gray] at (-1,1.5) {$1\oplus\eta$};
\end{tikzpicture}
\end{equation}
The coefficient $1/2$ comes from $|H^0(M,\Z_2)| = 2$, where $1/|H^0(M,G)|$ is the standard normalization for gauging a 0-form symmetry $G$ in 2d. Therefore, we have proved that $Z_\fT [T^2] = Z_{\fT / \Z_2} [T^2]$. 

\subsubsection{Operators vs.\ defects.}\label{sec:op_vs_defect}

Let us comment on one final point. So far we have been cavalier about the distinction between an \textit{operator}, which acts on the Hilbert space at a given time, and a \textit{defect}, which instead extends along the time direction. In 2d CFTs, we have a state-operator correspondence that maps a local operator $\cO$ to a state $| \cO \rangle$ in the Hilbert space of the theory quantized on a cylinder $\mathbb R\times S^1$, where the $S^1$ is the spatial direction and $\mathbb R$ is the time direction. Encircling $\cO$ with a topological line $a$ to measure its charge then maps to the action of the $a$ \textit{operator} on the state $| \cO \rangle$ 
\begin{equation}
\begin{tikzpicture}
    \draw [black,fill=black] (0,0) ellipse (0.05 and 0.05);
    \node at (0.25,0.25) {$\cO$};
    \node[purple] at (0.25,-1.25) {$a$};
    \draw [thick,->-,purple] (0,0) ellipse (1 and 1);
    \node at (2.5,0) {$\Longrightarrow$};
    \draw[thick] (5,1) ellipse (1 and 0.5);
    \draw[thick] (4,-1) arc (180:360:1 and 0.5);
    \draw[thick,dashed] (6,-1) arc (0:180:1 and 0.5);
    \draw[thick,purple,->-] (4,0) arc (180:360:1 and 0.5);
    \draw[thick,dashed,purple] (6,0) arc (0:180:1 and 0.5);
    \draw[thick] (4,-1) -- (4,1);
    \draw[thick] (6,-1) -- (6,1);
    \node[] at (5,-1.75) {$| \cO \rangle \in \cH$};
    \node[purple] at (5,-0.25) {$a$};
    \end{tikzpicture}
\end{equation}
In this case $a$ is placed at a given time. If we instead place the topological line along the time direction, we obtain a state $|\cO \rangle$ in a new Hilbert space, known as the twisted sector Hilbert space $\cH_a$. This corresponds to a twisted sector operator via the state-operator map.

Of course we can place a symmetry line both in the spatial and time direction, which corresponds to encircling a twisted-sector operator with a symmetry line (known as the \textit{lasso} action \cite{Chang:2018iay})
\begin{equation}\label{eq:lasso}
\begin{tikzpicture}
    \draw[thick,gray,->-] (0,0) -- (0,1);
    \draw[thick,cyan,->-] (0,1) -- (0,2);
    \draw [black,fill=black] (0,0) ellipse (0.05 and 0.05);
    \node at (0.25,-0.25) {$\cO$};
    \node[gray] at (0.25,0.25) {$a$};
    \node[cyan] at (0.25,1.5) {$c$};
    \node[purple] at (0.25,-1.25) {$b$};
    \draw [thick,->-,purple] (0,0) ellipse (1 and 1);
    \node at (2.5,0) {$\Longrightarrow$};
    \draw[thick] (5,1) ellipse (1 and 0.5);
    \draw[thick] (4,-1) arc (180:360:1 and 0.5);
    \draw[thick,dashed] (6,-1) arc (0:180:1 and 0.5);
    \draw[thick,purple,->-] (4,0) arc (180:360:1 and 0.5);
    \draw[thick,dashed,purple] (6,0) arc (0:180:1 and 0.5);
    \draw[thick] (4,-1) -- (4,1);
    \draw[thick] (6,-1) -- (6,1);
    \draw[thick,gray,->-] (5,-1.5) -- (5,-0.5);
    \draw[thick,cyan,->-] (5,-0.5) -- (5,0.5);
    \node[] at (5,-1.75) {$| \cO \rangle \in \cH_a$};
    \node[purple] at (4.5,-0.1) {$b$};
    \node[gray] at (5.25,-1) {$a$};
    \node[cyan] at (5.25,0) {$c$};
    \end{tikzpicture}
\end{equation}
It is important to stress that in general a non-invertible symmetry line will map between different twisted sector Hilbert spaces (as we have seen in the Ising example). In the above figure, $b$ provides a map $\cH_a \rightarrow \cH_c$. Note that we also need to resolve the quadrivalent junction between $a$ and $c$ in the above into trivalent junctions
\begin{equation}
\begin{tikzpicture}
    \draw[thick,gray,->-] (0,0) -- (0,1);
    \draw[thick,cyan,->-] (0,2) -- (0,3);
    \draw[thick,blue,->-] (0,1) -- (0,2);
    \draw [black,fill=black] (0,0) ellipse (0.05 and 0.05);
    \node at (0.25,-0.25) {$\cO$};
    \node[gray] at (0.25,0.25) {$a$};
    \node[cyan] at (0.25,2.5) {$c$};
    \node[blue] at (0.25,1.5) {$d$};
    \node[purple] at (1.25,-0.1) {$b$};
    \draw[purple,thick,->-]
    (0,2)
    .. controls (-2.2,2) and (-2.2,-1) ..
    (0,-1)
    .. controls (2.2,-1) and (2.2,1) ..
    (0,1);
\end{tikzpicture}    
\end{equation}

Coming back to the $\fT / \Z_2$ partition function in \eqref{eq:T2_pf}, we then see we have the following interpretation of the $\Z_2$-gauged torus partition function: the first two terms project into the untwisted $\Z_2$ invariant subspace of the Hilbert space, while the second two terms include the twisted sectors and project onto the $\Z_2$ even ones. 

\paragraph{Generalised charges.} For an ordinary group symmetry $G$, a charge is a representation: local operators sit in multiplets $\cO_i$ spanning a vector space $V$, each $g \in G$ acts on $V$, and the whole story takes place inside the untwisted Hilbert space.  A
generic topological line $b \in \cC$ instead maps 
$\cH_a \to \cH_c$ for various $c$, so there is no single vector space carrying an action of the symmetry, and consequently no immediate fusion-category analogue of the statement ``$\cO$ transforms in the representation $R$''. 

Via the linking action 
\begin{equation}
\begin{tikzpicture}
    \draw [black,fill=black] (0,0) ellipse (0.05 and 0.05);
    \node at (0.25,0.25) {$\cO$};
    \node[purple] at (0.25,-1.25) {$a$};
    \draw [thick,->-,purple] (0,0) ellipse (1 and 1);
    \end{tikzpicture}
\end{equation}
saying that an operator $\cO$ commutes with the non-invertible symmetry $a$ means that 
\begin{equation}\label{eq:uncharged}
    a \cdot \cO = d_a \,\cO \,,
\end{equation}
with $d_a$ the quantum dimension of $a$ \cite{Chang:2018iay}. This tells us what it means for an operator to be uncharged, but what is the correct notion of \textit{generalised charge} associated to a non-invertible symmetry? It turns out to be the following: the lasso operators of \eqref{eq:lasso} can be composed, and using the $F$-symbols one finds that they close into an associative algebra, the \textit{tube algebra} $\mathrm{Tube}(\cC)$ (see e.g.\ \cite{Ocneanu2016ChiralityFO,Lin:2022dhv}). Its action does not preserve the individual twisted sectors, but it does preserve their direct sum $\bigoplus_{a} \cH_a$: the untwisted sector and all twisted sectors must be treated as a single object, and a multiplet of $\cC$ generically contains local operators \textit{and} twisted-sector operators
together, exactly as we saw for $\sigma$ and $\mu$ in \eqref{eq:sigmamu}. Charges under $\cC$ are then irreducible representations of $\mathrm{Tube}(\cC)$. We will see later in Section~\ref{sec:SymTFT} how these can be organised using the so-called SymTFT. 

\subsection{Constraints on the dynamics}\label{sec:constraints}

\subsubsection{Gapped phases with fusion category symmetry}\label{sec:gapped}

In this section we explore some applications of fusion category symmetries, and in particular how they can be used to constrain the strongly coupled dynamics of a theory in the IR. An efficient way of organising the IR physics of QFTs is via the presence of a \textit{mass gap}. Indeed, we can have: 
\begin{itemize}
    \item Gapless theories: these theories are characterized by the presence of massless particles in the deep IR, therefore there is not a gap between the vacuum energy and the first excited state. These theories are described by a (possibly free) CFT. 
    \item Gapped theories: in these theories all the gauge invariant excitations have mass $m > 0$, therefore there is a gap between the vacuum energy and the first excited state. These are further divided into two categories: non-trivial TQFTs,  which are characterized by topological correlation functions (typically of extended operators) and have degenerate ground states, and topological invertible theories (trivially gapped), or SPT phases, which have only one ground state and are completely trivial (if we forget about the symmetry). 
\end{itemize}

As it is well known, the symmetries of a theory and their 't Hooft anomalies are quantities that are protected along the RG flow, meaning that they should match in the  UV  and in the IR. This often allows us to obtain non-trivial constraints on the strongly-coupled dynamics of a theory. This of course extends also to generalised symmetries and non-invertible symmetries. 

In particular, anomalies are very useful because they protect the \textit{non-triviality} of QFTs that are related by symmetry preserving continuous deformations, precisely such as an RG flow triggered by symmetry preserving operators. This means that if a QFT has a non-trivial 't Hooft anomaly $\omega$ in the UV, then the IR cannot be trivially gapped, since some degrees of freedom are required to match the anomaly. The only options are a non-trivial TQFT (possibly with multiple degenerate gapped vacua) or a CFT.

Now let us consider specifically fusion category symmetries. As we have seen, for a given set of fusion rules, the possible solutions to the pentagon identity are finite. The fact that the $F$-symbols do not have a continuous dependence, but rather come in discrete classes, suggests that they cannot deform continuously under RG flow, i.e.\ the corresponding anomaly is indeed an RG invariant. It turns out some non-invertible symmetries are intrinsically anomalous. Therefore, if we study an RG flow triggered by a relevant operator which commutes with an anomalous non-invertible symmetry (in the sense of satisfying Eq.\ \eqref{eq:uncharged}), we know that we cannot land on a trivially gapped phase. 

\paragraph{Absence of trivial  phase vs.\ gauging obstruction.} Let us comment on a subtle point that arises for non-invertible symmetries. For a symmetry described by a group $G$, being anomalous means either of the two following things: we cannot gauge the $G$ symmetry, or the $G$ symmetry  cannot be realised in a trivially symmetric gapped phase with a single vacuum.  For a non-invertible symmetry $\cC$, the two things are no longer equivalent. Indeed, it is possible that a fusion category symmetry can be gauged, in the sense that it admits a non-trivial algebra object $A$ containing all the simple objects in $\cC$, but the symmetry is still anomalous in the sense that it does not admit a realisation in a trivially symmetric gapped phase. We will always take the possible realisation in a trivially symmetric gapped phase as the anomaly-free condition (which is stronger than the symmetry being gaugeable). The canonical example of this phenomenon is the Fibonacci fusion category $\cC = \Fib$, which we encountered in Exercise~\ref{Ex:fib}. This admits an algebra object $A = 1 \oplus \tau$, despite being anomalous in the sense that $\Fib$ cannot be realised in a gapped phase with a single vacuum. However, $A$ is actually (Morita) equivalent to the trivial algebra object $A=1$ since $1\oplus \tau = \tau \otimes \tau$, and a mesh of $\tau \otimes \tau$ can be shrunk into the identity following the reverse argument of the torus partition function we used to prove the self-duality of a theory with $\Ising$ symmetry under $\Z_2$ gauging. See \cite{Choi:2023xjw} for a more in-depth discussion. 

\begin{figure}
\centering
\scalebox{0.9}{
\begin{tikzpicture}
    \begin{scope}[shift={(0,0)}]
    \draw[thick,->-] (0,1)--(0.5,0.5);
    \draw[thick,->-] (0.5,0.5)--(1,0);
    \draw[thick,->-] (0,0)--(0.5,0.5);
    \draw[thick,->-] (0,-1)--(1,0);
    \draw[thick,->-] (1,0) -- (1.5,0);
    \draw[thick,->-,purple] (1.5,-1) -- (1.5,0);
    \draw[thick,->-,purple] (1.5,0) -- (1.5,1);
    \draw[thick,->](2,1.5)--(2.5,2);
    \node[] at (2,2) {$\tilde{F}$};
    \draw[thick,->](2,-1.75)--(2.5,-2.25);
    \node[] at (2,-2.25) {$F$};
    \end{scope}
    \begin{scope}[shift={(3.5,2)}]
    \draw[thick,->-] (0.33,0.66)--(1,0.33);
    \draw[thick,->-] (0.33,0)--(1,0.33);
    \draw[thick,->-] (1,0.33)--(1.5,0.33);
    \draw[thick,->-] (0.33,-0.33) -- (1.5,-0.33);
    \draw[thick,->-,purple] (1.5,-1) -- (1.5,-0.33);
    \draw[thick,->-,purple] (1.5,-0.33) -- (1.5,0.33);
    \draw[thick,->-,purple] (1.5,0.33)--(1.5,1);
    \draw[thick,->](3,0)--(3.5,-0.5);
    \node[] at (3.5,0) {$\tilde{F}$};
    \end{scope}
    \begin{scope}[shift={(2,-4)}]
    \draw[thick,->-] (0,1)--(1,0);
    \draw[thick,->-] (0,0)--(0.5,-0.5);
    \draw[thick,->-] (0,-1)--(0.5,-0.5);
    \draw[thick,->-] (0.5,-0.5)--(1,0);
    \draw[thick,->-] (1,0) -- (1.5,0);
    \draw[thick,->-,purple] (1.5,-1) -- (1.5,0);
    \draw[thick,->-,purple] (1.5,0) -- (1.5,1);
    \draw[thick,->](2.25,0)--(3,0);
    \node[] at (2.6,0.5) {$\tilde{F}$};
    \end{scope}
    \begin{scope}[shift={(5.5,-4)}]
    \draw[thick,->-] (0.33,-0.66)--(1,-0.33);
    \draw[thick,->-] (0.33,-0)--(1,-0.33);
    \draw[thick,->-] (1,-0.33)--(1.5,-0.33);
    \draw[thick,->-] (0.33,0.33) -- (1.5,0.33);
    \draw[thick,->-,purple] (1.5,-1) -- (1.5,-0.33);
    \draw[thick,->-,purple] (1.5,-0.33) -- (1.5,0.33);
    \draw[thick,->-,purple] (1.5,0.33)--(1.5,1);
    \draw[thick,->](2,1.5)--(2.5,2);
    \node[] at (2.5,1.5) {$\tilde{F}$};
    \end{scope}
    \begin{scope}[shift={(7,0)}]
    \draw[thick,->-,purple] (1.5,-1) -- (1.5,-0.5);
    \draw[thick,->-,purple] (1.5,-0.5) -- (1.5,0);
    \draw[thick,->-,purple] (1.5,0) -- (1.5,0.5);
    \draw[thick,->-,purple] (1.5,0.5) -- (1.5,1);
    \draw[thick,->-] (0.5,-0.5) -- (1.5,-0.5);
    \draw[thick,->-] (0.5,0.5) -- (1.5,0.5);
    \draw[thick,->-] (0.5,0) -- (1.5,0);
    \end{scope}
\end{tikzpicture}}
\caption{Pentagon identity for the boundary $F$-symbol. Notice that this involves one standard $F$-symbol and four boundary $F$-symbols. }\label{fig:boundary_pentagon}
\end{figure}
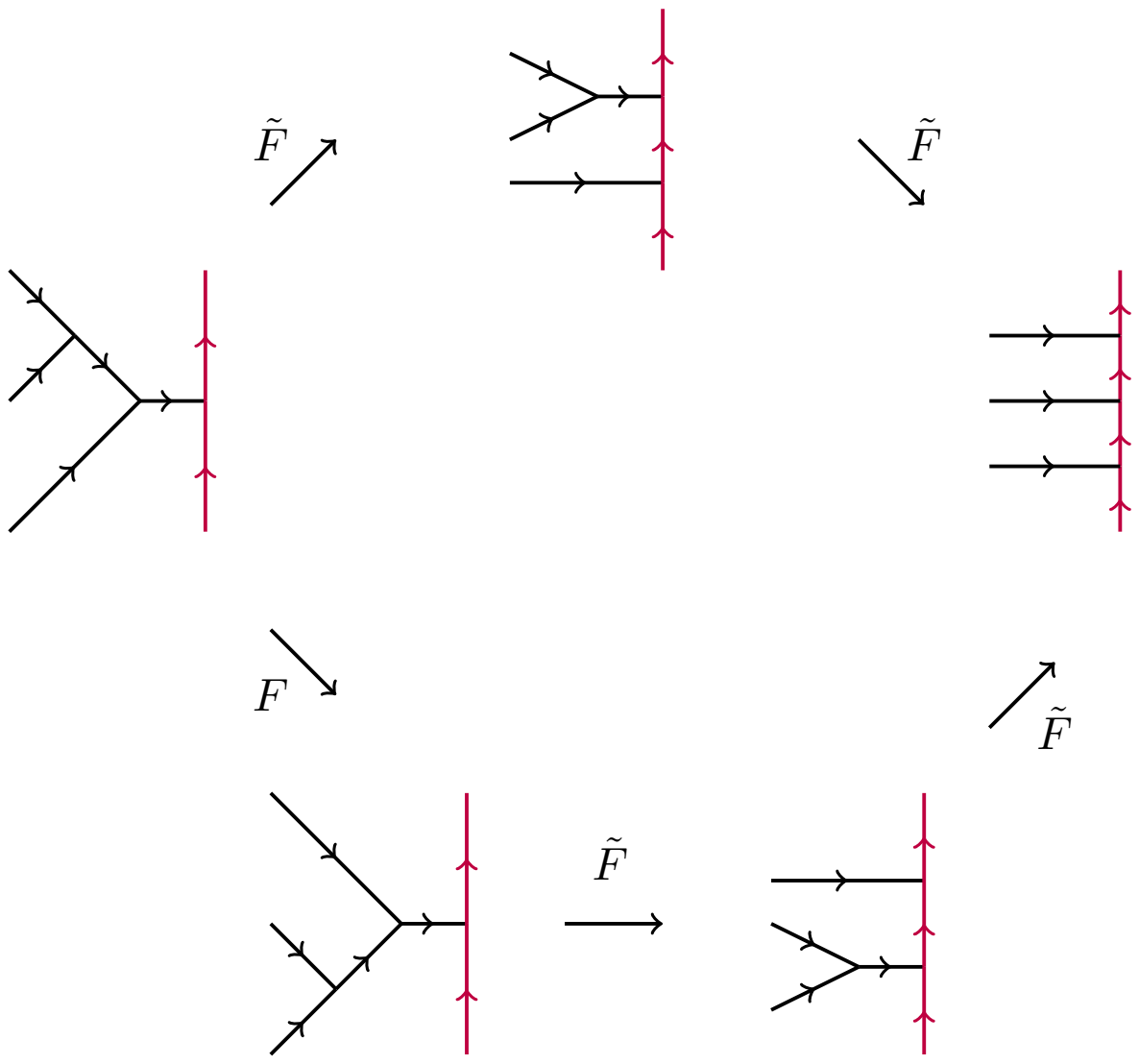

\paragraph{Module categories over $\cC$.} Gapped phases with fusion category symmetry $\cC$ are classified by module categories $\cM$ over $\cC$ \cite{Thorngren:2019iar} (see also \cite{Huang:2021ytb,Inamura:2021wuo,Huang:2021zvu}). A (left) module category $\cM$ over $\cC$ is a category equipped with a left action of $\cC$, i.e.\ $\triangleright: \cC \times \cM \rightarrow \cM$ is defined \cite{Ostrik:2001xnt}.\footnote{Remark: for any module category $\cM$ over $\cC$, there exists a Frobenius algebra $A$ such that $\cM = \Mod_A (\cC)$, that is, $\cM$ is the category of right $A$-modules. Moreover, there is a 1-1 correspondence between indecomposable module categories and Morita classes of separable Frobenius algebras. Two Frobenius algebras $A$ and $B$ are Morita equivalent if $\Mod_A(\cC) \simeq \Mod_B(\cC).$ }  Physically, $\cM$ represents a set of topological boundary conditions of the theory $\fT$ with symmetry $\cC$, since the action $\cC \times \cM \rightarrow \cM$ implies that the lines in $\cC$ can end on the objects $m \in \cM$. For any $m \in \cM$ and $a \in \cC$, the action takes the form 
\begin{equation}
\label{eq:Lea_Davide_intersect}
    a \otimes m = \sum_n \tilde{N}_{am}^n \,n \,,
\end{equation}
where $n\in \cM$ and $\tilde{N}_{am}^n \in \mathbb{N}$ is the dimension of the junction vector space\footnote{The coefficients $\tilde{N}_{am}^n$ have to furnish a non-negative integer representation (NIM-rep) of the fusion ring of $\cC$
\begin{equation}
    \sum_c N_{ab}^c \tilde{N}_{cm}^n = \sum_p \tilde{N}_{bm}^p  \tilde{N}_{ap}^n \,.
\end{equation}}
\begin{equation}\label{eq:module_junction}
\begin{tikzpicture}
\draw [thick,->-,purple](0,0) -- (0,1);
\draw [thick,->-,purple](0,1) -- (0,2);
\draw [thick,->-](-1,1) -- (0,1);
\node[left] at (-1,1) {$a$};
\node[right] at (0,0) {$m$};
\node[right] at (0,2) {$n$};
\draw[black,fill=black] (0,1) ellipse (0.05 and 0.05);
\node[right] at (0,1) {$x$};
\end{tikzpicture}
\end{equation}
Similarly to the standard $F$-symbol in a fusion category, we can define a boundary $F$-symbol $\tilde{F}$ for the action of $\cC$ on $\cM$ which relates the two following configurations\footnote{We omit the labelling of the junction not to clutter the diagram, but it is understood that we should sum also over those labels on the RHS of the diagram.}
\begin{equation}\label{eq:boundary_F}
\begin{tikzpicture}
\begin{scope}[shift={(0,0)}]
    \draw [thick,->-,purple](0,0) -- (0,1);
    \draw [thick,->-,purple](0,1) -- (0,2);
    \draw [thick,->-](-1,1) -- (0,1);
    \draw[thick,->-]  (-1.5,1.75)-- (-1,1);
    \node[left] at (-1.5,1.75) {$a$};
    \draw[thick,->-]  (-1.5,0.25)-- (-1,1);
    \node[left] at (-1.5,0.25) {$b$};
    \node[right] at (0,0) {$m$};
    \node[right] at (0,2) {$n$};
    \node[below] at (-0.5,1) {$c$};
    \node[right] at (0,1) {$=\sum_{p} (\tilde{F}_{ab}^{mn})_{cp}$};
\end{scope}    
\begin{scope}[shift={(3,0)}]
    \draw[->-,thick] (0,0.7) -- (1,0.7);
    \node[left] at (0,0.7) {$b$};
    \draw[->-,thick] (0,1.4) -- (1,1.4);
    \node[left] at (0,1.4) {$a$};
    \draw[->-,thick,purple] (1,0) -- (1,0.7);
    \draw[->-,thick,purple] (1,0.7) -- (1,1.4);
    \draw[->-,thick,purple] (1,1.4) -- (1,2);
    \node[right] at (1,0) {$m$};
    \node[right] at (1,1) {$p$};
    \node[right] at (1,2) {$n$};
\end{scope}
\end{tikzpicture}    
\end{equation}
Similarly to the standard F-symbols, these boundary associators need to satisfy a pentagon identity that constrains the possible solutions. See figure \ref{fig:boundary_pentagon}. 

The correspondence between a module category $\cM$ and a gapped phase $\fT_\cM$ can be understood via an open/closed map, which works as follows. We select a boundary condition $m \in \cM$ and use it to carve out a disk in the bulk TQFT. We can then shrink the boundary circle to zero size and we are left with the insertion of a local operator $v_m$ in the bulk:
\begin{equation}\label{eq:open/closed}
\begin{tikzpicture}
    \draw[thick,->-] (0,0) ellipse (0.5 and 0.5);
    \node at (0.75,0) {$m$};
    \draw[thick,->] (1.5,0) -- (2.5,0) node[midway,below] {shrink};
    \draw[thick,fill=black] (3,0) ellipse (0.05 and 0.05);
     \node at (3.5,0) {$v_m$};
\end{tikzpicture}    
\end{equation}
These local operators form an algebra under OPE. One can show using the properties of the module category that\footnote{In particular, this follows from the fact that the Hom space between two simple module category objects $m$ and $n$ is 1 if $m=n$ and zero otherwise. Then imagine nucleating an $m$ and $n$ bubble and see the two as connected by the identity. We can then perform an $F$-move to join them and form a single bubble, and the observation above gives the desired result.} 
\begin{equation}
    v_m v_n = \delta_{mn} v_n \,.
\end{equation}
The operators $\{ v_m\}$ form then a basis of \textit{idempotents}. Moreover, they are clearly acted upon by the symmetry using the  action $\cC \times \cM \rightarrow \cM$. Therefore, we identify them as the \textit{vacua} of the corresponding 2d TQFT, following from the spontaneous symmetry breaking of (part of) the fusion category symmetry $\cC$. Indeed, a module category $\cM$ over $\cC$ is a
category together with a rule for acting by the objects of $\cC$, compatible with fusion. In the physical setting this is precisely the structure through which $\cC$ acts on a 2d gapped system: the simple objects of $\cM$ label the vacua, and the $\cC$-action permutes them. Different module categories over the same $\cC$ then encode the distinct ways the symmetry can be realised, from (possibly) unbroken to (partially or completely) spontaneously broken.

For a generic fusion category $\cC$, there always exists  the \textit{regular} module category, which corresponds to choosing $\cC$ as a module category over itself. In this case the action $\cC \times \cM \rightarrow \cM$ simply corresponds to the fusion structure of $\cC$ and the boundary $F$-symbol \eqref{eq:boundary_F} reduces to the standard $F$-symbol.\footnote{Notice however that  the regular module category $\cM$ does not have the fusion structure. This is physically intuitive, as you do not fuse boundary conditions.} In this case we get a gapped phase with vacua $v_a$ labelled by the simple objects $a \in \cC$. Moreover, all the vacua are permuted by the action of the symmetry as $a\cdot v_b \ni v_c$ if $N_{ab}^c \neq 0$. Therefore, physically the regular module category corresponds to a gapped phase which fully spontaneously breaks the symmetry. 

On the contrary, a module category with a single object, $\cM=\VecCat$, corresponds to a gapped phase with a single vacuum, where the symmetry is fully preserved. These correspond to invertible theories with symmetry, i.e.\ SPT phases. These are completely trivial if we forget the symmetry, but their non-triviality is encoded in the coupling to a background gauge field for the symmetry that protects them.\footnote{Moreover, since there is no spontaneous symmetry breaking, they cannot be detected using normal local order parameters. Instead, they are usually detected via string order parameters, i.e.\ operators in the twisted sector of the symmetry.} Following our discussion in the introduction, a symmetry $\cC$ is therefore non anomalous if it admits a module category $\cM$ with a single object. This is also known as a \textit{fiber functor}. For example, a fusion category symmetry with a topological  line $a$ with quantum dimension $d_a \notin \Z_+$ is necessarily anomalous. This is because the existence of a fiber functor requires a map $\cC \rightarrow \VecCat$. Physically, each line $a$ in $\cC$ has to be mapped to a vector space of dimension $d_a$, i.e.\ $d_a$ copies of the identity line, which has $d_1=1$, so clearly we cannot find this map when $d_a$ is not an integer. Notice however that there are also anomalous fusion categories where all quantum dimensions are integers.\footnote{As an example of fusion category symmetries that instead \textit{do} admit a fiber functor, see e.g.\ $\Rep(S_3)$, with $S_3$ the permutation group of three elements, and $\Rep(D_8)$, with $D_8$ the dihedral group of order eight \cite{Bhardwaj:2024qrf,Seifnashri:2024dsd}. }
 
\begin{exercise}
Show that indecomposable module categories with a single object for $\cC=\VecCat_G$ with no anomaly are classified by a 2-cocycle $[\beta] \in H^2(G,U(1))$, recovering the SPT classification we referred to previously. 
\end{exercise}

\begin{solution}
    Since the module category consists of a single object and the fusion in $\cC=\VecCat_G$ is completely specified by group multiplication, the boundary $F$-symbol in \eqref{eq:boundary_F} effectively depends only on the labels of the two incoming lines, say $a=g_1$ and $b=g_2$. We then denote $\tilde{F}$ simply by $\beta(g_1,g_2)$. Moreover, since there is no anomaly, $\omega(g_1,g_2,g_3)=1$. Then the pentagon identity in Figure~\ref{fig:boundary_pentagon} for $\tilde{F}$ becomes 
    \begin{equation}
        \beta(g_1,g_2) \beta(g_1g_2,g_3) = \beta(g_2,g_3) \beta(g_1,g_2g_3) \,,
    \end{equation}
    i.e., $\beta$ is a 2-cocycle. One can moreover do a gauge transformation and rescale the junction \eqref{eq:module_junction} by a 1-cochain $\gamma(g)$. This modifies $\beta$ as $\beta(g_1,g_2) \rightarrow \beta(g_1,g_2) \frac{\gamma(g_1) \gamma(g_2)}{\gamma (g_1 g_2)} = \beta(g_1,g_2) \delta \gamma(g_1,g_2)$. Therefore, $[\beta]\in H^2(G,U(1))$. 
\end{solution}

\paragraph{Fusion category symmetries in RCFTs.} In the beginning of this chapter, we stated that we want to use fusion category symmetries to constrain (gapped) RG flows. This is particularly relevant because in 2d there is a large class of theories that has fusion category symmetries. One example is given by \textit{Verlinde lines} in diagonal rational conformal field theories (RCFTs) \cite{Verlinde:1988sn}, i.e.\ RCFTs for which the torus partition function takes the form
 \begin{equation}
    Z(\tau,\bar{\tau}) = \sum_{i,j} n_{ij} \,\chi_i(\tau) \chi_j(\bar{\tau}) \,, \quad n_{ij}=\delta_{ij} \,,
\end{equation}
where $i,j$ run over primaries, $\tau$ is the modulus of the torus, and $\chi_i(\tau)$ is a character of an irrep of the chiral vertex algebra. 
Verlinde lines are in one-to-one correspondence with primary operators $\phi_i$ of the chiral vertex algebras. Their fusion rules follow from the Verlinde formula
\begin{equation}
    l_i \otimes l_j = \bigoplus_k N_{ij}^k \,l_k \,, \quad N_{ij}^k =\sum_l \frac{S^{\rm mod}_{il} S^{\rm mod}_{jl} (S^{\rm mod}_{kl})^*}{S^{\rm mod}_{0l}}
\end{equation}
and coincide with  the OPE of primary operators.\footnote{In the case of Verlinde lines, the fusion category can be equipped with a \textit{braiding}, which is a compatible family of morphisms $a \otimes b \xrightarrow{\sim } b \otimes a$ (a necessary condition for this is the fusion ring to be commutative, i.e.\ $N_{ab}^c=N_{ba}^c$). The category acquires then extra structures and the Verlinde lines form what is known as a modular tensor category (MTC) (this requires in particular the braiding to be non-degenerate).} They act diagonally on primaries $| \phi_j\rangle$ as 
\begin{equation}
    l_i | \phi_j\rangle = \frac{S^{\rm mod}_{ij}}{S^{\rm mod}_{0j}} | \phi_j\rangle \,.
\end{equation}
Here $S^{\rm mod}$ is the modular $S$ matrix, defined such that 
\begin{equation}
    \chi_i(-1/\tau) = \sum_j S^{\rm mod}_{ij} \,\chi_j (\tau) \,.
\end{equation}

We will discuss two examples of RCFTs; for further discussion see \cite{Chang:2018iay}.

\paragraph{Ising CFT.} The critical Ising CFT with central charge $c=1/2$ that we have already encountered is a rational CFT. It is also known as the minimal model $M(4,3)$. It has three primaries, the identity $1_{0,0}$ ($\phi_{1,1}$), the spin operator $\sigma_{\frac{1}{16},\frac{1}{16}}$ ($\phi_{1,2}$) and the energy operator $\epsilon_{\frac{1}{2},\frac{1}{2}}$ ($\phi_{2,1}$)\,,  where $(h,\bar{h})$ are the conformal weights (such that the conformal dimension is $\Delta = h + \bar{h}$ and the spin is $s = h -\bar{h}$).\footnote{The primaries $\phi_{r,s}$ for the minimal model $M(p,q)$ have conformal weights $h_{r,s} = \frac{(pr-qs)^2-(p-q)^2}{4pq}$, with $1 \leq r \leq q-1$ and $1 \leq s \leq p-1$.}
As we have seen, the Ising CFT also has three topological line operators $1,\eta,\cN$. The correspondence with primaries is 
\begin{equation}
    1 \leftrightarrow 1 \,,\; \sigma \leftrightarrow \cN \,,\; \epsilon \leftrightarrow \eta \,.
\end{equation}
Their action on the primaries is as follows 
\begin{equation}
\begin{array}{c|c c c}
 & 1 & \epsilon & \sigma\\
\hline
1 & 1 & 1 & 1\\
\eta & 1 & 1 & -1 \\ 
\cN & \sqrt{2} & -\sqrt{2} & 0 
\end{array}    
\end{equation}
Notice a few things: $\cN$ acts on the identity by its quantum dimension, and invertibly (by a $-$ sign) on $\epsilon$. The fact that it maps $\sigma$ to 0 is due to the fact that, as we know, $\cN$ actually maps $\sigma$ to $\mu$, which lives in a different Hilbert space $\cH_\eta$. 

Consider deforming the Ising CFT by the energy operator $\epsilon$, which is relevant
\begin{equation}\label{eq:Ising_transition}
    S_\text{Ising} \rightarrow S_\text{Ising} + \lambda \int  \epsilon \,.
\end{equation}
This flow is known to end in two gapped phases depending on the sign of the deformation $\lambda$. Notice that $\epsilon$ commutes only with the invertible $\Z_2$ symmetry. Therefore, the flow does not explicitly break $\Z_2$, and the two gapped phases must be $\Z_2$-symmetric gapped phases (in which $\Z_2$ may be spontaneously broken). There are two possibilities for a $\Z_2$ symmetric gapped phase in 2d: a phase with a single vacuum $v_0$ where the symmetry is unbroken, and a phase with two vacua $v_\pm$ exchanged by the $\Z_2$ symmetry, which is then spontaneously broken. The theory \eqref{eq:Ising_transition} flows to these two gapped phases, and indeed the critical Ising CFT describes the phase transition between a disorder phase ($\Z_2$ unbroken) and an order phase ($\Z_2$ spontaneously broken). Notice also that, since $\mathcal{N}$ acts on $\epsilon$ with a $-$ sign, the non-invertible symmetry maps the deformation with $\lambda$ to the one with $-\lambda$, and therefore exchanges the two gapped phases: this is nothing but the Kramers–Wannier duality between the order and disorder phases.

\paragraph{Tricritical Ising CFT.}  We now consider the tricritical Ising CFT with central charge $c=7/10$, also known as the minimal model $M(5,4)$. This has six primaries $1_{0,0}$, $\epsilon_{\frac{1}{10},\frac{1}{10}}$, $\epsilon'_{\frac{3}{5},\frac{3}{5}}$, $\epsilon''_{\frac{3}{2},\frac{3}{2}}$, $\sigma_{\frac{3}{80},\frac{3}{80}}$, $\sigma'_{\frac{7}{16},\frac{7}{16}}$.  Correspondingly, there are six Verlinde lines, $1,\eta,\cN, \tau, \eta\tau , \cN \tau$. Here $1,\eta,\cN$ generate an $\Ising$ symmetry, while $\tau$ is the generator of a $\Fib$ symmetry. The action on the primaries is as follows 
\begin{equation}
\begin{array}{c|c c c c c c }
 & 1 & \epsilon & \epsilon' & \epsilon'' & \sigma & \sigma' \\
\hline
1 & 1 & 1 & 1 & 1 & 1 & 1\\
\eta & 1 & 1 & 1 & 1 & -1 & -1\\ 
\cN & \sqrt{2} & -\sqrt{2} &  \sqrt{2} & -\sqrt{2} & 0 & 0 \\
\tau & \varphi & -\varphi^{-1} & -\varphi^{-1} & \varphi & -\varphi^{-1} & \varphi
\end{array}    
\end{equation}
Here $\varphi = \frac{1+\sqrt{5}}{2}$ is the quantum dimension of $\tau$.

Consider deforming the tricritical Ising CFT by the operator $\epsilon'$, which is relevant
\begin{equation}\label{eq:triIsing_transition}
    S_\text{triIsing} \rightarrow S_\text{triIsing} + \lambda \int  \epsilon' \,.
\end{equation}
Notice that $\epsilon'$ commutes with the full $\Ising$ symmetry. It is known that for $\lambda <0$ this flow ends on a gapped phase with three vacua, while for $\lambda > 0 $ it flows to the previous minimal model, the critical Ising CFT \cite{Huse:1984mn,Zamolodchikov:1991vx}. Let us understand this from a symmetry perspective. Since the flow preserves $\Ising$, it has to end up in phases that also have the same symmetry. For the gapped flow, we need to understand the possible gapped phases with $\Ising$ symmetry. As we said, these are classified by module categories. For $\cC = \Ising$, there exists only the regular module category, namely $\cM = \Ising$ itself.\footnote{We will show this in Section~\ \ref{sec:SymTFT} using the so-called SymTFT.} This has then three simple objects, which we call $v_{\cN}$, $v_1$ and $v_\eta$, corresponding to the simple objects of $\Ising$, on which the symmetry acts by fusion as\footnote{Up to Euler-counterterms, as we will see in Section~\ \ref{sec:SymTFT}.}
\begin{equation}
\begin{aligned}
    \eta&: \qquad v_\cN \rightarrow v_\cN \,,\quad v_1 \leftrightarrow v_\eta \\
    \cN&: \qquad v_\cN \rightarrow v_1 \oplus v_\eta \,,\quad v_1,v_\eta \rightarrow v_\cN \,.
\end{aligned}
\end{equation}
Physically, it means the $\Ising$ symmetry is fully anomalous, that is, it can be only realised in a gapped phase with three vacua that fully spontaneously breaks the symmetry (meaning no vacuum is left invariant under the full $\Ising$ symmetry). 
This is precisely the gapped phase \eqref{eq:triIsing_transition} flows to for $\lambda < 0$.

\subsubsection{Spin selection rules}\label{sec:spin_sel}

The categorical manipulations we have explored can also be used to derive constraints on the spin of states in $\cH_a$, the Hilbert space of states twisted by a line $a$ in the symmetry category $\cC$ \cite{Chang:2018iay,Lin:2019kpn}. Let us explore this in the simplest case of $\cC=\VecCat_{\Z_2}$, where we will derive a consequence of the possible anomaly  $[\omega]\in H^3(\mathbb{Z}_2,U(1))=\mathbb{Z}_2$. 

Recall that on the cylinder the spin $s=h-\bar h$ of a state is its momentum around the spatial
circle (we take $c=\bar c$): rotating the circle by an angle $\theta$ acts on the state as $e^{i\theta s}$. For a
state in the untwisted Hilbert space $\mathcal{H}$, a rotation by $2\pi$ brings us back to where
we started, so that $e^{2\pi i s}=1$. This is just the statement that local operators in a bosonic theory have integer spin. What happens in $\mathcal{H}_\eta$? Now the $\eta$ line pierces the spatial circle
at one point, and a rotation by $2\pi$ drags this point once around the circle, so that the
$\eta$ line ends up wound once around the cylinder (see the second picture in \eqref{eq:Z2twist}).
Let us then rotate twice, so that the $\eta$ line winds twice around the cylinder. To see what
happens, in \eqref{eq:Z2zigzag} we cut the cylinder open along a vertical line (the two dashed
sides are identified). There is now a region where two strands of $\eta$ run next to each other
(dotted box in the first picture), and there we can reconnect them using the completeness relation
\eqref{eq:orth_comp_basis}: since $\eta\otimes\eta=1$, only the identity channel contributes, with coefficient $1$. We still have a single $\eta$ line, but following it from the bottom, it now turns
back at the junction $\eta\otimes\eta\to1$, runs backwards around the cylinder, and turns forward
again at the junction $1\to\eta\otimes\eta$ (the two dots in the second picture). Its net winding
is zero, so that we can deform it into a straight line with a zig-zag. Straightening the zig-zag
requires one $F$-move with all external lines equal to $\eta$ and the identity as intermediate line, followed by the removal of a bubble, which gives a factor $1$ since the line is invertible \cite{Lin:2019kpn}.
\begin{equation}\label{eq:Z2zigzag}
  \begin{tikzpicture}[baseline={(0,1.0)},x=1.3cm,y=2.1cm]
    \draw[gray!60] (0,0) -- (1,0) (0,1) -- (1,1);
    \draw[gray!60,densely dashed] (0,0) -- (0,1) (1,0) -- (1,1);
    \draw[purple,thick,-stealth] (0.5,0) -- (0.775,0.1375);
    \draw[purple,thick] (0.775,0.1375) -- (1,0.25);
    \draw[purple,thick,-stealth] (0,0.25) -- (0.3,0.4);
    \draw[purple,thick] (0.3,0.4) -- (1,0.75);
    \draw[purple,thick,-stealth] (0,0.75) -- (0.25,0.875);
    \draw[purple,thick] (0.25,0.875) -- (0.5,1);
    \draw[gray,densely dotted,rounded corners=4pt] (0.53,0.01) rectangle (0.97,0.74);
  \end{tikzpicture}%
  \;=\;%
  \begin{tikzpicture}[baseline={(0,1.0)},x=1.3cm,y=2.1cm]
    \draw[gray!60] (0,0) -- (1,0) (0,1) -- (1,1);
    \draw[gray!60,densely dashed] (0,0) -- (0,1) (1,0) -- (1,1);
    \draw[purple,thick,-stealth] (0.5,0) -- (0.55,0.025) to[out=39,in=262] (0.647,0.136);
    \draw[purple,thick] (0.647,0.136) to[out=82,in=-90] (0.65,0.275);
    \draw[purple,thick,-stealth] (0,0.25) -- (0.3,0.4);
    \draw[purple,thick] (0.3,0.4) -- (0.55,0.525) to[out=39,in=90] (0.65,0.275);
    \draw[purple,thick,-stealth] (0.85,0.475) to[out=-90,in=96] (0.853,0.289);
    \draw[purple,thick] (0.853,0.289) to[out=-84,in=219] (0.95,0.225) -- (1,0.25);
    \draw[purple,thick,-stealth] (0.85,0.475) to[out=90,in=262] (0.853,0.614);
    \draw[purple,thick] (0.853,0.614) to[out=82,in=219] (0.95,0.725) -- (1,0.75);
    \draw[purple,thick,-stealth] (0,0.75) -- (0.25,0.875);
    \draw[purple,thick] (0.25,0.875) -- (0.5,1);
    \fill[purple] (0.65,0.275) circle (1.6pt) (0.85,0.475) circle (1.6pt);
  \end{tikzpicture}%
  \;=\;%
  \begin{tikzpicture}[baseline={(0,1.0)},x=1.3cm,y=2.1cm]
    \draw[gray!60] (0,0) -- (1,0) (0,1) -- (1,1);
    \draw[gray!60,densely dashed] (0,0) -- (0,1) (1,0) -- (1,1);
    \draw[purple,thick,-stealth] (0.3,0) -- (0.3,0.3);
    \draw[purple,thick] (0.3,0.3) -- (0.3,0.62) to[out=90,in=180] (0.4,0.72);
    \draw[purple,thick,-stealth] (0.6,0.28) to[out=180,in=-90] (0.5,0.38) -- (0.5,0.5);
    \draw[purple,thick] (0.5,0.5) -- (0.5,0.62) to[out=90,in=0] (0.4,0.72);
    \draw[purple,thick] (0.6,0.28) to[out=0,in=-90] (0.7,0.38);
    \draw[purple,thick,-stealth] (0.7,0.38) -- (0.7,0.75);
    \draw[purple,thick] (0.7,0.75) -- (0.7,1);
    \fill[purple] (0.4,0.72) circle (1.6pt) (0.6,0.28) circle (1.6pt);
  \end{tikzpicture}%
  \;=\;F^{\eta\eta\eta}_{\eta}\;%
  \begin{tikzpicture}[baseline={(0,1.0)},x=1.3cm,y=2.1cm]
    \draw[gray!60] (0,0) -- (1,0) (0,1) -- (1,1);
    \draw[gray!60,densely dashed] (0,0) -- (0,1) (1,0) -- (1,1);
    \draw[purple,thick,-stealth] (0.5,0) -- (0.5,0.55);
    \draw[purple,thick] (0.5,0.55) -- (0.5,1);
  \end{tikzpicture}%
  \,,\qquad
  F^{\eta\eta\eta}_{\eta}=\omega(\eta,\eta,\eta)=\pm1\,.
\end{equation}
In terms of the cylinder, we have therefore found
\begin{equation}\label{eq:Z2twist}
  \begin{tikzpicture}[baseline={(0,0.6)},scale=0.58]
    \draw[dashed] (1,0) arc (0:180:1cm and 0.3cm);
    \draw (-1,0) arc (180:360:1cm and 0.3cm);
    \draw (0,2.4) ellipse (1cm and 0.3cm);
    \draw (-1,0) -- (-1,2.4) (1,0) -- (1,2.4);
    \draw[purple,thick] (0,-0.3) -- (0,2.1);
    \node[purple,right] at (0,1.2) {\scriptsize $\eta$};
  \end{tikzpicture}%
  \;\xrightarrow{\;2\pi\;}\;%
  \begin{tikzpicture}[baseline={(0,0.6)},scale=0.58]
    \draw[dashed] (1,0) arc (0:180:1cm and 0.3cm);
    \draw (-1,0) arc (180:360:1cm and 0.3cm);
    \draw (0,2.4) ellipse (1cm and 0.3cm);
    \draw (-1,0) -- (-1,2.4) (1,0) -- (1,2.4);
    \draw[purple,thick,solid,domain=0:0.25,samples=30,variable=\t] plot ({sin(360*\t)},{2.4*\t-0.3*cos(360*\t)});
    \draw[purple,thick,dashed,domain=0.25:0.75,samples=30,variable=\t] plot ({sin(360*\t)},{2.4*\t-0.3*cos(360*\t)});
    \draw[purple,thick,solid,domain=0.75:1,samples=30,variable=\t] plot ({sin(360*\t)},{2.4*\t-0.3*cos(360*\t)});
  \end{tikzpicture}%
  \;\xrightarrow{\;2\pi\;}\;%
  \begin{tikzpicture}[baseline={(0,0.6)},scale=0.58]
    \draw[dashed] (1,0) arc (0:180:1cm and 0.3cm);
    \draw (-1,0) arc (180:360:1cm and 0.3cm);
    \draw (0,2.4) ellipse (1cm and 0.3cm);
    \draw (-1,0) -- (-1,2.4) (1,0) -- (1,2.4);
    \draw[purple,thick,solid,domain=0:0.125,samples=30,variable=\t] plot ({sin(720*\t)},{2.4*\t-0.3*cos(720*\t)});
    \draw[purple,thick,dashed,domain=0.125:0.375,samples=30,variable=\t] plot ({sin(720*\t)},{2.4*\t-0.3*cos(720*\t)});
    \draw[purple,thick,solid,domain=0.375:0.625,samples=30,variable=\t] plot ({sin(720*\t)},{2.4*\t-0.3*cos(720*\t)});
    \draw[purple,thick,dashed,domain=0.625:0.875,samples=30,variable=\t] plot ({sin(720*\t)},{2.4*\t-0.3*cos(720*\t)});
    \draw[purple,thick,solid,domain=0.875:1,samples=30,variable=\t] plot ({sin(720*\t)},{2.4*\t-0.3*cos(720*\t)});
  \end{tikzpicture}%
  \;=\;\omega(\eta,\eta,\eta)\;%
  \begin{tikzpicture}[baseline={(0,0.6)},scale=0.58]
    \draw[dashed] (1,0) arc (0:180:1cm and 0.3cm);
    \draw (-1,0) arc (180:360:1cm and 0.3cm);
    \draw (0,2.4) ellipse (1cm and 0.3cm);
    \draw (-1,0) -- (-1,2.4) (1,0) -- (1,2.4);
    \draw[purple,thick] (0,-0.3) -- (0,2.1);
    \node[purple,right] at (0,1.2) {\scriptsize $\eta$};
  \end{tikzpicture}%
  \qquad\Longrightarrow\qquad e^{4\pi i s}=\omega(\eta,\eta,\eta)\,.
\end{equation}
Notice that $\omega(\eta,\eta,\eta)$ cannot be changed by a gauge transformation and it
is $-1$ precisely when the $\mathbb{Z}_2$ is anomalous. We conclude that the states in $\mathcal{H}_\eta$ have spins
\begin{equation}\label{eq:Z2spin}
  s\in\tfrac12\mathbb{Z}\quad(\text{no anomaly})\,,\qquad\qquad
  s\in\tfrac14+\tfrac12\mathbb{Z}\quad(\text{anomaly})\,.
\end{equation}
The generalisation to $\mathbb{Z}_n$ symmetries and to twisting by non-invertible symmetries can be found in \cite{Chang:2018iay}.

\subsubsection{Modified crossing}

Let us review finally a very nice application of fusion category symmetries from \cite{Copetti:2024rqj, Copetti:2024dcz}, in which the authors showed that the crossing symmetry of scattering $S$-matrices is modified in the presence of non-invertible symmetries (n.b.\
 this is not the modular $S$-matrix we have introduced above). 

We consider the scattering of kinks, which are massive excitations that  interpolate between different vacua. We restrict to cases where the fusion category symmetry $\cC$ is fully spontaneously broken (in terms of the module categories introduced before, $\cM=\cC_{\text{reg}}$). In particular, we focus on $2\rightarrow2$ scattering of kinks of identical mass. The $S$-matrix depends on the rapidity difference $\theta = \theta_1 - \theta_2$ with $p_i^\mu = (m \cosh(\theta_i),m \sinh(\theta_i))$. Pictorially, we can represent the $S$-matrix as 
\begin{equation}
\begin{tikzpicture}
    \node[] at (-2,0) {$S^{ab}_{dc}(\theta)=$};
    \draw[thick] (0,0) circle (0.5);
    \node at (0,0) {\small $S$};
    \draw[thick,->-] (-0.35,0.35) -- (-1.2,1.2) ;
    \draw[thick,->-] (-1.2,-1.2) -- (-0.35,-0.35);
    \draw[thick,->-] (0.35,0.35) -- (1.2,1.2);
    \draw[thick,->-] (1.2,-1.2) -- (0.35,-0.35);
    \node at (0,0.85) {\small $v_a$};
    \node at (0.85,0) {\small $v_b$};
    \node at (0,-0.85) {\small $v_c$};
    \node at (-0.85,0) {\small $v_d$};
    \node at (-1.25,-1.55) {\small $\theta_1$};
    \node at (1.25,-1.55) {\small $\theta_2$};
\end{tikzpicture}    
\end{equation}
where $v_a,v_b,v_c,v_d$ denote four (distinct) vacua. Notice you can only scatter kinks that share a vacuum. This $S$-matrix has to satisfy a series of conditions. The first one is crossing symmetry, which relates the $s$-channel (direct scattering) to the $t$-channel (where one particle is viewed as an outgoing anti-particle) and reads 
\begin{equation}\label{eq:crossing}
    S^{ab}_{dc} (\theta) = S^{bc}_{ad} (i \pi - \theta) \,.
\end{equation}
Pictorially, 
\begin{equation}
\begin{tikzpicture}
    \draw[thick] (0,0) circle (0.5);
    \node at (0,0) {\small $S$};
    \draw[thick,->-] (-0.35,0.35) -- (-1.2,1.2) ;
    \draw[thick,->-] (-1.2,-1.2) -- (-0.35,-0.35);
    \draw[thick,->-] (0.35,0.35) -- (1.2,1.2);
    \draw[thick,->-] (1.2,-1.2) -- (0.35,-0.35);
    \node at (0,0.85) {\small $v_a$};
    \node at (0.85,0) {\small $v_b$};
    \node at (0,-0.85) {\small $v_c$};
    \node at (-0.85,0) {\small $v_d$};
    \node at (-1.25,-1.55) {\small $\theta_1$};
    \node at (1.25,-1.55) {\small $\theta_2$};
    \node at (2,0) {$=$};
    \begin{scope}[shift={(4,0)}]
    \draw[thick] (0,0) circle (0.5);
    \node at (0,0) {\small $S$};
    \draw[thick,->-] (-0.35,0.35) -- (-1.2,1.2) ;
    \draw[thick,->-] (-0.35,-0.35) -- (-1.2,-1.2) ;
    \draw[thick,->-] (1.2,1.2) -- (0.35,0.35);
    \draw[thick,->-] (1.2,-1.2) -- (0.35,-0.35);
    \node at (0,0.85) {\small $v_b$};
    \node at (0.85,0) {\small $v_c$};
    \node at (0,-0.85) {\small $v_d$};
    \node at (-0.85,0) {\small $v_a$};
    \node at (-1.25,-1.55) {\small $\theta_1$};
    \node at (1.25,-1.55) {\small $\theta_2$};
    \end{scope}
\end{tikzpicture}    
\end{equation}
For an \textit{integrable} theory in 2d, we also have two further conditions. The first one is braiding unitarity, which schematically reads
\begin{equation}\label{eq:unitarity}
S(\theta)S(-\theta)=1 .
\end{equation}
This relation expresses the fact that exchanging two particles twice restores their original ordering and acts as the identity on their internal states. For real rapidities, conservation of probability requires
$$
S^\dagger(\theta) S(\theta)=1 \,.
$$
The two conditions are equivalent when the inverse exchange is represented by the adjoint, $S(-\theta)=S(\theta)^\dagger$, with the particle labels suppressed. See~\eqref{eq:Davide_unit_braidingunit_matrix} for the corresponding relations with explicit representation labels.
Secondly, we have the Yang-Baxter equation, the hallmark of integrability, which relates a three-particle scattering to a two-particle scattering. In particular, it says that scattering particles in the order $(12)\rightarrow (13) \rightarrow (23)$ is the same as scattering them in the order $(23)\rightarrow (13) \rightarrow (12)$. Schematically,
\begin{equation}\label{eq:yang-baxter}
    S (\theta_{12}) S (\theta_{13}) S (\theta_{23}) =  S (\theta_{23}) S (\theta_{13}) S (\theta_{12}) \,.
\end{equation}
If the theory also has a fusion category symmetry $\cC$,  the $S$-matrix also needs to satisfy the following Ward identity for a topological line $l \in \cC$
\begin{equation}\label{eq:WI}
\begin{tikzpicture}
    \node at (-2,0) {$\sum_g$};
    \draw[thick] (0,0) circle (0.5);
    \node at (0,0) {\small $S$};
    \draw[thick,->-] (-0.35,0.35) -- (-1.2,1.2) ;
    \draw[thick,->-] (-1.2,-1.2) -- (-0.35,-0.35);
    \draw[thick,->-] (0.35,0.35) -- (1.2,1.2);
    \draw[thick,->-] (1.2,-1.2) -- (0.35,-0.35);
    \draw[thick,purple] (-1.75,0.9) -- (1.75,0.9);
    \node[purple] at (-2,0.9) {$\varphi$};
    \node at (1.5,1.1) {\small$v_{c'}$};
    \node at (0,1.1) {\small$v_{b'}$};
    \node at (-1.5,1.1) {\small$v_{a'}$};
    \node at (0,0.65) {\small $v_g$};
    \node at (0.85,0) {\small $v_c$};
    \node at (0,-0.85) {\small $v_b$};
    \node at (-0.85,0) {\small $v_a$};
    \node at (-1.25,-1.55) {\small $\theta_1$};
    \node at (1.25,-1.55) {\small $\theta_2$};
    \node at (2.5,0) {$=\;\sum_g$};
    \begin{scope}[shift={(5,0)}]
    \node at (0,0) {\small $S$};
    \draw[thick] (0,0) circle (0.5);
    \draw[thick,->-] (-0.35,0.35) -- (-1.2,1.2) ;
    \draw[thick,->-] (-1.2,-1.2) -- (-0.35,-0.35);
    \draw[thick,->-] (0.35,0.35) -- (1.2,1.2);
    \draw[thick,->-] (1.2,-1.2) -- (0.35,-0.35);
    \draw[thick,purple] (-1.75,-0.9) -- (1.75,-0.9);
    \node[purple] at (-2,-0.9) {$\varphi$};
    \node at (1.5,-1.1) {\small$v_{c}$};
    \node at (0,-1.1) {\small$v_{b}$};
    \node at (-1.5,-1.1) {\small$v_{a}$};
    \node at (0,0.85) {\small $v_{b'}$};
    \node at (0.85,0) {\small $v_{c'}$};
    \node at (0,-0.7) {\small $v_g$};
    \node at (-0.85,0) {\small $v_{a'}$};
    \node at (-1.25,-1.55) {\small $\theta_1$};
    \node at (1.25,-1.55) {\small $\theta_2$};
    \end{scope}
\end{tikzpicture}    
\end{equation}
The action above can be computed concretely in terms of the $F$-symbols of the fusion category $\cC$, as shown in \cite{Copetti:2024rqj}. To see this, let us start by computing the symmetry action on a kink. We describe a state in the Hilbert space of kinks interpolating between vacua $v_a$ and $v_b$ as a state on an interval with boundary conditions at the two ends specifying the two vacua, with length of the interval going to infinity. Notice that in the special case $a=b$, we consider an excitation which lives inside a single vacuum, which is called a \textit{breather}. We write $\kket{a}$ for a state with boundary condition indicating the vacuum $v_a$ and  $\kket{a;b}$ for a state with boundary conditions specifying $v_a$ and $v_b$ at the two ends. To define them we regulate space-time by a Euclidean disk of radius $R\gg m^{-1}$ and send $R\to\infty$ at the end. A ket is prepared by the path integral on the lower half-disk, the bra is its mirror image, and an inner product is the path integral on the full disk.  Recall we are in a situation when the symmetry is spontaneously broken ($\cM$ is the regular module category), and therefore there is a 1-to-1 correspondence between vacua $v_a$ and topological line operators $a \in \cC$, with the symmetry acting as $a \cdot v_b \ni v_c$ if $N_{ab}^c\neq0$. Let us then start by considering the state $\kket{1}$, with boundary condition corresponding to the vacuum $v_1$ at infinity, and normalizing it to 1: $\dbraket{1}{1}=1$. Every other vacuum $v_a$ can be obtained by applying the line operator $a \in \cC$ to $v_1$, from which it follows that $\dbraket{a}{a}=d_a$. 
Now let us consider the norm of a kink state $\kket{a;b}$. Importantly, deep in the IR a kink worldline cannot be distinguished from the topological line $v$ separating two neighbouring vacua $v_a$ and $v_b$, which means the norm is given by evaluating a network of topological lines. 

In pictures, the states are defined as
\begin{equation}
  \kket{1}=
  \begin{tikzpicture}[baseline={(0,-0.6)},scale=0.75]
    \draw[kbd] (-1.4,0) arc (180:360:1.4);
    \draw[kslice] (-1.4,0)--(1.4,0);
    \node[font=\scriptsize,color=kinkbd] at (0,-0.7) {$0$};
  \end{tikzpicture}
  ,\qquad
  \kket{a}=
  \begin{tikzpicture}[baseline={(0,-0.6)},scale=0.75]
    \draw[kbd] (-1.4,0) arc (180:360:1.4);
    \draw[kslice] (-1.4,0)--(1.4,0);
    \draw[kvac] (-1.1,0) arc (180:360:1.1);
    \node at (0,-0.75) {$a$};
  \end{tikzpicture}
  ,\qquad
  \kket{a;b}=
  \begin{tikzpicture}[baseline={(0,-0.6)},scale=0.75]
    \draw[kbd] (-1.4,0) arc (180:360:1.4);
    \draw[kslice] (-1.4,0)--(1.4,0);
    \draw[kvac] (-1.1,0) arc (180:270:1.1);
    \draw[kvac] (0,-1.1) arc (270:360:1.1);
    \draw[thick,blue] (0,-1.1)--(0,0);
    \fill (0,-1.1) circle (1.6pt);
    \node at (-0.62,-0.55) {$a$}; \node at (0.62,-0.55) {$b$};
    \node[blue] at (0.22,-0.32) {$v$};
  \end{tikzpicture}
  \label{kink-eq-dictionary}
\end{equation}
where $v$ is the topological line operator corresponding to a kink, and the norms can be computed simply by evaluating
\begin{equation}
  \dbraket{a}{a}=
  \begin{tikzpicture}[baseline=-0.5ex,scale=0.55]
    \draw[kbd] (0,0) circle (1.4);
    \draw[kslice] (-1.4,0)--(1.4,0);
    \draw[kvac] (0,0) circle (1.05);
    \node at (0,-0.65) {\scriptsize $a$};
  \end{tikzpicture}
  =\qd_a ,
  \qquad
  \dbraket{a;b}{a;b}=
  \begin{tikzpicture}[baseline=-0.5ex,scale=0.55]
    \draw[kbd] (0,0) circle (1.4);
    \draw[kslice] (-1.4,0)--(1.4,0);
    \draw[kvac] (0,1.05) arc (90:270:1.05);
    \draw[kvac] (0,-1.05) arc (-90:90:1.05);
    \draw[thick,blue] (0,-1.05)--(0,1.05);
    \fill (0,1.05) circle (2pt); \fill (0,-1.05) circle (2pt);
    \node at (-0.65,0.3) {\scriptsize $a$};
    \node at (0.65,0.3) {\scriptsize $b$};
    \node[blue] at (0.22,-0.45) {\scriptsize $v$};
  \end{tikzpicture}
  =\Theta(a,v,b)=\sqrt{\qd_a\qd_b\qd_v}\,.
  \label{kink-eq-norms}
\end{equation}
Here for simplicity we are focusing on cases when all lines are unoriented ($\bar{a}= a$), and the fusion is 
multiplicity-free ($N_{ab}^c\in\{0,1\}$). The second diagram, in particular, is the so called $\Theta$ diagram 
\begin{equation}
  \Theta(a,b,c)\equiv
  \begin{tikzpicture}[baseline=-0.5ex,scale=0.55]
    \draw[kvac] (0,0) circle (1);
    \draw[kvac] (0,-1)--(0,1);
    \fill (0,1) circle (2pt); \fill (0,-1) circle (2pt);
    \node at (-1.35,0) {\scriptsize $a$};
    \node at (0.28,0) {\scriptsize $b$};
    \node at (1.35,0) {\scriptsize $c$};
  \end{tikzpicture}
  =\sqrt{\qd_a\qd_b\qd_c}\;N_{ab}{}^{c}.
  \label{kink-eq-theta}
\end{equation}
which can be evaluated explicitly by removing a bubble using the orthogonality relation in \eqref{eq:orth_comp_basis}.

We now consider the symmetry action by a topological line $\varphi$ on a state $\kket{a}$. This corresponds again to evaluating the $\Theta$ diagram 
\begin{equation}
  \bbra{b}\mathcal \varphi\kket{a}=
  \begin{tikzpicture}[baseline=-0.5ex,scale=0.55]
    \draw[kbd] (0,0) circle (1.4);
    \draw[kvac] (-1.05,0) arc (180:360:1.05);
    \draw[kvac] (1.05,0) arc (0:180:1.05);
    \draw[thick,purple] (-1.05,0) to (1.05,0);
    \fill (-1.05,0) circle (2pt); \fill (1.05,0) circle (2pt);
    \node at (0,-0.65) {\scriptsize $a$};
    \node at (0,0.68) {\scriptsize $b$};
    \node[purple] at (-0.5,0.2) {\scriptsize $\varphi$};
  \end{tikzpicture}
=\Theta(a,\varphi,b)=\sqrt{\qd_a\qd_b\qd_\varphi}\;N_{\varphi a}{}^{b}.
\end{equation}
The matrix element of $\varphi$ acting on normalized states is then 
\begin{equation} 
    \frac{\bbra{b}\varphi\kket{a}}{\sqrt{\dbraket{a}{a}\dbraket{b}{b}}}
  = \sqrt{d_\varphi}N_{\varphi a}{}^{b} \,,
\end{equation}
which contains an extra factor of $\sqrt{d_\varphi}$ compared to the usual action  $\varphi \kket{a} = N_{a \varphi}^b \kket{b}$ on the circle. Therefore, we reabsorb it by defining a new line operator on the infinite line 
\begin{equation}
    \hat{\varphi} := \frac{1}{\sqrt{d_\varphi}} \varphi \,.
\end{equation}

Now we finally have all the ingredients to compute the symmetry action of a line $\varphi$ on a kink state $\kket{a;b}$. This corresponds to the evaluation of the following diagram 
\begin{equation}
  \begin{tikzpicture}[baseline=-0.5ex,scale=0.7]
    \draw[kbd] (0,0) circle (1.6);
    \draw[kvac] (-1.2,0) arc (180:270:1.2);
    \draw[kvac] (0,-1.2) arc (270:360:1.2);
    \draw[kvac] (1.2,0) arc (0:90:1.2);
    \draw[kvac] (0,1.2) arc (90:180:1.2);
    \draw[thick,purple] (-1.2,0)--(1.2,0);
    \draw[thick,blue] (0,-1.2)--(0,1.2);
    \foreach \p in {(-1.2,0),(1.2,0),(0,-1.2),(0,1.2)} \fill \p circle (2pt);
    \node at (-0.62,-0.62) {\scriptsize $a$};
    \node at (0.62,-0.62) {\scriptsize $b$};
    \node at (0.62,0.62) {\scriptsize $b'$};
    \node at (-0.62,0.62) {\scriptsize $a'$};
    \node[purple] at (-0.3,0.2) {\scriptsize $\varphi$};
    \node[blue] at (0.2,-0.75) {\scriptsize $v$};
  \end{tikzpicture}
  \label{kink-eq-crossing}
\end{equation}
where it is important to notice that the lines $v$ and $\varphi$ \textit{do not} actually cross, despite the drawing. The intuition is that the symmetry action of $\varphi$ on the kink should follow entirely from the action of $\varphi$ on the vacua the kink interpolates between. This diagram can be evaluated performing first the $F$-move $[F^{\varphi a' v}_b]_{a b'}$, which moves $\varphi$ and $v$ past each other, and simplifying the resulting bubbles in the diagram using twice the orthogonality relation in \eqref{eq:orth_comp_basis}. Concretely, evaluating the network in \eqref{kink-eq-crossing} gives the factors 
\begin{equation}
    [F^{\varphi a' v}_b]_{a b'} \left( d_{a'}d_v \right)^{1/2} \left( d_{\varphi}d_b \right)^{1/2} \,.
\end{equation}
On normalized states and  using the rescaled operator $\hat{\varphi}$, we get 
\begin{equation}
    \frac{\bbra{a';b'} \hat{\varphi}\kket{a;b}}{\sqrt{\dbraket{a;b}{a;b} \dbraket{a';b'}{a';b'}}} = \big(\qd_a\qd_{a'}\qd_b\qd_{b'}\big)^{1/4}
  \tet{\varphi}{a'}{a}{v}{b}{b'} \,,
\end{equation}
where we used the \textit{tetrahedral} symbol, related to the $F$-symbols by
\begin{equation}
  \tet{a}{b}{x}{c}{d}{y}=\frac{1}{\sqrt{\qd_x\qd_y}}\,\big(F^{abc}_{d}\big)_{xy} \,.
\end{equation}
Drawing the matrix element schematically, we can draw the following picture for the symmetry action
\begin{equation}
  \begin{tikzpicture}[baseline=-0.5ex,scale=0.9]
    \draw[thick,blue] (0,-1)--(0,1);
    \node[above,blue] at (0,1) {\small $v$};
    \draw[thick,purple] (-1.2,0)--(1.2,0);
    \node[left,purple] at (-1.2,0) {\small $\varphi$};
    \node at (-0.55,-0.5) {$a$};  \node at (0.55,-0.5) {$b$};
    \node at (-0.55, 0.5) {$a'$}; \node at (0.55, 0.5) {$b'$};
  \end{tikzpicture}
  \;:\qquad
  \;
  \hat{\varphi} \,\kket{a;b}=\sum_{a',b'}M^{a'b'}_{ab}(\varphi)\,\kket{a';b'},
  \quad
  M^{a'b'}_{ab}(\varphi)=\big(\qd_a\qd_{a'}\qd_b\qd_{b'}\big)^{1/4}
  \tet{\varphi}{a'}{a}{v}{b}{b'}\;
  \label{kink-eq-M}
\end{equation}

Let us now go back to the Ward identity which we draw pictorially in \eqref{eq:WI}. In terms of equations, this simply reads 
\begin{equation}
    \hat{\varphi} \,S = S \, \hat{\varphi} \,.
\end{equation}
Equipped with single-kink action\eqref{kink-eq-M}, we can translate the picture \eqref{eq:WI} into the equation 
\begin{equation}
  \sum_g M^{a'b'}_{ag}\,M^{b'c'}_{gc}\;S^{gc}_{ab}(\theta)
  \;=\;
  \sum_g S^{b'c'}_{a'g}(\theta)\;M^{a'g}_{ab}\,M^{gc'}_{bc}\,.
  \label{kink-eq-WI}
\end{equation}
Notice that the external labels $a,b,c$ and $a',b',c'$ are fixed and that the $g$'s on the two sides (the only label which is unfixed) mean different things: on the left $g$ is the middle vacuum after scattering and before the line acts; on the right it is the middle vacuum produced by the line, before scattering. For invertible $\varphi$ each side has a single term, and \eqref{kink-eq-WI} relates one amplitude to one amplitude. For non-invertible $\varphi$ the number of terms on the two sides generally
differs, so a single amplitude is related to a linear combination of amplitudes. This is a strong constraint, as we will see an example soon. A more general derivation of this Ward identity in the case where the TQFT in the deep IR corresponds to a choice of arbitrary module category $\cM$  can be found in \cite{Copetti:2024dcz}. This relies on the so-called SymTFT description, which we introduce in the next section \ref{sec:SymTFT}. 

Consider now the $\epsilon'$ deformation of the tricritical Ising CFT to three gapped vacua we studied in Section~\ref{sec:gapped}. The form of the $S$-matrix for these kinks has been determined in the literature by imposing unitarity, Yang-Baxter equations and crossing symmetry \cite{Zamolodchikov:1992zr,Bernard:1990cw,Fendley:1993xa}. Let us denote it by $\widehat{S}^{ab}_{cd} (\theta)$ (the particular form of it is not important for our discussion). What the authors of \cite{Copetti:2024rqj} found is that the $S$-matrix in the literature $\widehat{S}^{ab}_{cd} (\theta)$ does not satisfy the Ward identity \eqref{eq:WI} for $\varphi  = \cN$. An example of such Ward identities is given by 
\begin{equation}
\begin{tikzpicture}
    \draw[thick] (0,0) circle (0.5);
    \node at (0,0) {\small $S$};
    \draw[thick,->-] (-0.35,0.35) -- (-1.2,1.2) ;
    \draw[thick,->-] (-1.2,-1.2) -- (-0.35,-0.35);
    \draw[thick,->-] (0.35,0.35) -- (1.2,1.2);
    \draw[thick,->-] (1.2,-1.2) -- (0.35,-0.35);
    \draw[thick,purple] (-1.75,0.9) -- (1.75,0.9);
    \node[purple] at (-2,0.9) {$\cN$};
    \node at (1.5,1.1) {\small$v_\cN$};
    \node at (0,1.1) {\small$v_1$};
    \node at (-1.5,1.1) {\small$v_\cN$};
    \node at (0,0.7) {\small $v_\cN$};
    \node at (0.85,0) {\small $v_1$};
    \node at (0,-0.85) {\small $v_\cN$};
    \node at (-0.85,0) {\small $v_1$};
    \node at (-1.25,-1.55) {\small $\theta_1$};
    \node at (1.25,-1.55) {\small $\theta_2$};
    \node at (2.5,0) {$=$};
    \begin{scope}[shift={(5,0)}]
    \node at (0,0) {\small $S$};
    \draw[thick] (0,0) circle (0.5);
    \draw[thick,->-] (-0.35,0.35) -- (-1.2,1.2) ;
    \draw[thick,->-] (-1.2,-1.2) -- (-0.35,-0.35);
    \draw[thick,->-] (0.35,0.35) -- (1.2,1.2);
    \draw[thick,->-] (1.2,-1.2) -- (0.35,-0.35);
    \draw[thick,purple] (-1.75,-0.9) -- (1.75,-0.9);
    \node[purple] at (-2,-0.9) {$\cN$};
    \node at (1.5,-1.1) {\small$v_1$};
    \node at (0,-1.2) {\small$v_\cN$};
    \node at (-1.5,-1.1) {\small$v_1$};
    \node at (0,0.85) {\small $v_1$};
    \node at (0.85,0) {\small $v_\cN$};
    \node at (0,-0.7) {\small $v_1$};
    \node at (-0.85,0) {\small $v_\cN$};
    \node at (-1.25,-1.55) {\small $\theta_1$};
    \node at (1.25,-1.55) {\small $\theta_2$};
    \node at (2.5,0) {$+$};
    \end{scope}
    \begin{scope}[shift={(10,0)}]
    \node at (0,0) {\small $S$};
    \draw[thick] (0,0) circle (0.5);
    \draw[thick,->-] (-0.35,0.35) -- (-1.2,1.2) ;
    \draw[thick,->-] (-1.2,-1.2) -- (-0.35,-0.35);
    \draw[thick,->-] (0.35,0.35) -- (1.2,1.2);
    \draw[thick,->-] (1.2,-1.2) -- (0.35,-0.35);
    \draw[thick,purple] (-1.75,-0.9) -- (1.75,-0.9);
    \node[purple] at (-2,-0.9) {$\cN$};
    \node at (1.5,-1.1) {\small$v_1$};
    \node at (0,-1.2) {\small$v_\cN$};
    \node at (-1.5,-1.1) {\small$v_1$};
    \node at (0,0.85) {\small $v_1$};
    \node at (0.85,0) {\small $v_\cN$};
    \node at (0,-0.7) {\small $v_\eta$};
    \node at (-0.85,0) {\small $v_\cN$};
    \node at (-1.25,-1.55) {\small $\theta_1$};
    \node at (1.25,-1.55) {\small $\theta_2$};
    \end{scope}
\end{tikzpicture}    
\end{equation}
which from \eqref{kink-eq-WI} reads 
\begin{equation}\label{eq:WI_ising}
     S^{\cN 1}_{1 \cN}(\theta)
  =S^{1 \cN}_{\cN 1}(\theta)+S^{1 \cN}_{\cN \eta}(\theta)
\end{equation}
(here all the factors coming from the three products of $M$'s are equal and drop out).

The fact that the S-matrix in the literature (determined using crossing, unitarity, and Yang-Baxter) does not satisfy \eqref{eq:WI_ising}, indicates that there is an incompatibility between \eqref{eq:crossing}, \eqref{eq:unitarity}, \eqref{eq:yang-baxter} and \eqref{eq:WI}. The solution of \cite{Copetti:2024rqj} was to propose a new $S$-matrix $S^{ab}_{cd} (\theta)$ which satisfies unitarity, Yang-Baxter equations, and Ward identities, but a modified crossing symmetry relation
\begin{equation}\label{eq:modified_crossing}
    S^{ab}_{dc} (\theta) = \sqrt{\frac{d_ad_c}{d_bd_d}} S^{bc}_{ad} (i \pi - \theta) \,.
\end{equation}

The modification \eqref{eq:modified_crossing} has its origin in the fact that the IR hosts a non-trivial TQFT describing the gapped vacua and that when defining the $S$-matrix of kinks,  we must divide it by an appropriate normalization of in-going and out-going states to ensure standard unitarity. This requires dividing the $S$-matrix $S^{ab}_{dc}$ by the square root of the following network of lines, corresponding to $\dbraket{\text{in}}{\text{in}}$ and $\dbraket{\text{out}}{\text{out}}$ respectively

\begin{equation}\label{eq:state-norm}
\scalebox{0.7}{
\begin{tikzpicture}[baseline=-0.5ex]
    \draw[kbd] (0,0) circle (1.55);
    \draw[kslice] (-1.6,0)--(1.6,0);
    \draw[kvac] (112.4:1.05) arc (112.4:247.6:1.05);
    \draw[kvac] (67.6:1.05) arc (67.6:112.4:1.05);
    \draw[kvac] (247.6:1.05) arc (247.6:292.4:1.05);
    \draw[kvac] (-67.6:1.05) arc (-67.6:67.6:1.05);
    \draw[thick,blue] (247.6:1.05)--(112.4:1.05);
    \draw[thick,blue] (292.4:1.05)--(67.6:1.05);
    \foreach \kk in {67.6,112.4,247.6,292.4} \fill (\kk:1.05) circle (1.6pt);
    \node at (-1.15,0.2) {\small $d$};
    \node at (0,1.3) {\small $c$};
    \node at (0,-1.3) {\small $c$};
    \node at (1.15,0.2) {\small $b$};
    \node[blue] at (-0.6,-0.45) {\small $v$};
    \node[blue] at (0.6,-0.45) {\small $v$};
    \node[right] at (1.75,0) {$=d_v\sqrt{d_bd_d}$};
    \begin{scope}[shift={(6.4,0)}]
      \draw[kbd] (0,0) circle (1.55);
      \draw[kslice] (-1.6,0)--(1.6,0);
      \draw[kvac] (112.4:1.05) arc (112.4:247.6:1.05);
      \draw[kvac] (67.6:1.05) arc (67.6:112.4:1.05);
      \draw[kvac] (247.6:1.05) arc (247.6:292.4:1.05);
      \draw[kvac] (-67.6:1.05) arc (-67.6:67.6:1.05);
      \draw[thick,blue] (247.6:1.05)--(112.4:1.05);
      \draw[thick,blue] (292.4:1.05)--(67.6:1.05);
      \foreach \kk in {67.6,112.4,247.6,292.4} \fill (\kk:1.05) circle (1.6pt);
      \node at (-1.15,0.2) {\small $d$};
      \node at (0,1.3) {\small $a$};
      \node at (0,-1.3) {\small $a$};
      \node at (1.15,0.2) {\small $b$};
      \node[blue] at (-0.6,-0.45) {\small $v$};
      \node[blue] at (0.6,-0.45) {\small $v$};
      \node[right] at (1.75,0) {$=d_v\sqrt{d_bd_d}$};
    \end{scope}
\end{tikzpicture}}
\end{equation}
Here the two kink worldlines are the lines $v$ crossing the interior. Cutting the disk horizontally, the in-state carries the vacua $(d,c,b)$ and the out-state $(d,a,b)$.
In both cases the diagram evaluates to $d_v$ times the square root of the quantum dimensions of the two outer vacua. In this Euclidean picture the passage from the $s$- to the $t$-channel is a rotation of the disk by $\pi/2$, which cuts it vertically instead: the in- and out-states now carry the vacua $(a,d,c)$ and $(a,b,c)$, so that $d$ and $b$ have become the intermediate labels and $a$ and $c$ the outer ones. By the same rule, we get 
\begin{equation}
\scalebox{0.7}{
\begin{tikzpicture}[baseline=-0.5ex]
    \begin{scope}[rotate=90]
    \draw[kbd] (0,0) circle (1.55);
    \draw[kslice] (-1.6,0)--(1.6,0);
    \draw[kvac] (112.4:1.05) arc (112.4:247.6:1.05);
    \draw[kvac] (67.6:1.05) arc (67.6:112.4:1.05);
    \draw[kvac] (247.6:1.05) arc (247.6:292.4:1.05);
    \draw[kvac] (-67.6:1.05) arc (-67.6:67.6:1.05);
    \draw[thick,blue] (247.6:1.05)--(112.4:1.05);
    \draw[thick,blue] (292.4:1.05)--(67.6:1.05);
    \foreach \kk in {67.6,112.4,247.6,292.4} \fill (\kk:1.05) circle (1.6pt);
    \end{scope}
    \node at (0.2,1.18) {\small $a$};
    \node at (-1.3,0) {\small $d$};
    \node at (1.3,0) {\small $d$};
    \node at (0.2,-1.18) {\small $c$};
    \node[blue] at (-0.45,0.6) {\small $v$};
    \node[blue] at (-0.45,-0.6) {\small $v$};
    \node[right] at (1.75,0) {$=d_v\sqrt{d_ad_c}$};
    \begin{scope}[shift={(6.4,0)}]
      \begin{scope}[rotate=90]
      \draw[kbd] (0,0) circle (1.55);
      \draw[kslice] (-1.6,0)--(1.6,0);
      \draw[kvac] (112.4:1.05) arc (112.4:247.6:1.05);
      \draw[kvac] (67.6:1.05) arc (67.6:112.4:1.05);
      \draw[kvac] (247.6:1.05) arc (247.6:292.4:1.05);
      \draw[kvac] (-67.6:1.05) arc (-67.6:67.6:1.05);
      \draw[thick,blue] (247.6:1.05)--(112.4:1.05);
      \draw[thick,blue] (292.4:1.05)--(67.6:1.05);
      \foreach \kk in {67.6,112.4,247.6,292.4} \fill (\kk:1.05) circle (1.6pt);
      \end{scope}
      \node at (0.2,1.18) {\small $a$};
      \node at (-1.3,0) {\small $b$};
      \node at (1.3,0) {\small $b$};
      \node at (0.2,-1.18) {\small $c$};
      \node[blue] at (-0.45,0.6) {\small $v$};
      \node[blue] at (-0.45,-0.6) {\small $v$};
      \node[right] at (1.75,0) {$=d_v\sqrt{d_ad_c}$};
    \end{scope}
\end{tikzpicture}}
\end{equation} 
The contribution from the state normalization  is therefore not crossing-symmetric. The ratio of the two then gives precisely $\sqrt{\frac{d_a d_c}{d_b d_d}}$ leading to the modified crossing \eqref{eq:modified_crossing}.

\paragraph{Further reading.} Some other very nice examples of applications of non-invertible symmetries in 2d are included in the references \cite{Kormos:2009sk,Gaiotto:2012np,Belletete:2018eua,Chang:2018iay, Komargodski:2020mxz, Belletete:2020gst,Thorngren:2021yso,Delmastro:2021otj, Lin:2022dhv, vanBeest:2023dbu, Lin:2023uvm, Zhang:2023wlu,Cordova:2024nux, Damia:2024kyt, Cordova:2024goh, Cordova:2024vsq, Antinucci:2024izg,   Benedetti:2024utz,Tavares:2024vtu,Sinha:2025jhh,Blakeney:2025ext,Antinucci:2025uvj,Antinucci:2025fjp,Antinucci:2026uuh,Nakayama:2024msv,Ambrosino:2025yug,Shimamori:2025ntq,Ambrosino:2026umb,Benedetti:2026drn,Ahn:2026ueb}.

\begin{exercise}
This is a long exercise based on \cite{Cordova:2024vsq,Cordova:2024iti}, which ties in nicely many of the things discussed in the previous sections. 
\begin{itemize}
\item[1.] For $\cC=\Fib$, there exists only the regular module category $\cM_\text{reg} \cong \Fib$. Determine the vacua and the symmetry action on them.  \\

Consider tricritical Ising deformed by the operator  we denoted by $\sigma'$, which commutes only with the $\Fib$ symmetry. The theory flows to a gapped phase which spontaneously breaks the full $\Fib$ symmetry (with two vacua $v_1, v_\tau$). 
    To study particles, we usually quantize the theory on the spatial line $\mathbb R$. We model $\mathbb R$ by taking the infinite
 limit of an interval with boundary conditions specified by elements of the module category $\cM_\text{reg}$, which are in 1-1 correspondence with the vacua $v_1, v_\tau$.
    The Hilbert space splits accordingly into sectors $\cH_{ij}$, with $i$ the vacuum at $-\infty$ and $j$ the vacuum at $+\infty$. In this case 
    \begin{equation}
        \cH = \cH_{11} \oplus \cH_{1\tau} \oplus \cH_{\tau 1} \oplus \cH_{\tau \tau} \,.
    \end{equation}
     In the literature, it was observed that the massive spectrum contains stable particle states in  $\cH_{1\tau}$ and  $\cH_{\tau 1}$ (solitons), interpolating between distinct vacua. These can be viewed as a particle/anti-particle pair, so naturally they have the same mass $m =m_s$. More surprisingly, it turns out there is a particle (breather) in $\cH_{\tau \tau}$ with the same mass $m=m_p=m_s$! We want to explain this mass degeneracy from the presence of the non-invertible symmetry $\Fib$. \\

\item[2.] Consider a general theory on an interval with topological boundaries labeled by elements $m,n \in \cM$ 
    \begin{equation}
    \scalebox{0.8}{
    \begin{tikzpicture}
    \begin{scope}[shift={(0,0)}]
    \fill[gray!20] (2,0) -- (3,0) -- (3,2) -- (2,2);
    \fill[gray!20] (0,0) -- (-1,0) -- (-1,2) -- (0,2);
    \draw [very thick,->-] (0,2) -- (0,0) ;
    \draw [very thick,->-] (2,0) -- (2,2) ;
    \node at (-0.5,1) {$m$};
    \node at (2.5,1) {$n$};
    \end{scope}
    \end{tikzpicture}}
    \end{equation}
This defines a Hilbert space $\cH_{mn}$, capturing the states that interpolate from boundary condition $m$ on the left to boundary condition $n$ on the right. A symmetry line $a\in C$ can act on this via $\cM \times \cC \rightarrow \cM$
    \begin{equation}\label{eq:L_map}
     \scalebox{0.8}{
    \begin{tikzpicture}
    \fill[gray!20] (2,0) -- (3,0) -- (3,2) -- (2,2);
    \fill[gray!20] (0,0) -- (-1,0) -- (-1,2) -- (0,2);
    \begin{scope}[shift={(0,0)}]
    \draw [very thick,->-] (0,1) -- (0,0);
    \draw [very thick,->-] (0,2) -- (0,1);
    \draw [very thick,->-] (2,0) -- (2,1);
    \draw [very thick,->-] (2,1) -- (2,2) ;
    \draw[very thick,->-] (0,1) -- (2,1);
    \node at (-0.5,0.5) {$m$};
    \node at (2.5,0.5) {$n$};
    \node at (-0.5,1.5) {$r$};
    \node at (2.5,1.5) {$s$};
    \node at (1,1.3) {$a$};
    \end{scope}
    \end{tikzpicture}}
    \end{equation}
    so it provides a map $L_{mn}^{rs}(a):\cH_{mn} \rightarrow\cH_{rs}$.
    Determine the composition of two lines $a,b \in \cC$ into a single line $c\in\cC$ (this is done in terms of the $F$-symbols and properties of line junctions that we introduced in the lectures)
    \begin{equation}\label{eq:strip}
    \scalebox{0.8}{
    \begin{tikzpicture} 
    \fill[gray!20] (2,0) -- (3,0) -- (3,2) -- (2,2);
    \fill[gray!20] (0,0) -- (-1,0) -- (-1,2) -- (0,2);
    \draw [very thick,->-] (0,2) -- (0,1.33) ;
    \draw [very thick,->-] (0,1.33) -- (0,0.67);
    \draw [very thick,->-] (0,0.67) -- (0,0);
    \draw [very thick,->-] (2,1.33) -- (2,2) ;
    \draw [very thick,->-] (2,0.67) -- (2,1.33) ;
    \draw [very thick,->-] (2,0) -- (2,0.67)  ;
    \draw [very thick,->-] (0,1.33) -- (2,1.33) ;
    \draw [very thick,->-] (0,0.67) -- (2,0.67) ;
    \node at (-0.5,0.25) {$m$};
    \node at (2.5,0.25) {$n$};
    \node at (-0.5,1.65) {$p$};
    \node at (2.5,1.65) {$q$};
    \node at (-0.5,1) {$r$};
    \node at (2.5,1) {$s$};
    \node at (1,1.65) {$b$};
    \node at (1,0.35) {$a$};
    \end{tikzpicture}}
    \end{equation}
 This defines an algebra known as the \textit{strip algebra}. See also e.g.\ \cite{Choi:2024tri}. \\
 
Because everything is topological, $L_{mn}^{rs}(a)$ defined above actually commutes with the Hamiltonian $H$ in each sector
\begin{equation}
    H_{rs} L_{mn}^{rs} (a) = L_{mn}^{rs} (a) H_{mn} \,.
\end{equation}
Take $|\psi\rangle \in \cH_{mn}$, an eigenstate of $H_{mn}$ with energy $E$. Then
\begin{equation}
    H_{rs} L_{mn}^{rs} (a) |\psi\rangle = L_{mn}^{rs} (a) H_{mn} |\psi\rangle = E \big( L_{mn}^{rs} (a) |\psi\rangle \big) \,.
\end{equation}
However, this does not immediately imply that there is a state  of energy $E$ in $\cH_{rs}$, as one has to check that $L_{mn}^{rs} (a) |\psi\rangle  \neq 0$, i.e.\ $|\psi\rangle \notin \ker L_{mn}^{rs} (a) $.
At the same time, having an eigenstate $|\phi\rangle \in \cH_{rs}$ of $H_{rs}$ with energy $E$ implies a state of the same energy in $\cH_{mn}$ if there exists $|\varphi\rangle \in \cH_{mn}$ such that $|\phi\rangle = L_{mn}^{rs} (a)|\varphi\rangle$, so $|\phi\rangle \notin \text{coker}(L_{mn}^{rs} (a))$. \\

\item[3.] Apply this to the $\Fib$ case to show that the degeneracy $m_s=m_p$ is effectively enforced. Hint 0: first consider the allowed junctions \eqref{eq:L_map}. Hint 1: Consider e.g.\ $L_{1\tau}^{\tau\tau}(\tau): \cH_{1\tau}\rightarrow\cH_{\tau\tau}$. Hint 2: To enforce the mass degeneracy between the solitons and the particle in $\cH_{\tau\tau}$ you also need to show that the morphism $L_{1\tau}^{\tau\tau}(\tau)$ has trivial kernel (cokernel). To do so, you can explicitly construct the left (right) inverse to show that $L_{1\tau}^{\tau\tau}(\tau)$ ($L_{\tau\tau}^{1\tau}(\tau)$) is injective (surjective). This is done by considering $L_{\tau\tau}^{1\tau}(\tau)$ ($L_{1\tau}^{\tau\tau}(\tau)$) and computing $L_{\tau\tau}^{1\tau} (\tau )\circ L_{1\tau}^{\tau\tau}(\tau)$ using the algebra \eqref{eq:strip} you previously determined. \\

\item[4.] Summarize the degeneracies in a quiver diagram,  where the nodes are vacua and the arrows between them are excited particle and soliton states.
\end{itemize}
\end{exercise}

\begin{solution}
    The solution can be found in \cite{Cordova:2024vsq} (see also \cite{Cordova:2024nux} for the quiver diagrams).
\end{solution}

\subsection{The symmetry topological field theory (SymTFT)}\label{sec:SymTFT}

So far we have studied symmetries by working directly inside a 2d theory $\fT$: topological lines, their fusion, their $F$-symbols. This is a little unsatisfying, because the same symmetry $\cC$ can be realised in very different theories, and much of what we derived above never used any dynamical input at all. It is then natural to ask whether the symmetry can be disentangled from the theory that carries it. The \textit{symmetry topological field theory}, or SymTFT, makes this separation manifest \cite{Ji:2019jhk, Gaiotto:2020iye, Apruzzi:2021nmk, Freed:2022qnc,Kong:2020cie}: the 2d theory is
reconstructed from a $(2+1)$d topological bulk $\cZ(\cC)$ on an interval, with the dynamics confined to one boundary and the symmetry to the other. This buys us two things. The charges under $\cC$, including those of twisted-sector
operators, are read off from the bulk lines \cite{Lin:2022dhv, Bhardwaj:2023ayw}; and theories related by gauging or by stacking an SPT share a bulk and differ only in their boundary conditions, so the various gaugings of the previous sections are
unified into a single picture.

Concretely, the SymTFT is a $(2+1)$-dimensional TQFT $\fZ(\cC)$ for a $2$-dimensional theory $\fT$ with a categorical symmetry $\cC$, which can be constructed as a ``gauged version" of the symmetry $\cC$ in $(2+1)$ dimensions. This TQFT (also denoted the \textit{bulk}) contains topological defect lines (\textit{anyons}) which mathematically form a modular tensor category (MTC) known as the \textit{Drinfeld centre} of $\cC$, $\cZ(\cC)$. Compared with the fusion category $\cC$, which records only how lines fuse and the associativity data, an MTC carries an additional structure that the extra dimension makes available. This is the braiding, an isomorphism $a \otimes b \xrightarrow{\sim} b \otimes a$ implementing the transport of one anyon past another, which in $(2+1)$ dimensions need not square to the identity. From this can be derived also a \textit{topological spin} $\theta_a$, the phase acquired when an anyon is rotated by $2\pi$. \textit{Modularity} is the further condition that this braiding be maximally non-degenerate: the vacuum is the only anyon that braids trivially with all others.

The SymTFT has two boundaries: a topological boundary $\Bsym_\cC$, which encodes the symmetry $\cC$, and a not necessarily topological boundary $\Bphys_\fT$, which is theory specific and encodes its dynamics. Compactifying the interval direction recovers $\fT$, which is known as the \textit{sandwich construction}. This is shown on the LHS of figure \ref{fig:SymTFT}.

Two fusion categories $\cC$ and $\cC'$ are said to be \textit{categorically Morita equivalent} if there exists a separable connected Frobenius algebra $A$ such that $\cC' \cong \text{Bimod}_{\cC}(A)$, i.e.\ if $\cC'$ is obtained from $\cC$ via the generalised gauging we discussed in Section~\ref{sec:generalised_gauging}. It is a theorem that two fusion categories are Morita equivalent if and only if they share the same Drinfeld centre, $\cZ(\cC) \cong \cZ(\cC')$ \cite{etingof2011weakly}. In SymTFT language the content of this statement is transparent: Morita equivalent symmetries are precisely those realised on different topological boundaries of the same SymTFT. The canonical example of Morita equivalent categories, which we have already encountered, is $\VecCat_G$ and $\Rep(G)$. Therefore we learn that $\cZ(\VecCat_G) \cong \cZ(\Rep(G))$.

\begin{figure}
$$
\scalebox{0.7}{
\begin{tikzpicture}
\begin{scope}[shift={(0,0)}]
\draw [white, thick, fill=white,opacity=1]
(0,0) -- (0,4) -- (2,5) -- (2,1) -- (0,0);
\end{scope}
\begin{scope}[shift={(5,0)}]
\draw [white, thick, fill=white,opacity=1]
(0,0) -- (0,4) -- (2,5) -- (2,1) -- (0,0);
\end{scope}
\begin{scope}[shift={(5,0)}]
\draw [black, thick]
(0,0) -- (0, 4) -- (2, 5) -- (2,1) -- (0,0);
\node at (1,2.5) {\large $\Bphys_{\mathfrak{T}}$};
\end{scope}
\begin{scope}[shift={(0,0)}]
\draw [black, thick]
(0,0) -- (0, 4) -- (2, 5) -- (2,1) -- (0,0);
\node at (1,2.5) {\large $\Bsym_\cC$};
\end{scope}
\node at (3.3, 2.5) {\large $\mathfrak{Z}({\mathcal{C}})$};
\draw[dashed] (0,0) -- (5,0);
\draw[dashed] (0,4) -- (5,4);
\draw[dashed] (2,5) -- (7,5);
\draw[dashed] (2,1) -- (7,1);
\begin{scope}[shift={(8,0)}]
\node at (-0.5,2.3) {$=$} ;
\draw [black, thick]
(0,0) -- (0, 4) -- (2, 5) -- (2,1) -- (0,0);
\node at (1,2.5) {\large $\fT$};    
\end{scope}
\end{tikzpicture}
}
\qquad \ 
\scalebox{0.7}{
\begin{tikzpicture}
\begin{scope}[shift={(0,0)}]
\draw [white, thick, fill=white,opacity=1]
(0,0) -- (0,4) -- (2,5) -- (2,1) -- (0,0);
\end{scope}
\begin{scope}[shift={(5,0)}]
\draw [white, thick, fill=white,opacity=1]
(0,0) -- (0,4) -- (2,5) -- (2,1) -- (0,0);
\end{scope}
\begin{scope}[shift={(5,0)}]
\draw [black, thick]
(0,0) -- (0, 4) -- (2, 5) -- (2,1) -- (0,0);
\node at (1,2.5) {\large $\fB^{\phys}_{\text{top}}$};
\end{scope}
\begin{scope}[shift={(0,0)}]
\draw [black, thick]
(0,0) -- (0, 4) -- (2, 5) -- (2,1) -- (0,0);
\node at (1,2.5) {\large $\Bsym_{\cC}$};
\end{scope}
\node at (3.3, 2.5) {\large $\mathfrak{Z}({\mathcal{C}})$};
\draw[dashed] (0,0) -- (5,0);
\draw[dashed] (0,4) -- (5,4);
\draw[dashed] (2,5) -- (7,5);
\draw[dashed] (2,1) -- (7,1);
\begin{scope}[shift={(8,0)}]
\node at (-0.5,2.3) {$=$} ;
\draw [black, thick]
(0,0) -- (0, 4) -- (2, 5) -- (2,1) -- (0,0);
\node at (1,2.5) {\large TQFT${}_{\cC}$};    
\end{scope}
\end{tikzpicture}}
$$
\caption{The basic SymTFT sandwich. (1)  LHS: The $d$-dimensional theory $\fT$ on the RHS is constructed as the interval compactification of $d+1$-dimensional SymTFT $\mathfrak{Z}(\cC)$ on the LHS, with two boundary conditions. The gapped, i.e.\ topological, boundary $\Bsym_{\cC}$ is on the left and the physical, possibly non-topological, boundary $\Bphys_{\fT}$ is on the right. (2) RHS: Here we focus on sandwich constructions for $\cC$-symmetric TQFTs (denoted TQFT${}_{\cC}$) in which case the physical boundary $\Bphys_\fT$ is also topological, $\fB^\phys_{\text{top}}$ (though not necessarily the same as the symmetry boundary on the left).\label{fig:SymTFT}}
\end{figure}

\paragraph{Order parameters from the SymTFT.}

Let us briefly review how order parameters come about from the SymTFT. Any (possibly non-topological) local operator $\cO$ in a 2d $\cC$-symmetric QFT $\fT$ is charged under the symmetry only if it somehow interacts with the symmetry boundary. This is possible only if the sandwich construction of $\cO$ involves a bulk anyon $q$ ending on the physical boundary $\Bphys_{\fT}$ along a (possibly non-topological) local operator $\cM$, as shown below\footnote{This is an analogue of figure \ref{fig:SymTFT}, but projected to one dimension lower in order to be more compact. We will adopt this ``reduced" version of picturing the SymTFT also in the following.}
\begin{equation}\label{eq:sandwichcharge}
\begin{tikzpicture}
\begin{scope}[shift={(0,0)}]
\draw [white] (-0.3,0.3) -- (-0.3,2) -- (2,2) -- (2,0.3) -- (-0.3,0.3)  ; 
\draw [very thick] (-0.3,0.3) -- (-0.3,2) ;
\draw [very thick] (2,0.3) -- (2,2) ;
\node at (0.9,1.6) {$\fZ(\cC)$} ;
\node[above] at (-0.3,2) {$\Bsym_{\cC}$}; 
\node[above] at (2,2) {$\Bphys_{\fT}$}; 
\end{scope}
\node at (3.3,1.2) {=};
\draw [very thick](4.4,2) -- (4.4,0.3);
\node at (4.4,2.3) {$\fT$};
\draw [thick,-stealth](4.7,2.2) .. controls (5.2,1.8) and (5.2,2.9) .. (4.7,2.5);
\node at (5.4,2.4) {$\cC$};
\draw [thick](-0.3,1) -- (2,1);
\node at (0.9,0.7) {$q$};
\draw [thick,black,fill=black] (2,1) ellipse (0.05 and 0.05);
\draw [thick,black,fill=black] (-0.3,1) ellipse (0.05 and 0.05);
\draw [thick,black,fill=black] (4.4,1) ellipse (0.05 and 0.05);
\node at (4,1) {$\cO$};
\node at (2.5,1) {$\cM$};
\node at (-0.7,1) {$\cE$};
\end{tikzpicture}
\end{equation}
The end $\cE$ of $q$ is a topological local operator along the symmetry boundary $\Bsym_{\cC}$, which may be attached to topological operators living on the boundary $\Bsym_{\cC}$ (in which case $q$ is also attached to topological operators in $\fT$ generating the symmetry $\cC$ and hence lives in twisted sector for the symmetry). The action of the symmetry $\cC$ on $\cO$ is captured by the bulk anyon $q$. Therefore, possible charges under $\cC$ are fully encoded in the topological lines of the SymTFT. More formally, as we have seen charges under $\cC$ are irreducible representations of $\mathrm{Tube}(\cC)$, which are in one-to-one correspondence with the simple objects of the Drinfeld centre $\cZ(\cC)$ \cite{Evans_Kawahigashi,Izumi:2000qa,Mueger:2001crc}. This is the precise sense in which the anyons of the SymTFT  classify the generalised charges, and \eqref{eq:sandwichcharge} is the pictorial statement of it: the bulk line $q$ is the charge, and where it is allowed to end on the symmetry boundary records which sector the operator lives in.

\paragraph{Gapped boundaries. }\label{sec:GappedBoundaries}

Topological boundary conditions of $\fZ(\cC)$ are described by Lagrangian algebras in the category $\cZ(\cC)$ \cite{Fuchs:2012dt,Kapustin:2010hk,Kong:2013aya, Cong:2016ayp}. The Lagrangian algebra $\cL$ can be expressed as
\begin{equation}
\cL=\bigoplus_a n_a \,a
\end{equation}
where the sum is over the simple bulk anyons $a$ in $\cZ(\cC)$. Physically, the presence of a term $n_a \,a$ in $\cL$ means that there is an $n_a$-dimensional vector space of topological local operators along any corresponding topological boundary $\fB_\cL$ at which the line $a$ can end
\begin{equation}
\begin{tikzpicture}
\begin{scope}[shift={(0,0)}]
\draw [white] (4,0.4) -- (4,2) -- (2,2) -- (2,0.4) -- (4,0.4) ; 
\draw [very thick] (2,0.4) -- (2,2) ;
\node[above] at (2,2) {$\fB_\cL$}; 
\end{scope}
\draw [thick](2,0.8) -- (4,0.8);
\draw [thick,-stealth](3,0.8) -- (2.9,0.8);
\node at (3,1.1) {$a$};
\draw [thick,purple,fill=purple] (2,0.8) ellipse (0.05 and 0.05);
\draw [->-](1.9,0.7) -- (1.3,0.2) ;
\node at (1.2,0) {$n_a$ dimensional};
\end{tikzpicture}
\end{equation}
Thus, a topological boundary condition is essentially  characterized by a set $\cL$ of topological defects that can end on it. Roughly speaking, topological defects in $\cL$ become trivial on the boundary, while the ones not in $\cL$ are not trivialized and become symmetry generators of $\cC$. More precisely, when a line $a\in\cL$ is pushed
onto the boundary it contains $n_a$ times the trivial line, i.e.\ it can be at least partially trivialized there. For an invertible line this simply means that it becomes trivial on the boundary, while a non-invertible one can also give non-trivial boundary  lines.

Any such algebra has to satisfy the fusion coefficient and dimension constraints,
\begin{equation}\label{eq:Lag_algebra_dim}
n_a n_b \leq \sum_c N_{ab}^c n_c  \quad \text{and} \quad\dimtext(\cL):=\sum_{a\in \cL } n_a \, d_a=\dimtext(\cC)^2\,,
\end{equation}
where $N_{ab}^c$ are the fusion coefficients of $a \otimes b \rightarrow c$ in $\cZ(\cC)$ and $\dimtext(\cC)^2 = \sum_a d_a^2$ is the square of the total quantum dimension of $\cC$. Finally, we note that all $a$ participating in $\cL$ must be bosons, i.e.\ have topological spin $\theta_a=1$. Being bosons, notice that moving $a$ around $b$ in the fusion channel $c$ produces the phase $\theta_c/(\theta_a\theta_b)$, which is $1$ whenever $c$ is also in $\cL$ (i.e.\ there $a$ and $b$ have trivial braiding in the channels in $\cL$). 

Importantly, the above conditions define $\cL$ only at the level of objects. However, an algebra $\cL$ also has a multiplication morphism $\mu: \cL \otimes \cL \rightarrow \cL$ which must be specified to fully determine the algebra (i.e.\ two Lagrangian algebras can have the same underlying objects but different multiplication). This subtlety will not enter in the examples we consider.

\paragraph{Symmetric gapped phases from the SymTFT.}\label{sec:gapped_phases}

We now illustrate how we can use the SymTFT to classify gapped phases with symmetry $\cC$ in 2d, following \cite{Bhardwaj:2023fca, Bhardwaj:2023idu}. For related works, see also \cite{Moradi:2022lqp,Zhang:2023wlu,Bhardwaj:2023ayw,Garre-Rubio:2022uum}.

The classification of gapped phases can be achieved via the following steps: 
\begin{itemize}
    \item Given a symmetry category  $\cC$, we construct the associated SymTFT $\fZ(\cC)$. We then classify all the topological boundary conditions of $\fZ(\cC)$, that is all the Lagrangian algebras $\cL \in \cZ(\cC)$.
    \item To classify $\cC$-symmetric gapped phases, we fix the symmetry boundary to be
    \begin{equation}
    \Bsym_\cC = \cL_{\cC}\,,
    \end{equation}
where $\cL_{\cC}$ is a Lagrangian algebra that realises the symmetry $\cC$ on the boundary 
    \item  The key difference with the standard SymTFT is the choice of physical boundary $\Bphys$, which we also take to be  topological, and is thus specified by a Lagrangian algebra $\cL_\phys$
\begin{equation}
\Bphys=\cL_\phys\,,
\end{equation}
which determines the topological defects that can end on $\Bphys$. 
Upon interval compactification of this SymTFT, this guarantees that we obtain a 2d TQFT.  By varying $\cL_\phys$, while keeping $\cL_\cC$ fixed, we move between different irreducible $\cC$-symmetric gapped phases, see RHS of figure \ref{fig:SymTFT}. 
    \item Recall that  the charges of operators under $\cC$ are captured by anyons of the SymTFT that can end on its physical boundary $\Bphys_\fT$. In our context, this implies that $\cL_{\phys}$ captures the \textit{order parameters} for the $\cC$-symmetric gapped phase.
    \item The number of vacua is easily determined by the number of the lines $q_i$ that can  end on both boundaries, i.e.\ that appear in both  $\cL_\cC$ and $\cL_\phys$ (with multiplicity depending on the coefficients $n_{q_i}$,  $\tilde{n}_{q_i}$ with which the anyon $q_i$ appears in the Lagrangian algebras $\cL_\cC$ and $\cL_\phys$ respectively). Indeed, these lines give rise to a topological local operator after taking the sandwich.
\begin{equation}\label{eq:basic_setup}
\begin{tikzpicture}
\begin{scope}[shift={(0,0)}]
\draw [thick] (0,-1) -- (0,1) ;
\draw [thick] (2,-1) -- (2,1) ;
\draw [thick] (2,0.6) -- (0,0.6) ;
\draw [thick] (0, -0.6) -- (2, -0.6) ;
\node[above] at (1,0.6) {$q_1$};
\node[above ] at (1,-0.6) {$q_n$};
\node[above] at (0,1) {$\cL_{\cC}$}; 
\node[rotate=90] at (1, 0.27) {$\cdots$};
\node[above] at (2,1) {$\cL_\phys$}; 
\draw [black,fill=black] (2,0.6) ellipse (0.05 and 0.05);
\draw [black,fill=black] (2,-0.6) ellipse (0.05 and 0.05);
\draw [black,fill=black] (0,0.6) ellipse (0.05 and 0.05);
\draw [black,fill=black] (0,-0.6) ellipse (0.05 and 0.05);
\end{scope}
\end{tikzpicture} 
\end{equation}
\end{itemize}

Notice that Lagrangian algebras in the Drinfeld centre of $\cC$ are in one-to-one correspondence with indecomposable module categories over $\cC$ \cite{Davydov:2010kfz}, therefore recovering our previous classification.\footnote{The SymTFT approach has been used also to approach \textit{gapless} phases, see e.g.\ \cite{Chatterjee:2022tyg,Bhardwaj:2023bbf,Wen:2023otf,Huang:2023pyk}.}

\paragraph{$\VecCat_{\Z_2}$ example.} We consider $\cC = \VecCat_{\Z_2}$. In this case the SymTFT is known as the \textit{toric code} and it contains four topological line defects 
\begin{equation}
    \{ 1,e,m,f\} \,,
\end{equation}
with $e^2=m^2=1$ and $f=e \otimes m$. The non-trivial excitations $e,m,f$ can also be understood as the \textit{charges}, \textit{fluxes} and \textit{dyons} of the $\Z_2$ gauge theory in $(2+1)$d respectively. 
The anyons $e$ and $m$ are bosons, $\theta_e=\theta_m=1$, while the composite $f$ is a fermion, $\theta_f=-1$. Moreover, $e$ and $m$ have a non-trivial braiding of $-1$ among each other. That is, shrinking a loop of $m$ linked with an $e$ line produces a non-trivial sign. 

There are two possible Lagrangian algebras in this case
\begin{equation}
    \cL_e = 1\oplus e \,, \quad \cL_m = 1\oplus m \,.
\end{equation}
\textbf{Exercise:} Check these satisfy all the conditions listed above for a Lagrangian algebra, while $1\oplus f$ does not!

Let us select  $\cL_e$ as symmetry boundary
\begin{equation}
    \Bsym = \cL_e \,.
\end{equation}
This means that $e$ gets annihilated at the boundary, while $m$ survives and becomes the generator of the $\Z_2$ symmetry on the boundary. 

To study gapped phases with $\VecCat_{\Z_2}$ symmetry, we then have two possible configurations. For the first one, we select $\cL_e$ \textit{also} as the physical boundary, so that we get 
\begin{equation}
\begin{tikzpicture}
\node at (-2.5,0) {$\Bphys=\cL_e:$};
\begin{scope}[shift={(0,0)}]
\draw [thick] (0,-0.5) -- (0,1) ;
\draw [thick] (2,-0.5) -- (2,1) ;
\draw [thick] (2,0.7) -- (0,0.7) ;
\draw [thick] (2, 0) -- (0, 0) ;
\node[above] at (1,0.7) {$1$};
\node[above] at (1,0) {$e$} ;
\node[above] at (0,1) {$\cL_e$}; 
\node[above] at (2,1) {$\cL_e$}; 
\draw [black,fill=black] (2,0.7) ellipse (0.05 and 0.05);
\draw [black,fill=black] (2,0) ellipse (0.05 and 0.05);
\draw [black,fill=black] (0,0.7) ellipse (0.05 and 0.05);
\draw [black,fill=black] (0,0) ellipse (0.05 and 0.05);
\end{scope}
\end{tikzpicture}
\end{equation}
The resulting phase has two topological operators, $1$ coming from the identity line, and $\cO$ coming from $e$ stretched between the two boundaries. Notice that since $e^2=1$, we also have $\cO^2=1$.  Because $e$ and $m$ have $-1$ braiding among each other, $\cO$ is charged $-1$ under the $\Z_2$ symmetry generated by $m$. Therefore, if we construct the two vacua 
\begin{equation}
    v_\pm = \frac{1\pm \cO}{2} \,,
\end{equation}
we immediately see that these are permuted by the $\Z_2$ symmetry $m: v_+ \leftrightarrow v_-$. Therefore, we obtained the $\Z_2$ SSB phase (order phase). 

The other possible configuration is to choose $\cL_m$ as physical boundary 
\begin{equation}
\begin{tikzpicture}
\node at (-2.5,0.75) {$\Bphys=\cL_m:$};
\begin{scope}[shift={(0,0)}]
\draw [thick] (0,0.3) -- (0,1) ;
\draw [thick] (2,0.3) -- (2,1) ;
\draw [thick] (2,0.7) -- (0,0.7) ;
\node[above] at (1,0.7) {$1$};
\node[above] at (0,1) {$\cL_e$}; 
\node[above] at (2,1) {$\cL_m$}; 
\draw [black,fill=black] (2,0.7) ellipse (0.05 and 0.05);
\draw [black,fill=black] (0,0.7) ellipse (0.05 and 0.05);
\end{scope}
\end{tikzpicture}
\end{equation}
In this case, the resulting 2d gapped phase has a single vacuum $v_0$ as only the identity operator can end on both boundaries. Clearly, $v_0$ is left invariant by the $\Z_2$ symmetry, and therefore this is a phase where the $\Z_2$ symmetry is preserved (disorder phase). Notice that here $m$ ends on the physical boundary, but not on the symmetry one, and therefore gives rise to a non-genuine topological operator in the $m$-twisted sector (since $m$ braids trivially with itself, this twisted sector operator is uncharged under the $\Z_2$ symmetry generated by $m$ itself. This is indeed a \textit{trivial} SPT phase).

\paragraph{$ \Ising$ example.} 
We consider now $\cC = \Ising$ and re-derive the results of the previous section from a SymTFT perspective. The SymTFT in this case is the 3d TQFT carrying modular fusion category $\cZ(\Ising)=\Ising\boxtimes\overline\Ising$ \cite{Izumi:2001mi, Gelaki:2009blp, Kaidi:2022cpf}
of topological line defects
\begin{equation}
    \{ 1, \eta ,\cN\}\boxtimes \{1, \overline{\eta}, \overline{\cN} \} =\{ 1, \eta, \overline{\eta}, \cN, \overline{\cN}, \cN \overline{\cN}, \eta \overline{\eta}, \cN \overline{\eta}, \eta \overline{\cN} \} \,.
\end{equation}
There is only one Lagrangian algebra 
\begin{equation}
    \cL_\Ising = 1 \oplus \eta \overline{\eta} \oplus \cN \overline{\cN} \,,
\end{equation}
and therefore the SymTFT admits only one topological boundary condition
\begin{equation}
\Bsym= \cL_\Ising \,.
\end{equation}
Hence the only possible configuration is
\begin{equation}
\begin{tikzpicture}
\node at (-2.5,0) {$\Bphys=\cL_\Ising:$};
\begin{scope}[shift={(0,0)}]
\draw [thick] (0,-1) -- (0,1) ;
\draw [thick] (2,-1) -- (2,1) ;
\draw [thick] (2,0.7) -- (0,0.7) ;
\draw [thick] (2, 0) -- (0, 0) ;
\draw [thick] (0, -0.7) -- (2, -0.7) ;
\node[above] at (1,0.7) {$1$};
\node[above ] at (1,-0.7) {$\eta \overline{\eta}$};
\node[above] at (1,0) {$\cN \overline{\cN}$} ;
\node[above] at (0,1) {$\cL_\Ising$}; 
\node[above] at (2,1) {$\cL_\Ising$}; 
\draw [black,fill=black] (2,0.7) ellipse (0.05 and 0.05);
\draw [black,fill=black] (2,0) ellipse (0.05 and 0.05);
\draw [black,fill=black] (2,-0.7) ellipse (0.05 and 0.05);
\draw [black,fill=black] (0,0.7) ellipse (0.05 and 0.05);
\draw [black,fill=black] (0,0) ellipse (0.05 and 0.05);
\draw [black,fill=black] (0,-0.7) ellipse (0.05 and 0.05);
\end{scope}
\end{tikzpicture}
\end{equation}
This phase has three vacua $v_\cN, v_1, v_\eta$, with the action of $\Ising$, which can be computed using the relations between the bulk anyons, given as follows
\begin{equation}\label{eq:IsingGapped}
\begin{aligned}
    \eta : &\quad v_\cN \rightarrow v_\cN \,, \quad v_1\rightarrow v_\eta \,, \quad v_\eta \rightarrow v_1 \,, \\ 
    \cN : &\quad v_\cN \to \sqrt{2} (v_1 + v_\eta) \,, \quad v_1, v_\eta \to \frac{1}{\sqrt{2}} v_\cN.
\end{aligned}    
\end{equation}
Notice the $\Ising$-symmetric phase decomposes as a trivial and $\Z_2$ SSB phase under the $\Z_2$, with the two sub-phases permuted by the non-invertible symmetry $\cN$. The three vacua form an irreducible phase under $\Ising$. We call this the $\Ising$ SSB phase. Notice that the symmetry clearly acts very differently on $v_\cN$ compared to $v_1,v_\eta$. This is a peculiarity of non-invertible symmetries: while SSB of invertible symmetries always leads to physically indistinguishable vacua, with the symmetry acting in the same way on all of them, spontaneous breaking of non-invertible symmetry can generate physically distinguishable vacua! The factors of $\sqrt{2}$ in \eqref{eq:IsingGapped} essentially come from the quantum dimension of $\cN$ and are another hallmark of non-invertible symmetries. We denote them as \textit{relative Euler terms} \cite{Bhardwaj:2023idu}.\footnote{Euler terms are invertible 2d TQFT $\fT_\lambda$ with partition function on a closed 2d manifold $\Sigma_g$ (of genus $g$) given by $Z[\Sigma_g]=\text{exp}\left(-\lambda\chi(\Sigma_g)\right)$, where $\chi(\Sigma_g)=2-2g$ is the Euler characteristic of $\Sigma_g$. These can normally be set to zero. When a non-invertible symmetry maps between two vacua $v_i$ and $v_j$, we can however generate a relative Euler term of the form $v_i \rightarrow e^{-(\lambda_i - \lambda_j)} v_j$, which is physical.}

\paragraph{Further reading.} For a sample of the recent works that use the SymTFT construction, including classification of phases in higher dimensions, studying phase transitions and generalising the framework to continuous and spacetime symmetries, as well as mixed-state phases, see references \cite{Chatterjee:2022kxb,Wen:2022tkg,Kaidi:2022cpf,Kaidi:2023maf,Antinucci:2024ltv,Antinucci:2024zjp,Delcamp:2024cfp,Argurio:2024ewp,Bhardwaj:2024qiv,Antinucci:2024bcm,Gagliano:2024off,Brennan:2024fgj,Bhardwaj:2024ydc,Wen:2024udn,Argurio:2024oym,Ma:2024kma,Antinucci:2025fjp,Apruzzi:2025hvs,Schafer-Nameki:2025fiy,Pace:2025hpb,Bottini:2025hri,Bhardwaj:2025jtf,Bhardwaj:2025piv,Bonetti:2025dvm,Bottini:2026zga,Chavda:2026mpz,Wen:2026iaz,Warman:2026gfz,Gai:2026hjk,Cheng:2026hgu,Schafer-Nameki:2026hgx,Wen:2026yao,Ravindran:2026jjn,Eck:2026chq}, and for a more comprehensive view, the recent review \cite{Pace:2026kgh}.

\begin{exercise}
    Consider $\cC=\VecCat_{G}$. The simple lines (or objects) of $\cZ(\VecCat_G)$ are labeled by a conjugacy class $[g]$ of $G$ and an irreducible representation $\rho$ of $H_g$, the centralizer of an arbitrary representative element $g\in [g]$. Now consider $G=S_3$, the permutation group on three elements. We label the elements of $S_3$ as
\begin{equation}\label{S3g}
S_3=\left\{ 1, a, a^2, b, ab, a^2 b \right\}\,,
\end{equation}
where $a$ is an order three element implementing a cyclic permutation, and $b$ is an order two element implementing a transposition, i.e.
\begin{equation}
a^3=b^2=1\,.
\end{equation}
The non-abelian nature of the group is encoded in the following relation
\begin{equation}
a b = b a^2\,.
\end{equation}
The conjugacy classes are
\begin{equation}
    [1] = \{1\} \quad , \quad [a] = \{ a, a^2 \} \quad , \quad [b] = \{ b, ab, a^2 b\} \,,
\end{equation}
with corresponding centralizer subgroups
\begin{equation}
    H_{\id} = S_3 \quad , \quad H_{a} = \Z_3=\{1,a,a^2\} \quad , \quad H_{b} = \Z_2=\{1,b\} \,.
\end{equation}
The simple topological lines of the SymTFT $\fZ(\VecCat_{S_3})$ are labelled by a conjugacy class and an irreducible representation of the centralizer
\begin{equation}\label{S3center}
\begin{aligned}
\Q_{[\id],1}&,\qquad \Q_{[\id],P},\qquad \Q_{[\id],E},\\
\Q_{[a],1}&,\qquad \Q_{[a],\omega},\qquad \Q_{[a],\omega^2},\\
\Q_{[b],+}&,\qquad \Q_{[b],-}\,.
\end{aligned}
\end{equation}
Here we denote by $1$ the trivial representation of $S_3$ or $\Z_3$; by $P$ the sign representation of $S_3$, which is a one-dimensional representation on which $a$ acts trivially and $b$ acts by a sign; by $E$ the standard representation of $S_3$, which is a two-dimensional irreducible representation of $S_3$ that admits a basis $\{V_1, V_2\}$ such that the action of $S_3$ is
\begin{equation}
\begin{aligned}
a&:~V_1\to\omega V_1,\quad V_2\to\omega^2 V_2\\
b&:~V_1\leftrightarrow V_2 
\end{aligned}
\end{equation}
where $\omega = e^{2 \pi i/3}$. The fusion rules of the lines are
\begin{equation}
\begin{aligned}
\Q_{[\id],P}\ot \Q_{[\id],P}&\cong \Q_{[\id],1}\\
\Q_{[\id],P}\ot \Q_{[\id],E}&\cong \Q_{[\id],E}\\
\Q_{[\id],E}\ot \Q_{[\id],E}&\cong \Q_{[\id],1}\oplus\Q_{[\id],P}\oplus\Q_{[\id],E}\\
\Q_{[\id],P}\ot \Q_{[a],\omega^i}&\cong \Q_{[a],\omega^i}~~,\qquad i\in\{0,1,2\}\\
\Q_{[\id],P}\ot \Q_{[b],s}&\cong \Q_{[b],-s},\qquad s\in\{+,-\}\\
\Q_{[\id],E}\ot \Q_{[a],\omega^i}&\cong \Q_{[a],\omega^{i+1}}\oplus\Q_{[a],\omega^{i+2}}\\
\Q_{[\id],E}\ot \Q_{[b],s}&\cong \Q_{[b],+}\oplus\Q_{[b],-},\qquad s\in\{+,-\}\\
\Q_{[a],\omega^i}\ot \Q_{[a],\omega^i}&\cong \Q_{[a],\omega^{i}}\oplus\Q_{[\id],1}\oplus\Q_{[\id],P}\\
\Q_{[a],\omega^i}\ot \Q_{[a],\omega^{i+1}}&\cong \Q_{[a],\omega^{i+2}}\oplus\Q_{[\id],E}\\
\Q_{[a],\omega^i}\ot \Q_{[b],s}&\cong \Q_{[b],+}\oplus\Q_{[b],-}, i\in\{0,1,2\}\\
\Q_{[b],s}\ot \Q_{[b],s}&\cong\bigoplus_{i=0}^2\Q_{[a],\omega^i}\oplus\Q_{[\id],1}\oplus\Q_{[\id],E}\\
\Q_{[b],s}\ot \Q_{[b],-s}&\cong\bigoplus_{i=0}^2\Q_{[a],\omega^i}\oplus\Q_{[\id],P}\oplus\Q_{[\id],E}\,.
\end{aligned}
\end{equation}
The quantum dimensions of the lines are
\begin{equation}
\dimtext(\Q_{[\id],P})=1,\quad \dimtext(\Q_{[\id],E})=2,\quad \dimtext(\Q_{[a],\omega^i})=2,\quad \dimtext(\Q_{[b],s})=3
\end{equation}
and the bosons are
\begin{equation}
\Q_{[\id],P},\qquad\Q_{[\id],E},\qquad \Q_{[a],1},\qquad \Q_{[b],+}\,.
\end{equation}
\begin{itemize}
\item[1.] Using this, determine the Lagrangian algebras $\cL \in \cZ(\VecCat_{S_3})$ at the level of objects.
\item[2.] Verify that $\Rep(S_3)$ admits a trivially symmetric gapped phase.  
\end{itemize}
\end{exercise}

\begin{solution}
    The solution can be found in \cite{Bhardwaj:2023idu}.
\end{solution}

\newpage
\section{Lattice Models and their Continuum Limit}
\label{sec:lattice}
When we describe a large physical system, we are typically interested only in phenomena at a particular length or energy scale. Rather than attempting to track all microscopic degrees of freedom, which may be complicated or even unknown, we try to construct an effective field theory that focuses on the relevant variables that govern, for instance, the long-distance or low-energy behaviour. The key idea is that there is a separation of scales: processes occurring at very short distances do not have a direct influence on physics at much larger distances. Instead, they first influence slightly larger structures, which in turn affect larger ones and so forth. As this process continues across scales, information about the original microscopic details is progressively lost. As a result, one can replace the detailed microscopic description with a coarse-grained continuum field theory in which the effects of short-distance physics are encoded in a set of effective parameters and interactions \cite{Kadanoff:1966wm,Wilson:1971bg,Wilson:1973jj,Cardy:1996xt}.

Concretely, a standard approach to constructing an effective field theory for a given lattice model is to express it in terms of fields representing the coarse-grained degrees of freedom, with an action (or free energy) built from all terms allowed by the symmetries of the system \cite{Wilson:1973jj,Goldenfeld:1992qy}. In statistical physics, such effective descriptions naturally emerge through direct coarse-graining procedures, where microscopic variables are averaged over short distances to produce a continuum field. The resulting theory captures the long-wavelength behaviour of the system, while short-distance details are encoded in a set of effective couplings. 

This framework becomes particularly powerful when applied to phase transitions, where the existence of fluctuations across different length scales plays a central role. The distinction between first- and second-order phase transitions is especially sharp when viewed through the behaviour of the correlation length \( \xi \). In a first-order transition, correlations remain short-ranged and \( \xi \) stays finite at the transition, reflecting the persistence of a characteristic microscopic scale and the coexistence of distinct phases. By contrast, in a second-order phase transition, the correlation length diverges, \( \xi \to \infty \), signalling that fluctuations are correlated over arbitrarily large distances. Hence, no intrinsic length scale is present, and the system becomes scale invariant. This scale invariance is directly mirrored in the effective field theory describing the system. At criticality, the long-distance theory inherits this symmetry, and in many cases it is further enhanced to conformal invariance \cite{Polyakov:1970xd}. The appropriate description is then given by a conformal field theory (CFT), which strongly constrains the form of correlation functions and dictates the critical behaviour of the lattice system, giving the values of the critical exponents observed in the critical lattice model \cite{Belavin:1984vu,DiFrancesco:1997nk}.

\paragraph{Roadmap.}
Our goal is to analyse the critical behaviour of RSOS models and identify the conformal field theories (CFTs) that describe their critical points. This is, however, a challenging task that requires rather technical methods from integrability. We take this as an opportunity to present the derivations in some detail, making the individual steps as explicit as possible. While this level of detail comes at the expense of readability, we hope it also makes the underlying arguments easier to follow and appreciate. To help the reader navigate these calculations, we provide a roadmap outlining the main steps of our approach, explaining how the different sections fit together, and motivating the technical derivations that follow.\par
\medskip
\noindent
\begin{minipage}[t]{0.585\textwidth}
\vspace{0pt}
\begin{description}\setlength{\itemsep}{3pt}\setlength{\parskip}{0pt}%
                   \setlength{\topsep}{0pt}
  \item[{\S\ref{sec:rsos-models}}] We introduce the 
  restricted solid-on-solid (RSOS) models following Andrews, Baxter, and Forrester \cite{Andrews:1984af}. 
    We introduce their transfer
    matrix and use it to make the mechanism described above explicit: the
    correlation length diverges at criticality, and the CFT data appear in the
    $1/N$ corrections to the transfer-matrix eigenvalues, through the
    finite-size formula~\cite{Bloete:1986qm,Affleck:1986bv}.
  \item[{\S\ref{sec:integrability}}] We discuss Yang--Baxter
    integrability~\cite{Yang:1967bm,Baxter:1972hz,Baxter:1982zz}: commuting transfer
    matrices and local conserved charges. The Temperley--Lieb algebra explains
    why the RSOS weights are integrable.
  \item[{\S\ref{sec:fusion}}] We then follow Date, Jimbo, Kuniba, Miwa, and Okado \cite{Date:1986ju,Date:1987wy,Date:1987zz} by discussing the concept of  
  Fusion~\cite{Date:1987wy,Kirillov:1987zz,Kulish:1981gi} which allows us to build a hierarchy of
    integrable models, the RSOS$(p,q)$ models.
  \item[{\S\ref{sec:functional}}] Their transfer matrices obey closed
    functional relations, the T- and Y-systems~\cite{Bazhanov:1987zu,Kuniba:1993cn,Zamolodchikov:1991et}.
  \item[{\S\ref{sec:scaling}}] Together with the analytic structure of the
    eigenvalues, these become non-linear integral equations
    (NLIE)~\cite{Klumper:1991jda,Klumper:1992vt,Destri:1992qk},
    from which the finite-size corrections follow exactly. For the
    RSOS$(1,1)$ models this identifies the unitary minimal
    models~\cite{Belavin:1984vu,Friedan:1983xq,Huse:1984mn,Cardy:1986ie}; further up the
    hierarchy we find the $\mathcal{N}=1$ superconformal series and, in
    general, the $\widehat{su}(2)$ coset models.
  \item[{\S\ref{sec:further}}] Summary and further reading.
\end{description}
\end{minipage}%
\hfill
\begin{minipage}[t]{0.385\textwidth}
\vspace{0pt}
\centering
\begin{tikzpicture}[
    node distance = 4.2mm,
    box/.style    = {draw=blue!55!black, fill=blue!6, rounded corners=2pt,
                     align=center, text width=3.3cm, minimum height=0.95cm,
                     inner sep=2pt, font=\footnotesize},
    assum/.style  = {box, draw=orange!75!black, fill=orange!14, dashed, thick},
    result/.style = {box, draw=green!45!black, fill=green!12, very thick},
    flow/.style   = {->, >=latex, thick},
    secref/.style = {font=\footnotesize, text=black!55},
  ]
  \node[box]                (B1) {\textbf{RSOS model}\\ transfer matrix $\mathbbm{T}(u)$};
  \node[box,    below=of B1] (B2) {\textbf{Integrability}\\ $[\mathbbm{T}(u),\mathbbm{T}(v)]=0$};
  \node[box,    below=of B2] (B3) {\textbf{Fusion}\\ hierarchy $\mathbbm{T}^{(p,q)}(u)$};
  \node[box,    below=of B3] (B4) {\textbf{T- and Y-systems}};
  \node[assum,  below=of B4] (B5) {\textbf{NLIE}\\ $N\to\infty$, dilogarithms};
  \node[result, below=of B5] (B6) {\textbf{CFT data}: $c$, $\Delta$};
  \draw[flow] (B1) -- (B2);  \draw[flow] (B2) -- (B3);  \draw[flow] (B3) -- (B4);
  \draw[flow] (B4) -- (B5);  \draw[flow] (B5) -- (B6);
  \node[secref, right=1mm of B1] {\S\ref{sec:rsos-models}};
  \node[secref, right=1mm of B2] {\S\ref{sec:integrability}};
  \node[secref, right=1mm of B3] {\S\ref{sec:fusion}};
  \node[secref, right=1mm of B4] {\S\ref{sec:functional}};
  \node[secref, right=1mm of B5] {\S\ref{sec:scaling}};
  \node[secref, right=1mm of B6] {\S\ref{sec:scaling}};
  \draw[->, >=latex, thick, dashed] (B1.west) -- ++(-0.45,0) |- (B6.west)
    node[pos=0.25, rotate=90, anchor=south, font=\footnotesize]
    {finite-size formula};
\end{tikzpicture}
\end{minipage}
 
\medskip
\noindent Section~\ref{sec:scaling}, which develops the NLIE approach, follows
the original work of Kl\"umper and Pearce~\cite{Pearce:1991ty,Klumper:1991jsp,Klumper:1992vt} closely. We do not claim any originality of the presented material. 
Finally, we give the interested reader a very brief overview of recent developments concerning these face models.  
\subsection{Restricted Solid-on-Solid models}\label{sec:rsos-models}
Statistical lattice models \cite{Baxter:1982zz,Gomez:1996az,Mussardo:2020rxh} provide a discrete framework for describing many-body systems with a large number of interacting degrees of freedom. In these models, space is replaced by a discrete graph, for example, by a regular lattice.  Variables $\boldsymbol{\sigma}=\{\sigma_i\}_{i\in\INDEXSET}$ — such as spins, heights, or occupation numbers — are assigned to the sites, edges, or faces of the lattice, labelled by an index set $\INDEXSET$. The physics is encoded in the statistical weights, the Boltzmann factors $\mathcal{W}(\boldsymbol{\sigma})\ge 0$ that specify how these variables interact, typically through local couplings between neighbouring elements. Thermodynamic properties are obtained from the partition function $\mathcal{Z}$, which sums over all possible configurations $\boldsymbol{\sigma}\in\mathcal{C}$ weighted by their Boltzmann factors $\mathcal{W}(\boldsymbol{\sigma})$
\begin{align}
 \mathcal{Z}=\sum_{\boldsymbol{\sigma}\in\mathcal{C}}\, \mathcal{W}(\boldsymbol{\sigma})\,.
\end{align}
The partition function is the generating object of equilibrium statistical mechanics: the free energy is $-k_{B}T\log\mathcal{Z}$, its derivatives with respect to temperature and external fields give the thermodynamic observables, and correlation functions follow by differentiating $\log\mathcal{Z}$ with respect to local sources coupled to the $\sigma_i$.  A given configuration $\boldsymbol{\sigma}$ is assigned the probability
\begin{align}
\mathcal{P}(\boldsymbol{\sigma})= \frac{\mathcal{W}(\boldsymbol{\sigma})}{\mathcal{Z}}\,.
\end{align}
We restrict our attention throughout to the two-dimensional square lattice of even $N$ sites per row and even $M$ rows, with periodic boundary conditions in both directions. The picture to keep in mind is the following:
\begin{center}
\begin{tikzpicture}
    
    \draw[-,red] (-0.5,-0.5)--(3.5,-0.5);
    \draw[-,red] (-0.5,0.0)--(3.5,0);
    \draw[-,red] (-0.5,0.5)--(3.5,0.5);
    \draw[-,red] (-0.5,1)--(3.5,1);
    \draw[-,red] (-0.5,1.5)--(3.5,1.5);
    \draw[-,red] (-0.5,2)--(3.5,2);
    \draw[-,red] (-0.5,2.5)--(3.5,2.5);
    
    \draw[-,red] (0,-1)--(0,3);
    \draw[-,red] (0.5,-1)--(0.5,3);
    \draw[-,red] (1,-1)--(1,3);
    \draw[-,red] (1.5,-1)--(1.5,3);
    \draw[-,red] (2,-1)--(2,3);
    \draw[-,red] (2.5,-1)--(2.5,3);
    \draw[-,red] (3,-1)--(3,3);

    \draw[->] (-1,-1.5)--(3.5,-1.5);
    \node[right] at (3.5,-1.5) {$i$}; 
    \draw[->] (-1,-1.5)--(-1,3.);
    \node[above] at (-1,3) {$j$}; 
    \draw[decorate,decoration={brace}]
  (-0.25,3.25) -- (3.25,3.25)
  node[midway,above=5pt]{$N$};
      \draw[decorate,decoration={brace,mirror}]
  (3.75,-0.75) -- (3.75,2.75)
  node[midway,right=5pt]{$M$};
\end{tikzpicture}
\end{center}
Sites are identified according to $(i,j)\sim(i+N,j)\sim(i,j+M)$, so that the lattice lives on a torus.
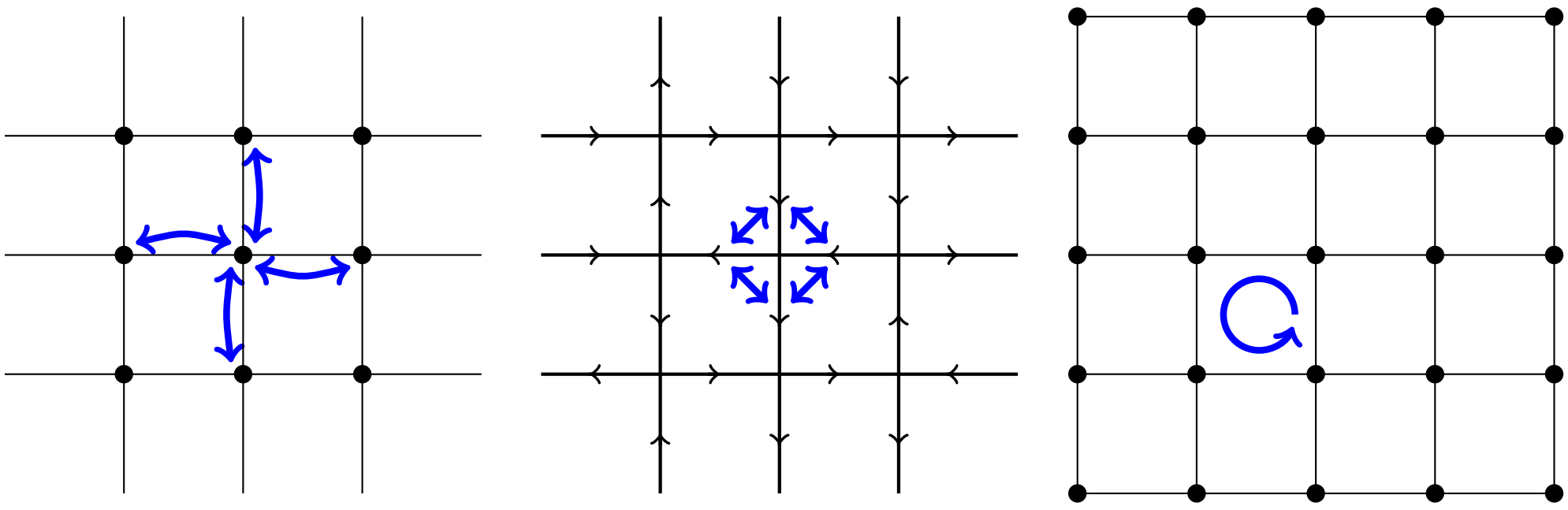
\begin{figure}
    \centering
    \begin{tikzpicture}
      \draw[blue,ultra thick,<->]
    (0.6,0.1+1) .. controls (1.0,0.2+1)  .. (1.4,0.1+1);
    \draw[blue,ultra thick,<->]
    (0.6+1,-0.1+1) .. controls (1.0+1,-0.2+1)  .. (1.4+1,-0.1+1);
    \draw[blue,ultra thick,<->]
    (0.4+1,0.1) .. controls (0.35+1,0.5)  .. (0.4+1,0.9);
    \draw[blue,ultra thick,<->]
    (0.6+1,0.1+1) .. controls (0.65+1,0.5+1)  .. (0.6+1,0.9+1);
    \draw[-] (-0.5,0)--(3.5,0);
    \draw[-] (-0.5,1)--(3.5,1);
    \draw[-] (-0.5,2)--(3.5,2);
    
    \draw[-] (0.5,-1)--(0.5,3);
    \draw[-] (1.5,-1)--(1.5,3);
    \draw[-] (2.5,-1)--(2.5,3);

    \filldraw[] (0.5,0) circle (2pt);
    \filldraw[] (1.5,0) circle (2pt);
    \filldraw[] (2.5,0) circle (2pt);
    \filldraw[] (0.5,1) circle (2pt);
    \filldraw[] (1.5,1) circle (2pt);
    \filldraw[] (2.5,1) circle (2pt);
    \filldraw[] (0.5,2) circle (2pt);
    \filldraw[] (1.5,2) circle (2pt);
    \filldraw[] (2.5,2) circle (2pt);

    \draw[blue,<->,ultra thick] (5.5+0.1,1+0.1) --(6-0.1,1.5-0.1);
    \draw[blue,<->,ultra thick] (5.5+0.1,1-0.1) --(6-0.1,0.5+0.1);
    \draw[blue,<->,ultra thick] (6.5-0.1,1+0.1) --(6+0.1,1.5-0.1);
    \draw[blue,<->, ultra thick] (6.5-0.1,1-0.1) --(6+0.1,0.5+0.1);

    \Larrow{5-1}{0}
    \Rarrow{6-1}{0}
    \Rarrow{7-1}{0}
    \Larrow{8-1}{0}
    
    \Rarrow{5-1}{1}
    \Larrow{6-1}{1}
    \Larrow{7-1}{1}
    \Rarrow{8-1}{1}
    
    \Rarrow{5-1}{2}
    \Rarrow{6-1}{2}
    \Rarrow{7-1}{2}
    \Rarrow{8-1}{2}
    
    \Uarrow{6-1}{-1}
    \Darrow{6-1}{0}
    \Uarrow{6-1}{1}
    \Uarrow{6-1}{2}
    
    \Darrow{7-1}{-1}
    \Darrow{7-1}{0}
    \Darrow{7-1}{1}
    \Darrow{7-1}{2}
    
    \Darrow{8-1}{-1}
    \Uarrow{8-1}{0}
    \Darrow{8-1}{1}
    \Darrow{8-1}{2}

\draw (-0.5+9,-1)--(3.5+9,0-1) ;
\draw (-0.5+9,1-1)--(3.5+9,1-1) ;
\draw (-0.5+9,2-1)--(3.5+9,2-1) ;
\draw (-0.5+9,3-1)--(3.5+9,3-1) ;
\draw (-0.5+9,4-1)--(3.5+9,4-1) ;

\draw (-0.5+9,0-1)--(-0.5+9,4-1) ;
\draw (0.5+9,0-1)--(0.5+9,4-1) ;
\draw (1.5+9,0-1)--(1.5+9,4-1) ;
\draw (2.5+9,0-1)--(2.5+9,4-1) ;
\draw (3.5+9,0-1)--(3.5+9,4-1) ;

\filldraw (-0.5+9,-1) circle (2pt);
\filldraw (0.5+9,-1)  circle (2pt);
\filldraw (1.5+9,-1)  circle (2pt);
\filldraw (2.5+9,-1)  circle (2pt);
\filldraw (3.5+9,-1)  circle (2pt);

\filldraw (-0.5+9,0) circle (2pt);
\filldraw (0.5+9,0)  circle (2pt);
\filldraw (1.5+9,0)  circle (2pt);
\filldraw (2.5+9,0)  circle (2pt);
\filldraw (3.5+9,0)  circle (2pt);

\filldraw (-0.5+9,1) circle (2pt);
\filldraw (0.5+9,1)  circle (2pt);
\filldraw (1.5+9,1)  circle (2pt);
\filldraw (2.5+9,1)  circle (2pt);
\filldraw (3.5+9,1)  circle (2pt);

\filldraw (-0.5+9,2) circle (2pt);
\filldraw (0.5+9,2)  circle (2pt);
\filldraw (1.5+9,2)  circle (2pt);
\filldraw (2.5+9,2)  circle (2pt);
\filldraw (3.5+9,2)  circle (2pt);

\filldraw (-0.5+9,3) circle (2pt);
\filldraw (0.5+9,3)  circle (2pt);
\filldraw (1.5+9,3)  circle (2pt);
\filldraw (2.5+9,3)  circle (2pt);
\filldraw (3.5+9,3)  circle (2pt);

    \draw[blue,ultra thick,->](8.325,0.5) ++(0:2cm)
    arc[start angle=0, end angle=340, radius=0.3cm];
    \end{tikzpicture}
    \caption{ Degrees of freedom are shown as black dots while interactions are highlighted in blue.
    Left: A spin model, in which the local degrees of freedom reside on the vertices, and interactions occur along the edges, e.g. the Ising model \cite{Ising:1925em,Onsager:1943jn,McCoyWu1973}.
Middle: A vertex model, where the degrees of freedom live on the edges, and interactions are associated with the vertices e.g., the six-vertex model \cite{Lieb:1967zz}.
Right: A face model, in which the degrees of freedom are located on the vertices, but the interactions couple the four vertices around each face, e.g. RSOS models \cite{Andrews:1984af}.}
    \label{fig:S_fgkdjgnfjgn}
\end{figure}
To define a statistical mechanics model, we need to say what the degrees of freedom are and how they interact. Three prominent examples are spin, vertex, and face models, depicted in Figure \ref{fig:S_fgkdjgnfjgn}. In this lecture series, we will focus on a specific type of face models, the restricted solid-on-solid (RSOS) models \cite{Andrews:1984af}.

\begin{figure}
    \centering
    \begin{tikzpicture}

        \node at (0,0) {\includegraphics[width=0.4\linewidth]{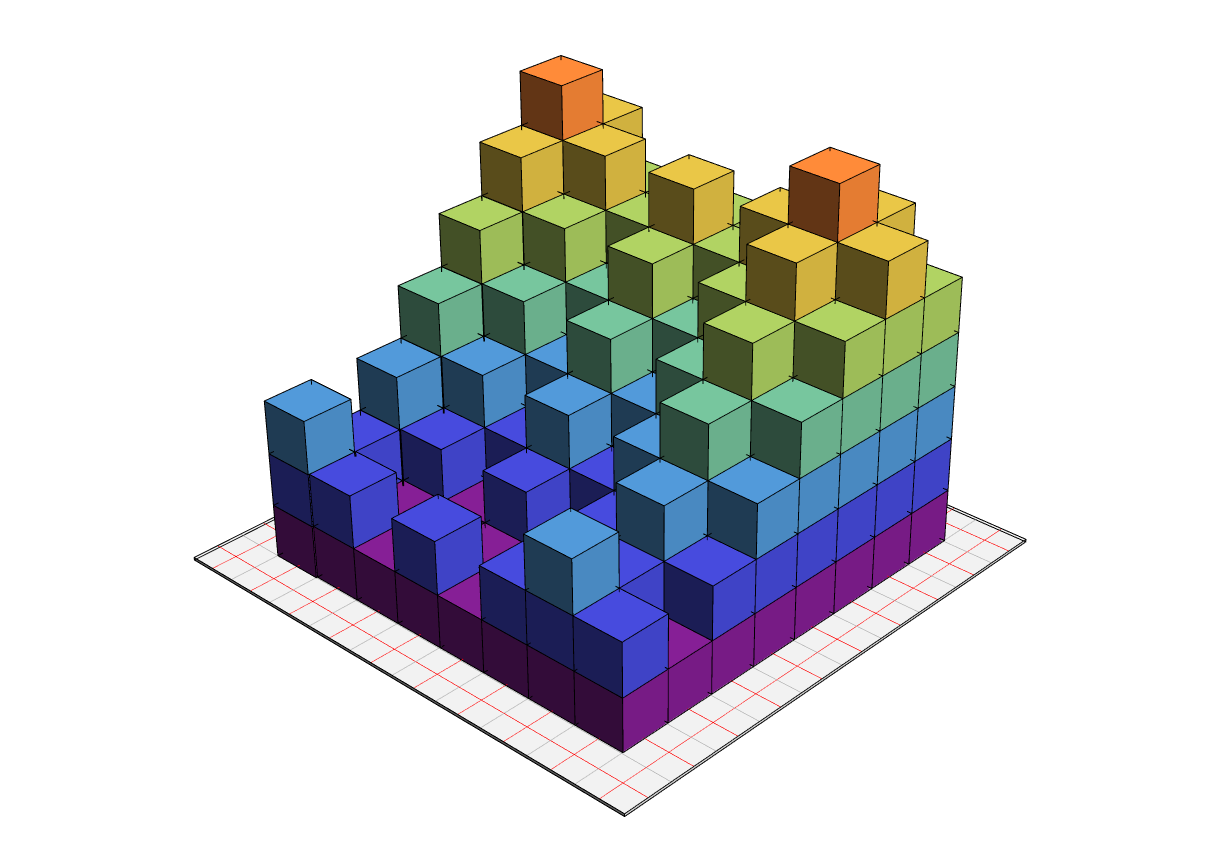}};

                \node at (7,0) {\includegraphics[width=0.4\linewidth]{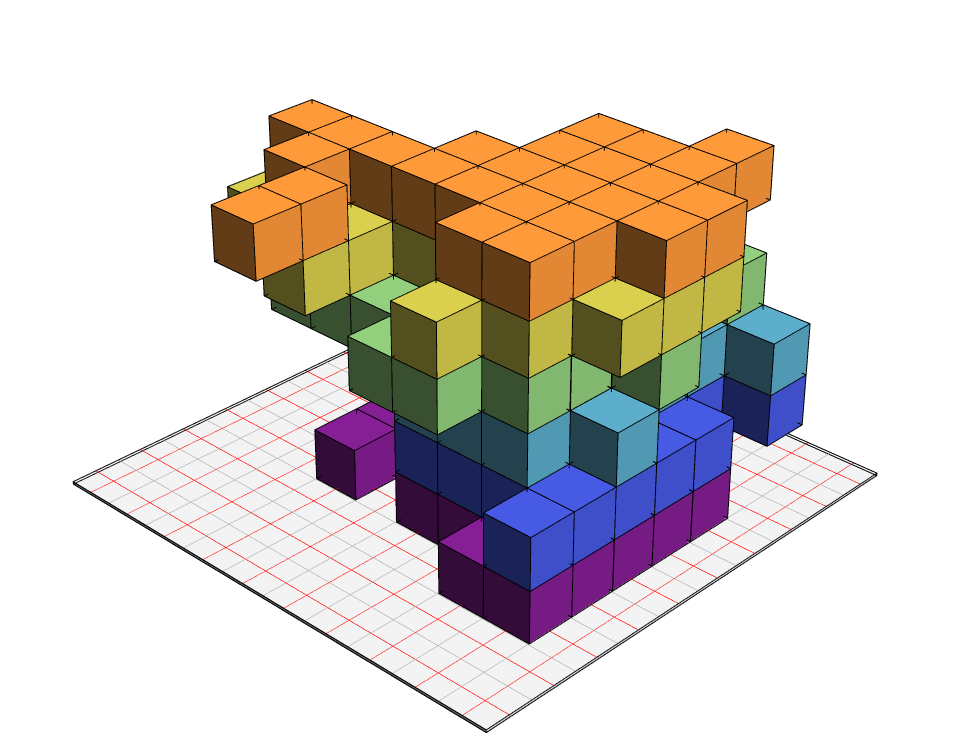}};
                \draw[ultra thick, red] (5,-2)--(9,2);
                \draw[ultra thick, red] (5,2)--(9,-2);

    \def\x{4}
\def\y{-4}

                    \node at (\x,\y) {\includegraphics[width=0.4\linewidth]{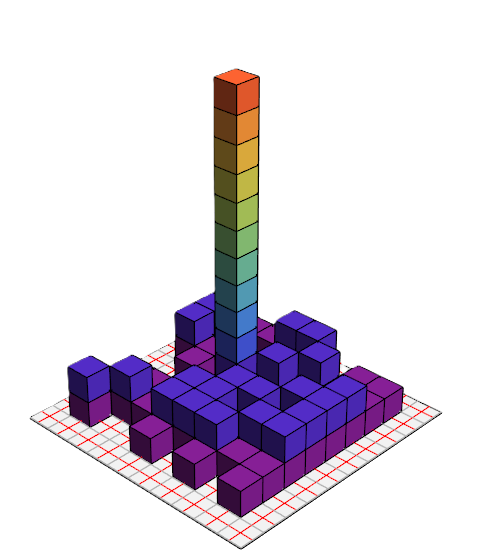}};
                \draw[ultra thick, red] (-2+\x,-3+\y)--(2+\x,\y);
                \draw[ultra thick, red] (2+\x,-3+\y)--(-2+\x,\y);

    \end{tikzpicture}
    \caption{Single patches (ignoring PBC) of a surface growth of a solid (colors) on another solid (gray plane). In the elementary RSOS model, we allow configurations like the left one, where all the neighbouring heights differ by $1$, and we have an overall maximum height. We do not allow for overhangs or holes such as in the right configuration. By restricting the heights to be adjacent, we also eliminate unphysical configurations like the one in the lower middle. 
    Note the dual positioning of the red square lattice.}
    \label{fig:sos_model}
\end{figure}
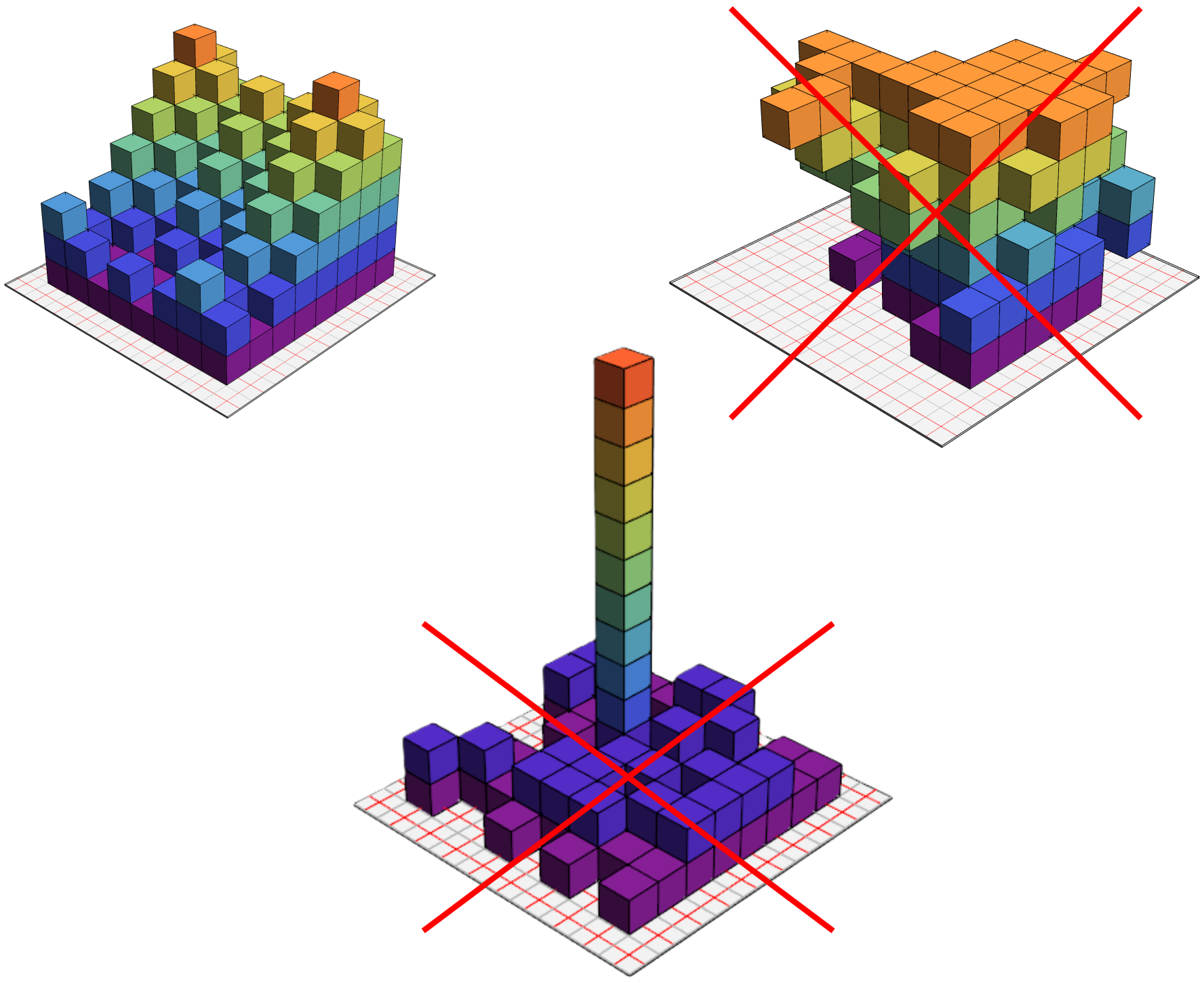

The term solid-on-solid (SOS) reflects the physical interpretation of these models as descriptions of the atomic-scale height fluctuations of a crystal surface \cite{BurtonCabreraFrank1951,Temperley:1952sos,Beijeren:1977svd}. In this picture, each lattice site is assigned an integer height representing the number of atomic layers stacked at that position on top of a rigid solid substrate. The defining feature of SOS models is that the surface is described by a single-valued height function, excluding overhangs and voids, so that each column of atoms sits directly on the solid beneath it, see Figure \ref{fig:sos_model}. RSOS models further impose constraints on allowed height differences, capturing the discrete step structure of real crystal surfaces.

Given the assumptions that we have no holes or overhangs, we assign a local degree of freedom $a_{(i,j)}$ measuring the surface height at position $(i,j)$. Sometimes we will also refer to them as spins. One clear fact is that given any closed loop in a surface growth configuration, the height changes will cancel to zero, i.e. height differences integrate to zero around any closed loop.  We will use this viewpoint to incorporate two further physical restrictions, both suppressing surface configurations that would cost a large amount of energy. First, we bound the total excursion of the surface by letting the heights take values in the finite set $V_L=\{1,2,\dots,L\}$. Second, we forbid large steps by imposing the adjacency condition that heights on neighbouring sites differ by exactly $1$; the height variables are therefore not independent, and only a subset of the $L^{NM}$ assignments is admissible. We define the adjacency matrix $A$ on $V_L$ to be 
\begin{align}
A_{a,b}=\begin{cases}
1\qquad \text{if}\quad |a-b|=1\\
0\qquad \text{if}\quad |a-b|\neq1\\
\end{cases}
\end{align}
and call the pair $(V_L,A)$ the adjacency graph; it is the linear chain on $L$ vertices, that is, the $A_L$ Dynkin diagram. The adjacency constraint yields the following six configuration patterns for one isolated face:
\begin{center}
\begin{tikzpicture}
\F{0}{0}{$a$}{$a+1$}{$a$}{$a-1$}{}
\F{4}{0}{$a$}{$a-1$}{$a$}{$a+1$}{}
\F{8}{0}{$a+1$}{$a$}{$a-1$}{$a$}{}
\F{0}{2.5}{$a-1$}{$a$}{$a+1$}{$a$}{}
\F{4}{2.5}{$a+1$}{$a$}{$a+1$}{$a$}{}
\F{8}{2.5}{$a-1$}{$a$}{$a-1$}{$a$}{}
\end{tikzpicture}
\end{center}
where we assumed $L>a>1$ and $L\ge 3$. At the ends of the graph, $a=1$ or $a=L$, some of these patterns are absent, and the count is reduced. The six split naturally into the four with $a=c$ and the two with $b=d$ and $a\neq c$. Now we assign interactions to the elementary faces (plaquettes).  To each local configuration we assign a Boltzmann factor $W(u|\,a,b,c,d)$ which we represent graphically as 
\begin{center}
\begin{tikzpicture}
\node at (-2,0.5) {$\WW{u}{a}{b}{c}{d}=$};
\F{0}{0}{$a$}{$b$}{$c$}{$d$}{$u$}
\end{tikzpicture}
\end{center}
Here, $u\in\mathbb{C}$ is for the moment a free complex variable parametrising the Boltzmann weight, the so-called spectral parameter. Then the partition function is given by 
\begin{align}
\mathcal{Z}=\sum_{\text{allowed config.}}  \prod_{f\in\mathcal{F}} \WW{u}{a_f}{b_f}{c_f}{d_f}\,,
\end{align}
where $\mathcal{F}$ is the set of the $NM$ faces of the lattice. Evaluating this sum directly is hopeless, and it is useful to formulate the partition function in terms of a so-called transfer matrix: a matrix whose entries collect the Boltzmann weights of one lattice row, so that powers of the matrix build up the full lattice row by row. To an allowed height configuration along a row, we associate a state
\begin{align}
\ket{\mathbf{a}}=\ket{a_1,\,a_2,\,\dots ,\,a_{N}}\,, \qquad \text{with}\qquad a_{j+1}=a_j\pm1 \qquad \text{and} \qquad a_{N+1}=a_{1} \,.
\end{align}
Since the heights alternate in parity along the row, closure $a_{N+1}=a_1$ is possible only for even $N$, which we assume from now on. We define $\mathscr{H}_N$ as the span of all these states. Note that due to the adjacency condition, $\mathscr{H}_N$ is a proper subspace of $(\mathbb{C}^{L})^{\otimes N}$ which does not itself factorise as a tensor product over sites. Instead, it can be visualized as the set of the closed height paths of length $N$.  For example, a state for $N=8$ could be
\begin{center}
\begin{tikzpicture}[scale=0.8,baseline=(current bounding box.center)]
  \draw[step=1cm,gray!20] (0,0) grid (8.5,3);
  \draw[->] (-0.2,0) -- (8.5,0) node[right]{$j$};

  \draw[very thick,blue]
    (0,0) -- (1,1) -- (2,2) -- (3,1) -- (4,2) -- (5,1) -- (6,0) -- (7,1) -- (8,0);

  \foreach \i/\h in {1/1,2/2,3/3,4/2,5/3,6/2,7/1,8/2,9/1}
    \node[below,font=\small] at (\i-1,-0.1) {\i}
    node[fill=white,inner sep=1pt,above,font=\footnotesize] at (\i-1,\h-1) {\h};
\end{tikzpicture}
\end{center}
The number of walks of length $N$ from a vertex $a$ to a vertex $b$ on a graph with adjacency matrix $A$
is given by the $(a,b)$-entry of $A^{N}$.
Consequently, the dimension of $\mathscr{H}_{N}$ is
\begin{equation}
\dimtext(\mathscr{H}_{N}) = \operatorname{Tr}\!\left(A^{N}\right)
\end{equation}
The trace is dominated at large $N$ by the two largest (in modulus) eigenvalues  $\pm \mathcalboondox{d}$ of $A$, so that
\begin{equation}\label{mfgnsjnjbjbhgzzlmkuugz}
\dimtext\!\left(\mathscr{H}_N\right) \sim 2\mathcalboondox{d}^{N}\,.
\end{equation}
For the $A_L$ graph, one finds $\mathcalboondox{d}=2\cos\!\big(\tfrac{\pi}{L+1}\big)$, which is not in general an integer: the state space grows with a non-integer effective dimension per site. 

\subsubsection{Anyon chains}
As a connection to different chapters, the height paths are
closely related to what are known as anyonic chains~\cite{Feiguin:2006ydp,Gils:2013swa}.
The underlying mathematical structure is that of fusion
categories, introduced in the chapter on generalized
symmetries. Let us consider a fusion path consisting
of successive fusions with a fixed object $a$:
\begin{center}
\begin{tikzpicture}
\draw[thick] (-1,0)--(6,0);
\draw[thick] (0,0)--(0,1);
\draw[thick] (1,0)--(1,1);
\draw[thick] (2,0)--(2,1);
\draw[thick] (3,0)--(3,1);
\draw[thick] (4,0)--(4,1);
\draw[thick] (5,0)--(5,1);
\node[above] at (0,1) {$a$};
\node[above] at (1,1) {$a$};
\node[above] at (2,1) {$a$};
\node[above] at (3,1) {$a$};
\node[above] at (4,1) {$a$};
\node[above] at (5,1) {$a$};

\node[below] at (0-0.5,0) {$a_0$};
\node[below] at (1-0.5,0) {$a_1$};
\node[below] at (2-0.5,0) {$a_2$};
\node[below] at (3-0.5,0) {$a_3$};
\node[below] at (4-0.5,0) {$a_4$};
\node[below] at (5-0.5,0) {$\dots$};
\node[below] at (6-0.5,0) {$a_{N-1}$};
\end{tikzpicture}
\end{center}
The object $a_0$ fuses with $a$ into the object $a_1$,
which is then fused again with $a$, and so on.
The allowed fusion channels are determined by the
fusion rules
\begin{equation}
a_{i-1}\otimes a
=
\bigoplus_{a_i}
N_{a_{i-1}a}^{a_i}\,a_i,
\end{equation}
where $N_{ab}^{c}$ are the fusion coefficients.
For simplicity, we consider fusion categories without
fusion multiplicities, so that $N_{ab}^{c}$ is either
zero or one. A fusion path is then allowed precisely
when
\[
N_{a_{i-1}a}^{a_i}=1
\] at every step. The similarity with the height paths of RSOS models
becomes particularly clear by considering the Ising
fusion category. This category contains three simple
objects, denoted by $\mathbf{1}$, $\sigma$ and $\psi$,
with fusion rules
\begin{equation}
\sigma\otimes\sigma=\mathbf{1}\oplus\psi,
\qquad
\sigma\otimes\psi=\sigma,
\qquad
\psi\otimes\psi=\mathbf{1}.
\end{equation}
Choosing $a=\sigma$, the allowed successive fusions
are therefore
\[
\mathbf{1}\otimes\sigma=\sigma,
\qquad
\sigma\otimes\sigma=\mathbf{1}\oplus\psi,
\qquad
\psi\otimes\sigma=\sigma.
\]
Consequently, the allowed fusion paths are described
by the adjacency graph
\[
\mathbf{1}\;-\;\sigma\;-\;\psi,
\]
which is precisely the Dynkin diagram $A_3$.
Identifying the three objects with the RSOS heights
\[
\mathbf{1}\longleftrightarrow 1,
\qquad
\sigma\longleftrightarrow 2,
\qquad
\psi\longleftrightarrow 3,
\]
we recover exactly the RSOS adjacency condition
\[
|a_i-a_{i+1}|=1.
\]
Thus, the fusion paths of Ising anyons are in
one-to-one correspondence with the allowed height
paths of the $A_3$ RSOS model. The quantum dimension $\sqrt{2}$  of the non-invertible element $\sigma$ is exactly the effective growth rate of the Hilbert space \eqref{mfgnsjnjbjbhgzzlmkuugz}. This correspondence generalizes to the
$A_L$ RSOS models and the truncated fusion ring $SU(2)_{L-1}$. For further details
especially the relation to topological defects and
generalized symmetries, see
\cite{Aasen:2020jwb}.

\subsubsection{The transfer matrix \label{sec:lat-cft}}
Using the above notation, we introduce the row-to-row transfer matrix $\mathbbm{T}$ as ~\cite{Kramers:1941kn,Kramers:1941zz,Baxter:1982zz}
\begin{align}
\bra{\mathbf{a}}\mathbbm{T}(u)\ket{\mathbf{b}}=\prod^{N}_{j=1}W\left(u-u_j\,\,\bigg|\,\,\,\!\begin{matrix}
  a_j &a_{j+1}\\[2pt]
  b_j & b_{j+1}
\end{matrix}\right)\,,
\end{align}
where we identify index $N+1$ with the first one to impose periodic boundary conditions, and for the sake of generality, we have introduced some new parameters $u_i\in \mathbb{C}$, which will be set to zero whenever the homogeneous model is meant. The transfer matrix takes the form graphically 
\begin{equation}\label{fkdsnfjdnsnjnjnjnsss}
\begin{tikzpicture}[baseline={(current bounding box.center)}]
\Ft{0}{0}{$u-u_1$}
\Ft{1.25}{0}{$u-u_2$}
\Ft{2.5}{0}{$u-u_3$}
\fill (4.2,0.65) circle (1pt)
        (4.4,0.65) circle (1pt)
        (4.6,0.65) circle (1pt);
\Ft{5}{0}{$u-u_N$}
\node[below] at (0,0){$b_1$};
\node[below] at (1.25,0){$b_2$};
\node[below] at (2.5,0){$b_3$};
\node[below] at (3.75,0){$b_4$};
\node[below] at (5.,0){$b_{N}$};
\node[below] at (6.25,0){$b_{N+1}=b_{1}$};

\node[above] at (0,1.25){$a_1$};
\node[above] at (1.25,1.25){$a_2$};
\node[above] at (2.5,1.25){$a_3$};
\node[above] at (3.75,1.25){$a_4$};
\node[above] at (5.,1.25){$a_{N}$};
\node[above] at (6.25,1.25){$a_{N+1}=a_{1}$};
\end{tikzpicture}
\end{equation}
The transfer matrix allows us to express the whole partition function as  
\begin{align}\label{ffff}
\mathcal{Z}={\rm{Tr}}\left( \mathbbm{T}^M(u)\right)\,.
\end{align}
It is interesting to consider the limit of large $M$. For this, let us denote by $\Lambda_k$ and $\ket{\Psi_k}$ the eigenvalues and associated eigenvectors of $\mathbbm{T}$ in decreasing order of modulus. We assume throughout that $\mathbbm{T}$ is diagonalisable. In the physical regime, we assume that $\mathbbm{T}$ is a non-negative and irreducible matrix. The Perron--Frobenius theorem therefore guarantees that its spectral radius $\Lambda_0$ is a real, positive and non-degenerate eigenvalue.

However, we have to take into account a particular property of the RSOS models arising from the adjacency conditions. Since neighbouring heights differ by exactly one, the heights along a row alternate between even and odd integers. Hence, the parity of the first height determines the parity of all other heights along the row. We define the height-parity operator $\Gamma$ acting on $\mathscr{H}_N$ by
\begin{align}
    \Gamma\ket{a_1,\dots,a_N}
    =(-1)^{a_1}\ket{a_1,\dots,a_N}\,.
\end{align}
Since $\Gamma^2=\mathbbm{1}$, its eigenvalues are $\pm1$, and we can decompose the row Hilbert space into two parity sectors,
\begin{align}\label{dmskdsmkdsmkksss}
    \mathscr{H}_N
=\mathscr{H}_N^{(+)}\oplus\mathscr{H}_N^{(-)}\,,
    \qquad
    \mathscr{H}_N^{(\pm)}
    =\left\{\ket{\Psi}\in\mathscr{H}_N\mid
    \Gamma\ket{\Psi}=\pm\ket{\Psi}\right\}\,.
\end{align}
The two sectors thus consist of linear combinations of row configurations whose first height is even or odd, respectively. Now, since neighbouring heights in the vertical direction also differ by exactly one, the transfer matrix maps a row configuration of even parity to one of odd parity and vice versa. In other words, the transfer matrix exchanges the two parity sectors, which implies
\begin{align}
    \Gamma\mathbbm{T}(u)=-\mathbbm{T}(u)\Gamma\,.
\end{align}
Consequently, if $\ket{\Psi_k}$ is an eigenvector of $\mathbbm{T}$ with eigenvalue $\Lambda_k$, we have
\begin{align}
    \mathbbm{T}\Gamma\ket{\Psi_k}
    =-\Gamma\mathbbm{T}\ket{\Psi_k}
    =-\Lambda_k\Gamma\ket{\Psi_k}\,.
\end{align}
Hence, the eigenvalues of the transfer matrix come in pairs $\Lambda_k$ and $-\Lambda_k$, independently of the explicit form of the Boltzmann weights. In particular, although $\Lambda_0$ is non-degenerate, it is not the only eigenvalue of maximal modulus, since $-\Lambda_0$ is also an eigenvalue. Assuming that $\pm\Lambda_0$ are the only two eigenvalues of maximal modulus, the partition function behaves for large even $M$ as
\begin{align}
    \mathcal{Z}\sim 2\Lambda_0^M\,.
\end{align}
For odd $M$, no admissible periodic configurations exist. The presence of the eigenvalue $-\Lambda_0$ may give rise to non-decaying staggered correlations purely due to the adjacency constraint. To avoid this subtlety, we note that, unlike $\mathbbm{T}$, the two-row transfer matrix $\mathbbm{T}^2$ preserves the two parity sectors. We therefore restrict ourselves in the following to one of these sectors, where $\Lambda_0^2$ is the unique eigenvalue of maximal modulus. We denote the corresponding partition function by 
\begin{align}\label{smdsjgjgjgjgjg}
   \mathcal{Z}_{\pm}
    =\operatorname{Tr}_{\mathscr{H}_N^{(\pm)}}
    \left(\mathbbm{T}^M(u)\right)\sim\Lambda^M_0
\end{align}
For pedagogical simplicity, we retain the one-row eigenvalue notation $\Lambda_k$, such that $\Lambda_k^2$ are the eigenvalues of the restricted two-row transfer matrix, and consider even vertical separations measured in units of the original lattice spacing. This restriction does not affect the bulk free energy or the finite-size corrections extracted from $\Lambda_0$.
\subsubsection{Correlators in the transfer matrix framework}
Connected correlators of local observables can be naturally expressed within this framework. In the following, we implicitly restrict ourselves to a fixed parity sector \eqref{dmskdsmkdsmkksss}, since we are interested in correlations arising from fluctuations of the heights in the context of phase transitions and critical phenomena, rather than in non-decaying correlations imposed purely by the geometric constraints of the RSOS model.  All traces and expectation values in the following are
understood to be restricted to the chosen parity sector.
Consider two lattice sites $(i_1,j_1)$ and $(i_1,j_2)$ with $j_2>j_1$. So the separation is given by the transfer direction. Let $A(a_{(i_1,j_1)})$ and $B(a_{(i_1,j_2)})$ be local observables supported at these sites. We define the corresponding row-to-row operators $\hat{A}$ and $\hat{B}$ acting on $\mathscr{H}_N$ as follows: they act as the identity on all sites except at the spatial position $i_1$ on their respective rows, where they act diagonally with weights $A(a_{(i_1,j_1)})$ and $B(a_{(i_1,j_2)})$, respectively. With these definitions, we obtain
\begin{equation}
\begin{aligned}
   \braket{AB}_{\rm con}=&\braket{AB}-\braket{A}\braket{B}\\
   =&\frac{1}{\mathcal{Z}_\pm}  \operatorname{Tr}\big( \hat{B} \,\mathbbm{T}^{j_2-j_1}(u)\,\hat{A}\,\mathbbm{T}^{M-(j_2-j_1)}(u) \big)-\frac{1}{\mathcal{Z}^2_\pm}\operatorname{Tr}\big(\hat{A}\,\mathbbm{T}^M(u)\big)\operatorname{Tr}\big(\hat{B}\,\mathbbm{T}^M(u)\big)\,.
\end{aligned}
\end{equation}
Given $\mathcal{Z}_\pm$ as in \eqref{smdsjgjgjgjgjg} we note that for $N$ fixed and in the limit of large even $M$ we have that
\begin{align}
\braket{AB}_{\rm con}\sim& \sum_{k\neq 0} \left(\frac{\Lambda_{k}}{\Lambda_{0}}\right)^{j_2-j_1}\braket{\Psi^l_0|\hat{B}|\Psi_k}\braket{\Psi^l_k|\hat{A}|\Psi_0}\label{fdnfjdnfjalandjndjfd}\,,
\end{align}
where $\ket{\Psi_k}$ and $\bra{\Psi^l_k}$ are the
biorthonormal right and left eigenvectors of
$\mathbbm{T}^2$ restricted to the chosen parity sector,
with corresponding eigenvalues $\Lambda_k^2$. The dominant contributions in the above arise from the term $k=1$. We obtain exponential decay in the distance $j_2-j_1$ in the limit of large  $N$, provided the ratio $\Lambda_1/\Lambda_0$ approaches a non-vanishing value strictly less than $1$ -- we say we have a spectral gap --  as $N\to \infty$ and the overlaps remain $O(1)$. Under these assumptions, we have
\begin{align}
\braket{AB}_{\rm con}\sim \re^{-\frac{(j_2-j_1)}{\xi}}\,,
\end{align}
where we defined the correlation length $\xi$ as 
\begin{align}
\xi=\frac{1}{\ln(\frac{\Lambda_0}{\Lambda_1})}\,.
\end{align}
If, however, the spectrum becomes continuous above $\Lambda_0$ in the limit $N\to \infty$, the sum in \eqref{fdnfjdnfjalandjndjfd} needs to be handled differently. 
We first replace it with an integral (assuming that all the $\Lambda_j>0$)
\begin{align}
\braket{AB}_{\rm con}=\int^{\infty}_{0}{\rm d}\omega \, \sum_{j\neq0}\, \delta(\omega-(\ln(\Lambda_0)
-\ln(\Lambda_j))) \, \braket{\Psi^l_0|\hat{B}|\Psi_j}\braket{\Psi^l_j|\hat{A}|\Psi_0} \re^{-\omega (j_2-j_1)}\
\end{align}
Assuming that in the limit $N\to \infty$ the weighted spectral measure
\begin{align}
\Omega_N(\omega)=\sum_{k\neq0}\delta\big(\omega-\ln(\Lambda_0/\Lambda_k)\big)\,\braket{\Psi^l_0|\hat{B}|\Psi_k}\braket{\Psi^l_k|\hat{A}|\Psi_0}
\end{align}
converges to a smooth spectral density $\Omega(\omega)$
\begin{align}
\braket{AB}_{\rm con}=\int^{\infty}_{0}{\rm d}\omega \, \Omega(\omega)\re^{-\omega (j_2-j_1)}\
\end{align}
The main contribution to the integral comes from a region around $\omega=0$ due to the exponentially suppressing factor. So we expand $\Omega(\omega)\sim \omega^\eta$ with $\eta>-1$, and Watson's lemma gives
\begin{align}
\braket{AB}_{\rm con}\sim \frac{1}{(j_2-j_1)^{\eta+1}}
\end{align}
Note that similar arguments also apply in the gapped case, where the lower limit of integration is not zero but some $\Delta > 0$, leading to exponential decay. %

Now, consider a regime of microscopic parameters in which the system exhibits a finite spectral gap and well-defined macroscopic physical properties. In this regime, connected correlations decay exponentially, characterised by a finite correlation length $\xi$. Small perturbations of the microscopic parameters generally do not alter the macroscopic behaviour: the system continues to exhibit exponential decay of correlations, retains a finite $\xi$, and preserves its other physical properties. The region in parameter space over which these qualitative features remain unchanged is referred to as a phase.

However, sufficiently large changes in the parameters can, of course, lead to qualitatively different macroscopic physical behaviour, implying the existence of multiple distinct phases. When tuning parameters from one phase to another, a qualitative change must occur. One way this can happen is a divergence of the correlation length: as $\xi\to\infty$ the decay becomes progressively slower and, by the argument above, algebraic rather than exponential. Correlations then extend over all length scales and the system sits at a critical point, associated with a continuous (second-order) transition. Not every transition is of this type — at a first-order transition $\xi$ stays finite — but the critical case is the one relevant here. The absence of a characteristic length scale is precisely the statement of an enhanced symmetry, scale invariance. 

These are mathematical statements; the physical motivation for the same limit is more direct. A real crystal surface consists of a macroscopic number of atoms, so extracting physics from a model of atomic layer growth requires $N\to\infty$. Nor is the height at an individual site the quantity of interest. What one measures is whether the surface has a macroscopic slope $\sim\nabla a $ or whether it is rough or smooth, as diagnosed by the width $\sim\sqrt{\braket{a^2}-\braket{a}^2}$ and whether that width stays bounded or grows with system size. These are coarse-grained quantities: what matters is their behaviour averaged over large patches, not site by site. We therefore group many microscopic degrees of freedom into patches centred at positions $(t,x)$  by $\phi(t,x)\sim\frac{1}{K}\sum^{K}_{i=1} a_i$, and iterate this procedure, which is the block-spin construction of Kadanoff \cite{Kadanoff:1966wm}. In the end, we assume that we can describe the overall behaviour by a smoothly varying field $\phi(t,x)$. 

We have argued above that the underlying lattice model becomes scale invariant at its critical point. In two dimensions, scale invariance together with unitarity, locality and a discrete spectrum is believed to be enhanced to conformal invariance~\cite{Zamolodchikov:1986gt,Polchinski:1987dy}. However, 
without these assumptions counterexamples exist~\cite{Riva:2005gd}. See~\cite{Nakayama:2013is} for a review. Critical points of isotropic, homogeneous lattice models are generally expected to fall into the first class~\cite{Polyakov:1970xd}. So the field theoretical description of the lattice systems at criticality we will study is a conformal field theory, as introduced in Section~\ref{sec:cft2}. Let us assume that we have some regularised lattice function $\phi^{\rm reg}(t,x)$ which will become a smooth field in the limit $N\to \infty$. The above block-spin picture motivates the choice of observable; the derivation below needs only that $\phi^{\rm reg}$ is some operator on the row Hilbert space, and holds verbatim for the bare heights.

To infer from the lattice model the field theory, it is very useful to adopt the following viewpoint: We interpret the vertical direction as an \textbf{imaginary} time direction already suggested by using the letter $t$ above, and the horizontal direction as space $x$. Then we can think of the $\ket{\boldsymbol{a}}$ as states at a given time step.  The spatial translation at a fixed time $t$ is generated by the usual translation operator $\exp\{\ri \mathbbm{P}\}$:
\begin{align}
\re^{\ri \mathbbm{P}}\ket{a_1,a_2,a_3,\dots ,a_{N}}=\ket{a_{N},a_1,a_2,a_3,\dots a_{N-1}}\,,
\end{align}
where $\mathbbm{P}$ is the momentum operator. Since the $N$-fold shift is the identity, the eigenvalues of $\mathbbm{P}$ lie in $\tfrac{2\pi}{N}\mathbb{Z}$ and are defined modulo $2\pi$. The time evolution, i.e., the amplitude to generate from a state $\ket{\boldsymbol{a}}$ a state $\ket{\boldsymbol{b}}$ after \textbf{one} time step, is given by the corresponding matrix element of the transfer matrix:
\begin{align}
\bra{\boldsymbol{b}}\mathbbm{T}(u)\ket{\boldsymbol{a}}\,.
\end{align}
Hence, we see $\mathbbm{T}(u)$ as the time translation operator. In this sense we associate to $\mathbbm{T}(u)$ also an infinitesimal generator namely a Hamiltonian $\tilde{\mathbbm{H}}$:
\begin{align}
\mathbbm{T}(u)=\re^{-\tilde{\mathbbm{H}}(u)}\,.
\end{align}
Correspondingly, we assign to the eigenvalues $\Lambda$ of $\mathbbm{T}(u)$ energies of the Hamiltonian $\tilde{\mathbbm{H}}$: 
\begin{align}
\tilde{E}=-\log(\Lambda)\,.
\end{align}
Note that $\tilde{\mathbbm{H}}(u)$ need not be Hermitian
in general, and the energies may be complex, depending
on the spectrum of the transfer matrix and the choice
of logarithmic branch. The following argument is heuristic and only meant to motivate the finite-size formula. For simplicity we treat $\tilde E$ as real, i.e.\ we consider spinless states and ignore the phase of $\Lambda$. Let us redo the derivation of the correlators for regularized versions $\phi^{\rm reg}(t,x)$ of the fields $\phi(t,x)$ but now in the low-energy regime, meaning for the ground state  expectation value   (we take $\braket{\Psi^l_0|\hat\phi^{\rm reg}|\Psi_0}=0$, so that the $n=0$ term drops and the full correlator coincides with the connected one, and we order the times as $t_1>t_2$)
\begin{align}\label{dspoloqls}
\langle\Psi^l_0|\hat{\phi}^{{\rm reg}}\left(t_1, x_1\right) \hat{\phi}^{{\rm reg}}\left(t_2, x_{2}\right)|\Psi_0\rangle=&\sum_n \langle \Psi^l_0| \hat{\phi}^{\rm reg}(t_1, x_1)|\Psi_n\rangle\langle \Psi^l_n| \hat{\phi}^{\rm reg}(t_2, x_2)|\Psi_0\rangle\,. \\
=&\sum_n |\langle \Psi^l_n| \hat{\phi}^{\rm reg}(0)|\Psi_0\rangle|^2 \re^{-(\tilde{E}_n-\tilde{E}_0)(t_1-t_2)}\re^{-\ri (P_n-P_0) (x_1-x_2)}\,.
\end{align}
In the first step, we have inserted a complete set of eigenstates of $\tilde{\mathbbm{H}}$ and $\mathbbm{P}$ with eigenvalues $\tilde{E}_n$ and $P_n$, respectively\footnote{Here for the sake of simplicity we assumed we can choose the right and left ones identical. }. To reach the second line, we have used the time and space translation property of the Hamiltonian and momentum operator meaning 
\begin{align}
\hat{\phi}^{\rm reg}(t+\delta t,x+\delta x)= \re^{+\ri \delta x \mathbbm{P}}\re^{+\delta t \tilde{\mathbbm{H}}} \hat{\phi}^{\rm reg}(t,x) \re^{-\delta t \tilde{\mathbbm{H}}}\re^{-\ri \delta x \mathbbm{P}}\,.
\end{align}
A similar calculation can be done starting from a conformal field theory. See Section~\ref{sec:cft-stress-tensor} for the corresponding calculation on the cylinder. Matching the two expressions suggests the following identification
\begin{align}\label{S_fnjsdnsjdn}
    \tilde{E}_n-\tilde{E}_0&\asymp\frac{2\pi v_{\rm F}}{N}(\Delta+\bar{\Delta}+{\tt L}+\bar{{\tt L}})\,\\
  P-P_0&\asymp\frac{2\pi}{N}\left(\Delta-\bar{\Delta}+{\tt L}-\bar{{\tt L}} \right)+2D k_{\rm F}\,. 
\end{align}
where $\Delta=h$, $\bar{\Delta}=\bar h$ are the chiral conformal weights of the primary fields (their sum is the scaling dimension $x$), while ${\tt L}$ and $\bar{\tt L}$ measure the level of the descendant (see Section~\ref{ssec: hilbert space construction}) \cite{Bloete:1986qm,Affleck:1986bv,Cardy:1984epx}. In the above, $2k_{\rm F}D$ is a possible macroscopic momentum of the state $\phi|0\rangle$ measured in units of the Fermi momentum $k_{\rm F}$ and $v_{\rm F}$ is the Fermi velocity. For the row-to-row transfer matrix at spectral parameter $u$, $v_{\rm F}$ is replaced by the
geometric anisotropy factor $\sin(\pi u/\lambda)$~\cite{Kim:1987aniso}.
Further, one can also do a similar calculation for the ground state energy:
\begin{align}
\tilde{E}_0\asymp N E_\infty -\frac{\pi v_{\rm F}}{6N}c  \,,
\end{align}
where $E_\infty$ is the energy density of the lattice model in the thermodynamic limit, and $c$ is the central charge of the CFT (see Section~\ref{sec:virasoro-algebra}). Combining this with \eqref{S_fnjsdnsjdn} and expressing the energies in terms of the $\Lambda$'s, we arrive at the following formula, which we take as the working hypothesis for the rest of these notes
\begin{align}\label{somwqp}
       -\log(\Lambda_n)\asymp  N E_\infty+ \frac{2\pi v_{\rm F}}{N}X_{{\rm eff}}(n)\,, \qquad 
    X_{{\rm eff}}(n)=-\frac{c}{12}+ \Delta(n)+ \bar{\Delta}(n) +{\tt L}(n)+ \bar{{\tt L}}(n)\,.
\end{align}
The above shows that the interesting universal quantities of the underlying CFT are related to the spectral properties of the transfer matrix. In general settings, it is very hard to gain analytical insights into the large $N$-asymptotics of the transfer matrix spectrum. However, in the following, we will discuss integrable models, where this is possible. 
\subsection{Basics of Integrability\label{sec:integrability}}
\subsubsection{The Yang--Baxter equation}
For generic Boltzmann weights, $W(u|a,b,c,d)$, diagonalising the transfer matrix is only possible numerically, and since we are ultimately interested in the large $N$ limit, this is hopeless: the dimension of $\mathscr{H}_N$ grows exponentially. However, for very special cases of the Boltzmann weights, meaning that the system is integrable, we can make progress. There are several definitions of integrability in the literature (see, e.g., \cite{Caux:2010by} for an overview). In these notes, we adopt the convention that a system is integrable if it possesses a family of mutually commuting, algebraically independent conserved charges that are local, in the sense of being sums of operators of bounded range, and whose number grows extensively with $N$. The existence of these conserved quantities enables both analytical and numerical progress.

In what follows, we impose several conditions on the Boltzmann weights yielding an integrable system. Although these assumptions may initially appear somewhat ad hoc, their purpose will become clear as the analysis progresses. The most important ingredient for integrability is the Yang-Baxter equation \cite{Yang:1967bm,Baxter:1972hz,Baxter:1982zz}. The Yang-Baxter relation is given by \footnote{Note that many authors also use the following convention 
\begin{equation}\label{emskmenkmne2}
\begin{aligned}
\sum_{g\in V_L}\WW{\tilde{u}}{a}{b}{g}{f}&\WW{\tilde{u}+\tilde{v}}
{f}{g}{d}{e}\WW{\tilde{v}}{g}{b}{c}{d}\\&=\sum_{g\in V_L}\WW{\tilde{v}}{f}{a}{g}{e}\WW{\tilde{u}}{g}{c}{d}{e}\WW{\tilde{u}+\tilde{v}}{a}{b}{c}{g}\,,
\end{aligned}
\end{equation}
which can be obtained from \eqref{emskmenkmne1} by shifting $(u,v,a,b,c,d,e,f,g)\mapsto (\tilde{u}+\tilde{v},\tilde{u},f,a,b,c,d,e,g)$. }
\begin{equation}\label{emskmenkmne1}
\begin{aligned}
\sum_{g\in A_L}\WW{u-v}{a}{b}{g}{f}&\WW{v}
{g}{d}{e}{f}\WW{u}{b}{c}{d}{g}\\&=\sum_{g\in A_L}\WW{u}{a}{g}{e}{f}\WW{v}{b}{c}{g}{a}\WW{u-v}{g}{c}{d}{e}\,.
\end{aligned}
\end{equation}
The Yang-Baxter relation \eqref{emskmenkmne1} can be graphically represented as
\begin{center}
\begin{tikzpicture}
\rotF{0}{0}{$b$}{}{$f$}{$a$}{$u-v$}
\F{1.2}{0.5}{}{}{$e$}{$f$}{$v$}
\F{1.2}{-0.5}{$b$}{$c$}{}{}{$u$}
\node at (2.5,0.5){$d$};
\fill (1.2,0.5) circle (0.05cm);
\node at (3.25,0.5){$=$};

\fill (5.2,0.5) circle (0.05cm);
\node at (4.0,0.5){$a$};
\rotF{5.4}{0}{$c$}{$d$}{$e$}{}{$u-v$}
\F{4.2}{0.5}{}{}{$e$}{$f$}{$u$}
\F{4.2}{-0.5}{$b$}{$c$}{}{}{$v$}
\end{tikzpicture}
\end{center}
where we have introduced the convention that a black dot on a vertex means the corresponding index is summed over.  An explicit solution of the Yang-Baxter equation is given by the following formula \cite{Andrews:1984af,Pasquier:1986jc}
\begin{equation}\label{fndgjdlamsdkdnfjdfjmnsjdjs}
\begin{aligned}
\WW{u}{a}{b}{c}{d}&=\dfrac{\sin(\lambda - u)}{\sin \lambda}\,\delta_{a,c}
\;+\;
\dfrac{\sin u}{\sin \lambda}
\sqrt{\dfrac{S_a\,S_c}{S_b\,S_d}}
\dfrac{g_a}{g_c}\,\delta_{b,d},
\\
g_a &= (-1)^{a/2} \qquad 
S_a = \sin(a\lambda)\,,
\end{aligned}
\end{equation}
where $\lambda$ is the so-called crossing parameter
\begin{align}\label{dkfmdkfmsköasdsdm}
\lambda=\frac{\pi}{r}\,, \qquad \qquad\qquad r=L+1\,.
\end{align}
Other rational values of the crossing parameter, $\lambda=(r'-r)\pi/r'$, give the
non-unitary RSOS models of Forrester and Baxter~\cite{Forrester:1985gla}.
Note that the adjacency constraint is still implicit here, meaning that we set all entries to zero if not
\begin{align}
 |a-b|=|b-c|=|c-d|=|d-a|=1\,.
\end{align}

Not every value of the spectral parameter corresponds to a physical system. The
physical regime of interest in these lecture notes is the interval 
\begin{align}
0< u<\lambda\,.
\end{align}
Here both amplitudes
in \eqref{fndgjdlamsdkdnfjdfjmnsjdjs}, $\sin(\lambda-u)/\sin\lambda$ and
$\sin u/\sin\lambda$, are strictly positive (at the endpoints $u=0$ and $u=\lambda$ one of the two vanishes). We emphasize that the gauge factors $g_a$ are chosen for
convenience in subsequent calculations. Since these factors
cancel completely in the computation of the partition function,
we could equally well set $g_a=1$, in which case every face
configuration compatible with the adjacency conditions carries manifestly
a strictly positive Boltzmann weight. Thus, despite the
presence of gauge factors, the model in this regime defines
a statistical mechanical system in the usual sense, with
local Boltzmann weights admitting a probabilistic interpretation. However, we will find it useful to treat $u\in\mathbbm{C}$ formally and restrict to the physical strip only at the end of formal calculations. 

The weight \eqref{fndgjdlamsdkdnfjdfjmnsjdjs} possesses an inverse of sorts; this property is called unitarity, which takes the form
\begin{center}
\begin{tikzpicture}
\rotF{0}{0}{$b$}{}{$d$}{$a$}{$u$}
\fill (1.2,0.5) circle (0.05cm);
\rotF{1.4}{0}{$b$}{$c$}{$d$}{}{$-u$}
\node[right] at (3.25,0.5) {$=\quad\REGf(u)\REGf(-u)\, \delta_{a,c}$};
\end{tikzpicture}
\end{center}
For the special solution \eqref{fndgjdlamsdkdnfjdfjmnsjdjs}, we have 
\begin{align}
\rho(u)=\frac{\sin(u+\lambda)}{\sin(\lambda)}
\end{align}
In addition to the above properties, we also need a crossing symmetry: we require that there exists a shift $\lambda$ of the spectral parameter $u$ which rotates the face by one in the mathematical positive direction:
\begin{align}
\WW{u}{a}{b}{c}{d}=\sqrt{\frac{S_aS_c}{S_bS_d}}\frac{g_ag_d}{g_bg_c}\WW{\crp-u}{b}{c}{d}{a}
\end{align}
For our special solution, $\lambda$ is given by \eqref{dkfmdkfmsköasdsdm}.

Having an explicit solution like \eqref{fndgjdlamsdkdnfjdfjmnsjdjs} at hand, the Yang-Baxter equation implies that the transfer matrix built from \eqref{fndgjdlamsdkdnfjdfjmnsjdjs} commutes for different arguments
\begin{align}\label{fnjsnfjnjlkanafnfjdn}
\left[\mathbbm{T}(u, \{u_j\}),\mathbbm{T}(v, \{u_j\})\right]=0\,,
\end{align}
where we introduce, for the sake of generality, different local shifts in the spectral parameter, the so-called inhomogeneities $\{u_j\}$. The proof of \eqref{fnjsnfjnjlkanafnfjdn} is best performed graphically. We start with
\begin{center}
\begin{tikzpicture}
\Ft{0}{0}{$v-u_1$}
\Ft{1.25}{0}{$v-u_2$}
\Ft{2.5}{0}{$v-u_3$}
\fill (4.2,0.65) circle (1pt)
        (4.4,0.65) circle (1pt)
        (4.6,0.65) circle (1pt);
\Ft{5}{0}{$v-u_N$}

\Ft{0}{-1.25}{$u-u_1$}
\Ft{1.25}{-1.25}{$u-u_2$}
\Ft{2.5}{-1.25}{$u-u_3$}
\fill (4.2,0.65) circle (1pt)
        (4.4,0.65) circle (1pt)
        (4.6,0.65) circle (1pt);
\Ft{5}{-1.25}{$u-u_N$}

\fill (0,0) circle (2pt);
\fill (1.25,0) circle (2pt);
\fill (2.5,0) circle (2pt);
\fill (3.75,0) circle (2pt);
\fill (5.00,0) circle (2pt);
\fill (6.25,0) circle (2pt);

\node[below] at (0,-1.25){$b_1$};
\node[below] at (1.25,-1.25){$b_2$};
\node[below] at (2.5,-1.25){$b_3$};
\node[below] at (3.75,-1.25){$b_4$};
\node[below] at (5.,-1.25){$b_{N}$};
\node[below] at (6.25,-1.25){$b_{1}$};

\node[above] at (0,1.25){$a_1$};
\node[above] at (1.25,1.25){$a_2$};
\node[above] at (2.5,1.25){$a_3$};
\node[above] at (3.75,1.25){$a_4$};
\node[above] at (5.,1.25){$a_{N}$};
\node[above] at (6.25,1.25){$a_{1}$};
\end{tikzpicture}
\end{center}
We insert the identity $\mathbbm{1}$ using unitarity (we drop the factor for simplicity as it will cancel)
\begin{center}
\begin{tikzpicture}
\rotF{-1.25}{-0.5}{$b_1$}{}{$a_1$}{}{$u-v$}
\rotF{-2.65}{-0.5}{$b_1$}{}{$a_1$}{}{$-u+v$}
\fill (-1.45,0) circle (2pt);
\fill (-2.85,0) circle (2pt);
\Ft{0}{0}{$v-u_1$}
\Ft{1.25}{0}{$v-u_2$}
\Ft{2.5}{0}{$v-u_3$}
\fill (4.2,0.65) circle (1pt)
        (4.4,0.65) circle (1pt)
        (4.6,0.65) circle (1pt);
\Ft{5}{0}{$v-u_N$}

\Ft{0}{-1.25}{$u-u_1$}
\Ft{1.25}{-1.25}{$u-u_2$}
\Ft{2.5}{-1.25}{$u-u_3$}
\fill (4.2,0.65) circle (1pt)
        (4.4,0.65) circle (1pt)
        (4.6,0.65) circle (1pt);
\Ft{5}{-1.25}{$u-u_N$}

\fill (0,0) circle (2pt);
\fill (1.25,0) circle (2pt);
\fill (2.5,0) circle (2pt);
\fill (3.75,0) circle (2pt);
\fill (5.00,0) circle (2pt);
\fill (6.25,0) circle (2pt);

\node[below] at (0,-1.25){$b_1$};
\node[below] at (1.25,-1.25){$b_2$};
\node[below] at (2.5,-1.25){$b_3$};
\node[below] at (3.75,-1.25){$b_4$};
\node[below] at (5.,-1.25){$b_{N}$};
\node[below] at (6.25,-1.25){$b_{1}$};

\node[above] at (0,1.25){$a_1$};
\node[above] at (1.25,1.25){$a_2$};
\node[above] at (2.5,1.25){$a_3$};
\node[above] at (3.75,1.25){$a_4$};
\node[above] at (5.,1.25){$a_{N}$};
\node[above] at (6.25,1.25){$a_{1}$};
\end{tikzpicture}
\end{center}
We use the Yang-Baxter equation to push the rotated face through, thereby swapping the weights. 
\begin{center}
\begin{tikzpicture}
\rotF{-1.25}{-0.5}{$b_1$}{}{$a_1$}{}{$-u+v$}
\rotF{6.5}{-0.5}{$b_1$}{}{$a_1$}{}{$u-v$}
\fill (-1.45,0) circle (2pt);
\fill (7.75,0) circle (2pt);
\Ft{0}{0}{$u-u_1$}
\Ft{1.25}{0}{$u-u_2$}
\Ft{2.5}{0}{$u-u_3$}
\fill (4.2,0.65) circle (1pt)
        (4.4,0.65) circle (1pt)
        (4.6,0.65) circle (1pt);
\Ft{5}{0}{$u-u_N$}

\Ft{0}{-1.25}{$v-u_1$}
\Ft{1.25}{-1.25}{$v-u_2$}
\Ft{2.5}{-1.25}{$v-u_3$}
\fill (4.2,0.65) circle (1pt)
        (4.4,0.65) circle (1pt)
        (4.6,0.65) circle (1pt);
\Ft{5}{-1.25}{$v-u_N$}

\fill (0,0) circle (2pt);
\fill (1.25,0) circle (2pt);
\fill (2.5,0) circle (2pt);
\fill (3.75,0) circle (2pt);
\fill (5.00,0) circle (2pt);
\fill (6.25,0) circle (2pt);

\node[below] at (0,-1.25){$b_1$};
\node[below] at (1.25,-1.25){$b_2$};
\node[below] at (2.5,-1.25){$b_3$};
\node[below] at (3.75,-1.25){$b_4$};
\node[below] at (5.,-1.25){$b_{N}$};
\node[below] at (6.25,-1.25){$b_{1}$};

\node[above] at (0,1.25){$a_1$};
\node[above] at (1.25,1.25){$a_2$};
\node[above] at (2.5,1.25){$a_3$};
\node[above] at (3.75,1.25){$a_4$};
\node[above] at (5.,1.25){$a_{N}$};
\node[above] at (6.25,1.25){$a_{1}$};
\end{tikzpicture}
\end{center}
Using the cyclicity of the trace and unitarity again, we finally arrive at
\begin{center}
\begin{tikzpicture}
\Ft{0}{0}{$u-u_1$}
\Ft{1.25}{0}{$u-u_2$}
\Ft{2.5}{0}{$u-u_3$}
\fill (4.2,0.65) circle (1pt)
        (4.4,0.65) circle (1pt)
        (4.6,0.65) circle (1pt);
\Ft{5}{0}{$u-u_N$}
\Ft{0}{-1.25}{$v-u_1$}
\Ft{1.25}{-1.25}{$v-u_2$}
\Ft{2.5}{-1.25}{$v-u_3$}
\fill (4.2,0.65) circle (1pt)
        (4.4,0.65) circle (1pt)
        (4.6,0.65) circle (1pt);
\Ft{5}{-1.25}{$v-u_N$}
\fill (0,0) circle (2pt);
\fill (1.25,0) circle (2pt);
\fill (2.5,0) circle (2pt);
\fill (3.75,0) circle (2pt);
\fill (5.00,0) circle (2pt);
\fill (6.25,0) circle (2pt);
\node[below] at (0,-1.25){$b_1$};
\node[below] at (1.25,-1.25){$b_2$};
\node[below] at (2.5,-1.25){$b_3$};
\node[below] at (3.75,-1.25){$b_4$};
\node[below] at (5.,-1.25){$b_{N}$};
\node[below] at (6.25,-1.25){$b_{1}$};

\node[above] at (0,1.25){$a_1$};
\node[above] at (1.25,1.25){$a_2$};
\node[above] at (2.5,1.25){$a_3$};
\node[above] at (3.75,1.25){$a_4$};
\node[above] at (5.,1.25){$a_{N}$};
\node[above] at (6.25,1.25){$a_{1}$};
\end{tikzpicture}
\end{center}
This commutativity leads to an extensive number of conserved quantities. This can be seen if one expands \eqref{fnjsnfjnjlkanafnfjdn} around $u\sim0$ and $v\sim0$ and matches powers:
\begin{align}
\mathbbm{T}(u)=\mathbbm{I}_0+u\,\mathbbm{I}_1+u^2\,\mathbbm{I}_2+\dots \quad \Longrightarrow \quad \big[\mathbbm{I}_i,\mathbbm{I}_j\big]=0
\end{align}
These charges need not be local, and without locality the family is not yet enough to call the model integrable in the sense defined above. Locality is supplied by a further property of $W$. In particular, we have that the Boltzmann weights obey regularity 
\begin{center}
\begin{tikzpicture}
\F{0}{0}{$a$}{$b$}{$c$}{$d$}{$0$}
\node[right] at (1.25,0.5) {$=\REGf(0)\, \delta_{a,c}$};
\end{tikzpicture}
\end{center}
Regularity implies that the homogeneous transfer matrix evaluated at zero is the translation operator  by one lattice site
\begin{align}
\bra{\mathbf{a}}\mathbbm{T}(0)\ket{\mathbf{b}}=\prod^N_{j=1}\, \delta_{b_j,a_{j+1}}
\end{align}
By the Leibniz Rule and regularity, we obtain local conserved quantities from the logarithmic derivatives of the transfer matrix at
zero~\cite{Luscher:1976pb,Tetelman:1982boost,Sogo:1983boost,Grabowski:1994qn}
\begin{align}
\left.\frac{{\rm d}^k}{{\rm d}u^k}\right|_{u=0}\log\big(\mathbbm{T}(u)\big)=-\left.\frac{{\rm d}^k}{{\rm d}u^k}\right|_{u=0}\tilde{\mathbbm{H}}(u)=\mathbbm{Q}^k\,.
\end{align}
So we have that
\begin{align}
\log\big(\mathbbm{T}(u)\big)=\sum_{k=0}\frac{u^k }{k!}\mathbbm{Q}^k\,.
\end{align}
One usually singles out the first charge $\mathbbm{Q}_1$ and takes it as the Hamiltonian of an associated quantum chain. Note here that this is not the lattice model Hamiltonian $\tilde{\mathbbm{H}}(u)$; the identification holds only near $u\approx 0$ in the zero momentum sector, where $\mathbbm{Q}_0=\ri\mathbbm{P}$ drops out and the leading term in $\tilde{\mathbbm{H}}$ is $\mathbbm{Q}^1$. 

In general terms, the conserved quantities $\mathbbm{Q}^k$ are operators of maximal range $k+2$ for $k\ge 1$. 
We have for the $\mathbbm{Q}^1$ that 
\begin{align}\label{sfnjdnfjdnfjdflll}
\mathbbm{Q}^1=\sum^N_{i=1} h_{i-1,i,i+1}\,.
\end{align}
Here the Hamiltonian density acts on three sites and the matrix elements are given by 
\begin{align}\label{mensjrnfjnrnsms}
\bra{b_{i-1},b_i,b_{i+1}}h_{i-1,i,i+1}\ket{a_{i-1},a_i,a_{i+1}}=\left.\frac{{\rm d}}{{\rm d}u}\right|_{u=0}\delta_{a_{i-1},b_{i-1}}\delta_{a_{i+1},b_{i+1}} \WW{u}{a_{i}}{a_{i+1}}{b_{i}}{b_{i-1}}
\end{align}
These relations provide constraints on the transfer-matrix eigenvalues and, together with
their Fourier-polynomial structure and asymptotic behaviour, can be used to solve the
spectral problem. The idea goes back to the inversion-relation method for bulk free
energies~\cite{Stroganov:1979et,Baxter:1982xp}; for face models the corresponding
transfer-matrix inversion identities were derived in~\cite{Pearce:1987orj,Pearce:1991xe},
see also~\cite{Frahm:2014kca}. The approach is closely related to the analytic Bethe
ansatz~\cite{Reshetikhin:1983vw,Reshetikhin:1987nob,Kuniba:1994na} and to Baxter's
$\mathbb{Q}$-operator~\cite{Baxter:1972hz,Baxter:1972wg}, whose continuum counterpart is constructed
in~\cite{Bazhanov:1996dr}
\subsubsection{The Temperley-Lieb algebra}
The algebra underlying the solution \eqref{fndgjdlamsdkdnfjdfjmnsjdjs} of the Yang--Baxter equation, and with it the extensive family of conserved charges generated by the transfer matrix, is most cleanly exposed by isolating the factor that is differentiated in \eqref{mensjrnfjnrnsms}. We call the resulting object the tilted weight $\mathcal{X}_m(u)$;  it is obtained by reading the weight \eqref{fndgjdlamsdkdnfjdfjmnsjdjs} along the diagonal of the face rather than across it, so that it takes the triple of heights $(d,a,b)$ to $(d,c,b)$. We define $\mathcal{X}_m(u)$ to act as the identity except on the heights at positions $m-1,m,m+1$, where its action reads
\begin{align}
\bra{b_{m-1}b_m b_{m+1}}\mathcal{X}_m(u)\ket{a_{m-1}a_m a_{m+1}}=&\dfrac{\sin(\lambda - u)}{\sin \lambda}\,\delta_{a_{m-1},b_{m-1}}\delta_{a_m,b_m}\delta_{a_{m+1},b_{m+1}}\\
&+\delta_{a_{m-1},a_{m+1}}\delta_{b_{m-1},a_{m-1}}\delta_{b_{m+1},a_{m+1}}
\dfrac{\sin u}{\sin \lambda}
\dfrac{\sqrt{S_{a_m}\,S_{b_m}}}{S_{a_{m-1}}}
\dfrac{g_{a_m}}{g_{b_m}}.\notag
\end{align}
The first line is the identity operator $\mathbbm{1}$ up to the scalar prefactor; naming the operator appearing on the second line $e_m$, we may write
\begin{align}
\mathcal{X}_m(u)&=\frac{\sin(\lambda-u)}{\sin(\lambda)}\mathbbm{1}+\frac{\sin(u)}{\sin(\lambda)}\, e_m\,.
\end{align}
The operator $e_m$ is the so-called Temperley--Lieb operator \cite{Temperley:1971iq,Martin:1991book}, whose path representation is due to Wenzl~\cite{Wenzl:1988hecke}
\begin{align}\label{emjsnfhtjtn}
e_m\ket{a_{m-1},a_m,a_{m+1}}=\delta_{a_{m-1},a_{m+1}}\sum_{b_m\sim a_{m-1}}\dfrac{\sqrt{S_{a_m}\,S_{b_m}}}{S_{a_{m-1}}}\,\dfrac{g_{a_m}}{g_{b_m}}\, \ket{a_{m-1}, b_m, a_{m+1}},
\end{align}
where the sum $b_m \sim a_{m-1}$ is over all $b_m$ that are adjacent to $a_{m-1}=a_{m+1}$ on the underlying graph. Note that $e_m$ annihilates every configuration with $a_{m-1}\neq a_{m+1}$, and that the gauge factors telescope in any product of generators, so nothing below depends on the choice of $g$. The generators $e_n$ satisfy the relations
\begin{equation}\label{emlsnennnnnnnnn}
\begin{aligned}
e^2_n&=2\cos(\lambda) e_n=[2]\, e_n,\qquad \text{with}\qquad [x]= \frac{\re^{\ri \lambda x}-\re^{-\ri \lambda x}}{\re^{\ri \lambda }-\re^{-\ri \lambda }}=\frac{\sin(\lambda x)}{\sin(\lambda)}\\
e_ne_{n\pm1}e_n&=e_n, \\
e_ne_m&=e_me_n \,, \qquad |n-m|>1,
\end{aligned}
\end{equation}
the defining relations of the Temperley--Lieb algebra\footnote{We defer introducing periodicity here. We will need the TL-relations only on an open segment.} $\mathrm{TL}_N(\delta)$ at loop fugacity $\delta=[2]=2\cos\lambda$, where $[x]$ is the so-called $\rm{q}$-bracket or $\rm{q}$-integer of $x$. The Yang--Baxter equation for $W$, written in the braid-like form
\begin{align}
\mathcal{X}_m(u)\,\mathcal{X}_{m+1}(u+v)\,\mathcal{X}_m(v)=\mathcal{X}_{m+1}(v)\,\mathcal{X}_m(u+v)\,\mathcal{X}_{m+1}(u)\,,
\end{align}
follows from \eqref{emlsnennnnnnnnn} alone: no property of the heights or of the graph enters beyond what is already encoded in the generators. Every representation of $\mathrm{TL}_N(\delta)$ therefore supplies a solution of the Yang--Baxter equation, a mechanism known as Baxterisation \cite{Jones:1990hq}. The six-vertex representation and the loop representation are the two standard examples~\cite{Temperley:1971iq,Baxter:1976bkw,Pasquier:1989kd}. We shall repeatedly use the following identity for the $\rm{q}$-integers, which is no more than a standard trigonometric identity:
\begin{align}\label{PF}
[a-1]+[a+1]=[2][a]
\end{align}
Read as a recursion in $a$, \eqref{PF} is precisely the Perron--Frobenius eigenvalue equation on the $A_L$ Dynkin diagram: $S_a=[a]$ solves $\sum_b A_{a,b}S_b=2\cos(\lambda)S_a$, which is why the $A_n$ models are the ones for which the weights above take their simplest form \cite{Pasquier:1986jc,Pasquier1987b}.
\begin{exercise}
Prove \eqref{emlsnennnnnnnnn} for \eqref{emjsnfhtjtn}.
\end{exercise}
\ifshowsolution\begin{solution}
Heights $a_i\in\{1,\dots,L\}$ live on the linear $A_L$ graph, with adjacency
$a\sim b \iff |a-b|=1$. A basis state $\ket{\dots a_{i-1},a_i,a_{i+1}\dots}$ is
\emph{admissible} iff $a_i\sim a_{i+1}$ for all $i$. Set
\[
  S_a=\sin(a\lambda),\qquad \lambda=\frac{\pi}{r},
\]
so $S_a>0$ for $1\le a\le L$ and $S_0=S_{r}=0$; the $g_a$ are arbitrary nonzero
gauge constants. The generator acts as
\begin{equation}\label{eq:def}
  e_n\ket{a_{n-1},a_n,a_{n+1}}
  =\delta_{a_{n-1},a_{n+1}}
   \sum_{b_n\sim a_{n-1}}
   \frac{\sqrt{S_{a_n}S_{b_n}}}{S_{a_{n-1}}}\,
   \frac{g_{a_n}}{g_{b_n}}\,
   \ket{a_{n-1},b_n,a_{n+1}},
\end{equation}
the sum running over heights $b_n$ adjacent to the common neighbour value
$a_{n-1}=a_{n+1}$ fixed by the Kronecker delta. Note $e_n$ changes only the height
at site $n$ and never alters its neighbours.

\paragraph{Lemma (eigenvector relation).}
For every integer $a$,
\begin{equation}\label{eq:star}
  S_{a-1}+S_{a+1}=2\cos\lambda\,S_a .
\end{equation}
\emph{Proof.} By $\sin X+\sin Y=2\sin\tfrac{X+Y}{2}\cos\tfrac{X-Y}{2}$ with
$X=(a+1)\lambda$, $Y=(a-1)\lambda$,
\[
  S_{a-1}+S_{a+1}=\sin\!\big((a-1)\lambda\big)+\sin\!\big((a+1)\lambda\big)
  =2\sin(a\lambda)\cos\lambda=2\cos\lambda\,S_a .
\]
Equivalently $\sum_{b\sim a}S_b=2\cos\lambda\,S_a$; at the boundaries the missing
neighbour costs nothing since $S_0=S_{r}=0$. \hfill$\square$

\paragraph{Relation 1: $e_n^2=2\cos\lambda\,e_n$.}
Applying \eqref{eq:def} twice, and using that $a_{n-1},a_{n+1}$ are untouched
(hence still equal, and the second $\delta$ is the same),
\[
  e_n^2\ket{a_{n-1},a_n,a_{n+1}}
  =\delta_{a_{n-1},a_{n+1}}\!\!\sum_{c_n\sim a_{n-1}}\!\Bigg(
   \sum_{b_n\sim a_{n-1}}\!
   \frac{\sqrt{S_{a_n}S_{b_n}}}{S_{a_{n-1}}}\frac{g_{a_n}}{g_{b_n}}\,
   \frac{\sqrt{S_{b_n}S_{c_n}}}{S_{a_{n-1}}}\frac{g_{b_n}}{g_{c_n}}
   \Bigg)\ket{a_{n-1},c_n,a_{n+1}} .
\]
In the inner sum the gauge telescopes,
$\tfrac{g_{a_n}}{g_{b_n}}\tfrac{g_{b_n}}{g_{c_n}}=\tfrac{g_{a_n}}{g_{c_n}}$, and
$\sqrt{S_{a_n}S_{b_n}}\sqrt{S_{b_n}S_{c_n}}=S_{b_n}\sqrt{S_{a_n}S_{c_n}}$, so with
\eqref{eq:star},
\[
  \sum_{b_n\sim a_{n-1}}(\cdots)
  =\frac{\sqrt{S_{a_n}S_{c_n}}}{S_{a_{n-1}}^{2}}\frac{g_{a_n}}{g_{c_n}}
   \sum_{b_n\sim a_{n-1}}S_{b_n}
  =\frac{\sqrt{S_{a_n}S_{c_n}}}{S_{a_{n-1}}^{2}}\frac{g_{a_n}}{g_{c_n}}\,
   2\cos\lambda\,S_{a_{n-1}} .
\]
Cancelling one $S_{a_{n-1}}$,
\begin{align*}
  e_n^2\ket{a_{n-1},a_n,a_{n+1}}
  =&2\cos\lambda\;\delta_{a_{n-1},a_{n+1}}\!\!\sum_{c_n\sim a_{n-1}}\!
   \frac{\sqrt{S_{a_n}S_{c_n}}}{S_{a_{n-1}}}\frac{g_{a_n}}{g_{c_n}}
   \ket{a_{n-1},c_n,a_{n+1}}\\
  =&2\cos\lambda\,e_n\ket{a_{n-1},a_n,a_{n+1}} .
\end{align*}

\paragraph{Relation 2: $e_n e_{n+1} e_n=e_n$.}
Act on $\ket{a_{n-1},a_n,a_{n+1},a_{n+2}}$. First $e_n$:
\[
  e_n\ket{a_{n-1},a_n,a_{n+1},a_{n+2}}
  =\delta_{a_{n-1},a_{n+1}}\sum_{b_n\sim a_{n-1}}
   \frac{\sqrt{S_{a_n}S_{b_n}}}{S_{a_{n-1}}}\frac{g_{a_n}}{g_{b_n}}
   \ket{a_{n-1},b_n,a_{n+1},a_{n+2}} .
\]
Then $e_{n+1}$ (neighbours sites $n,n+2$, i.e. $b_n,a_{n+2}$):
\[
  e_{n+1}\ket{a_{n-1},b_n,a_{n+1},a_{n+2}}
  =\delta_{b_n,a_{n+2}}\sum_{b_{n+1}\sim b_n}
   \frac{\sqrt{S_{a_{n+1}}S_{b_{n+1}}}}{S_{b_n}}\frac{g_{a_{n+1}}}{g_{b_{n+1}}}
   \ket{a_{n-1},b_n,b_{n+1},a_{n+2}} .
\]
Here $\delta_{b_n,a_{n+2}}$ forces $b_n=a_{n+2}$ (admissible, as
$a_{n+2}\sim a_{n+1}=a_{n-1}$), giving
\[\begin{aligned}
  e_{n+1}e_n\ket{\dots}
  &=\delta_{a_{n-1},a_{n+1}}
   \frac{\sqrt{S_{a_n}S_{a_{n+2}}}}{S_{a_{n-1}}}\frac{g_{a_n}}{g_{a_{n+2}}}
   \\ &\qquad{}\times \sum_{b_{n+1}\sim a_{n+2}}
   \frac{\sqrt{S_{a_{n+1}}S_{b_{n+1}}}}{S_{a_{n+2}}}\frac{g_{a_{n+1}}}{g_{b_{n+1}}}
   \ket{a_{n-1},a_{n+2},b_{n+1},a_{n+2}} .
\end{aligned}\]
Now $e_n$ again (neighbours $a_{n-1},b_{n+1}$; centre $a_{n+2}$):
\[
  e_n\ket{a_{n-1},a_{n+2},b_{n+1},a_{n+2}}
  =\delta_{a_{n-1},b_{n+1}}\sum_{c_n\sim a_{n-1}}
   \frac{\sqrt{S_{a_{n+2}}S_{c_n}}}{S_{a_{n-1}}}\frac{g_{a_{n+2}}}{g_{c_n}}
   \ket{a_{n-1},c_n,b_{n+1},a_{n+2}} .
\]
The factor $\delta_{a_{n-1},b_{n+1}}$ forces $b_{n+1}=a_{n-1}\,(=a_{n+1})$; there
$\sqrt{S_{a_{n+1}}S_{b_{n+1}}}=S_{a_{n-1}}$ and $g_{a_{n+1}}/g_{b_{n+1}}=1$, so
\[
  \frac{\sqrt{S_{a_n}S_{a_{n+2}}}}{S_{a_{n-1}}}\frac{g_{a_n}}{g_{a_{n+2}}}\cdot
  \frac{S_{a_{n-1}}}{S_{a_{n+2}}}
  =\sqrt{\frac{S_{a_n}}{S_{a_{n+2}}}}\,\frac{g_{a_n}}{g_{a_{n+2}}},
\]
and multiplying by the surviving summand
$\tfrac{\sqrt{S_{a_{n+2}}S_{c_n}}}{S_{a_{n-1}}}\tfrac{g_{a_{n+2}}}{g_{c_n}}$ the
intermediate $S_{a_{n+2}},g_{a_{n+2}}$ cancel:
\[
  \sqrt{\frac{S_{a_n}}{S_{a_{n+2}}}}\,\frac{g_{a_n}}{g_{a_{n+2}}}\cdot
  \frac{\sqrt{S_{a_{n+2}}S_{c_n}}}{S_{a_{n-1}}}\frac{g_{a_{n+2}}}{g_{c_n}}
  =\frac{\sqrt{S_{a_n}S_{c_n}}}{S_{a_{n-1}}}\frac{g_{a_n}}{g_{c_n}} .
\]
Since $\delta_{a_{n-1},a_{n+1}}$ lets $b_{n+1}=a_{n-1}$ be written as $a_{n+1}$,
\begin{align}
  e_n e_{n+1} e_n\ket{a_{n-1},a_n,a_{n+1},a_{n+2}}
  =&\delta_{a_{n-1},a_{n+1}}\sum_{c_n\sim a_{n-1}}
   \frac{\sqrt{S_{a_n}S_{c_n}}}{S_{a_{n-1}}}\frac{g_{a_n}}{g_{c_n}}
   \ket{a_{n-1},c_n,a_{n+1},a_{n+2}}\\
  =&e_n\ket{a_{n-1},a_n,a_{n+1},a_{n+2}} .
\end{align}
The mirror case $e_n e_{n-1} e_n=e_n$ follows identically on
$\ket{a_{n-2},a_{n-1},a_n,a_{n+1}}$: $\delta_{a_{n-2},b_n}$ forces $b_n=a_{n-2}$,
$\delta_{b_{n-1},a_{n+1}}$ with the overall $\delta_{a_{n-1},a_{n+1}}$ forces
$b_{n-1}=a_{n-1}$, whereupon
$\tfrac{\sqrt{S_{a_{n-1}}S_{b_{n-1}}}}{S_{a_{n-2}}}\tfrac{g_{a_{n-1}}}{g_{b_{n-1}}}
=\tfrac{S_{a_{n-1}}}{S_{a_{n-2}}}$ and the intermediate $S_{a_{n-2}},g_{a_{n-2}}$
cancel, returning $e_n$.

\paragraph{Relation 3: $e_n e_m=e_m e_n$ for $|n-m|>1$.}
Take $m\ge n+2$ (the case $m\le n-2$ is identical). Then $e_n$ modifies only
site $n$ and reads $n-1,n+1$, while $e_m$ modifies only site $m$ and reads
$m-1,m+1$. The modified sites $n,m$ are distinct, and each lies outside the
other's support; the only possibly shared site, $n+1=m-1$ (when $m=n+2$), is
read by both but written by neither. Hence on any basis state
\[\begin{aligned}
  e_m e_n\ket{\dots}
  &=\delta_{a_{n-1},a_{n+1}}\delta_{a_{m-1},a_{m+1}}
   \sum_{b_n\sim a_{n-1}}\sum_{b_m\sim a_{m-1}}
   \frac{\sqrt{S_{a_n}S_{b_n}}}{S_{a_{n-1}}}\frac{g_{a_n}}{g_{b_n}}
   \\ &\qquad{}\times \frac{\sqrt{S_{a_m}S_{b_m}}}{S_{a_{m-1}}}\frac{g_{a_m}}{g_{b_m}}
   \ket{\dots b_n\dots b_m\dots},
\end{aligned}\]
and $e_n e_m\ket{\dots}$ yields the identical scalar and ket, since neither
substitution enters the other's coefficient. Therefore $[e_n,e_m]=0$.
\end{solution}\else\fi

\subsection{The RSOS\texorpdfstring{$(p,q)$}{(p,q)} Models via Fusion\label{sec:fusion}}
In what follows, we construct an entire family of models, the RSOS$(p,q)$
models, and study them within the unified framework of fusion hierarchies. These are interesting for two reasons: the fused models describe new critical behaviour
beyond the minimal models, and, more importantly for us, their transfer
matrices satisfy closed functional relations (Section~\ref{sec:functional}).
These relations are what will allow us to compute the finite-size corrections,
even for the elementary model.

While the basic idea of fusion can be stated easily, its concrete implementation is somewhat technically involved. At a conceptual level, one starts from a known solution of the Yang--Baxter equation and generates new solutions by combining (``fusing'') several elementary ones and subsequently projecting onto appropriate subspaces. This construction has its origins in vertex models \cite{Kulish:1981gi} and higher spin-chains \cite{Kirillov:1987zz}, where the degrees of freedom reside on edges and are typically represented by spins. From a representation-theoretic perspective, fusion corresponds to taking tensor products of representations, on the level of the weights, multiplying solutions of the Yang--Baxter equation. For example, taking two spin-$\tfrac{1}{2}$ representations, one uses the emerging block-diagonal structure $\tfrac{1}{2} \otimes \tfrac{1}{2} = 0 \oplus 1.$
By projecting out - that is, by applying a projector to the product of elementary solutions - the singlet component, one obtains a spin-1 representation, and hence a new solution of the Yang--Baxter equation, one attached to a different local degree of freedom from the elementary one. In this way, higher-spin solutions can be systematically generated from the fundamental spin-$\tfrac{1}{2}$ solution. Here, we carry out the analogous construction for the heights \cite{Date:1986ju,Date:1987wy,Date:1988sos2}. So far neighbouring heights have been allowed to differ only by $\pm1$; fusion will enlarge the set of admissible height differences, in direct analogy with passing to higher spin.

\subsubsection{The Fusion process for two faces}
Let us illustrate the general process of fusion by considering the example of two faces in great detail. The higher orders follow the same logic. Consider a single face; so far, we have the adjacency condition 
\begin{center}
\begin{tikzpicture}
\F{0}{0}{$a_1$}{$a_2$}{$b_2$}{$b_1$}{$u$}
\node[right] at (3,0.5) {$|a_1-a_2|=|a_2-b_2|=|b_2-b_1|=|b_1-a_1|=1$};
\end{tikzpicture}
\end{center}
We seek a way to get different adjacency conditions, meaning, for example, $|a_i-a_j|\neq 1$  without spoiling integrability. A natural and straightforward way of getting different adjacency conditions is to consider the ``end heights'' of two faces:
\begin{center}
\begin{tikzpicture}
\F{0}{0}{$a_1$}{}{}{$b_1$}{$u$}
\F{1}{0}{}{$a_2$}{$b_2$}{}{$u$}
\node[right] at (3,0.5) {$|b_2-a_2|=|a_1-b_1|=1\,, \quad |b_1-b_2|=0,2\,, \quad |a_1-a_2|=0,2\,. $ };
\end{tikzpicture}
\end{center}
There are two issues arising from this. One is that the intermediate heights are not fixed, e.g. if $b_1=b_2=b$, the intermediate height can take values $b\pm 1$. So there is still an ambiguity. Secondly, if we sum over the intermediate variable, the partition function of this model would be simply the same as the original one, but with twice the length in the horizontal direction. Hence, we need to do something different with the intermediate weight to fix the ambiguity, thereby making the system different from the original one, while also keeping integrability. The way out is to note that the tilted Boltzmann weight $\mathcal{X}(-\lambda)$ reduces, up to the scalar $\rho(\crp)$, to a local projector $\mathcal{P}^{(2)}$, namely
\begin{center}
\begin{tikzpicture}
\rotF{0}{0}{$a_3$}{$b_2$}{$a_1$}{$a_2$}{$-\lambda$}
\node[left] at (-0.75,0.5) {$\bra{b_1,b_2,b_3} \mathcal{P}^{(2)}\ket{a_1,a_2,a_3}= \rho^{-1}(\lambda)\delta_{a_1,b_1}\delta_{a_3,b_3}\times$ };
\node[] at (2.25,0.5) {$=$};
\rotFWLines{4}{0.5}{}{}{}{}{$\mathcal{P}^{(2)}$}{2}{1}
\node[below] at (3,1.5) {$b_1$};
\node[below] at (4,1.5) {$b_2$};
\node[below] at (5,1.5) {$b_3$};
\node[below] at (3,0) {$a_1$};
\node[below] at (4,0) {$a_2$};
\node[below] at (5,0) {$a_3$};
\end{tikzpicture}
\end{center}
By the concrete form of the Boltzmann weight \eqref{fndgjdlamsdkdnfjdfjmnsjdjs} one can check that the projector property is obeyed:
\begin{align}
\left(\mathcal{P}^{(2)}\right)^2=\mathcal{P}^{(2)}
\end{align}
In terms of the Temperley--Lieb generator this is immediate: $\mathcal{X}_m(-\crp)=\rho(\crp)\mathbbm{1}-e_m$ with $\rho(\crp)=[2]$, so $\mathcal{P}^{(2)}=\mathbbm{1}-e_m/[2]$ and $\big(\mathcal{P}^{(2)}\big)^2=\mathbbm{1}-2e_m/[2]+e_m^2/[2]^2=\mathbbm{1}-e_m/[2]$ by $e_m^2=[2]e_m$. The explicit check below is included because it also exhibits the boundary behaviour.

To do an explicit calculation, it is useful to note that if we take $a_1\neq a_3$ in the face, then we get $a_2=b_2$ by adjacency. This in turn leaves us with the first term in \eqref{fndgjdlamsdkdnfjdfjmnsjdjs}, so the same factor of $\sin(2\lambda)/\sin(\lambda)=\rho(\lambda)$ for all $a_1,a_3$. This is exactly the factor we cancel, leaving us with the pure identity in this subspace. In the case of $a_1=a_3=a$ with $1<a<L$, the action for fixed $a$ can be described by the following $2\times2$ matrix
\begin{align}
\frac{1}{\rho(\lambda)}
\begin{pmatrix}
\WW{-\lambda}{a+1}{a}{a+ 1 }{a}&\WW{-\lambda}{a+1}{a}{a- 1 }{a}\\
\WW{-\lambda}{a-1}{a}{a+ 1 }{a}&\WW{-\lambda}{a-1}{a}{a- 1 }{a}
\end{pmatrix}
\end{align}
The off-diagonal elements are equal, since the gauge ratios satisfy $g_{a+1}/g_{a-1}=g_{a-1}/g_{a+1}=-1$ and the $S$-prefactor is symmetric under $a\pm1\leftrightarrow a\mp1$:
\begin{align}
\WW{-\lambda}{a+1}{a}{a- 1 }{a}=\WW{-\lambda}{a-1}{a}{a+ 1 }{a}
\end{align}
Further, we note that for $1<a<L$
\begin{equation}
\begin{aligned}
\rho(\lambda)=\WW{-\lambda}{a+1}{a}{a+ 1 }{a}+\WW{-\lambda}{a-1}{a}{a- 1 }{a}\\
\WW{-\lambda}{a+1}{a}{a- 1 }{a}=\sqrt{\WW{-\lambda}{a+1}{a}{a+ 1 }{a}\WW{-\lambda}{a-1}{a}{a- 1 }{a}}
\end{aligned}
\end{equation}The first of these is nothing but the $q$-integer identity \eqref{PF}, $S_{a-1}+S_{a+1}=2\cos(\crp)S_a$; using it one finds the diagonal entries to be $S_{a+1}/S_a$ and $S_{a-1}/S_a$, from which the second identity follows at once.
This leaves us with a matrix of the form 
\begin{align}
\frac{1}{x+y}\left(
\begin{array}{cc}
 x & \sqrt{x y} \\
 \sqrt{x y} & y \\
\end{array}
\right)\,.
\end{align}
This matrix has trace $1$ and vanishing determinant, so its eigenvalues are $0$ and $1$ and it is diagonalisable.  Hence, $\mathcal{P}^{(2)}$ is indeed a projector.  At the boundary values $a=1$ and $a=L$ the block is one-dimensional, and since $S_2/S_1=S_{L-1}/S_L=2\cos\crp$ the single entry is $\rho(\crp)^{-1}\big(2\cos\crp-2\cos\crp\big)=0$: the projector annihilates these blocks entirely.

Note now the very important fact: All eigenvectors of eigenvalue $1$  of the projector are fixed by the values of the heights at site one and site three: if $a_1\neq a_3$ the middle height is already determined by the elementary adjacency condition, while if $a_1=a_3$ the surviving vector is the single linear combination of $\ket{a,a+1,a}$ and $\ket{a,a-1,a}$ that lies in the image of the projector.
We will use this fact to resolve the ambiguity of the middle site, namely,  that our vector space on which we construct a solution of the Yang-Baxter equation is the image of this projector, fully described by the new heights $a_1,a_3$ parametrising the non-zero eigenvector of $\mathcal{P}^{(2)}$. Here we say that $a_1$ $a_3$ obey the adjacency conditions 
\begin{align}
a_1-a_3=0,\pm2\qquad \qquad 2<a_1+a_3<2L\,.
\end{align}
While the first one follows simply from the elementary adjacency of two heights of distance $2$,  in the second one the sharp boundary $<$ and not $\le$ originates from the fact that the projector kills the special states $\ket{1,2,1}$ and $\ket{L,L-1,L}$ involving the minimal and maximal heights. We can see this as the first appearance of the truncation that eventually becomes \eqref{emskfnfnfnnfndmdlslsmememensns}.

We have found above that an elementary face, when evaluated at $-\lambda$ and interpreted as acting on three successive heights, gives rise to a projector and that a basis of its image (the eigenvectors of eigenvalue $1$) is uniquely determined by the values of $a_1$ and $a_3$. On this space we now construct a solution of the Yang-Baxter equation. For this we need yet another ingredient, the so-called triangularity condition. To introduce it let us define the complementary projector $\mathcal{P}^{(2)}_{\perp}$ to $\mathcal{P}^{(2)}$:
\begin{align}
\mathcal{P}^{(2)}_{\perp}=\id-\mathcal{P}^{(2)}
\end{align}
The orthogonality condition can be graphically represented as
\begin{center}
\begin{tikzpicture}
\rotFWLines{1}{0.5}{}{}{}{}{$\mathcal{P}^{(2)}_{\perp}$}{2}{1}
\rotFWLines{1}{-0.5}{}{}{}{}{$\mathcal{P}^{(2)}$}{2}{1}
\fill (1,0) circle (0.05cm);
\node at (3,0) {$=0$};
\end{tikzpicture}
\end{center}
Now consider the Yang-Baxter equation but in its tilted form:
\begin{center}
\begin{tikzpicture}
\F{0}{0}{}{}{}{}{$u-v$}
\F{1}{0}{}{}{}{}{$u$}
\rotFWLines{1}{1.5}{}{}{}{}{$v$}{2}{1}
\fill (1,1) circle (0.05cm);
\node at (3,0.5){$=$};
\F{0+4}{0}{}{}{}{}{$u$}
\F{1+4}{0}{}{}{}{}{$u-v$}
\rotFWLines{1+4}{-0.5}{}{}{}{}{$v$}{2}{1}
\fill (5,0) circle (0.05cm);
\end{tikzpicture}
\end{center}
If we evaluate the above for $v=-\lambda$ the action of ``diamond face'' becomes the projector $\mathcal{P}^{(2)}$:
\begin{center}
\begin{tikzpicture}
\F{0}{0}{}{}{}{}{$u+\lambda$}
\F{1}{0}{}{}{}{}{$u$}
\rotFWLines{1}{1.5}{}{}{}{}{$\mathcal{P}^{(2)}$}{2}{1}
\fill (1,1) circle (0.05cm);
\node at (3,0.5){$=$};
\F{0+4}{0}{}{}{}{}{$u$}
\F{1+4}{0}{}{}{}{}{$u+\lambda$}
\rotFWLines{1+4}{-0.5}{}{}{}{}{$\mathcal{P}^{(2)}$}{2}{1}
\fill (5,0) circle (0.05cm);
\end{tikzpicture}
\end{center}
Now we act from above with the complementary projector $\mathcal{P}^{(2)}_{\perp}$; using the orthogonality of the projectors, we get the triangularity conditions:
\begin{center}
\begin{tikzpicture}
\node at (3,0.5){$0=$};
\F{0+4}{0}{}{}{}{}{$u$}
\F{1+4}{0}{}{}{}{}{$u+\lambda$}
\rotFWLines{1+4}{-0.5}{}{}{}{}{$\mathcal{P}^{(2)}$}{2}{1}
\rotFWLines{1+4}{1.5}{}{}{}{}{$\mathcal{P}^{(2)}_{\perp}$}{2}{1}
\fill (5,0) circle (0.05cm);
\fill (5,1) circle (0.05cm);
\end{tikzpicture}
\end{center}
The triangularity condition means nothing else but that the two faces differing by $\lambda$ have block triangular form in the eigenbasis of the projector $\mathcal{P}^{(2)}$.
What we will do in the following is to employ this structure to show that the Yang--Baxter equation holds for $W(u)W(u+\crp)$ restricted to the image of $\mathcal{P}^{(2)}$.
However, before we start, note that, by a similar analysis of the different tilted Yang-Baxter equation, we also have
\begin{center}
\begin{tikzpicture}
\node at (-2,0){$0=$};
\F{0}{0}{}{}{}{}{$u$}
\F{0}{-1}{}{}{}{}{$u-\lambda$}
\rotFHLines{-0.5}{0}{}{}{}{}{$\mathcal{P}^{(2)}$}{1}{2}
\rotFHLines{1.5}{0}{}{}{}{}{$\mathcal{P}^{(2)}_{\perp}$}{1}{2}
\fill (0,0) circle (0.05cm);
\fill (1,0) circle (0.05cm);
\end{tikzpicture}
\end{center}
Now consider the Yang-Baxter equation but with two faces. By using the elementary Yang-Baxter equation we arrive at swapping $u$ and $v$:
\begin{center}
\begin{tikzpicture}
\rotFHLines{-0.5}{0}{}{}{}{}{$u-v$}{1}{2}
\F{0}{0}{}{}{}{}{$v$}
\F{1}{0}{}{}{}{}{$v+\lambda$}
\F{0}{-1}{}{}{}{}{$u$}
\F{1}{-1}{}{}{}{}{$u+\lambda$}
\node at (2.5,0) {$=$};
\rotFHLines{5.5}{0}{}{}{}{}{$u-v$}{1}{2}
\F{0+3}{0}{}{}{}{}{$u$}
\F{1+3}{0}{}{}{}{}{$u+\lambda$}
\F{0+3}{-1}{}{}{}{}{$v$}
\F{1+3}{-1}{}{}{}{}{$v+\lambda$}
\fill (0,0) circle (0.05cm);
\fill (1,0) circle (0.05cm);
\fill (4,0) circle (0.05cm);
\fill (5,0) circle (0.05cm);

\end{tikzpicture}
\end{center}
The equation is still obeyed if we apply the projector $\mathcal{P}^{(2)}$ from above and below
\begin{center}
\begin{tikzpicture}
\rotFWLines{1}{1.5}{}{}{}{}{$\mathcal{P}^{(2)}$}{2}{1}
\rotFHLines{-0.5}{0}{}{}{}{}{$u-v$}{1}{2}
\F{0}{0}{}{}{}{}{$v$}
\F{1}{0}{}{}{}{}{$v+\lambda$}
\F{0}{-1}{}{}{}{}{$u$}
\F{1}{-1}{}{}{}{}{$u+\lambda$}
\rotFWLines{1}{-1.5}{}{}{}{}{$\mathcal{P}^{(2)}$}{2}{1}
\fill (0,0) circle (0.05cm);
\fill (1,0) circle (0.05cm);
\fill (1,-1) circle (0.05cm);
\fill (1,1) circle (0.05cm);
\node at (2.5,0) {$=$};
\rotFHLines{5.5}{0}{}{}{}{}{$u-v$}{1}{2}
\F{0+3}{0}{}{}{}{}{$u$}
\F{1+3}{0}{}{}{}{}{$u+\lambda$}
\F{0+3}{-1}{}{}{}{}{$v$}
\F{1+3}{-1}{}{}{}{}{$v+\lambda$}
\rotFWLines{1+3}{1.5}{}{}{}{}{$\mathcal{P}^{(2)}$}{2}{1}
\rotFWLines{1+3}{-1.5}{}{}{}{}{$\mathcal{P}^{(2)}$}{2}{1}
\fill (0+4,0) circle (0.05cm);
\fill (1+4,0) circle (0.05cm);
\fill (1+3,-1) circle (0.05cm);
\fill (1+3,1) circle (0.05cm);

\end{tikzpicture}
\end{center}
Now we insert on each site in the middle of the two faces with $u$ and $v$ a resolution of the identity
\begin{align}
\id= \mathcal{P}^{(2)}+\mathcal{P}^{(2)}_{\perp}
\end{align}
giving us
\begin{center}
\begin{tikzpicture}
 \begin{scope}[shift={(0,1)}]
\rotFWLines{1}{1.5}{}{}{}{}{$\mathcal{P}^{(2)}$}{2}{1}
\F{1}{0}{}{}{}{}{$v+\lambda$}
\F{0}{0}{}{}{}{}{$v$}
    \end{scope}
\fill (4,0.5) circle (0.05cm);
\fill (5,2) circle (0.05cm);
\fill (5,1) circle (0.05cm);
\fill (5,0) circle (0.05cm);
\fill (5,-1) circle (0.05cm);

\fill (4-4,0.5) circle (0.05cm);
\fill (5-4,2) circle (0.05cm);
\fill (5-4,1) circle (0.05cm);
\fill (5-4,0) circle (0.05cm);
\fill (5-4,-1) circle (0.05cm);

\rotFHLines{-0.5}{0.5}{}{}{}{}{$u-v$}{1}{3}
\rotFWLines{1}{0.5}{}{}{}{}{$\mathcal{P}^{(2)}$}{2}{1}

\F{0}{-1}{}{}{}{}{$u$}
\F{1}{-1}{}{}{}{}{$u+\lambda$}
\rotFWLines{1}{-1.5}{}{}{}{}{$\mathcal{P}^{(2)}$}{2}{1}
\node at (2.5,0.5) {$+$};

\begin{scope}[shift={(4,0)}]
 \begin{scope}[shift={(0,1)}]
\rotFWLines{1}{1.5}{}{}{}{}{$\mathcal{P}^{(2)}$}{2}{1}
\F{1}{0}{}{}{}{}{$v+\lambda$}
\F{0}{0}{}{}{}{}{$v$}
    \end{scope}

\rotFHLines{-0.5}{0.5}{}{}{}{}{$u-v$}{1}{3}
\rotFWLines{1}{0.5}{}{}{}{}{$\mathcal{P}^{(2)}_\perp$}{2}{1}

\F{0}{-1}{}{}{}{}{$u$}
\F{1}{-1}{}{}{}{}{$u+\lambda$}
\rotFWLines{1}{-1.5}{}{}{}{}{$\mathcal{P}^{(2)}$}{2}{1}
\end{scope}
\begin{scope}[shift={(0,-7)}]
\fill (6,0.5) circle (0.05cm);
\fill (5,2) circle (0.05cm);
\fill (5,1) circle (0.05cm);
\fill (5,0) circle (0.05cm);
\fill (5,-1) circle (0.05cm);

\fill (6-4,0.5) circle (0.05cm);
\fill (5-4,2) circle (0.05cm);
\fill (5-4,1) circle (0.05cm);
\fill (5-4,0) circle (0.05cm);
\fill (5-4,-1) circle (0.05cm);
\begin{scope}[shift={(0,1)}]
\node at (-1.5,-0.5) {$=$};
\rotFWLines{1}{1.5}{}{}{}{}{$\mathcal{P}^{(2)}$}{2}{1}
\F{1}{0}{}{}{}{}{$u+\lambda$}
\F{0}{0}{}{}{}{}{$u$}
    \end{scope}

\rotFHLines{2.5}{0.5}{}{}{}{}{$u-v$}{1}{3}
\rotFWLines{1}{0.5}{}{}{}{}{$\mathcal{P}^{(2)}$}{2}{1}

\F{0}{-1}{}{}{}{}{$v$}
\F{1}{-1}{}{}{}{}{$v+\lambda$}
\rotFWLines{1}{-1.5}{}{}{}{}{$\mathcal{P}^{(2)}$}{2}{1}
\node at (3.5,0.5) {$+$};

\begin{scope}[shift={(4,0)}]
 \begin{scope}[shift={(0,1)}]
\rotFWLines{1}{1.5}{}{}{}{}{$\mathcal{P}^{(2)}$}{2}{1}
\F{1}{0}{}{}{}{}{$u+\lambda$}
\F{0}{0}{}{}{}{}{$u$}
    \end{scope}

\rotFHLines{2.5}{0.5}{}{}{}{}{$u-v$}{1}{3}
\rotFWLines{1}{0.5}{}{}{}{}{$\mathcal{P}^{(2)}_\perp$}{2}{1}

\F{0}{-1}{}{}{}{}{$v$}
\F{1}{-1}{}{}{}{}{$v+\lambda$}
\rotFWLines{1}{-1.5}{}{}{}{}{$\mathcal{P}^{(2)}$}{2}{1}
\end{scope}
\end{scope}

\end{tikzpicture}
\end{center}
The second terms on both sides of the equation vanish due to the triangularity property. Further we can use the fact $\mathcal{P}^{(2)}=\left(\mathcal{P}^{(2)}\right)^2$ to finally obtain: 
\begin{center}
\begin{tikzpicture}
\fill (0,1) circle (0.05cm);
\fill (1,3) circle (0.05cm);
\fill (1,2) circle (0.05cm);
\fill (1,1) circle (0.05cm);
\fill (1,0) circle (0.05cm);
\fill (1,-1) circle (0.05cm);

\fill (0+6,1) circle (0.05cm);
\fill (1+4,3) circle (0.05cm);
\fill (1+4,2) circle (0.05cm);
\fill (1+4,1) circle (0.05cm);
\fill (1+4,0) circle (0.05cm);
\fill (1+4,-1) circle (0.05cm);
 \begin{scope}[shift={(0,2)}]
\rotFWLines{1}{1.5}{}{}{}{}{$\mathcal{P}^{(2)}$}{2}{1}
\F{1}{0}{}{}{}{}{$v+\lambda$}
\F{0}{0}{}{}{}{}{$v$}
\end{scope}

\rotFHLines{-0.5}{1}{}{}{}{}{$u-v$}{1}{4}
\rotFWLines{1}{0.5}{}{}{}{}{$\mathcal{P}^{(2)}$}{2}{1}
\rotFWLines{1}{1.5}{}{}{}{}{$\mathcal{P}^{(2)}$}{2}{1}

\F{0}{-1}{}{}{}{}{$u$}
\F{1}{-1}{}{}{}{}{$u+\lambda$}
\rotFWLines{1}{-1.5}{}{}{}{}{$\mathcal{P}^{(2)}$}{2}{1}
\node at (3,1) {$=$};

\begin{scope}[shift={(4,0)}]
 \begin{scope}[shift={(0,2)}]
\rotFWLines{1}{1.5}{}{}{}{}{$\mathcal{P}^{(2)}$}{2}{1}
\F{1}{0}{}{}{}{}{$u+\lambda$}
\F{0}{0}{}{}{}{}{$u$}
    \end{scope}

\rotFHLines{2.5}{1}{}{}{}{}{$u-v$}{1}{4}
\rotFWLines{1}{0.5}{}{}{}{}{$\mathcal{P}^{(2)}$}{2}{1}
\rotFWLines{1}{1.5}{}{}{}{}{$\mathcal{P}^{(2)}$}{2}{1}

\F{0}{-1}{}{}{}{}{$v$}
\F{1}{-1}{}{}{}{}{$v+\lambda$}
\rotFWLines{1}{-1.5}{}{}{}{}{$\mathcal{P}^{(2)}$}{2}{1}
\end{scope}

\end{tikzpicture}
\end{center}
So we define
\begin{center}
\begin{tikzpicture}
\node[right] at (-4,0.5) {$\WWpq{u}{a}{b}{c}{d}{2}{1}\,\,=\,\,$};
\rotFWLines{1}{1.5}{}{}{}{}{$\mathcal{P}^{(2)}$}{2}{1}
\F{1}{0}{}{}{}{}{$u+\lambda$}
\F{0}{0}{}{}{}{}{$u$}
\rotFWLines{1}{-0.5}{}{}{}{}{$\mathcal{P}^{(2)}$}{2}{1}
\fill (1,1) circle (0.05cm);
\fill (1,0) circle (0.05cm);
\node[below] at (0,-1) {$a$};
\node[below] at (2,-1) {$b$};
\node[above] at (0,2) {$d$};
\node[above] at (2,2) {$c$};
\node[left] at (-5,0.5) {$\WWpq{u}{a}{b}{c}{d}{1}{1}=\WW{u}{a}{b}{c}{d}$};
\end{tikzpicture}
\end{center}
The derived equation becomes
\begin{equation}
\begin{aligned}
\sum_{g\in V_L}\WWpq{u-v}{a}{b}{g}{f}{1}{1}&\WWpq{v}
{g}{d}{e}{f}{2}{1}\WWpq{u}{b}{c}{d}{g}{2}{1}\\&=\sum_{g\in V_L}\WWpq{u}{a}{g}{e}{f}{2}{1}\WWpq{v}{b}{c}{g}{a}{2}{1}\WWpq{u-v}{g}{c}{d}{e}{1}{1}\,.
\end{aligned}
\end{equation}
This Yang-Baxter equation ensures commutativity for the transfer matrices built from $W^{(2,1)}$. In exactly the same way, by repeating the above procedure for the tilted Yang-Baxter equation (swapping the spectral parameters from left to right), one can obtain a Yang-Baxter equation
\begin{equation}\label{fgnfjgnsdlkfgsdoöhgdsjkgndjghnfdjngfjsn}
\begin{aligned}
\sum_{g\in V_L}\WWpq{u-v}{a}{b}{g}{f}{1}{2}&\WWpq{v}
{g}{d}{e}{f}{1}{1}\WWpq{u}{b}{c}{d}{g}{1}{2}\\&=\sum_{g\in V_L}\WWpq{u}{a}{g}{e}{f}{1}{2}\WWpq{v}{b}{c}{g}{a}{1}{1}\WWpq{u-v}{g}{c}{d}{e}{1}{2}\,.
\end{aligned}
\end{equation}
Here the vertical fused weight $W^{(1,2)}$ is given by
\begin{center}
\begin{tikzpicture}
\node at (-4,0){$\WWpq{u}{a}{b}{g}{f}{1}{2}=$};
\F{0}{0}{}{}{}{}{$u$}
\F{0}{-1}{}{}{}{}{$u-\lambda$}
\rotFHLines{-0.5}{0}{}{}{}{}{$\mathcal{P}^{(2)}$}{1}{2}
\rotFHLines{1.5}{0}{}{}{}{}{$\mathcal{P}^{(2)}$}{1}{2}
\fill (0,0) circle (0.05cm);
\fill (1,0) circle (0.05cm);
\end{tikzpicture}
\end{center}
\subsubsection{The structure of Fusion at the \texorpdfstring{$(p,q)$}{(p,q)} level}
The procedure is analogously extended to the $(p,q)$ fusion level, meaning that we have $p$ horizontal faces and $q$ vertically stacked ones. Let us first state the results and later provide the justifications. We have
\begin{center}
\begin{tikzpicture}[scale=0.7, transform shape]
\draw[dashed] (0,-9)--(0,5);
\draw[dashed] (2,-9)--(2,5);
\draw[dashed] (4,-9)--(4,5);
\draw[dashed] (6,-9)--(6,5);
\draw[dashed] (8,-9)--(8,5);

\draw[dashed] (-3,2)--(11,2);
\draw[dashed] (-3,0)--(11,0);
\draw[dashed] (-3,-2)--(11,-2);
\draw[dashed] (-3,-4)--(11,-4);
\draw[dashed] (-3,-6)--(11,-6);

\node[right] at (-7,-2) {$\WWpq{u}{a}{b}{c}{d}{p}{q}\,\,=\,\,$};
\FScal{0}{0}{2}{}{}{}{}{\small $u+(q-p)\lambda$}
\tikzDotsH{3}{1}
\tikzDotsV{1}{-1}
\FScal{4}{0}{2}{}{}{}{}{ \small $u+(q-2)\lambda$}
\FScal{6}{0}{2}{}{}{}{}{ \small $u+(q-1)\lambda$}
\tikzDotsH{3}{-3}
\tikzDotsH{3}{-5}
\FScal{0}{-4}{2}{}{}{}{}{\small $u-(p-2)\lambda$}
\FScal{0}{-6}{2}{}{}{}{}{ \small $u-(p-1)\lambda$}
\tikzDotsV{5}{-1}
\tikzDotsd{3}{-1}
\tikzDotsV{7}{-1}
\FScal{4}{-4}{2}{}{}{}{}{$u$}
\FScal{4}{-6}{2}{}{}{}{}{$u-\crp$}
\FScal{6}{-4}{2}{}{}{}{}{$u+\crp$}
\FScal{6}{-6}{2}{}{}{}{}{$u$}

\filldraw[fill=white, draw=black, thick]
  (-0.2,-6) -- (-1.2,2) -- (-2.2,-6) -- cycle;

\filldraw[fill=white, draw=black, thick]
  (10.2,-6) -- (9.2,2) -- (8.2,-6) -- cycle;

\filldraw[fill=white, draw=black, thick]
  (0,2.2) -- (8,3.2) -- (0,4.2) -- cycle;

\filldraw[fill=white, draw=black, thick]
  (0,-8.2) -- (8,-7.2) -- (0,-6.2) -- cycle;

\draw[-] (0,0)--(0,-2);
\draw[-] (2,0)--(2,-2);

\draw[-] (2,2)--(4,2);
\draw[-] (2,0)--(4,0);
\draw[-] (2,-2)--(4,-2);
\draw[-] (2,-4)--(4,-4);
\draw[-] (2,-6)--(4,-6);

\draw[-] (4,0)--(4,-2);
\draw[-] (6,0)--(6,-2);
\draw[-] (8,0)--(8,-2);

\fill (0,0) circle (0.1cm);
\fill (0,-2) circle (0.1cm);
\fill (0,-4) circle (0.1cm);

\fill (2,0) circle (0.1cm);
\fill (2,-2) circle (0.1cm);
\fill (2,-4) circle (0.1cm);
\fill (2,-6) circle (0.1cm);

\fill (4,0) circle (0.1cm);
\fill (4,-2) circle (0.1cm);
\fill (4,-4) circle (0.1cm);
\fill (4,-6) circle (0.1cm);

\fill (6,0) circle (0.1cm);
\fill (6,-2) circle (0.1cm);
\fill (6,-4) circle (0.1cm);
\fill (6,-6) circle (0.1cm);

\fill (2,2) circle (0.1cm);
\fill (4,2) circle (0.1cm);
\fill (6,2) circle (0.1cm);

\fill (8,0) circle (0.1cm);
\fill (8,-2) circle (0.1cm);
\fill (8,-4) circle (0.1cm);

\node at (0,5.2) {$d$};
\node at (8,5.2) {$c$};
\node at (0,-9.2) {$a$};
\node at (8,-9.2) {$b$};

\node at (-3.2,2) {$d$};
\node at (-3.2,-6) {$a$};

\node at (-3.2+14.5,2) {$c$};
\node at (-3.2+14.5,-6) {$b$};

\node at (-1.25,-5) {$\mathcal{P}^{(q)}$};
\node at (-1.25+10.5,-5) {$\mathcal{P}^{(q)}$};

\node at (1,-7.25) {$\mathcal{P}^{(p)}$};
\node at (1,-7.25+10.5) {$\mathcal{P}^{(p)}$};

\end{tikzpicture}
\end{center}
Again, we have that the corner heights uniquely fix the state in the image of the projector and so the value of the fused weight. For the $\mathrm{RSOS}(p,q)$ models, adjacent spins or heights are subject to the constraints
\begin{equation}
-m \le a_i - a_j \le m,
\qquad
m < a_i + a_j < 2L - m + 2,
\end{equation}
where $m$ is equal to $p$ for a horizontal pair and $q$ for a vertical pair. Further, $p$ and $q$ are integers subject to the important restriction
\begin{align}\label{emskfnfnfnnfndmdlslsmememensns}
{\rm max}(p,q)<L\,.
\end{align}
Note that $a_i$ and $a_j$ still need to be connected by a path of increments of $\pm 1$, meaning that the differences and sums $a_i\pm a_j$ are quantized in units of $\pm 2$. In terms of a formula, the Boltzmann weight reads
\begin{equation}\label{fmskemrnsjsns}
\begin{aligned}
\WWpq{u}{a}{b}{c}{d}{p}{q}=&\left(\prod^{q-2}_{k=0}(s^p_k(u))^{-1}\right)\sum_{\{\alpha_2,\dots \alpha_{q}\},\, \{\beta_2,\dots \beta_{q}\}}[\mathcal{P}^{(q)}]^{a,\dots,d}_{a,\alpha_2,\dots \alpha_{q}, d}\\&\prod^q_{k=1}\,\WWpq{u+(k-1)\lambda}{\alpha_k}{\beta_k}{\beta_{k+1}}{\alpha_{k+1}}{p}{1}[\mathcal{P}^{(q)}]^{b,\beta_2,\dots \beta_{q},c}_{b,\dots, c}
\end{aligned}
\end{equation}
where $\alpha_1=a$, $\alpha_{q+1}=d$, $\beta_1=b$ and $\beta_{q+1}=c$ . Since the image of $\mathcal{P}^{(q)}$ on a fixed pair of end heights is one-dimensional, the upper index $a,\dots,d$ denotes any one representative path from $a$ to $d$. In the following, we restrict ourselves to the image of the projector. That is, for each corner height, we implicitly choose the corresponding eigenvector in the image of the projector. Alternatively, to allow for an arbitrary choice of representation, we could modify the formula by dividing by an appropriate function of the overlap of the chosen representative with the image of the projector, provided this overlap is nonzero. If the overlap vanishes, we define the corresponding expression to be zero.
Further, we defined
\begin{equation}
s^m_k(u)
=
\prod_{j=0}^{m-1}
\frac{\sin\!\left(u+(k-j)\lambda\right)}
{\sin\lambda}.
\end{equation}
and 
\begin{align}
\WWpq{u}{a}{b}{c}{d}{p}{1}&=\sum_{\alpha_2,\, \dots,\, \alpha_p,\beta_2,\, \dots,\, \beta_p}[\mathcal{P}^{(p)}]^{d,\dots, c }_{d,\beta_2,\dots ,\beta_{p}, c}\nonumber\\
&\quad{}\times\prod^p_{k=1}\WW{u+(k-p)\lambda}{\alpha_k}{\alpha_{k+1}}{\beta_{k+1}}{\beta_{k}}[\mathcal{P}^{(p)}]^{a,\alpha_2,\dots ,\alpha_{p}, b}_{a,\dots, b }
\end{align}
where $\alpha_1=a$, $\alpha_{p+1}=b$, $\beta_1=d$ and $\beta_{p+1}=c$. The normalisation factor has been chosen for reasons which will become clear in the next section.  
Also, one can check that the division by the function $s$ is not introducing any poles, as we have a compensating zero in the numerator: the zeros of \(s^p_k(u)\) sit at \(u=(j-k)\lambda\), where the projector sandwich forces the numerator to degenerate.  The projector at an arbitrary level $n$ is given by the triangle:
\begin{equation}\label{emsjtnfmdndndnsms}
\begin{tikzpicture}
\node[left] at (-4,0.5) {$\bra{b_1,\dots,b_{n+1}} \mathcal{P}^{(n)}\ket{a_1,\dots a_{n+1}}=\frac{\delta_{a_1,b_1}\delta_{a_{n+1},b_{n+1}}}{
\displaystyle\prod_{1\le i<j\le n}[j-i+1]
}\times$ };

\pgfmathsetmacro{\dis}{1/sqrt(2)}

\rotF{0}{0}{}{$a_{n+1}$}{}{}{\scriptsize ${-(n\!-\!1)\lambda}$}
\rotF{-\dis}{\dis}{}{}{}{}{\scriptsize ${-(n-2)\!\lambda}$}
\rotF{-\dis}{-\dis}{}{}{}{}{\scriptsize ${-(n-2)\!\lambda}$}

\rotF{-2*\dis}{2*\dis}{}{}{}{}{}
\rotF{-2*\dis}{0}{}{}{}{}{}
\rotF{-2*\dis}{-2*\dis}{}{}{}{}{}

\rotF{-4*\dis}{4*\dis}{}{}{$b_2$}{$a_1$}{$-\lambda$}
\rotF{-4*\dis}{2*\dis}{}{}{}{$a_1$}{$-\lambda$}
\rotF{-4*\dis}{0}{}{}{}{$a_1$}{$-\lambda$}
\rotF{-4*\dis}{-2*\dis}{}{}{}{$a_1$}{$-\lambda$}
\rotF{-4*\dis}{-4*\dis}{$a_2$}{}{}{$a_1$}{$-\lambda$}

\rotF{-3*\dis}{+3*\dis}{}{}{}{}{}
\rotF{-3*\dis}{-3*\dis}{}{}{}{}{}

\node[below] at (\dis,-0.2) {$a_{n}$};
\node[above] at (\dis,1.2) {$b_{n}$};

\node[below] at (0,-1.) {$a_{n-1}$};
\node[above] at (0,2.) {$b_{n-1}$};

\node[above] at (-6.5,-4.75-1) {$=$};
\foreach \i in {1,...,6} {
  \draw[dashed] ({-5.5+\i-1},{-5.25-1}) -- ({-5.5+\i-1},{-3.75-1});

  \ifnum\i<3
    \node[below] at ({-5.5+\i-1},{-5.25-1}) {$a_{\i}$};
    \node[above] at ({-5.5+\i-1},{-3.75-1}) {$b_{\i}$};
  \else
    \ifnum\i=5
      \node[below] at ({-5.5+\i-1},{-5.25-1}) {$a_{n}$};
      \node[above] at ({-5.5+\i-1},{-3.75-1}) {$b_{n}$};
    \else
      \ifnum\i=6
        \node[below] at ({-5.5+\i-1},{-5.25-1}) {$a_{n+1}$};
        \node[above] at ({-5.5+\i-1},{-3.75-1}) {$b_{n+1}$};
      \fi
    \fi
  \fi
}

\draw[draw=black, fill=white]
  (-6,-5-1) -- (0,-4.5-1) -- (-6,-4-1) -- cycle;
\node at (-5.25,-5.5) {$\mathcal{P}^{(n)}$};
\end{tikzpicture}
\end{equation}

The fused weights obey the following Yang--Baxter equation: 
\begin{equation}\label{fndjdjnjdfnhslrkr}
\begin{aligned}
\sum_{g}&\WWpq{u-v}{a}{b}{g}{f}{q}{\ell}\WWpq{v}
{g}{d}{e}{f}{p}{q}\WWpq{u}{b}{c}{d}{g}{p}{\ell}\\&\qquad\qquad=\sum_{g}\WWpq{u}{a}{g}{e}{f}{p}{\ell}\WWpq{v}{b}{c}{g}{a}{p}{q}\WWpq{u-v}{g}{c}{d}{e}{q}{\ell}\,.
\end{aligned}
\end{equation}
Now let us first justify the form of the $(p,q)$ fused Boltzmann weight and the form of the projector. The structure of the Boltzmann weight is the natural extension of the two-face fusion: starting from the bottom left face, one increases the spectral parameter to the right (horizontal fusion) and to the top (vertical fusion). Recall from the two-face fusion that one of the most important relations is the triangular condition. It followed from the Yang--Baxter equation: the projector applied to a product of Boltzmann weights can be pushed through them, and applying the complementary projector to one side of the resulting equality then yields triangularity. This justifies the form of the projector. It is the natural extension of the two-face-projector. We have (and analogous for the vertical ones)
\begin{center}
\begin{tikzpicture}[scale=0.7, transform shape]
\draw[dashed] (0,-9)--(0,5);
\draw[dashed] (2,-9)--(2,5);
\draw[dashed] (4,-9)--(4,5);
\draw[dashed] (6,-9)--(6,5);
\draw[dashed] (8,-9)--(8,5);

\node[right] at (-2,-2) {$0\,\,=\,\,$};
\FScal{0}{0}{2}{}{}{}{}{$u$}
\tikzDotsH{3}{1}
\tikzDotsV{1}{-1}
\FScal{4}{0}{2}{}{}{}{}{ \small $u+(q-2)\lambda$}
\FScal{6}{0}{2}{}{}{}{}{ \small $u+(q-1)\lambda$}
\tikzDotsH{3}{-3}
\tikzDotsH{3}{-5}
\FScal{0}{-4}{2}{}{}{}{}{\small $u-(p-2)\lambda$}
\FScal{0}{-6}{2}{}{}{}{}{ \small $u-(p-1)\lambda$}
\tikzDotsV{5}{-1}
\tikzDotsd{3}{-1}
\tikzDotsV{7}{-1}
\FScal{4}{-4}{2}{}{}{}{}{$u$}
\FScal{4}{-6}{2}{}{}{}{}{$u-\crp$}
\FScal{6}{-4}{2}{}{}{}{}{$u+\crp$}
\FScal{6}{-6}{2}{}{}{}{}{$u$}

\filldraw[fill=white, draw=black, thick]
  (0,2.2) -- (8,3.2) -- (0,4.2) -- cycle;

\filldraw[fill=white, draw=black, thick]
  (0,-8.2) -- (8,-7.2) -- (0,-6.2) -- cycle;

\draw[-] (0,0)--(0,-2);
\draw[-] (2,0)--(2,-2);

\draw[-] (2,2)--(4,2);
\draw[-] (2,0)--(4,0);
\draw[-] (2,-2)--(4,-2);
\draw[-] (2,-4)--(4,-4);
\draw[-] (2,-6)--(4,-6);

\draw[-] (4,0)--(4,-2);
\draw[-] (6,0)--(6,-2);
\draw[-] (8,0)--(8,-2);

\fill (0,0) circle (0.1cm);
\fill (0,-2) circle (0.1cm);
\fill (0,-4) circle (0.1cm);

\fill (2,0) circle (0.1cm);
\fill (2,-2) circle (0.1cm);
\fill (2,-4) circle (0.1cm);
\fill (2,-6) circle (0.1cm);

\fill (4,0) circle (0.1cm);
\fill (4,-2) circle (0.1cm);
\fill (4,-4) circle (0.1cm);
\fill (4,-6) circle (0.1cm);

\fill (6,0) circle (0.1cm);
\fill (6,-2) circle (0.1cm);
\fill (6,-4) circle (0.1cm);
\fill (6,-6) circle (0.1cm);

\fill (2,2) circle (0.1cm);
\fill (4,2) circle (0.1cm);
\fill (6,2) circle (0.1cm);

\fill (8,0) circle (0.1cm);
\fill (8,-2) circle (0.1cm);
\fill (8,-4) circle (0.1cm);

\node at (0,5.2) {$d$};
\node at (8,5.2) {$c$};
\node at (0,-9.2) {$a$};
\node at (8,-9.2) {$b$};

\node at (1,-7.25) {$\mathcal{P}^{(p)}_{\perp}$};
\node at (1,-7.25+10.5) {$\mathcal{P}^{(p)}$};

\end{tikzpicture}
\end{center}

\begin{exercise}
Prove the above graphically.
\end{exercise}
\ifshowsolution\begin{solution}
Start with the ``square'' only and apply the projector from above. Then use the elementary Yang-Baxter equation iteratively to push the whole projector through. Apply the complementary projector from below. 
\end{solution}\else\fi

Having the triangularity condition at hand, the proof of \eqref{fndjdjnjdfnhslrkr} is exactly the same as for the two-face fusion. Note that the faces of the two face fusion in the last section are related to our general formula by a shift in the spectral parameter and the normalisation factor $s$. 

What is left to show is that the stated quantity is indeed a projector and that the corner heights uniquely fix the output. These are both non-trivial statements. 
The first statement is due to Jones and Wenzl \cite{Jones:1983kv,Wenzl1987,Wenzl:1988hecke}. For a pedagogical account of
the projector and its properties see~\cite{Kauffman:1994book}. It is central in the representation theory (for faces see  for example \cite{Morin-Duchesne:2014jya}) of the Temperley-Lieb algebra, the projector is called the Jones-Wenzl projector. 

\subsubsection{The Jones-Wenzl Projector ...}
The defining relation of the Jones-Wenzl projector is given by the following recursion relation
\begin{align}
\mathcal{P}^{(n+1)}=\mathcal{P}^{(n)}-\mathcal{L}^{(n-1)}\,,\qquad \qquad \mathcal{L}^{(n-1)}=\frac{[n]}{[n+1]}\mathcal{P}^{(n)}e_n\mathcal{P}^{(n)}\qquad \qquad \mathcal{P}^{(1)}=\mathbbm{1}\,.
\end{align}
The recursion is well defined only while $[n+1]\neq0$, that is $n+1\le L$, so $\mathcal{P}^{(n)}$ exists for $n\le L$ and the construction first breaks down at $n=r$, where $[r]=0$. The strict bound \eqref{emskfnfnfnnfndmdlslsmememensns} has a different origin: at $m=L$ the constraints stated above force $a+b=r$ together with $a-b\equiv L \bmod 2$, which are incompatible, so $\mathcal{P}^{(L)}$ annihilates the entire path space and the model is empty. We will now first prove that the object defined by the above recursion relation is indeed a projector just based on the relations of the Temperley-Lieb algebra. Secondly, having established that $\mathcal{P}^{(n)}$ is a projector, we will show that it matches our construction \eqref{emsjtnfmdndndnsms}. 
\subsubsection{... is indeed a projector}
We will show: 
\begin{align}
e_m\mathcal{P}^{(k)}&=\mathcal{P}^{(k)}e_m=0\qquad\qquad  \, 1\le m\le k-1\\
\mathcal{P}^{(m)}\mathcal{P}^{(k)}&=\mathcal{P}^{(k)}\mathcal{P}^{(m)}=\mathcal{P}^{(k)}\qquad 1\le m\le k
\end{align}
The first of these is often called the swallowing relation, and we refer to it by that name below. Note that the second one is the projector property for $ m=k$. These two relations can be proven by simultaneous induction in $k$. The statements for $k=1$ are trivial as $\mathcal{P}^{(1)}=\mathbbm{1}$.  Let us then assume that the statements hold for $k$ and show them for $k+1$. 
We have by the recursion relation:
\begin{align}
e_{m}\mathcal{P}^{(k+1)}=e_{m}\mathcal{P}^{(k)}-\frac{[k]}{[k+1]}e_{m}\mathcal{P}^{(k)}e_k\mathcal{P}^{(k)}
\end{align}
Now we have by induction hypothesis that both terms on the right vanish if $m<k$, so we are done except for the case $m=k$. For this, we have by using the recursion relation twice:
\begin{align*}
e_{k}\mathcal{P}^{(k+1)}=&e_{k}\mathcal{P}^{(k)}-\frac{[k]}{[k+1]}e_{k}\mathcal{P}^{(k)}e_k\mathcal{P}^{(k)}\\
=&e_{k}\mathcal{P}^{(k)}-\frac{[k]}{[k+1]}e_{k}\big(\mathcal{P}^{(k-1)}-\frac{[k-1]}{[k]}\mathcal{P}^{(k-1)}e_{k-1}\mathcal{P}^{(k-1)}\big)e_k\mathcal{P}^{(k)}\\
=&e_{k}\mathcal{P}^{(k)}-\frac{[k]}{[k+1]}e_{k}\mathcal{P}^{(k-1)}e_k\mathcal{P}^{(k)}+\frac{[k-1]}{[k+1]}e_{k}\mathcal{P}^{(k-1)}e_{k-1}\mathcal{P}^{(k-1)}e_k\mathcal{P}^{(k)}\\
=&e_{k}\mathcal{P}^{(k)}-\frac{[k]}{[k+1]}e_{k}e_k\mathcal{P}^{(k-1)}\mathcal{P}^{(k)}+\frac{[k-1]}{[k+1]} \mathcal{P}^{(k-1)}e_{k}e_{k-1}e_k\mathcal{P}^{(k-1)}\mathcal{P}^{(k)}
\end{align*}
In the last step, we used that $\mathcal{P}^{(k-1)}$ and $e_k$ commute as they both act as the identity on their shared height $k-1$. Now, by the Temperley-Lieb algebra and the induction hypothesis of the swallowing relation, we get 
\begin{align*}
e_{k}\mathcal{P}^{(k+1)}=&e_{k}\mathcal{P}^{(k)}-\frac{[k][2]}{[k+1]}e_{k}\mathcal{P}^{(k)}+\frac{[k-1]}{[k+1]} \mathcal{P}^{(k-1)}e_{k}\mathcal{P}^{(k)}\\
=&e_{k}\mathcal{P}^{(k)}-\frac{[k][2]}{[k+1]}e_{k}\mathcal{P}^{(k)}+\frac{[k-1]}{[k+1]} e_{k}\mathcal{P}^{(k)}\\
=&\left(1-\frac{[k][2]}{[k+1]}+\frac{[k-1]}{[k+1]} \right)e_{k}\mathcal{P}^{(k)}\\
=&0
\end{align*}
where the last step follows from the property of the bracket $[\dots ]$, namely \eqref{PF}. Analogously for the other ordering.

For the other statement, take $m\le k+1$ and perform an additional induction in $m$; the statement is clear for $m=1$ and so assume now it holds for $m-1$:
\begin{align*}
\mathcal{P}^{(m)}\mathcal{P}^{(k+1)}=&\mathcal{P}^{(m-1)}\mathcal{P}^{(k+1)}-\frac{[m-1]}{[m]}\mathcal{P}^{(m-1)}e_{m-1}\mathcal{P}^{(m-1)}\mathcal{P}^{(k+1)}\\
=&\mathcal{P}^{(k+1)}-\frac{[m-1]}{[m]}\mathcal{P}^{(m-1)}e_{m-1}\mathcal{P}^{(k+1)}\\
=&\mathcal{P}^{(k+1)}
\end{align*}
So we are done. 

An immediate consequence of the above properties is that the terms in the recursion relation are orthogonal  
\begin{align}\label{memsnsknfeeeeeee}
\mathcal{P}^{(q+1)}\mathcal{L}^{(q-1)}=\mathcal{L}^{(q-1)}\mathcal{P}^{(q+1)}=0
\end{align}
This is due to the properties of the Jones-Wenzl projectors:
\begin{align*}
\mathcal{P}^{(q+1)}\mathcal{L}^{(q-1)}=\frac{[q]}{[q+1]}\mathcal{P}^{(q+1)}\mathcal{P}^{(q)}e_{q}\mathcal{P}^{(q)}=\frac{[q]}{[q+1]}\mathcal{P}^{(q+1)}e_{q}\mathcal{P}^{(q)}=0
\end{align*}
and analogously for the other one.
\subsubsection{... is symmetric and has the pyramid structure}
Using the idempotency of the Jones-Wenzl projector,
$
\left(\mathcal{P}^{(n)}\right)^2=\mathcal{P}^{(n)},
$
its recursive definition can be rewritten in a form that directly matches the pyramid construction:
\begin{align*}
\mathcal{P}^{(n+1)}=\mathcal{P}^{(n)}-\frac{[n]}{[n+1]}\mathcal{P}^{(n)}e_n\mathcal{P}^{(n)}=\mathcal{P}^{(n)}\left(\mathbbm{1}-\frac{[n]}{[n+1]}e_n\right)\mathcal{P}^{(n)}=\mathcal{P}^{(n)}\frac{\mathcal{X}_n(-n\lambda)}{[n+1]}\mathcal{P}^{(n)}.
\end{align*}
It is then straightforward to verify graphically that this recursion reproduces the pyramid construction:
The key observation is that $\mathcal{P}^{(n-1)}$ is obtained from $\mathcal{P}^{(n)}$ by deleting either the upper or lower diagonal row of faces. Using the idempotency relation
\[
\left(\mathcal{P}^{(n-1)}\right)^2=\mathcal{P}^{(n-1)},
\]
the overlapping projectors can be merged, yielding the pyramid form precisely. Also note that we have that $\mathcal{X}_n(u)=\mathcal{X}^T_n(u)$ is invariant under transposition, so by induction and the above formula, also the Jones-Wenzl projector is symmetric. Note that the statement that $\mathcal{X}_n(u)=\mathcal{X}^T_n(u)$ is gauge dependent and works for our gauge factor $g_a=(-1)^\frac{a}{2}$ by taking into account the adjacency condition.

\subsubsection{... has a one-dimensional image fixed by the corner weights}
Finally, let us prove that the corner heights fix the action of the projector uniquely. Let us formalize this statement. Consider the vector space of elementary paths starting with $a$ and ending with $b$, not to be confused with the space $\mathscr{H}_N$ of closed paths introduced earlier:
\begin{align}
\mathscr{H}_m(a,b)=\text{span}\left\{\ket{a_1,\dots ,a_{m+1}}\,\quad |\, \quad a_i-a_{i+1}=\pm 1\,,\quad a_1=a\,,\quad a_{m+1}=b\right\}
\end{align}
For $a-b=m$ mod $2$ we will show that
\begin{align}\label{labedmdmmdmdmd}
F_{m}(a,b):=\text{dim}(\mathcal{P}^{(m)}\mathscr{H}_m(a,b))=\begin{cases}
1\,\qquad 0\le \frac{a-b+m}{2}\le m\quad \&\quad  m<a+b<2L-m+2\\
0\,\qquad \text{otherwise}
\end{cases}
\end{align}
This provides us with the new adjacency condition; otherwise, the Boltzmann weight is zero by the action of the projector. Moreover, out of all possible elementary paths (note that by the sum of the outer edges we are indeed generating all elementary paths), the projector picks exactly \emph{one} linear combination only depending on the corner heights, and so fixing the value of the whole Boltzmann weight.

To do so, we have to work out what the operator $\mathcal{L}^{(q-1)}$ is doing. To investigate this, we need to define mappings to add or remove heights:
\begin{align}
U_q:\qquad \mathscr{H}_{q-1}&\quad \mapsto\quad \mathscr{H}_{q+1}\qquad \qquad
U_q\ket{a_0,\dots,a_{q-1}}= \sum_{x}\sqrt{\frac{S_x}{S_{a_{q-1}}}}\frac{g_{a_{q-1}}}{g_x}\ket{a_0,\dots,a_{q-1},x,a_{q-1}} \\
D_q:\qquad \mathscr{H}_{q+1}&\quad \mapsto\quad \mathscr{H}_{q-1}\qquad \qquad D_q\ket{a_0,\dots,a_{q-1},x,a_{q-1}}= \sqrt{\frac{S_x}{S_{a_{q-1}}}}\frac{g_x}{g_{a_{q-1}}}\ket{a_0,\dots,a_{q-1}} 
\end{align}
Note that by combining these mappings, and thanks to the choice of prefactors, we can express the Temperley-Lieb generator and the identity as the combination where we used \eqref{PF}: 
\begin{align}
e_q=U_q\,D_q\,,\qquad \qquad
[2]\mathbbm{1}= D_q U_q
\end{align}
If we also define the map
\begin{align}
\iota_q=\sqrt{\frac{[q]}{[q+1]}}\mathcal{P}^{(q)}\,U_q\,\mathcal{P}^{(q-1)}\,,\qquad \qquad
\pi_q=\sqrt{\frac{[q]}{[q+1]}}\mathcal{P}^{(q-1)}\,D_q\,\mathcal{P}^{(q)}
\end{align}
We can express
\begin{align}\label{emsjnenfhhhhhhhhsls}
\mathcal{L}^{(q-1)}=&\frac{[q]}{[q+1]}\mathcal{P}^{(q)}e_q\mathcal{P}^{(q)}=\frac{[q]}{[q+1]}\mathcal{P}^{(q)}U_q D_q\mathcal{P}^{(q)}=\frac{[q]}{[q+1]}\mathcal{P}^{(q)}\mathcal{P}^{(q-1)}U_q D_q\mathcal{P}^{(q)}\notag\\=&\frac{[q]}{[q+1]}\mathcal{P}^{(q)}U_q \mathcal{P}^{(q-1)} D_q\mathcal{P}^{(q)}
=\frac{[q]}{[q+1]}\mathcal{P}^{(q)}U_q \left(\mathcal{P}^{(q-1)}\right)^2 D_q\mathcal{P}^{(q)}=\iota_q \pi_q
\end{align}
and 
\begin{align}
\pi_q \, \iota_q\,=&\frac{[q]}{[q+1]}\, \mathcal{P}^{(q-1)}D_q \mathcal{P}^{(q)}U_q\mathcal{P}^{(q-1)}\notag\\
=&\frac{[q]}{[q+1]}\, \mathcal{P}^{(q-1)}D_q \mathcal{P}^{(q-1)}U_q\mathcal{P}^{(q-1)}-\frac{[q]}{[q+1]}\, \mathcal{P}^{(q-1)}D_q \frac{[q-1]}{[q]} \mathcal{P}^{(q-1)}e_{q-1}\mathcal{P}^{(q-1)}U_q\mathcal{P}^{(q-1)}\notag\\
=&\frac{[q]}{[q+1]}\, \mathcal{P}^{(q-1)}D_q U_q\mathcal{P}^{(q-1)}-\frac{[q-1]}{[q+1]}\, \mathcal{P}^{(q-1)}D_q e_{q-1}U_q\mathcal{P}^{(q-1)}\notag\\
=&\frac{[q][2]}{[q+1]}\,\mathcal{P}^{(q-1)}-\frac{[q-1]}{[q+1]}\, \mathcal{P}^{(q-1)}D_q  e_{q-1}U_q\mathcal{P}^{(q-1)}\notag\\
=&\frac{[q][2]-[q-1]}{[q+1]}\,\mathcal{P}^{(q-1)}\notag\\
=&\mathcal{P}^{(q-1)}
\end{align}
where we used the fact that $D_q e_{q-1}U_q=\mathbbm{1}$. Now, since
\begin{align}
\mathcal{L}^{(q-1)}=\iota_q\pi_q,
\qquad
\pi_q\iota_q=\mathcal{P}^{(q-1)},
\end{align}
the restriction
\begin{align}
\iota_q:
\operatorname{Im}\mathcal{P}^{(q-1)}
\longrightarrow
\operatorname{Im}\iota_q
\end{align}
is surjective by definition. It is also injective, since for every
$\ket{\psi}\in\operatorname{Im}\mathcal{P}^{(q-1)}$ we have
\begin{align}
\pi_q\iota_q\ket{\psi}
=
\mathcal{P}^{(q-1)}\ket{\psi}
=
\ket{\psi}.
\end{align}
Thus $\pi_q$ is a left inverse of $\iota_q$ on
$\operatorname{Im}\mathcal{P}^{(q-1)}$, and therefore
\begin{align}
\operatorname{Im}\iota_q
\cong
\operatorname{Im}\mathcal{P}^{(q-1)}.
\end{align}
Moreover,
\begin{align}
\operatorname{Im}\mathcal{L}^{(q-1)}
=
\operatorname{Im}(\iota_q\pi_q)
\subseteq
\operatorname{Im}\iota_q.
\end{align}
Conversely, for every
$\ket{\psi}\in\operatorname{Im}\mathcal{P}^{(q-1)}$,
\begin{align}
\mathcal{L}^{(q-1)}\iota_q\ket{\psi}
&=
\iota_q\pi_q\iota_q\ket{\psi}
=
\iota_q\mathcal{P}^{(q-1)}\ket{\psi}
=
\iota_q\ket{\psi}.
\end{align}
Hence
\begin{align}
\operatorname{Im}\iota_q
\subseteq
\operatorname{Im}\mathcal{L}^{(q-1)},
\end{align}
and therefore
\begin{align}
\operatorname{Im}\mathcal{L}^{(q-1)}
=
\operatorname{Im}\iota_q
\cong
\operatorname{Im}\mathcal{P}^{(q-1)}.\label{emsjnrnrnrnrnrnrn}
\end{align}
Now let us consider the recursion relation 
\begin{align}
\mathcal{P}^{(m+1)}=\mathcal{P}^{(m)}-\mathcal{L}^{(m-1)}
\end{align}
This induces a recursion relation for $F$ if we consider the above action on $\mathscr{H}_{m+1}(a,c)$. The LHS directly translate to $F_{m+1}(a,c)$. The dimension of the image of $\mathcal{P}^{(m)}$ on $\mathscr{H}_{m+1}(a,c)$ can be expressed as the sum over all possible $F_m(a,b)$ if $b$ is adjacent to $c$, the final height $c$ being a spectator on which $\mathcal{P}^{(m)}$ does not act. Let us employ the above demonstrated fact \eqref{emsjnrnrnrnrnrnrn} that $\mathcal{L}^{(m-1)}$ can be interpreted as the embedding of $\mathcal{P}^{(m-1)}$ into the paths space with $m+2$ heights, and so this term contributes simply $F_{m-1}(a,c)$. Hence, we have
\begin{align}
F_{m+1}(a,c)=\sum_{b\sim c} F_{m}(a,b)-F_{m-1}(a,c)
\end{align}
or in matrix form 
\begin{align}
F_{m+1}=F_{m}A-F_{m-1}
\end{align}
where we recall that $A$ is the adjacency matrix. For the initial cases:  $m=0$ corresponds to no faces at all, so the space is one-dimensional if start and end heights coincide, giving $F_0(a,b)=\delta_{a,b}$. In the case of $m=1$ we have that $\mathcal{P}^{(1)}=\mathbbm{1}$ and so
\begin{align*}
F_1(a,b)=&\text{dim}(\mathcal{P}^{(1)}\mathscr{H}_1(a,b))=\text{dim}(\mathscr{H}_1(a,b))
=A_{a,b}
\end{align*}
So in total 
\begin{align}
F_0(a,b)=\delta_{a,b}\,,\qquad \quad F_{1}(a,b)=A_{a,b}\,.
\end{align}
With these initial conditions, the recursion relation may be solved, yielding \eqref{labedmdmmdmdmd}

To solve the recursion, the key thing to note is that this recursion relation is the same as that of the Chebyshev polynomials $\mathcal{U}_i$ of the second kind
\begin{align}
\mathcal{U}_0(x)=1\,,\qquad \mathcal{U}_1(x)=2x\,,\qquad \mathcal{U}_{m+1}(x)=2x\, \mathcal{U}_{m}(x)-\mathcal{U}_{m-1}(x)
\end{align}
If we set $x=\frac{A}{2}$ we get 
\begin{align}
\mathcal{U}_0\Big(\frac{A}{2}\Big)=\mathbbm{1}\,, \qquad \mathcal{U}_{1}\Big(\frac{A}{2}\Big)=A\,,\qquad
\mathcal{U}_{m+1}\Big(\frac{A}{2}\Big)
=\mathcal{U}_{m}\Big(\frac{A}{2}\Big)\,A-\mathcal{U}_{m-1}\Big(\frac{A}{2}\Big)
\end{align}
where we used that $\mathcal{U}_m(\frac{A}{2})$ and $A$ commute. This is due to the fact that the initial seeds of the recursion relation are the identity and $A$ itself. The recursion relation is just subtracting things or multiplying with $A$. Hence all $\mathcal{U}_m(\frac{A}{2})$ commute with $A$. Now we just diagonalise the adjacency matrix 
\begin{align}
A\phi_k=2\cos\big(\zeta_k \big)\phi_k\,, \qquad \phi_{k}(a)=\sqrt{\frac{2}{r}}\sin\big(a\zeta_k\big)\qquad \zeta_k=\frac{\pi k}{r}
\end{align}
we therefore get 
\begin{align}
\mathcal{U}_m\Big(\frac{A}{2}\Big)\phi_k=\mathcal{U}_m(\cos(\zeta_k)) \phi_k
\end{align}
Now use the known identity for the Chebyshev polynomials 
\begin{align}
\mathcal{U}_m(\cos(\zeta))=\frac{\sin((m+1)\zeta)}{\sin(\zeta)}
\end{align}
So we now just rewrite $F_m(a,b)$ or equivalently $\mathcal{U}_m\Big(\frac{A}{2}\Big)$ in the spectral decomposition to get
\begin{align}
F_m(a,b)=\frac{2}{r}\sum^{L}_{k=1}\frac{\sin((m+1)\zeta_k)}{\sin(\zeta_k)} \sin(a\zeta_k)\sin(b\zeta_k)
\end{align}
This sum can now be evaluated by using the following identity, called the Verlinde formula 
\begin{align}
\frac{\sin(a\zeta)\sin((m+1)\zeta)}{\sin(\zeta)}=\sum^{\text{min}(a-1,m)}_{j=0}\sin((a+m-2j)\zeta)
\end{align}
This gives us 
\begin{align}
F_m(a,b)=&\sum^{\text{min}(a-1,m)}_{j=0}\frac{2}{r}\sum^L_{k=1}\sin((a+m-2j)\zeta_k)\sin(b\zeta_k)
\end{align}
Now note that the latter sum is just an orthogonality condition. Recall that $a$ and $b$ can take only the values in $1,\dots, L$. Further, we have that $p$, $q$ and so $m$ can only take values up to $L-1$. Hence, the argument $a+m-2j$ in the first $\sin$ can reach to the value of $2L-1$, so it extends beyond the standard range  $1\,,\dots\,, L$; this additional range can be mapped back by using $\sin(x+\pi)=-\sin(x)$, yielding:
\begin{align}
\frac{2}{r}\sum^L_{k=1}\sin((a+m-2j)\zeta_k)\sin(b\zeta_k)=\begin{cases}
\delta_{a+m-2j,b} \qquad &1\le a+m-2j\le L\\
0 \qquad &a+m-2j= r\\
-\delta_{2r-a-m+2j,b} \qquad &L+2 \le a+m-2j\le  2L\\
\end{cases}
\end{align}
Therefore, the term in the $j$-sum contributes exactly once a $\mathbf{+1}$ if its label
\[
n=a+m-2j
\]
falls in $1,\dots,\, L$, and cancels if it lies beyond the ceiling and reflects onto an already counted interior label. The surviving values are precisely those with
\[
b=a+m-2j \quad \Longleftrightarrow \quad a-b=2j-m
\]
for some integer $j$ such that the reflected image does not cancel it. The range of $j$ can be reformulated as the logical conditions
\begin{align}
  0\le j\quad \&\quad j\le m\quad \&\quad j\le a-1 
\end{align}
Hence, we get from the first two $j$-constraints the following condition on $a,b$:  
\[
|a-b|\le m,\qquad a-b\equiv m \pmod{2},
\]
From the third one we get
\[
m+2\le a+b
\]
Lastly, we need to incorporate the fact that the contribution is not cancelled by the reflected one. 
We have a reflected contribution if 
\begin{align}
2r-b=a+m-2j
\end{align}
and $0\le j$. So we can never get a contribution if we require
\begin{align}
2r-b>a+m\quad \Longrightarrow a+b<2L+2-m
\end{align}
Because $a+b\equiv m \pmod{2}$ and collecting all the inequalities, the final answer is indeed \eqref{labedmdmmdmdmd}. This completes our discussion of the Jones--Wenzl projector. We continue now to construct the fusion hierarchies. 
\subsection{Fusion Hierarchies\label{sec:functional}}
\subsubsection{The T-system\label{The T-System}}
Let us now define the transfer matrix for the fused RSOS$(p,q)$ model. We take the matrix element of the transfer matrix to be
\begin{align}
\bra{\mathbf{a}}\mathbbm{T}^{(p,q)}_k(u)\ket{\mathbf{b}}=\prod^{N}_{j=1}\WWpq{u+k\lambda}{b_{j}}{b_{j+1}}{a_{j+1}}{a_j}{p}{q}
\end{align}
so that the subscript denotes a shift of the spectral parameter, $\mathbbm{T}^{(p,q)}_k(u)=\mathbbm{T}^{(p,q)}_0(u+k\lambda)$. The generalized Yang-Baxter equation \eqref{fndjdjnjdfnhslrkr} implies the following commutativity relation between elements of the \emph{different} models:
\begin{equation}
\mathbbm{T}^{(p,q)}_{k_1}(u)\,\mathbbm{T}^{(p,q')}_{k_2}(v)
=
\mathbbm{T}^{(p,q')}_{k_2}(v)\,\mathbbm{T}^{(p,q)}_{k_1}(u),
\end{equation}
Thus, if $p$ is held fixed, we obtain a hierarchy of commuting families of transfer
matrices.  We call the models associated with the transfer matrix from the weights \eqref{fmskemrnsjsns} RSOS$(p,q)$ models. 

Bazhanov and Reshetikhin showed that the fusion hierarchy satisfies a closed set of functional equations \cite{Bazhanov:1987zu}. In the literature, the set of these functional equations is also called the T-system:
\begin{align}
\mathbbm{T}_{0}^{(p,1)}\,\mathbbm{T}_{1}^{(p,1)}
&=
f_{-1}^{\,p}\,f_{1}^{\,p}\mathbbm{1}
+
f^p_0\,\mathbbm{T}_{0}^{(p,2)},\label{fdjfdnjfndjfndjfn}
\\
\mathbbm{T}_{0}^{(p,q)}\,\mathbbm{T}_{q}^{(p,1)}
&=
f_{q}^{\,p}\,\mathbbm{T}_{0}^{(p,q-1)}
+
f_{q-1}^{\,p}\,\mathbbm{T}_{0}^{(p,q+1)},
\qquad q\ge1,\label{flaofnfesmghgmsjsrb}
\end{align}
where
\begin{equation}\label{eslngkeneslfnem}
f_q^{\,p} = \left(s_q^{\,p}\right)^N.
\end{equation}
Equation \eqref{fdjfdnjfndjfndjfn} is the case $q=1$ of \eqref{flaofnfesmghgmsjsrb} once we define
\begin{align}\label{emedjdmnjdnnf}
\mathbbm{T}^{(p,-1)}_0=0\,,\qquad \qquad \mathbbm{T}_{0}^{(p,0)} = f_{-1}^{\,p}\,\mathbbm{1}.
\end{align}
Note here that the above equation still contains the \emph{free} parameter $u$. The fact that $u$ is free can be employed to shift $u$ by $k\lambda$ and then absorb the $k\lambda$ into the subscript again, yielding
\begin{align}
\mathbbm{T}_{k}^{(p,q)}\,\mathbbm{T}_{k+q}^{(p,1)}
&=
f_{k+q}^{\,p}\,\mathbbm{T}_{k}^{(p,q-1)}
+
f_{q+k-1}^{\,p}\,\mathbbm{T}_{k}^{(p,q+1)}, \qquad \mathbbm{T}_{k}^{(p,0)} = f_{k-1}^{\,p}\,\mathbbm{1}.
\end{align}
To derive the functional equation consider the LHS $\mathbbm{T}^{(p,q)}_0\mathbbm{T}^{(p,1)}_q$. We can see this merged transfer matrix with the following local weight, which can be sketched graphically 
\begin{equation}\label{emskenfmfmf}
\begin{tikzpicture}
\node at (-1,-1.6) {$W^{(p,q;1)}=\sum_{g_1,g_2}\WWpq{u}{a_1}{a_2}{g_2}{g_1}{p}{q}\WWpq{u+q\lambda}{g_1}{g_2}{b_1}{b_2}{p}{1}=$};
\def\x{6}
\begin{scope}[scale=0.6, transform shape]
  \foreach \i in {1,...,7} {
    \draw[dashed]
      ({\x+5.25+1},{-5.5+\i-1}) --
      ({\x+3.75+1},{-5.5+\i-1});
  }
  \draw[draw=black, fill=white]
    ({5+1+\x},-6) --
    ({4.5+1+\x},0) --
    ({4+1+\x},-6) -- cycle;

  \node at (5.5+\x,-5.25) {$\mathcal{P}^{(q)}$};
\end{scope}
\def\x{3}
\begin{scope}[scale=0.6, transform shape]
  \foreach \i in {1,...,7} {
    \draw[dashed]
      ({\x+5.25+1},{-5.5+\i-1}) --
      ({\x+3.75+1},{-5.5+\i-1});

    \draw
      ({\x+5.25+1},{-5.5+\i-1}) --
      ({\x+6.75+1},{-5.5+\i-1});
  }
  \draw[draw=black, fill=white]
    ({5+1+\x},-6) --
    ({4.5+1+\x},0) --
    ({4+1+\x},-6) -- cycle;

  \node at (5.5+\x,-5.25) {$\mathcal{P}^{(q)}$};
\end{scope}
\draw (5.6,0.3)--(5.6,-3.3);
\draw (6.4,0.3)--(6.4,-3.3);
\draw (5.6,0.3)--(6.4,0.3);
\draw (5.6,-3.3)--(6.4,-3.3);
\end{tikzpicture}
\end{equation}
The sketch demonstrated that the projector acting from the left and right of the weight in the merged transfer matrix $\mathbbm{T}^{(p,q)}_0\mathbbm{T}^{(p,1)}_q$ is 
\begin{align}
\mathcal{P}^{(q)}\otimes \mathbbm{1}
\end{align}
where $\mathcal{P}^{(q)}$ acts on the first $q+1$ vertical height and the identity acts on th single $(q+2)$-th vertical height. Now we can use the reshuffled Jones-Wenzl projector recursion relation to say that 
\begin{align}
\mathcal{P}^{(q)}\otimes \mathbbm{1}
=&\mathcal{P}^{(q+1)}+\mathcal{L}^{(q-1)}
\end{align}
Now one notices that if we use this identity for both projectors in \eqref{emskenfmfmf} we get terms like
\begin{equation}
\begin{aligned}
W^{(p,q;1)}=&\mathcal{P}^{(q+1)}B^{(p,q;1)}\mathcal{P}^{(q+1)}+\mathcal{P}^{(q+1)}B^{(p,q;1)}\mathcal{L}^{(q-1)}\\&+\mathcal{L}^{(q-1)}B^{(p,q;1)}\mathcal{P}^{(q+1)}+\mathcal{L}^{(q-1)}B^{(p,q;1)}\mathcal{L}^{(q-1)}
\end{aligned}
\end{equation}
where we defined $B^{(p,q;1)}$ to be the weight $W^{(p,q;1)}$ without any of the projectors on the left and right attached.
Notice now that, except for a missing factor of $(s^p_{q-1}(u))^{-1}$ the first term is exactly the Boltzmann weight $W^{(p,q+1)}(u)$
since the multiplied weight $W^{(p,1)}(u+q\lambda)$ with a fine-tuned spectral parameter shift is exactly the missing factor to fuse from $q$ to $q+1$. In addition, the raw weight $B^{(p,q;1)}$ is also sandwiched between the correct projectors. 

Now also recall that in the derivation of the triangularity properties, we used the fact that the projector $\mathcal{P}^{(q+1)}$ can be pushed through the Boltzmann weight by iterative application of the elementary Yang-Baxter equation. Hence we get
\begin{equation}
\begin{aligned}
W^{(p,q;1)}=&s^p_{q-1}(u)W^{(p,q+1)}+B^{(p,q;1)}\mathcal{P}^{(q+1)}\mathcal{L}^{(q-1)}\\&+\mathcal{L}^{(q-1)}\mathcal{P}^{(q+1)}B^{(p,q;1)}+\mathcal{L}^{(q-1)}B^{(p,q;1)}\mathcal{L}^{(q-1)}
\end{aligned}
\end{equation}
Now the middle terms vanish due to the properties \eqref{memsnsknfeeeeeee}. So we are left to deal with the last term
\begin{align}
\mathcal{L}^{(q-1)}B^{(p,q;1)}\mathcal{L}^{(q-1)}=\frac{[q]^2}{[q+1]^2}\mathcal{P}^{(q)}e_{q}\mathcal{P}^{(q)}B^{(p,q;1)}\mathcal{P}^{(q)}e_{q}\mathcal{P}^{(q)}
\end{align}
Note that we have here a sandwich between two Temperley-Lieb generators and recall that the non-vanishing action of the Temperley-Lieb generators requires
\begin{align}
e_{q}\sim \delta_{a_{q-1},a_{q+1}}
\end{align}
Hence, the weights of the $q+1$ level are the same as the ones of the $q-1$ level. The first $q-1$ layers form, however, exactly the Boltzmann weight necessary for $W^{(p,q-1)}$. This is the hand-waving argument why this term is giving us the lower fused weight $W^{(p,q-1)}$.  Let us do a better job and employ the identity \eqref{emsjnenfhhhhhhhhsls}
to get for horizontally stacked weights:
\begin{align*}
&\dots \mathcal{L}^{(q-1)}B^{(p,q;1)}\mathcal{L}^{(q-1)}\mathcal{L}^{(q-1)}B^{(p,q;1)}\mathcal{L}^{(q-1)}\dots\\
&=\dots\iota_q \pi_qB^{(p,q;1)}\iota_q \pi_q\iota_q \pi_qB^{(p,q;1)}\iota_q \pi_q\dots\\
&=\dots \mathcal{P}^{(q-1)} (\pi_qB^{(p,q;1)}\iota_q) \mathcal{P}^{(q-1)} (\pi_q B^{(p,q;1)}\iota_q) \mathcal{P}^{(q-1)}\dots
\end{align*}
Notice that we managed to get the correct projector, and we have that 
\begin{align}
(\pi_qB^{(p,q;1)}\iota_q)\,:\qquad \mathscr{H}_{q-1}\quad \mapsto\quad \mathscr{H}_{q-1} \,.
\end{align}
This operator acts on the same space as $W^{(p,q-1)}$. Now we will show that it is indeed proportional to it; for this, look at an arbitrary matrix element
\begin{align*}
\bra{b_0,\,\dots, b_{q-1}}&\pi_qB^{(p,q;1)}\iota_q\ket{a_0,\, \dots, a_{q-1}}\\=&\frac{[q]}{[q+1]}\bra{b_0,\,\dots, b_{q-1}}\mathcal{P}^{(q-1)}D_q \mathcal{P}^{(q)}B^{(p,q;1)}\mathcal{P}^{(q)}U_q \mathcal{P}^{(q-1)}\ket{a_0,\, \dots, a_{q-1}}\\
=&\frac{[q]}{[q+1]}\bra{b_0,\,\dots, b_{q-1}}\mathcal{P}^{(q-1)}D_q \mathcal{P}^{(q)}B^{(p,q;1)}U_q \mathcal{P}^{(q-1)}\ket{a_0,\, \dots, a_{q-1}}\\
\end{align*}
where we used the fact that we can push $\mathcal{P}^{(q)}$ through $B^{(p,q;1)}$ and then absorb it by idempotency. Now,  by definition $U_q$ creates only vectors in which $a_{q+1}=a_{q-1}$. Hence, we get for the first two top weights the following
\begin{equation*}
\begin{tikzpicture}
\FScal{0}{0}{2}{}{}{$a_{q-1}$}{$x$}{$u+q\lambda$}
\FScal{0}{-2}{2}{$y$}{$a_{q-1}$}{}{}{$u+(q-1)\lambda$}
\fill (0,0) circle (0.1cm);
\fill (2,0) circle (0.1cm);
\draw[dashed] (2,-2)--(2,-3);
\draw[dashed] (0,-2)--(0,-3);
\draw[dashed] (0,-2)--(-1,-2);
\draw[dashed] (0,0)--(-1,0);
\draw[dashed] (0,2)--(-1,2);
\end{tikzpicture}
\end{equation*}
This fraction, including the weighted (by $U_q$) sum over the right dot, is given by
\begin{align*}
&\sum_{c_2} \sqrt{\frac{[c_2]}{[a_{q-1}]}}\frac{g_{a_{q-1}}}{g_{c_2}}\WW{u+q\lambda}{c_1}{c_2}{a_{q-1}}{x}\,\WW{u+(q-1)\lambda}{y}{a_{q-1}}{c_{2}}{c_1}\\=&\sum_{c_2}\frac{g_{a_{q-1}}}{g_{c_2}}\sqrt{\frac{[c_2]}{[a_{q-1}]}}\frac{g_{c_1}g_x}{g_{c_2}g_{a_{q-1}}}\sqrt{\frac{[c_1][a_{q-1}]}{[c_2][x]}}\\
&\qquad{}\times\WW{-u-(q-1)\lambda}{c_2}{a_{q-1}}{x}{c_1}\,\WW{u+(q-1)\lambda}{y}{a_{q-1}}{c_{2}}{c_1}\\
=&-\sum_{c_2}\frac{g_x}{g_{c_1}}\sqrt{\frac{[c_1]}{[x]}} \WW{-u-(q-1)\lambda}{c_2}{a_{q-1}}{x}{c_1}\,\WW{u+(q-1)\lambda}{y}{a_{q-1}}{c_{2}}{c_1}\\
=&-\rho(u+(q-1)\lambda)\rho(-u-(q-1)\lambda)\sqrt{\frac{[c_1]}{[x]}}\delta_{x,y}\frac{g_x}{g_{c_1}}
\end{align*}
where we used crossing symmetry in the first step, the adjacency condition to modify the gauge factors in the second, and unitarity in the third. We see that, again, the next two weights $x,y$ need to be identical, and the remaining square root factor is exactly the one needed to interpret the matrix element as the action of $U_q$ on the next intermediate column $p-1$. Hence, the process iterates through the whole of the two top rows, leaving us with just the weight $B^{(p,q-1)}$, an additional scalar factor, and the application of $U_q$ afterward:
\begin{align}
(-1)^{p}\prod^p_{j=1} \rho(u+(q-j)\crp)\rho(-u-(q-j)\crp) (s^p_{q-2})^{-1}U_q B^{(p,q-1)}=s^p_qU_q B^{(p,q-1)}
\end{align}
Hence, we get 
\begin{align*}
\bra{b_0,\,\dots, b_{q-1}}&\pi_qB^{(p,q;1)}\iota_q\ket{a_0,\, \dots, a_{q-1}}\\
=&\frac{[q]s^p_q}{[q+1]}\bra{b_0,\,\dots, b_{q-1}}\mathcal{P}^{(q-1)}D_q \mathcal{P}^{(q)} U_q B^{(p,q-1)}\mathcal{P}^{(q-1)}\ket{a_0,\, \dots, a_{q-1}}\\
=&\frac{[q]s^p_q}{[q+1]}\bra{b_0,\,\dots, b_{q-1}}\mathcal{P}^{(q-1)}D_q \mathcal{P}^{(q)} U_q \mathcal{P}^{(q-1)} B^{(p,q-1)}\mathcal{P}^{(q-1)}\ket{a_0,\, \dots, a_{q-1}}\\
=&s^p_q\bra{b_0,\,\dots, b_{q-1}}\pi_q\iota_q B^{(p,q-1)}\mathcal{P}^{(q-1)}\ket{a_0,\, \dots, a_{q-1}}\\
=&s^p_q\bra{b_0,\,\dots, b_{q-1}}\mathcal{P}^{(q-1)}B^{(p,q-1)}\mathcal{P}^{(q-1)}\ket{a_0,\, \dots, a_{q-1}}\\
=&s^p_q\bra{b_0,\,\dots, b_{q-1}}W^{(p,q-1)}\ket{a_0,\, \dots, a_{q-1}}\
\end{align*}
where we used $\left(\mathcal{P}^{(q-1)}\right)^2=\mathcal{P}^{(q-1)}$, that we can push it through $B^{(p,q-1)}$, and our previous result on $\pi_q\iota_q$. We thus indeed have that the product of weights can locally be decomposed as
\begin{equation}
\begin{aligned}
 W^{(p,q;1)}=& s^p_{q-1}(u)\, W^{(p,q+1)} + s^p_q\, W^{(p,q-1)}
\end{aligned}
\end{equation}
where we stress that this equation is to be understood in the above context of the embedding maps, meaning that the first and second terms do not mix; rather, each multiplies with copies of itself when the LHS is stacked horizontally. Having established this local decomposition, the fusion relation for the transfer matrices \eqref{flaofnfesmghgmsjsrb}, consisting of $N$ horizontally multiplied weights, follows immediately by raising the prefactors to the $N^{\rm th}$ power.

We have already seen in the context of the Jones-Wenzl Projector that $\text{max}(p,q)\le L-1$. The same truncation can be seen from a second point of view, as a symmetry that maps the transfer matrices of the hierarchy onto one another.. Namely, the $\mathrm{RSOS}(p,q)$ transfer matrices satisfy the symmetry
\begin{equation}\label{emkdnkfmfnsksmrnrrr}
\begin{aligned}
\mathbbm{T}_0^{(p,q)}
=
\mathbbm{V}\,\mathbbm{T}_{q+1}^{(p,r-2-q)},
\qquad
q=1,2,\ldots,r-3,\qquad
\mathbbm{T}^{(p,r-2)}_0=f^{p}_{r-2}(u)\,\mathbbm{V}\,,
\qquad
\mathbbm{T}^{(p,r-1)}_0=0,
\end{aligned}
\end{equation}
where $\mathbbm{V}$ is the height-reflection operator defined by
\begin{equation}
\bra{\mathbf{a}}\mathbbm{V} \ket{\mathbf{b}}
=
\prod_{j=1}^{N}\delta(a_j,r-b_j),
\qquad \qquad
[\mathbbm{T}^{(p,q)}(u),\mathbbm{V}]=0.
\end{equation}
This truncation is not visible in the fusion construction itself; it follows from the
explicit closed-form fused weights~\cite{Date:1988sos2}, which in the
critical form used below are given in~\cite{Bazhanov:1987zu}; see also~\cite{Klumper:1992vt}.
\subsubsection{The Y-system}

It will be very convenient to rewrite the fusion hierarchies \eqref{flaofnfesmghgmsjsrb} into another form, called the thermodynamic form or the so-called Y-system \cite{Zamolodchikov:1991et,Klumper:1992vt}, in which we can perform the analysis when $N\to \infty$, at present $N$ enters \eqref{eslngkeneslfnem} explicitly as the exponent of $s^p_q$ which is rather inconvenient. To do so, we first show that the fusion hierarchies are equivalent to 
\begin{equation}\label{wekfrslsjdsn}
\mathbbm{T}_{0}^{(p,q)}\mathbbm{T}_{1}^{(p,q)}
= f_{-1}^{\,p}f_{q}^{\,p}\mathbbm{1}+
\mathbbm{T}_{0}^{(p,q+1)}
\mathbbm{T}_{1}^{(p,q-1)}
\end{equation}
We prove this by induction. For $q=1$ this statement is clear, as this is just \eqref{fdjfdnjfndjfndjfn}. Now let us assume that the statement holds for $q$ and prove that it also holds for $q+1$. 
We start by considering the following equality, which follows from the commutativity of the transfer matrices:
\begin{equation}
\mathbbm{T}_{0}^{(p,q)}
\left(
\mathbbm{T}_{1}^{(p,q-1)}
\mathbbm{T}_{q}^{(p,1)}
\right)
=
\left(
\mathbbm{T}_{0}^{(p,q)}
\mathbbm{T}_{q}^{(p,1)}
\right)
\mathbbm{T}_{1}^{(p,q-1)},
\end{equation}
Applying the fusion hierarchy \eqref{flaofnfesmghgmsjsrb} to the terms in parentheses yields
\begin{equation}
\mathbbm{T}_{0}^{(p,q)}
\left(
f_{q}^{\,p}\,
\mathbbm{T}_{1}^{(p,q-2)}
+
f_{q-1}^{\,p}\,
\mathbbm{T}_{1}^{(p,q)}
\right)
=
\left(
f_{q}^{\,p}\,
\mathbbm{T}_{0}^{(p,q-1)}
+
f_{q-1}^{\,p}\,
\mathbbm{T}_{0}^{(p,q+1)}
\right)
\mathbbm{T}_{1}^{(p,q-1)}.
\end{equation}
Expanding both sides, rearranging terms, and applying the induction hypothesis
gives
\begin{equation}
\begin{aligned}
f_{q-1}^{\,p}\,
\mathbbm{T}_{0}^{(p,q)}
\mathbbm{T}_{1}^{(p,q)}
&=
f_{q}^{\,p}\,
\mathbbm{T}_{0}^{(p,q-1)}
\mathbbm{T}_{1}^{(p,q-1)}
+
f_{q-1}^{\,p}\,
\mathbbm{T}_{0}^{(p,q+1)}
\mathbbm{T}_{1}^{(p,q-1)}-f_{q}^{\,p}\mathbbm{T}_{0}^{(p,q)}
\mathbbm{T}_{1}^{(p,q-2)}\\
&=
f_{q-1}^{\,p}
\left(
f_{-1}^{\,p}f_{q}^{\,p}\mathbbm{1}
+
\mathbbm{T}_{0}^{(p,q+1)}
\mathbbm{T}_{1}^{(p,q-1)}
\right).
\end{aligned}
\end{equation}
Cancelling the common factor of $f_{q-1}^{\,p}$ then yields the desired functional
equation \eqref{wekfrslsjdsn}. Now we are ready to define the Y-system by introducing a normalized operator
\begin{equation}\label{emsjnrdlrkrnd}
\mathbbm{t}^{(p,q)}_0
=
\frac{\mathbbm{T}^{(p,q-1)}_1\,\mathbbm{T}^{(p,q+1)}_0}
{f_{-1}^{\,p}\,f_q^{\,p}},
\qquad 1\le q \le r-3,
\end{equation}
Then the functional relations may be recast as
\begin{equation}\label{emsjrnrpsmrnrj}
\mathbbm{t}^{(p,q)}_0\,\mathbbm{t}^{(p,q)}_1
=
\bigl(\mathbbm{1}+\mathbbm{t}^{(p,q-1)}_1\bigr)\bigl(\mathbbm{1}+\mathbbm{t}^{(p,q+1)}_0\bigr)\,, \qquad \qquad \mathbbm{t}^{(p,0)}_0=\mathbbm{t}^{(p,r-2)}_0=0\,.
\end{equation}
The closing conditions follow from those for $\mathbbm{T}^{(p,q)}_0$ given in \eqref{emedjdmnjdnnf} and \eqref{emkdnkfmfnsksmrnrrr}. Further, the action of the symmetry $\mathbbm{V}$ operator gives
\begin{align}\label{smefjensmskwrntn}
\mathbbm{t}^{(p,q)}_{0}=(-1)^{pN}\, \mathbbm{t}^{(p,r-2-q)}_{q+1}
\end{align}
We have in addition 
\begin{align}
\mathbbm{t}^{(p,q)}_{0}=\mathbbm{t}^{(r-2-p,q)}_{r-1-p}
\end{align}
which expresses the corresponding symmetry in the first fusion label; it is proved in the same way, using the analogue of \eqref{emkdnkfmfnsksmrnrrr} for $p$.
\begin{exercise}
 Show formula \eqref{emsjrnrpsmrnrj}.
\end{exercise}
\ifshowsolution\begin{solution}
We start simply from $\mathbbm{t}^{(p,q)}_0\,\mathbbm{t}^{(p,q)}_1$ and plug in the definition \eqref{emsjnrdlrkrnd}, use the commutativity of the fused transfer matrices and then use the fusion hierarchy and then finally using definition \eqref{emsjnrdlrkrnd} again:
\begin{align*}
\mathbbm{t}^{(p,q)}_0\,\mathbbm{t}^{(p,q)}_1&=\frac{\mathbbm{T}^{(p,q-1)}_1\,\mathbbm{T}^{(p,q+1)}_0\mathbbm{T}^{(p,q-1)}_2\,\mathbbm{T}^{(p,q+1)}_1}
{f_{-1}^{\,p}\,f_q^{\,p}f_{0}^{\,p}\,f_{q+1}^{\,p}}\\
&=\frac{\mathbbm{T}^{(p,q-1)}_1\,\mathbbm{T}^{(p,q-1)}_2\,\mathbbm{T}^{(p,q+1)}_0\,\mathbbm{T}^{(p,q+1)}_1}
{f_{-1}^{\,p}\,f_q^{\,p}f_{0}^{\,p}\,f_{q+1}^{\,p}}\\
&=\frac{(f^p_{0}f^p_{q}\,\mathbbm{1}+\mathbbm{T}_{1}^{(p,q)}
\mathbbm{T}_{2}^{(p,q-2)})}{f_{0}^{\,p}\,f_{q}^{\,p}}\frac{(f^p_{-1}f^p_{q+1}\,\mathbbm{1}+\mathbbm{T}_{0}^{(p,q+2)}
\mathbbm{T}_{1}^{(p,q)})}
{f_{-1}^{\,p}\,f_{q+1}^{\,p}}\\
&=\bigl(\mathbbm{1}+\mathbbm{t}^{(p,q-1)}_1\bigr)\bigl(\mathbbm{1}+\mathbbm{t}^{p,q+1}_0\bigr)\,.
\end{align*}
\end{solution}\else\fi
\begin{exercise}
 Show formula \eqref{smefjensmskwrntn}.
\end{exercise}
\ifshowsolution\begin{solution}
We simply insert $\mathbbm{V}^2$ in the definition of $\mathbbm{t}^{(p,q)}_{0}$:
\begin{align*}
\mathbbm{t}^{(p,q)}_{0}=&\frac{\mathbbm{T}^{(p,q-1)}_1\mathbbm{T}^{(p,q+1)}_0}{f^p_{-1}f^p_q}\\
=&\frac{\mathbbm{T}^{(p,q-1)}_1\mathbbm{V}^2\mathbbm{T}^{(p,q+1)}_0}{f^p_{-1}f^p_q}\\
=&\frac{\mathbbm{V}\mathbbm{T}^{(p,q-1)}_1\mathbbm{V}\mathbbm{T}^{(p,q+1)}_0}{f^p_{-1}f^p_q}\\
=&\frac{\mathbbm{T}^{(p,r-1-q)}_{q+1}\mathbbm{T}^{(p,r-3-q)}_{q+2}}{f^p_{-1}f^p_q}\\
=&\frac{\mathbbm{T}^{(p,r-3-q)}_{q+2}\mathbbm{T}^{(p,r-1-q)}_{q+1}}{f^p_{-1}f^p_q}\\
=&\mathbbm{t}^{(p,r-2-q)}_{q+1}\frac{f^p_{-1+q+1}f^p_{r-2-q+q+1}}{f^p_{-1}f^p_q}\\
=&(-1)^{Np}\mathbbm{t}^{(p,r-2-q)}_{q+1}\,,
\end{align*}
where in the last step we used the fact that $f^p_{r-1}=(-1)^{Np}f^p_{-1}$ by $\sin(u+\pi)=-\sin(u)$\,.
\end{solution}\else\fi

Before turning to the functional relations, it is useful to record the two exact symmetries in the spectral parameter that the fused transfer matrices inherit from
the elementary weight. We have the periodicities and crossing symmetries,
\begin{align}
\mathbbm{T}^{(p,q)}(u)=&\mathbbm{T}^{(p,q)}(u+\pi)\,,\qquad \qquad \qquad\qquad\quad\mathbbm{t}^{(p,q)}(u)=\mathbbm{t}^{(p,q)}(u+\pi)\,\,,\\
\mathbbm{T}^{(p,q)}(u)=&\big[\mathbbm{T}^{(p,q)}(-\bar{u}+(p-q+1)\lambda)\big]^{\dagger},\qquad
\mathbbm{t}^{(p,q)}(u)=\big[\mathbbm{t}^{(p,q)}(-\bar{u}+(p-q)\lambda)\big]^{\dagger}\,.
\end{align}
Both are elementary in origin. Every elementary Boltzmann
weight is a trigonometric polynomial in $u$ built from $\sin u$ and
$\sin(\lambda-u)$, each of which is antiperiodic under $u\mapsto u+\pi$; the signs
cancel out in $\mathbbm{T}^{(p,q)}$ and $\mathbbm{t}^{(p,q)}$, leaving the strict
$\pi$-periodicity above. The second relation reflects the crossing symmetry of a
single face, $u\mapsto\lambda-u$. The
normalisation $\prod_{k}(s^p_k(u))^{-1}$ in \eqref{fmskemrnsjsns} was chosen exactly
so that no residual scalar factor survives here. These identity then also mirror on the level of the eigenvalues:
\begin{align}
T^{(p,q),k}(u)=\overline{T^{(p,q),k}\big(-\bar{u}+(p-q+1)\lambda\big)}\,,\qquad
t^{(p,q),k}(u)=\overline{t^{(p,q),k}\big(-\bar{u}+(p-q)\lambda\big)}\,.\label{eq:crossing-eigen}
\end{align}
\subsection{The scaling limit of the RSOS\texorpdfstring{$(p,p)$}{(p,p)} model \label{emmmmmsjjjjjjnnnn} \label{sec:scaling}}
In the last section, we have established the hierarchies -- the T- and Y-systems -- for the operators $\mathbbm{T}^{(p,q)}$ and  $\mathbbm{t}^{(p,q)}$. As the $\mathbbm{T}^{(p,q)}$ and $\mathbbm{T}^{(p,q')}$ commute for fixed $p$, the same functional relation also hold for the eigenvalues $t^{(p,q)}$ of $\mathbbm{t}^{(p,q)}$ and $T^{(p,q)}$ of $\mathbbm{T}^{(p,q)}$ by simply applying the equation to an arbitrary simultaneous eigenvector. Namely,
\begin{equation}
\begin{aligned}\label{fjeemensnns}
T_{0}^{(p,q)}T_{1}^{(p,q)}
=& f_{-1}^{\,p}f_{q}^{\,p}+
T_{0}^{(p,q+1)}
T_{1}^{(p,q-1)}\,, \qquad T^{(p,0)}_0=f^p_{-1}\,,\quad T^{(p,r-1)}_0=0\,,\quad T^{(p,r-2)}_0=\pm f^p_{r-2}\\
t^{(p,q)}_0\,t^{(p,q)}_1
=&
\bigl(1+t^{(p,q-1)}_1\bigr)\bigl(1+t^{(p,q+1)}_0\bigr)\,, \qquad t^{(p,0)}_0=t^{(p,r-2)}_0=0\,.
\end{aligned}
\end{equation}
Ultimately, we are interested in deriving an analytical expression for $\log(T^{(p,q),k}_{0})$ where $k$ labels the excitation, meaning $k=0$ is the largest eigenvalue, also referred to as the ground state, $k=1$ is the second largest one called the first excitation, and so forth. 
Let us briefly comment now on the general strategy to arrive at this expression. In the derivation of the functional equation, we never really used the fact that $0\le u\le\lambda$, nor assumed anything about the value of $u$. Hence, in general these equations should hold for $u\in \mathbb{C}$. By extending $u$ to take complex values, we are able to use the machinery of complex analysis to derive analytic expressions for $t^{(p,q),k}_0$ in terms of integrals by differentiating and integrating the equations and employing shifts in the integration contour. After doing so, we can again restrict to the physical strip $0\le u\le \lambda$. However, we need to be very careful, since as soon as we take $u\in \mathbb{C}$ the eigenvalues $T^{(p,q)}$, $t^{(p,q)}$ also become complex and then the logarithm of $t^{(p,q)}$ can develop branch cuts, singularities, and so forth. Hence, to start our analysis, it is of great importance to study the region of $u\in \mathbb{C}$ in which $T^{(p,q),k}$ and $t^{(p,q),k}$ are analytic and non-zero (the logarithm being singular at $0$). So we start by classifying these ``safe spaces'' and then perform our machinery of complex analysis in these. Here, because in \eqref{fjeemensnns} also the shifted functions $t^{(p,q)}_1$ appear and we want to transform the whole equation, we need to find a region where \emph{all} functions appearing in the equation are analytic and non-zero (ANZ). 

First, by considering the elementary weight 
\eqref{fndgjdlamsdkdnfjdfjmnsjdjs} we see that the functions appearing \begin{align}
\sin(\lambda-u)\,,\qquad \qquad \sin(u)
\end{align}
are indeed analytic functions of $u$. Therefore also the weight $W^{(p,1)}(u)$ are analytic function of $u$. Then also the $W^{(p,q)}(u)$ are analytic functions, as we have discussed earlier that the apparent pole in \eqref{fmskemrnsjsns} is actually removable. So we conclude that the entries of $\mathbbm{T}^{(p,q)}$ are entire functions. Employing the fact that the transfer matrix commutes with itself for different arguments, so that the eigenvectors $\ket{\Psi_k}$ do not depend on $u$, we can extract the eigenvalues by 
\begin{align}\label{fnejfjenfejfsll}
T^{(p,q),k}(u)=\frac{\braket{\Psi_k|\mathbbm{T}^{(p,q)}(u)|\Psi_k}}{\braket{\Psi_k|\Psi_k}}\,.
\end{align}
As matrix-vector multiplication is just summing the matrix elements (which are entire functions!), the eigenvalues must also be entire functions of $u$. Now let us also fix a specific ordering. Let us consider the real physical strip $0\le u\le\lambda$ and set $p=q$. Then we fix the eigenvector for the largest eigenvalue and label it by $\ket{\Psi_0}$, and then the next one by $\ket{\Psi_1}$ and so on. Now we define $T^{(p,p),k}$ to be the eigenvalue associated to the eigenvector $\ket{\Psi_k}$ for the whole $u\in \mathbb{C}$, so we are analytically continuing the eigenvalue to the whole complex plane by employing the formula \eqref{fnejfjenfejfsll}. As for fixed $p$, the transfer matrices with different $q'$ commute; we extend this ordering also to $p\neq q$.

In summary, we fix the ordering of the eigenvalues and associated eigenvectors in $k$ in the physical strip for $p=q$ and then employ the fact that the $\ket{\Psi_k}$ are independent of $u$ and \eqref{fnejfjenfejfsll} to extend them to the whole complex plane, where a priori there is no notion of order of eigenvalues. 

Functional equations, on their own, similar to integrable or differential equations, do not fix the function; we need additional data such as analyticity properties, asymptotic behavior, or boundary conditions to pin down the function uniquely. Unfortunately, these properties are not handed to us the way boundary conditions are for a differential equation. They have to be worked out explicitly, and doing so takes some effort. This will be done in the next three sections. Following \cite{Pearce:1991ty,Klumper:1991jsp,Klumper:1992vt}, we will derive integral expressions for the finite-size corrections, and then evaluate them explicitly.

\subsubsection{Analytic, non-zero and constant asymptotics}
\(T^{(p,q)}\) is analytic in \(u\), since the matrix elements of \(\mathbb T^{(p,q)}\) have no poles. However, the eigenvalues can be zero, still bad for the log. This is the next step to classify the zeros. We should not attempt to solve this problem in an analytical closed-form expression, as this is the same as solving the eigenvalue problem directly. The $T^{(p,q)}$ are essentially Fourier polynomials and so determined up to a constant uniquely by their zeros. 

However, we can make some progress partially by considering the functions $f$ in the fusion hierarchy. These will induce some zeros which are present for all states. 
For $p\le p'$ these are given by
\begin{align}\label{lableenef_1}
\{\lambda,\ldots,(p-q)\lambda\},
&\qquad 0 \le q \le p-1, \notag\\
\emptyset,
&\qquad p \le q \le p', \\
\{-q\lambda,\ldots,-(p'+1)\lambda\},
&\qquad p'+1 \le q \le r-2. \notag
\end{align}
where 
\begin{align}
j'=r-2-j
\end{align}
For $p>p'$ the first and third lines overlap for $p'+1\le q\le p-1$; since both follow independently (see the exercise), the forced zeros are then the union of the two sets.
\begin{exercise}
Derive \eqref{lableenef_1} from the fusion relation by induction from the seeds $q=0$ and $q=1$ and by symmetry arguments. For $q=1$ the statement can be inferred from numerics.  
\end{exercise}
\ifshowsolution\begin{solution} 
We have 
\begin{align}
\big[\tfrac{u}{\lambda}-k\big]=\frac{\sin(u-k\lambda)}{\sin\lambda}\,,\qquad\text{so that the fusion functions are}\qquad f^p_k=\Big(\prod_{j=-k}^{\,p-1-k}\big[\tfrac{u}{\lambda}-j\big]\Big)^{\!N}.
\end{align}
Consider the two lowest levels as the start of the induction. We have for $q=0$
\begin{align}
T^{(p,0)}_0=f^p_{-1}=\Big(\big[\tfrac{u}{\lambda}-1\big]\big[\tfrac{u}{\lambda}-2\big]\cdots\big[\tfrac{u}{\lambda}-p\big]\Big)^{\!N}.
\end{align}
In addition, for $q=1$ we find that the state-independent zeros of $T^{(p,1)}_0$ are given by $\big(\big[\tfrac{u}{\lambda}-1\big]\cdots\big[\tfrac{u}{\lambda}-(p-1)\big]\big)^{N}$, so we may write
\begin{align}
 T^{(p,1)}_0=\Big(\big[\tfrac{u}{\lambda}-1\big]\cdots\big[\tfrac{u}{\lambda}-(p-1)\big]\Big)^{\!N}\, \Phi^{(p,1)}_0\,,
\end{align}
where we denote by $\Phi^{(p,1)}_0$ the state dependent part. 
Having established these two seeds,  employ the functional relation to proceed with an induction. Assume that for a $q$ the state-independent zeros are induced by the functions
\begin{align}
 q-1&:\qquad \big[\tfrac{u}{\lambda}-1\big]\cdots\big[\tfrac{u}{\lambda}-(p-q+1)\big]\,,\\
 q&:\qquad \big[\tfrac{u}{\lambda}-1\big]\cdots\big[\tfrac{u}{\lambda}-(p-q)\big]\,,
\end{align}
each raised to the power $N$.
Then we consider the functional relation
\begin{align}
&T^{(p,q+1)}_0
= \frac{T^{(p,q)}_0\, T^{(p,q)}_1 - f^p_{-1} f^p_q}
        {T^{(p,q-1)}_1} \\
=& \frac{
\Phi^{(p,q)}_0 \Phi^{(p,q)}_1 \big(\big[\tfrac{u}{\lambda}-1\big]\!\cdot\!\cdot\!\cdot\!\big[\tfrac{u}{\lambda}-(p-q)\big]\,\big[\tfrac{u}{\lambda}\big]\!\cdot\!\cdot\!\cdot\!\big[\tfrac{u}{\lambda}-(p-q-1)\big]\big)^{N}}{\Phi^{(p,q-1)}_1 \big(\big[\tfrac{u}{\lambda}\big]\cdot\!\cdot\!\cdot\big[\tfrac{u}{\lambda}-(p-q)\big]\big)^{N}}\\
&-
\frac{\big(\big[\tfrac{u}{\lambda}-1\big]\!\cdot\!\cdot\!\cdot\!\big[\tfrac{u}{\lambda}-p\big]\,\big[\tfrac{u}{\lambda}+q\big]\!\cdot\!\cdot\!\cdot\!\big[\tfrac{u}{\lambda}-(p-1-q)\big]\big)^{N}}
{\Phi^{(p,q-1)}_1 \big(\big[\tfrac{u}{\lambda}\big]\cdot\!\cdot\!\cdot\big[\tfrac{u}{\lambda}-(p-q)\big]\big)^{N}}\\
=& \frac{
\Phi^{(p,q)}_0 \Phi^{(p,q)}_1 
-
\big(\big[\tfrac{u}{\lambda}+q\big]\cdots\big[\tfrac{u}{\lambda}+1\big]\,\big[\tfrac{u}{\lambda}-(p-q+1)\big]\cdots\big[\tfrac{u}{\lambda}-p\big]\big)^{N}
}
{\Phi^{(p,q-1)}_1 } \,\\&\times \Big(\big[\tfrac{u}{\lambda}-1\big]\cdots\big[\tfrac{u}{\lambda}-(p-q-1)\big]\Big)^{N}.
\end{align}
So we have for $T^{(p,q+1)}_0$ that the state-independent factors are given by
\begin{align}
 \Big(\big[\tfrac{u}{\lambda}-1\big]\cdots\big[\tfrac{u}{\lambda}-(p-q-1)\big]\Big)^{N}
\end{align} provided the remaining state-dependent numerator contributes no further state-independent zeros. The above
yield zeros at 
\begin{align}\label{fmskrnrjd}
\lambda,\, 2\lambda,\dots (p-q-1)\lambda\,, \qquad q\le p-1
\end{align}
each of order $N$.
So we are done with the induction, and the statement is true for $q\le p-1$, and we have no zeros forced by the induction for $q = p$. Note that the structure of the induction hypothesis terminates at $p=q$.  The claims from the induction therefore also stop here. This means two things. First, the induction fails for $q>p$, so we can no longer prove that there are no zeros. Second, there is equally no reason, forced by the fusion hierarchy, for zeros to be present. The zeros may nonetheless reappear, and we can infer this from using the symmetry \eqref{emkdnkfmfnsksmrnrrr}, which gives
\begin{align}
T^{(p,q)}_0=\pm T^{(p,r-2-q)}_{q+1}
\end{align}
Using this we simply have to replace $q$ by $r-2-q$ in \eqref{fmskrnrjd}   and shift all zeros by $-(q+1)\lambda$ such that we have
\begin{align}
\{-q\lambda,\dots,-(p'+1)\lambda\}, \qquad\qquad p'+1 \le q \le r-2 \qquad p'=r-2-p.
\end{align}
\end{solution}\else\fi

From the zeros of $T^{(p,q)}$ the zeros and poles of $t^{(p,q)}$ can be inferred. Using
\eqref{emsjnrdlrkrnd} together with the zeros \eqref{lableenef_1} of the transfer matrices and those
of the functions $f^{p}_{k}$, all of which are of order $N$, we obtain for $p<r/2-1$ (the case $p>p'$ follows from the symmetry $\mathbbm{t}^{(p,q)}_0=\mathbbm{t}^{(p',q)}_{r-1-p}$) the following five cases:
\[
\renewcommand{\arraystretch}{1.2}
\begin{array}{c l l l}
\hline
\text{Case} & \text{Range of }q & \text{Zeros} & \text{Poles} \\
\hline
\mathrm{(I)}
& 1\le q\le p-1
& \emptyset
& \{-q\crp,\dots,-\crp\}\cup\{(p-q+1)\crp,\dots,p\crp\}
\\[0.3em]

\mathrm{(II)}
& q=p
& \{0\}
& \{-p\crp,\dots,-\crp\}\cup\{\crp,\dots,p\crp\}
\\[0.3em]

\mathrm{(III)}
& p+1\le q\le p'-1
& \emptyset
& \{-q\crp,\dots,(p-q-1)\crp\}\cup\{\crp,\dots,p\crp\}
\\[0.3em]

\mathrm{(IV)}
& q=p'
& \{-(p'+1)\crp\}
& \{-p'\crp,\dots,(p-p'-1)\crp\}\cup\{\crp,\dots,p\crp\}
\\[0.3em]

\mathrm{(V)}
& p'+1\le q\le r-3
& \emptyset
& \{-p'\crp,\dots,(p-q-1)\crp\}\cup\{\crp,\dots,(r-q-2)\crp\}
\\
\hline
\end{array}
\]
where $p'=r-2-p$. In the self-dual case $p=p'$ the cases (II) and (IV) coincide and $t^{(p,p)}$ has the zeros $\{0,-(p+1)\lambda\}$ with the poles of case (II); only the zero at $u=0$ lies in the analyticity strip. 

All these zeros and poles are of order $N$ and, being inherited from the
parametrisation of the Boltzmann weights, are the same for every eigenvalue. Note that
$t^{(p,q)}$ possesses zeros only in the two cases $q=p$ and $q=p'$; in all other cases the zeros
of the numerator of \eqref{emsjnrdlrkrnd} are exactly compensated by zeros of the denominator, and only
the uncompensated zeros of $f^{p}_{-1}f^{p}_{q}$ survive, as poles.

\subsubsection{The Zero Pattern Hypothesis}
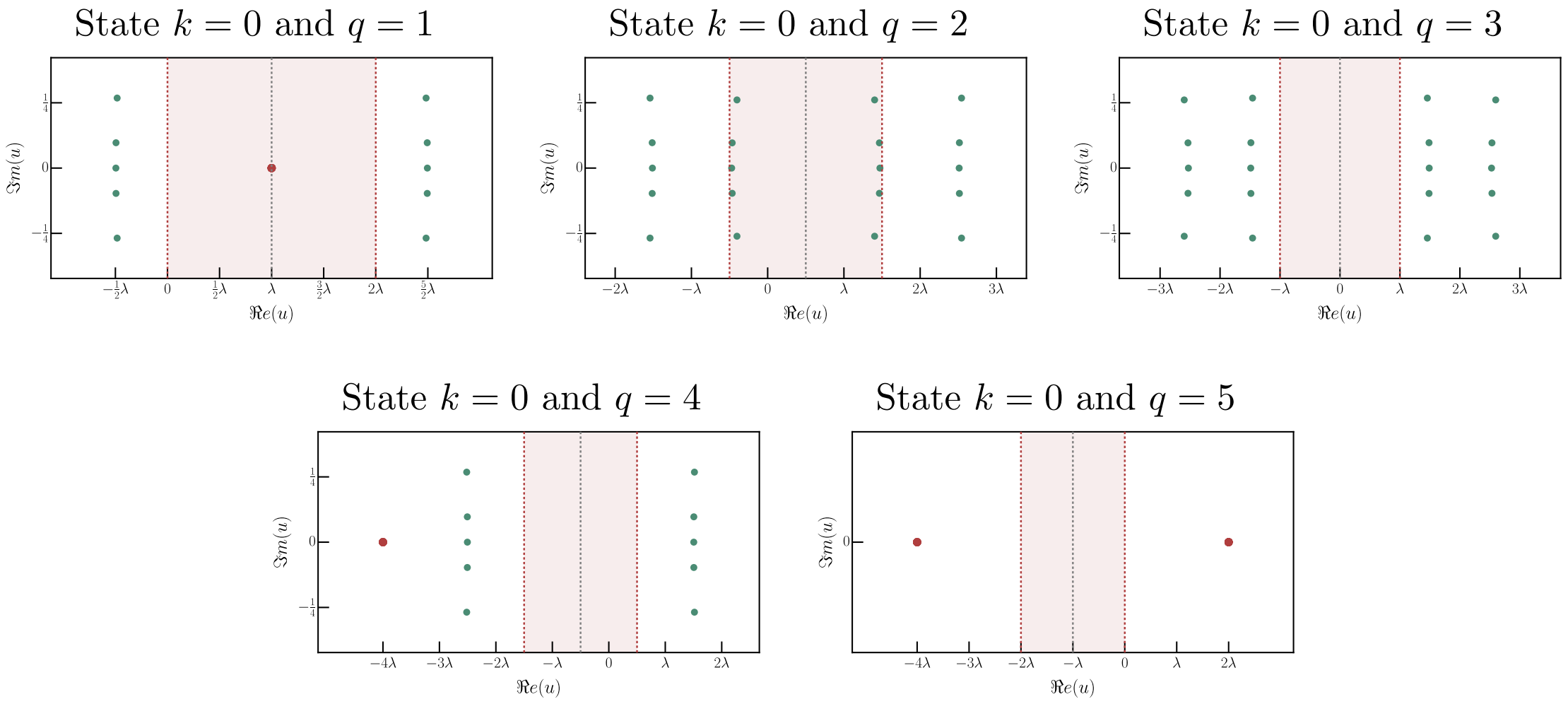
\begin{figure}[t]
\centering

\begin{tikzpicture}
    \node (q1) at (0,0) {
        \includegraphics[width=0.32\textwidth]{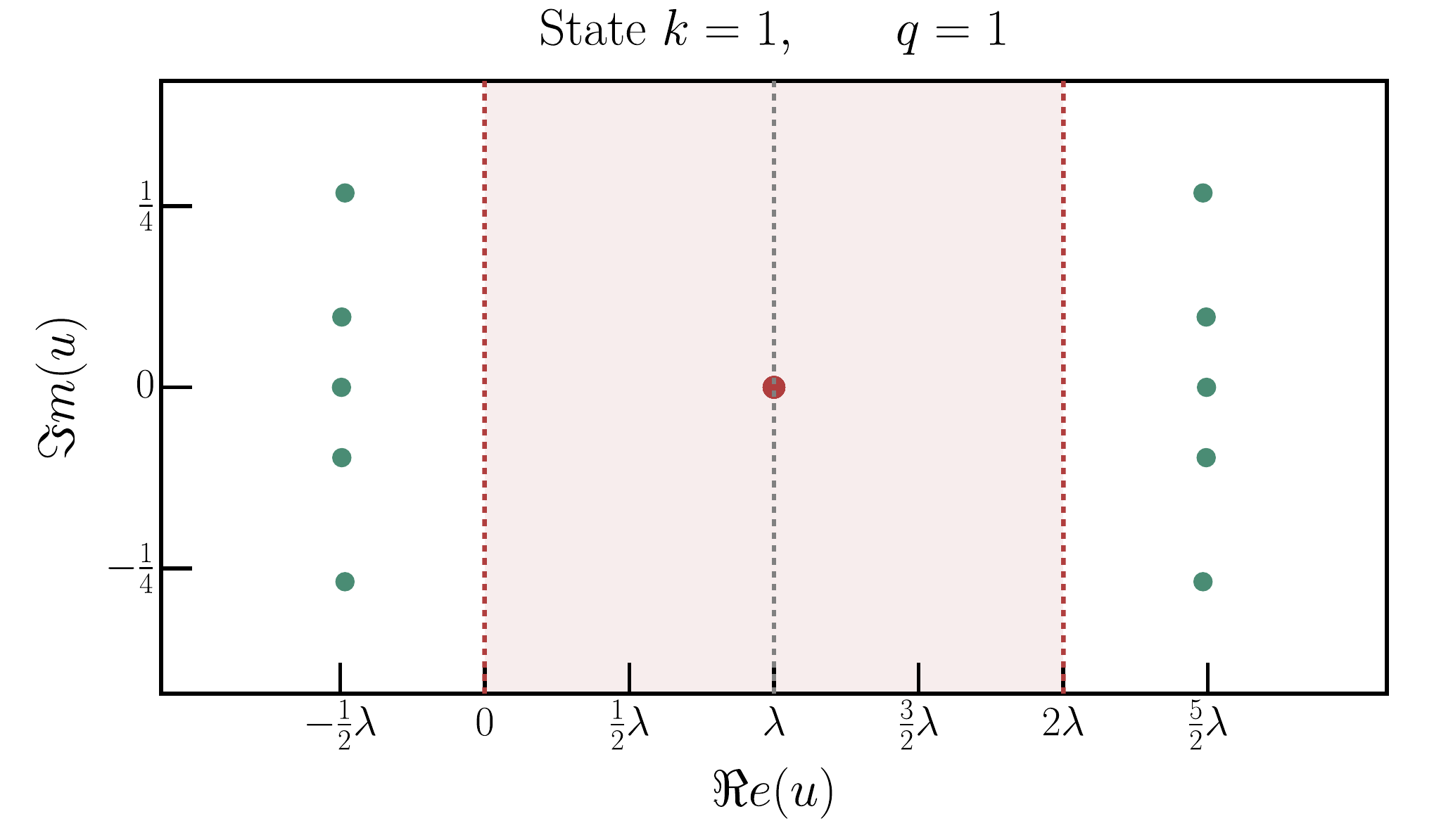}
    };
    \node (q2) at (5,0) {
        \includegraphics[width=0.32\textwidth]{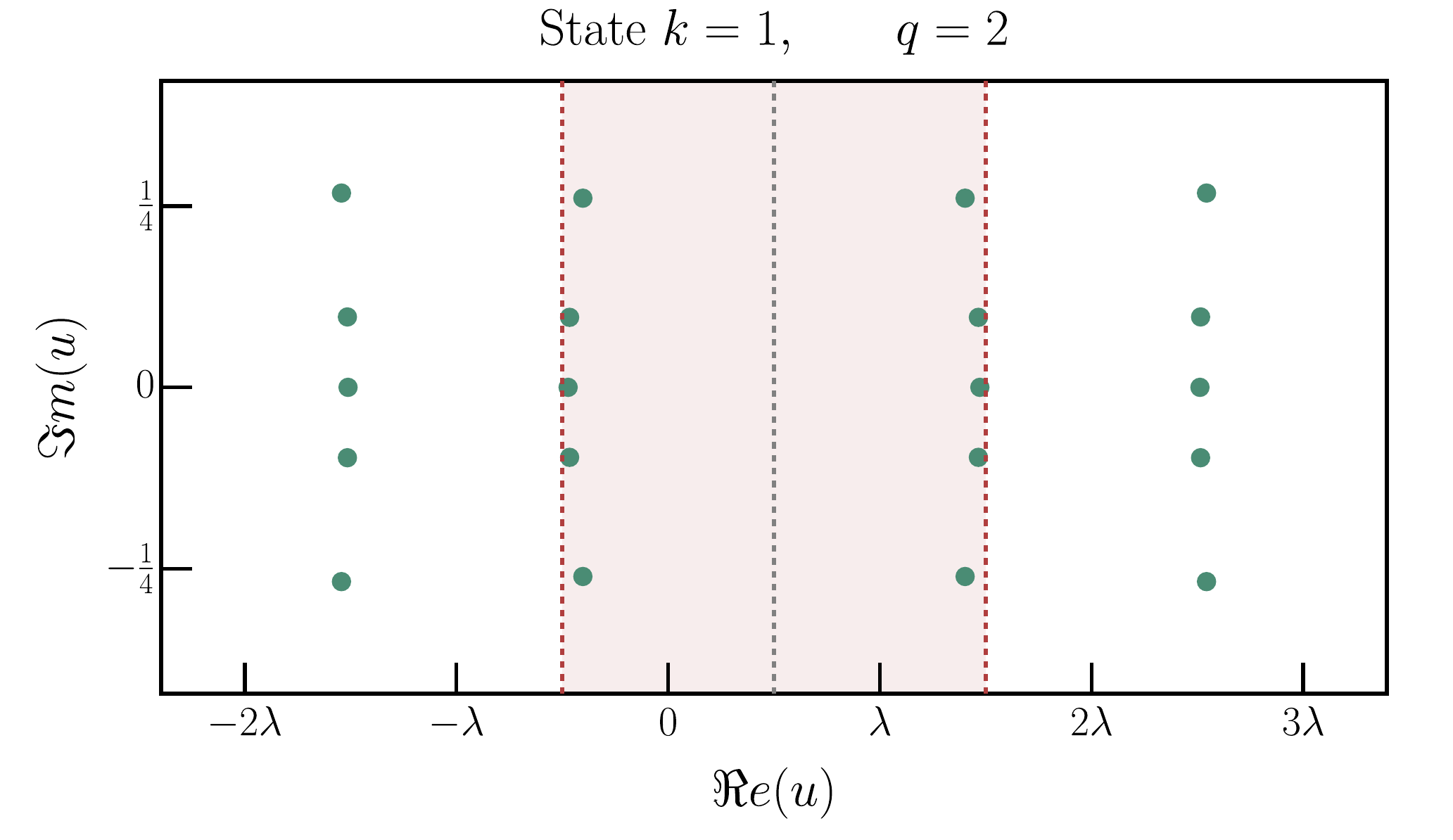}
    };
    \node (q3) at (10,0) {
        \includegraphics[width=0.32\textwidth]{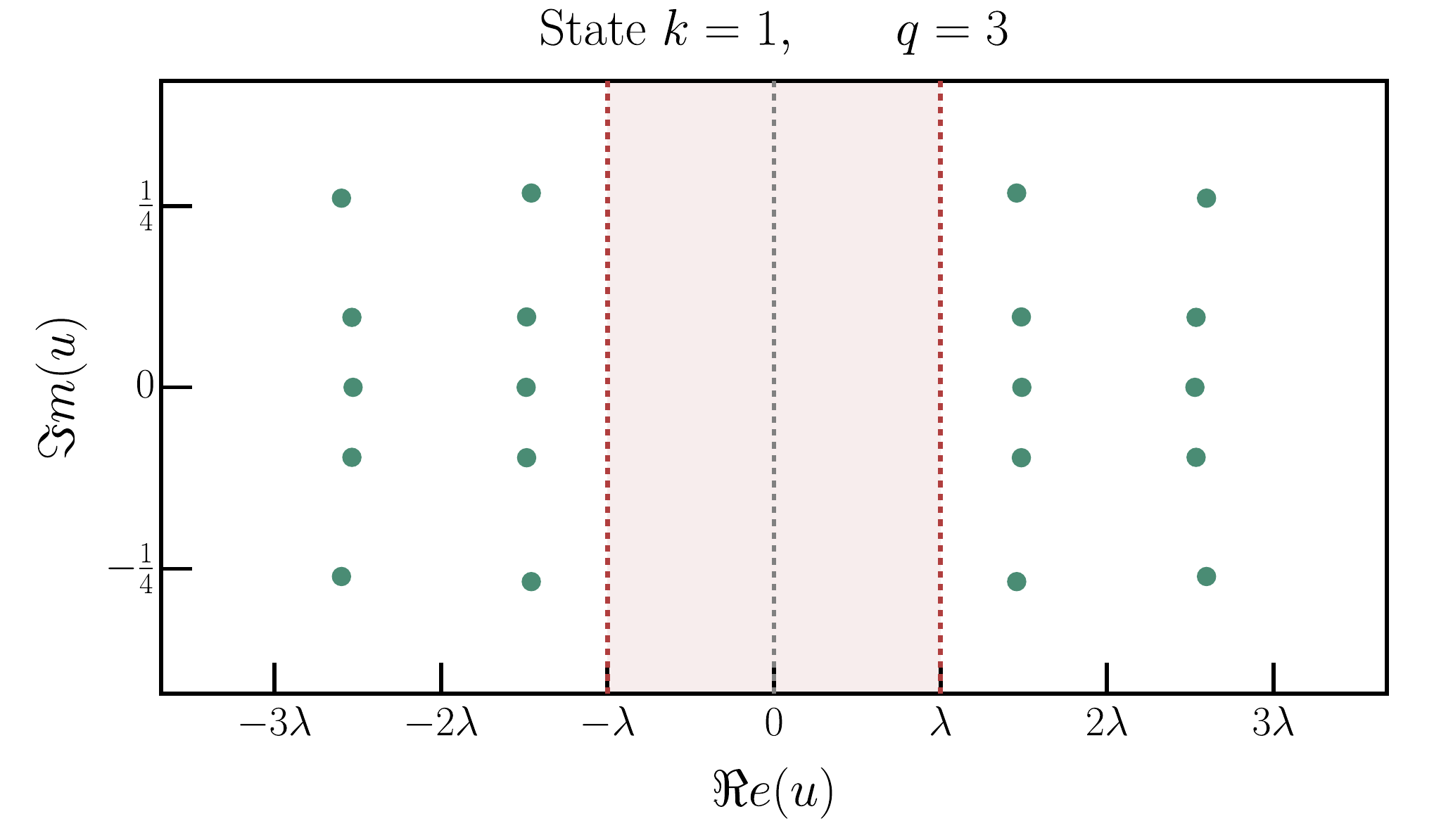}
    };

    \node[fill=white, yshift=-0.1cm] at (q1.north) {State $k=0$ and $q=1$};
    \node[fill=white, yshift=-0.1cm] at (q2.north) {State $k=0$ and $q=2$};
    \node[fill=white, yshift=-0.1cm] at (q3.north) {State $k=0$ and $q=3$};

    \node (q4) at (2.5,-3.5) {
        \includegraphics[width=0.32\textwidth]{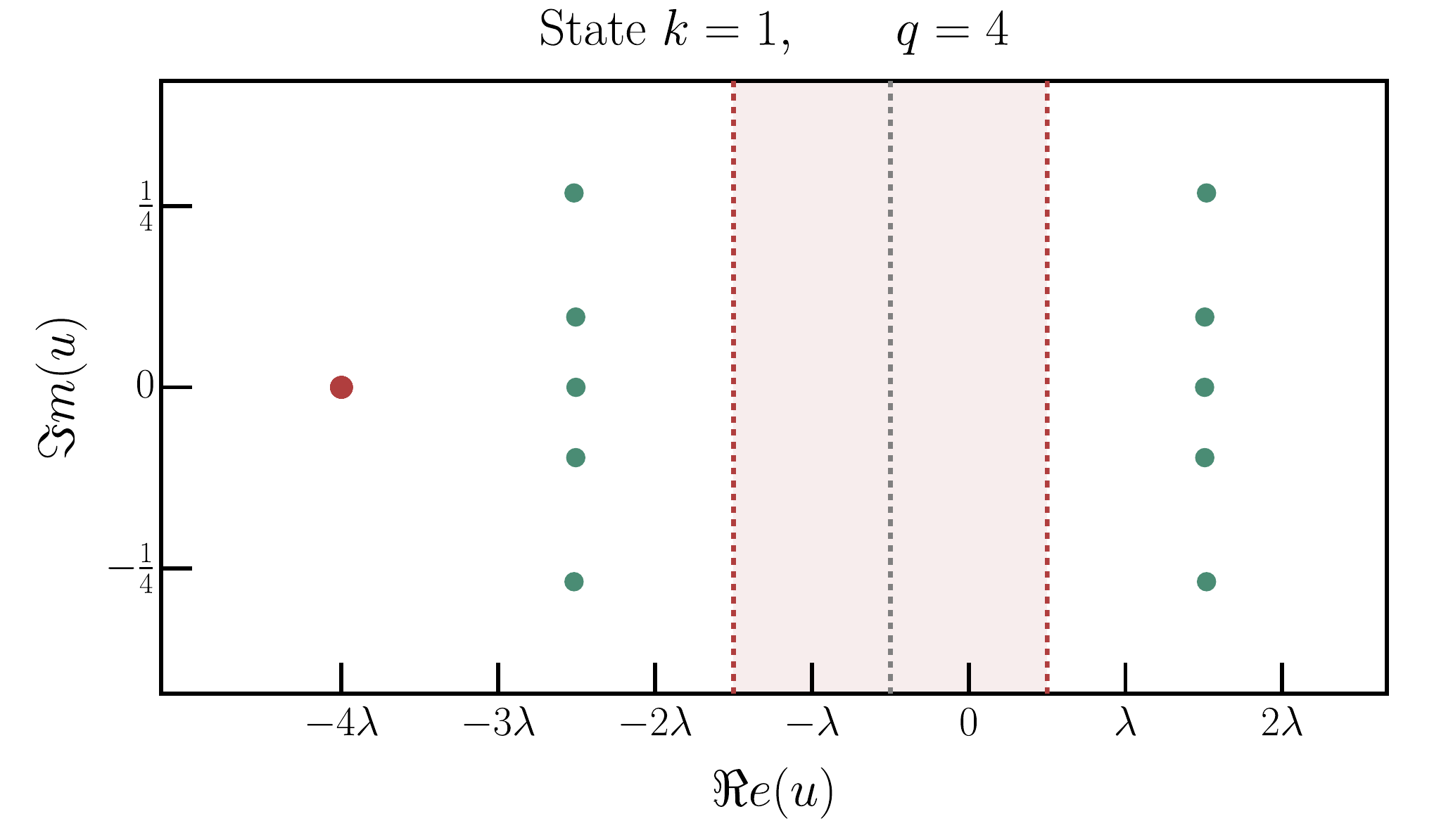}
    };
    \node (q5) at (7.5,-3.5) {
        \includegraphics[width=0.32\textwidth]{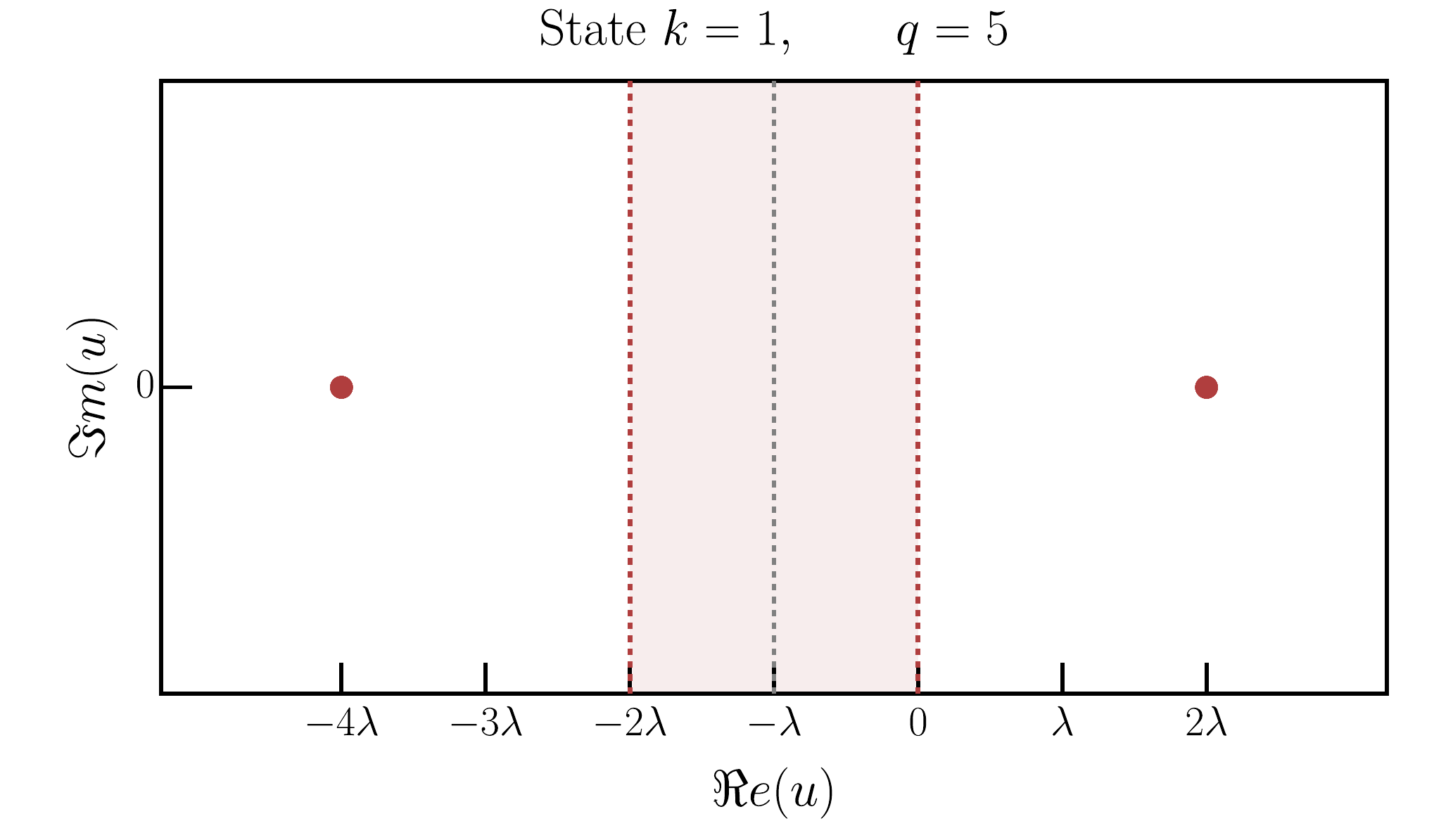}
    };
    \node[fill=white, yshift=-0.10cm] at (q4.north) {State $k=0$ and $q=4$};
    \node[fill=white, yshift=-0.10cm] at (q5.north) {State $k=0$ and $q=5$};
\end{tikzpicture}

\caption{$N=10$, $L=6$. Zeros of the transfer matrix $T^{(2,q)}$ eigenvalues for the ground state ($k=0$) and fusion levels $p=2$, $q=1,\dots,5$. The red shaded area gives the analyticity strip, while the gray line denotes $\Re e( u)=\frac{(p-q+1)\lambda}{2}$. The red dots denote the trivial, state-independent zeros of the transfer matrix, while the olive ones denote the state-dependent ones. We see that, except for some deviations $\pm\epsilon(N)$ which will tend to zero, the ground state has, except for the trivial zero, no zeros in the analyticity strip. }
\label{fig:TMZeros}
\end{figure}

Regarding the state-dependent zeros, we are left with numerics. The procedure is to diagonalize the transfer matrices directly for small system sizes and inspect their zeros and form a conjecture about the qualitative pattern. This is not about the exact position but their form e.g., that they all lie on a common axis, and assume that this holds for all system sizes. This method, widely used in the study of integrable systems, is widely referred to as some sort of \emph{Bethe-Hypothesis}, because Bethe did the same initial work for the Bethe-roots in the Heisenberg chain \cite{Bethe:1931hc} and later Yang and Yang proved it \cite{Yang:1966ty} in specific cases. However, this proof holds only for a specific model, and in a general setting such as ours we cannot prove it.  The \emph{zero-pattern
hypothesis} used here underlies the analytic method \cite{Pearce:1991ty,Klumper:1991jsp,Klumper:1992vt} and
the classification of excitations by patterns of zeros was developed
in \cite{Pearce:2000dv,Feverati:2002oyq,Feverati:2009ba}. Either by following these works or by separate numerical investigation, we find that the ground state, i.e., the largest eigenvalue, has no additional zeros in the strip:
\begin{align}
\frac{p-q-1}{2}\lambda+\epsilon(N)< \Re e(u)<\frac{p-q-1}{2}\lambda+2\lambda-\epsilon(N)\,,
\end{align}
where $\epsilon(N)$ is a finite-size correction which tends to zero in the thermodynamic limit $N\to \infty$. So for $N$ very large, we assume (zero pattern hypothesis) that the following strip of the ground state eigenvalue is analytic and non-zero (except for the state-independent zeros):
\begin{align}\label{eq:Tstrip}
\frac{p-q-1}{2}\lambda< \Re e(u)<\frac{p-q-1}{2}\lambda+2\lambda\,,
\end{align}
An example of this behavior for small system sizes is given in figure \ref{fig:TMZeros}. 

\begin{figure}[t]
\centering

\begin{tikzpicture}
    \node (q1) at (0,0) {
        \includegraphics[width=0.32\textwidth]{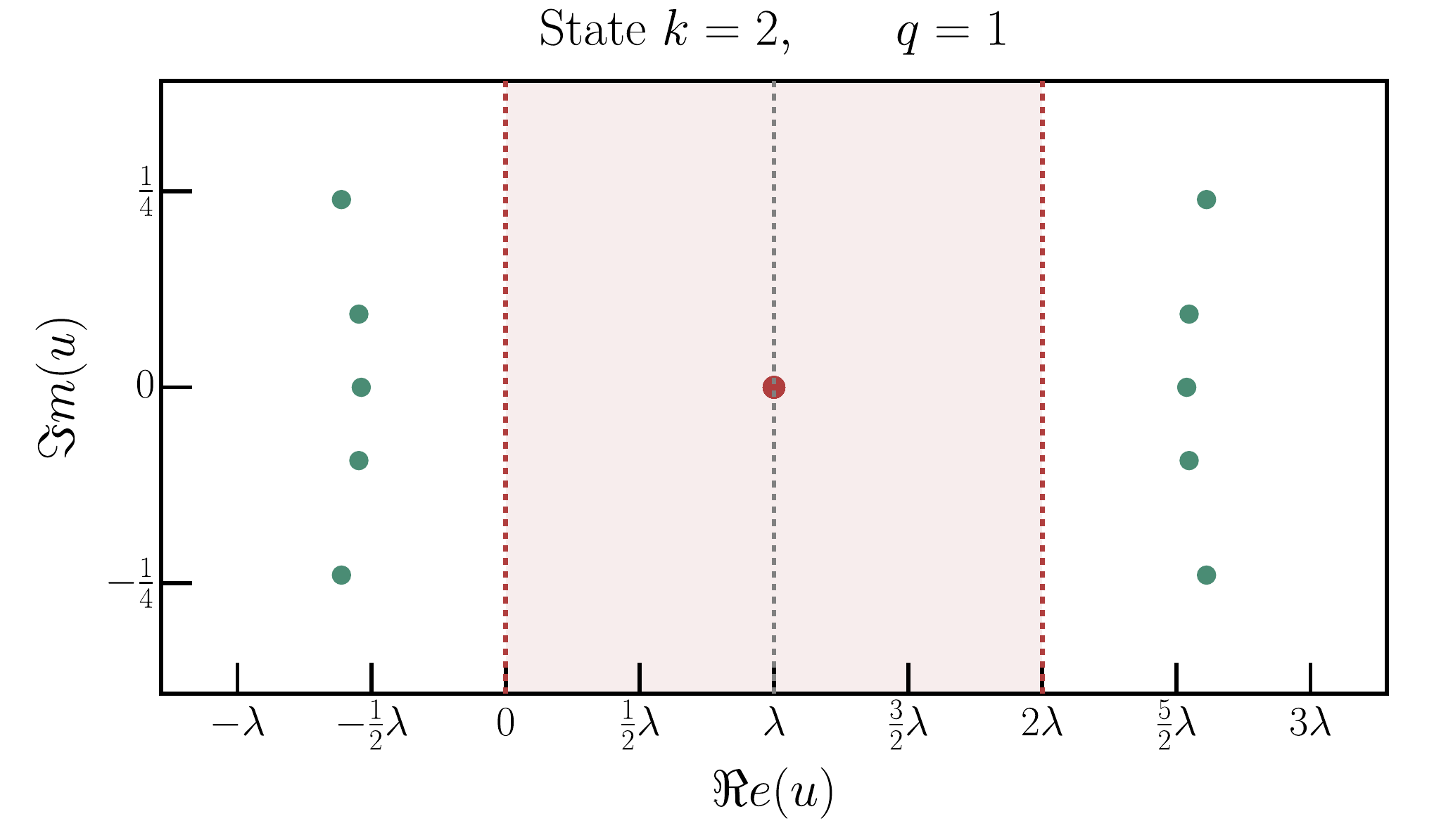}
    };
    \node (q2) at (5,0) {
        \includegraphics[width=0.32\textwidth]{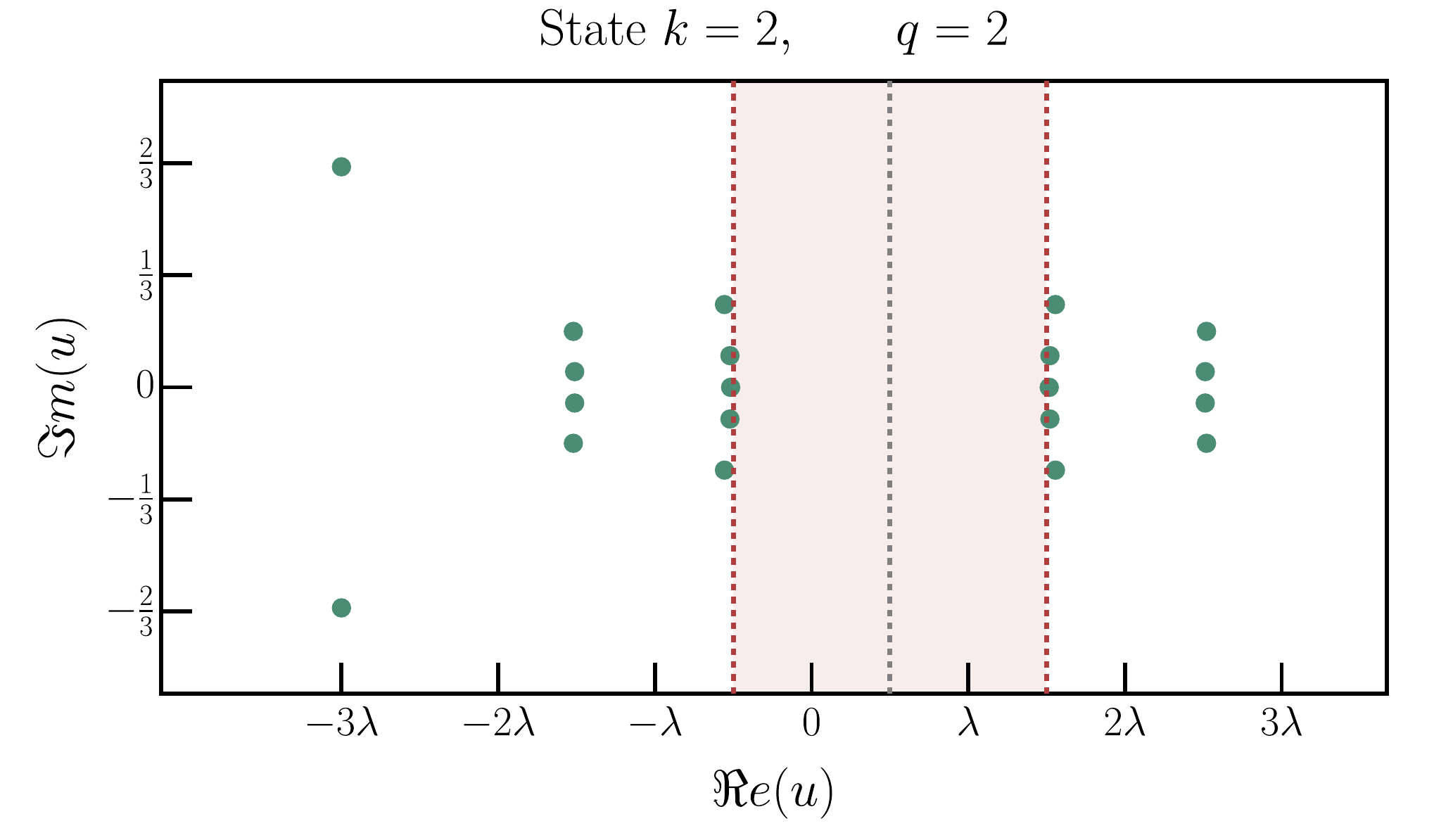}
    };
    \node (q3) at (10,0) {
        \includegraphics[width=0.32\textwidth]{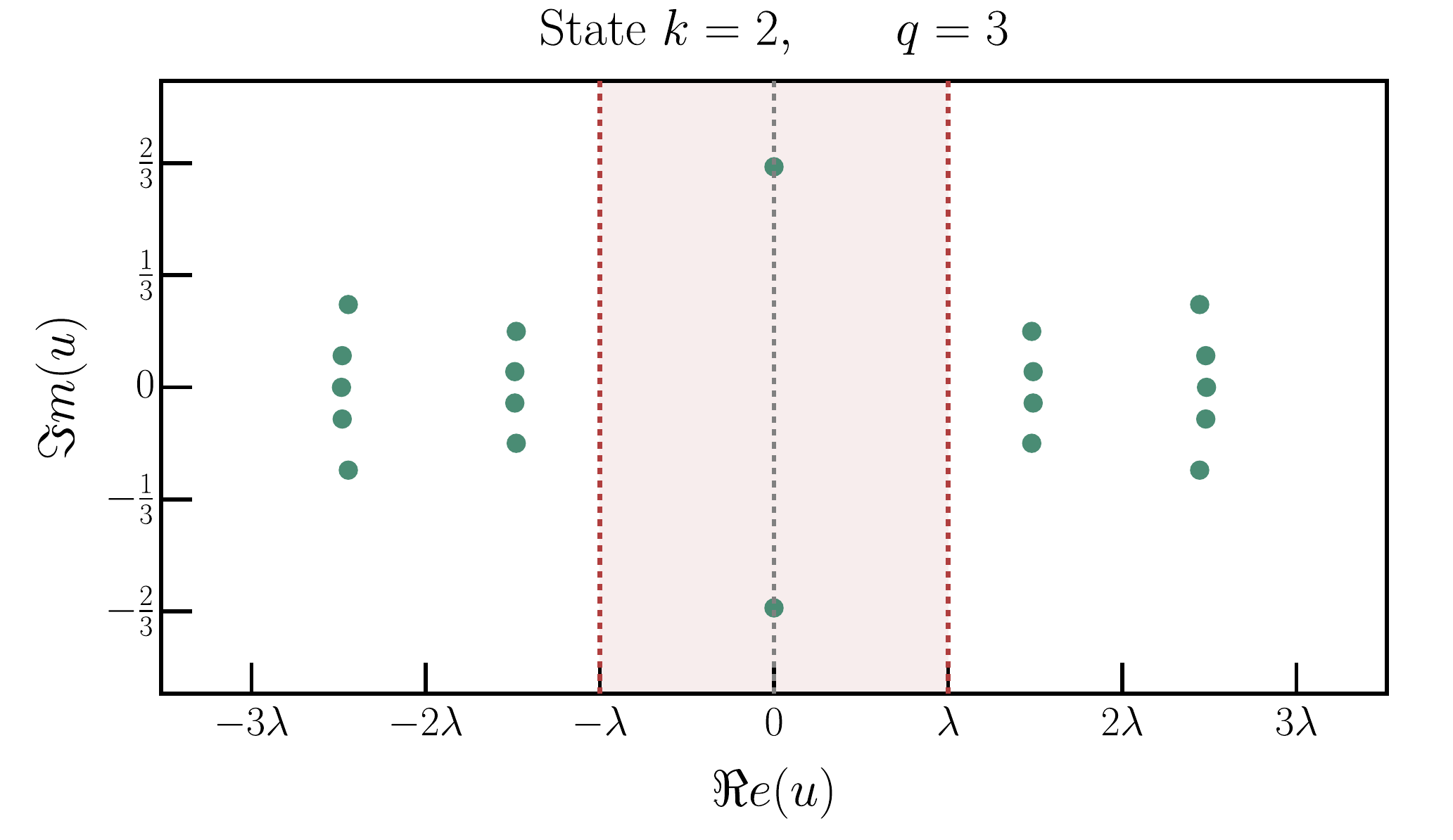}
    };

    \node[fill=white, yshift=-0.1cm] at (q1.north) {State $k=1$ and $q=1$};
    \node[fill=white, yshift=-0.1cm] at (q2.north) {State $k=1$ and $q=2$};
    \node[fill=white, yshift=-0.1cm] at (q3.north) {State $k=1$ and $q=3$};

    \node (q4) at (2.5,-3.5) {
        \includegraphics[width=0.32\textwidth]{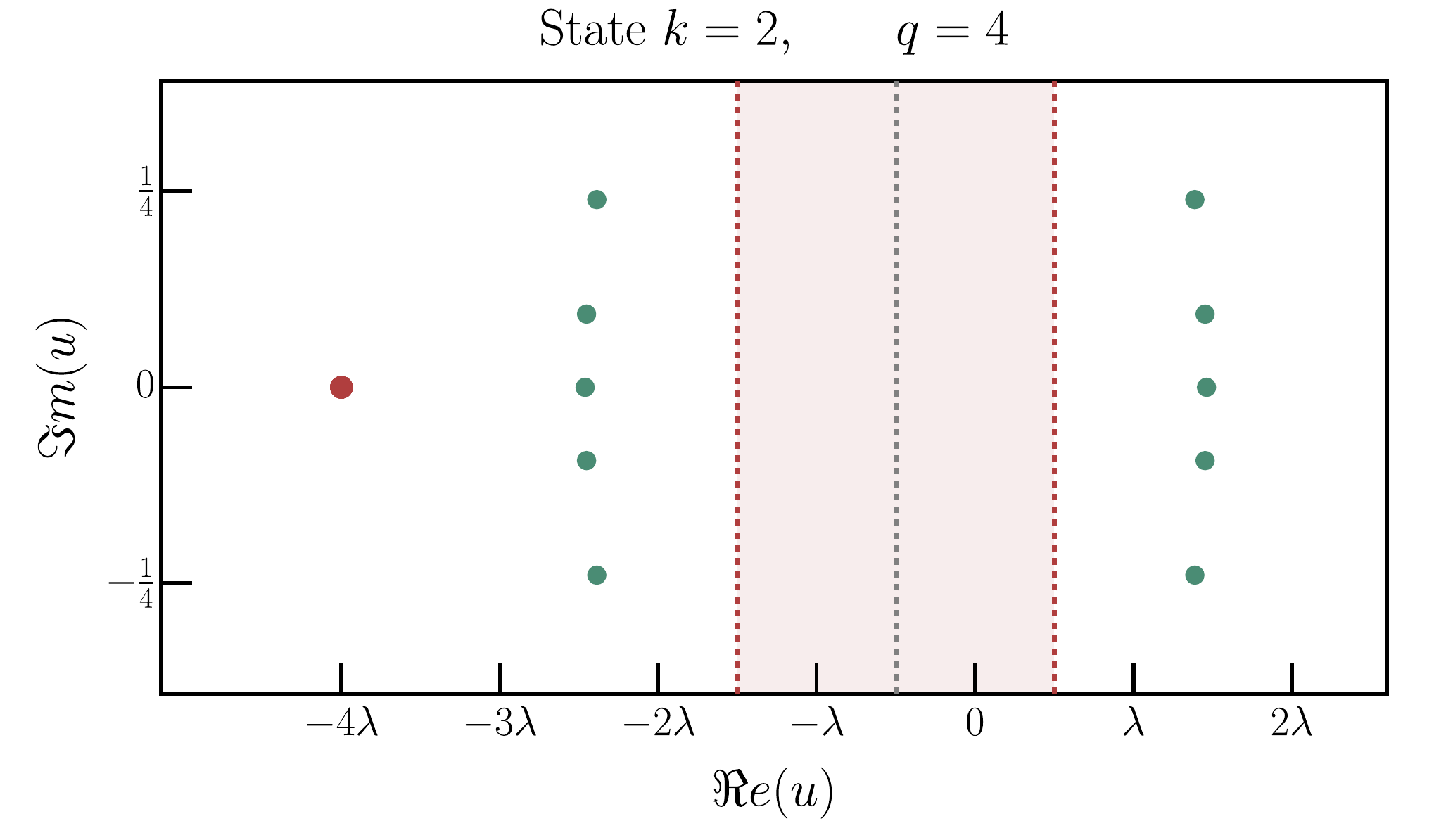}
    };
    \node (q5) at (7.5,-3.5) {
        \includegraphics[width=0.32\textwidth]{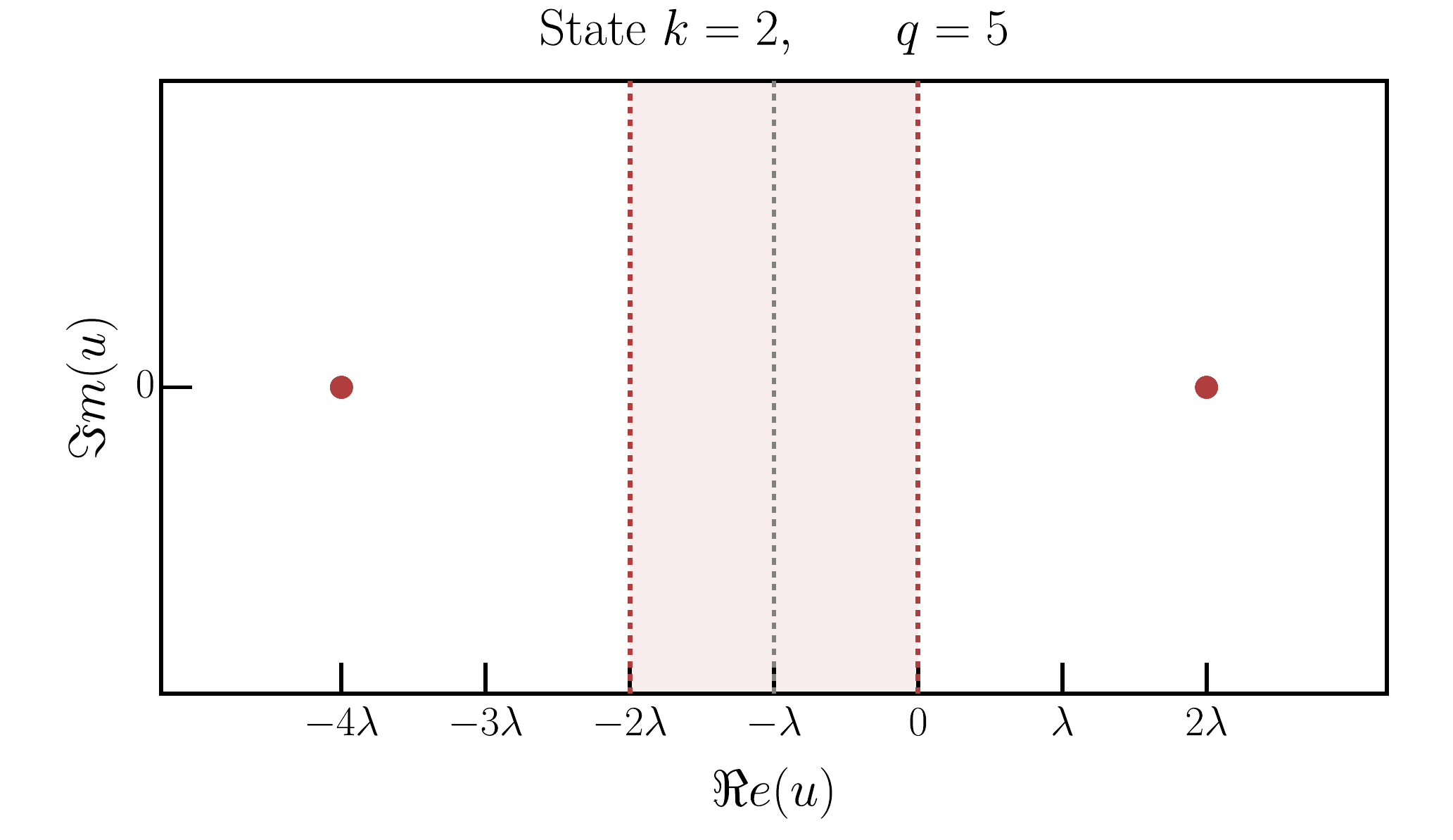}
    };
    \node[fill=white, yshift=-0.10cm] at (q4.north) {State $k=1$ and $q=4$};
    \node[fill=white, yshift=-0.10cm] at (q5.north) {State $k=1$ and $q=5$};
\end{tikzpicture}

\caption{$N=10$, $L=6$. Zeros of the transfer matrix $T^{(2,q)}$ eigenvalues for the first excited level ($k=1$) and fusion levels $p=2$, $q=1,\dots,5$. The red shaded area gives the analyticity strip while the gray line denotes $\Re e( u)=\frac{(p-q+1)\lambda}{2}$. The red dots denote the trivial, state-independent zeros of the transfer matrix, while the olive ones denote the state-dependent ones. We see that, in contrast to the ground-state transfer matrix eigenvalue, the first excited transfer matrix eigenvalue contains zeros for $ q=3$ with real parts $\frac{(p-q+1)\lambda}{2}$.}
\label{fig:TMZeros_k2}
\end{figure}

Based on numerical analysis, the next largest eigenvalues, i.e.\ the excitations (see Figure~\ref{fig:TMZeros_k2} for the first excited level), are assumed to be generated only by placing additional zeros on the middle line
\begin{align}
\Re e( u)=\frac{(p-q+1)\lambda}{2}
\end{align}

The analyticity strip for $t^{(p,q)}$ follows from \eqref{eq:Tstrip} and the definition
\eqref{emsjnrdlrkrnd}. Indeed, the two factors in the numerator of \eqref{emsjnrdlrkrnd} possess one and the
same analyticity domain: shifting \eqref{eq:Tstrip} by $q\to q+1$ at fixed argument, and by
$q\to q-1$ together with $u\to u+\crp$, yields in both cases the identical interval. Hence, $t^{(p,q)}$ for the ground state is analytic in the strip
\begin{equation}\label{eq:tstrip}
  \frac{p-q}{2}\,\crp-\crp
  <\operatorname{Re}u<
  \frac{p-q}{2}\,\crp+\crp\,.
\end{equation}
Note that also $t^{(p,q)}$ is non-zero for $p\neq q$ but possesses a zero at $u=0$ for $p=q$. 

\subsubsection{Asymptotics: Solving the Y-System in the braid limit\label{emmmmmmsssssnn}}
Let us consider the limits $u\to\pm\ri\infty$ of the Y-system, and first check that
$t^{(p,q)}(\pm\ri\infty)$ exists at all. Put $z:=\re^{\ri u}$, so that
$|z|=\re^{-\operatorname{Im}u}$ and the two limits $u\to\pm\ri\infty$ correspond to
$z\to0$ and $z\to\infty$, respectively. Every sine occurring in the Boltzmann weights is
of the form $\sin(u+a)=\tfrac{1}{2\ri}\bigl(\re^{\ri a}z-\re^{-\ri a}z^{-1}\bigr)$, so each
elementary weight is a Laurent polynomial in $z$ with extremal powers $\pm1$, and
$W^{(p,1)}$, being a sum of products of $p$ elementary weights, has extremal powers $\pm p$.
The normalisation factor $s^{p}_{k}$ entering \eqref{fmskemrnsjsns} is a product of $p$ sines and hence
also carries the extremal powers $\pm p$. Since $W^{(p,q)}$ is built from $q$ copies of
$W^{(p,1)}$ divided by $q-1$ such factors, its extremal powers are
\begin{equation}
  \pm\bigl[\,pq-(q-1)p\,\bigr]=\pm p ,
\end{equation}
independently of $q$. Taking the product over the $N$ columns of a row, the transfer matrix
$\mathbbm{T}^{(p,q)}(u)$ is therefore a Laurent polynomial in $z$ with extremal powers
$\pm Np$. Because the transfer matrices commute for all $u$, they can be diagonalised in a
$u$-independent basis, so each eigenvalue $T^{(p,q)}(u)$ inherits the same extremal powers;
the same holds for $f^{p}_{k}=[s^{p}_{k}]^{N}$. By the definition \eqref{emsjnrdlrkrnd}, $t^{(p,q)}$ is a
ratio of two eigenvalues over two such functions, whence numerator and denominator have
identical extremal powers $\pm2Np$. Consequently $t^{(p,q)}$ is a rational function of $z$
which is regular and generically non-vanishing both at $z=0$ and at $z=\infty$, so that the
two limits exist and are finite.

Let us start by solving the $Y$-system in the limit of $u\to \ri \infty$ in which we do not have to worry about any restriction on the functional behaviour in $u$.  The Y-system becomes
\begin{align}\label{constantY}
\left(t^{(p,q)}_{\ri \infty}\right)^2=(1+t^{(p,q-1)}_{\ri \infty})(1+t^{(p,q+1)}_{\ri \infty})\,,\qquad t^{(p,0)}_{\ri \infty}=t^{(p,r-2)}_{\ri \infty}=0
\end{align}
This is a recursion relation which we can solve, yielding 
\begin{align}\label{emsjrnrndnnd}
1+t^{(p,q)}_{\ri \infty}=\frac{\sin^2((q+1)\theta)}{\sin^2(\theta)} \,\qquad \text{with}\qquad \theta=\frac{\pi m}{r}\,\qquad m=1,\dots, r-1
\end{align}

\begin{exercise} 
Show that \eqref{emsjrnrndnnd} solves the Y-system in the braid limit.  
\end{exercise}

\ifshowsolution\begin{solution} 
The equation \eqref{constantY} says that the RHS is a perfect square. Hence, we parametrise 
\begin{align}
1+t^{(p,q)}_{\ri \infty}=x^2_{q+1}\quad \Longrightarrow \quad  t^{(p,q)}_{\ri \infty}=x^2_{q+1}-1
\end{align}
Plugging this into the equation yields an equation for $x_j$ where the square root can be removed
\begin{align}
(x^2_{j+1}-1)^2=(x_jx_{j+2})^2 \quad \Longrightarrow \quad x^2_{j+1}-1=x_j x_{j+2}
\end{align}
Now we take the latter equation for $j\mapsto j-1$ and take the difference between the two, yielding
\begin{align}
&x_j^2-x^2_{j+1}=x_{j-1}x_{j+1}-x_{j+2}x_j\\
\Longleftrightarrow& x_{j}(x_j+x_{j+2})=x_{j+1}(x_{j+1}+x_{j-1})\\
\Longleftrightarrow& \frac{x_j+x_{j+2}}{x_{j+1}}=\frac{x_{j+1}+x_{j-1}}{x_j}
\end{align}
We see that the LHS is the RHS but with $j\mapsto j+1$, hence these fractions are conserved under translation in $j$, so they are invariants of the solution sequence! Denoting by $c$ this invariant, we arrive at a linear equation of second order:
\begin{align}
x_{j+1}=c x_j-x_{j-1}
\end{align}
We know how to solve linear equations of this kind: by an exponential ansatz $x_j\sim t^j$ with $t$ to be determined. We get
\begin{align}
t^{j+1}=ct^j-t^{j-1}\qquad \Longrightarrow \qquad t^2-ct+1=0 \Longrightarrow t_{\pm}=\frac{c\pm \sqrt{c^2-4}}{2}
\end{align}
Now we get different cases $|c|<2$, $|c|=2$ and $|c|>2$. The latter two are not of interest to us as they would lead to $t\in \mathbb{R}$ and so to constant or exponentially decaying or growing behaviour. Neither can realise the abrupt closing condition $t^{(p,r-2)}=0$. So we are left with $|c|<2$, and so we parametrise $c=2\cos(\theta)$ with $\theta$ to be determined. We get that $t_\pm=\re^{\pm \ri \theta}$. Hence, 
\begin{align}
x_j=A \re^{\ri \theta j}+B\re^{-\ri \theta j}
\end{align}
We have that 
\begin{align}
&x_0=A+B\,,\qquad x_1=A\re^{\ri \theta}+B \re^{-\ri \theta}\,.\\
\Longrightarrow & A=x_0-B\,, \qquad B=\frac{x_0 \re^{\ri \theta }-x_1}{2\ri \sin(\theta)}
\end{align}
So we can express all in terms of $x_0$ and $x_1$
\begin{align}
x_j=\frac{x_1\sin(\theta j)-x_0 \sin(\theta(j-1))}{\sin(\theta)}
\end{align}
So in turn
\begin{align}
1+t^{(p,q)}_{\ri \infty}=\left(\frac{x_1\sin(\theta (q+1))-x_0 \sin(\theta q)}{\sin(\theta)}\right)^2
\end{align}
The initial condition $t^{(p,0)}_{\ri \infty}=0$ yields $x_1=1$ and to satisfy the level $q=1$, i.e. $(t^{(p,1)}_{\ri \infty})^2=1+t^{(p,2)}_{\ri \infty}$, we choose $x_0=0$. 
Hence, we have 
\begin{align}
1+t^{(p,q)}_{\ri \infty}=\left(\frac{\sin(\theta (q+1))}{\sin(\theta)}\right)^2
\end{align}
Finally, we get from the closing condition $t^{(p,r-2)}_{\ri \infty}=0$ that
\begin{align}
\left(\frac{\sin((r-1)\theta)}{\sin(\theta)}\right)^2=1 \quad \Longleftrightarrow \quad \sin(r\theta)\sin((r-2)\theta)=0
\end{align}
The additional solutions of the second branch must be discarded since the physical braid-limit eigenvalues must also satisfy the original fusion hierarchy. Its truncation $T^{(p,r-1)}=0$, together with the braid-limit fusion recursion, imposes the stronger condition $\sin(r\theta)=0$, thereby selecting $\theta=m\pi/r$ with $m=1,\dots,r-1$.
\end{solution}\else\fi

\subsubsection{Splitting bulk and finite size corrections \label{emskfmgngngngngssss}}
Consider the relation \eqref{somwqp} again. It motivates splitting the transfer matrix eigenvalue
into a bulk part, which scales exponentially with the system size, and a part carrying the
finite-size corrections,
\begin{align}
  T^{(p,q)}(u)=T^{(p,q)}_{\rm Bulk}(u)\,T^{(p,q)}_{\rm FS}(u)\,.
\end{align}
To see how $t^{(p,q)}$ controls the second factor, recall the inversion identity
\eqref{wekfrslsjdsn} together with the defining equation \eqref{emsjnrdlrkrnd} of $t^{(p,q)}$,
\begin{equation}
  T^{(p,q+1)}_0\,T^{(p,q-1)}_1 = f_{-1}^{\,p}\,f_q^{\,p}\,t^{(p,q)}_0 ,
\end{equation}
which allow us to write the inversion identity in the compact form
\begin{equation}\label{eq:invhier-compact}
  T^{(p,q)}_0\,T^{(p,q)}_1 = f_{-1}^{\,p}\,f_q^{\,p}\,\bigl(1+t^{(p,q)}_0\bigr) .
\end{equation}
The functions $f$ scale exponentially with $N$, see \eqref{eslngkeneslfnem}, so it is natural to
associate them with the bulk behaviour. We therefore make the ansatz and split \eqref{eq:invhier-compact} as
\begin{align}
  T^{(p,q)}_{\rm Bulk}(u)\,T^{(p,q)}_{\rm Bulk}(u+\crp)
  &= f_{-1}^{\,p}\,f_q^{\,p} ,
  \label{emememessmsmsmsmmsmkkkwkwkwkwwkwksjsjs}\\[2pt]
  T^{(p,q)}_{\rm FS}(u)\,T^{(p,q)}_{\rm FS}(u+\crp)
  &= 1+t^{(p,q)}_0 .
  \label{eeekkk}
\end{align}
Both the factorisation and its distribution over these two particular equations constitute an
ansatz: \eqref{emememessmsmsmsmmsmkkkwkwkwkwwkwksjsjs} fixes $T^{(p,q)}_{\rm Bulk}$ only up to a
factor $g$ with $g(u)g(u+\crp)=1$, and the choice is made by demanding the correct analytic
structure. It has to be confirmed that $\log T^{(p,q)}_{\rm Bulk}$ indeed reproduces
the model-dependent extensive part growing like $N$, while $\log T^{(p,q)}_{\rm FS}$ yields the
universal contribution of order $N^{-1}$.

We now translate our knowledge of the analyticity and non-vanishing regions of $T$ to the bulk and finite-size part. 
These regions are vertical strips in the complex $u$-plane: only $\operatorname{Re}u$ is
constrained, while the imaginary direction is unbounded. It is therefore natural to run a real
variable $x$ along the imaginary direction, along the line through the centre of the relevant
strip,
\begin{align}
  u=\frac{\ri x}{r}+c_q ,\qquad c_q\in\mathbb{R} ,
\end{align}
the offset $c_q$ being chosen separately for each function. Throughout this section the fusion
level $p$ is kept fixed and suppressed in the notation, and we define
\begin{align}
  \mathfrak{b}^{q}(x)
  &= T^{(p,q)}_{\rm FS}\!\left(\frac{\ri x}{r}+\frac{p-q+1}{2}\,\crp\right),
  &
  \mathfrak{a}^{q}(x)
  &= t^{(p,q)}\!\left(\frac{\ri x}{r}+\frac{p-q}{2}\,\crp\right),
  &
  \mathfrak{A}^{q}(x)
  &= 1+\mathfrak{a}^{q}(x).
\end{align}
The two offsets differ by $\crp/2$ because they are the midpoints of the analyticity strips
\eqref{eq:Tstrip} of $T^{(p,q)}$ and \eqref{eq:tstrip} of $t^{(p,q)}$, respectively; both strips
have width $2\crp$, so in either case the region $|\operatorname{Im}x|<\pi$ is precisely the image
of the corresponding strip. These definitions express the finite-size quantity
$T^{(p,q)}_{\rm FS}$, which is our primary object of interest, through the auxiliary function
$t^{(p,q)}$. Indeed, the functional relation \eqref{emsjrnrpsmrnrj} becomes
\begin{align}\label{eq:a-functional}
\boxed{
  \mathfrak{a}^{q}\!\left(x-\frac{\ri\pi}{2}\right)
  \mathfrak{a}^{q}\!\left(x+\frac{\ri\pi}{2}\right)
  = \mathfrak{A}^{q-1}(x)\,\mathfrak{A}^{q+1}(x)
}
\end{align}
while \eqref{eeekkk} takes the equally simple form
\begin{align}\label{emskskkfnfnfnfnfnnnn}
\boxed{
  \mathfrak{b}^{q}\!\left(x-\frac{\ri\pi}{2}\right)
  \mathfrak{b}^{q}\!\left(x+\frac{\ri\pi}{2}\right)
  = \mathfrak{A}^{q}(x)
}
\end{align}
Equations \eqref{eq:a-functional} and \eqref{emskskkfnfnfnfnfnnnn} are the two relations we have to
solve. Before converting them into integral equations, let us collect the properties this
requires. 

In the previous section we established that $t^{(p,q)}(u)$ approaches a finite and generically non-vanishing constant as $u\to\pm\ri\infty$, that is, as
$x\to\pm\infty$. Hence $\mathfrak{a}^{q}$ and $\mathfrak{A}^{q}$ have constant asymptotics as well,
\begin{equation}\label{eq:Aasym}
  \mathfrak{A}^{q}_{\pm}:=\lim_{x\to\pm\infty}\mathfrak{A}^{q}(x)
  =\frac{\sin^{2}\!\bigl[(q+1)\theta\bigr]}{\sin^{2}\theta}\,.
\end{equation}
The same is true of $\mathfrak{b}^{q}$, although this requires a short argument, since
$\mathfrak{b}^{q}$ is the quotient of two quantities which individually grow exponentially. Being
a ratio of Laurent polynomials in $z=\re^{\ri u}$, the function $\mathfrak{b}^{q}$ can only
approach a pure exponential,
\begin{equation}
  \mathfrak{b}^{q}(x)\;\sim\;B_{\pm}\,\re^{\gamma_{\pm}x},
  \qquad B_{\pm}\neq0,\quad \gamma_{\pm}\in\tfrac{1}{r}\mathbb{Z},
  \qquad x\to\pm\infty .
\end{equation}
Inserting this into \eqref{emskskkfnfnfnfnfnnnn}, the two imaginary shifts cancel against each
other,
\begin{equation}
  \mathfrak{b}^{q}\!\left(x-\tfrac{\ri\pi}{2}\right)\mathfrak{b}^{q}\!\left(x+\tfrac{\ri\pi}{2}\right)
  \;\sim\;B_{\pm}^{2}\,\re^{\gamma_{\pm}(x-\ri\pi/2)}\,\re^{\gamma_{\pm}(x+\ri\pi/2)}
  =B_{\pm}^{2}\,\re^{2\gamma_{\pm}x} ,
\end{equation}
and since by \eqref{eq:Aasym} this must tend to a finite non-zero constant, we conclude
$\gamma_{\pm}=0$. Thus $\mathfrak{b}^{q}$ has constant asymptotics as well. 

Analyticity is inherited from \eqref{eq:Tstrip} and \eqref{eq:tstrip} by the above identification
of the strips. Concerning the absence of zeros, consider first $\mathfrak{b}^{q}$. Inside
\eqref{eq:Tstrip} the eigenvalue $T^{(p,q)}(u)$ has zeros imposed by the
parametrisation of the Boltzmann weights; these are of order $N$, sit at the fixed positions
\eqref{lableenef_1}, and are the same for every state. They are, however, already contained in
the bulk part: the right-hand side of
\eqref{emememessmsmsmsmmsmkkkwkwkwkwwkwksjsjs} is built solely from the functions $f$, which carry
exactly these order-$N$ zeros, so that $T^{(p,q)}_{\rm Bulk}$ is fixed so as to reproduce them.
The quotient $T^{(p,q)}_{\rm FS}=T^{(p,q)}/T^{(p,q)}_{\rm Bulk}$ is therefore free of state-independent zeros, and
$\mathfrak{b}^{q}$ is analytic and non-vanishing for $|\operatorname{Im}x|<\pi$.

For $\mathfrak{a}^{q}$ the same holds for $q\neq p$, whereas $\mathfrak{a}^{p}$
carries an explicit zero of order $N$ at $x=0$, inherited from the zero of $t^{(p,p)}$ at $u=0$. We will split off this zero in \eqref{fmfndnfsksksmdsdmskdsmkd} below.  From our numerical investigations, we conclude that the ground state has no further zeros.

This
completes the ANZC property of $\mathfrak{a}^{q}$, $\mathfrak{A}^{q}$ and $\mathfrak{b}^{q}$ in the
strip $|\operatorname{Im}x|<\pi$ for the ground state, after removing the order-$N$ zero of $\mathfrak{a}^p$ at $x=0$. For the excited states, we need to modify the non-zero property by numerically supported forms of zero we have to take care of. 

\begin{exercise}
Solve the bulk equation \eqref{emememessmsmsmsmmsmkkkwkwkwkwwkwksjsjs} for odd $r$, showing that it gives an extensive contribution indeed. 
\end{exercise}
\ifshowsolution\begin{solution}
The equation couples finite differences multiplicatively together. The default way to approach such an equation is to take the logarithm to convert it to an additive linear equation: 
\begin{align}
&\log(T^{(p,q)}_{\rm Bulk}(u))+\log(T^{(p,q)}_{\rm Bulk}(u+\crp))=\log(f^p_{-1})+\log(f^p_q)\\
\Longleftrightarrow& (1+\mathcal{S}_\crp)\log(T^{(p,q)}_{\rm Bulk}(u))=\log(f^p_{-1})+\log(f^p_q)\
\end{align}
where we introduce the shift operator $\mathcal{S}_\crp$. Note that \(T^{(p,q)}_{\rm Bulk}(u)\) is \(\pi\)-periodic, like \(T^{(p,q)}(u)\). Hence, assuming this is also true for the particular log branch, for odd $r$ we obtain on the space of $\pi$-periodic functions that $1+\mathcal{S}_\crp$ is invertible by 
\begin{align}
(1+\mathcal{S}_\crp)^{-1}=\frac{1}{2}\,\sum^{r-1}_{k=0}\, (-1)^k\, \mathcal{S}^{k}_\crp
\end{align}
as
\begin{align}
\frac{1}{2}\,\sum^{r-1}_{k=0}\, (-1)^k\, \mathcal{S}^{k}_\crp(1+\mathcal{S}_\crp)=\frac{1}{2}(1+(-1)^{(r-1)}\mathcal{S}^r_\crp)=1
\end{align}
Now we have that 
\begin{align}
\log(T^{(p,q)}_{\rm Bulk})=\frac{1}{2}\, \sum^{r-1}_{k=0}\, (-1)^k\, \mathcal{S}^{k}_\crp(\log(f^p_{-1})+\log(f^p_q))
\end{align}
as $f\sim (\dots)^N$ we have that $\log(T^{(p,q)}_{\rm Bulk})\sim N(\dots)$ giving us indeed an extensive part. 
\end{solution}\else\fi

\subsubsection{The non-linear integral equation for finite size correction of the ground state\label{unfjfdhjjllllllllljjjjjoooo} }
Let us first consider the ground state, where we have that no zeros are present in $\mathfrak{a}^q(x)$ in the interval $|\Im m(x)|<\pi$ except for the case when $q=p$ and we have an $N$-fold zero at $x=0$. To parameterise this, let us write
\begin{align}\label{fmfndnfsksksmdsdmskdsmkd}
\mathfrak{a}^q=\begin{cases}
\ell^q(x)\qquad\qquad\qquad \, q\neq p\\
\tanh^N(\frac{x}{2})\ell^q(x)\qquad q=p
\end{cases}
\end{align}
such that the function $\ell^q(x)$ is non-zero in the strip $|\Im m(x)|<\pi$ for all $q$, making it ANZC (analytic, non-zero, constant asymptotics). Due to the fact that $\tanh(x+\tfrac{\ri \pi}{4})\tanh(x-\tfrac{\ri \pi}{4})=1$ the function $\ell$ obeys the functional equation
\begin{align}\label{w}
\ell^q\Big(x-\frac{\ri \pi}{2}\Big)\ell^q\Big(x+\frac{\ri \pi}{2}\Big)=\mathfrak{A}^{q-1}(x)\mathfrak{A}^{q+1}(x)
\end{align}
Due to the fact that $\ell$ is ANZC we have that its derivative has vanishing asymptotic values and so does the logarithmic derivative. Hence, we are allowed to take the log of the equation \eqref{w}, differentiate the result, and then Fourier transform. The motivation behind this is that the log turns it into an additive difference equation, the derivative of which can be solved for via Fourier transform. However, due to the constant asymptotic, the Fourier transform does not exist. However, for the derivative it does. Hence we differentiate, and then Fourier transform. We will use in the following the convention and notation for the Fourier transform
\begin{align}
\widehat{\log(\ell^q)'}(\omega)=&\frac{1}{2\pi}\int^{\infty}_{-\infty}\, \text{d}x\, \big(\log(\ell^q(x))\big)'\, \re^{-\ri \omega x}\\
\big(\log(\ell^q(x))\big)'=&\int^{\infty}_{-\infty}\, \text{d}\omega\, \widehat{\log(\ell^q)'}(\omega)\, \re^{\ri \omega x}
\end{align}
Then the equation to be solved takes the form 
\begin{align}
\widehat{\log(\ell^q)'}(\omega)=\frac{1}{\re^{\frac{\pi}{2}\omega}+\re^{-\frac{\pi}{2}\omega}}\big(\widehat{\log(\mathfrak{A}^{q+1})'}(\omega)+\widehat{\log(\mathfrak{A}^{q-1})'}(\omega)\big)
\end{align}
Transforming back, expressing the $A$'s as Fourier integrals, interchanging the order of integration and using the fact that 
\begin{align}
\int^{\infty}_{-\infty}\,{\rm d}\omega\frac{\re^{\ri \omega (x-y)}}{\re^{\frac{\pi \omega}{2}}+\re^{-\frac{\pi \omega}{2}}}=\frac{1}{\cosh(x-y)}
\end{align}
we arrive at
\begin{align}
\big(\log(\ell^q(x))\big)'=&\int^{\infty}_{-\infty}\, \text{d}y\, \frac{\big(\log(\mathfrak{A}^{q-1}(y))\big)'}{2\pi\cosh(x-y)}+\int^{\infty}_{-\infty}\, \text{d}y\, \frac{\big(\log(\mathfrak{A}^{q+1}(y))\big)'}{2\pi\cosh(x-y)}\, 
\end{align}
Integrating this equation and restoring the factor for $q=p$ we arrive at the non-linear-integral equation
\begin{align}
\log(\mathfrak{a}^q)=\log(d^q)+K*\log(\mathfrak{A}^{q-1})+K*\log(\mathfrak{A}^{q+1})+D^q
\end{align}
where the $*$ denotes the convolution, and we have introduced the kernel function 
\begin{align}\label{ememememejjsjssjsjsjsjsndndndndn}
K(x)=\frac{1}{2\pi\cosh(x)}\,, \qquad d^q=\begin{cases}
1\qquad\qquad\quad q\neq p\\
\tanh^N(\frac{x}{2})\qquad p=q
\end{cases}
\end{align}
Grouping the indices into vectors of length $r-3$ and $(r-3)\times(r-3)$ matrices, we can rewrite the whole set of equations as
\begin{align}\label{emjsjjssj}
\boxed{\log \boldsymbol{\mathfrak{a}}
=
\log\boldsymbol{ d}
+
\boldsymbol{K}*\,\log\,\boldsymbol{ \mathfrak{A}}
+
\boldsymbol{D}.}
\end{align}
and 
\begin{align}
\boldsymbol{K}(x) = K(x)
\begin{bmatrix}
0      & 1      & 0      & \cdots & 0      & 0 \\
1      & 0      & 1      & \ddots &        & 0 \\
0      & 1      & 0      & \ddots & \ddots & \vdots \\
\vdots & \ddots & \ddots & \ddots & 1      & 0 \\
0      &        & \ddots & 1      & 0      & 1 \\
0      & 0      & \cdots & 0      & 1      & 0
\end{bmatrix}.
\end{align}
Note the following symmetry of the kernel, which will be essential in the following
\begin{align}
\boldsymbol{K}(x-y)=\boldsymbol{K}^T(y-x)
\end{align}
\subsubsection{Via different contours to excitations\label{emfjgngngngnnnnn}}
\begin{figure}

\begin{tikzpicture}[scale=1.1]

\begin{scope}

\draw[->] (0,-0.3) -- (0,3.2);
\draw[->] (0,0) -- (5.2,0);

\draw[dashed] (0,3) -- (5,3);
\draw[dashed] (0,1.5) -- (5,1.5);

\node[left] at (0,3) {$\pi$};
\node[left] at (0,1.5) {$\pi/2$};
\node[left] at (0,0) {$0$};
\node[below] at (5.05,0) {$\mathcal C_-$};

\draw[thick]
(0.2,2.92)
-- (2.2,2.92)
.. controls (2.55,2.92) and (2.75,3.12) ..
(3.0,3.12)
.. controls (3.25,3.12) and (3.45,2.92) ..
(3.8,2.92)
-- (5.0,2.92);

\draw[thick]
(0.2,2.92-3)
-- (2.2,2.92-3)
.. controls (2.55,2.92-3) and (2.75,3.12-3) ..
(3.0,3.12-3)
.. controls (3.25,3.12-3) and (3.45,2.92-3) ..
(3.8,2.92-3)
-- (5.0,2.92-3);

\fill (3.0,0) circle (1.6pt);

\node at (2.5,-0.55) {(a)};
\node at (4.7,3.15) {$\mathcal C_+$};

\end{scope}

\begin{scope}[xshift=7cm]

\draw[->] (0,-0.3) -- (0,3.2);
\draw[->] (0,0) -- (5.2,0);

\draw[dashed] (0,3) -- (5,3);
\draw[dashed] (0,1.5) -- (5,1.5);

\node[left] at (0,3) {$\pi$};
\node[left] at (0,1.5) {$\pi/2$};
\node[left] at (0,0) {$0$};

\draw[thick]
(0.2,1.42)
-- (2.2,1.42)
.. controls (2.55,1.42) and (2.75,1.62) ..
(3.0,1.62)
.. controls (3.25,1.62) and (3.45,1.42) ..
(3.8,1.42)
-- (5.0,1.42);

\fill (3.0,1.42) circle (1.6pt);

\node at (2.5,-0.55) {(b)};
\node at (4.7,1.65) {$\mathcal C$};

\end{scope}
\end{tikzpicture}
\caption{A possible contour of integration incorporating excitations \cite{Klumper:1992vt}\label{fig:Contour}}
\end{figure}
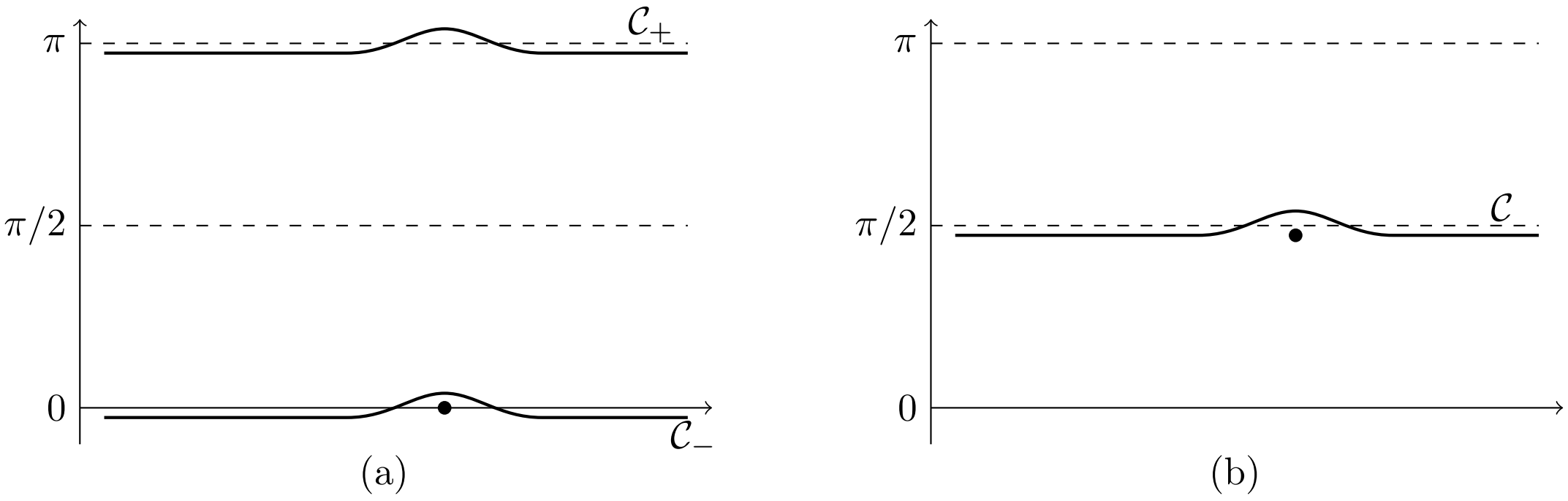

Now consider the case where we have an excited state. The function $\ell^q(x)$ is still analytic and of constant asymptotic, but will now possess a finite number of zeros located at some real $x_i$, which in turn induce that one of the functions $\mathfrak{A}^{q\pm 1}(x)$ has a zero at $x_i\pm \frac{\ri \pi}{2}$. These zeros prohibit us from evaluating the $\log$ of the functions in the functional equation. However, we can use a different contour to define the Fourier transform. Let's assume that there is one zero, $x_0$; the scheme is the same for all other zeros. Let us define the contour $\mathcal{C}$ to be just below the line $\operatorname{Im}x=\frac{\pi}{2}$ but then moving above, avoiding $x_0+\frac{\ri\pi}{2}$ from above and then going back below the line $\operatorname{Im}x=\frac{\pi}{2}$. The reason for this choice is simple: we can now differentiate the log of the equation and then Fourier transform the result along the path $\mathcal{C}$ since the shifted function $\mathfrak{a}^{q}(x\pm\frac{\ri\pi }{2})$ and the function $\mathfrak{A}^{q\pm 1}$ appearing in the functional equation will never be evaluated at the bad point as shown in figure~\ref{fig:Contour}. For the log derivative of the LHS of \eqref{w}, we have 
\begin{align}
\int_{\mathcal{C}} {\rm d}x\,&\left(\bigl[\ln(\ell(x-\frac{\ri\pi}{2}))\bigr]'+\bigl[\ln(\ell(x+\frac{\ri\pi}{2}))\bigr]'\right) \re^{-\ri \omega x}\\
&=\re^{(\pi/2)\omega}
\int_{\mathcal{C}_-} {\rm d}x\,\bigl[\ln(\ell(x))\bigr]' \re^{-\ri \omega x}
+
\re^{-(\pi/2)\omega}
\int_{\mathcal{C}_+} {\rm d}x\,\bigl[\ln(\ell(x))\bigr]' \re^{-\ri \omega x}\\
&=
\left(\re^{(\pi/2)\omega}+\re^{-(\pi/2)\omega}\right)
\int_{\mathcal{C}} {\rm d}x\,\bigl[\ln(\ell(x))\bigr]' e^{-\ri \omega x}.
\end{align}
In the last step, we have noted that the function $\log(\ell^{q})$ is analytic between $\mathcal{C}_{\pm}$, hence, both contour integrals can be shifted backward to $\mathcal{C}$ by Cauchy's theorem.
Now we can derive \eqref{emjsjjssj} in the same way as we did for the ground state, except that the convolution is defined over the contour $\mathcal{C}$
\begin{align}
(f*g)(x)=\int_{\mathcal{C}} {\rm{d}}y\, f(x-y)g(y)
\end{align}
This works as long as we have a finite number of zeros on the real line.  
\subsubsection{The NLIE in the scaling limit}
Recall, we have 
\begin{align*}
\log \boldsymbol{\mathfrak{a}}
=
\log\boldsymbol{ d}
+
\boldsymbol{K}*\,\log\,\boldsymbol{ \mathfrak{A}}
+
\boldsymbol{D}.
\end{align*}
The system size enters in a single place: in the driving term $d^p(x)=\tanh^N(x/2)$  at
level $q=p$,
\begin{align}
\log d^p(x) = N\log\Bigl|\tanh\Bigl(\frac{x}{2}\Bigr)\Bigr|
 = -2N\!\!\sum_{n\ \mathrm{odd}}\frac{\re^{-n|x|}}{n}
 = -2N\re^{-|x|}\bigl(1+O(\re^{-2|x|})\bigr)\,,
\end{align}
so the driving term depends on $N$ and $x$ only through the combination
$|x|-\log N$, up to corrections of relative order $N^{-2}$. This yields three
regimes:
\begin{itemize}
\item[(i)] We first consider the region $|x|\ll\log N$. In this regime, $N\re^{-|x|}\to\infty$, so the driving term $d^p$ becomes very small. More precisely,
\[
\log d^p=N\log|\tanh(x/2)|\longrightarrow-\infty.
\]
As a consequence, $\mathfrak a^p\to0$ and $\mathfrak A^p=1+\mathfrak a^p\to1$. Thus, the level $q=p$ is effectively switched off: the driving term becomes so strongly negative that it forces $\mathfrak a^p$ to vanish, independently of the neighbouring levels.

For the ground state (we assume analogous behaviour for the excited states), the functions $\mathfrak A^q$ become approximately constant throughout this region. Although the logarithmic derivative of $\mathfrak a^p$ itself need not be small, its contribution to the differentiated convolution equations is suppressed by the factor $\mathfrak a^p/\mathfrak A^p$, since $(\log\mathfrak A^p)'=(\mathfrak a^p/\mathfrak A^p)(\log\mathfrak a^p)'$. Under the assumption of a contractive ground-state NLIE, this suppression propagates to the neighbouring levels, giving rise to the plateau.  

To determine these constants, we substitute the constant values into the NLIEs. Since $\int K=\tfrac12$, the convolution terms simplify, and we recover the same algebraic equations as in the braid limit, but with the additional condition $\mathfrak A^p=1$:
\begin{align}
\bigl(\mathfrak a^{q}\bigr)^{2}
&=\mathfrak A^{q-1}\mathfrak A^{q+1}
\qquad q\neq p,
\qquad
\mathfrak A^{0}=\mathfrak A^{r-2}=1,
\qquad
\mathfrak A^{p}=1.
\label{eq:plateau-Ysystem}
\end{align}

The additional condition $\mathfrak A^p=1$ has an important consequence: it separates the system into two independent parts, one with $q<p$ and the other with $q>p$. Indeed, the equation at $q=p$ is the only one that directly couples $\mathfrak A^{p-1}$ and $\mathfrak A^{p+1}$. Since the value at $q=p$ is already fixed by the driving term, this equation is no longer used to determine the plateau values on either side. Each part can therefore be solved separately, in the same way as the constant system in the braid limit.

The resulting plateau values are
\begin{equation}\label{eq:plateau-values}
\begin{alignedat}{3}
1\le q\le p-1:\quad&
\mathfrak a^{q}
=\frac{\sin(q\sigma)\sin\bigl[(q+2)\sigma\bigr]}{\sin^{2}\sigma},
&\qquad&
\mathfrak A^{q}
=\frac{\sin^{2}\bigl[(q+1)\sigma\bigr]}{\sin^{2}\sigma},
\\[2pt]
p+1\le q\le r-3:\quad&
\mathfrak a^{q}
=\frac{\sin\bigl[(q-p)\tau\bigr]\sin\bigl[(q-p+2)\tau\bigr]}{\sin^{2}\tau},
&\qquad&
\mathfrak A^{q}
=\frac{\sin^{2}\bigl[(q-p+1)\tau\bigr]}{\sin^{2}\tau}.
\end{alignedat}
\end{equation}
Here, the angles $\sigma=g\pi/(p+2)$ and $\tau=t\pi/(r-p)$ are determined independently by the boundary conditions of the two parts, with $g=1,\dots,p+1$ and $t=1,\dots,r-p-1$. Unlike in the braid limit, where a single angle parametrises the entire solution, the plateau is therefore described by two independent angles, reflecting the separation of the system at $q=p$.

\item[(ii)] $|x|\gg\log N$: here $N\re^{-|x|}\to0$ and $d^p\to1$. The driving term is
absent and the $\mathfrak a^q$ take the braid values determined in section \ref{emmmmmmsssssnn}.
\item[(iii)] $|x|=\log N+O(1)$: the crossover. Setting $x=\pm(\tilde x+\log N)$ the
factor $N$ is absorbed and
\begin{align}
d^p_\pm( x):=\lim_{N\to\infty}d^p\bigl(\pm(x+\log N)\bigr)
 =\exp\bigl(-2\re^{-x}\bigr)\,,
\end{align}
the same profile for both signs.
\end{itemize}
These three profiles can be sketched as follows (take here $q<p$)

\begin{center}
\resizebox{\linewidth}{!}{%
\begin{tikzpicture}[scale=0.8]
\fill[black!6]  (-2.2,-0.25) rectangle (2.2,4.35);
\fill[blue!8]   (-4.6,-0.25) rectangle (-2.2,4.35);
\fill[blue!8]   ( 2.2,-0.25) rectangle ( 4.6,4.35);

\draw[->] (-7.4,0) -- (8.0,0) node[below] {$x$};
\draw[->] (0,-0.25) -- (0,4.7);
\node[anchor=south east,font=\footnotesize] at (-0.1,4.35) {$a_q(x)$};
\node[left,font=\footnotesize] at (-0.1,-0.18) {$0$};

\draw[very thick,domain=-7.4:0,samples=250,smooth]
   plot (\x,{2.6*exp(-2*exp(-(abs(\x)-3.4))});
\draw[very thick,domain=0:7.4,samples=250,smooth]
   plot (\x,{3.6*exp(-2*exp(-(abs(\x)-3.4))});
\draw[very thick,red!70!black,dashed,domain=-7.4:0,samples=250,smooth]
   plot (\x,{1.1+0.8/(1+exp(-1.7*(abs(\x)-3.4)))});
\draw[very thick,red!70!black,dashed,domain=0:7.4,samples=250,smooth]
   plot (\x,{1.1+1.6/(1+exp(-1.7*(abs(\x)-3.4)))});

\draw[gray,dotted,thick] (-7.2,2.6) -- (0,2.6);
\draw[gray,dotted,thick] (-7.2,1.9) -- (0,1.9);
\draw[gray,dotted,thick] (0,3.6) -- (7.4,3.6);
\draw[gray,dotted,thick] (0,2.7) -- (7.4,2.7);
\draw[gray,dotted,thick] (-7.2,1.1) -- (7.4,1.1);

\node[right,font=\footnotesize] at (7.5,3.6)
  {$\dfrac{\sin^{2}\bigl((p+1)\theta_{+}\bigr)}{\sin^{2}\theta_{+}}-1$};
\node[right,font=\footnotesize] at (7.5,2.7)
  {$\dfrac{\sin^{2}\bigl((q+1)\theta_{+}\bigr)}{\sin^{2}\theta_{+}}-1$};
\node[right,font=\footnotesize] at (7.5,1.1)
  {$\dfrac{\sin^{2}\bigl((q+1)\sigma\bigr)}{\sin^{2}\sigma}-1$};
\node[left,font=\footnotesize] at (-7.3,2.6) {same with $\theta_{-}$};
\node[left,font=\footnotesize] at (-7.3,1.9) {same with $\theta_{-}$};

\draw[dashed] (-3.4,-0.25) -- (-3.4,4.35);
\draw[dashed] ( 3.4,-0.25) -- ( 3.4,4.35);
\node[below,font=\small] at (-3.4,-0.3) {$-\log N$};
\node[below,font=\small] at ( 3.4,-0.3) {$+\log N$};

\node[font=\small\bfseries] at (0,4.85+1)    {(i) plateau};
\node[font=\small\bfseries] at (-3.4,4.85+1) {(iii) kink};
\node[font=\small\bfseries] at ( 3.4,4.85+1) {(iii) kink};
\node[font=\small\bfseries] at (-6.2,4.85+1) {(ii) braid $\theta_{-}$};
\node[font=\small\bfseries] at ( 6.2,4.85+1) {(ii) braid $\theta_{+}$};

\node[font=\small,anchor=south] at (-6.0,2.65) {$a_p$};
\node[red!70!black,font=\small,anchor=north] at (-5.9,1.85) {$a_q,\ q\neq p$};

\node[font=\footnotesize,align=center] at (0,0.62)
   {$a_p\equiv 0$\\[-2pt]{\footnotesize level $p$ switched off}};

\draw[<->,thick] (3.4,-0.95) -- (5.6,-0.95)
   node[midway,below,font=\footnotesize] {$\tilde x=x-\log N$};
\draw[<->,thick] (-5.6,-0.95) -- (-3.4,-0.95)
   node[midway,below,font=\footnotesize] {$\tilde x=-x-\log N$};

\end{tikzpicture}%
}
\end{center}

This scaling region is the one that matters.  In the plateau and in the far region, the
auxiliary functions are constant, so we have already control over them. However, the scaling region moves with $\log(N)$. To capture this, we move to a ``co-moving'' frame and define the scaled functions
\begin{align}\label{emememsmskfngngngn}
a^q_\pm( x):=\lim_{N\to\infty}\mathfrak a^q\bigl(\pm(x+\log N)\bigr)\,,
\qquad
A^q_\pm( x):=1+a^q_\pm( x)\,,
\end{align}
In this scaling limit the NLIE take the form 
\begin{align}
\log(a^q_\pm)=\log(d^q_\pm)+K*\log(A^{q-1}_\pm)+K*\log(A^{q+1}_\pm)+D^{q}_\pm
\end{align}
The integration constants can again be determined by the asymptotic
\begin{align}
D^q_\pm =\log(a^q_\pm (\infty))-\frac{1}{2}\log(A^{q-1}_\pm (\infty))-\frac{1}{2}\log(A^{q+1}_\pm (\infty))
\end{align}

\subsubsection{The finite size part}
In the same way as done in section \ref{unfjfdhjjllllllllljjjjjoooo}, we can also use the method therein starting from \eqref{emskskkfnfnfnfnfnnnn}  to get,
\begin{align}
\log(\mathfrak{b}^q)=K*\log(\mathfrak{A}^{q})+C^q
\end{align}
Here the convolution is taken along the real axis for the ground state and along the contour \(\mathcal C\) of §\ref{emfjgngngngnnnnn} for an excited state. The integration constants can be obtained from the asymptotic limits $u\to \pm \ri \infty$: 
\begin{align}
\log\mathfrak{b}^q_\infty
=
\frac{1}{2}\,\log\, \mathfrak{A}^q_\infty
+
C^q.
\end{align}
Note that here $\mathfrak{A}_\infty=1+\mathfrak{a}_\infty=1+t^{(p,q)}(\pm\ri\infty)$ and we have already obtained the braid limit values of $t^{(p,q)}_{\ri \infty}$ in section~\ref{emmmmmmsssssnn}. 

Now, we are finally in a position to evaluate $\mathfrak{b}^p$, which gives us access to the finite size corrections.  For the excited states, the integration limits in the following expressions are understood as the endpoints of the corresponding deformed integration contours.
We start by 
\begin{align}
\log(\mathfrak{b}^p)(x)=&\frac{1}{2\pi}\int^{\infty}_{-\infty}{\rm d}y \, \frac{\log(\mathfrak{A}^{p})(y)}{\cosh(x-y)}+C^p\notag\\
=&\frac{1}{2\pi}\int^{\infty}_{0}{\rm d}y \, \frac{\log(\mathfrak{A}^{p})(y)}{\cosh(x-y)}+\frac{1}{2\pi}\int^{0}_{-\infty}{\rm d}y \, \frac{\log(\mathfrak{A}^{p})(y)}{\cosh(x-y)}+C^p\notag\\
=&\frac{1}{2\pi}\int^{\infty}_{-\log(N)}{\rm d}y \, \frac{\log(\mathfrak{A}^{p})(y+\log(N))}{\cosh(x-(y+\log(N)))}+\frac{1}{2\pi}\int^{\log(N)}_{-\infty}{\rm d}y \, \frac{\log(\mathfrak{A}^{p})(y-\log(N))}{\cosh(x-(y-\log(N)))}+C^p\notag\\
=&\frac{1}{2\pi}\int^{\infty}_{-\log(N)}{\rm d}y \, \left[\frac{\log(\mathfrak{A}^{p})(y+\log(N))}{\cosh(x-(y+\log(N)))} +\frac{\log(\mathfrak{A}^{p})(-y-\log(N))}{\cosh(x+y+\log(N))}\right]+C^p\notag\\
\approx &\frac{\re^x}{\pi N}\int^{\infty}_{-\infty}{\rm d}y \,\re^{-y} \,\log(A^{p}_+)(y) +\frac{\re^{-x}}{\pi N}\int^{\infty}_{-\infty}{\rm d}y \,\re^{-y} \,\log(A^{p}_-)(y)+C^p\label{emsjnrnfnfnfnndjdnn}
\end{align}

\subsubsection{Evaluation of the NLIE}
It turns out that the finite-size part for $q=p$ can actually be evaluated analytically due to the highly symmetric kernel $\boldsymbol{K}(x)=\boldsymbol{K}^T(\pm x)$. Clearly, the problem is the evaluation of the convolution integral. However, we can make the convolution drop out completely. The calculation makes use of the fact that: 
\begin{equation}\label{emjdjsjsjsjssjjjsjjjddddndnndd}
\begin{aligned}
&\sum^{r-3}_{q=1}\int^{\infty}_{-\infty}\, {\rm d}x\, \Bigl[\big(\log(a^q_\pm)\big)'(x)\log(A^q_\pm)(x)-\log(a^q_\pm)(x)\big(\log(A^q_\pm)\big)'(x)\Bigr]\\
&=\sum^{r-3}_{q=1}\, \int^{\infty}_{-\infty}\,{\rm d}x \, \Bigl[\big(\log(d^q_\pm)\big)'(x)\, \log(A^q_\pm)(x)-(\log(d^q_\pm)(x)+D^q_\pm)\big(\log(A^q_\pm)\big)'(x)\Bigr]
\end{aligned}
\end{equation}
Now we have that $\log(d^q_\pm)(x)=-2\re^{-x}\delta_{p,q}$ and the RHS of \eqref{emjdjsjsjsjssjjjsjjjddddndnndd} evaluates to 
\begin{equation}\label{mkerkemrker}
\begin{aligned}
&\sum^{r-3}_{q=1}\, \int^{\infty}_{-\infty}\,{\rm d}x \, \Bigl[\big(\log(d^q_\pm)\big)'(x)\, \log(A^q_\pm)(x)-(\log(d^q_\pm)(x)+D^q_\pm)\big(\log(A^q_\pm)\big)'(x)\Bigr]\\=&
4\int^{\infty}_{-\infty}\, {\rm d}x \, \re^{-x}\log(A^p_\pm)(x)-\sum^{r-3}_{q=1}\, D^q_\pm\, \left.\log(A^q_\pm)\right|^{x=\infty}_{x=-\infty}
\end{aligned}
\end{equation}
Note that the first term is exactly the one we have in the finite-size correction in \eqref{emsjnrnfnfnfnndjdnn}. Hence, we reshuffle to express this term as 
\begin{equation}
\begin{aligned}
\int^\infty_{-\infty}&{\rm d}x \,\re^{-x}\, \log(A^p_\pm)(x)=\frac{1}{4}\sum^{r-3}_{q=1}\, \int^{\infty}_{-\infty} {\rm d }x \Bigl[\log(a^q_\pm)'(x)\log(A^q_\pm)(x)-\log(a^q_\pm)(x)\log(A^q_\pm)'(x)\Bigr]\\&+\frac{1}{4}\sum^{r-3}_{q=1}\, D^q_\pm\, \left.\log(A^q_\pm)\right|^{x=\infty}_{x=-\infty}
\end{aligned}
\end{equation}
We now turn to the so-called dilogarithm trick, which allows us to evaluate the first integral through the change of variables \(x\mapsto a^q_\pm(x)\). We denote by \(\gamma_{q,\pm}\) the oriented curve traced out by \(a^q_\pm(x)\) as \(x\) runs from \(-\infty\) to \(\infty\). Importantly, the possible initial and terminal points of these curves are already known, as they are determined by the solutions of the braid limits \(\lim_{x\to\pm\infty}a^q_\pm(x)\). At first sight, evaluating the resulting contour integrals might appear to require detailed knowledge of the potentially complicated trajectories \(\gamma_{q,\pm}\). Remarkably, however, this is not necessary. Once the initial branches of the logarithms are fixed and analytically continued along the curves, the integrals depend only on their endpoints and their homotopy classes in \(\mathbb C\setminus\{0,-1\}\). The latter encode how the curves wind around the two branch points, including the order in which these windings occur.  How a path moves and encircles the branch points simply reflects how the zeros
of \(a^q_\pm\) and \(A^q_\pm=1+a^q_\pm\) are avoided. Recall that the
excitations are labelled by these zeros, and that in deriving the integral
equations we deliberately deformed the contour to avoid them. We thus have a
mirroring: the pattern of zeros that characterises an excited state
reappears, in the language of paths, as its winding data. The detailed geometry of the trajectories is irrelevant; only their topological information matters. We now make this statement precise. Performing the substitution, we obtain
\begin{equation}
\begin{aligned}
\int^\infty_{-\infty}{\rm d}x \,\re^{-x}\, \log(A^p_\pm)(x)=&\frac{1}{4}\sum^{r-3}_{q=1}\, \int_{\gamma_{q,\pm}} {\rm d }a^q_\pm\, \Bigl[\frac{\log(1+a^q_\pm)}{a^q_\pm}-\frac{\log(a^q_\pm)}{1+a^q_\pm}\Bigr]\\\qquad \qquad &+\frac{1}{4}\sum^{r-3}_{q=1}\, D^q_\pm\, \left.\log(A^q_\pm)\right|^{x=\infty}_{x=-\infty}\,.
\end{aligned}
\end{equation}
Since the curves $\gamma_{q,\pm}$ may wind around
$a=0$ and $a=-1$, the logarithms appearing in these
integrals require a careful specification of their branches. This substitution is also called the ``dilog-trick'' as the resulting integral is indeed a \emph{total derivative} of the dilogarithm \cite{Zagier:2007knq}
\begin{align}
L(x)=-\frac{1}{2}\int^x_0\, {\rm d}t \left(\frac{\log(1-t)}{t}+\frac{\log(t)}{1-t}\right)
\end{align}
We have 
\begin{align}
\frac{{\rm d}}{{\rm d}a}L\left(\frac{a}{1+a}\right)= \frac{1}{2}\left( \frac{\log(1+a)}{a}-\frac{\log(a)}{1+a}\right)
\end{align}
Using the following property of the dilog function 
\begin{align}
L\left(\frac{a}{1+a}\right)=L\left(1-\frac{1}{1+a}\right)=L(1)-L\left(\frac{1}{1+a}\right)
\end{align}
We obtain
\begin{equation}
\begin{aligned}
\int_{-\infty}^{\infty} dx\,e^{-x}\log(A^p_\pm)(x)
={}&-\frac12\sum_{q=1}^{r-3}
\left[
L_{u\circ\gamma_{q,\pm}}
\left((A^q_\pm(+\infty))^{-1}\right)
-
L\left((A^q_\pm(-\infty))^{-1}\right)
\right]
\\
&+\frac14\sum_{q=1}^{r-3}D^q_\pm
\left[
\log_{\gamma_{q,\pm}}(A^q_\pm(+\infty))
-
\log(A^q_\pm(-\infty))
\right],
\end{aligned}
\end{equation}
where $u(a)=1/(1+a)$ and
$L_{u\circ\gamma_{q,\pm}}$ denotes the value of
the Rogers dilogarithm obtained by analytic
continuation of its initial value along the
image curve $u\circ\gamma_{q,\pm}$.
Analogously, $\log_{\gamma_{q,\pm}}$ denotes
the analytic continuation of the initial
logarithm germ along $\gamma_{q,\pm}$ (a step correcting our sloppy treatment of the logarithm in \eqref{mkerkemrker}). Substituting into the finite-size corrections
\eqref{emsjnrnfnfnfnndjdnn}, we obtain
\begin{equation}
\begin{aligned}
\log(\mathfrak{b}^p)(x)\asymp\;&
\frac{1}{2\pi N}
\sum_{\epsilon=\pm}\re^{\epsilon x}
\Bigg\{
-\sum_{q=1}^{r-3}
\left[
L_{u\circ\gamma_{q,\epsilon}}
\left((A^q_\epsilon(+\infty))^{-1}\right)
-
L_{u\circ\gamma_{q,\epsilon}}\left((A^q_\epsilon(-\infty))^{-1}\right)
\right]
\\
&\qquad
+\frac12\sum_{q=1}^{r-3}D^q_\epsilon
\left[
\log_{\gamma_{q,\epsilon}}
(A^q_\epsilon(+\infty))
-
\log_{\gamma_{q,\epsilon}}(A^q_\epsilon(-\infty))
\right]
\Bigg\}+C^p.
\end{aligned}
\label{eq:fss}
\end{equation}
Let us inspect this formula: provided we can fix the analytic continuation explicitly, the finite-size corrections are fully determined by the terminal values of $A$ together
with the constants $D$ and $C$, since the latter can themselves be expressed through the terminal
values, they are a function of the terminals alone. Recall from the previous sections that the terminal values are given by 
\begin{equation}
\begin{aligned}
  A^{q}(+\infty)\;&=\;\frac{\sin^{2}\!\big[(q+1)\theta\big]}{\sin^{2}\theta},\\[1ex]
  A^{q}(-\infty)\;&=\;
  \begin{cases}
    \dfrac{\sin^{2}\!\big[(q+1)\sigma\big]}{\sin^{2}\sigma}, & 1\le q\le p-1,\\[3.0ex]
    1, & q=p,\\[1.5ex]
    \dfrac{\sin^{2}\!\big[(q-p+1)\tau\big]}{\sin^{2}\tau}, & p+1\le q\le r-3,
  \end{cases}
\end{aligned}
\label{eq:term}
\end{equation}
together with the closure conditions $A^{0}\equiv A^{r-2}\equiv1$, which quantise the three angles to
\begin{equation}
  \theta=s\,\frac{\pi}{r},\qquad
  \sigma=\bar s\,\frac{\pi}{p+2},\qquad
  \tau=t\,\frac{\pi}{r-p},
  \qquad
  1\le s\le r-1,\quad 1\le \bar s\le p+1,\quad 1\le t\le r-p-1 ,
  \label{eq:angles}
\end{equation}
each admissible triple together with the homotopy labelling one eigenvalue of the hierarchy.  At this stage, all the necessary ingredients are in place: the finite-size corrections have been expressed in terms of the known terminal values and the homotopy classes of the curves traced out by the solutions \(a^q_\pm\). It remains to characterize these homotopy classes in terms of their winding data, substitute the admissible values, and evaluate the resulting sums using suitable dilogarithm identities. The basic idea of this calculation is sketched in Section~\ref{app:lattice-terminal}. The argument follows \cite{Klumper:1992vt} for the full details.  Here in the main text, we simply state the final result.

Together with the winding angle $\Winding\in \pi \mathbb{Z}$, parametrising the homotopy (introduced in the Appendix below), the three angles in \eqref{eq:angles} are subject to two constraints which leave only $s$ and $t$ free:
\begin{equation}
  \Winding=(t-s)\pi,\qquad
  \bar s=s-t+2n+1,\qquad
  n=\Big\lfloor\frac{s-t}{p}\Big\rfloor,\qquad
  \nu=s-t-np .
  \label{eq:labels}
\end{equation}
Note that the $\bar s$ of \eqref{eq:labels} is an unrestricted integer whose winding number is $n$.
Its representative in the fundamental range of \eqref{eq:angles} is $\bar s-(p+2)n=\nu+1$.

 As recalled, conformal invariance predicts for a
cylinder of circumference $N$ that
\begin{equation}
  \log\Lambda\asymp -N E_{\infty}-\frac{2\pi v_{\rm F}}{N}X_{\rm eff},
  \qquad
  X_{\rm eff}=-\frac{c}{12}+\Delta+\bar\Delta+{\tt L}+\bar{{\tt L}} ,
  \label{eq:cft}
\end{equation}
and the terminal-value formula \eqref{eq:fss} evaluates for a class of states to
\begin{equation}
  \boxed{\;
  X_{\rm eff}(s,t)=\frac{\bar s^{2}}{2(p+2)}+\frac{t^{2}}{2(r-p)}-\frac{s^{2}}{2r}-\frac14-n(n+1),
  \;}
  \label{eq:Xeffres}
\end{equation}
with $\bar s$ and $n$ as in \eqref{eq:labels}.  Its minimum, attained at $s=t=1$ and ${\tt L},\bar{{\tt L}}=0$, fixes the central
charge, and the remainder the conformal weights:
\begin{equation}
  \boxed{\;
  c=\frac{3p}{p+2}\left[1-\frac{2(p+2)}{r(r-p)}\right],\;}
  \qquad
  \boxed{\;
  \Delta=\bar\Delta=\frac{\big[rt-(r-p)s\big]^{2}-p^{2}}{4pr(r-p)}+\frac{\nu(p-\nu)}{2p(p+2)} .\;}
  \label{eq:cres}
\end{equation}
For $p=1$ the weights \eqref{eq:cres} are those of the unitary Virasoro minimal series
$M(r-1,r)$, for $p=2$ those of the $N=1$ superconformal minimal series, and for general $p$ the
models on this critical line can be associated with the diagonal $su(2)$ coset
\begin{equation}
  \frac{\widehat{su}(2)_{r-p-2}\otimes\widehat{su}(2)_{p}}{\widehat{su}(2)_{r-2}},
  \qquad r\ge p+3\,.
\end{equation}
Two remarks are in order concerning the status of the general identification. Although the agreement of
the central charge and of the complete set of primary conformal weights is highly
compelling, our calculation relies on two inputs that we have not derived: the
conjectured structure of the zeros of the transfer-matrix eigenvalues, and the
homotopy classes in $\mathbb{C}\setminus\{0,-1\}$ of the curves traced by the
auxiliary functions $\mathfrak{a}_q$. 
Second, one would in principle need to classify and count all admissible
configurations at each level in order to determine the degeneracies, and hence
the characters of the conformal modules associated with each primary state. This
would ultimately allow one to reconstruct the full torus partition function,
rather than merely its leading exponents. Such an analysis lies well beyond the
scope of this introduction, and the author is not 
aware of any reference in the literature. We do not pursue it here.

\subsection{Summary and further reading\label{sec:further}}
Let us summarize what the preceding analysis has established. Starting solely from the Boltzmann weights of the RSOS$(1,1)$ model, we derived the functional relations satisfied by the fused transfer matrices, reformulated the associate functional relations for the eigenvalues as non-linear integral equations, took the scaling limit, 
and, under the assumptions concerning the zero structure and winding behaviour discussed above, evaluated the finite-size corrections using the dilogarithm trick. From the $1/N$ corrections to the corresponding eigenvalues, we extracted the central charge and conformal weights. For $p=1$, the resulting conformal weights reproduce precisely the complete Kac table of the unitary minimal model $M(r-1,r)$, comprising $\tfrac12(r-1)(r-2)$ weights and no others. This provides strong evidence that the scaling limit of the critical RSOS$(1,1)$ model is described by the corresponding unitary minimal conformal field theory.

It is remarkable how much could be extracted from such elementary starting data: the critical RSOS models are defined entirely through local rules on a lattice of heights, with no reference to a continuum field theory. Yet the exact central charge and the complete set of primary conformal weights emerge as rational numbers from sums of dilogarithms evaluated at algebraic arguments. The essential ingredients are the Yang--Baxter equation, the algebraic structure of the Y-system, and analytic information about the zeros of the transfer-matrix eigenvalues. Moreover, the same Y-systems and dilogarithm identities arise in the thermodynamic Bethe ansatz, explaining the close parallel between the lattice and TBA approaches. This illustrates a central lesson of integrability: the critical spectrum of a lattice model can be accessed through controlled, exact calculations, while much of the structure of the continuum theory is already encoded in the functional relations of the underlying lattice model.

In the same spirit many other models have been studied. 
The existing literature on the continuum and scaling limits of integrable lattice models is
vast, and a comprehensive review lies well beyond the scope of this manuscript. Hence, we will not try to give an exhaustive overview about the literature. Instead, we highlight for the interested reader several recent research directions that either connect directly to RSOS lattice models or introduce new integrable techniques for establishing scaling limits.

\paragraph{Dynamical quantum groups and Felder's $R$-matrix.}
In these notes we have only studied the critical RSOS models whose Boltzmann weights contain trigonometric functions. It is possible to extend this to elliptic functions. The mathematical structure underlying integrable face models
links to the theory of dynamical quantum groups.
A fundamental development in this direction was Felder's
introduction of elliptic quantum groups and dynamical
$R$-matrices, which satisfy the dynamical version of the
Yang--Baxter equation
\cite{Felder:1994pb,Felder:1994be}.
The corresponding representation theory and algebraic
Bethe ansatz were developed in
\cite{FelderVarchenko1996Representations,
Felder:1996xym}.
The general mathematical framework of dynamical quantum
groups, including the classification of solutions of the
quantum dynamical Yang--Baxter equation and their
algebraic interpretation, was subsequently established in
\cite{EtingofVarchenko1998Dynamical,
EtingofVarchenko1999Exchange}.
Further developments include the formulation in terms
of quasi-Hopf algebras and dynamical twists
\cite{Jimbo:1999zz}.
For a systematic mathematical introduction to dynamical
Yang--Baxter equations and their representation-theoretic
structures, see \cite{Etingof:2001lectures}. Also see for recent developments \cite{Felder:2020tct}, \cite{Ren:2023mtn}.

\paragraph{Topological defects and connection to generalized symmetries.}
A very interesting research area is the explicit construction of lattice analogues of CFT topological defect lines. Starting from the Ising model \cite{Aasen:2016dop}, topological defects in two-dimensional classical lattice models have been constructed
\cite{Aasen:2020jwb} by making use of fusion categories
as the underlying mathematical structure of the lattice models. If the model is critical and described by a CFT, the lattice defects become the corresponding conformal field theory defects in the scaling limit \cite{Buican:2017rxc}. An exhaustive construction of all topological defects in minimal-model CFTs has been conjectured for RSOS models in \cite{Belletete:2020gst}. Explicit integrable constructions and numerical verifications using inhomogeneous RSOS models
have been carried out \cite{Sinha:2023hum,Sinha:2025jhh,Pearce:2024udz}.
The inhomogeneities can be varied, allowing the study of renormalization-group flows between defect fixed points \cite{Tavares:2024vtu}; related
constructions and numerical tests have now been extended to non-unitary
minimal-model CFTs \cite{Sinha:2026icc}.
Because these topological lines can have non-invertible fusion rules, they naturally
belong to the modern framework of generalized, and in particular
non-invertible, symmetries.

\paragraph{Fusion hierarchies beyond the $A$ series.}
In this manuscript, we have made extensive use of the fusion hierarchy of the RSOS$(p,q)$ models based on the adjacency graph associated with the Dynkin diagram $A_L$. The extension of integrable face models beyond the elementary $A$-type
adjacency graphs has a long history. Pasquier already introduced critical models
labelled by $A$--$D$--$E$ Dynkin diagrams, and Zhou, Pearce and collaborators
constructed fusion hierarchies and functional relations for $A$--$D$--$E$
and dilute $A$ models
\cite{Pasquier:1986jc,Zhou:1994er,Zhou:1995tp}. Furthermore, the scaling limits of fusion hierarchies of RSOS models based on affine algebras have also been studied recently \cite{Morin-Duchesne:2018apx,Morin-Duchesne:2019cnv,Morin-Duchesne:2021vvv}.

\paragraph{Correlation functions}
We have not touched upon the topic of the exact computation
of lattice correlation functions using integrability techniques,
including at finite system sizes, although it is a particularly
beautiful and interesting subject. See, for example, 
\cite{Kitanine:1998oii,Kitanine:2000srg,
Gohmann:2004ja,Boos:2004tp,
Boos:2006mq,Jimbo:2008kn} and the references therein.  In the concrete case of face models, local height probabilities were obtained with corner transfer
matrices~\cite{Andrews:1984af,Date:1987wy}, multi-point correlations with vertex
operators~\cite{Foda:1993fg,Lukyanov:1996qs}.
In recent years exact local observables have become increasingly accessible.
The factorization of correlation functions familiar from vertex-model and
higher-spin-chain techniques
\cite{Boos:2004tp,Ribeiro:2016yjo}
has been adapted to interaction-round-a-face models.
Functional relations for reduced density matrices have been calculated and used to derive
short-distance RSOS correlations \cite{Frahm:2021ugl,Westerfeld:2023mjr,Tavares:2024xar}.
Related work has formulated conjectural representation-independent factorization relations for
Temperley--Lieb observables in spin and anyonic chains
\cite{Fukai:2023qvx}. Furthermore, entanglement properties near RSOS
critical points have been investigated, exposing the roles of operator content, boundary conditions,
and unusual corrections to scaling \cite{Calabrese:2004eu,Cardy:2010zs,DeLuca:2012xd}. The possibility to realise the anyonic chains on a quantum simulator have also been recently explored \cite{Roy:2024xdi}.

\paragraph{New integrable anyonic chains.}
We have introduced the fact that each RSOS model has an associated anyonic chain. Recent work has expanded the catalogue of Yang--Baxter integrable constrained
and anyonic chains, including models associated with the Haagerup fusion
category and broader families constructed from Temperley--Lieb projectors
\cite{Corcoran:2024eeh,Blakeney:2025ext,Blakeney:2026xsp}.

\paragraph{Finite-size spectrum analysis via integrable techniques.}
In recent decades, new possible scaling limits have been identified.
In these notes, we have obtained CFTs with discrete spectra, meaning that the conformal dimensions take discrete values. Remarkably, a lattice model with a finite-dimensional local state space need not have a
compact CFT as its continuum limit \cite{Essler:2005ag}. One instance of such a behaviour is the antiferromagnetic transition of
the square-lattice Potts model. The associated staggered vertex formulation
exhibits an infinite tower of states with strong logarithmic corrections to the scaling dimensions which can be interpreted as evidence for a continuous component in
the spectrum of scaling dimensions
\cite{Jacobsen:2005xz,Ikhlef:2008zz}.
A subsequent analysis of an integrable staggered spin chain \cite{Ikhlef:2011ay} relates it to the black-hole
CFT introduced by Witten \cite{Witten:1991yr}.

An important tool in this programme is the correspondence between ordinary
differential equations and integrable models \cite{Dorey:1998pt}. See \cite{Dorey:2007zx} for a pedagogical review.
Combining this correspondence with Bethe-ansatz and finite-size analyses, a particularly detailed
quantitative picture of the scaling spectrum and a precise
identification of the continuum field theory have been achieved
\cite{Bazhanov:2019xvy,Bazhanov:2020dlm}.
Complementary analyses employing non-linear integral equations have also been
carried out \cite{Frahm:2013cma,Candu:2013fva,Azhari:2024adj}. Boundary and surface critical behaviour has also been investigated 
\cite{Robertson:2020imc,Frahm:2021ohj,Frahm:2022gtk,Frahm:2023ery,Frahm:2024mqp}. Extensions to higher-rank models exhibit multiple non-compact degrees of freedom \cite{Vernier:2014uja,Vernier:2016xha,Frahm:2023lpe,Frahm:2025emg}.
A particularly instructive physical application concerns the collapse of two-dimensional polymers \cite{VernierJacobsenSaleur2015}.

\subsection{Appendix: Evaluation of the terminal formula}\label{app:lattice-terminal}

\paragraph{Step 1: the winding assumption and constructing the auxiliary path.}
The boundary terms in \eqref{eq:fss} involve the multivalued functions
$L\big(a/(1+a)\big)$, $\log a$ and $\log A$, with branch points at
$a=0$ and $a=-1$. These functions are analytically continued along the
curves $x\mapsto a^{q}(x)$ from $x=-\infty$ to $x=+\infty$.
Their resulting values depend only on the end points and the homotopy
classes of these curves. Following Kl\"umper and Pearce, we make the
following empirical assumption concerning the primary excitations.

\paragraph{Assumption I (general winding pattern).}
For any primary excitation, the successive loops of each true curve
$x\mapsto a^{q}(x)$ encircle the branch points $0$ and $-1$ alternately,
always in the clockwise sense, up to an initial turn around the
starting point $a^{1}=0$, which changes no term of \eqref{eq:fss}.\\

Since only the homotopy class of each curve is relevant, we need not
determine its precise dependence on $x$. Instead, we seek an auxiliary
path with the same end points and winding behaviour, along which the
analytic continuation can be performed in closed form. To this end,
we introduce the family
\begin{equation}
  A^{q}(\varphi,\omega)
  =\frac{\sin^{2}[(q+1)\varphi+\omega]}{\sin^{2}\varphi},
  \qquad
  a^{q}(\varphi,\omega)
  =\frac{\sin(q\varphi+\omega)\,\sin[(q+2)\varphi+\omega]}
  {\sin^{2}\varphi},
  \label{eq:auxfamily}
\end{equation}
with complex parameters $\varphi$ and $\omega$. This family satisfies
\[
  A^{q}=1+a^{q},
  \qquad
  (a^{q})^{2}=A^{q-1}A^{q+1}.
\]
The parametrization is chosen to reproduce the braid and plateau
values in \eqref{eq:term} and to encode the alternating winding
around the two branch points. The braid end is reached at
$(\varphi,\omega)=(\theta,\Winding)$, while the plateau end is
reached at $(\sigma,\Winding)$ for $1\le q\le p$ and at
$(\tau,-p\tau)$ for $p\le q\le r-3$, where
\[
  \theta=\frac{s\pi}{r},\qquad
  \sigma=\frac{\bar s\pi}{p+2},\qquad
  \tau=\frac{t\pi}{r-p}
\]
are the quantised angles of \eqref{eq:angles}.
Here $\Winding\in\pi\mathbb Z$ is an additional parameter.
Since a multiple of $\pi$ leaves the expressions in
\eqref{eq:auxfamily} unchanged at the end points, it affects only
the sheets reached by analytic continuation. To construct the auxiliary path, we introduce a common base point
for the continuations to the plateau and braid ends. For
$1\le q\le p$ this base point is
$(\varphi,\omega)=(\pi/r,-\pi/r)$, while for
$p\le q\le r-3$ it is $(\pi/r,-p\pi/r)$. From the base point, the braid end is reached by first varying
$\omega$ to $\Winding$ at fixed $\varphi=\pi/r$, and then varying
$\varphi$ to $\theta$. The plateau end is reached in the same way
for $1\le q\le p$, with $\varphi$ ending at $\sigma$, whereas for
$p\le q\le r-3$ we vary $\varphi$ from $\pi/r$ to $\tau$ along
$\omega=-p\varphi$. In each step, the varied parameter passes
through its upper half plane, thereby specifying the analytic
continuation. At the regular base points, we take the principal branches of the logarithms and the Rogers dilogarithm before performing the analytic continuation.
Note that the auxiliary path still contains two free parameters,
$\Winding$ and $\bar s$. These are fixed by requiring consistency
with the closure of the fusion hierarchy and with the junction
of the two plateau prescriptions.
\begin{itemize}
  \item \emph{Closure at $q=r-2$.}
  The truncation of the fusion hierarchy gives $A^{r-2}\equiv1$.
  Extending the auxiliary prescription for $q\ge p$ to $q=r-2$,
  we therefore require $\log A^{r-2}$ to take the same value at
  both ends of the path. This fixes
  \[
    \Winding=(t-s)\pi.
  \]

  \item \emph{Junction at $q=p$.}
  The prescriptions for $q\le p$ and $q\ge p$ overlap at $q=p$
  and must yield the same continued value of $\log A^{p}$ at
  the plateau end. Since the latter prescription gives
  $A^{p}=1$ with $\log A^{p}=0$, the former must agree with it.
  This fixes
  \[
    \bar s=s-t+2n+1,
    \qquad
    n=\left\lfloor\frac{s-t}{p}\right\rfloor.
  \]
  Introducing the remainder
  \[
    \nu:=s-t-np\in\{0,\dots,p-1\},
  \]
  we may equivalently write
  \[
    \bar s=(p+2)n+\nu+1.
  \]
\end{itemize}

The auxiliary path is the image under \eqref{eq:auxfamily} of the
path running from the plateau end back to the base point and then
on to the braid end. We stress again that it is not intended to reproduce the precise
shape of the true curve, but only its relevant homotopy class, i.e.\ we make the following additional assumption.

\paragraph{Assumption II (homotopy equivalence).}
For each primary excitation, the auxiliary path constructed above
belongs to the same homotopy class as the corresponding true curve
$x\mapsto a^{q}(x)$, for an appropriate choice of $\omega$.
In particular, it is assumed to reproduce the winding behaviour
specified in Assumption I.\\

Under Assumptions I and II, every logarithm and dilogarithm in
\eqref{eq:fss}, and hence the constants $D^{q}$, may be evaluated
by analytic continuation along the auxiliary path instead of
the true curve as done in Steps~2--5. Before doing so, we briefly describe how Assumption~I, which supplies the physical input, can be checked numerically, since it cannot in general be proved or motivated analytically.

\begin{enumerate}
\item \emph{Exact diagonalisation.} Diagonalise the transfer matrix $T^q(u)$ for small $N$,
  identify the states of interest, and read off $a^{q}$, $A^{q}$ and the labelled zeros.

\item \emph{NLIE.} Solve the NLIE for these states
  and continue the solution to the scaling limit.

\item \emph{Homotopy class.} Continue $a^{q}$ into the complex $x$-plane using the NLIE
  and read off the homotopy class of its curve.
\end{enumerate}

\paragraph{Step 2: the constants $D^{q}$.}
Using $\sin^{2}X-\sin^{2}Y=\sin(X+Y)\sin(X-Y)$, we have
$a^{q}(+\infty)=\sin[q\theta+\Winding]\sin[(q+2)\theta+\Winding]/\sin^{2}\theta$. Recall that
$D^{q}=\log a^{q}-\tfrac12\log A^{q-1}-\tfrac12\log A^{q+1}$ at $x=+\infty$. Put
$\chi_{k}:=\sin(k\varphi+\omega)/\sin\varphi$, so that $A^{q}=\chi_{q+1}^{2}$ and $a^{q}=\chi_{q}\chi_{q+2}$, and let
$\ell_{k}$ be the logarithm of $\chi_{k}$ continued along the path of Step~1. For $q\le p$ and for $q\ge p$ separately, the path in the
$(\varphi,\omega)$-plane does not depend on $q$. Hence $\log A^{q}=2\ell_{q+1}$ and $\log a^{q}=\ell_{q}+\ell_{q+2}$ exactly, and not
only modulo $\ri\pi$. It follows that
$\tfrac12\log A^{q-1}+\tfrac12\log A^{q+1}=\log a^{q}$ at $x=+\infty$, and $D^{q}$ vanishes for every
interior $q$.  Only at the two ends, where the recursion is truncated by $A^{0}\equiv A^{r-2}\equiv1$,
does a term survive:
\begin{equation}
  D^{q}=
  \begin{cases}
    \log\!\left(\dfrac{\sin(\theta+\Winding)}{\sin\theta}\right), & q=1,\\[3.0ex]
    0, & 1<q<r-3,\\[1.0ex]
    \log\!\left(\dfrac{\sin[(r-1)\theta+\Winding]}{\sin\theta}\right), & q=r-3 .
  \end{cases}
  \label{eq:Dq}
\end{equation}
Both are integer multiples of $\ri\pi$: the arguments of the logarithms have modulus one, so only
the accumulated branch survives. For $r=4$ the cases $q=1$ and $q=r-3$ coincide, and the two terms add.

\paragraph{Step 3: assembling the dilogarithm sums.}
Write the first sum in \eqref{eq:fss} as
\[
\sum_{q}\big[L(1/A^{q}(-\infty))-L(1/A^{q}(+\infty))\big]
\] and relabel $k=q+1$ in the $\theta$- and
$\sigma$-blocks and $k=q+1-p$ in the $\tau$-block, so that $k$ runs over $2,\dots,r-2$, $2,\dots,p$
and $2,\dots,r-p-2$, respectively.  Padding each range to the one required by \eqref{eq:A1} below, and
noting that the $q=p$ terminal contributes $L(1)$, that the $k=1$ term of the $\tau$-block equals
$L(1)$, and that the $k=p+1$ term of the $\sigma$-block equals $L(1)$ by the matching condition of
Step~1, we find that the three terms with different signs combine into a single $-L(1)$.  Together with \eqref{eq:Dq} the
bracket of \eqref{eq:fss}, denoting it by $\mathcal{I}$, becomes
\begin{align}
  \mathcal{I}=\;&\sum_{k=1}^{p+1}L\!\left(\frac{\sin^{2}\sigma}{\sin^{2}(k\sigma+\Winding)}\right)
   +\sum_{k=1}^{r-p-1}L\!\left(\frac{\sin^{2}\tau}{\sin^{2}(k\tau)}\right)
   -\sum_{k=1}^{r-1}L\!\left(\frac{\sin^{2}\theta}{\sin^{2}(k\theta+\Winding)}\right)
   \nonumber\\[0.5ex]
   &+L\!\left(\frac{\sin^{2}\theta}{\sin^{2}(\theta+\Winding)}\right)
    +L\!\left(\frac{\sin^{2}\theta}{\sin^{2}[(r-1)\theta+\Winding]}\right)
   \nonumber\\[0.5ex]
   &-L\!\left(\frac{\sin^{2}\sigma}{\sin^{2}(\sigma+\Winding)}\right)
    -L\!\left(\frac{\sin^{2}\tau}{\sin^{2}[(r-p-1)\tau]}\right)-L(1)
   \nonumber\\[0.5ex]
   &+\log\!\left(\frac{\sin(\theta+\Winding)}{\sin\theta}\right)
     \left[\log\!\left(\frac{\sin(2\theta+\Winding)}{\sin\theta}\right)
          -\log\!\left(\frac{\sin(2\sigma+\Winding)}{\sin\sigma}\right)\right]
   \nonumber\\[0.5ex]
   &+\log\!\left(\frac{\sin[(r-1)\theta+\Winding]}{\sin\theta}\right)
     \left[\log\!\left(\frac{\sin[(r-2)\theta+\Winding]}{\sin\theta}\right)
          -\log\!\left(\frac{\sin[(r-p-2)\tau]}{\sin\tau}\right)\right].
  \label{eq:Ifull}
\end{align}

\paragraph{Step 4: the dilogarithm identity.}
Each of the three sums in \eqref{eq:Ifull} is an instance of
\begin{align}
  \sum_{k=1}^{R-1}&L\!\left(\frac{\sin^{2}\Theta}{\sin^{2}(\Phi+k\Theta)}\right)
  =\;2(R-1)\Theta\Phi+(R-1)R\,\Theta^{2}
  \nonumber\\
  &+\Big[L_{2}\big(-\tfrac{\sin\Phi}{\sin\Theta}\re^{\ri(\Phi+\Theta)}\big)
        +L_{2}\big(-\tfrac{\sin\Phi}{\sin\Theta}\re^{-\ri(\Phi+\Theta)}\big)
        +\log\tfrac{\sin\Phi}{\sin\Theta}\log\tfrac{\sin(\Phi+\Theta)}{\sin\Theta}\Big]
        ^{\Phi}_{\Phi+(R-1)\Theta},
  \label{eq:A1}
\end{align}
with $(R,\Theta,\Phi)=(p+2,\sigma,\Winding)$, $(r-p,\tau,0)$ and $(r,\theta,\Winding)$ and
\[
L_2(x)=-\int_0^x \frac{dy}{y}\,\ln(1-y).
\]
The identity is analytic in $(\Theta,\Phi)$, and we apply it to the continuation of Step~1, in which $\omega$ is first
taken to $\Winding$ in the upper half plane and then the angles are moved. At $\Phi=\Winding\in\pi\mathbb Z$ individual terms of the
brackets are singular, namely $\log\sin\Phi$ and the continued values of $L_{2}$ at vanishing argument. Their sum is finite because the
left-hand side is, so the identity is evaluated as the limit $\omega\to\Winding$. The polynomial parts of \eqref{eq:A1} give
$2(p+1)\sigma\Winding+(p+1)(p+2)\sigma^{2}+(r-p-1)(r-p)\tau^{2}-2(r-1)\theta\Winding-(r-1)r\theta^{2}$. The remaining terms,
$2\Winding(\sigma-\theta)-2\pi^{2}n(n+1)-3L(1)$, come from the brackets, from the $\log\!\cdot\!\log$ products and from the last two
lines of \eqref{eq:Ifull}. They are evaluated with the identities (A.6)--(A.13) of \cite{Klumper:1992vt}, which hold when $\omega$ is first
increased to $\Winding$ in the upper half plane and then the angles are moved. This is the step at which the winding data are used. The continued values that enter are
$L_{2}\big(-\tfrac{\sin[\Winding+(p+1)\sigma]}{\sin\sigma}\re^{\pm\ri[\Winding+(p+2)\sigma]}\big)=L(1)$ and
$2\pi^{2}n(n+1)+L(1)$ for the upper and lower sign, respectively. This is where the integer $n$ of \eqref{eq:labels} enters. One is left
with
\begin{align}
  \mathcal{I}=\;&2(p+2)\sigma\Winding+(p+1)(p+2)\sigma^{2}
   +(r-p-1)(r-p)\tau^{2}
   \nonumber\\
   &-2r\theta\Winding-(r-1)r\theta^{2}
   -2\pi^{2}n(n+1)-3L(1).
  \label{eq:Ipoly}
\end{align}

\paragraph{Step 5: inserting the quantised angles.}
Substituting \eqref{eq:angles} and \eqref{eq:labels} into \eqref{eq:Ipoly} and dividing by $\pi^{2}$, with $L(1)=\pi^{2}/6$,
\begin{equation}
  \frac{\mathcal{I}}{\pi^{2}}
  =2\bar s(t-s)-2s(t-s)+\frac{(p+1)\bar s^{2}}{p+2}+\frac{(r-p-1)t^{2}}{r-p}
   -\frac{(r-1)s^{2}}{r}-2n(n+1)-\frac12 .
\end{equation}
Using $\tfrac{(p+1)\bar s^{2}}{p+2}=\bar s^{2}-\tfrac{\bar s^{2}}{p+2}$,
$\tfrac{(r-p-1)t^{2}}{r-p}=t^{2}-\tfrac{t^{2}}{r-p}$ and
$-\tfrac{(r-1)s^{2}}{r}=-s^{2}+\tfrac{s^{2}}{r}$, this becomes
\begin{equation}
  \frac{\mathcal{I}}{\pi^{2}}=\frac{s^{2}}{r}-\frac{\bar s^{2}}{p+2}-\frac{t^{2}}{r-p}
  -\frac12-2n(n+1)+\Big[2(\bar s-s)(t-s)+\bar s^{2}+t^{2}-s^{2}\Big],
\end{equation}
and with $d:=s-t$, $\bar s=d+2n+1$ the bracket collapses,
\begin{equation}
  2(2n+1-t)(-d)+(d+2n+1)^{2}-d(t+s)=d(t-s)+d^{2}+(2n+1)^{2}=(2n+1)^{2}=1+4n(n+1),
\end{equation}
so that finally
\begin{equation}
  \mathcal{I}=\left(\frac{s^{2}}{r}-\frac{\bar s^{2}}{p+2}-\frac{t^{2}}{r-p}
  +\frac12+2n(n+1)\right)\pi^{2}.
  \label{eq:Ifinal}
\end{equation}

\paragraph{Step 6: back into the finite-size formula.} For the particular class of states considered here, the asymptotics in the upper and lower half planes coincide, $A^{q}_{+}=A^{q}_{-}$, so
$\sum_{\epsilon}\re^{\epsilon x}\mathcal{I}=2\mathcal{I}\cosh x$ and
\begin{equation}
  \log(\mathfrak{b}^{p})(x)\asymp\frac{\cosh x}{\pi N}\,\mathcal{I}+C^{p}
  =-\frac{2\pi\cosh x}{N}\,X_{\rm eff}+C^{p},
  \qquad
  X_{\rm eff}:=-\frac{\mathcal{I}}{2\pi^{2}} ,
  \label{eq:Xeffdef}
\end{equation}
which by \eqref{eq:Ifinal} is the announced result \eqref{eq:Xeffres}.  Here
$\cosh x=\sin(ru)$ is the geometric anisotropy factor, playing the role of $v_{\rm F}$ in
\eqref{eq:cft}.

\subsection*{Interpretation: central charge and conformal weights}

Equation \eqref{eq:Xeffdef} has exactly the structure \eqref{eq:cft}.  Since only $\cosh x$ occurs
and no $\sinh x$, the two chiral halves are equal, $\Delta=\bar\Delta$; the residual
$C^{p}=\ri\Winding$ carries the lattice momentum $P_{0}=\Winding=(t-s)\pi$, so the states sit at momentum
$0$ or $\pi$ and carry no spin.  Only primaries are reached by this ansatz,
${\tt L}=\bar{{\tt L}}=0$; descendants should correspond to further zero configurations in the analyticity
strips, having different winding data.

The split of \eqref{eq:Xeffres} into a state-independent and a state-dependent part is fixed by
$\Delta\ge0$ with equality for the lowest state, $s=\bar s=t=1$, $n=0$.  Reading off that value as
$-c/12$ gives
\begin{equation}
  c=3-\frac{6}{p+2}-\frac{6}{r-p}+\frac{6}{r}=\frac{3p}{p+2}-\frac{6p}{r(r-p)},
\end{equation}
using $3-\tfrac{6}{p+2}=\tfrac{3p}{p+2}$ and $\tfrac6r-\tfrac{6}{r-p}=-\tfrac{6p}{r(r-p)}$, which is
the central charge quoted in \eqref{eq:cres}.  The remainder is $\Delta+\bar\Delta=2\Delta$, hence
\begin{equation}
  \Delta=\frac{\bar s^{2}-1}{4(p+2)}+\frac{t^{2}-1}{4(r-p)}-\frac{s^{2}-1}{4r}-\frac{n(n+1)}{2}.
  \label{eq:Delta1}
\end{equation}
To bring this into the standard Kac form, use $\bar s=(p+2)n+\nu+1$ from \eqref{eq:labels} to write
\begin{equation}
  \frac{\bar s^{2}-1}{4(p+2)}-\frac{n(n+1)}{2}
  =\frac{n^{2}p}{4}+\frac{n\nu}{2}+\frac{\nu(\nu+2)}{4(p+2)},
  \qquad
  \frac{\nu(\nu+2)}{4(p+2)}-\frac{\nu(p-\nu)}{2p(p+2)}=\frac{\nu^{2}}{4p},
\end{equation}
so that the $\bar s$- and $n$-dependent part of \eqref{eq:Delta1} equals
$\tfrac{(np+\nu)^{2}}{4p}+\tfrac{\nu(p-\nu)}{2p(p+2)}=\tfrac{(s-t)^{2}}{4p}+\tfrac{\nu(p-\nu)}{2p(p+2)}$.
Combining the first term with the remaining $s$- and $t$-terms over the common denominator $4pr(r-p)$
gives $-pr+p(r-p)=-p^{2}$ for the constants and
$r^{2}t^{2}+(r-p)^{2}s^{2}-2r(r-p)st=[rt-(r-p)s]^{2}$ for the quadratic part. Altogether
\begin{equation}
  \Delta=\frac{[rt-(r-p)s]^{2}-p^{2}}{4pr(r-p)}+\frac{\nu(p-\nu)}{2p(p+2)},
\end{equation}
which reproduces the conformal weights of \eqref{eq:cres}.

\newpage
\section{Thermodynamic Bethe Ansatz}
\label{sec:TBA}

Here we introduce the Bethe Ansatz and the thermodynamic Bethe Ansatz. In the previous chapters we explained how integrability allows one to determine the exact two-body $S$-matrix and, by factorization, all multiparticle scattering processes.

When one wants to compare an integrable theory with its ultraviolet (UV) and infrared (IR) limits, however, infinite-volume scattering data are no longer the most natural observables. In the scale-invariant regime the natural data are those of a conformal field theory: scaling dimensions and structure constants. At finite volume, knowing the scaling dimensions is equivalent to knowing the spectrum. Here $x=h+\bar h$ denotes the full scaling dimension; the chiral weights called $(\Delta,\bar\Delta)$ in Chapter~\ref{sec:lattice} are $(h,\bar h)$. We use propagation velocity $v=1$, and $R$ denotes the spatial circumference, rather than the radius used in Chapter~\ref{sec:cft2}. On the cylinder the energy levels of a two-dimensional conformal field theory are
\begin{equation}\label{eq:spectrumfiniteV}
    E_n = \frac{2\pi}{R}x_n - \frac{\pi c}{6R} \ ,
\end{equation}
where $x_n=h_n+\bar h_n$ is the scaling dimension of the operator creating the state and $c$ is the central charge. A natural question is therefore how exact infinite-volume scattering data can be converted into finite-volume spectral data.

Another, only apparently different, question concerns the computation of thermodynamic quantities in integrable theories, such as the free energy density. Finite-temperature effects are not only important in laboratory settings: they also provide a way to relate integrability techniques to the UV/IR limits, since thermodynamic quantities in CFTs are non-trivial.

\paragraph{CFT$_2$ thermodynamics}
The fact that a CFT is scale invariant allows us to completely fix the thermodynamic quantities of the systems up to a single constant. This is a correct statement in any dimension, but let's focus on $1+1$ CFTs: we have that the energy density \begin{equation}\label{eq:ThermoCFT1}
   \langle T^{00}\rangle_\beta =  E = \frac{\epsilon}{\beta^2} = \epsilon T^2 \ ,
\end{equation}
just by dimensional analysis. For the same reason we also have that the free energy density is fixed up to a constant $F = f T^2$. The thermodynamic equation \begin{equation}\label{eq:ThermoCFT2}
    F = E- TS = E+ T \frac{d F}{dT } \ ,
\end{equation}
further fixes $\epsilon = -f$. Therefore, all the thermodynamics of a two-dimensional theory is fixed by $\epsilon$. To compute this quantity we need to realize that finite temperature effects are equivalent to placing the theory on $S_\beta^1\times \mathbb R$, where the time direction is compact and the length of the time circle is the inverse temperature $\beta = 1/T$. Consider the CFT in Euclidean space $\mathbb R^2$: it was already pointed out in \eqref{eq: conf map cyl} and \eqref{eq:cft-stress-cylinder} that there exists a conformal map between the plane and the cylinder and that the one-point function of the stress tensor is non-zero due to conformal anomalies: the same term that generates the Casimir term in equation \eqref{eq:spectrumfiniteV}. In fact one easily concludes that in a unitary theory \footnote{The sign changes under Wick rotation since $\langle T_{\rm Eucl}^{00}\rangle_\beta = i^2 \langle T_{\rm Mink}^{00}\rangle_\beta $.}\begin{equation}
    \epsilon = \frac{\pi c}{6} \ ,
\end{equation}
and therefore the free energy density and the entropy density are respectively \begin{equation}\label{eq:FreeEnergyCFT}
    F = -\frac{\pi c}{6} T^2 \ , \hspace{1 cm} S = \frac{\pi c}{3} T \ .
\end{equation}
We will see later in these notes what changes in the context of non-unitary models.

It is already clear from here that these questions about the finite temperature effects and the finite volume spectra are in fact closely related. In $1+1$ spacetime dimensions, placing a theory at finite volume amounts to considering it on a cylinder, where space is compact and time is non-compact. In the imaginary-time formalism, finite-temperature effects are instead described by compactifying the Euclidean time direction. In $1+1$ dimensions this geometry is again a cylinder. Finite-temperature and finite-volume problems are therefore essentially equivalent, in a sense that will be made precise below.
\paragraph{Organization of the notes}
In these notes we approach this problem using the Zamolodchikov--Faddeev algebra, which axiomatizes integrability in terms of factorized scattering. We will show that an integrable system at finite volume is constrained by the \textit{Bethe--Yang equations}, which encode the periodicity of the spatial circle. We will apply these ideas to explicit examples, such as the Lieb--Liniger model.

In quantum field theory, virtual particles give rise to non-trivial finite-size corrections, known as L\"uscher corrections, which are exponentially small at large volume. Because of these effects, the Bethe--Yang equations can only be trusted asymptotically, in the thermodynamic regime. We will then use them to derive the \textit{thermodynamic Bethe Ansatz}, which relates the thermal free energy of an integrable theory to its exact scattering matrix.

Using the equivalence between finite temperature in the imaginary-time formalism and finite volume in $1+1$ dimensions, we will reinterpret the thermal free energy as the ground-state energy of the theory on a circle. We will also briefly comment on how this framework can be generalized to excited states.

Finally, we will study analytically the UV and IR limits of the thermal free energy and compare these results with numerical solutions of the TBA equations in simple models, such as the Lee--Yang model and the magnetically deformed Ising model, also known as the $E_8$ model.

    \subsection{Bethe Ansatz}
    \subsubsection{Zamolodchikov--Faddeev algebra}
Integrable theories are often regarded as the interacting theories closest to free theories: they are non-trivial, yet they remain exactly solvable. In the canonical quantization of a free bosonic theory one introduces annihilation and creation operators satisfying a simple algebra. Denoting by $A$ the annihilation operator and by $A^\dagger$ the creation operator, we have
\begin{equation}
    \zfa ^\dagger (\theta_1) \zfa^\dagger (\theta_2) =  \zfa^\dagger (\theta_2) \zfa^\dagger (\theta_1) \ , \hspace{1 cm}
    \zfa (\theta_1) \zfa(\theta_2) = \zfa (\theta_2)\zfa (\theta_1) \ ,
\end{equation}
\begin{equation}
    \zfa (\theta_1) \zfa ^\dagger(\theta_2) =   \zfa ^\dagger(\theta_2) \zfa (\theta_1) + \delta(\theta_1-\theta_2) \ ,
\end{equation}
which are the usual commutation relations of harmonic oscillators. To continue the analogy with a free theory, we would like to understand whether an interacting integrable model also admits an algebra of creation and annihilation operators, and how this algebra keeps track of the interaction.

For a relativistic particle of mass $m$ it is convenient to introduce the rapidity $\theta$,
\begin{equation}
    E=m\cosh\theta \ , \qquad p=m\sinh\theta \ ,
\end{equation}
so that Lorentz invariance implies that, in a diagonal theory, the two-body $S$-matrix depends only on the rapidity difference $\theta_1-\theta_2$.

In the free theory, for the two-particle state $\ket{\Psi} = \op A^\dagger (\theta_1)\op A^\dagger (\theta_2)\ket{0}$, the scattering amplitude is trivial: $S=1$. In an interacting integrable theory the scattering is still purely elastic, but the two-body $S$-matrix is no longer trivial. One can then introduce operators $\{\op A_i^\dagger(\theta),\op A^i(\theta)\}$, where the index $i$ labels particle species, such that
\begin{equation}\label{eq:ZF1}
    \begin{aligned}
         \zfa _i^\dagger (\theta_1) \zfa _j^\dagger (\theta_2)
        &= S_{i j}^{k l}(\theta_1-\theta_2) \zfa _l^\dagger (\theta_2) \zfa _k^\dagger (\theta_1) \ , \\
         \zfa ^j (\theta_2) \zfa ^i(\theta_1)
        &= \left(S_{i j}^{k l}(\theta_1-\theta_2)\right)^\star \zfa ^k (\theta_1) \zfa ^l (\theta_2) \ ,
    \end{aligned}
\end{equation}
where the second line is the Hermitian conjugate of the first, and
\begin{equation}\label{eq:ZF2}
     \zfa ^l(\theta_1) \zfa _i^\dagger(\theta_2) = S_{ij}^{kl}(\theta_2-\theta_1) \zfa _k^\dagger(\theta_2) \zfa ^j(\theta_1) + \delta(\theta_1-\theta_2)\delta_{i}^{\, l}\ .
\end{equation}
For a single species these reduce to $\zfa(\theta_1)\zfa(\theta_2)=S(\theta_1-\theta_2)\zfa(\theta_2)\zfa(\theta_1)$ (using $|S|=1$ for real rapidities) and $\zfa(\theta_1)\zfa^\dagger(\theta_2)=S(\theta_2-\theta_1)\zfa^\dagger(\theta_2)\zfa(\theta_1)+\delta(\theta_1-\theta_2)$.
These relations define the \textbf{Zamolodchikov--Faddeev algebra} \cite{Zamolodchikov:1978xm,Zamolodchikov:1979ba,Faddeev:1996iy}. They encode factorized scattering: by repeatedly exchanging adjacent creation operators one reconstructs multiparticle scattering amplitudes. In particular, consistency of different reorderings of a three-particle state leads to the Yang--Baxter equation.

For a theory with a single particle species, unitarity follows immediately by exchanging the same pair of operators twice:
\begin{equation}
     \zfa ^\dagger(\theta_1) \zfa ^\dagger(\theta_2)
    = S(\theta_1-\theta_2) \zfa ^\dagger(\theta_2) \zfa ^\dagger(\theta_1)
    = S(\theta_1-\theta_2)S(\theta_2-\theta_1) \zfa ^\dagger(\theta_1) \zfa ^\dagger(\theta_2)\ .
\end{equation}
Therefore,
\begin{equation}
    S(\theta)S(-\theta)=1\ .
\end{equation}
Crossing is a separate analytic property and will not be derived here.

    \subsubsection{The power of periodicity}
To make contact with finite-volume quantization, let us first consider the
coordinate-space wave function associated with an $n$-particle state in a free
scalar theory.\footnote{This is the QFT analogue of the quantum-mechanical
definition $\Psi(x)=\langle x|\Psi\rangle$. More precisely, the wave function
may be defined as an equal-time matrix element of two scalar fields between the
vacuum and the state.} Consider an asymptotic state of the form
\begin{equation}\label{eq:state}
    |\Psi\rangle
    = \zfa ^\dagger(p_1) \zfa ^\dagger(p_2)\ldots  \zfa ^\dagger(p_n)|0\rangle \ ,
\end{equation}
with momenta $p_1$, $p_2$, $\ldots$, $p_n$. In the following, we restrict attention to
scalar particles. The extension to fermions is straightforward, with the
appropriate antisymmetrization and statistics factors.

For a bosonic theory, the $n$-particle wave function is symmetric under the
exchange of the identical bosons:
\begin{equation}\label{eq:symmwavefun}
    \Psi(x_1,\ldots,x_n)
    =
    \sum_{\sigma\in S_n}
    \varphi\bigl(x_{\sigma(1)},\ldots,x_{\sigma(n)}\bigr)\ ,
\end{equation}
where $S_n$ is the symmetric group on $n$ elements.

In the free theory, the fundamental wave function is simply a plane wave,
\begin{equation}
    \varphi(x_1,\ldots,x_n)
    =
    \psi_0\,
    e^{i p_1 x_1+i p_2 x_2+\ldots+i p_n x_n}\ ,
\end{equation}
where $\psi_0$ is an overall normalization factor.

Let us now place the theory at finite volume, namely on
$\mathbb{R}\times S^1_L$, where $L$ is the circumference of the spatial
circle. Imposing periodic boundary conditions on a two-particle wave function gives
\begin{equation}
    \Psi(x_1+L,x_2)=\Psi(x_1,x_2)
    \qquad \Rightarrow \qquad
    e^{ip_1L}=1\ , \qquad e^{ip_2L}=1\ .
\end{equation}
The allowed momenta are therefore quantized according to
\begin{equation}
    p_i=\frac{2\pi k_i}{L}\ ,
    \qquad
    k_i\in\mathbb{Z}\ ,
    \qquad
    i=1,2\ .
\end{equation}

We now turn on interactions and assume the theory to be integrable. In
$1+1$ dimensions, integrability implies that scattering is elastic and
factorized: particles retain their individual rapidities, while a
multi-particle scattering process decomposes into a sequence of two-body
scatterings. The creation and annihilation operators therefore satisfy the
Zamolodchikov--Faddeev algebra,
\begin{equation}
     \zfa ^\dagger(\theta_1)\ \zfa ^\dagger(\theta_2)
    =
    S(\theta_1-\theta_2)\,
     \zfa ^\dagger(\theta_2)\ \zfa ^\dagger(\theta_1)\ .
\end{equation}

The definition of the state in \eqref{eq:state}, as well as the bosonic
symmetrization in \eqref{eq:symmwavefun}, remains unchanged. However,
the fundamental wave function is no longer described by a single plane wave
over the whole configuration space. Instead we can imagine that a plane-wave approximation is definitely suitable when the two particles are separated enough (namely when $x_1 \gg x_2$ or vice versa with respect to the correlation length of the system). For two particles, we may write
\begin{equation}\label{eq:wavefunint}
    \varphi(x_1,x_2)
    =
    \Big[
    \Theta(x_1 \gg x_2)\,\chi(p_1,p_2)
    +
    \Theta(x_2 \gg x_1)\,\chi(p_2,p_1)
    \Big]
    e^{ip_1x_1+ip_2x_2}\ .
\end{equation}
Note that in two dimensions the only difference between the limits $x_1 \gg x_2$ and $x_2 \gg x_1$ is in the exchange of $p_1$ and $p_2$ in the normalization factor.

With the conventions above, the ratio between the coefficients in the two
ordering regions is fixed by the two-body $S$-matrix:
\begin{equation}
    \frac{\chi(p_1,p_2)}{\chi(p_2,p_1)}
    =
    S_{12}\ .
\end{equation}
For a relativistic diagonal theory, it is convenient to parametrize the
momenta by rapidities, $p_i=m\sinh\theta_i$, so that
\begin{equation}
    S_{12}=S(\theta_1-\theta_2)\ .
\end{equation}
Unitarity implies
\begin{equation}
    S(\theta)\,S(-\theta)=1\ ,
    \qquad
    S_{21}=S(\theta_2-\theta_1)=S_{12}^{-1}\ .
\end{equation}

Imposing periodicity now has a simple physical interpretation. We take one
particle around the spatial circle once. In doing so, it crosses the other
particle and acquires both the usual propagation phase and the corresponding
two-body scattering phase. For two particles, this gives
\begin{equation}
    \Psi(x_1,x_2)
    =
    \Psi(x_1+L,x_2)
    =
    \Psi(x_1,x_2+L)\ ,
\end{equation}
where, from \eqref{eq:symmwavefun} and \eqref{eq:wavefunint},
\begin{equation}
    \Psi(x_1,x_2) =  \begin{cases}
        \chi(p_1,p_2)e^{i p_1 x_1+i p_2 x_2}+ \chi(p_2,p_1) e^{i p_1 x_2+i p_2 x_1} \ ,
        & x_1 \gg x_2\ ,\\[2mm]
        \chi(p_2,p_1)e^{i p_1 x_1+i p_2 x_2}+ \chi(p_1,p_2) e^{i p_1 x_2+i p_2 x_1} \ ,
        & x_2 \gg x_1 .
    \end{cases}
\end{equation}
We can set $x_1 =0$ for simplicity and call $x_2 = x$, so periodicity reads\begin{equation}
    \Psi(0,x) = \Psi(L,x) \ ,
\end{equation}
namely \begin{equation}
    \chi(p_2,p_1) e^{i p_2 x}+ \chi(p_1,p_2) e^{i p_1 x} =  \chi(p_1,p_2) e^{i p_2 x} e^{i p_1 L}+\chi(p_2,p_1) e^{i p_1 x} e^{i p_2 L} \ .
\end{equation}
Since $e^{i p_1 x}$ and $e^{i p_2 x}$ are independent, we end with \begin{equation}
    \chi(p_2,p_1) = \chi(p_1,p_2) e^{i p_1 L} \ , \hspace{1 cm}\chi(p_1,p_2) = \chi(p_2,p_1) e^{i p_2 L} \ ,
\end{equation}
which leads to
\begin{equation}
    e^{ip_1L}\frac{\chi(p_1,p_2)}{\chi(p_2,p_1)}=e^{ip_1L} S_{12} = 1\ ,
    \qquad
    e^{ip_2L} \frac{\chi(p_2,p_1)}{\chi(p_1,p_2)}=e^{ip_2L}  S_{21} = 1\ .
\end{equation}

From a physical perspective, in the free case the particles pass through one
another without acquiring any additional phase. In an interacting integrable
theory, each crossing produces a two-body $S$-matrix factor. This is precisely
the origin of the interacting finite-volume quantization conditions.

The same argument straightforwardly generalizes to an arbitrary number of
particles. In particular, factorized scattering guarantees that taking one
particle around the circle only produces the product of its two-body
scattering phases with all the other particles.

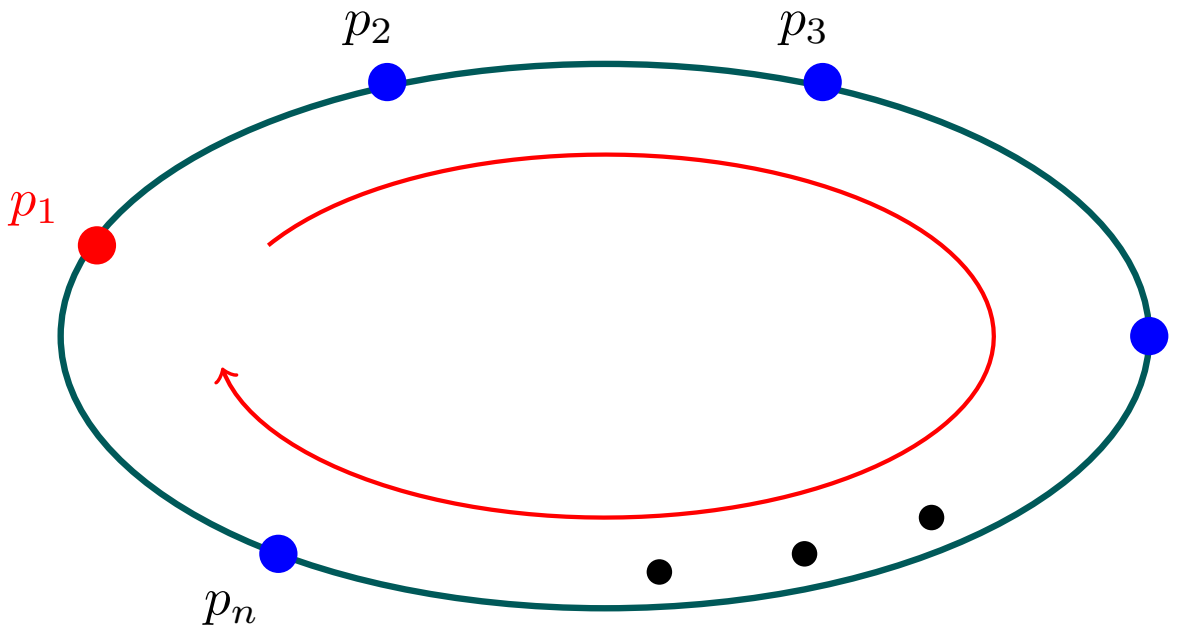
\begin{figure}[h!]
    \centering
    \begin{tikzpicture}[scale=1.2]
        \draw[line width=1.2pt, color=teal!70!black]
        (0,0) ellipse (3 and 1.5);

        \fill[red] (-2.8,0.5) circle (3pt);
        \node[red,left] at (-2.9,0.7) {$p_1$};

        \draw[->, red, thick]
        (0,0)
        ++({2.14286*cos(150)},{1*sin(150)})
        arc[start angle=150,end angle=-170,x radius=2.14286,y radius=1];

        \fill[blue] (-1.2,1.4) circle (3pt);
        \node[above] at (-1.3,1.5) {$p_2$};

        \fill[blue] (1.2,1.4) circle (3pt);
        \node[above] at (1.1,1.5) {$p_3$};

        \fill[blue] (3,0.0) circle (3pt);

        \fill[black] (0.3,-1.3) circle (2pt);
        \fill[black] (1.1,-1.2) circle (2pt);
        \fill[black] (1.8,-1.) circle (2pt);

        \fill[blue] (-1.8,-1.2) circle (3pt);
        \node[left] at (-1.8,-1.5) {$p_n$};
    \end{tikzpicture}
    \caption{$n$-particle state on a circle: the red particle is dragged around the circle. The Bethe Ansatz follows from the periodicity of the wave function.}
    \label{fig:BAexample}
\end{figure}

One can construct the $n$-particle wave function $\Psi(x_1,\ldots,x_n)$ and impose periodicity as
\begin{equation}
    \Psi(x_1,\ldots,x_n)
    =\Psi(x_1+L,\ldots,x_n)
    =\ldots
    =\Psi(x_1,\ldots,x_n+L)\ .
\end{equation}
For relativistic particles the two-body amplitudes depend only on rapidity differences. With the conventions used above, every time the red particle in Fig.~\ref{fig:BAexample} crosses another particle while being dragged around the circle, the wave function picks up the corresponding two-body $S$-matrix factor. In the free case this reduces to
\begin{equation}
    e^{ip_iL}=1\ .
\end{equation}
In general one finds
\begin{equation}\label{eq:Bethe-Ansatz}
    e^{ip_iL}\prod_{j\neq i}S(\theta_i-\theta_j)=1\ ,
\end{equation}
or equivalently, using unitarity, $e^{ip_iL}=\prod_{j\neq i}S(\theta_j-\theta_i)$. These are the \emph{Bethe--Yang equations}, often simply referred to as the \emph{Bethe Ansatz} \cite{Bethe:1931hc,Yang:1967bm,Lieb:1963rt,Lieb:1963zz}\footnote{Historically, these equations were introduced by Bethe in quantum mechanics and later adapted to quantum field theory by Yang. See also \cite{Korepin:1993kvr,Faddeev:1996iy,Takahashi:1999bgb,Bajnok:2010ke} and references therein for more pedagogical approaches.}.

\begin{exercise}
Derive the Bethe-Yang equations for fermionic particles.
\end{exercise}

\begin{solution}

For identical fermions, the coordinate-space wave function is
antisymmetric,
\begin{equation}
    \Psi_F(x_1,x_2)
    =
    \varphi(x_1,x_2)-\varphi(x_2,x_1)\ .
\end{equation}
More generally, for an $n$-fermion state,
\begin{equation}\label{eq:antisymmwavefun}
    \Psi_F(x_1,\ldots,x_n)
    =
    \sum_{\sigma\in S_n}
    \operatorname{sgn}(\sigma)\,
    \varphi\bigl(x_{\sigma(1)},\ldots,x_{\sigma(n)}\bigr)\ .
\end{equation}

In an integrable theory, it is convenient to include the fermionic exchange
sign in the two-body scattering amplitude. The Zamolodchikov--Faddeev algebra
then reads
\begin{equation}
     \zfa ^\dagger(\theta_1)\ \zfa ^\dagger(\theta_2)
    =
    S_F(\theta_1-\theta_2)\,
     \zfa ^\dagger(\theta_2) \zfa ^\dagger(\theta_1)\ ,
\end{equation}
where $S_F$ denotes the full exchange amplitude. In particular, for a free
fermion one has
\begin{equation}
    S_F(\theta)=-1\ .
\end{equation}

As in the bosonic case, the wave function is a plane wave in each ordered
region of configuration space. The coefficients in two regions related by an
exchange of adjacent particles differ by the corresponding $S_F$ factor. For
example, exchanging particles $1$ and $2$ gives
\begin{equation}
    \frac{\chi_F(p_1,p_2)}{\chi_F(p_2,p_1)}
    =
    S_F(\theta_1-\theta_2)\ .
\end{equation}

We can now impose periodicity by taking particle $i$ once around the spatial
circle. During this process, it crosses every other particle and therefore
picks up one factor of $S_F$ for each crossing. The resulting quantization
condition is
\begin{equation}
    e^{ip_iL}
    \prod_{j\neq i}S_F(\theta_i-\theta_j)
    =
    1\ ,
\end{equation}
or, equivalently,
\begin{equation}
    e^{ip_iL}
    =
    \prod_{j\neq i}S_F(\theta_j-\theta_i)\ .
\end{equation}
Thus, the Bethe--Yang equations have exactly the same form as for bosons,
provided that the full fermionic exchange amplitude is used.

If instead one defines a dynamical $S$-matrix $S_{\rm dyn}$ with the
fermionic minus sign stripped off, so that
\begin{equation}
    S_F(\theta)=-S_{\rm dyn}(\theta)\ ,
\end{equation}
the Bethe--Yang equations become
\begin{equation}\label{eq:BYfermionsign}
    e^{ip_iL}
    (-1)^{n-1}
    \prod_{j\neq i}S_{\rm dyn}(\theta_i-\theta_j) = 1\ .
\end{equation}
The factor $(-1)^{n-1}$ is simply the sign acquired by moving one fermion
past the remaining $n-1$ fermions.

Some care is needed in interpreting these equations, since the fermionic sign must
be counted only once. The derivation above treats the plane-wave coefficients in
the ordered regions as in the bosonic case, with all exchange signs carried by
$S_F$. This is the appropriate description, for instance, of hard-core bosons, or
of the fermions obtained from a spin chain by a Jordan--Wigner transformation, whose
effective boundary condition depends on the fermion parity (Ramond vs
Neveu--Schwarz). If instead the exchange sign is already built into the
antisymmetric wave function \eqref{eq:antisymmwavefun} of a fermion field with a
fixed periodic boundary condition, it must not be included again in the
amplitude: in that case
\begin{equation}
    e^{ip_iL}\prod_{j\neq i}S_{\rm dyn}(\theta_i-\theta_j)=1\ ,
\end{equation}
and a free fermion has $p=2\pi k/L$ independently of $n$, without the sign
$(-1)^{n-1}$ of \eqref{eq:BYfermionsign}.
\end{solution}

\paragraph{Multi-species systems}
So far we have considered either a single particle species or theories in which different species scatter diagonally. In general, several particle species may be present, and the two-particle $S$-matrix becomes operator-valued, acting on the internal space of particle species. In this case the Bethe--Yang quantization condition is no longer a scalar equation. Instead, taking particle \(i\) once around the circle gives
\[
e^{ip_iL}\,\mathcal{T}_i(\{\theta\})\,|\Psi\rangle = |\Psi\rangle \ ,
\]
where \(\mathcal{T}_i(\{\theta\})\) is the ordered product of two-body $S$-matrices describing the scattering of particle \(i\) through all the other particles, and \(|\Psi\rangle\) is a vector in the internal space of particle species. Equivalently, after diagonalizing \(\mathcal{T}_i\), one obtains
\[
e^{ip_iL}\,\Lambda_i(\{\theta\})=1 \ ,
\]
with \(\Lambda_i\) an eigenvalue of the corresponding transfer matrix. Thus the logic of the scalar case survives, but the quantization conditions require diagonalizing the internal scattering problem, which in non-diagonal theories typically leads to a nested Bethe Ansatz.

How to solve this more complicated problem is beyond the scope of these notes. The literature offers several systematic approaches, including the coordinate Bethe Ansatz, the algebraic Bethe Ansatz, and the nested Bethe Ansatz; see \cite{Levkovich-Maslyuk:2016kfv}, \cite{Faddeev:1996iy}, and \cite{Slavnov:2019hdn} for pedagogical introductions.

\paragraph{Non-integrable theories}
So far we have related the finite-volume spectrum of an integrable theory to its exact $S$-matrix. We now briefly discuss what happens when integrability is lost. Although the Bethe Ansatz no longer holds exactly, part of its structure survives at sufficiently low energies.

The breakdown of \eqref{eq:Bethe-Ansatz} in non-integrable theories is tied to the loss of particle-number conservation, namely to inelastic scattering. Indeed, the previous reasoning fails if two particles can fuse into a third one.

Let us assume a spectrum of particles with masses $m_1<m_2<m_3<\ldots$. In a relativistic theory, the energy of a particle is
\begin{equation}
    E_i=\sqrt{m_i^2+p_i^2}\ .
\end{equation}
Consider the scattering of two particles of mass $m_1$ in the center-of-mass frame, with momenta $\pm p$. The total energy is
\begin{equation}
    E=2\sqrt{m_1^2+p^2}\ .
\end{equation}
If
\begin{equation}
    2m_1<E<\min\{3m_1,m_1+m_2\}\ ,
\end{equation}
the system lies below the first inelastic threshold, so scattering is purely elastic. In this regime one finds
\begin{equation}\label{eq:nonintegrabilecase}
    e^{ipL}S_{\text{elastic}}(E)=1\ ,
\end{equation}
or, writing $S_{\text{elastic}}(E)=e^{i\varphi(E)}$,
\begin{equation}
    Lp+\varphi(E)=2\pi n \ .
\end{equation}

In conclusion, a restricted version of the Bethe Ansatz remains valid in a limited energy window even for non-integrable theories. Although much less powerful than in the integrable case, it can still be useful, for example, to reconstruct the $S$-matrix from finite-volume spectral data \cite{Gabai:2019ryw}.

The discussion above is intrinsically tied to $1+1$-dimensional models. In
higher dimensions, imposing integrability in the sense of factorized
scattering is, under mild assumptions, sufficiently restrictive to imply a
trivial, essentially free, theory. Consequently, a direct higher-dimensional
analogue of Bethe--Ansatz quantization does not generally exist.
Nevertheless, the idea behind \eqref{eq:nonintegrabilecase}, namely relating
finite-size or thermal data to scattering phases, extends to generic
non-integrable theories in any dimension; we will come back to this point when
discussing the Dashen--Ma--Bernstein formula in the section on the thermodynamic
Bethe Ansatz.

\subsection{An example: the Lieb--Liniger model}

The Lieb--Liniger model describes $N$ identical bosons moving on a circle of length $L$ and interacting through a contact potential. In units such that $\hbar=2m=1$, the Hamiltonian is
\begin{equation}
    \op H
    =
    -\sum_{j=1}^N \partial_{x_j}^2
    + 2c \sum_{1\leq i<j\leq N} \delta(x_i-x_j) \ ,
\end{equation}
where $c\in\mathbb{R}$ is the coupling constant. The model is repulsive for $c>0$ and attractive for $c<0$. Historically this model was among the first models to be studied in the literature with the use of the Bethe Ansatz \cite{Lieb:1963rt,Lieb:1963zz,Yang:1968rm} (see also \cite{Franchini:2011BetheNotes} for a review).

\paragraph{Two-body scattering}

Let us start from the two-particle sector. Since the interaction is localized at coincident points, away from the locus $x_1=x_2$ the wave function solves the free Schr\"odinger equation. It is therefore natural to write it in ordered coordinates as
\begin{equation}\label{eq:wavefunctionLL}
    \Psi(x_1,x_2)
    =
    f(x_1,x_2)\,\Theta(x_2-x_1)
    +
    f(x_2,x_1)\,\Theta(x_1-x_2) \ ,
\end{equation}
where in each chamber we use the plane-wave Ansatz
\begin{equation}\label{eq:fLL}
    f(x_1,x_2)
    =
    A(k_1,k_2)\,e^{i k_1 x_1+i k_2 x_2}
    +
    A(k_2,k_1)\,e^{i k_2 x_1+i k_1 x_2} \ .
\end{equation}

The two coefficients depend on the normalization of the wave function, but their ratio is physical. It is natural to define the two-body scattering amplitude by
\begin{equation}\label{eq:SmatrixLL}
    S(k_1-k_2)
    =
    \frac{A(k_2,k_1)}{A(k_1,k_2)} \ .
\end{equation}
This is the coordinate Bethe Ansatz analogue of the Zamolodchikov--Faddeev relation discussed earlier.

To determine $S(k)$ one integrates the Schr\"odinger equation across the contact point $x_1=x_2$. The wave function is continuous, while its first derivative has a jump,
\begin{equation}\label{eq:jumpLL}
    \left[(\partial_{x_2}-\partial_{x_1})\Psi\right]_{x_2=x_1^+}
    -
    \left[(\partial_{x_2}-\partial_{x_1})\Psi\right]_{x_2=x_1^-}
    =
    2c\,\Psi(x_1,x_1) \ .
\end{equation}
Substituting the Ansatz \eqref{eq:wavefunctionLL}--\eqref{eq:fLL} into \eqref{eq:jumpLL} gives
\begin{equation}
    S(k)
    =
    \frac{k-i c}{k+i c} \ ,
    \qquad k\equiv k_1-k_2 \ .
\end{equation}
For $c>0$ this is a pure phase, as expected for elastic scattering in a repulsive theory. It is convenient to write it as
\begin{equation}\label{eq:phaseLL}
    S(k)
    =
    -e^{i\Phi(k)} \ ,
    \qquad
    \Phi(k)=2\arctan\!\left(\frac{k}{c}\right) \ ,
\end{equation}
so that
\begin{equation}\label{eq:kernelLL}
    K(k)= \Phi'(k)=\frac{2c}{c^2+k^2} \ .
\end{equation}
The function $K(k)$ will later appear, divided by $2\pi$, as the kernel of the thermodynamic Bethe Ansatz equations.

\begin{exercise}
    Starting from the Hamiltonian, derive the discontinuity condition \eqref{eq:jumpLL} and use it to reconstruct the two-body S-matrix.
\end{exercise}

\begin{solution}
    To derive the discontinuity condition it is convenient to introduce center-of-mass and relative coordinates,
\begin{equation}
    X=\frac{x_1+x_2}{2} \ , \qquad r=x_2-x_1 \ .
\end{equation}
In terms of these variables one has
\begin{equation}
    \partial_{x_1}=\frac{1}{2}\partial_X-\partial_r \ , \qquad
    \partial_{x_2}=\frac{1}{2}\partial_X+\partial_r \ ,
\end{equation}
and therefore
\begin{equation}
    \partial_{x_1}^2+\partial_{x_2}^2=\frac{1}{2}\partial_X^2+2\partial_r^2 \ .
\end{equation}
The two-body Schr\"odinger equation then becomes
\begin{equation}
    \left[-\frac{1}{2}\partial_X^2-2\partial_r^2+2c\,\delta(r)\right]\Psi(X,r)=E\,\Psi(X,r) \ .
\end{equation}
We now integrate this equation with respect to $r$ across a small interval $[-\varepsilon,\varepsilon]$ around the contact point. In the limit $\varepsilon\to0$, the regular terms vanish, while the delta-function contribution survives. One finds
\begin{equation}
    -2\Big[\partial_r\Psi(X,r)\Big]_{0^-}^{0^+}+2c\,\Psi(X,0)=0 \ ,
\end{equation}
or equivalently
\begin{equation}
    \Big[\partial_r\Psi(X,r)\Big]_{0^+}-\Big[\partial_r\Psi(X,r)\Big]_{0^-}=c\,\Psi(X,0) \ .
\end{equation}
Using
\begin{equation}
    \partial_r=\frac{1}{2}\big(\partial_{x_2}-\partial_{x_1}\big) \ ,
\end{equation}
we obtain the desired jump condition
\begin{equation}
    \left[(\partial_{x_2}-\partial_{x_1})\Psi\right]_{x_2=x_1^+}
    -
    \left[(\partial_{x_2}-\partial_{x_1})\Psi\right]_{x_2=x_1^-}
    =
    2c\,\Psi(x_1,x_1) \ ,
\end{equation}
which is exactly equation \eqref{eq:jumpLL}.

To reconstruct the S-matrix, let us introduce the shorthand notation
\begin{equation}
    A_{12}\equiv A(k_1,k_2) \ , \qquad A_{21}\equiv A(k_2,k_1) \ .
\end{equation}
In the chamber $x_2>x_1$ the wave function is
\begin{equation}
    \Psi_+(x_1,x_2)=A_{12}e^{ik_1x_1+ik_2x_2}+A_{21}e^{ik_2x_1+ik_1x_2} \ ,
\end{equation}
so that
\begin{equation}
    (\partial_{x_2}-\partial_{x_1})\Psi_+
    =
    i(k_2-k_1)A_{12}e^{ik_1x_1+ik_2x_2}
    +
    i(k_1-k_2)A_{21}e^{ik_2x_1+ik_1x_2} \ .
\end{equation}
Evaluating at coincidence $x_1=x_2=x$, this gives
\begin{equation}
    \left[(\partial_{x_2}-\partial_{x_1})\Psi\right]_{x_2=x_1^+}
    =
    i(k_1-k_2)(A_{21}-A_{12})e^{i(k_1+k_2)x} \ .
\end{equation}

In the opposite chamber $x_1>x_2$ we have
\begin{equation}
    \Psi_-(x_1,x_2)=A_{12}e^{ik_1x_2+ik_2x_1}+A_{21}e^{ik_2x_2+ik_1x_1} \ ,
\end{equation}
hence
\begin{equation}
    (\partial_{x_2}-\partial_{x_1})\Psi_-
    =
    i(k_1-k_2)A_{12}e^{ik_1x_2+ik_2x_1}
    +
    i(k_2-k_1)A_{21}e^{ik_2x_2+ik_1x_1} \ .
\end{equation}
At coincidence one finds
\begin{equation}
    \left[(\partial_{x_2}-\partial_{x_1})\Psi\right]_{x_2=x_1^-}
    =
    i(k_1-k_2)(A_{12}-A_{21})e^{i(k_1+k_2)x} \ .
\end{equation}

Subtracting the two expressions yields the jump of the derivative,
\begin{equation}
    \left[(\partial_{x_2}-\partial_{x_1})\Psi\right]_{x_2=x_1^+}
    -
    \left[(\partial_{x_2}-\partial_{x_1})\Psi\right]_{x_2=x_1^-}
    =
    2i(k_1-k_2)(A_{21}-A_{12})e^{i(k_1+k_2)x} \ .
\end{equation}
On the other hand, the wave function itself is continuous at the contact point and satisfies
\begin{equation}
    \Psi(x,x)=(A_{12}+A_{21})e^{i(k_1+k_2)x} \ .
\end{equation}
Substituting these expressions into the jump condition gives
\begin{equation}
    2i(k_1-k_2)(A_{21}-A_{12})e^{i(k_1+k_2)x}
    =
    2c(A_{12}+A_{21})e^{i(k_1+k_2)x} \ .
\end{equation}
After cancelling the common factor $2e^{i(k_1+k_2)x}$, we obtain
\begin{equation}
    i(k_1-k_2)(A_{21}-A_{12})=c(A_{12}+A_{21}) \ .
\end{equation}
Finally, using the definition of the two-body S-matrix,
\begin{equation}
    S(k_1-k_2)=\frac{A_{21}}{A_{12}} \ ,
\end{equation}
we arrive at
\begin{equation}
    i(k_1-k_2)(S-1)=c(1+S) \ ,
\end{equation}
which is immediately solved by
\begin{equation}
    S(k_1-k_2)=\frac{i(k_1-k_2)+c}{i(k_1-k_2)-c}
    =\frac{k_1-k_2-ic}{k_1-k_2+ic} \ .
\end{equation}
Therefore,
\begin{equation}
    S(k)=\frac{k-ic}{k+ic} \ , \qquad k\equiv k_1-k_2 \ ,
\end{equation}
in agreement with the result quoted above.
\end{solution}

\paragraph{Bound states}

The analytic structure of the two-body $S$-matrix already contains
information about the spectrum. In particular, poles of the $S$-matrix under
analytic continuation of the relative momentum may signal the presence of
bound states.

A bound state is characterized by a wave function that is normalizable in the
relative coordinate. For real relative momentum $k$, a scattering wave
function takes the asymptotic form
\begin{equation}
    \psi(x)\sim A\,e^{ikx}+B\,e^{-ikx}.
\end{equation}
Both terms are oscillatory and have constant modulus at spatial infinity;
they therefore describe two particles that can be arbitrarily far apart.

A localized state requires instead an exponentially decaying wave function.
This can be obtained by analytically continuing the relative momentum to
\begin{equation}
    k=i\kappa,
    \qquad
    \kappa>0.
\end{equation}
For $x>0$, the two plane waves become
\begin{equation}
    e^{ikx}=e^{-\kappa x},
    \qquad
    e^{-ikx}=e^{+\kappa x}.
\end{equation}
Normalizability requires the coefficient of the exponentially growing term to
vanish. Repeating the same argument for $x<0$, one obtains
\begin{equation}
    \psi_{\rm B}(x)\propto e^{-\kappa |x|},
\end{equation}
which is localized near $x=0$.

Equivalently, the $S$-matrix relates outgoing and incoming amplitudes. After
continuation to imaginary momentum, the outgoing wave becomes exponentially
decaying, while the incoming wave becomes exponentially growing. A bound
state exists when the matching conditions admit a non-trivial solution with
vanishing incoming amplitude. If the $S$-matrix is defined as the ratio of
outgoing to incoming coefficients, this condition appears as a pole at
\begin{equation}
    k=i\kappa,
    \qquad
    \kappa>0.
\end{equation}
Thus, a pole in the physical upper half-plane is the scattering-theory
manifestation of a normalizable bound-state wave function.

Let us now make this statement explicit in the Lieb--Liniger model. We
introduce center-of-mass and relative coordinates,
\begin{equation}
    x_+ = \frac{x_1+x_2}{2},
    \qquad
    x_- = \frac{x_1-x_2}{2},
\end{equation}
together with the corresponding momenta,
\begin{equation}
    k_+ = \frac{k_1+k_2}{2},
    \qquad
    k_- = \frac{k_1-k_2}{2}.
\end{equation}
Writing $A_{12}\equiv A(k_1,k_2)$ and $A_{21}\equiv A(k_2,k_1)$, the ansatz
\eqref{eq:wavefunctionLL}--\eqref{eq:fLL} gives
\begin{equation}
    \Psi(x_+,x_-)
    =
    e^{2ik_+x_+}
    \begin{cases}
        A_{21}e^{2ik_-x_-}+A_{12}e^{-2ik_-x_-}, & x_->0,\\[2mm]
        A_{12}e^{2ik_-x_-}+A_{21}e^{-2ik_-x_-}, & x_-<0.
    \end{cases}
\end{equation}
For real $k_-$ and $x_->0$, the term proportional to $A_{21}$ is the outgoing wave and the
one proportional to $A_{12}$ the incoming one, consistently with $S=A_{21}/A_{12}$.
The center-of-mass factor is a plane wave, which is delta-normalizable provided
\begin{equation}
    \mathrm{Im}(k_+)=0 .
\end{equation}
Moreover, if $\mathrm{Im}(k_-)>0$, the terms proportional to $A_{12}$ grow exponentially
as $|x_-|\to\infty$, and one must impose $A_{12}=0$. Conversely, if $\mathrm{Im}(k_-)<0$,
normalizability requires $A_{21}=0$.
Therefore, a non-trivial solution with either $A_{12}=0$ or $A_{21}=0$ exists only when
\begin{equation}
    k_1-k_2=\pm ic .
\end{equation}
Consider the pole of $S(k)=(k-ic)/(k+ic)$, namely
\begin{equation}
    k_1-k_2=-ic, \qquad A_{12}=0,
\end{equation}
i.e.\ vanishing incoming amplitude. The wave function then reduces to
\begin{equation}
    \Psi(x_+,x_-)
    =
    A_{21}e^{2ik_+x_+}
    \begin{cases}
        e^{cx_-}, & x_->0,\\
        e^{-cx_-}, & x_-<0,
    \end{cases}
    =
    A_{21}e^{2ik_+x_+}e^{c|x_-|}.
\end{equation}
Its norm in the relative coordinate is proportional to
\begin{equation}
    \int_{-\infty}^{+\infty} dx_-\,e^{2c|x_-|}
    =
    2\int_0^\infty dx_-\,e^{2cx_-},
\end{equation}
which converges if and only if
\begin{equation}
    c<0.
\end{equation}
Thus, only the attractive Lieb--Liniger model admits two-particle bound
states. Their wave function can be written as
\begin{equation}
    \Psi_{\rm bound}(x_1,x_2)
    \propto
    e^{2ik_+x_+}e^{c|x_-|}
    =
    e^{ik_{\rm bound}(x_1+x_2)/2}
    e^{-\frac{|c|}{2}|x_1-x_2|},
\end{equation}
where
\begin{equation}
    k_{\rm bound}=2k_+,
    \qquad
    E_{\rm bound}
    =
    k_1^2+k_2^2
    =
    \frac{k_{\rm bound}^2}{2}-\frac{c^2}{2}.
\end{equation}

For $c<0$, this pole lies in the physical upper half-plane,
$k_1-k_2=i|c|$, and produces the decaying wave function above. For $c>0$,
the pole lies in the lower half-plane and the corresponding wave function
grows at infinity instead of defining a bound state. In the following, we
will restrict our attention to the repulsive regime $c>0$.

\paragraph{Bethe equations and the Tonks--Girardeau limit}

Let us now place the system at finite volume and impose periodic boundary conditions. By dragging particle $j$ once around the circle, one obtains the Bethe equations, which take the form \eqref{eq:Bethe-Ansatz}, $e^{ik_jL}\prod_{\ell\neq j}S(k_j-k_\ell)=1$, namely
\begin{equation}\label{eq:BAforLL-product}
    e^{ik_jL}
    =
    \prod_{\ell\neq j}
    \frac{k_j-k_\ell+i c}{k_j-k_\ell-i c}
    =
    (-1)^{N-1}
    \prod_{\ell\neq j} e^{-i\Phi(k_j-k_\ell)} \ ,
\end{equation}
where $\Phi(k)$ is defined in \eqref{eq:phaseLL}. Taking the logarithm gives
\begin{equation}\label{eq:BAforLL}
    k_jL
    =
    2\pi I_j
    -
    \sum_{\ell\neq j}\Phi(k_j-k_\ell) \ ,
    \qquad j=1,\ldots,N \ .
\end{equation}
The quantum numbers $I_j$ are distinct integers for $N$ odd and distinct half-integers for $N$ even. In the repulsive regime $c>0$ all roots $k_j$ are real.

These are $N$ coupled nonlinear equations for the $N$ quasi-momenta. Even when explicit analytic solutions are unavailable, they already encode the exact finite-volume spectrum. The total momentum and energy are
\begin{equation}
    K=\sum_{j=1}^N k_j \ , \qquad
    E=\sum_{j=1}^N k_j^2 \ .
\end{equation}
\begin{figure}[t!]
    \centering
    \includegraphics[scale=0.25]{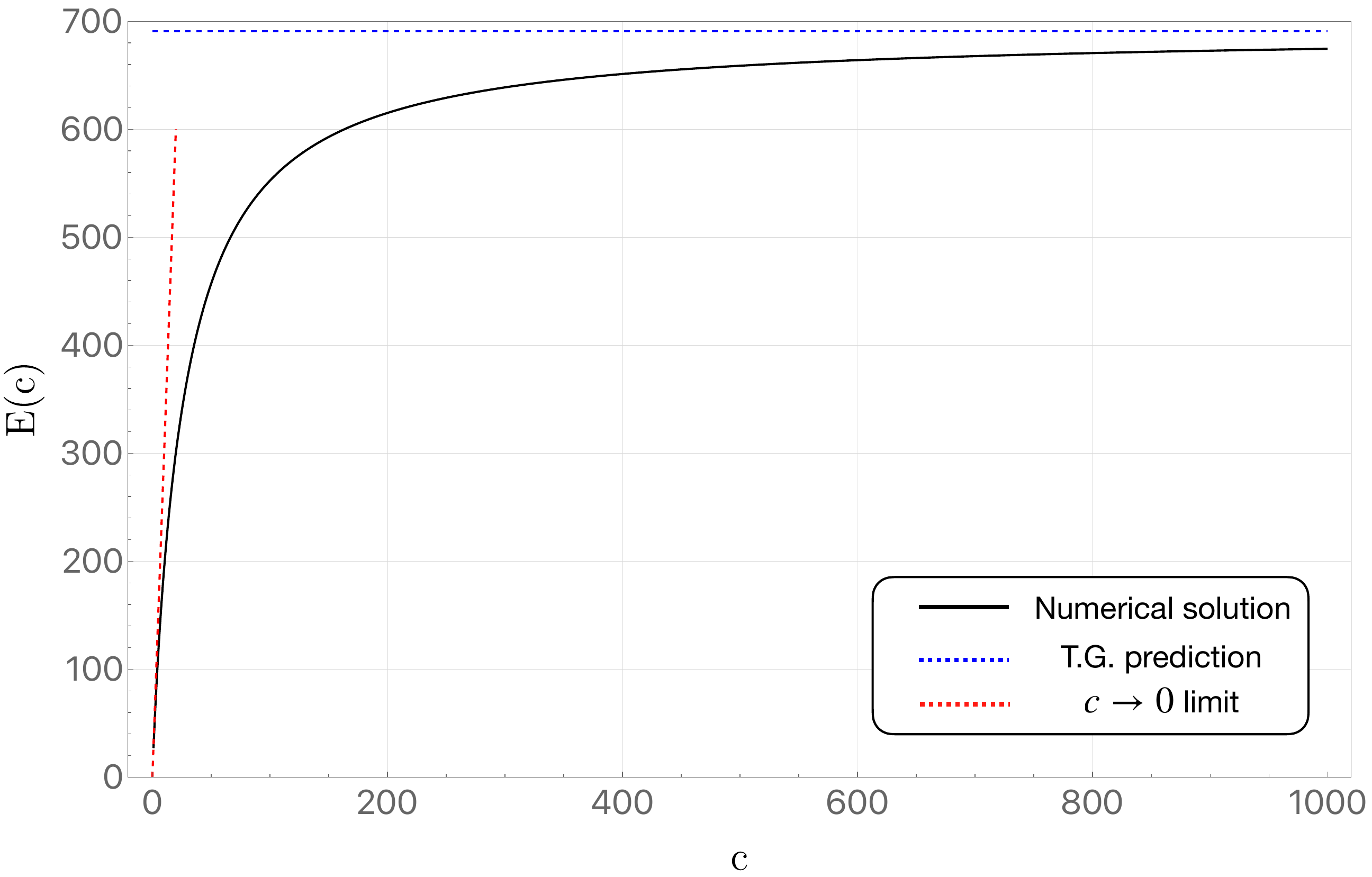}
    \caption{
        Numerical solution of the Bethe Ansatz equations for the ground-state energy of the Lieb--Liniger model with $N=6$ and $L=1$, as a function of $c$. At large $c$ the numerical solution approaches the Tonks--Girardeau prediction (dashed blue), while at small $c$ it approaches the weak-coupling prediction $E\simeq N(N-1)c/L$ (dashed red).
    }
    \label{Fig:TGregime}
\end{figure}

A numerical solution of the Bethe Ansatz equations, providing the energy as a function of the coupling $c$, is shown in Figure \ref{Fig:TGregime}.

A particularly instructive limit is the strong-coupling regime $c\to\infty$, known as the \textit{Tonks--Girardeau limit}. In this limit $\Phi(k)\to 0$, and the Bethe equations reduce to
\begin{equation}
    k_j=\frac{2\pi I_j}{L} \ .
\end{equation}
The ground state is obtained by filling the quantum numbers symmetrically around the origin,
\begin{equation}
    I_j = j-\frac{N+1}{2} \ , \qquad j=1,\ldots,N \ ,
\end{equation}
which is the familiar Fermi-sea configuration. Although the microscopic degrees of freedom are bosonic, in this limit the particles become impenetrable and the spectrum coincides with that of free fermions.

For finite positive $c$, the roots are shifted by the scattering phase, but the same Fermi-sea pattern of quantum numbers still labels the repulsive ground state. The equations can then be solved numerically or studied in the thermodynamic limit.

\begin{exercise}
    Solve the Bethe equations numerically for the repulsive Lieb--Liniger model. Compute the ground-state energy for fixed density and show that it approaches the free-fermion result in the Tonks--Girardeau regime. Study also the opposite limit $c\to 0^+$ and compare your analytic expectations with the numerical roots.
\end{exercise}
\begin{solution}
    As a simple exercise, let us solve numerically the Bethe equations of the repulsive Lieb--Liniger model for a finite number of particles and verify the approach to the Tonks--Girardeau (TG) limit. We consider for example \(N=6\) particles on a circle of length \(L=1\). For the ground state of an even number of bosons the Bethe quantum numbers are half-integers,
\[
I_j\in \left\{-\frac52,-\frac32,-\frac12,\frac12,\frac32,\frac52\right\}.
\]
The Bethe equations \eqref{eq:BAforLL} can be written as
\[
k_j L+\sum_{\ell=1}^{N}\Phi(k_j-k_\ell)=2\pi I_j,
\qquad
\Phi(k)=2\arctan\!\left(\frac{k}{c}\right),
\]
with \(c>0\) the interaction strength (the term \(\ell=j\) vanishes since \(\Phi(0)=0\)). Once the roots \(k_j\) are found, the energy is simply
\[
E(c)=\sum_{j=1}^{N} k_j^2.
\]

The numerical strategy is straightforward: for each value of \(c\) one solves the coupled algebraic system for the rapidities \(k_j\), starting from the free values
\[
k_j^{(0)}=\frac{2\pi}{L}I_j,
\]
which provide a convenient initial guess for the root finder\footnote{This can be easily done with the \texttt{Mathematica} function \texttt{FindRoot}.}. Repeating the procedure for a sequence of increasing couplings gives the full interpolation from weak to strong coupling. The full solution in \texttt{Mathematica} including the numerical code is provided in an attached file.

It is important to keep in mind which limit corresponds to the TG regime. In the present convention the scattering phase behaves as
\[
\Phi(k)=2\arctan\!\left(\frac{k}{c}\right)\longrightarrow 0
\qquad \text{for } c\to\infty,
\]
so the Bethe equations reduce to
\[
k_j L=2\pi I_j.
\]
Therefore the Tonks--Girardeau limit is reached at large coupling,
\[
k_j^{\mathrm{TG}}=\frac{2\pi}{L}I_j,
\]
and the corresponding ground-state energy is
\[
E_{\mathrm{TG}}
=
\sum_{j=1}^{N}\left(\frac{2\pi}{L}I_j\right)^2.
\]
For \(N=6\) and \(L=1\) this gives
\[
E_{\mathrm{TG}}
=
\sum_{I=\pm \frac12,\pm \frac32,\pm \frac52}
\left(\frac{2\pi}{L}I\right)^2
=\frac{35}{2}\,(2\pi)^2
\simeq 690.8723\ldots.
\]
In Figure \ref{Fig:TGregime} we show this prediction in dashed blue: one can check that when $c \gg 1$ the numerical results tend to the correct limit.

By contrast, in the weak-coupling limit \(c\to 0^+\) the ground-state rapidities collapse towards zero, as expected for free bosons, and consequently $E(c)\longrightarrow 0$.
This behavior can also be derived analytically. For \(c\to 0^+\), while keeping the roots ordered as
\[
k_1<k_2<\cdots<k_N,
\]
the phase shift admits the large-argument expansion
\[
2\arctan\!\left(\frac{k_j-k_\ell}{c}\right)
=
\pi\,\mathrm{sign}(k_j-k_\ell)
-\frac{2c}{k_j-k_\ell}
+O\!\left(\frac{c^3}{(k_j-k_\ell)^3}\right).
\]
Substituting this into the Bethe equations gives
\[
Lk_j+\sum_{\ell\neq j}\pi\,\mathrm{sign}(k_j-k_\ell)
-2c\sum_{\ell\neq j}\frac{1}{k_j-k_\ell}
=
2\pi I_j.
\]
Since the roots are ordered, one has
\[
\sum_{\ell\neq j}\mathrm{sign}(k_j-k_\ell)
=(j-1)-(N-j)=2j-N-1,
\]
and for the ground state this exactly matches the Bethe quantum numbers,
\[
2\pi I_j=\pi(2j-N-1).
\]
Therefore the \(O(c^0)\) terms cancel and the leading weak-coupling equation becomes
\[
Lk_j-2c\sum_{\ell\neq j}\frac{1}{k_j-k_\ell}=0.
\]
This immediately shows that the roots scale as \(k_j\sim \sqrt{c}\). Writing
\[
k_j=\sqrt{\frac{2c}{L}}\,x_j,
\]
the equation reduces to
\[
x_j=\sum_{\ell\neq j}\frac{1}{x_j-x_\ell}.
\]
This is the Stieltjes equation for the zeros of the Hermite polynomial \(H_N(x)\). Hence the weak-coupling rapidities are
\[
k_j=\sqrt{\frac{2c}{L}}\,x_j+O(c^{3/2}),
\qquad
H_N(x_j)=0.
\]
The energy then behaves as
\[
E(c)=\sum_{j=1}^N k_j^2
=
\frac{2c}{L}\sum_{j=1}^N x_j^2+O(c^2).
\]
Using the identity for the zeros of Hermite polynomials
\[
\sum_{j=1}^N x_j^2=\frac{N(N-1)}{2},
\]
one finally obtains the explicit weak-coupling asymptotics
\[
E(c)=\frac{N(N-1)}{L}\,c+O(c^2).
\]
In Figure \ref{Fig:TGregime} we show this prediction in dashed red and compare it with the numerical results.

\end{solution}

\paragraph{Thermodynamic limit}

We now take the thermodynamic limit,
\begin{equation}
    N,L\to\infty \ , \qquad n\equiv \frac{N}{L}=\text{fixed} \ .
\end{equation}
It is convenient to introduce the counting function
\begin{equation}\label{eq:countingLL}
    y(k)
    =
    k
    +
    \int_{-q}^{q}dk'\,\Phi(k-k')\,\rho(k') \ ,
\end{equation}
such that when $k = k_j$ at the Bethe roots, we have
\begin{equation}
    y(k_j)=\frac{2\pi I_j}{L} \ .
\end{equation}
Here $\rho(k)$ is the density of the occupied roots, i.e., the number of occupied roots in $[k,k+dk]$ is given by $L \rho(k) dk$. More generally one should also allow for holes, with density $\rho_h(k)$, and define the total density of available states
\begin{equation}
    \rho_t(k)=\rho(k)+\rho_h(k) \ .
\end{equation}

Since the number of available states in $[k,k+dk]$, i.e.\ of allowed values of $I$, is $dI = L \rho_t(k) dk$, we have
\begin{equation}
    2\pi \rho_t(k)
    =
    y'(k)
    =
    1
    +
    \int_{-q}^{q}dk'\,K(k-k')\,\rho(k') \ ,
\end{equation}
where $K(k)$ is the kernel \eqref{eq:kernelLL}.
Equivalently, we can derive the same result considering two consecutive available states,
\begin{equation}
    I_{j+1}-I_j=  1   \Rightarrow y(k_{j+1})- y(k_{j}) = \frac{2 \pi}{L} \ ,
\end{equation}
which implies  \begin{equation}
    y'(k_j) (k_{j+1}-k_j) \sim  \frac{2 \pi}{L}  \ ,
\end{equation}
and since the spacing between consecutive available states is $(k_{j+1}-k_j) \sim 1/(L \rho_t(k_j))$ we conclude $y' = 2 \pi \rho_t$ as above. Note that the spacing between consecutive \emph{roots} measures $\rho$ rather than $\rho_t$ whenever there are holes; the two coincide for the ground state discussed below.
At zero temperature in the repulsive ground state all available levels in the interval $[-q,q]$ are filled, so $\rho_h(k)=0$ there and therefore
\begin{equation}\label{eq:LLdensity}
    \rho(k)
    =
    \frac{1}{2\pi}
    +
    \frac{1}{2\pi}
    \int_{-q}^{q}dk'\,
    \frac{2c}{c^2+(k-k')^2}\,\rho(k') \ .
\end{equation}
This is the Lieb--Liniger integral equation for the ground-state root density.

The endpoint $q$ is not arbitrary: it is fixed by the particle density,
\begin{equation}\label{eq:densityLL}
    n=\frac{N}{L}=\int_{-q}^{q}dk\,\rho(k) \ .
\end{equation}
Once $\rho(k)$ is known, the momentum and energy densities follow from
\begin{equation}
    p=\frac{K}{L}=\int_{-q}^{q}dk\,k\,\rho(k) \ ,
    \qquad
    e=\frac{E}{L}=\int_{-q}^{q}dk\,k^2\,\rho(k) \ .
\end{equation}
For the ground state, symmetry implies $\rho(-k)=\rho(k)$ and hence
\begin{equation}
    p_{\text{GS}}=0 \ , \qquad
    e_{\text{GS}}=2\int_{0}^{q}dk\,k^2\,\rho(k) \ .
\end{equation}

In the Tonks--Girardeau limit the kernel vanishes, so the density becomes constant,
\begin{equation}
    \rho(k)=\frac{1}{2\pi} \ ,
    \qquad
    q=\pi n \ ,
\end{equation}
and therefore
\begin{equation}
    e_{\text{GS}}
    =
    \frac{q^3}{3\pi}
    =
    \frac{\pi^2}{3}n^3 \ .
\end{equation}
This is exactly the ground-state energy density of a free one-dimensional Fermi gas, again confirming the Tonks--Girardeau interpretation.

\begin{exercise}
    Expand the kernel of the Lieb--Liniger equation for large $c$ and compute the density $\rho(k)$ up to $\mathcal O(1/c^2)$. Use \eqref{eq:densityLL} to determine the corresponding Fermi momentum $q$ at fixed particle density, and then compute the first strong-coupling correction to the ground-state energy density.
\end{exercise}
\begin{solution}

Let us now solve the standard thermodynamic-limit exercise for the repulsive Lieb--Liniger model at large coupling. The integral equation for the root density is
\[
\rho(k)
=
\frac{1}{2\pi}
+
\frac{1}{2\pi}
\int_{-q}^{q}
\frac{2c}{c^2+(k-p)^2}\,\rho(p)\,dp,
\]
where \(q\) is the Fermi momentum. We also impose the fixed-density condition \eqref{eq:densityLL},
\[
n=\int_{-q}^{q}\rho(k)\,dk.
\]

For \(c\to\infty\) we expand the kernel as
\[
\frac{2c}{c^2+(k-p)^2}
=
\frac{2}{c}
-\frac{2(k-p)^2}{c^3}
+O(c^{-5}).
\]
To determine \(\rho(k)\) up to \(O(c^{-2})\), it is enough to keep only the leading term \(2/c\), since the next correction starts at order \(c^{-3}\). The integral equation then becomes
\[
\rho(k)
=
\frac{1}{2\pi}
+
\frac{1}{\pi c}\int_{-q}^{q}\rho(p)\,dp
+O(c^{-3}).
\]
The right-hand side is independent of \(k\), so \(\rho(k)\) is constant to this order. Writing
\[
\rho(k)=\rho_0+O(c^{-3}),
\]
we obtain
\[
\rho_0
=
\frac{1}{2\pi}\frac{1}{1-\frac{2q}{\pi c}}
+O(c^{-3}),
\]
and therefore
\[
\rho(k)
=
\frac{1}{2\pi}
+
\frac{q}{\pi^2 c}
+
\frac{2q^2}{\pi^3 c^2}
+O(c^{-3}).
\]
This is the density up to \(O(c^{-2})\) at fixed \(q\).

We now use the density constraint. Since \(\rho(k)\) is constant to this order,
\[
n
=
2q\,\rho_0
=
\frac{q}{\pi}
\left(
1+\frac{2q}{\pi c}+\frac{4q^2}{\pi^2 c^2}
\right)
+O(c^{-3}).
\]
Inverting this series at fixed \(n\) gives
\[
q
=
\pi n
\left(
1-\frac{2n}{c}+\frac{4n^2}{c^2}
\right)
+O(c^{-3}).
\]
Substituting back into \(\rho(k)\), one finds that the \(1/c^2\) term cancels, so at fixed density
\[
\rho(k)
=
\frac{1}{2\pi}
+
\frac{n}{\pi c}
+O(c^{-3}).
\]

Finally, the ground-state energy density is
\[
\frac{E_0}{L}
=
\int_{-q}^{q}k^2\rho(k)\,dk
=
\frac{2q^3}{3}\rho_0 = \frac{q^3}{3\pi}
\left(
1+\frac{2q}{\pi c}+\frac{4q^2}{\pi^2 c^2}
\right)
+O(c^{-3}) \ .
\]
Replacing \(q\) by the fixed-density expansion found above yields
\[
\frac{E_0}{L}
=
\frac{\pi^2 n^3}{3}
\left(
1-\frac{4n}{c}+O(c^{-2})
\right),
\]
or, equivalently, in terms of the dimensionless coupling \(\gamma=c/n\),
\[
\frac{E_0}{L}
=
\frac{\pi^2 n^3}{3}
\left(
1-\frac{4}{\gamma}+O(\gamma^{-2})
\right).
\]
The leading term is the free-fermion/Tonks--Girardeau energy density, while the negative \(1/c\) correction describes the first effect of a large but finite repulsion.
\end{solution}

\begin{exercise}
Consider the periodic XXX spin-$\tfrac12$ chain with Hamiltonian
\begin{equation}
    H=J\sum_{i=1}^{L}\bigl[\mathbb 1_{i,i+1}-P_{i,i+1}\bigr],
\end{equation}
where $\mathbb 1$ is the identity operator and $P_{i,i+1}$ exchanges the spins at
sites $i$ and $i+1$. Recall that $P_{i,i+1}=\tfrac12+2\,\vec S_i\cdot\vec S_{i+1}$,
so that $J>0$ describes a ferromagnet and $J<0$ an antiferromagnet.
\begin{enumerate}
    \item Consider the ferromagnetic vacuum $|\!\uparrow\uparrow\ldots\uparrow\rangle$
    and its one-magnon excitation. Using the plane-wave Ansatz
    \begin{equation}
        |\psi\rangle=\sum_{j=1}^{L}e^{-ikj}|j\rangle,
    \end{equation}
    where $|j\rangle$ denotes the state with the spin at site $j$ flipped, show that
    the dispersion relation is
    \begin{equation}
        E=2J(1-\cos k).
    \end{equation}

    \item Repeat the analysis in the two-magnon sector and derive the S-matrix
    \begin{equation}
        S(\lambda_1,\lambda_2)=\frac{\lambda_1-\lambda_2+i}{\lambda_1-\lambda_2-i},
        \qquad
        e^{ik}=\frac{\lambda+\frac i2}{\lambda-\frac i2}.
    \end{equation}
    Write the corresponding Bethe equations in terms of the rapidities $\lambda_j$,
    and show that the energy of an $M$-magnon state is
    $E=\sum_j J/(\lambda_j^2+\frac14)$.

    \item Solve the Bethe equations for short chains, for instance $2\le L\le4$, and
    compare the resulting spectrum with direct diagonalization of the Hamiltonian.
    Show that the Hamiltonian commutes with the total spin, so that each eigenstate
    belongs to an $SU(2)$ multiplet. Then verify that:
    \begin{itemize}
        \item finite Bethe roots describe only the highest-weight states of each
        multiplet; the descendants, obtained by acting with
        $S^-_{\rm tot}$, correspond to roots sent to $\lambda=\infty$, where the
        momentum and the energy of the magnon vanish;
        \item some highest-weight states correspond to \emph{singular} solutions.
        For $L=4$, $M=2$, find the real solution $\lambda=\pm1/(2\sqrt3)$ and the
        singular one $\lambda=\pm\tfrac i2$, and identify the corresponding
        eigenvalues in the exact spectrum $E/J=\{0,2,2,2,4,6\}$.
    \end{itemize}

    \item Consider the thermodynamic limit at fixed magnon density
    $m=M/L$. Introduce a root density $\rho(\lambda)$ and a hole density
    $\rho_h(\lambda)$, and derive the integral equation that replaces the
    finite-volume Bethe equations. Specialize it to the state in which all real
    rapidities in an interval $[-B,B]$ are occupied, and compare its structure with
    the Lieb--Liniger equation derived above. For which sign of $J$ is this state
    the ground state at fixed $m$? Explain why, for the other sign, it is not.

    \item (Optional) For $J<0$, consider half filling, $M=L/2$, where $B\to\infty$.
    Solve the integral equation by Fourier transform and show that
    \begin{equation}
        \rho(\lambda)=\frac{1}{2\cosh\pi\lambda},
        \qquad
        \frac{E_0}{L}=-2|J|\log2 .
    \end{equation}
\end{enumerate}
\end{exercise}

\begin{solution}
    We consider the periodic XXX spin-\(\tfrac12\) chain with periodic identification \(L+1\equiv 1\). We take as reference state the ferromagnetic vacuum
\[
|\Omega\rangle=|\uparrow\uparrow\cdots\uparrow\rangle,
\]
which is an exact zero-energy eigenstate, since every neighboring pair is symmetric and therefore \(P_{i,i+1}|\Omega\rangle=|\Omega\rangle\).

\begin{itemize}
    \item[1.] Let \(|j\rangle\) denote the state with the spin at site \(j\) flipped,
\[
|j\rangle=S_j^-|\Omega\rangle.
\]
Only the two bonds adjacent to \(j\) act non-trivially, and one finds
\[
H|j\rangle
=
J\bigl(2|j\rangle-|j-1\rangle-|j+1\rangle\bigr),
\]
with periodic convention on the site labels. We now use the plane-wave ansatz
\[
|\psi(k)\rangle=\sum_{j=1}^{L}e^{-ikj}|j\rangle.
\]
Acting with the Hamiltonian gives
\begin{multline}
H|\psi(k)\rangle
=
J\sum_{j=1}^{L}e^{-ikj}\bigl(2|j\rangle-|j-1\rangle-|j+1\rangle\bigr) =
J\bigl(2-e^{ik}-e^{-ik}\bigr)\sum_{j=1}^{L}e^{-ikj}|j\rangle \\ =
2J(1-\cos k)\,|\psi(k)\rangle.
\end{multline}
Hence the dispersion relation is
\[
E(k)=2J(1-\cos k).
\]
\item[2.]
In the two-magnon sector we write the state as
\[
|\Psi\rangle=\sum_{1\le x<y\le L}\psi(x,y)\,|x,y\rangle,
\]
where \(|x,y\rangle\) denotes the configuration with down spins at sites \(x\) and \(y\). For well-separated magnons, \(y>x+1\), the Schr\"odinger equation becomes
\[
E\,\psi(x,y)
=
J\Bigl[
4\psi(x,y)-\psi(x-1,y)-\psi(x+1,y)-\psi(x,y-1)-\psi(x,y+1)
\Bigr].
\]
This suggests the coordinate Bethe ansatz
\[
\psi(x,y)
=
A_{12}e^{-i(k_1x+k_2y)}+A_{21}e^{-i(k_2x+k_1y)},
\qquad x<y.
\]
Substituting into the bulk equation immediately gives the additive energy
\[
E=2J(1-\cos k_1)+2J(1-\cos k_2).
\]

The non-trivial information comes from the contact equation at \(y=x+1\). In that case the bond joining the two magnons contributes zero, and one finds
\[
E\,\psi(x,x+1)
=
J\Bigl[2\psi(x,x+1)-\psi(x-1,x+1)-\psi(x,x+2)\Bigr].
\]
Substituting the Bethe wave function and simplifying yields
\[
\frac{A_{21}}{A_{12}}
=
-\frac{1-2e^{-ik_2}+e^{-i(k_1+k_2)}}{1-2e^{-ik_1}+e^{-i(k_1+k_2)}}.
\]
It is convenient to parametrize the momenta in terms of rapidities \(\lambda\) by
\[
e^{ik}=\frac{\lambda+\frac{i}{2}}{\lambda-\frac{i}{2}}.
\]
In this parametrization,
\[
\frac{A_{21}}{A_{12}}
=
\frac{\lambda_1-\lambda_2-i}{\lambda_1-\lambda_2+i}.
\]
Equivalently, defining the two-body S-matrix as the inverse ratio
\[
S(\lambda_1,\lambda_2)\equiv \frac{A_{12}}{A_{21}} = \frac{\lambda_1-\lambda_2+i}{\lambda_1-\lambda_2-i},
\]
which is exactly the expression quoted in the exercise. Since the plane waves here are written as \(e^{-ikx}\), this \(S\) is the inverse of the ratio \(A_{21}/A_{12}\) used for Lieb--Liniger.

The periodic boundary conditions now give the Bethe equations. When a magnon goes once around the chain, it accumulates its free phase and scatters against all the other magnons. For \(M\) magnons this gives
\[
e^{ik_jL}=\prod_{\ell\neq j}S(\lambda_j,\lambda_\ell),
\qquad j=1,\dots,M,
\]
or, equivalently, \(e^{ik_jL}\prod_{\ell\neq j}(A_{21}/A_{12})(\lambda_j,\lambda_\ell)=1\), which has the same form as \eqref{eq:Bethe-Ansatz}.
Using the rapidity parametrization, the Bethe equations become
\[
\left(\frac{\lambda_j+\frac{i}{2}}{\lambda_j-\frac{i}{2}}\right)^L
=
\prod_{\ell\neq j}^{M}
\frac{\lambda_j-\lambda_\ell+i}{\lambda_j-\lambda_\ell-i},
\qquad j=1,\dots,M.
\]
It is also useful to rewrite the one-particle energy in rapidity form. Since
\[
\cos k=\frac{\lambda^2-\frac14}{\lambda^2+\frac14},
\]
we get
\[
2J(1-\cos k)=\frac{J}{\lambda^2+\frac14}.
\]
Therefore the energy of an \(M\)-magnon state is
\[
E=\sum_{j=1}^{M}\frac{J}{\lambda_j^2+\frac14}.
\]

\item[3.]
This is the part that is most naturally handled in the Mathematica file. The two things to compare are:
\begin{enumerate}
\item[$\star$] the spectrum obtained by direct diagonalization of
\[
H=J\sum_{i=1}^{L}(1-P_{i,i+1})
\]
for \(L=3,4\);
\item[$\star$] the energies obtained from the Bethe roots by means of
\[
E=\sum_{j=1}^{M}\frac{J}{\lambda_j^2+\frac14}.
\]
\end{enumerate}
The one-magnon sector already provides a simple analytic check: for
\[
k=\frac{2\pi n}{L},
\]
the energies are
\[
E_n=2J\left(1-\cos\frac{2\pi n}{L}\right).
\]
For instance, for \(L=3\) this gives
\[
E=\{0,3J,3J\},
\]
while for \(L=4\) one finds
\[
E=\{0,2J,4J,2J\}.
\]
The state with \(k=0\) and \(E=0\) is the descendant \(S^-_{\rm tot}|\Omega\rangle\) of the vacuum, corresponding to \(\lambda=\infty\).

In the two-magnon sector with \(L=4\), direct diagonalization gives \(E/J=\{0,2,2,2,4,6\}\). Only two of these states are highest-weight states with two finite roots. The real solution \(\lambda=\pm1/(2\sqrt3)\) gives \(E=6J\), while the singlet with \(E=2J\) corresponds to the singular solution \(\lambda=\pm\tfrac i2\), for which the individual magnon energies diverge and must be regularized. The remaining four states are descendants: \(E=0\) has two roots at infinity, while \(E=2J,4J,2J\) are the descendants of the one-magnon states, with one root at infinity. The higher-magnon sectors are then treated numerically in Mathematica by solving the finite-volume Bethe equations and comparing with the exact diagonalization of the Hamiltonian matrix.

\item[4.]Let \(M\) be the number of magnons and consider the thermodynamic limit
\[
L\to\infty,
\qquad
M\to\infty,
\qquad
\frac{M}{L}=m\quad\text{fixed}.
\]
Introduce the counting function
\[
Z(\lambda)
=
\frac{1}{2\pi}
\left[
Lp(\lambda)-\sum_{j=1}^{M}\Phi(\lambda-\lambda_j)
\right],
\]
where
\[
p(\lambda)=i\log\frac{\lambda+\frac{i}{2}}{\lambda-\frac{i}{2}},
\qquad
\Phi(\lambda)=i\log\frac{\lambda+i}{\lambda-i}.
\]
The Bethe equations are equivalent to
\[
Z(\lambda_j)=I_j,
\]
with \(I_j\) the Bethe quantum numbers. In the thermodynamic limit the roots condense on an interval \([-B,B]\), and we introduce a root density \(\rho(\lambda)\) and a hole density \(\rho_h(\lambda)\). Differentiating the counting function gives
\[
\rho(\lambda)+\rho_h(\lambda)
=
\frac{1}{2\pi}p'(\lambda)
-\frac{1}{2\pi}\int_{-B}^{B}\Phi'(\lambda-\mu)\rho(\mu)\,d\mu.
\]
Now
\[
p'(\lambda)=\frac{1}{\lambda^2+\frac14},
\qquad
\Phi'(\lambda)=\frac{2}{\lambda^2+1},
\]
so it is convenient to define
\[
a_n(\lambda)=\frac{1}{2\pi}\frac{n}{\lambda^2+\frac{n^2}{4}}.
\]
Then the integral equation becomes
\[
\rho(\lambda)+\rho_h(\lambda)
=
a_1(\lambda)-\int_{-B}^{B}a_2(\lambda-\mu)\rho(\mu)\,d\mu.
\]
Let us now consider the state in which all the available real rapidities in
$[-B,B]$ are occupied, so that $\rho_h(\lambda)=0$ for $\lambda\in[-B,B]$. The
equation then reduces to
\begin{equation}
    \rho(\lambda)+\int_{-B}^{B}a_2(\lambda-\mu)\rho(\mu)\,d\mu=a_1(\lambda),
\end{equation}
with $B$ fixed by $m=\int_{-B}^{B}\rho(\lambda)d\lambda$, and energy density
\begin{equation}
    \frac{E}{L}=J\int_{-B}^{B}\frac{\rho(\lambda)}{\lambda^2+\frac14}\,d\lambda .
\end{equation}
Some care is needed in interpreting this state. For $J>0$ every real root carries
positive energy, while the descendants $(S^-_{\rm tot})^M|\Omega\rangle$ of the
ferromagnetic vacuum have zero energy in every sector. In the Bethe Ansatz these
descendants correspond to roots sent to $\lambda=\infty$ (where $p(\lambda)\to0$ and
the energy vanishes), and they are not captured by finite real roots. Hence, for
$J>0$, the filled real-root sea is \emph{not} the ground state at fixed $M$: it is
rather the highest-energy state of the sector. For example, for $L=4$, $M=2$ the
exact spectrum is $E/J=\{0,2,2,2,4,6\}$, and the real solution
$\lambda=\pm1/(2\sqrt3)$ gives $E=6J$.

The situation is reversed in the antiferromagnetic regime $J<0$: then each real
root lowers the energy, and filling all of them gives the ground state at fixed
magnon density. The absolute ground state is reached at half filling,
$M=L/2$, where $B\to\infty$. The equation can then be solved by Fourier transform,
\begin{equation}
    \rho(\lambda)=\frac{1}{2\cosh\pi\lambda},
    \qquad
    \frac{E_0}{L}=J\int_{-\infty}^{\infty}\frac{d\lambda}{(\lambda^2+\frac14)\,2\cosh\pi\lambda}
    =2J\log2=-2|J|\log 2 ,
\end{equation}
which reproduces Hulth\'en's classic result for the antiferromagnetic Heisenberg chain.

\end{itemize}
\end{solution}

       \subsubsection{L\"uscher corrections: particles wrapping around the world}

So far we have used the Bethe--Yang equations as if the finite-volume theory were obtained from the infinite-volume one simply by imposing periodicity. This is not quite true in quantum field theory. At finite volume, virtual particles can propagate around the compact spatial direction before being reabsorbed, and such processes have no analogue in infinite volume. They generate finite-size effects that are not captured by the asymptotic Bethe Ansatz. The corresponding corrections were analyzed systematically by M.~L\"uscher \cite{Luscher:1983rk,Luscher:1985dn,Luscher:1986pf}.

\begin{figure}[!ht]
    \centering
    \begin{tikzpicture}[scale=1.2]

    \def\a{2}
    \def\b{0.6}
    \def\h{4}

    \draw[thick] (0,0) ellipse (2 and 0.6);

    \draw[thick] (-\a,0) -- (-\a,-\h);
    \draw[thick] (\a,0) -- (\a,-\h);

    \draw[very thick,red,->] (0,-4.6) -- (0,-3.6);
    \draw[very thick,red,->] (0,-3.6) -- (0,-1.6);
    \draw[very thick,red] (0,-1.6) -- (0,-0.6);

    \draw[very thick,blue] (0,-2) ellipse (2 and 0.6);
    \fill[black] (0,-2.6) circle (4pt);

    \draw[thick,dashed] (0,-4) ellipse (2 and 0.6);

    \draw[thick]
      (0,-4) ++(-2,0)
      arc[start angle=180,end angle=360,x radius=\a,y radius=\b];

    \end{tikzpicture}
    \caption{Schematic representation of the virtual processes responsible for L\"uscher corrections. The red line represents the propagation of a physical particle, while the blue loop corresponds to a virtual excitation wrapping around the compact spatial direction.}
    \label{fig:figLusher}
\end{figure}
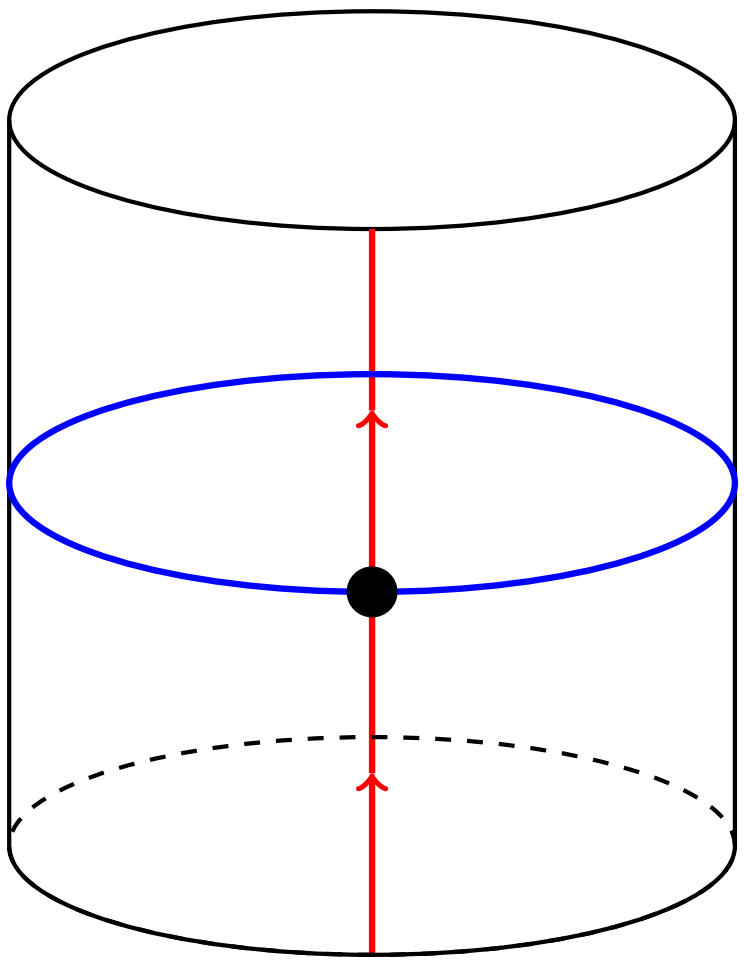

The physical picture is simple. Consider a theory on a cylinder of circumference $L$. In addition to the propagation of a physical particle between two points, one must also allow for virtual particles that wrap around the cylinder one or more times. These \emph{particles wrapping around the world} modify propagators, energy levels, and more generally all finite-volume observables. A schematic representation of this mechanism is shown in Fig.~\ref{fig:figLusher}.

\noindent
Let us now estimate the parametric size of these corrections. From now on we assume that the theory has a mass gap, so that the lightest particle has mass $m>0$. The massless case is more subtle because exponential suppression is typically replaced by power-like finite-size effects.

In Euclidean signature, the free propagator of a massive particle in two dimensions is
\begin{equation}
    G_\infty(x,\tau)
    =
    \frac{1}{2\pi}
    K_0\!\left(m\sqrt{x^2+\tau^2}\right),
\end{equation}
where $K_0$ is the modified Bessel function of the second kind. For large Euclidean distance $r=\sqrt{x^2+\tau^2}$ one has
\begin{equation}
    K_0(mr)\sim \sqrt{\frac{\pi}{2mr}}\,e^{-mr},
    \qquad mr\gg 1.
\end{equation}
Thus a massive propagator is exponentially suppressed, up to an algebraic prefactor. This already suggests that a particle wrapping once around a circle of length $L$ should produce a correction of order
\begin{equation}
    e^{-mL},
\end{equation}
possibly multiplied by powers of $1/L$.

To make the argument concrete, consider weakly coupled Euclidean $\phi^4$ theory,
\begin{equation}
    \mathcal{L}_E
    =
    \frac{1}{2}(\partial\phi)^2
    +
    \frac{m^2}{2}\phi^2
    +
    \frac{\lambda}{4!}\phi^4 \ .
\end{equation}
At first order in $\lambda$, the leading correction to the two-point function is the tadpole self-energy,
\begin{equation}
    \Pi
    =
    \begin{tikzpicture}[scale=3]
        \draw[red] (.15,0) -- (1.5,0);
        \draw[blue] (.75,.25) circle (.25);
        \draw[black,fill=black] (.75,0) circle (.05);
    \end{tikzpicture}
    \, .
\end{equation}

At finite volume, the spatial direction is periodic and the free propagator can be written using the method of images \footnote{For a free massive scalar on $S^1_L\times\mathbb R$, with
$x\sim x+L$, Poisson resummation gives
$$
G_L(x,\tau)
=
\frac{1}{L}\sum_{n\in\mathbb Z}
\int\frac{d\omega}{2\pi}\,
\frac{e^{i\frac{2\pi n}{L}x+i\omega\tau}}
{\omega^2+\left(\frac{2\pi n}{L}\right)^2+m^2}
=
\sum_{\ell\in\mathbb Z}G_\infty(x+\ell L,\tau)
=
\frac{1}{2\pi}\sum_{\ell\in\mathbb Z}
K_0\!\left(
m\sqrt{(x+\ell L)^2+\tau^2}
\right) .
$$}

\begin{equation}
    G_L(x,\tau)
    =
    \sum_{n\in\mathbb{Z}} G_\infty(x+nL,\tau)
    =
    \frac{1}{2\pi}
    \sum_{n\in\mathbb{Z}}
    K_0\!\left(m\sqrt{(x+nL)^2+\tau^2}\right).
\end{equation}
The term with $n=0$ is the infinite-volume propagator, while the terms with $n\neq0$ describe virtual propagation with non-trivial winding number around the cylinder.

The finite-volume part of the tadpole is therefore
\begin{equation}
    \delta\Pi_L
    \propto
    \lambda\Bigl[G_L(0,0)-G_\infty(0,0)\Bigr]
    =
    \frac{\lambda}{2\pi}
    \sum_{n\neq0}K_0(m|n|L).
\end{equation}
Using the large-argument asymptotics $K_0(x) \sim \sqrt{\pi} e^{-x}/\sqrt{2 x}$, we find
\begin{equation}
    \delta\Pi_L
    \sim
    \frac{\lambda}{2\pi}
    \sum_{n\neq0}
    \sqrt{\frac{\pi}{2m|n|L}}\,
    e^{-m|n|L},
    \qquad mL\gg1.
\end{equation}
The leading contribution comes from the sectors with $|n|=1$, namely from a single wrapping around the world:
\begin{equation}
    \delta\Pi_L
    =
    \mathcal{O}\!\left(\frac{e^{-mL}}{\sqrt{mL}}\right).
\end{equation}
The crucial point is the exponential factor $e^{-mL}$; the precise power of $L$ multiplying it depends on the observable and on the spacetime dimension.

This simple example captures the general lesson. Finite-volume effects are not exactly encoded by the Bethe--Yang equations because virtual particles can wind around the compact direction. In a massive theory these effects are exponentially small at large volume, which is why the asymptotic Bethe Ansatz works so well when $mL\gg1$. The corresponding corrections to energies and matrix elements are what one usually calls \emph{L\"uscher corrections}.

In integrable quantum field theory, these wrapping effects admit a more systematic description. For example, the leading correction generated by a virtual particle circulating around the cylinder is often called the \emph{F-term}, while additional corrections associated with virtual bound-state processes are known as \emph{$\mu$-terms}. We will not derive these formulas here. For the purposes of this course, the important message is that finite-volume corrections are generically invisible to the asymptotic Bethe Ansatz, but are exponentially suppressed in the large-volume regime.

\subsection{Thermodynamic Bethe Ansatz}

We now turn to an apparently different problem: the thermodynamics of an integrable model. We have already encountered some of the relevant ideas in the Lieb--Liniger example, but we now discuss the general structure for a relativistic integrable field theory.

For simplicity, we begin with a theory with a single particle species and diagonal scattering. Let $E(\theta)$ and $p(\theta)$ denote the one-particle energy and momentum, and write the two-body S-matrix as
\begin{equation}
    S(\theta)=e^{i\delta(\theta)} \ .
\end{equation}
For the interacting models considered below, $S(0)=-1$. Therefore choose the branch of the scattering phase such that $\delta(0) = \pi$.
Taking the logarithm of the Bethe--Yang equations \eqref{eq:Bethe-Ansatz} for an $N$-particle state then gives
\begin{equation}
    p(\theta_j)L+\sum_{k}\delta(\theta_j-\theta_k)=2\pi I_j+\pi \ ,
\end{equation}
where the $I_j$ are the Bethe quantum numbers (integers or half-integers, depending on $N$ and on the branch chosen for the logarithm).

In the thermodynamic limit,
\begin{equation}
    N\to\infty \ , \qquad
    L\to\infty \ , \qquad
    \frac{N}{L}\ \text{fixed},
\end{equation}
the Bethe roots condense into a continuum. It is convenient to introduce the counting function\paragraph{}
\begin{equation}
    Z(\theta)=\frac{1}{2\pi} \left[p(\theta)L+\sum_k\delta(\theta-\theta_k)-\pi\right],
\end{equation}
which is defined for every real $\theta$, not only at the roots. Similarly to what we saw in the case of the Lieb--Liniger model, we have
\begin{equation}
    Z(\theta_j) = I_j \ ,
\end{equation}
by definition. More generally, every rapidity $\theta$ at which $Z(\theta)$ takes an allowed (integer or half-integer) value is an \emph{available} rapidity: if it is occupied by a root we call it a particle, otherwise a \emph{hole}. We assume that $Z(\theta)$ is monotonically increasing, which is the case in all the examples below.

We then define the density of occupied roots $\rho(\theta)$, so that the number of roots in $[\theta,\theta+d\theta]$ is by definition $L \rho(\theta)d\theta$, and similarly the density of holes $\rho^h(\theta)$ and the total density of available rapidities $\rho^{\rm tot}(\theta)$, such that
\begin{equation}
\rho^{\rm tot}(\theta)=\rho(\theta)+\rho^h(\theta) \ .
\end{equation}
Consecutive available rapidities correspond to consecutive allowed values of $Z$, so the number of available rapidities in $[\theta,\theta+d\theta]$ is $Z'(\theta)d\theta$. Note that the spacing between two consecutive \emph{roots} measures $\rho$, not $\rho^{\rm tot}$, since there can be holes between them; the two coincide only for a completely filled distribution, such as the Lieb--Liniger ground state. In the thermodynamic limit the sum over roots becomes an integral,
\begin{equation}
    \sum_k \delta(\theta-\theta_k) \to L \int_{-\infty}^\infty d\theta' \ \rho(\theta') \delta(\theta-\theta')  \ ,
\end{equation}
and differentiating $Z(\theta)$ we conclude that
\begin{equation}\label{eq:BAThermoLimit}
    \rho(\theta)+\rho^h(\theta)=\rho^{\rm tot}(\theta) = \frac{Z'(\theta)}{L}
    =
    \frac{1}{2\pi}\frac{dp}{d\theta}
    +
    (\mathcal K\star \rho)(\theta),
    \qquad
    \mathcal K(\theta)
    =
    \frac{1}{2\pi}\frac{d\delta}{d\theta}
    =
    \frac{1}{2\pi i}\frac{d}{d\theta}\log S(\theta),
\end{equation}
where the convolution is defined by
\begin{equation}
    (f\star g)(\theta)
    =
    \int_{-\infty}^{+\infty} d\theta'\,
    f(\theta-\theta')g(\theta') \ .
\end{equation}
Equation~\eqref{eq:BAThermoLimit} is the thermodynamic form of the Bethe--Yang quantization condition. As discussed in the previous section, finite-volume L\"uscher corrections are not captured by the asymptotic Bethe Ansatz, but they are exponentially suppressed when the volume is large. In the strict thermodynamic limit, \eqref{eq:BAThermoLimit} becomes exact.

For a parity-invariant theory the kernel is even, $\mathcal K(\theta)=\mathcal K(-\theta)$, and then
\begin{equation}\label{eq:K-transpose}
    \int d\theta\,
    f(\theta)
    \bigl(
        \mathcal K\star g
    \bigr)(\theta)
    =
    \int d\theta\,
    \bigl(
        \mathcal K \star f
    \bigr)(\theta)
    g(\theta) \ .
\end{equation}
Without parity, the right-hand side involves the reflected kernel $\mathcal K(-\theta)$ instead.

\paragraph{Exclusion statistics of the Bethe numbers}

Before counting states we must decide how many times a given Bethe quantum number can be used. Suppose two roots had the same quantum number, $I_j=I_k$. Then $\theta_j$ and $\theta_k$ would solve the same equation and therefore coincide. For interacting theories one generically has
\begin{equation}\label{eq:S0}
    S(0)=-1 \ ,
\end{equation}
as one can check, e.g., for the Lee--Yang amplitude, $S_{\rm LY}(0)=-1$, or for Lieb--Liniger, where $S(0)=(0-ic)/(0+ic)=-1$. As a consequence, the Bethe wave function vanishes when two rapidities coincide, and each Bethe quantum number can be occupied \emph{at most once}.

This \emph{fermionic exclusion} holds irrespective of the microscopic statistics: the Lieb--Liniger particles are bosons, yet their Bethe numbers obey Pauli exclusion. This is the origin of the Fermi-sea structure of their ground state and of the Tonks--Girardeau ``fermionization''. Only for $S(0)=+1$, as for a free boson, is the counting genuinely bosonic. In all the interacting examples of these notes we therefore use the fermionic description.

\paragraph{Yang--Yang entropy}

Let us now turn to thermodynamics. We keep a chemical potential $\mu$, which is needed for the Lieb--Liniger gas; for relativistic theories without conserved charges one simply sets $\mu=0$ at the end. The free-energy density is
\begin{equation}
    f=e-\mu n-Ts,
\end{equation}
where $e$, $n$ and $s$ are the energy, particle-number and entropy densities. Since only occupied states contribute to energy and particle number,
\begin{equation}
    e[\rho]
    =
    \int d\theta\, E(\theta)\rho(\theta) \ ,
    \qquad
    n[\rho]=\int d\theta\,\rho(\theta) \ .
\end{equation}

The entropy is slightly subtler. It counts the ways of distributing the $L\rho(\theta)d\theta$ roots among the $L\rho^{\rm tot}(\theta)d\theta$ available rapidities in the interval $[\theta,\theta+d\theta]$, each of which can be occupied at most once:
\begin{equation}
    \Omega_\theta
    =
    \frac{
        \left[L\rho^{\rm tot}(\theta)d\theta\right]!
    }{
        \left[L\rho(\theta)d\theta\right]!\,
        \left[L\rho^h(\theta)d\theta\right]!
    }.
\end{equation}
The total entropy is $S=\log\Omega$, with $\Omega=\prod_\theta\Omega_\theta$. After Stirling's approximation and dividing by $L$, one obtains the Yang--Yang entropy density
\begin{equation}\label{eq:YYentropy}
    s[\rho,\rho^h]
    =
    \int d\theta\,
    \Big[
        \rho^{\rm tot}(\theta)\log\rho^{\rm tot}(\theta)
        -
        \rho(\theta)\log\rho(\theta)
        -
        \rho^{h}(\theta)\log\rho^{h}(\theta)
    \Big].
\end{equation}
Thus the free-energy functional is
\begin{equation}
    f[\rho,\rho^h]
    =
    \int d\theta\, \bigl(E(\theta)-\mu\bigr)\rho(\theta)
    -
    T\,s[\rho,\rho^h].
\end{equation}

\paragraph{Derivation of the TBA equation}

Thermal equilibrium is obtained by minimizing the free-energy functional under the constraint \eqref{eq:BAThermoLimit}. Since the driving term $p'/(2\pi)$ is fixed, the constraint relates the variations of $\rho$ and $\rho^h$:
\begin{equation}
    \delta\rho^h(\theta)
    =
    \bigl(\mathcal K\star\delta\rho\bigr)(\theta)-\delta\rho(\theta),
    \qquad
    \delta\rho^{\rm tot}(\theta)
    =
    \bigl(\mathcal K\star\delta\rho\bigr)(\theta).
    \label{eq:variationconstraint}
\end{equation}

It is convenient to introduce the \emph{pseudoenergy} $\varepsilon(\theta)$ through the ratio of particles to holes,
\begin{equation}\label{eq:pseudoenergy-def}
    \frac{\rho(\theta)}{\rho^h(\theta)}
    =
    e^{-\varepsilon(\theta)/T},
    \qquad\text{so that}\qquad
    \frac{\rho(\theta)}{\rho^{\rm tot}(\theta)}
    =
    \frac{1}{e^{\varepsilon(\theta)/T}+1}.
\end{equation}
The filling fraction $\rho/\rho^{\rm tot}$ thus has the form of a Fermi--Dirac distribution in the dressed energy $\varepsilon$. Equivalently,
\begin{equation}
    \frac{\rho^{\rm tot}}{\rho}
    =
    1+e^{\varepsilon/T},
    \qquad
    \frac{\rho^{\rm tot}}{\rho^h}
    =
    1+e^{-\varepsilon/T}.
    \label{eq:fermionic-identities}
\end{equation}

Let us now vary the entropy functional \eqref{eq:YYentropy}. First,
\begin{align}
    \delta\bigl[\rho^{\rm tot}\log\rho^{\rm tot}\bigr]
    &=
    \bigl[\log\rho^{\rm tot}+1\bigr]
    \bigl(\delta\rho+\delta\rho^h\bigr),
    \notag\\
    \delta\bigl[\rho\log\rho\bigr]
    &=
    \bigl[\log\rho+1\bigr]\delta\rho,
    \notag\\
    \delta\bigl[\rho^h\log\rho^h\bigr]
    &=
    \bigl[\log\rho^h+1\bigr]\delta\rho^h.
\end{align}
The constant terms cancel, and hence
\begin{equation}
    \delta s
    =
    \int d\theta\,
    \left[
        \log\frac{\rho^{\rm tot}}{\rho}\,
        \delta\rho
        +
        \log\frac{\rho^{\rm tot}}{\rho^h}\,
        \delta\rho^h
    \right].
    \label{eq:variation-entropy}
\end{equation}
Using \eqref{eq:fermionic-identities} and $\log(1+e^{\varepsilon/T})=\varepsilon/T+\log(1+e^{-\varepsilon/T})$, this becomes
\begin{equation}
\begin{aligned}
    \delta s
    &=
    \int d\theta\,
    \left[
        \frac{\varepsilon}{T}\,\delta\rho
        +
        \log\!\left(1+e^{-\varepsilon/T}\right)
        \bigl(\delta\rho+\delta\rho^h\bigr)
    \right]\\
    &=
    \int d\theta\,
    \left[
        \frac{\varepsilon(\theta)}{T}\,
        \delta\rho(\theta)
        +
        \log\!\left(
            1+e^{-\varepsilon(\theta)/T}
        \right)
        \bigl(\mathcal K\star\delta\rho\bigr)(\theta)
    \right],
    \label{eq:variation-entropy-epsilon}
\end{aligned}
\end{equation}
where in the last step we used the constraint \eqref{eq:variationconstraint}.

We can now vary the free energy,
\begin{equation}
    \delta f
    =
    \int d\theta\,
    \bigl(E(\theta)-\mu\bigr)\,\delta\rho(\theta)
    -
    T\,\delta s.
\end{equation}
Substituting \eqref{eq:variation-entropy-epsilon} and using \eqref{eq:K-transpose}, we find
\begin{equation}
    \delta f
    =
    \int d\theta\,
    \left[
        E(\theta)
        -\mu
        -
        \varepsilon(\theta)
        -
        T\,
        \bigl(
            \mathcal K\star
            \log[1+e^{-\varepsilon/T}]
        \bigr)(\theta)
    \right]
    \delta\rho(\theta).
\end{equation}
Since $\delta\rho$ is arbitrary, stationarity implies the \emph{thermodynamic Bethe Ansatz} (TBA) equation
\begin{equation}\label{eq:TBA}
    \varepsilon(\theta)
    =
    E(\theta)-\mu
    -
    T\,
    \bigl(
        \mathcal K\star
        \log[1+e^{-\varepsilon/T}]
    \bigr)(\theta).
\end{equation}
This is a non-linear integral equation for the single function $\varepsilon(\theta)$. Once it is solved, \eqref{eq:BAThermoLimit} and \eqref{eq:pseudoenergy-def} determine $\rho$ and $\rho^h$ separately.

It is also useful to derive the free energy at the saddle point. From \eqref{eq:fermionic-identities}, the entropy density can be rewritten as
\begin{equation}
    s
    =
    \int d\theta\,
    \left[
        \rho\log\frac{\rho^{\rm tot}}{\rho}
        +
        \rho^h\log\frac{\rho^{\rm tot}}{\rho^h}
    \right]
    =
    \int d\theta\,
    \left[
        \frac{\varepsilon(\theta)}{T}\rho(\theta)
        +
        \rho^{\rm tot}(\theta)
        \log\!\left(
            1+e^{-\varepsilon(\theta)/T}
        \right)
    \right].
    \label{eq:entropy-in-terms-of-pseudoenergy}
\end{equation}
Hence
\begin{equation}
    f
    =
    \int d\theta\,\bigl(E-\mu-\varepsilon\bigr)\rho
    -
    T\int d\theta\,\rho^{\rm tot}\log\!\left(1+e^{-\varepsilon/T}\right).
\end{equation}
By \eqref{eq:TBA}, $E-\mu-\varepsilon=T\,\mathcal K\star\log(1+e^{-\varepsilon/T})$. After using \eqref{eq:K-transpose}, this term cancels the $\mathcal K\star\rho$ part of $\rho^{\rm tot}$ in \eqref{eq:BAThermoLimit}, and one is left with
\begin{equation}\label{eq:freeenergyTBA}
    f
    =
    -\frac{T}{2\pi}
    \int d\theta\,
    \frac{dp}{d\theta}\,
    \log\!\left(1+e^{-\varepsilon(\theta)/T}\right).
\end{equation}
For a free fermion, $\mathcal K=0$, $\varepsilon=E-\mu$, and \eqref{eq:freeenergyTBA} reduces to the familiar free Fermi gas. In the interacting case the bare energy is replaced by the self-consistently dressed $\varepsilon(\theta)$.

\paragraph{A first example: the Yang--Yang equation and the Lieb--Liniger ground state}

For Lieb--Liniger we replace $\theta\to k$, with $p(k)=k$ and $E(k)=k^2$. Since $S(k)=-e^{2i\arctan(k/c)}$, the kernel is
\begin{equation}
    \mathcal K(k)=\frac{1}{2\pi}\frac{2c}{k^2+c^2} \ .
\end{equation}
The additive constant $i\pi$ in $\log S$ does not affect the derivative; it only shifts the quantum numbers by $1/2$. Equation \eqref{eq:TBA} becomes
\begin{equation}\label{eq:YY-equation}
    \varepsilon(k)
    =
    k^2-\mu
    -
    \frac{T}{2\pi}\int_{-\infty}^{+\infty}dq\,
    \frac{2c}{c^2+(k-q)^2}\,
    \log\!\left(1+e^{-\varepsilon(q)/T}\right),
\end{equation}
which is the original Yang--Yang equation \cite{Yang:1968rm}.

As $T\to0$ one has $-T\log(1+e^{-\varepsilon/T})\to\varepsilon\,\Theta(-\varepsilon)$. For the repulsive gas $\varepsilon(k)<0$ exactly on an interval $|k|<Q$, and \eqref{eq:YY-equation} reduces to
\begin{equation}
    \varepsilon(k)
    =
    k^2-\mu+
    \int_{-Q}^{Q}\frac{dq}{2\pi}\,
    K(k-q)\,\varepsilon(q),
    \qquad
    K(k)=\frac{2c}{k^2+c^2},
    \qquad
    \varepsilon(\pm Q)=0 \ .
    \label{eq:LL-dressed-energy}
\end{equation}
At the same time, \eqref{eq:pseudoenergy-def} gives $\rho^h=0$ for $|k|<Q$ and $\rho=0$ for $|k|>Q$. Equation \eqref{eq:BAThermoLimit} then reproduces the Lieb--Liniger integral equation \eqref{eq:LLdensity} for the ground-state density, with Fermi rapidity $Q=q$, and \eqref{eq:freeenergyTBA} tends to $f\to\frac{1}{2\pi}\int_{-Q}^{Q}dk\,\varepsilon(k)=e_{\rm GS}-\mu n$. The zero-temperature analysis of the previous section is thus recovered as the $T\to0$ limit of the TBA.

At small but non-zero temperature, only excitations close to the Fermi points $\pm Q$ contribute. A Sommerfeld-type expansion of \eqref{eq:YY-equation} and \eqref{eq:freeenergyTBA} gives
\begin{equation}\label{eq:LL-lowT}
    f(T)=f(0)-\frac{\pi T^2}{6\,v_s}+O(T^4),
    \qquad
    v_s=\frac{\varepsilon'(Q)}{2\pi\rho^{\rm tot}(Q)} ,
\end{equation}
where $v_s$ is the sound velocity, i.e.\ the group velocity of the dressed excitation at the Fermi point. Comparing with \eqref{eq:FreeEnergyCFT} (with the velocity $v_s$ restored, $T\to T/v_s$ in the free energy per unit length) shows that the low-energy physics of the Lieb--Liniger gas is described by a CFT with $c=1$: a compact boson, or Luttinger liquid. This is a first example of how the TBA interpolates between a microscopic description and a conformal one.

\paragraph{The bosonic case}

One can describe the same system by counting $L\sigma_{\rm B}(\theta)d\theta$ bosonic modes in each interval, each of which may be occupied an arbitrary number of times. The relevant combinatorics is then
\begin{equation}
    \Omega^{\rm B}_\theta
    =
    \frac{
        \left[
            L\bigl(\sigma_{\rm B}(\theta)+\rho(\theta)\bigr)
            d\theta
        \right]!
    }{
        \left[L\rho(\theta)d\theta\right]!\,
        \left[L\sigma_{\rm B}(\theta)d\theta\right]!
    }.
\end{equation}
This describes \emph{the same} physical state only if the mode density and the kernel are transformed together,
\begin{equation}\label{eq:bosonic-identities}
    \sigma_{\rm B}=\rho^h ,
    \qquad
    \mathcal K_{\rm B}(\theta)=\mathcal K(\theta)-\delta_{\rm D}(\theta) ,
    \qquad
    e^{\varepsilon_{\rm B}/T}=1+e^{\varepsilon/T} ,
\end{equation}
where $\delta_{\rm D}$ denotes the Dirac delta, so that $\log(1-e^{-\varepsilon_{\rm B}/T})=-\log(1+e^{-\varepsilon/T})$. Minimizing the bosonic functional under the constraint
\begin{equation}\label{eq:bosonic-mode-density}
    \sigma_{\rm B}(\theta)
    =
    \frac{1}{2\pi}\frac{dp}{d\theta}
    +
    \bigl(\mathcal K_{\rm B}\star\rho\bigr)(\theta)
\end{equation}
gives
\begin{equation}
    \varepsilon_{\rm B}
    =
    E-\mu
    +
    T\,
    \mathcal K_{\rm B}\star
    \log\!\left(1-e^{-\varepsilon_{\rm B}/T}\right),
    \qquad
    f
    =
    \frac{T}{2\pi}
    \int d\theta\,
    \frac{dp}{d\theta}\,
    \log\!\left(1-e^{-\varepsilon_{\rm B}(\theta)/T}\right),
\end{equation}
which, by \eqref{eq:bosonic-identities}, are equivalent to \eqref{eq:TBA} and \eqref{eq:freeenergyTBA}. Using instead the \emph{same} kernel $\mathcal K$ in the two descriptions would describe two physically different gases: for $\mathcal K=0$, free bosons and free fermions. The free energy is therefore independent of the bookkeeping, not of the statistics. Since $S(0)=-1$ in the theories of interest, the fermionic bookkeeping is the natural one, and the one used in the rest of these notes.

\paragraph{Several particle species}

The previous discussion generalizes straightforwardly to a theory with several particle species and \emph{diagonal} scattering, $S_{ab}(\theta)=e^{i\delta_{ab}(\theta)}$. If the species are labelled by $a=1,\ldots,N$, the thermodynamic Bethe--Yang equations become
\begin{equation}
    \rho_a+\rho^h_a
    =
    \frac{1}{2\pi}\frac{dp_a}{d\theta}
    +
    \sum_{b=1}^N \mathcal K_{ab}\star\rho_b ,
    \qquad
    \mathcal K_{ab}(\theta)
    =
    \frac{1}{2\pi i}\frac{d}{d\theta}\log S_{ab}(\theta).
\end{equation}
One introduces one pseudoenergy for each species, $\rho_a/\rho^h_a=e^{-\varepsilon_a/T}$, and the TBA becomes a coupled system,
\begin{equation}\label{eq:TBA-multi}
    \varepsilon_a(\theta)
    =
    E_a(\theta)-\mu_a
    -
    T\sum_{b=1}^N
    \bigl(
        \mathcal K_{ab}
        \star
        \log[1+e^{-\varepsilon_b/T}]
    \bigr)(\theta),
    \qquad a=1,\ldots,N.
\end{equation}
The corresponding free-energy density is
\begin{equation}\label{eq:freeenergyTBA-multi}
    f
    =
    -\frac{T}{2\pi}
    \sum_{a=1}^N
    \int d\theta\,
    \frac{dp_a}{d\theta}\,
    \log\!\left(1+e^{-\varepsilon_a(\theta)/T}\right).
\end{equation}
Strictly speaking, the variation produces the transposed kernel $\mathcal K_{ba}(\theta'-\theta)$; unitarity and parity give $\mathcal K_{ab}(\theta)=\mathcal K_{ba}(-\theta)$, which brings it to the displayed form. For a genuinely non-diagonal S-matrix the Bethe--Yang equations are matrix equations. Their diagonalization introduces auxiliary (``magnonic'') Bethe roots, which carry no bare energy but contribute to the entropy and appear as additional nodes in the TBA. This is beyond the scope of these notes.

\paragraph{What is the pseudo-energy?}

The pseudo-energy $\varepsilon(\theta)$ is best understood as a dressed one-particle energy. In a free theory the S-matrix is rapidity-independent, so the kernel vanishes:
\begin{equation}
    \mathcal K(\theta)=0.
\end{equation}
The TBA equation then collapses to
\begin{equation}
    \varepsilon(\theta)=E(\theta)-\mu,
\end{equation}
so the pseudo-energy coincides with the physical single-particle energy, measured from the chemical potential. In an interacting integrable theory, by contrast, the pseudo-energy is shifted by the self-consistent interaction of a particle with the whole thermal ensemble: $\varepsilon(\theta)$ is the energy, measured from the Fermi level, of a particle ($\varepsilon>0$) or hole ($\varepsilon<0$) excitation added to the equilibrium state at rapidity $\theta$. This is why it is the pseudo-energy, rather than the bare energy, that enters the thermal free energy.

These dressed excitations should not be confused with asymptotic particles in the usual sense. Narnhofer, Requardt and Thirring \cite{Narnhofer:1983hp} showed that, in a relativistic thermal (KMS) state, one cannot in general have particles with a sharp mass shell and a non-trivial scattering theory in the same sense as in the vacuum: the thermal medium generically broadens the spectral lines (we refer to the original paper for the precise assumptions). Intuitively, a particle is always interacting with the thermal medium, and this interaction can never be neglected, no matter how far the particles are from each other. This does not contradict the stability of the Bethe excitations discussed below, because the latter are excitations of a specific many-body state, labelled by their rapidities, and not asymptotic particles built on the vacuum Fock space.

It is useful to make precise in what sense the quasiparticles appearing in perturbation theory are related to the quasiparticles of the Bethe Ansatz and of the TBA. The relation is not, in general, an exact identification of operators. Rather, the perturbative quasiparticle is the weak-coupling approximation to an exact dressed excitation of the interacting many-body state.

A particularly transparent example is provided by the repulsive Lieb--Liniger model we studied before. Let us first fix our conventions. In the $N$-particle sector, the Lieb--Liniger Hamiltonian is
\begin{equation}
    H
    =
    -\sum_{j=1}^{N}\partial_{x_j}^2
    +
    2c\sum_{i<j}\delta(x_i-x_j),
    \qquad c>0.
    \label{eq:LL-first-quantized}
\end{equation}
Introducing a bosonic field satisfying
\begin{equation}
    [\Psi(x),\Psi^\dagger(y)]=\delta(x-y),
\end{equation}
the same Hamiltonian can be written in second-quantized form as
\begin{equation}
    H
    =
    \int dx\,
    \left[
        \partial_x\Psi^\dagger\partial_x\Psi
        +
        c\,\Psi^\dagger\Psi^\dagger\Psi\Psi
    \right].
    \label{eq:LL-second-quantized}
\end{equation}

To see the equivalence explicitly, consider a symmetric $N$-body wave function $\Phi_N(x_1,\ldots,x_N)$ and the corresponding Fock-space state
\begin{equation}
    |\Phi_N\rangle
    =
    \frac{1}{\sqrt{N!}}
    \int dx_1\cdots dx_N\,
    \Phi_N(x_1,\ldots,x_N)
    \Psi^\dagger(x_1)\cdots\Psi^\dagger(x_N)|0\rangle.
\end{equation}
The kinetic term in \eqref{eq:LL-second-quantized} acts on this state as
\begin{equation}
    \int dx\,\partial_x\Psi^\dagger\partial_x\Psi
    \quad\longleftrightarrow\quad
    -\sum_{j=1}^{N}\partial_{x_j}^2.
\end{equation}
Similarly, the local quartic operator annihilates two particles at the same point and then recreates them there. Consequently,
\begin{equation}
    \int dx\,\Psi^\dagger(x)^2\Psi(x)^2
    \quad\longleftrightarrow\quad
    \sum_{i\neq j}\delta(x_i-x_j)
    =
    2\sum_{i<j}\delta(x_i-x_j).
\end{equation}
The coefficient $c$ in \eqref{eq:LL-second-quantized} therefore reproduces the interaction $2c\,\delta(x_i-x_j)$ in \eqref{eq:LL-first-quantized}. With the alternative convention $c\,\delta(x_i-x_j)$ in first quantization, the coefficient of the quartic operator would instead be $c/2$. At fixed density $n$, the dimensionless coupling is
\begin{equation}
    \gamma=\frac{c}{n} \ ,
\end{equation}
where the particle-number operator is
\begin{equation}
    N=\int dx\,\Psi^\dagger\Psi.
\end{equation}
To describe a homogeneous state of non-zero density, it is convenient to work with the grand-canonical Hamiltonian $K = H-\mu N$, where $\mu$ is the chemical potential. At finite temperature, this is the operator which enters the thermal density matrix,
\begin{equation}
    \rho_\beta
    =
    \frac{e^{-\beta(H-\mu N)}}{Z}.
\end{equation}
At fixed particle number, $\mu$ can equivalently be viewed as a Lagrange multiplier used to select the desired density.

We now expand around a uniform configuration of density $n$,
\begin{equation}
    \Psi(x)=\sqrt{n}+\varphi(x),
    \label{eq:Bogoliubov-expansion}
\end{equation}
and organize the grand-canonical Hamiltonian in powers of the fluctuation field. The zeroth-order term
\begin{equation}
    K_0=L(cn^2-\mu n)
\end{equation}
is a constant, while the linear term is
\begin{equation}
    K_1
    =
    \sqrt{n}\,(2cn-\mu)
    \int dx\,\bigl(\varphi+\varphi^\dagger\bigr).
\end{equation}
The condition that the homogeneous background be stationary is therefore
\begin{equation}
    \mu=2cn.
    \label{eq:mean-field-chemical-potential}
\end{equation}
This is the uniform Gross--Pitaevskii equation. Notice that setting $\mu=0$ would select the vacuum as the ground state of the repulsive theory, rather than a state with density $n$.

Using \eqref{eq:mean-field-chemical-potential}, the quadratic part becomes
\begin{equation}
    K_2
    =
    \int dx\,
    \left[
        \partial_x\varphi^\dagger\partial_x\varphi
        +
        \mu \,\varphi^\dagger\varphi
        +
        \frac{\mu}{2} \left(
            \varphi^\dagger\varphi^\dagger+
            \varphi\varphi
        \right)
    \right].
    \label{eq:Bogoliubov-quadratic-Hamiltonian}
\end{equation}
The remaining terms are
\begin{equation}
    K_3
    =
    2c\sqrt{n}
    \int dx\,
    \left(
        \varphi^\dagger\varphi^\dagger\varphi+
        \varphi^\dagger\varphi\varphi
    \right),
    \qquad
    K_4
    =
    c\int dx\,\varphi^{\dagger 2}\varphi^2.
\end{equation}
They describe interactions between the perturbative quasiparticles. After imposing the saddle-point condition, so that $K_1=0$, the \textit{Bogoliubov approximation} consists in retaining the quadratic Hamiltonian $K_2$ and neglecting the interaction terms $K_3$ and $K_4$. This approximation is controlled in the weakly interacting regime
\begin{equation}
    \gamma\equiv\frac{c}{n}\ll1.
\end{equation}

The relevant length scale is the healing length $\xi_{\rm H}$, namely the distance over which a local density perturbation relaxes back to its homogeneous value $n$. Up to a convention-dependent numerical factor, it is obtained by balancing the kinetic and interaction energy scales,
\begin{equation}
    E_{\rm kin}\sim\frac{1}{\xi_{\rm H}^2},
    \qquad
    E_{\rm int}\sim cn,
\end{equation}
which gives
\begin{equation}
    \xi_{\rm H}\sim\frac{1}{\sqrt{cn}}.
\end{equation}
An interval of length $\xi_{\rm H}$ contains
\begin{equation}
    N_{\xi}=n\xi_{\rm H}
    \sim
    \sqrt{\frac{n}{c}}
    =
    \frac{1}{\sqrt{\gamma}}
\end{equation}
particles. Therefore, for $\gamma\ll1$, many particles occupy a healing length and the uniform background can be treated semiclassically.

A canonically normalized fluctuation localized over an interval of length $\xi_{\rm H}$ has a typical amplitude
\begin{equation}
    \varphi\sim\frac{1}{\sqrt{\xi_{\rm H}}}.
\end{equation}
Hence its size relative to the background is
\begin{equation}
    \frac{\varphi}{\sqrt n}
    \sim
    \frac{1}{\sqrt{n\xi_{\rm H}}}
    =
    \frac{1}{\sqrt{N_\xi}}
    \sim
    \gamma^{1/4}.
\end{equation}

Around the healing scale, where the kinetic and interaction contributions to $K_2$ are comparable, the three terms scale as
\begin{equation}
    K_2\sim cn\,\varphi^2,
    \qquad
    K_3\sim c\sqrt n\,\varphi^3,
    \qquad
    K_4\sim c\,\varphi^4.
\end{equation}
It follows immediately that
\begin{equation}
    \frac{K_3}{K_2}
    \sim
    \frac{c\sqrt n\,\varphi^3}{cn\,\varphi^2}
    =
    \frac{\varphi}{\sqrt n}
    \sim
    \gamma^{1/4},
    \qquad
    \frac{K_4}{K_2}
    \sim
    \frac{c\,\varphi^4}{cn\,\varphi^2}
    =
    \left(\frac{\varphi}{\sqrt n}\right)^2
    \sim
    \sqrt{\gamma}.
\end{equation}
Thus, in the weak-coupling regime, $K_2$ is the leading Hamiltonian for the fluctuations, while $K_3$ and $K_4$ give perturbative corrections. Notice that the expansion is not organized by powers of $c$ alone: each additional fluctuation field replaces a factor of the large background $\sqrt n$ and is consequently suppressed by a power of $\gamma^{1/4}$. Two caveats should be kept in mind. First, in one dimension there is no true condensate: the uniform background describes a quasi-condensate, which is adequate for local quantities and for the spectrum at weak coupling, but not for the long-distance phase correlations. Second, the expansion is controlled only for $\gamma\ll1$. Writing
\begin{equation}
    \varphi(x)
    =
    \frac{1}{\sqrt{L}}
    \sum_{p\neq0}a_p e^{ipx},
\end{equation}
we obtain
\begin{equation}
    K_2
    =
    \sum_{p\neq0}
    \left[
        (p^2+2cn)a_p^\dagger a_p
        +
        cn\left(
            a_p^\dagger a_{-p}^\dagger+
            a_pa_{-p}
        \right)
    \right].
\end{equation}
This Hamiltonian is diagonalized by a Bogoliubov transformation,
\begin{equation}
    a_p=u_p b_p-v_p b_{-p}^\dagger,
    \qquad
    u_p^2-v_p^2=1,
\end{equation}
which gives
\begin{equation}
    K_2
    =
    \sum_{p\neq0}
    E_{\rm Bog}(p)\,b_p^\dagger b_p+\text{const.},
\end{equation}
with dispersion relation
\begin{equation}
    E_{\rm Bog}(p)
    =
    \sqrt{p^2\bigl(p^2+4cn\bigr)}.
    \label{eq:Bogoliubov-dispersion}
\end{equation}
Thus $b_p^\dagger$ creates the quasiparticle of perturbation theory. For example, the retarded density-density response function,
\begin{equation}
    \chi_R(\omega,p)
    =
    -i\int dt\,dx\;
    e^{i\omega t-ipx}\,\Theta(t)\,
    \langle[\hat n(t,x),\hat n(0,0)]\rangle ,
\end{equation}
where $n = \Psi^\dagger \Psi$ and $\hat n = n- \langle n\rangle$, is at this order
\begin{equation}\label{eq:chiR}
    \chi_R(\omega,p)
    =
    \frac{2np^2}
    {(\omega+i0^+)^2-E_{\rm Bog}(p)^2} \ .
\end{equation}
As a check, for $\omega=0$ and $p\to0$ it gives $-1/(2c)=-\partial n/\partial\mu$, consistent with \eqref{eq:mean-field-chemical-potential}. At quadratic order, the Bogoliubov quasiparticle is an exact eigenmode of the approximate Hamiltonian $K_2$; correspondingly, the poles of \eqref{eq:chiR} lie on the real axis and the excitation has infinite lifetime. In a generic weakly interacting, non-integrable Bose gas, the cubic and quartic interactions $K_3$ and $K_4$ generate a non-trivial self-energy. Whenever its on-shell imaginary part is non-vanishing, the poles move away from the real axis and the Bogoliubov quasiparticle becomes a resonance with a finite lifetime. In the exactly integrable Lieb--Liniger model, however, the exact Bethe--Ansatz excitations remain stable; an apparent broadening of the Bogoliubov mode should therefore not automatically be interpreted as a genuine particle decay.

Let us now compare this result with the exact solution. The Bethe roots $\{k_j\}$ obey
\begin{equation}
    k_jL+
    \sum_{\ell\neq j}
    2\arctan\!\left(\frac{k_j-k_\ell}{c}\right)
    =
    2\pi I_j.
\end{equation}
In the thermodynamic limit, the ground state is a filled interval of Bethe rapidities, $k\in[-Q,Q]$. A particle excitation at rapidity $|\lambda|>Q$ (or a hole at $|\lambda|<Q$) has energy and momentum
\begin{equation}
    E(\lambda)=|\varepsilon(\lambda)|, \hspace{1 cm} P(\lambda) = 2 \pi \int_{Q}^\lambda dk \ \rho^{\rm tot}(k) \ ,
\end{equation}
where $\rho^{\rm tot}$ is the total density of Bethe states and $\varepsilon$ is the dressed energy \eqref{eq:LL-dressed-energy}, i.e.\ precisely the $T\to0$ limit of the pseudo-energy.

Solving these equations at weak coupling gives, for the particle (``type-I'') branch,
\begin{equation}
    E(P)
    =
    \sqrt{P^2\bigl(P^2+4cn\bigr)}
    \,\bigl[1+\mathrm O(\sqrt{\gamma})\bigr] \ .
    \label{eq:BA-Bogoliubov-matching}
\end{equation}
In particular, both descriptions give the same sound mode,
\begin{equation}
    E(P)=v_s|P|+\cdots,
    \qquad
    v_s
    =
    2\sqrt{cn}
    \left[1+O\!\left(\sqrt{\gamma}\right)\right],
\end{equation}
consistent with the sound velocity appearing in \eqref{eq:LL-lowT}. Hence the pole in the perturbative response function is the weak-coupling approximation to the energy of the exact dressed type-I Bethe excitation.

The important point is that $b_p^\dagger$ is not an exact creation operator at finite coupling: acting with it also has overlap with multiparticle states. Nevertheless, when $\gamma\ll1$, its spectral weight is dominated by the type-I branch, and its pole reproduces the exact dressed dispersion to the order at which Bogoliubov theory is valid. In this precise sense, the Bogoliubov quasiparticle is the perturbative limit of the Bethe--Ansatz quasiparticle.

Strictly speaking, the equations above describe the $T=0$ finite-density limit of the TBA. At finite temperature the sharp Fermi interval is replaced by the thermal filling $\rho/\rho^{\rm tot}=(1+e^{\varepsilon/T})^{-1}$, and the particle and hole energies are dressed by the thermal background through \eqref{eq:TBA}. The same physical interpretation survives: the elementary excitations are Bethe particles and holes propagating through the medium, with dressed energy and momentum. However, a finite-temperature two-point function need not be saturated by a single sharp pole, since it also receives contributions from particle--hole continua.

\paragraph{Relation to non-integrable theories}

It is natural to ask whether an analogue of the TBA exists outside integrability. The answer is yes, although in a less rigid form. The general bridge between scattering data and thermodynamics is provided by the Dashen--Ma--Bernstein (DMB) formalism \cite{Dashen:1969ep}. For a relativistic quantum field theory at temperature $T=1/\beta$, the free energy can be decomposed schematically as
\begin{equation}
    f=f_{\rm free}+\Delta f_{\rm scatt},
\end{equation}
where the interaction part admits a virial expansion in terms of connected scattering data. In its most compact form,
\begin{equation}\label{eq:DMB}
    \Delta f_{\rm scatt}
    =
    -\frac{1}{2\pi i\,\beta V}
    \int_0^\infty dE\,
    e^{-\beta E}
    \mathrm{Tr}
    \left[
        \Bigl(
            S^{-1}(E)\frac{d}{dE}S(E)
        \Bigr)_{\!c}
    \right],
\end{equation}
where the trace runs over multiparticle sectors, with the appropriate (anti)symmetrization for identical particles, and the subscript $c$ indicates the connected part. In the two-body sector this reduces to the familiar Beth--Uhlenbeck formula, in which the second virial coefficient is governed by the scattering phase shifts.

Let us now sketch how to derive the formula above without making use of integrability, or even of the special kinematics of \(1+1\) dimensions. We start from the spectral representation of the difference between the interacting and free partition functions:
\begin{equation}
\begin{aligned}
    Z(\beta)-Z_0(\beta)
    &=
    -\frac{1}{2\pi i}
    \int dE\, e^{-\beta E}\,
    \operatorname{Tr}\left[
    \frac{1}{E-\op H+i0^+}
    -\frac{1}{E-\op H-i0^+}
    \right.\\
    &\qquad\left.{}-\frac{1}{E-\op H_0+i0^+}
    +\frac{1}{E-\op H_0-i0^+}
    \right].
\end{aligned}
\end{equation}
We write the Hamiltonian as \(\op H=\op H_0+\op V\), where \(\op H_0\) is the free Hamiltonian. Introducing the spectral shift function \(\xi(E)\), the Krein trace formula reads
\begin{equation}
    \operatorname{Tr}\left[
    \frac{1}{E-\op H+i0^+}
    -
    \frac{1}{E-\op H_0+i0^+}
    \right]
    =
    \int dE'\,
    \frac{\xi(E')}{(E-E'+i0^+)^2}.
\end{equation}
Taking the discontinuity across the real axis, we find that the interacting contribution to the density of states is
\begin{equation}
    \Delta \rho(E)
    =
    -\frac{d\xi(E)}{dE}.
\end{equation}

The spectral shift function is related to the scattering matrix through the Birman--Krein formula,
\begin{equation}
    \det S(E)=e^{-2\pi i \xi(E)}.
\end{equation}
Therefore,
\begin{equation}\label{eq:DMB-rho}
    \Delta\rho(E)
    =
    \frac{1}{2\pi i}
    \operatorname{Tr}\left[
    S^{-1}(E)\frac{dS(E)}{dE}
    \right].
\end{equation}
Note that \eqref{eq:DMB-rho} is a statement about $Z$, not yet about $\log Z$. To obtain the free energy one works in the grand-canonical ensemble and takes the logarithm, which, by the linked-cluster theorem, retains only the \emph{connected} multiparticle scattering contributions. At the same time, the quantum-statistical (anti)symmetrization must be included in the trace, and stable bound states must be counted as part of the asymptotic spectrum in $f_{\rm free}$. These are precisely the steps that make the result non-trivial; see \cite{Dashen:1969ep,Baratella:2025fcj} for a complete treatment. One finally obtains
\begin{equation}
    \Delta f_{\rm scatt}
    =
    -\frac{1}{2\pi i\,\beta V}
    \int_0^\infty dE\,e^{-\beta E}\,
    \operatorname{Tr}\left[\left(
    S^{-1}(E)\frac{dS(E)}{dE}
    \right)_c
    \right],
\end{equation}
which is the DMB formula.

Integrability is special because all multiparticle scattering factorizes into two-body processes. As a consequence, the thermodynamic information carried by the virial expansion can be resummed exactly into the TBA equations \eqref{eq:TBA} and \eqref{eq:freeenergyTBA}. In this sense, the TBA may be viewed as the non-perturbative thermodynamic resummation made possible by factorized scattering.

\paragraph{Thermodynamics in higher dimensions}

As discussed above, the notion of integrability relevant for $1+1$-dimensional quantum field theories does not have a non-trivial analogue in higher dimensions. Under standard assumptions, factorized scattering in $d>2$ implies a trivial, essentially free, $S$-matrix. Nevertheless, thermodynamics in higher-dimensional QFTs and CFTs remains of considerable interest.

For CFTs, the main qualitative difference with respect to two dimensions is the absence of a global conformal map between flat space and the thermal cylinder $S^1_\beta\times\mathbb R^{d-1}$. Consequently, finite-temperature correlation functions cannot in general be obtained from their vacuum counterparts by a conformal transformation. The thermodynamic relations \eqref{eq:ThermoCFT1} and \eqref{eq:ThermoCFT2}, however, admit a direct generalization. Writing the free-energy density as
\begin{equation}
    \mathcal F(T)=f\,T^d,
\end{equation}
where $f$ is a dimensionless constant, conformal invariance implies
\begin{equation}
    \epsilon
    =
    \langle T^{00}\rangle_\beta
    =
    -(d-1)f\,T^d,
    \qquad
    s=-d f\,T^{d-1},
\end{equation}
with $\epsilon$ and $s$ denoting the energy and entropy densities, respectively.

Despite these universal relations, thermal correlation functions on $S^1_\beta\times\mathbb R^{d-1}$ are highly non-trivial. Exact results are known only in a limited number of cases, including free or quasi-free models and holographic CFTs \cite{Sachdev:2011fcc,Hartnoll:2018xxg,Dodelson:2022yvn}. On the other hand, the conformal-bootstrap program has made it possible to determine remarkably precise CFT data in physically relevant theories, most notably the three-dimensional Ising CFT \cite{El-Showk:2012cjh,Chang:2024whx}. By exploiting consistency conditions such as crossing symmetry and unitarity, the bootstrap constrains physical observables, including critical exponents \cite{Poland:2018epd}. Its thermal extension has also been used to constrain thermal one-point functions and thermodynamic quantities, including the free-energy density of the three-dimensional Ising model \cite{Iliesiu:2018fao,Iliesiu:2018zlz,Barrat:2025wbi}.

For generic higher-dimensional QFTs, the absence of factorized scattering makes the problem still more challenging. Nevertheless, the Dashen--Ma--Bernstein formula remains valid in arbitrary dimension and relates the interacting thermal free energy to scattering data. This approach has recently been revisited and developed into a practical computational tool \cite{Baratella:2025fcj}. Moreover, finite-temperature perturbation theory is often plagued by infrared divergences and early breakdowns (sometimes referred to as the Linde problem), which can render naive perturbative expansions unreliable. This motivates the development of alternative, non-perturbative methods to access thermal observables in these systems; see, for example, \cite{Ali:2026ehk} for recent proposals.

    \subsection{Mirror trick and finite volume effects}
   Let us now complement the thermodynamic derivation of the TBA with its geometric interpretation. The key point is that the TBA naturally computes the free energy of the theory in infinite volume at temperature $T=1/R$, and in two dimensions this quantity can be reinterpreted as the ground-state energy of the same theory placed on a circle of circumference $R$. This space--time interchange is usually called the \emph{mirror trick}.

   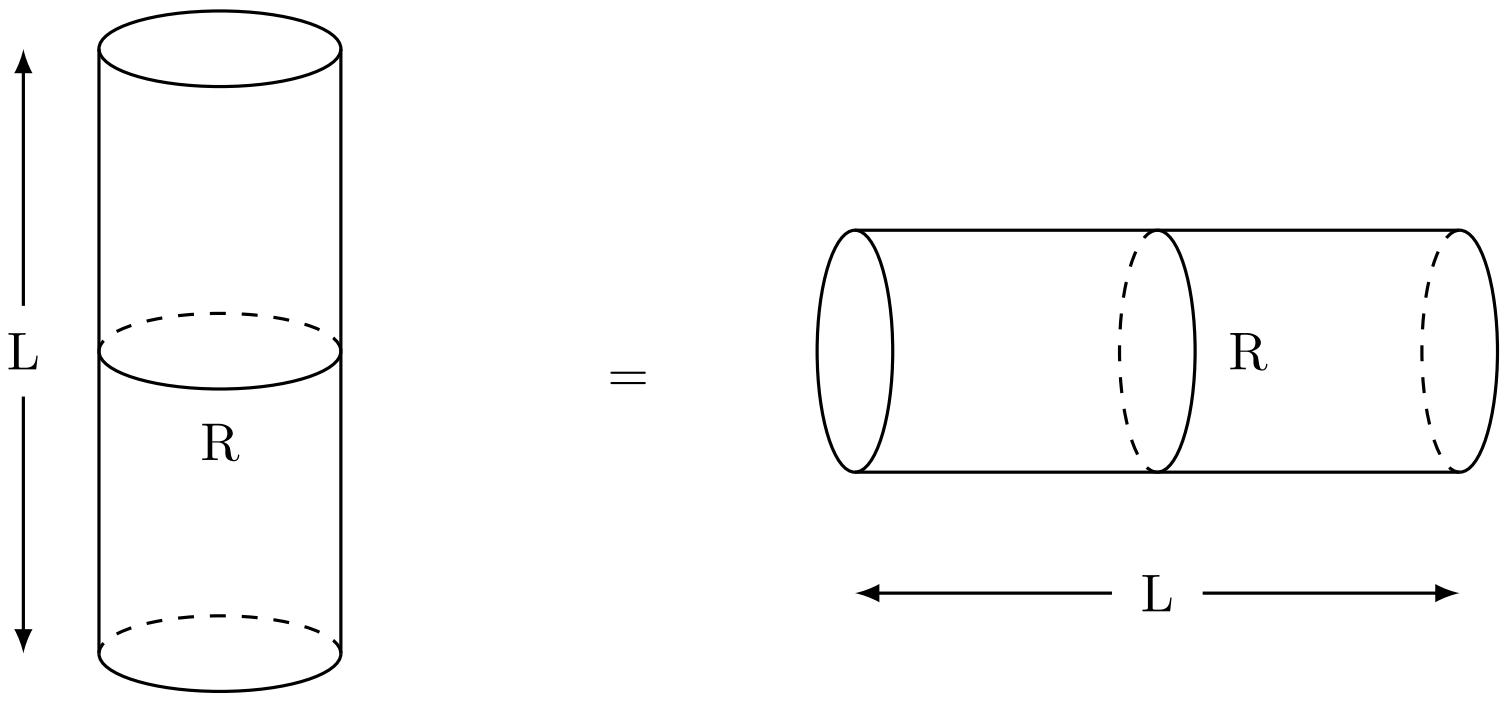
\begin{figure}
       \centering
       \begin{tikzpicture}[>=latex, line width=0.6pt]

  \draw[dashed] (0.8,0) arc (0:180:0.8 and 0.25);
  \draw (-0.8,0) arc (180:360:0.8 and 0.25);

  \draw (0,4) ellipse (0.8 and 0.25);

  \draw[ dashed] (0.8,2) arc (0:180:0.8 and 0.25);

  \draw (-0.8,2) arc (180:360:0.8 and 0.25);

  \draw (-0.8,0) -- (-0.8,4);
  \draw (0.8,0) -- (0.8,4);

  \node at (0, 1.4) {R};

  \draw[<-] (-1.3, 4) -- (-1.3, 2.3);
  \draw[<-] (-1.3, 0) -- (-1.3, 1.7);
  \node at (-1.3, 2) {L};

  \begin{scope}[shift={(4.2, 0)}]
    \draw (0,2) ellipse (0.25 and 0.8);

    \draw[dashed] (4,2.8) arc (90:270:0.25 and 0.8);
    \draw (4,1.2) arc (-90:90:0.25 and 0.8);

    \draw[ dashed] (2,2.8) arc (90:270:0.25 and 0.8);
    \draw (2,1.2) arc (-90:90:0.25 and 0.8);

    \draw (0,2.8) -- (4,2.8);
    \draw (0,1.2) -- (4,1.2);

    \node at (2.6, 2) {R};

    \draw[<-] (0, 0.4) -- (1.7, 0.4);
    \draw[<-] (4, 0.4) -- (2.3, 0.4);
    \node at (2, 0.4) {L};

    \node at (-1.5, 1.8) {$ = $};

  \end{scope}

\end{tikzpicture}
       \caption{The mirror trick in pictures: one may quantize a QFT on a cylinder either by taking the compact direction as Euclidean time and the non-compact one as space, or vice versa. In the first channel the system is at finite temperature with $T=1/R$, while in the second channel it is at zero temperature but finite volume.}
       \label{fig:modular}
   \end{figure}

This thermodynamic description can be reinterpreted in terms of the Euclidean path integral on a cylinder (see Figure~\ref{fig:modular}). Consider the partition function on a torus with circumferences $L$ and $R$,\footnote{For simplicity, we consider a bosonic theory. A similar argument holds for fermions when we correctly account for their anti-periodicity on the thermal circle.}
\begin{equation}
Z(L,R)=\mathrm{Tr}_{\mathcal H_R}\,e^{-L\,\op H_R}
      =\mathrm{Tr}_{\mathcal H_L}\,e^{-R\,\op  H_L}\,,
\end{equation}
where $\mathcal H_R$ denotes the Hilbert space obtained by quantizing on the spatial circle of size $R$, and $\mathcal H_L$ the one obtained by quantizing on the circle of size $L$. The corresponding Hamiltonians are generated by the appropriate components of the stress tensor,
\begin{equation}
\op H_R=\int_0^{R}\!dx\;T_{yy}\,,\qquad
\op H_L=\int_0^{L}\!dy\;T_{xx}\,,
\end{equation}
(in Euclidean coordinates $(x,y)$).\footnote{In a CFT this exchange of the two cycles is the basic mechanism behind modular invariance, and the resulting constraints can be remarkably powerful \cite{Cardy:1986ie}.}
If we choose $L=\beta=1/T$ to be the Euclidean time circle and quantize along $y$, then the low-temperature limit $\beta\to\infty$ projects onto the ground state on the circle of size $R$,
\begin{equation}
\lim_{L \to \infty }Z(L,R){=}\exp\!\bigl[-L\,E_0(R)\bigr]\,.
\end{equation}
On the other hand, exchanging the roles of the two cycles (i.e.\ quantizing along $x$ and interpreting $R$ as the Euclidean time circle) the limit $L\to\infty$ becomes the thermodynamic limit of a one-dimensional quantum system of length $L$ at temperature $T=1/R$. By locality and translation invariance the partition function is extensive, hence
\begin{equation}
\lim_{L \to \infty } Z(L,R)=\exp\!\bigl[-L\,R\,f(R)\bigr]\,,
\end{equation}
where $f(R)$ is the free-energy density at temperature $T=1/R$. Comparing the two channels one obtains the standard ``mirror'' (or space--time interchange) relation
\begin{equation}\label{eq:mirrorTrick}
E_0(R)=R\,f(R)\,.
\end{equation}
Up to the bulk vacuum contribution, which we will discuss below, the expectation value of the stress tensor trace $\Theta \equiv T^\mu{}_\mu$ satisfies
\begin{equation}
\langle \Theta\rangle
=\frac{2\pi}{R}\,\frac{d}{dR}\!\bigl(R\,E_0(R)\bigr)
=\frac{2\pi}{R}\,\frac{d}{dR}\!\bigl(R^2 f(R)\bigr)\,,
\end{equation}
so that, via~\eqref{eq:mirrorTrick}, the thermal free energy computed from the TBA can be traded for the ground-state energy at zero temperature but finite volume. We emphasize that the space--time interchange argument is special to two dimensions and does not straightforwardly generalize to higher dimensions; moreover, it does \emph{not} rely on integrability. Integrability enters only when we want an \emph{exact} handle on $f(R)$ (or $E_0(R)$), which is precisely what the TBA provides in $1+1$ dimensions.

Let us also note that the energy and momentum in the theories defined by the
Hamiltonians \(\op H_L\) and \(\op H_R\) are not identical. Rather,
they are related by the \textit{mirror transformation}
\begin{equation}\label{eq:mirrortransf}
    E_R = i p_L ,
    \qquad
    p_R = i E_L .
\end{equation}
This relation follows from the Wick rotations which relate the two geometries.

In a relativistic theory, the energy and momentum of a particle can be parametrized
in terms of the rapidity \(\theta\) as
\begin{equation}
    E(\theta)=m\cosh\theta,
    \qquad
    p(\theta)=m\sinh\theta .
\end{equation}
It is then natural to ask how the mirror transformation
\eqref{eq:mirrortransf} acts on the rapidity. The answer is particularly simple:
it corresponds to the analytic continuation
\begin{equation}
    \theta
    \longrightarrow
    \theta+i\frac{\pi}{2}.
\end{equation}
Indeed,
\begin{equation}
    E\left(\theta+i\frac{\pi}{2}\right)
    =
    m\cosh\left(\theta+i\frac{\pi}{2}\right)
    =
    i m\sinh\theta
    =
    i p(\theta),
\end{equation}
and similarly
\begin{equation}
    p\left(\theta+i\frac{\pi}{2}\right)
    =
    m\sinh\left(\theta+i\frac{\pi}{2}\right)
    =
    i m\cosh\theta
    =
    i E(\theta).
\end{equation}
Therefore the mirror theory can be obtained, in practice, by analytically continuing
the rapidity and shifting it by \(i\pi/2\).

    \subsubsection{The c-function and the effective central charge}
    We have seen that the TBA gives direct access to the finite-size ground-state energy through the mirror relation~\eqref{eq:mirrorTrick}. It is then natural to ask what information about the renormalization-group flow is encoded in this quantity.

Suppose that the theory is obtained by perturbing a UV conformal field theory,
\begin{equation}
\mathcal A
=
\mathcal A_{\mathrm{CFT}}
+
\sum_i g_i \int d^{2}x\, \mathcal O_i(x) \,.
\end{equation}
Then, schematically and up to improvement/contact terms, the trace of the stress tensor is proportional to the beta functions,
\begin{equation}
\Theta(x)\equiv T^{\mu}{}_{\mu}(x)
\sim
\sum_i \beta_i(g)\, \mathcal O_i(x),
\qquad
\beta_i(g)=\mu\frac{d g_i}{d\mu}\,.
\end{equation}
Therefore \(\Theta\) measures the departure from criticality and is the local operator which drives the RG flow.

At a conformal fixed point, after subtracting the non-universal bulk term, the universal Casimir energy on a circle of circumference \(R\) is
\begin{equation}\label{eq:defE0cft}
    E_0(R)=-\frac{\pi}{6R}\,c
\end{equation}
for a unitary theory. More generally, in a non-unitary theory with real spectrum, the quantity entering finite-size scaling is the \emph{effective} central charge
\begin{equation}
    c_{\rm eff}=c-12x_{\min}\,,
\end{equation}
where \(x_{\min}\) is the smallest scaling dimension, so that the same formula holds with \(c\) replaced by \(c_{\rm eff}\). This motivates the introduction of a scaling function \(c_{\rm TBA}(mR)\) extracted from the finite-size ground-state energy: in the UV and IR limits it reproduces the data of the corresponding fixed points.

There is, however, another very important \(c\)-function, namely the local RG monotone introduced by Zamolodchikov \cite{Zamolodchikov:1986gt}. Let us briefly recall its construction in a unitary two-dimensional relativistic QFT. In complex coordinates \(z=x+iy\), \(\bar z=x-iy\), rotational invariance allows us to parametrize the stress-tensor two-point functions as
\begin{equation}
    \langle T(z,\bar z)T(0,0)\rangle=\frac{F(r)}{z^4},
    \qquad
    \langle \Theta(z,\bar z)T(0,0)\rangle=\frac{G(r)}{z^3\bar z},
    \qquad
    \langle \Theta(z,\bar z)\Theta(0,0)\rangle=\frac{H(r)}{z^2\bar z^2},
\end{equation}
with \(r^2=z\bar z\). Stress-tensor conservation implies
\begin{equation}
    \partial_{\bar z}T+\frac{1}{4}\partial_z \Theta=0\,,
\end{equation}
and from this one derives differential relations among \(F\), \(G\) and \(H\). The particular combination
\begin{equation}
    C(r)=2F(r)-G(r)-\frac{3}{8}H(r)
\end{equation}
satisfies
\begin{equation}
    r\frac{d}{dr}C(r)=-\frac{3}{2}H(r)\le 0\,.
\end{equation}
By reflection positivity one has \(H(r)\ge 0\), so \(C(r)\) decreases monotonically along the RG flow \footnote{This argument does not easily apply to higher dimensions: for results in $3+1$ and $2+1$ dimensions see \cite{Komargodski:2011vj} and \cite{Jafferis:2011zi} respectively. See also \cite{Hartman:2023qdn,Hartman:2023ccw,Casini:2023kyj} for alternative proofs in various dimensions.}. At a conformal fixed point \(\Theta=0\), hence \(G=H=0\), \(F=c/2\), and therefore \(C=c\).

It is important not to confuse the two functions \(C(r)\) and \(c_{\rm TBA}(mR)\). Away from criticality they are generically different. Nevertheless they interpolate between the same fixed-point data, and this is why the finite-size ground-state energy computed from the TBA is such a powerful probe of RG flows.

As a simple application, consider the unitary minimal models \cite{Belavin:1984vu}. Their central charge is
\begin{equation}
    c_{\mathcal M(n,n+1)}=1-\frac{6}{n(n+1)}\,.
\end{equation}
Therefore a flow of the form
\begin{equation}
    \mathcal M(n,n+1)\to \mathcal M(m,m+1)
\end{equation}
is compatible with the \(c\)-theorem only if \(m<n\). This is the basic reason why RG flows among minimal models are strongly constrained \cite{Zamolodchikov:1987ti}. For non-unitary theories the analogous story is subtler: the quantity naturally captured by finite-size scaling is \(c_{\rm eff}\), and additional assumptions are needed to formulate a generalized monotonicity theorem \cite{Castro-Alvaredo:2017udm,Lencses:2022ira,Lencses:2023evr}. We will not need those details here.

    \subsubsection{UV and IR limits}
    Let us now analyse the behaviour of the TBA scaling function in the two opposite limits \(mR\to 0\) and \(mR\to\infty\) \cite{Klassen:1989ui,Klassen:1990dx}. For convenience we introduce the dimensionless variable
\begin{equation}
    r=mR,
\end{equation}
where \(m\) is some reference mass scale, and write the masses as \(m_a=\hat m_a\, m\). A generic diagonal relativistic TBA system, in fermionic convention, then takes the form
\begin{equation}
    \mathcal E_a(\theta)
    =
    r \hat m_a \cosh\theta
    -
    \sum_b
    \left(\mathcal K_{ab}\star \mathscr{L}_b\right)(\theta),
    \qquad
    \mathscr{L}_a(\theta)=\log\left(1+e^{-\mathcal E_a(\theta)}\right) \ ,
\end{equation}
where we define $\mathcal E_a(\theta) = \beta \varepsilon_a (\theta)$.

\paragraph{IR limit.}
Assume first that the theory is massive in the infrared. When \(r\to\infty\), the driving term \(r\hat m_a\cosh\theta\) becomes large and positive, hence the occupation numbers are exponentially small:
\begin{equation}
    \mathcal E_a(\theta)\sim r\hat m_a\cosh\theta,
    \qquad
    \mathscr{L}_a(\theta)\sim e^{-r\hat m_a\cosh\theta}.
\end{equation}
Physically this means that the particles are dilute and the interactions among them are exponentially suppressed. To leading order the theory behaves like a free gas of massive particles. Inserting this approximation into the TBA expression for the scaling function gives
\begin{equation}
    c_{\rm TBA}(r)
    \sim
    \frac{6r}{\pi^2}
    \sum_a \hat m_a
    \int_0^\infty d\theta\,
    \cosh\theta\, e^{-r\hat m_a\cosh\theta}.
\end{equation}
Using
\begin{equation}
    K_1(z)
    =
    \int_0^\infty d\theta\,
    \cosh\theta\, e^{-z\cosh\theta},
\end{equation}
one finds
\begin{equation}
    c_{\rm TBA}(r)
    \sim
    \frac{6r}{\pi^2}
    \sum_a \hat m_a\, K_1(r\hat m_a)\,.
\end{equation}
Since \(K_1(z)\) decays exponentially for large \(z\), this shows that
\begin{equation}
    c_{\rm TBA}(r)\longrightarrow 0
    \qquad
    \text{as}
    \qquad
    r\to\infty ,
\end{equation}
as expected for a massive theory flowing to the trivial infrared fixed point.

If instead the flow is massless and ends at a non-trivial IR conformal field theory, the large-\(R\) asymptotics is different. After subtracting the bulk term, one should have
\begin{equation}
    E_0(R)
    =
    -\frac{\pi}{6R}\,c_{\rm eff}^{\rm IR}
    +
    o\!\left(\frac{1}{R}\right),
    \qquad
    R\to\infty .
\end{equation}
Hence the infrared effective central charge is extracted from the universal \(1/R\) term,
\begin{equation}
    c_{\rm eff}^{\rm IR}
    =
    -\lim_{R\to\infty}\frac{6R}{\pi}\,E_0(R)\,.
\end{equation}
So, in a massless flow, the IR data are not encoded in an exponential suppression but in the asymptotic Casimir behaviour of the ground-state energy. This case is harder to study: the TBA systems describing massless flows involve both right- and left-moving excitations, and the IR effective central charge is typically compared with the numerical solution of the TBA.

The full ground-state energy generally contains an additional bulk term proportional to the volume,
\begin{equation}\label{eq:energycomplete}
    E_0(R)
    =
    e_{\rm bulk} R
    -
    \frac{\pi}{6R}\,c_{\rm TBA}(r)
    +\cdots .
\end{equation}
Here \(e_{\rm bulk}\) is the bulk vacuum energy density. In the TBA treatment this term is often automatically subtracted, but if one reconstructs the full finite-size energy spectrum it has to be added back explicitly.

The bulk energy can be read off from the first non-trivial term in the UV expansion of the scaling function. If
\begin{equation}
    c_{\rm TBA}(r)=c_{\rm UV}+a\,r^2+\dots ,
\end{equation}
then \eqref{eq:energycomplete} contains a term $-\frac{\pi m^2 a}{6}R$ linear in the volume. In conformal perturbation theory, with the standard normalization of the identity counterterm, the full finite-size energy has no such term at this order, so that the $e_{\rm bulk}R$ contribution must cancel it. This gives
\begin{equation}
    e_{\rm bulk}
    =
    +\frac{\pi m^2}{6}\,a\,.
\end{equation}
Equivalently,
\begin{equation}
    e_{\rm bulk}
    =
    \frac{\pi m^2}{12}
    \lim_{r\to 0}
    \frac{1}{r}\frac{d c_{\rm TBA}(r)}{dr}\,.
\end{equation}
For the Lee--Yang model discussed below one finds $a=-\sqrt3/(2\pi)$, hence $e_{\rm bulk}=-m^2/(4\sqrt3)$. Two caveats should be kept in mind. First, this result relies on the matching with conformal perturbation theory just described, and the absolute bulk energy depends on the chosen normalization of the identity operator. Second, $a\,r^2$ need not be the leading correction in general: in other models lower powers of $r$ or logarithms can appear, and the limit above has to be modified accordingly.

\paragraph{UV limit.}
Let us now turn to the opposite regime, \(r\to0\). Throughout this discussion we assume a diagonal TBA system with integrable kernels \(\mathcal K_{ab}(\theta)\) that decay sufficiently rapidly at large rapidity difference. We also assume that the bulk solution is regular and unique. These assumptions are important: generic sine-Gordon theory is not directly covered, since soliton--antisoliton scattering is non-diagonal and requires a nested TBA description.

Introduce
\[
B=\log\frac{2}{r}.
\]
In the ultraviolet limit, the driving term is small over a large central region of rapidity space,
\begin{equation}
    -B\ll \theta \ll B,
\end{equation}
up to species-dependent \(O(1)\) shifts. Indeed, at large positive rapidity,
\begin{equation}
    r \hat m_a \cosh \theta
    \sim
    \frac{1}{2}\hat m_a r e^{\theta}
    =
    \hat m_a e^{\theta-B}.
\end{equation}
Similarly, at large negative rapidity,
\[
r \hat m_a \cosh\theta
\sim
\hat m_a e^{-\theta-B}.
\]
Thus, the driving term becomes of order one only near the two edges
\[
\theta\simeq \pm B,
\]
while it is negligible in the central region.

In the central region, the explicit rapidity dependence of the TBA equations is therefore confined to two boundary layers. Since the kernels depend only on \(\theta-\theta'\) and decay at large separation, the effect of these boundary layers on a point deep inside the central region vanishes in the limit \(r\to0\). The TBA equations there reduce to
\begin{equation}
    \mathcal E_a(\theta)
    \simeq
    -\sum_b
    \left(\mathcal K_{ab}\star \mathscr{L}_b\right)(\theta).
\end{equation}
This limiting equation is invariant under translations of \(\theta\). Under the assumption of a unique regular bulk solution, the pseudoenergies therefore develop an approximately constant \emph{plateau} \footnote{Note that regularity  is a crucial assumption: in some cases where the UV theory is free (typically Lagrangian theories such as Sinh–Gordon and Toda models), the function $\mathcal E_a(\theta)$ diverges as $\log(m_a r)$.}. We denote its limiting values by
\[
    \mathcal E_a^{(0)}
    =
    \lim_{r\to 0}\mathcal E_a(\theta),
    \qquad
    |\theta|\ll \log\frac{2}{r}.
\]

Inside the plateau region the driving term can be neglected, and the TBA equations reduce to the algebraic system
\begin{equation}\label{eq:plateaueq}
    \mathcal E_a^{(0)}
    =
    \sum_b
    N_{ab}
    \log\left(1+e^{-\mathcal E_b^{(0)}}\right),
    \qquad
    N_{ab}
    =
    -
    \int_{-\infty}^{+\infty} d\theta\,
    \mathcal K_{ab}(\theta).
\end{equation}

Outside the plateau, the driving term becomes important again. To resolve the profile near the right edge, it is convenient to introduce the shifted rapidity
\[
    \theta=\vartheta+\log\frac{2}{r}.
\]
Then
\begin{equation}
    r\hat m_a \cosh\theta
    =
    r\hat m_a
    \cosh\left(\vartheta+\log\frac{2}{r}\right)
    =
    \hat m_a e^\vartheta
    +
    \frac{r^2\hat m_a}{4}e^{-\vartheta}
    \longrightarrow
    \hat m_a e^\vartheta .
\end{equation}
The pseudoenergies therefore approach a universal kink profile,
\[
\widetilde{\mathcal E}_a(\vartheta)
=
\lim_{r\to0}
\mathcal E_a\left(\vartheta+\log\frac{2}{r}\right),
\]
which interpolates between the plateau and the large-rapidity region,
\[
\widetilde{\mathcal E}_a(\vartheta)
\longrightarrow
\mathcal E_a^{(0)}
\quad
(\vartheta\to-\infty),
\qquad
\widetilde{\mathcal E}_a(\vartheta)
\longrightarrow
+\infty
\quad
(\vartheta\to+\infty).
\]
Examples of these profiles varying $r$ are shown in Figure \ref{Fig:LYTBASolution} in the case of the scaling region of the Lee-Yang model.
The limiting TBA equations become
\begin{equation}\label{eq:TBAlimitUV}
    \widetilde{\mathcal E}_a(\vartheta)
    =
    \hat m_a e^\vartheta
    -
    \sum_b
    \left(\mathcal K_{ab}\star \widetilde{\mathscr{L}}_b\right)(\vartheta),
    \qquad
    \widetilde{\mathscr{L}}_b(\vartheta)
    =
    \log\left(1+e^{-\widetilde{\mathcal E}_b(\vartheta)}\right).
\end{equation}

Assuming parity invariance, the two edges of the plateau contribute equally to the ultraviolet scaling function. One finds
\begin{equation}\label{eq:c0}
    c_{\rm TBA}(0)
    =
    \frac{6}{\pi^2}
    \sum_a
    \int_{-\infty}^{+\infty}
    d\vartheta\,
    \hat m_a e^\vartheta
    \widetilde{\mathscr{L}}_a(\vartheta).
\end{equation}

Differentiating~\eqref{eq:TBAlimitUV} gives
\begin{equation}
    \hat m_a e^\vartheta
    =
    \frac{d\widetilde{\mathcal E}_a}{d\vartheta}
    +
    \sum_b
    \left(
    \mathcal K_{ab}\star
    \frac{d\widetilde{\mathscr{L}}_b}{d\vartheta}
    \right)(\vartheta),
\end{equation}
or, equivalently,
\begin{equation}
    \hat m_a e^\vartheta
    =
    \frac{d\widetilde{\mathcal E}_a}{d\vartheta}
    -
    \sum_b
    \left[
    \mathcal K_{ab}\star
    \left(
    \frac{e^{-\widetilde{\mathcal E}_b}}
    {1+e^{-\widetilde{\mathcal E}_b}}
    \frac{d\widetilde{\mathcal E}_b}{d\vartheta}
    \right)
    \right](\vartheta).
\end{equation}
Using the plateau equations~\eqref{eq:plateaueq}, they reduce to an endpoint contribution, and one obtains
\begin{equation}
    \sum_a
    \int_{-\infty}^{+\infty}
    d\vartheta\,
    \hat m_a e^\vartheta\widetilde{\mathscr{L}}_a(\vartheta)
    =
    \sum_a
    \left[
    \int_{\mathcal E_a^{(0)}}^\infty
    d\epsilon\,
    \log(1+e^{-\epsilon})
    +
    \frac{1}{2}
    \mathcal E_a^{(0)}
    \log(1+e^{- \mathcal E_a^{(0)}})
    \right].
\end{equation}
The expression in square brackets is the Rogers dilogarithm,
\[
    \mathcal L
    \left(
        \frac{1}{1+e^{\mathcal E_a^{(0)}}}
    \right).
\]
Therefore,
\begin{equation}\label{eq:c0res}
    c_{\rm TBA}(0)
    =
    \frac{6}{\pi^2}
    \sum_a
    \mathcal L
    \left(
        \frac{1}{1+e^{\mathcal E_a^{(0)}}}
    \right),
\end{equation}
where \(\mathcal L(x)\) is the Rogers dilogarithm,
\begin{equation}
    \mathcal L(x)
    =
    -\frac{1}{2}
    \int_0^x dt\,
    \left[
        \frac{\log t}{1-t}
        +
        \frac{\log(1-t)}{t}
    \right],
\end{equation}
or equivalently,
\begin{equation}
    \mathcal L(x)
    =
    \operatorname{Li}_2(x)
    +
    \frac{1}{2}\log x\,\log(1-x).
\end{equation}

Thus, the ultraviolet central charge --- or the effective central charge in the non-unitary case --- is completely determined by the plateau solution of the algebraic system~\eqref{eq:plateaueq}.

 \subsubsection{Excited states}

So far we have used the TBA to compute the thermal free energy, or equivalently the finite-volume vacuum energy. One can go further and reconstruct excited levels as well \cite{Dorey:1996re,Bazhanov:1996aq,Fendley:1991xn}. In the ultraviolet, after subtracting the bulk term, the energies behave as
\[
E_n(R)\sim \frac{2\pi}{R}\left(x_n-\frac{c}{12}\right),
\qquad
x_n=h_n+\bar h_n ,
\]
for \(R\to 0\). Hence the excited-state spectrum contains the conformal data of the UV fixed point. In a massive infrared theory, by contrast, the excited levels flow to asymptotic multiparticle states on the circle.

The physical origin of excited-state TBA is simple. The ground-state TBA sums virtual particles wrapping around the compact direction. If the state contains real particles, these virtual particles scatter on them before closing their worldlines. In an integrable theory every such process factorizes into two-body scatterings, so the effect of the physical particles is to add extra driving terms to the TBA equations.

Schematically, for a diagonal theory with one particle species, the pseudoenergy of an excited state takes the form
\begin{equation}\label{eq:TBAexcited}
    \mathcal E(\theta)
    =
    mR\cosh\theta
    -
    \sum_j  \log S(\theta-u_j)
    -
    \int d\theta'\,
    \mathcal K(\theta-\theta')\,
    \log\left(1+e^{-\mathcal E(\theta')}\right),
\end{equation}
 The points \(u_j\) are fixed by the quantization conditions
\begin{equation}
    1+e^{-\mathcal E(u_j)}=0 .
\end{equation}
We stress that \eqref{eq:TBAexcited} is only schematic and should not be used as a universal recipe. The signs of the source terms, the positions of the singularities \(u_j\) (which are in general complex, and often come in complex-conjugate pairs), the branches of the logarithms and the integers entering the quantization conditions all depend on the state and on the path of analytic continuation in \(mR\). A complete worked example, for the Lee--Yang model, can be found in \cite{Dorey:1996re}.
The message is that excited-state TBA is obtained by analytically continuing the ground-state equations and keeping track of the singularities of the \(Y\)-functions.

This mechanism is already visible in the simplest possible example, namely a free massive fermion. Here
\begin{equation}
    S=-1 ,
\end{equation}
so the kernel vanishes, \(\mathcal K=0\), and the pseudoenergy is simply
\begin{equation}
    \mathcal E(\theta)=mR\cosh\theta .
\end{equation}
The vacuum energy reads
\begin{equation}
    E_0(R)
    =
    -m\int_{\mathbb R}\frac{d\theta}{2\pi}
    \cosh\theta\,
    \log\left(1+e^{-mR\cosh\theta}\right).
\end{equation}

To see how a one-particle state emerges, let us impose for definiteness antiperiodic boundary conditions, so that the physical rapidity \(\theta_\star\) satisfies
\begin{equation}
    p_\star R=(2n+1)\pi ,
    \qquad
    p_\star=m\sinh\theta_\star .
\end{equation}
Equivalently,
\begin{equation}
    1+e^{-i mR\sinh\theta_\star}=0 .
\end{equation}
The mirror rapidity entering the TBA is obtained by the shift
\begin{equation}
    \theta=\theta_\star+\frac{i\pi}{2}\,,
\end{equation}
which turns the quantization condition into
\begin{equation}\label{eq:TBAQC}
    1+e^{-mR\cosh\theta}
    =
    1+e^{-\mathcal E(\theta)}
    =
    0 .
\end{equation}

The crucial observation is that the logarithm in the TBA becomes singular precisely when its argument vanishes. More concretely, if \(u\) is a zero of \(1+e^{-mR\cosh\theta}\), then
\begin{equation}
    \partial_\theta
    \log\left(1+e^{-mR\cosh\theta}\right)
    \sim
    \frac{1}{\theta-u}\,.
\end{equation}
To isolate the corresponding contribution, it is convenient to integrate the vacuum-energy formula by parts. Introducing the mirror momentum
\begin{equation}
    \tilde p(\theta)=m\sinh\theta,
    \qquad
    \tilde p\,{}'(\theta)=m\cosh\theta,
\end{equation}
we can rewrite
\begin{equation}
    E_0(R)
    =
    \int_{\mathbb R}\frac{d\theta}{2\pi}
    \tilde p(\theta)\,
    \partial_\theta
    \log\left(1+e^{-mR\cosh\theta}\right).
\end{equation}
When the contour is deformed across the zero \(u\), the integral picks up the residue
\begin{equation}
    -i\,\tilde p(u).
\end{equation}
Using
\[
u=\theta_\star+\frac{i\pi}{2},
\]
we obtain
\begin{equation}
    -i\,\tilde p(u)
    =
    -i\,m\sinh\left(\theta_\star+\frac{i\pi}{2}\right)
    =
    m\cosh\theta_\star .
\end{equation}
This is exactly the relativistic energy of the physical particle. Therefore
\begin{equation}
    E_1(R)
    =
    E_0(R)
    +
    m\cosh\theta_\star ,
\end{equation}
with \(\theta_\star\) fixed by
\begin{equation}
    mR\sinh\theta_\star=(2n+1)\pi .
\end{equation}

This free example captures the general mechanism. In an interacting integrable theory the convolution term is also affected: when a zero or pole of \(1+e^{-\mathcal E(\theta)}\) crosses the integration contour, the contour deformation produces an additional term proportional to \(\log S(\theta-u_j)\), because the kernel is the logarithmic derivative of the exact two-body \(S\)-matrix. The resulting integral equations are the excited-state TBA equations. Their extra source terms encode the presence of physical particles, while the conditions \(1+e^{-\mathcal E(u_j)}=0\) play the role of exact finite-volume quantization conditions.

      \subsubsection{An example: the Lee-Yang model}
    The simplest model to study is the Lee--Yang model. Before discussing the
implementation of the TBA, let us briefly review its definition.

The starting point is the Ising model in the presence of a complex magnetic field
\(h\). Lee and Yang showed that the zeros of the Ising partition function in the
complex \(h\)-plane lie on the imaginary axis. For \(T>T_c\) they do not reach the
real axis: their distribution ends at two complex-conjugate endpoints
\(h=\pm i h_c(T)\), the \emph{Yang--Lee edges}. Near each edge the density of zeros
diverges with a universal power law, so the edge is a critical point in its own
right, reached at imaginary magnetic field \cite{Yang:1952be,Lee:1952ig}. As
\(T\to T_c^+\) the edges approach the real axis and pinch it at \(h=0\): this is the
ordinary Ising critical point, which is a \emph{different} fixed point, with the
Ising critical data.

The Yang--Lee edge singularity can be described by a Ginzburg--Landau theory with cubic
interaction \cite{Fisher:1978pf,Lencses:2024wib}
\begin{equation}
    \mathcal L_{\rm GL,LY}
    =
    \frac{1}{2}(\partial_\mu \phi)^2
    +
    i g\,\phi^3,
    \qquad
    g\in\mathbb R .
\end{equation}
In other words, the critical Lee--Yang point can be understood as the infrared fixed
point of the \(\phi^3\) theory with imaginary coupling.

The imaginary coupling makes the theory non-unitary. Nevertheless, the theory is
\(\mathcal P\mathcal T\)-symmetric. Under \(\mathcal P\mathcal T\), one has
\begin{equation}
    i\mapsto -i,
    \qquad
    \phi\mapsto -\phi .
\end{equation}
If this symmetry is not spontaneously broken, it is sufficient to guarantee the
reality of the spectrum (see \cite{Bender:1998ke,Bender:2019cwm,Bender:2023cem} and references therein). Note that \(\mathcal P\mathcal T\) invariance of the action is not by itself a proof of a real spectrum for every value of the coupling: one has to be in the regime where \(\mathcal P\mathcal T\) is unbroken.

Cardy showed that this fixed point is described by the minimal model \(M(2,5)\) \cite{Cardy:1985yy}.
This conformal field theory contains only two Virasoro primary operators, namely
the identity \(\mathbf 1\) and the field \(\phi\), with conformal weights
\begin{equation}
    h_{\mathbf 1}=0,
    \qquad
    h_\phi=-\frac{1}{5}.
\end{equation}
The latter is the CFT counterpart of the field appearing in the Ginzburg--Landau
description.

The massive Lee--Yang model is obtained by perturbing the CFT by the relevant
operator \(\phi\),
\begin{equation}
    \mathcal A
    =
    \mathcal A_{\rm LY}
    +
    i g
    \int d^2x\,\phi(x),
\end{equation}
where the coupling is again taken to be purely imaginary in order to preserve
\(\mathcal P\mathcal T\) symmetry; in the regime where \(\mathcal P\mathcal T\) is unbroken, which is the one relevant for the massive scaling theory considered here, the spectrum is real.

This theory is integrable and has a particularly simple S-matrix. The spectrum
contains a single massive particle, which is also a bound state of itself, reflecting
the underlying cubic interaction. For this reason, the Lee--Yang model is the
simplest non-trivial example to study using the Thermodynamic Bethe Ansatz.
The exact two-particle amplitude can be written as \cite{Cardy:1989fw}
\begin{equation}
    S_{\rm LY}(\theta)
    =
    \frac{\sinh\theta+i\sin\frac{2\pi}{3}}
         {\sinh\theta-i\sin\frac{2\pi}{3}} \,.
\end{equation}
\begin{figure}[t!]
    \centering
    \includegraphics[scale=0.3]{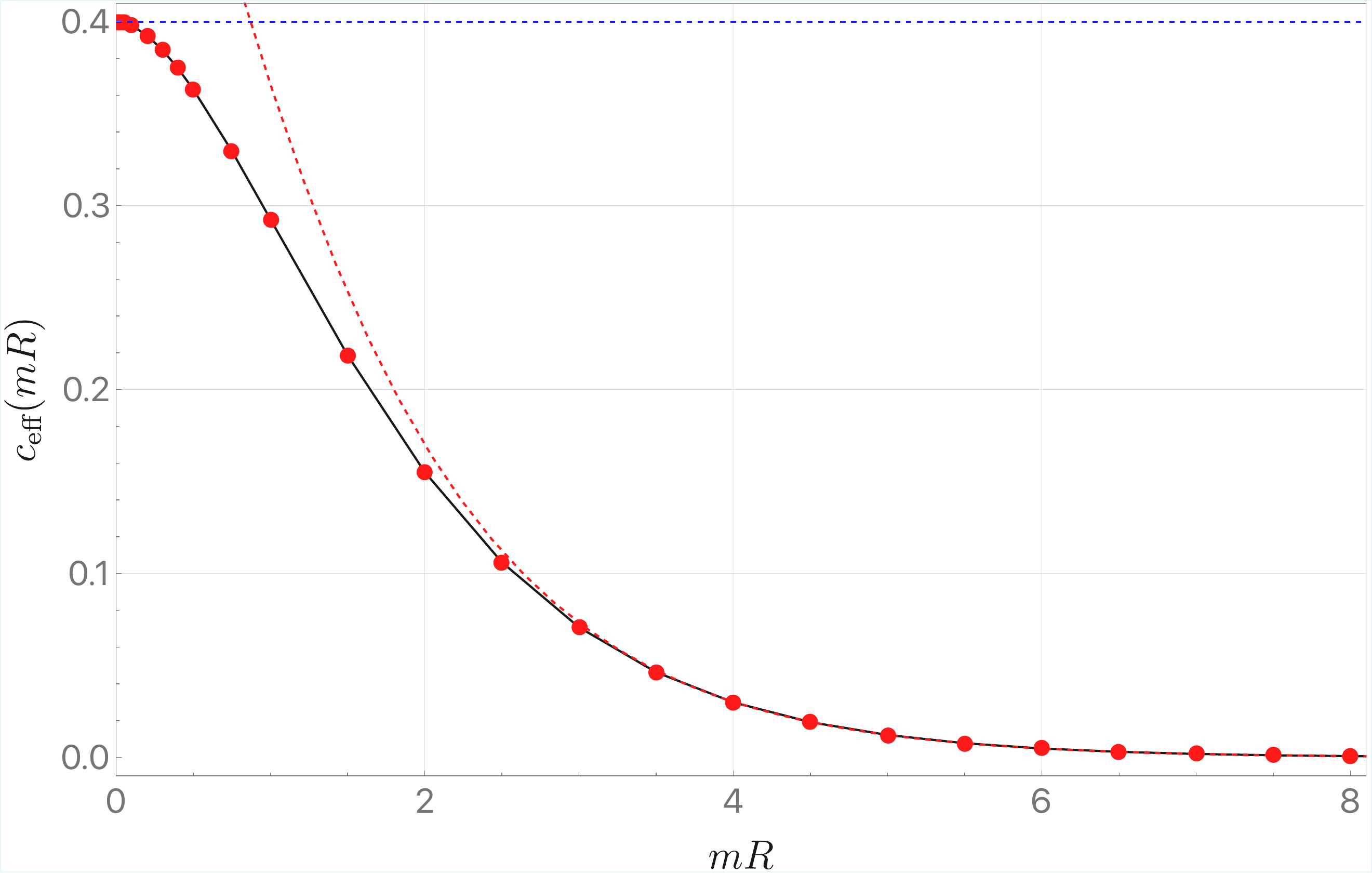}
    \caption{
    The effective central charge \(c_{\rm TBA}(mR)\). In the UV,
    \(mR\to 0\), the numerical solution reproduces the Lee--Yang value
    \(c_{\rm eff}=2/5\). In the IR, \(mR\to\infty\), it approaches zero, as expected
    for a massive theory. The numerical data are compared with the analytical
    predictions in the IR and UV, shown respectively as dashed red and dashed blue
    curves.
    }
    \label{Fig:TBAceffLY}
\end{figure}

In the conventions used in the general TBA discussion, the ground-state equation reads
\begin{equation}\label{eq:LYTBA}
    \mathcal E(\theta)
    =
    r\cosh\theta
    -
    \int_{-\infty}^{+\infty} d\theta'\,
    \mathcal K(\theta-\theta')\,
    \log\left(1+e^{-\mathcal E(\theta')}\right),
    \qquad
    r=mR .
\end{equation}
The kernel is obtained from the scattering phase,
\begin{equation}
    \phi(\theta)
    =
    -i\frac{d}{d\theta}\log S_{\rm LY}(\theta)
    =
    -\frac{4\sqrt{3}\cosh\theta}{1+2\cosh(2\theta)},
\end{equation}
so that
\begin{equation}
    \mathcal K(\theta)=\frac{1}{2\pi}\,\phi(\theta) = -\frac{2\sqrt{3}\cosh\theta}{\pi(1+2\cosh(2\theta))}.
\end{equation}
The finite-volume ground-state energy is then
\begin{equation}
    E_0(R)
    =
    -\frac{m}{2\pi}
    \int_{-\infty}^{+\infty} d\theta\,
    \cosh\theta\,
    \log\left(1+e^{-\mathcal E(\theta)}\right).
\end{equation}

Let us now explain how to implement the TBA in the simplest possible way. Thanks to
the simplicity of the Lee--Yang model, the numerical procedure is straightforward and
can be implemented with a basic iterative algorithm.

The idea is to solve the TBA equation by iteration. We start from a simple initial
guess for the pseudoenergy,
\begin{equation}
    \mathcal E^{(0)}(\theta)=r\cosh\theta, \qquad r=mR,
\end{equation}
where we have set the particle mass to $m=1$ when no ambiguity can arise. Let us
denote by $F[\mathcal E]$ the right-hand side of \eqref{eq:LYTBA},
\begin{equation}
    F[\mathcal E](\theta)=r\cosh\theta-\int_{-\infty}^{+\infty}d\theta'\,
    \mathcal K(\theta-\theta')\,\log\bigl(1+e^{-\mathcal E(\theta')}\bigr).
\end{equation}
The simplest scheme is the fixed-point iteration $\mathcal E^{(n+1)}=F[\mathcal E^{(n)}]$.
More generally, one uses the damped update
\begin{equation}\label{eq:dampediteration}
    \mathcal E^{(n+1)}=(1-\alpha)\,\mathcal E^{(n)}+\alpha\,F[\mathcal E^{(n)}],
    \qquad 0<\alpha\le1 .
\end{equation}
Whether the undamped iteration ($\alpha=1$) converges is not automatic. A useful
diagnostic is the UV plateau, where $\mathcal E(\theta)\simeq\mathcal E_0$ is
constant. There the map reduces to $\mathcal E_0\mapsto\log(1+e^{-\mathcal E_0})$,
whose derivative at the fixed point is $-1/(1+Y_0)$, with $Y_0=e^{\mathcal E_0}$. For
Lee--Yang, $Y_0=\frac{1+\sqrt5}{2}$, so the derivative is $\simeq-0.38$: the map is a
contraction and the plain iteration converges. We will see that this is not the
case for $E_8$.

It is important to stress that the pseudoenergy itself does \emph{not} decay at large
rapidity: $\mathcal E(\theta)\simeq r\cosh\theta$ for $|\theta|\gg\log(2/r)$. What decays
is the combination entering the convolution,
\begin{equation}
    \mathscr{L}(\theta)=\log\bigl(1+e^{-\mathcal E(\theta)}\bigr)\simeq e^{-r\cosh\theta}.
\end{equation}
In practice one truncates the rapidity axis to $[-\Lambda,\Lambda]$ and replaces
the integral by a quadrature rule on a uniform grid. The cutoff must be chosen so
that $\mathscr{L}(\pm\Lambda)$ is below the target accuracy $\delta$, i.e.\
$\tfrac r2 e^{\Lambda}\gtrsim\log(1/\delta)$, which gives
\begin{equation}
    \Lambda\gtrsim\log\frac{2\log(1/\delta)}{r}.
\end{equation}
Since the plateau extends over $|\theta|\lesssim\log(2/r)$, a fixed cutoff is not
adequate for arbitrarily small $r$: for $\delta=10^{-12}$, $\Lambda=10$ is sufficient
down to $r\simeq 3\times10^{-3}$. Note also that $\log(1+e^{-\mathcal E})$ should be
evaluated in a numerically stable way when $\mathcal E$ is large and positive.

As a stopping criterion, one should not rely only on the difference between two
consecutive iterates, which is artificially small when the damping is strong.
Rather, one monitors the residual of the \emph{undamped} equation,
\begin{equation}
    \max_{\theta}\bigl|\mathcal E^{(n)}(\theta)-F[\mathcal E^{(n)}](\theta)\bigr|<\delta ,
\end{equation}
and checks that the final result for $c_{\rm TBA}(r)$ is stable under an increase of
$\Lambda$ and a refinement of the grid. %

The first check is that the effective central charge \(c_{\rm TBA}(r)\) interpolates
between the UV value of the critical Lee--Yang model and the IR value of the massive
theory. In the infrared all degrees of freedom are massive and therefore decouple,
so that
\begin{equation}
    c_{\rm TBA}(r)\longrightarrow 0,
    \qquad
    r\to\infty .
\end{equation}
In the ultraviolet, instead, the effective central charge is that of the Lee--Yang
CFT. Since
\begin{equation}
    c=-\frac{22}{5},
    \qquad
    h_{\min}=-\frac{1}{5},
\end{equation}
one finds
\begin{equation}
    c_{\rm eff}
    =
    c-24h_{\min}
    =
    -\frac{22}{5}
    -
    24\left(-\frac{1}{5}\right)
    =
    \frac{2}{5}.
\end{equation}

\begin{figure}[t!]
    \centering
    \begin{subfigure}[b]{0.48\textwidth}
        \centering
        \includegraphics[scale=0.16]{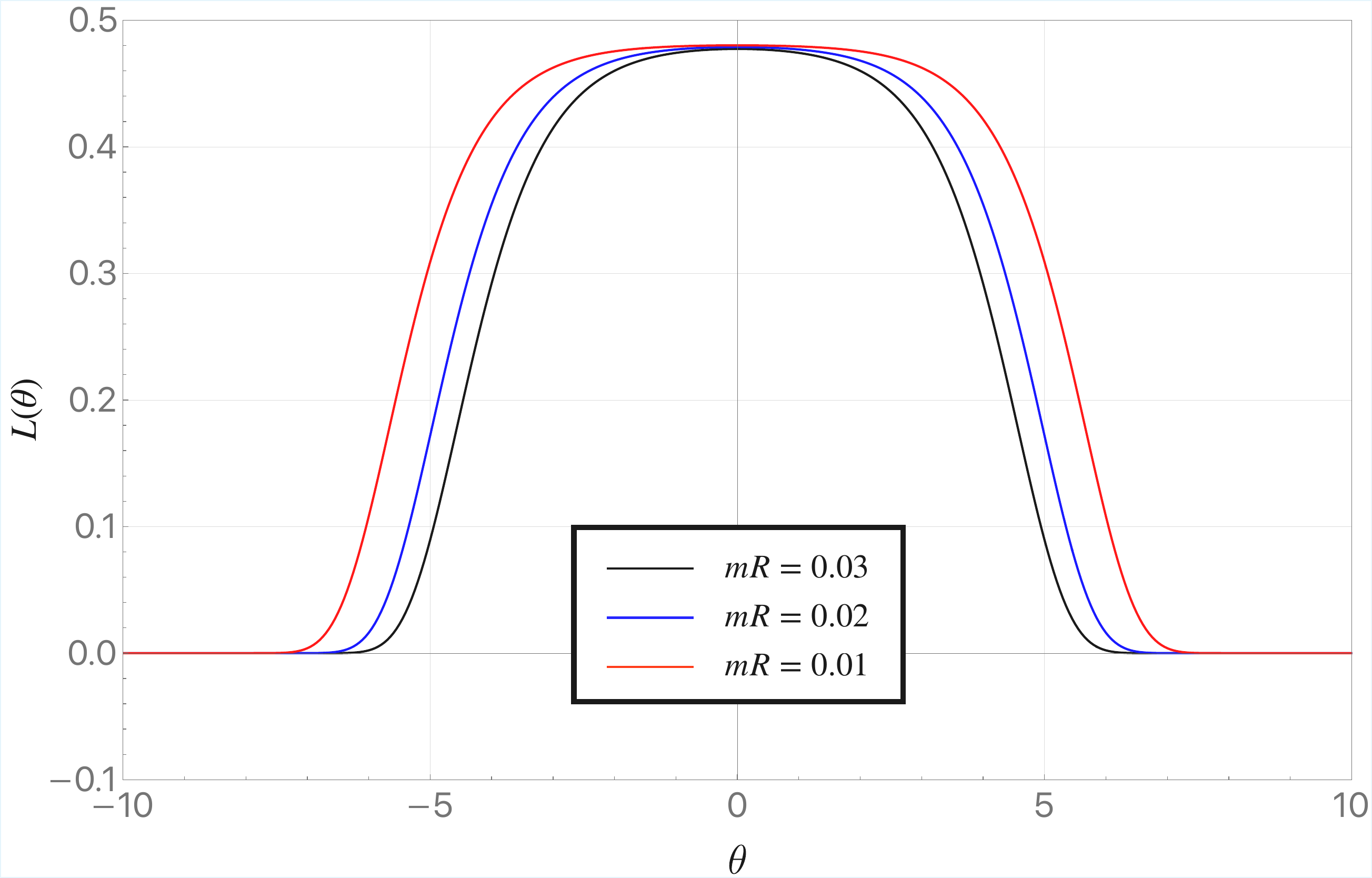}
        \caption{}
        \label{LY1}
    \end{subfigure}
    \hfill
    \begin{subfigure}[b]{0.48\textwidth}
        \centering
        \includegraphics[width=\linewidth]{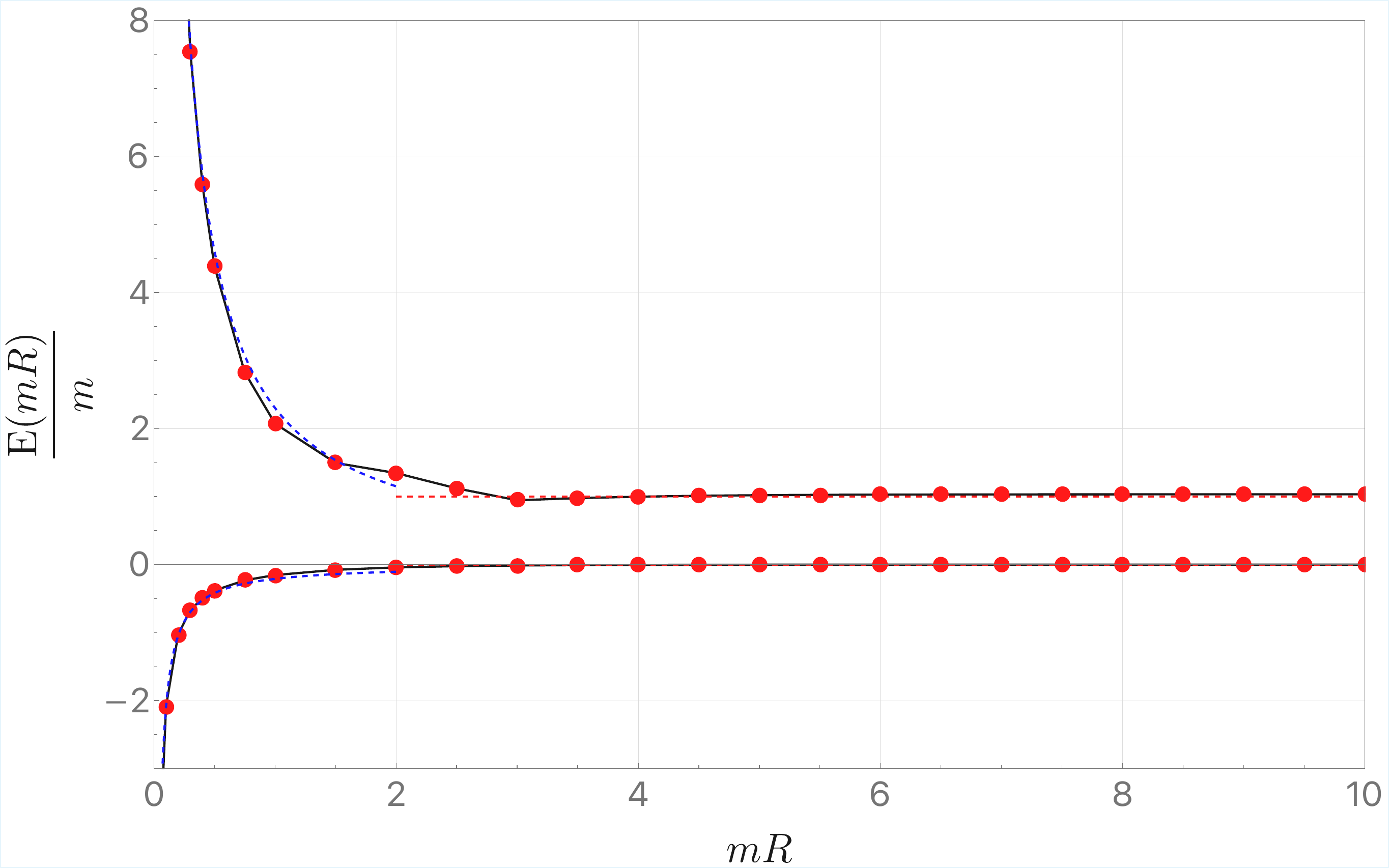}
        \caption{}
        \label{LY2}
    \end{subfigure}
    \caption{
    \textit{Left}: The function
    \(\mathscr{L}(\theta)=\log\left(1+e^{-\mathcal E(\theta)}\right)\) for several small values
    of \(mR\). We observe the formation of a constant plateau around
    \(\theta\sim 0\), followed by a rapid decay outside the plateau region.
    \textit{Right}: The ground-state energy and the first excited level of the Lee--Yang model computed with the TBA. In the UV,
    \(mR\to 0\), the numerical solution reproduces the Lee--Yang CFT expectation. In the IR, \(mR\to\infty\), the ground-state energy approaches zero and the first excited level approaches the one-particle threshold \(E_1=m\), as expected
    for a massive theory. The numerical data are compared with the analytical
    predictions in the IR and UV, shown respectively as dashed red and dashed blue
    curves. For the excited level, the curve combines the IR and UV branches of the excited-state TBA, which are interpolated around \(mR\simeq2.5\), and at the smallest values of \(mR\) it is matched to the CFT asymptotics.
    }
    \label{Fig:LYTBASolution}
\end{figure}

Let us now reproduce the UV result analytically. In the UV analysis of the TBA one
first solves the plateau equation and then plugs the result into the Rogers
dilogarithm formula for \(c_{\rm TBA}(0)\). For the Lee--Yang model the plateau
equation is
\begin{equation}
    \mathcal E^{(0)}
    =
    \log\left(1+e^{-\mathcal E^{(0)}}\right).
\end{equation}
This equation can be solved explicitly. Setting
\begin{equation}
    x=e^{-\mathcal E^{(0)}},
\end{equation}
the plateau equation becomes
\begin{equation}
    x=\frac{1}{1+x},
    \qquad\Longleftrightarrow\qquad
    x^2+x-1=0.
\end{equation}
The positive solution is therefore
\begin{equation}
    x=\frac{1}{\varphi},
    \qquad
    \varphi=\frac{1+\sqrt{5}}{2},
\end{equation}
where \(\varphi\) is the golden ratio. Hence
\begin{equation}
    \mathcal E^{(0)}
    =
    \log\varphi .
\end{equation}

The argument of the Rogers dilogarithm in equation \eqref{eq:c0res} is therefore
\begin{equation}
    \frac{1}{1+e^{\mathcal E^{(0)}}}
    =
    \frac{1}{1+\varphi}
    =
    \frac{1}{\varphi^2}
    =
    \frac{2}{3+\sqrt{5}} .
\end{equation}
Using the identity
\begin{equation}
    \mathcal L\left(\frac{1}{\varphi^2}\right)
    =
    \frac{\pi^2}{15},
\end{equation}
the UV formula gives
\begin{equation}
    c_{\rm TBA}(0)
    =
    \frac{6}{\pi^2}
    \mathcal L\left(\frac{1}{\varphi^2}\right)
    =
    \frac{6}{\pi^2}
    \frac{\pi^2}{15}
    =
    \frac{2}{5}.
\end{equation}
This agrees with the effective central charge of the critical Lee--Yang CFT.
In the infrared the leading approximation is simply
\begin{equation}
    c_{\rm TBA}(mR) \sim \frac{6}{\pi^2} m R K_1(m R) \ .
\end{equation}
The comparison of the numerical results with the UV and IR predictions is shown in Fig. \ref{Fig:TBAceffLY}.

We can also predict the leading UV behaviour of the first energy levels. In general,
\begin{equation}
    E_n(R)\sim \frac{2 \pi}{ R}\left(x_n-\frac{c}{12}\right).
\end{equation}
For the Lee--Yang model the finite-volume ground state corresponds to the state of
lowest conformal dimension, namely
\(x_\phi=2h_\phi=-2/5\), while the first excited state corresponds to the
identity module, \(x_1=0\). Hence
\begin{equation}
    E_0(R)\sim \frac{2 \pi}{ R}\left(x_\phi-\frac{c}{12}\right)
    =-\frac{\pi}{15 R},
    \qquad
    E_1(R)\sim \frac{2 \pi}{ R}\left(-\frac{c}{12}\right)
    =\frac{11 \pi}{15 R}.
\end{equation}
In the infrared, by contrast, we expect the vacuum energy to vanish exponentially,
while the first excited state approaches the one-particle threshold \(E_1\sim m\).
These predictions are compared with the numerical data in
Fig.~\ref{Fig:LYTBASolution}.

  \begin{exercise}
      Implement the numerical procedure explained in the text to compute the effective central charge of the Lee--Yang model and reproduce Fig.~\ref{Fig:TBAceffLY}. (Bonus: As a further check, extract the first excited level and compare it with the asymptotics shown in Fig.~\ref{Fig:LYTBASolution}).
  \end{exercise}

  \begin{solution}
      The implementation of the TBA is provided in the Mathematica file attached to these notes.
  \end{solution}

\begin{figure}[t!]
    \centering
    \includegraphics[scale=0.3]{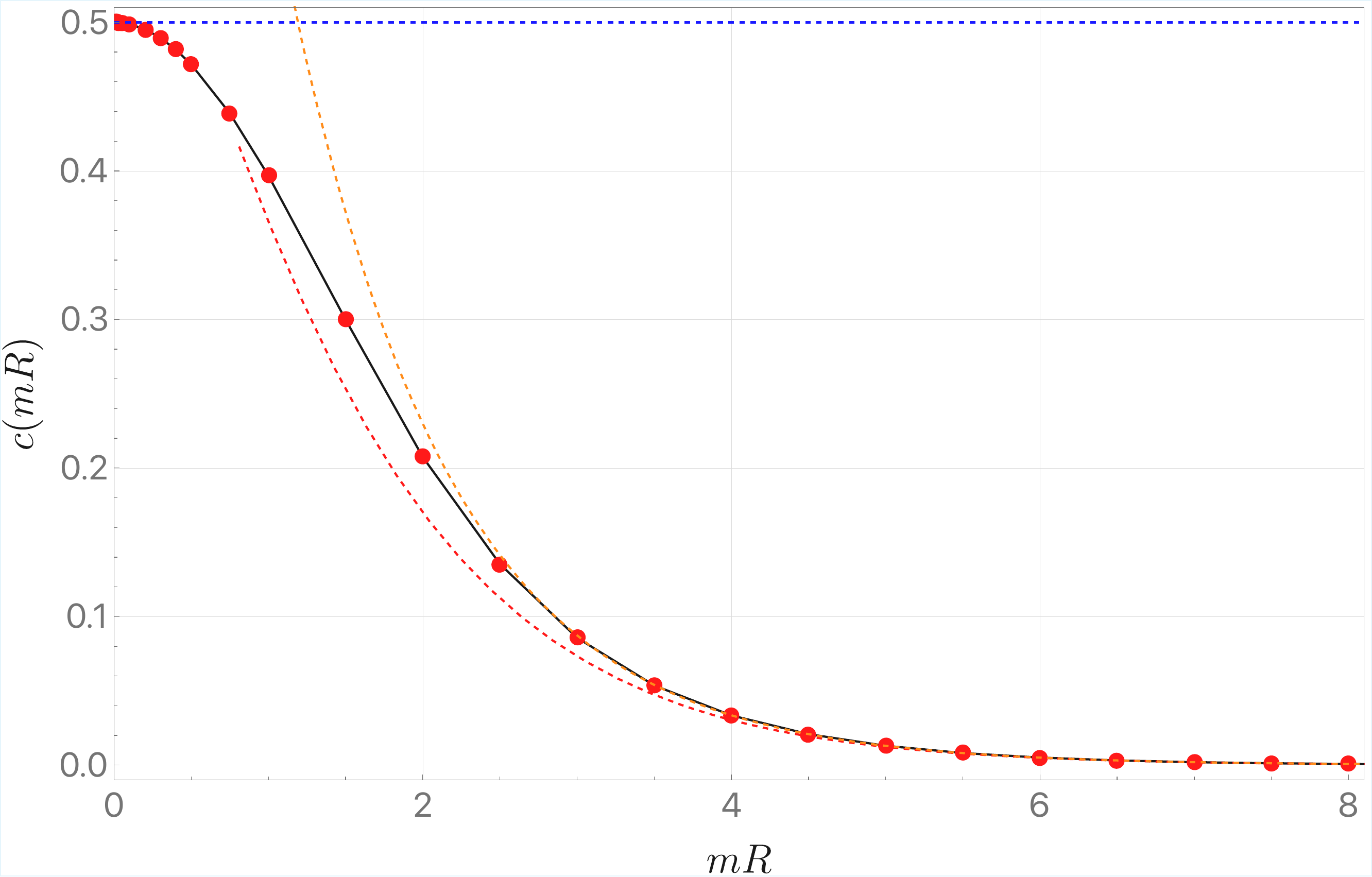}
    \caption{
    The finite-size scaling function \(c_{\rm TBA}(mR)\) in the \(E_8\) model. In the UV limit,
    \(mR\to 0\), the numerical solution reproduces the Ising value
    \(c=1/2\). In the IR limit, \(mR\to\infty\), it approaches zero, as expected
    for a massive theory. The numerical data are compared with the analytical
    predictions in the IR, obtained by keeping either only the lightest particle or
    the two lightest particles, and with the UV prediction. These are shown,
    respectively, as the dashed red curve, the dashed orange curve, and the dashed
    blue curve.
    }
    \label{Fig:TBAE8}
\end{figure}

\subsubsection{Example: the E8 model}
Let us now consider the magnetic deformation of the critical Ising model, usually
called the \(E_8\) model. This theory is unitary, so in this case the UV limit of the
scaling function \(c_{\rm TBA}(r)\) is the ordinary central charge of the critical
Ising model rather than an effective central charge. For finite \(r\), however,
\(c_{\rm TBA}(r)\) is a finite-size scaling function, not the central charge of any
CFT. The model is integrable and contains eight stable massive
particles \cite{Zamolodchikov:1989fp}. Their masses are proportional to the components of the
Perron--Frobenius eigenvector of the (non-negative) incidence matrix \(I=2-C\) of the
\(E_8\) Dynkin diagram, equivalently the eigenvector of the Cartan matrix \(C\) with
the smallest eigenvalue. Choosing \(m_1\equiv m\) as the lightest mass, one has
\begin{align}
    m_1 &= m,
    &
    m_2 &= 2m\cos\frac{\pi}{5},
    &
    m_3 &= 2m\cos\frac{\pi}{30},
    \\
    m_4 &= 2m_2\cos\frac{7\pi}{30},
    &
    m_5 &= 2m_2\cos\frac{2\pi}{15},
    &
    m_6 &= 2m_2\cos\frac{\pi}{30},
    \\
    m_7 &= 4m_2\cos\frac{\pi}{5}\cos\frac{7\pi}{30},
    &
    m_8 &= 4m_2\cos\frac{\pi}{5}\cos\frac{2\pi}{15}.
\end{align}
The corresponding TBA system involves eight pseudoenergies,
\begin{equation}\label{eq:E8TBA}
    \mathcal E_a(\theta)
    =
    r\frac{m_a}{m}\cosh\theta
    -
    \sum_{b=1}^8
    \left(\mathcal K_{ab}\star \mathscr{L}_b\right)(\theta),
    \qquad
    \mathscr{L}_a(\theta)=\log\left(1+e^{-\mathcal E_a(\theta)}\right),
\end{equation}
with \(r=mR\). The central-charge scaling function is
\begin{equation}
    c_{\rm TBA}(r)
    =
    \frac{3r}{\pi^2}
    \sum_{a=1}^8 \frac{m_a}{m}
    \int_{-\infty}^{+\infty} d\theta\,
    \cosh\theta\,\mathscr{L}_a(\theta).
\end{equation}
The explicit kernels \(\mathcal K_{ab}\) are determined by the exact two-particle
\(S\)-matrix. For the present discussion we only need the integrated quantities
entering the UV plateau equations.

We begin with the UV limit. For the \(E_8\) TBA system, the matrix \(N_{ab}\) entering
the plateau equations is
\begin{equation}
N_{ab} =
\begin{pmatrix}
3 & 4 & 6 & 6 & 8 & 8 & 10 & 12 \\
4 & 7 & 8 & 10 & 12 & 14 & 16 & 20 \\
6 & 8 & 11 & 12 & 16 & 16 & 20 & 24 \\
6 & 10 & 12 & 15 & 18 & 20 & 24 & 30 \\
8 & 12 & 16 & 18 & 23 & 24 & 30 & 36 \\
8 & 14 & 16 & 20 & 24 & 27 & 32 & 40 \\
10 & 16 & 20 & 24 & 30 & 32 & 39 & 48 \\
12 & 20 & 24 & 30 & 36 & 40 & 48 & 59
\end{pmatrix}.
\end{equation}
Solving the corresponding plateau equations gives the following result.
\begin{equation}
    \mathcal E_1^{(0)} = \log \left(2+2 \sqrt 2\right),
    \qquad
   \mathcal E_2^{(0)} = \log \left(5+4 \sqrt 2\right),
    \qquad
    \mathcal E_3^{(0)} = \log \left(11+8 \sqrt 2\right),
\end{equation}
\begin{equation}
    \mathcal E_4^{(0)} = \log \left(16+12 \sqrt 2\right),
    \qquad
    \mathcal E_5^{(0)} = \log \left(42+30 \sqrt 2\right),
    \qquad
    \mathcal E_6^{(0)} = \log \left(56+40 \sqrt 2\right),
\end{equation}
and
\begin{equation}
    \mathcal E_7^{(0)} = \log \left(152+108 \sqrt 2\right),
    \qquad
    \mathcal E_8^{(0)} = \log \left(543+384 \sqrt 2\right).
\end{equation}
The UV central charge is then obtained from the Rogers dilogarithm formula,
\begin{equation}
    c_{\rm TBA}(0)
    =
    \frac{6}{\pi^2}
    \sum_{a=1}^8
    \mathcal L
    \left(
        \frac{1}{1+e^{\mathcal E_a^{(0)}}}
    \right)
    =
    \frac{1}{2}.
\end{equation}
This agrees with the central charge of the critical Ising CFT.

Numerically, the system~\eqref{eq:E8TBA} is solved as in the Lee--Yang case, but the
iteration is now vector-valued and must be damped:
\begin{equation}
\begin{aligned}
    \mathcal E_a^{(n+1)}(\theta)
    &=
    (1-\alpha)\,\mathcal E_a^{(n)}(\theta)
    +
    \alpha\left[
    r\frac{m_a}{m}\cosh\theta
    -
    \sum_{b=1}^8
    \left(\mathcal K_{ab}\star \mathscr{L}_b^{(n)}\right)(\theta)
    \right],
    \\
    \mathscr{L}_b^{(n)}(\theta)&=\log\left(1+e^{-\mathcal E_b^{(n)}(\theta)}\right).
\end{aligned}
\end{equation}
The need for damping can again be seen on the UV plateau. Linearizing the plateau
equations \eqref{eq:plateaueq} around their solution gives the Jacobian
\begin{equation}
    J_{ab}=-\frac{N_{ab}}{1+Y_b},
    \qquad
    Y_b=e^{\mathcal E_b^{(0)}},
\end{equation}
whose spectral radius is \(\simeq2.61>1\): the plain iteration (\(\alpha=1\)) is
unstable. With \(\alpha=1/2\) the spectral radius of the damped map,
\((1-\alpha)\mathbb 1+\alpha J\), drops to \(\simeq0.80\) and the iteration
converges. This plateau analysis is only a stability test, not the spectrum of the
full integral operator at finite \(r\), but it correctly signals the need for
damping. One updates all eight functions simultaneously, and stops when the residual
of the undamped equations, maximized over species and rapidities, falls below the
desired tolerance. The cutoff criterion is the same as for Lee--Yang, since the
lightest particle, with \(m_1=m\), has the slowest decay. %

We can also derive the leading IR behaviour. In the massive regime, the
pseudoenergies are dominated by the driving terms, and therefore we have seen that
\begin{equation}
    c_{\rm TBA}(mR)
    \sim
    \frac{6}{\pi^2} R
    \sum_a m_a K_1(m_a R).
\end{equation}
Since the modified Bessel function \(K_1(z)\) decays exponentially at large \(z\),
the dominant IR contributions come from the lightest particles. Keeping only the
lightest particle gives
\begin{equation}
    c_{\rm TBA}(mR)
    \sim
    \frac{6}{\pi^2}\,mR\,K_1(mR).
\end{equation}
Including also the second-lightest particle, whose mass is
\[
    m_2=2m\cos\frac{\pi}{5},
\]
one obtains
\begin{equation}
    c_{\rm TBA}(mR)
    \sim
    \frac{6}{\pi^2}\,mR\,K_1(mR)
    +
    \frac{12}{\pi^2}\,mR\cos\frac{\pi}{5}\,
    K_1\left(2mR\cos\frac{\pi}{5}\right)
    +\cdots .
\end{equation}
Here the ellipsis denotes contributions from the heavier particles, which are more
strongly exponentially suppressed in the IR.

In Fig.~\ref{Fig:TBAE8} we compare the numerical solution of the \(E_8\) TBA system
with the analytical UV and IR predictions. The UV value \(c=1/2\) is shown as the
dashed blue curve. The leading IR prediction, obtained by keeping only the lightest
particle, is shown as the dashed red curve, while the improved IR prediction obtained
by including also the second-lightest particle is shown as the dashed orange curve.
This example is conceptually important: unlike Lee--Yang, where one deals with a
single equation, here the full Lie-algebraic structure of the scattering theory shows
up through a genuinely coupled TBA system. Nevertheless, the UV and IR logic is
exactly the same, and the TBA still reconstructs the correct short-distance CFT data
from purely massive scattering information.
\subsection{The Y-system}\label{sec:Ysystem}

The TBA equations derived so far are integral equations: the pseudo-energy at a
rapidity $\theta$ depends, on its values
at all values of the real rapidities. In a large class of models this non-local system can
be traded for a set of local functional relations among the $Y$-functions
\begin{equation}\label{eq:Ydef}
    Y_a(\theta)=e^{\mathcal E_a(\theta)} ,
\end{equation}
evaluated at rapidities that differ by finite imaginary shifts. These relations are
known as the \textit{Y-system} \cite{Zamolodchikov:1991et,Ravanini:1992fi,Kuniba:2010ir}.
The Y-system is remarkable for several reasons, and in this section we will see
each of them at work. 

Throughout we use the conventions of the previous sections: the ground-state TBA
reads
\begin{equation}\label{eq:TBAforY}
    \mathcal E_a(\theta)=\nu_a(\theta)-\sum_b\left(\mathcal K_{ab}\star\mathscr L_b\right)(\theta),
    \qquad
    \nu_a(\theta)=r\frac{m_a}{m}\cosh\theta,
    \qquad
    \mathscr L_a=\log\left(1+e^{-\mathcal E_a}\right),
\end{equation}
with $\mathcal K_{ab}=\phi_{ab}/2\pi$ and $(f\star g)(\theta)=\int d\theta' f(\theta-\theta')g(\theta')$.
We will also use the shorthand
\begin{equation}\label{eq:shiftnotation}
    f^{[\pm k]}(\theta)\equiv f\!\left(\theta\pm \frac{i\pi k}{h}\right),
    \qquad
    f^{\pm}\equiv f^{[\pm1]} ,
\end{equation}
where the number $h$ will be fixed by the model.

\subsubsection{From the TBA to the Y-system}

Let us first understand, in general, why a local relation can emerge from
\eqref{eq:TBAforY}. The key observation is that a shift of the argument becomes a
multiplication in Fourier space. With
$\hat f(\omega)=\int d\theta\, e^{i\omega\theta}f(\theta)$ one has, for any function
analytic in the strip $|\Im\theta|\le \pi/h$ and decaying fast enough,
\begin{equation}\label{eq:shiftFourier}
    f^{+}(\theta)+f^{-}(\theta)
    \quad\longleftrightarrow\quad
    2\cosh\!\left(\frac{\pi\omega}{h}\right)\hat f(\omega) .
\end{equation}
Hence, if the Fourier transform of the kernel satisfies a relation of the schematic form
\[2\cosh(\pi\omega/h)\times(\text{kernel})= \text{ polynomial in the kernel}\,,\] applying the
shift operator to \eqref{eq:TBAforY} will remove the convolution. Three ingredients
are needed:
\begin{enumerate}
    \item[$\star$]  By simple trigonometric identities,  we have \begin{equation}\label{eq:drivingzero}
        \nu_a^+ + \nu_a^- - \sum_b I_{ab}\,\nu_b
        = \frac{r}{m}\cosh\theta\left(2\cos\frac{\pi}{h}\,m_a-\sum_b I_{ab}m_b\right)=0 ,
    \end{equation}
    provided the vector of masses is the Perron--Frobenius eigenvector of the incidence
    matrix $I_{ab}$ of a Dynkin diagram, with eigenvalue $2\cos(\pi/h)$, where $h$ is the
    Coxeter number. This is exactly the property of the masses of the ADE diagonal
    scattering theories, of which the $E_8$ model of Fig.~\ref{Fig:TBAE8} is an
    example: its mass spectrum is the Perron--Frobenius vector of the
    $E_8$ Dynkin diagram.
    \item[$\star$]  For the minimal ADE diagonal scattering theories considered here, the kernels obtained from their exact S-matrices satisfy the following model-dependent identity \cite{Zamolodchikov:1991et,Ravanini:1992fi,Klassen:1989ui}
    \begin{equation}\label{eq:kernelidentityFourier}
        \left(\delta_{ab}-\hat{\mathcal K}_{ab}(\omega)\right)^{-1}
        =
        \delta_{ab}-\frac{I_{ab}}{2\cosh(\pi\omega/h)} ,
    \end{equation}
    which, multiplying by $2\cosh(\pi\omega/h)$ and rearranging, is equivalent to
    \begin{equation}\label{eq:kernelidentity}
        \mathcal K_{ab}\!\left(\theta+\tfrac{i\pi}{h}-i0\right)
        +
        \mathcal K_{ab}\!\left(\theta-\tfrac{i\pi}{h}+i0\right)
        -\sum_c I_{ac}\mathcal K_{cb}(\theta)
        =
        -I_{ab}\,\delta(\theta).
    \end{equation}

    More precisely diagonal scattering alone does not imply this identity. A rapidity-dependent CDD factor changes the kernel and, in general, need not preserve the equations above.

    The $\pm i0$ prescriptions are important: the kernels have poles at
    $\theta=\pm i\pi/h$, and the contact term on the right-hand side is the
    contribution of these poles when the shifted contours are brought back to the
    real axis.
    \item[$\star$] The functions $\mathcal E_a$ must be analytic in the strip $|\Im\theta|\le\pi/h$, so that the shifts are legitimate. For the ground state
    this is the case; for excited states it is not, and this will be important below.
\end{enumerate}
Applying $f\mapsto f^++f^--\sum_b I_{ab}f_b$ to \eqref{eq:TBAforY} and using
\eqref{eq:drivingzero}--\eqref{eq:kernelidentity} we find
\begin{equation}
    \mathcal E_a^+ + \mathcal E_a^- -\sum_b I_{ab}\,\mathcal E_b
    =
    \sum_b I_{ab}\,\mathscr L_b ,
    \qquad\text{i.e.}\qquad
    \mathcal E_a^+ + \mathcal E_a^-
    =\sum_b I_{ab}\log\left(1+e^{\mathcal E_b}\right),
\end{equation}
since $\mathcal E+\log(1+e^{-\mathcal E})=\log(1+e^{\mathcal E})$. Exponentiating,
\begin{equation}\label{eq:YsystemADE}
    Y_a^+(\theta)\,Y_a^-(\theta)
    =
    \prod_b \left(1+Y_b(\theta)\right)^{I_{ab}} .
\end{equation}
This is the Y-system proposed by Zamolodchikov \cite{Zamolodchikov:1991et}. Notice
that the volume $r$, the masses and the explicit form of the
S-matrix disappeared apparently from the equation.

\paragraph{Example: Lee-Yang model}
Lee–Yang is treated separately: $I_{11} = 1$ is an effective one-node incidence, rather than the incidence matrix of an ordinary ADE Dynkin diagram and $h = 3$.
Indeed $2\cos(\pi/3)=1$, so that condition \eqref{eq:drivingzero} is the identity
$\cosh(\theta+i\pi/3)+\cosh(\theta-i\pi/3)=\cosh\theta$, and the kernel identity
\eqref{eq:kernelidentity} becomes
\begin{equation}
    \mathcal K\!\left(\theta+\frac{i\pi}{3}-i0\right)
    +
    \mathcal K\!\left(\theta-\frac{i\pi}{3}+i0\right)
    =
    \mathcal K(\theta)-\delta(\theta).
\end{equation}
The TBA then collapses to
\begin{equation}
    \mathcal E\!\left(\theta+\frac{i\pi}{3}\right)
    +
    \mathcal E\!\left(\theta-\frac{i\pi}{3}\right)
    =
    \mathcal E(\theta)
    +
    \log\!\left(1+e^{-\mathcal E(\theta)}\right),
\end{equation}
that is
\begin{equation}\label{eq:YsystemLY}
    Y\!\left(\theta+\frac{i\pi}{3}\right)
    Y\!\left(\theta-\frac{i\pi}{3}\right)
    =
    1+Y(\theta).
\end{equation}

\paragraph{Excited states from analyticity}
This new point of view explains the structure of the excited-state TBA of
eq.~\eqref{eq:TBAexcited}. For an excited state the Y-system
\eqref{eq:YsystemADE} is unchanged, but the analyticity condition changes: some of the functions
$1+Y_b$ develop zeros $\theta_j$ inside the strip as explained previously. Then the right-hand side of
\eqref{eq:YsystemADE} vanishes at $\theta_j$, which forces, for every neighbouring node $a$, a zero of $Y_a$ at
$\theta_j+i\pi/h$ or at $\theta_j-i\pi/h$. This is the method of Dorey and
Tateo \cite{Dorey:1996re}: the same functional relation describes all states,
and different states correspond to different patterns of zeros and different
choices of logarithmic branches. The pattern changes when, as $r$ varies, a zero
crosses the boundary of the strip, and it must be followed by analytic continuation
in $r$ \cite{Dorey:1996re,Bazhanov:1996aq}.

\paragraph{Periodicity and conformal data}

The most striking property of the Y-system is that its solutions have some type of  periodicity. Consider
the Lee--Yang relation \eqref{eq:YsystemLY} and set $Y_k\equiv Y(\theta+ik\pi/3)$
for fixed $\theta$. The Y-system becomes the recursion $Y_{k+1}=(1+Y_k)/Y_{k-1}$.
Starting from arbitrary $Y_0=x$, $Y_1=y$:
\begin{equation}\label{eq:pentagon}
    Y_2=\frac{1+y}{x},\qquad
    Y_3=\frac{1+x+y}{xy},\qquad
    Y_4=\frac{1+x}{y},\qquad
    Y_5=x,\qquad Y_6=y .
\end{equation}
The sequence is periodic with period five. This is the classic five-term (pentagon)
recursion, related to the five-term identity of the dilogarithm. For the Lee--Yang
Y-functions it means
\begin{equation}
    Y\!\left(\theta+\frac{5\pi i}{3}\right)=Y(\theta).
\end{equation}
This is a crucial condition, which can be easily generalized to
\cite{Zamolodchikov:1991et}
\begin{equation}\label{eq:Yperiodicity}
    Y_a\!\left(\theta+i\pi\,\frac{h+2}{h}\right)=Y_{\bar a}(\theta) \ ,
\end{equation} and that can be used to constrain the $Y$-function.

This periodicity constrains the powers that may appear in the UV expansion. In the kink region the basic allowed step is $r^{2h/(h+2)}$, but periodicity alone does not determine which allowed power corresponds to one insertion of the physical perturbing coupling. If that insertion corresponds to the n-th step, comparison with $\lambda R^{2-2\Delta}$ gives
\[
\Delta=1-\frac{nh}{h+2}.
\]
The value of n requires additional input, such as the operator content, selection rules or an independent mass–coupling relation. For Lee-Yang, $h = 3$ and the physical perturbing field has $\Delta = -1/5$; its coupling scales as $r^{12/5}$, the second allowed step ($n=2$). Thus the Y-system periodicity is consistent with this perturbation.

\subsection{The TBA today: recent perspectives}
As we saw in these notes, the TBA is a powerful tool to compute the thermodynamics of integrable systems. It was originally developed to study the thermodynamics of the Bose gas
\cite{Yang:1968rm}. Through the mirror trick, it also provides a tool to compute
finite-volume spectra of relativistic QFTs \cite{Zamolodchikov:1989cf}. In the last
fifteen years its applications have widened considerably. We close the chapter with a short
and necessarily incomplete guide to some of these developments. 

\paragraph{Out of equilibrium: GGE and generalized hydrodynamics.}
An integrable system does not thermalize to a Gibbs state, because of its infinitely
many conserved charges $Q_k$. At late times, for example after a quench, it relaxes instead to a
\emph{generalized Gibbs ensemble} (GGE), $\rho\propto e^{-\sum_k\beta_kQ_k}$
\cite{Rigol:2007hbz,Ilievski:2015jhc,Essler:2016ufo}, where $Q_k$ are the infinitely many charges of the integrable model. The TBA \eqref{eq:TBA}
goes through almost unchanged, with the driving term
$\beta E(\theta)$ replaced by a generic source $w(\theta)=\sum_k\beta_k q_k(\theta)$.
The ``quench action'' method uses a generalization of the  Yang--Yang functional to find the
stationary state from the overlaps with the initial state \cite{Caux:2013ra}. When the
GGE parameters vary slowly in space and time, one obtains \emph{generalized
hydrodynamics} (GHD) \cite{Castro-Alvaredo:2016cdj,Bertini:2016tmj}: those models are among the very few models in which (generalized) hydrodynamics can be derived from the microscopic model.  The Yang--Yang thermodynamics in this context was measured on an atom
chip \cite{vanAmerongen:2008zz}, and GHD was used to describe the real phenomena measured in experiments \cite{Kinoshita:2006xby,Schemmer:2019jll,Malvania:2021swt}. Similar techniques also explain anomalous transport in
spin chains. In the isotropic Heisenberg chain spin transport is superdiffusive,
with exponent $z=3/2$ and Kardar-Parisi-Zhang scaling
\cite{Ljubotina:2019odz,Wei:2021wko}. See \cite{Doyon:2019nhl,Doyon:2023zcl} for
reviews.

\paragraph{CDD factors, $T\bar T$ and the Hagedorn transition}
A CDD factor multiplies the S-matrix without spoiling unitarity, crossing or
factorization. The simplest one,
\begin{equation}\label{eq:TTbarCDD}
    S_{ab}(\theta)\;\longrightarrow\;S_{ab}(\theta)\,e^{-i t\, m_am_b\sinh\theta},
\end{equation}
has a deep physical interpretation. Since $m_am_b\sinh(\theta_a-\theta_b)=p_aE_b-E_ap_b$,
the extra phase in the Bethe--Yang equations of particle $j$ is
$e^{-it(p_jE-E_jP)}$, where $E$ and $P$ are the total energy and momentum. For
$P=0$ this is just a shift of the volume, $R\to R-tE$, so that
\begin{equation}\label{eq:TTbarBurgers}
    E(R,t)=E(R-t\,E(R,t),0) .
\end{equation}
This is the solution of the inviscid Burgers equation
$\partial_tE=-E\,\partial_RE$, and it is precisely the spectrum of the
$T\bar T$-deformed theory \cite{Zamolodchikov:2004ce,Smirnov:2016lqw,Cavaglia:2016oda}.
The TBA shows that the statement holds at all volumes, including the L\"uscher
corrections. Starting from a CFT, $E(R,0)=-\pi c/6R$, one finds
\begin{equation}
    E(R,t)=\frac{R-\sqrt{R^2+\frac{2\pi c}{3}t}}{2t}.
\end{equation}
For $t<0$ the square root becomes complex below $R_H=\sqrt{2\pi c|t|/3}$. This is called a
Hagedorn density of states. For $c=D-2$ free
bosons this formula reproduces the Nambu--Goto spectrum of a string in $D$ dimensions
\cite{Dubovsky:2012wk}. More
general CDD factors produce generalized $T\bar T$ deformations and an infinite
landscape of TBAs, whose Hagedorn singularities and possible UV completions are
under active study \cite{Smirnov:2016lqw,Camilo:2021gro,Cordova:2021fnr} (see also
\cite{Jiang:2019epa} for a more pedagogical review).

\paragraph{AdS/CFT and the Quantum Spectral Curve}
Through AdS/CFT, the scaling dimensions of single-trace operators in planar
$\mathcal N=4$ SYM are energies of a string on a cylinder. These energies are
computed by a Bethe--Yang system that is valid only asymptotically, with L\"uscher
(``wrapping'') corrections appearing at high loop order
\cite{Ambjorn:2005wa,Bajnok:2008bm,Bajnok:2010ke}. The mirror trick \eqref{eq:mirrorTrick} turns the problem into a TBA for the mirror theory
\cite{Arutyunov:2009ur,Bombardelli:2009ns,Gromov:2009bc} or, as we explained above, an equivalent Y-system. It was used to compute, for instance, the Konishi anomalous
dimension at finite coupling \cite{Gromov:2009zb,Frolov:2010wt}. Exploiting all the
analyticity of the Y-functions reduced the infinite TBA to a finite set of equations, usually called the \emph{Quantum Spectral Curve}
\cite{Gromov:2013pga,Gromov:2017blm}. Today it is the most efficient tool for
high-precision spectroscopy in $\mathcal N = 4$ SYM. It has been combined with the numerical conformal
bootstrap in the study of line defects \cite{Cavaglia:2021bnz} (a technique sometimes called \textit{bootstrability}). The same techniques have also been extended to the fishnet CFTs
\cite{Gromov:2017cja,Basso:2019xay} and to AdS$_3$/CFT$_2$
\cite{Frolov:2021bwp,Ekhammar:2021pys,Cavaglia:2021eqr,Brollo:2023pkl}.

\paragraph{Other recent perspectives}
The TBA also played a crucial role in other physical problems. Among them the TBA and Bethe Ansatz equations have
thus become an exactly solvable laboratory for resurgence and trans-series in QFT
\cite{Volin:2009wr,Marino:2019eym,Marino:2021dzn}, for example in asymptotically free models such as the $\mathrm O(N)$ sigma models at large chemical potential.
Other observables at zero and finite temperature include correlation functions, which can be expanded in form factors. These can be built on the TBA occupation numbers \cite{Leclair:1999ys}. Another recent interesting direction is the connection of the TBA with the Dashen--Ma--Bernstein formula~\eqref{eq:DMB} \cite{Dashen:1969ep,Baratella:2025fcj} and, more generally, the relation between the TBA and other methods (Hamiltonian truncation, S-matrix bootstrap) which could be generalized also for non-integrable models \cite{James:2017cpc,EliasMiro:2019kyf}.  Finally, a recent line of research studies the classical limit of the TBA. It
describes the thermodynamics of integrable classical field theories in terms of
solitons and radiation, either from a direct  semiclassical limit of quantum TBAs
\cite{DeLuca:2016etx,Koch:2023xuw} or from the inverse scattering
transform \cite{Brollo:2026wvo}.

\newpage

\newpage

\bibliography{bib}
\bibliographystyle{ytphys}

\end{document}